\documentclass[PAPER, atlasdraft=false, cernpreprint, UKenglish, texmf, orcidlogo]{atlasdoc}
\usepackage{atlaspackage}
\usepackage{atlasbiblatex}

\usepackage{atlasphysics}
\graphicspath{{logos/}{figures/}}

\usepackage{ANA-STDM-2024-17-PAPER-defs}
\usepackage{PMGRefs-defs}
\AtlasTitle{Measurement of jet observables sensitive to $c$-quark fragmentation using events containing a $W$ boson and a charmed meson in $pp$ collisions at $\sqrt{s} = \SI{13}{\TeV}$ with the ATLAS detector}

\AtlasAbstract{%
The longitudinal and transverse fragmentation properties of jets containing charmed ($c$-) hadrons are studied using \SI{140}{\ifb} of $\sqrt{s}=\SI{13}{\TeV}$ proton--proton collision data collected with the ATLAS detector at the Large Hadron Collider. Events are required to have a $W$ boson candidate and a reconstructed $c$-hadron. The $W$ boson is reconstructed from an electron or a muon and the missing transverse momentum. The $c$-hadrons are reconstructed in the modes $D^{+} \to K^- \pi^+ \pi^+$ and $D^{*+} \to D^{0} \pi^+ \to (K^- \pi^+) \pi^+$ and the charge-conjugate decays. Events are separated into regions dominated by $W+c$-hadron associated production and by top-quark pair production based on the presence of identified $b$-tagged jets geometrically separated from reconstructed $c$-hadrons. Fragmentation observables are studied for four collections of anti-$k_t$ jets: charged-particle jets with radius parameters $R=0.6$, 0.8 and 1.0 and particle jets with $R=0.4$. The analysis exploits the charge correlation of the $W$ boson and the $c$-quark to remove charge-symmetric backgrounds, including those from gluon splitting into heavy-flavour quark pairs and from $b$-jets produced in top-quark decays. The measured normalised differential cross sections are compared with the predictions of several Monte Carlo generators. In $W$+$c$ events, the predictions of \textsc{Pythia}~8 with the A14 tune describe the longitudinal observables best, while those of \textsc{Sherpa}~2.2.11 and \textsc{Herwig}~7 correspond to a harder fragmentation than observed for charged-particle jets. In these events, all generators predict a smaller mean transverse momentum of the $D^{+}$ meson relative to the axis of charged-particle jets than measured.
}

\AtlasRefCode{STDM-2024-17}

\PreprintIdNumber{CERN-EP-2026-312}

\AtlasJournal{\EPJC}
\hypersetup{pdftitle={ATLAS document},pdfauthor={The ATLAS Collaboration}}

\begin{document}

\maketitle

\enlargethispage{2\baselineskip}
\tableofcontents

\clearpage
%

%
\section{Introduction}
\label{sec:introduction}

At leading order (LO) in perturbation theory, Quantum Chromodynamics (QCD) calculations of hadron collider cross sections are based on the factorisation into a hard scattering process that can be calculated perturbatively and into non-perturbative initial- and final-state distributions that must be determined experimentally.
These initial- and final-state distributions are known as parton distribution functions and fragmentation functions, respectively.
Higher order corrections modify this approach by allowing for the evolution of the initial- and final-state configurations through gluon radiation, resulting in a calculable logarithmic dependence on the momentum transfer.
Fragmentation functions $D_i^h(z,\mu^2)$ represent the probability that an
outgoing parton of species $i$ produces a hadron $h$ that carries a fraction $z$ of the parton's momentum.  Here $\mu$ represents the factorisation scale, typically of the order of the momentum transfer $q$~\cite{ParticleDataGroup:2024cfk}.
A central assumption of these calculations is that the fragmentation functions are universal and process-independent.
For heavy quarks, this assumption is challenged by measurements in $pp$ collisions at the LHC, which show that charm and beauty quarks hadronise into baryons more often than in $e^+e^-$ and $ep$ collisions, most strongly at hadron transverse momenta up to a few~\GeV~\cite{ALICE:2021dhb,ALICE:2021rzj,ALICE:2023sgl,CMS-HIN-21-004,LHCb:2019fns,LHCb:2023wbo}.
Several hadronisation mechanisms have been proposed to describe this enhancement~\cite{Christiansen:2015yqa,He:2019tik,Song:2018tpv,Minissale:2020bif,Altmann:2024odn}.
Whether the momentum distributions of heavy-flavour mesons are also process-dependent has not yet been established.

In the case of heavy quarks, the hadron containing the fragmenting quark is expected to carry a large fraction of the quark's momentum~\cite{Khoze:1976sf,Bj1978}.  This prediction has been verified experimentally.
Charm fragmentation was measured in $e^+e^-$ annihilation both at centre-of-mass energies ($\sqrt{s}$) near the $\Upsilon(4S)$ resonance using data collected by CLEO~\cite{CLEO:2004enr} and Belle~\cite{Belle:2005mtx,Belle:2017caf,Belle:2024vua},\footnote{The numerical results of \Refn{\cite{Belle:2005mtx}} were removed from its HEPData record in November 2014 at the request of the authors because of an unrecoverable error in the measurement~\cite{Belle:2005mtx:hepdata}.} and on the $Z$ pole using data collected at LEP by ALEPH~\cite{ALEPH:1999syy} and OPAL~\cite{OPAL:1994cct}.
Results on bottom fragmentation are dominated by measurements performed on the $Z$ pole~\cite{OPAL:2002plk,ALEPH:2001pfo,DELPHI:2011aa,SLD:2002poq}.
For these measurements, the initial quark momentum is taken to be the beam energy; thus, they are independent of a choice of jet finding algorithm.
Charm fragmentation has also been studied using electron--proton ($ep$) collisions at HERA~\cite{H1:2008nbh,ZEUS:2008axw}, proton--antiproton ($p\overline p$) collisions at the Tevatron~\cite{CDF:1989gpa}, and proton--proton ($pp$) collisions at the Large Hadron Collider (LHC)~\cite{STDM-2011-12,ALICE:2019cbr,ALICE:2022mur,ALICE:2023jgm,CMS-HIN-18-007}. These measurements require an experimental observable, such as the momentum of a jet built from the final-state particles, to act as a proxy for the initial quark momentum.

Although existing measurements provide strong constraints on bottom fragmentation, the situation is less favourable in the case of charm.
Data collected at centre-of-mass energies near the $\Upsilon(4S)$ resonance must be corrected for initial-state photon radiation, and at these low energies the effects of the hadron mass on the phase space are appreciable~\cite{Kneesch:2007ey}.
Non-perturbative power corrections and a careful treatment of heavy-quark thresholds are required to evolve the fragmentation functions measured at these low energies to higher scales~\cite{Cacciari_2024}.
The evolution of fragmentation functions measured at the $Z$ pole is less sensitive to such non-perturbative contributions.
The LEP measurements, however, require significant corrections for feed-down from bottom decays, and at low $z$ they are dominated by contributions from gluon splitting into heavy-flavour (HF) pairs~\cite{Mangano:1992qq,Seymour:1994bz,Miller:1998ig}.
Measurements from hadron colliders have even larger uncertainties due to the modelling of gluon splitting.  Furthermore, unlike the $e^+e^-$ case,
the quark momentum  must be approximated using results obtained by applying
a jet finding algorithm to the final-state particles.\footnote{In $ep$ collisions, several definitions of the fragmentation variable were employed.  Some use a jet clustering algorithm. The \enquote{hemisphere method} instead divides the energy plus longitudinal momentum of the $c$-hadron by the sum of the energies and momenta of all particles in its hemisphere of the $\gamma^{*}p$ rest frame.}  Fragmentation observables therefore depend on the choice of algorithm and predictions for the distributions of these observables are sensitive to the details of the showering Monte Carlo (MC) used to obtain these predictions.

The measurements at hadron colliders cited above use inclusive samples of jets containing $c$-hadrons, in which the $c$-quarks are produced by several mechanisms, including gluon splitting. None of them separates single $c$-quarks produced in the hard process from $c$-quark/antiquark pairs arising from gluon splitting. In the signal processes studied in this paper, the $c$-quark is produced in association with a leptonically decaying \Wboson boson.
The contributions from gluon splitting largely cancel out in the difference between events with opposite-sign and same-sign charges of the lepton and the $c$-hadron, as described below. Such events therefore allow the fragmentation of $c$-quarks produced in the hard process to be studied at a hadron collider.
The modelling of charm fragmentation in MC generators affects the simulation of $c$-jets, for example their identification with flavour-tagging algorithms that are trained on simulated events. It thereby also affects measurements involving charm quarks, such as searches for Higgs boson decays into charm quarks.

\begin{figure}[hbtp!]
\centering
\subfloat[]{
\includegraphics{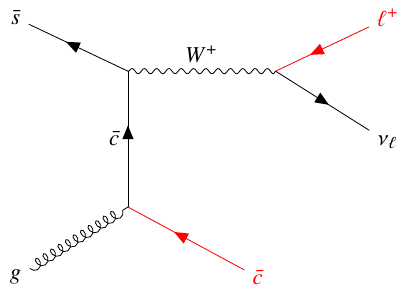}
\label{fig:FeynWc}
}\hfill
\subfloat[]{
\includegraphics{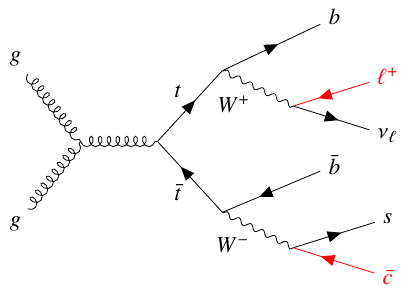}
\label{fig:Feyttbar}
}
\caption[]{Examples of leading-order Feynman diagrams for
signal processes that lead to prompt \Dmeson
production: \protect\subref{fig:FeynWc} \Wplusc and
\protect\subref{fig:Feyttbar} \Wtocs decays in \ttbar events.  The colours highlight the fact that the lepton and the charm antiquark have opposite charges.}
\label{fig:FeynWcAndttbar}
\end{figure}

This paper presents a measurement of observables sensitive to $c$-quark fragmentation using events containing a leptonically decaying \Wboson boson and a fully reconstructed prompt $c$-hadron using \SI{140}{\ifb} of $\sqrt{s}=\SI{13}{\TeV}$
$pp$ collision data recorded with the ATLAS detector at the LHC.
The event and object selection and fitting techniques follow closely those
of the ATLAS measurement of the production cross section for a \(W\) boson in association with a $c$-hadron in \(pp\) collisions~\cite{STDM-2019-22}.
The $c$-hadrons are reconstructed in the modes
$D^{+} \to K^{-} \pi^+ \pi^+$ and $D^{*+} \to D^{0}\pi^+ \to (K^- \pi^+) \pi^+$ (and their charge conjugates)\footnote{For simplicity, charge conjugated states are implied from here onwards and the symbol $D^0$ is used to represent either $D^0$ or $\overline{D^0}$.}, collectively referred to as \Dmeson.
The signal includes contributions from two processes, the production of a $c$-quark in association with a $W$ boson (\Wplusc) and top-quark pair production (\ttbar) where one \Wboson boson
decays via the \Wtocs mode\footnote{Here and in the following, \Wtocs also includes the Cabibbo-suppressed $\Wboson\rightarrow c\bar{d}$ decays.} (see  \Fig{\ref{fig:FeynWcAndttbar}} for
representative Feynman diagrams).
The contributions from these processes can be separated into
\Wplusc-enriched and \ttbar-enriched regions by categorising the
events according to whether $b$-tagged jets separated in phase space from the
\Dmeson candidate are present.  For both signal processes,
the charged lepton and the $c$-quark have opposite-sign electric charges,
while many of the backgrounds (e.g. gluon splitting and $b$-hadron production from \ttbar events)
have equal rates for the production of leptons and \Dmeson
with opposite-sign (OS) or same-sign (SS) charges.
This is exploited in the analysis by extracting the signal as the
difference between the number of OS and SS candidates,
denoted OS--SS.

Signal and background yields are determined using a
profile likelihood  fit~\cite{Cowan:2010js} to the reconstructed
secondary vertex mass distribution for the \Dplus and the mass
difference $\mdiff \equiv m(\DstarPlus) - m(\Dzero)$ for the \DstarPlus.

Three observables sensitive to charm fragmentation are measured:
\begin{eqnarray*}
\zt & \equiv & \frac{|\ptD|}{|\ptJ|} \;,\\
\zl & \equiv & \frac{\pD \cdot \pJ}{|\pJ|^2} \;,\\
\ptRel &  \equiv & \frac{|\pD \times \pJ|}{|\pJ|},
\end{eqnarray*}
where \pD is the three-momentum of the \Dmeson,  \pJ is the three-momentum of the jet containing the \Dmeson and \ptD and \ptJ are the transverse momenta with respect to the beamline of the \Dmeson and of the jet, respectively.
The transverse momentum ratio, \zt, is the simplest observable to construct and is used as part of the definition of the fiducial region.
The longitudinal profile, \zl, quantifies the fraction of the jet momentum carried by the \Dmeson in the direction parallel to the jet axis while the transverse profile, \ptRel, quantifies the momentum of the meson in the
direction orthogonal to the jet axis.
These observables are measured for
four jet collections, all of which use the \antikt algorithm~\cite{Cacciari:2008gp,Fastjet}. Jets with a radius parameter $R=0.4$ are reconstructed using the particle-flow strategy~\cite{PERF-2015-09}, and \trackjets with radius parameters $R=0.6$, 0.8 and 1.0 are reconstructed from inner-detector tracks (\Sect{\ref{sec:reconstruction:basicObjects}}).
For \trackjets, fragmentation observables are studied for four
intervals of jet transverse momentum: $8 \le \ptJ < \SI{20}{\GeV}$, $20 \le \ptJ < \SI{25}{\GeV}$,
$25 \le \ptJ < \SI{50}{\GeV}$ and $50 \le \ptJ < \SI{150}{\GeV}$.  For particle-flow jets, the intervals
$25 \le \ptJ < \SI{50}{\GeV}$ and $50 \le \ptJ < \SI{150}{\GeV}$ are employed.
For the \ttbar process, only these two intervals are used for all jet collections.
Measurements fully unfolded to particle level (particle-flow jets to
\textit{particle jets}
and \trackjets to \textit{charged-particle jets})
are compared with the predictions of several state-of-the-art MC generators using different parton shower and hadronisation models.

Results obtained using $R=0.4$ particle jets allow a comparison of the data with MC predictions for the standard ATLAS choice of jet algorithm.  These measurements, however, have significant systematic uncertainties due to jet energy scale (JES), jet energy resolution (JER) and jet angular resolution (JAR).  Measurements obtained using track jets, which are unfolded to charged-particle jets, have better experimental resolution and smaller associated uncertainties, which depend on the tracking performance rather than on the combined tracking and calorimeter performance, but are more sensitive to the MC modelling of hadronisation. Additionally, such \chjet-based measurements can be used to study fragmentation observables using large $R$ jets, which may be more appropriate at low \ptJ, with only minimal dependence on
the effects of multiple interactions in the same and neighbouring bunch crossings
(\pileup).

This paper is organised as follows.
\Sect{\ref{sec:detector}} provides a brief overview of the ATLAS detector.
The data and the MC simulation samples used for the analysis are described in \Sect{\ref{sec:samples}}.
\Sect{\ref{sec:event_reconstruction}} discusses the physics objects used in the analysis as well as the event selection criteria.
The extraction of  the signal and background yields from the \Dmeson candidate mass distributions is  discussed in \Sect{\ref{sec:massFit}}.
The strategy to extract the distribution of the background-subtracted reconstruction-level fragmentation observables and the uncertainties in these distributions is presented in \Sect{\ref{sec:frag_observables}}, together with
the definition of the unfolding observables.
The method of unfolding the observables to particle level, including the definition of the fiducial region, is provided in \Sect{\ref{sec:unfolding}}.
The results of the unfolding, together with the comparisons to MC
predictions, are presented in \Sect{\ref{sec:results}} and conclusions are
provided in \Sect{\ref{sec:conclusions}}.

%


%
\section{The ATLAS detector}
\label{sec:detector}
\newcommand{\AtlasCoordFootnote}{%
ATLAS uses a right-handed coordinate system with its origin at the nominal interaction point (IP)
in the centre of the detector and the \(z\)-axis along the beampipe.
The \(x\)-axis points from the IP to the centre of the LHC ring,
and the \(y\)-axis points upwards. Cylindrical coordinates \((r,\phi)\) are used in the transverse plane,
\(\phi\) being the azimuthal angle around the \(z\)-axis.
The pseudorapidity is defined in terms of the polar angle \(\theta\) as \(\eta = -\ln \tan(\theta/2)\).
Angular distance is measured in units of \(\Delta R \equiv \sqrt{(\Delta\eta)^{2} + (\Delta\phi)^{2}}\).}

The ATLAS detector~\cite{PERF-2007-01} at the LHC covers nearly the entire solid angle around the collision point.\footnote{\AtlasCoordFootnote}
It consists of an inner tracking detector surrounded by a thin superconducting solenoid, electromagnetic and hadronic calorimeters,
and a muon spectrometer incorporating three large superconducting air-core toroidal magnets.

The inner-detector system (ID) is immersed in a \qty{2}{\tesla} axial magnetic field
and provides charged-particle tracking in the range \(|\eta| < 2.5\).
The high-granularity silicon pixel detector covers the vertex region and typically provides four measurements per track,
the first hit generally being in the insertable B-layer (IBL) installed before Run~2~\cite{ATLAS-TDR-19,PIX-2018-001}.
It is followed by the Semiconductor Tracker (SCT), which usually provides eight measurements per track.
These silicon detectors are complemented by the transition radiation tracker (TRT),
which enables radially extended track reconstruction up to \(|\eta| = 2.0\).

The calorimeter system covers the pseudorapidity range \(|\eta| < 4.9\).
Within the region \(|\eta|< 3.2\), electromagnetic calorimetry is provided by barrel and
endcap high-granularity lead/liquid-argon (LAr) calorimeters,
with an additional thin LAr presampler covering \(|\eta| < 1.8\)
to correct for energy loss in material upstream of the calorimeters.
Hadronic calorimetry is provided by the steel/scintillator-tile calorimeter,
segmented into three barrel structures within \(|\eta| < 1.7\), and two copper/LAr hadronic endcap calorimeters.
The solid angle coverage is completed with forward copper/LAr and tungsten/LAr calorimeter modules
optimised for electromagnetic and hadronic energy measurements, respectively.

The muon spectrometer (MS) comprises separate trigger and
high-precision tracking chambers measuring the deflection of muons in a magnetic field generated by the superconducting air-core toroidal magnets.
The field integral of the toroids ranges between \num{2.0} and \qty{6.0}{\tesla\metre}
across most of the detector.
Three layers of precision chambers, each consisting of layers of monitored drift tubes, cover the region \(|\eta| < 2.7\),
complemented by cathode-strip chambers in the forward region, where the background is highest.
The muon trigger system covers the range \(|\eta| < 2.4\) with resistive-plate chambers in the barrel, and thin-gap chambers in the endcap regions.

The luminosity is measured mainly by the LUCID--2~\cite{LUCID2} detector that records Cherenkov light produced in the quartz windows of photomultipliers located close to the beampipe.

Events are selected by the first-level trigger system implemented in custom hardware,
followed by selections made by algorithms implemented in software in the high-level trigger~\cite{TRIG-2016-01}.
The first-level trigger accepts events from the \qty{40}{\MHz} bunch crossings at a rate close to \qty{100}{\kHz},
which the high-level trigger further reduces in order to record complete events to disk at about \qty{1.25}{\kHz}.

A software suite~\cite{SOFT-2022-02} is used in data simulation, in the reconstruction
and analysis of real and simulated data, in detector operations, and in the trigger and data acquisition
systems of the experiment.


%
\section{Data and Monte Carlo samples}
\label{sec:samples}
%
%

\subsection{Data set description}
\label{sec:samples:data}

Events are selected from $\sqrt{s}=\SI{13}{\TeV}$ $pp$ collision data
collected with the ATLAS detector in the period between 2015 and 2018 (Run~2 of the LHC).
After data quality requirements~\cite{DAPR-2018-01} are applied to ensure that all detector
components are in good working condition, the data set amounts to an integrated luminosity of \SI{140}{\ifb} with an uncertainty of  \SI{0.83}{\percent}~\cite{DAPR-2021-01}.

Events were recorded by either single-electron or single-muon triggers~\cite{TRIG-2018-05,TRIG-2018-01}.
The minimum \pt threshold ranged during data-taking from \SI{24}{\GeV} to \SI{26}{\GeV} for electrons and from \SI{20}{\GeV} to \SI{26}{\GeV} for muons.
These triggers include isolation requirements. Additional triggers with higher \pt thresholds and without isolation requirements are used to increase the selection efficiency.


%

%
\subsection{Simulated Monte Carlo samples}
\label{sec:samples:mc}
MC simulations are used to model the signal and all backgrounds except QCD \MJ production,
which is modelled using data-driven methods.
Samples  produced with various MC generators are processed using a full detector simulation~\cite{SOFT-2010-01}
based on \GEANT~\cite{Agostinelli:2002hh} and then reconstructed using the same algorithms as the data.
Pile-up is modelled by overlaying
each simulated hard scattering event with inelastic $pp$ events generated with \PYTHIA[8.186]~\cite{Sjostrand:2007gs}
using the \nnpdftwo set of parton distribution functions (PDFs)~\cite{Ball:2012cx} and a set of tuned parameters called the A3 tune~\cite{ATL-PHYS-PUB-2016-017}.
The MC events are weighted to reproduce the distribution of the average number of interactions per bunch crossing (\avgmu) observed in the data.
A reweighting procedure is applied to all MC samples to correct the $c$-hadron production fractions to the world-average values of \Refn{\cite{Lisovyi:2015uqa}}, following the procedure of \Refn{\cite{ATL-PHYS-PUB-2022-035}}.

Three different packages are used in this analysis to model the parton shower and hadronisation: \PYTHIA[8], \SHERPA and \HERWIG[7].
For samples generated using \PYTHIA[8] or \HERWIG[7],
the decays of bottom and charm hadrons are simulated using the \EVTGEN program~\cite{Lange:2001uf}.  For samples generated with \SHERPA, the native \SHERPA decay tables are used.
The three packages differ in how they model heavy-flavour fragmentation.
Fragmentation in \PYTHIA[8] is based on the Lund string model~\cite{Andersson:1983ia,Sjostrand:1984ic}. The functional form of the charm fragmentation function used in the A14 tune~\cite{ATL-PHYS-PUB-2014-021}
of \PYTHIA[8] is
the Bowler--Lund model~\cite{Bowler:1981sb}:

$$
f(z) \propto \frac{1}{z^{1+R_c b m_{c}^2}}\left(1-z \right) ^a \exp \left(-\frac{bm_{\mathrm{h,T}}^2}{z} \right)
$$

where $z$ is the fraction of the quark  momentum that is carried by the daughter hadron,
$m_c$ is the $c$-quark mass,
$m_{\mathrm{h,T}}$ is the transverse mass of the hadron ($m_{\mathrm{h,T}}^2 = m_{\mathrm{hadron}}^2 + p_{\mathrm{T,hadron}}^2$) and $m_{\mathrm{hadron}}$ and $p_{\mathrm{T,hadron}}$ are the hadron mass and transverse momentum with respect to the string axis, respectively. The parameters $a$ and $b$ are taken to be universal for all quark species, while the Bowler parameter $R_c$ modifies the fragmentation function of $c$-quarks only. Larger values of $R_c$ give a softer $c$-quark fragmentation function.
The A14 tune keeps the fragmentation parameters of the Monash 2013 tune~\cite{Skands:2014pea}, $a = 0.68$, $b = \SI{0.98}{\GeV^{-2}}$ and $R_c = 1.32$, which were determined from $e^+e^-$ data at the $Z$ pole.
The default hadronisation model in \SHERPA is a cluster fragmentation model implemented in AHADIC++~\cite{Winter:2003tt}.  Clusters are either split into lighter clusters or transformed into hadrons, depending on their masses and flavours.  The samples described below use this default model together with the default parameter settings associated with the specified \SHERPA release.
The \HERWIG[7] samples described below use the default hadronisation model, the cluster model~\cite{Webber:1983if}.  Properties of the $c$-quark fragmentation are determined by the parameters of the fission of clusters containing $c$-quarks and by the mass-dependent splitting functions of the parton shower~\cite{Bellm:2025pcw}.

\subsubsection{\Vjets}
\label{sec:mc:VjetsSamples}

Vector boson ($W$ or $Z$) plus jet (\Vjets) samples
simulated with two different configurations are employed in this analysis.  These are \MGNLO~\cite{Alwall:2014hca} with \FXFX merging~\cite{Frederix:2012ps} and \PYTHIA[8]~\cite{Sjostrand:2014zea} showering, and \SHERPA[2.2.11]~\cite{Bothmann:2019yzt} (\SHERPA[2.2.14] for $Z\to\tau\tau$).
Configuration details and the abbreviated names of the two \Vjets samples are provided here:

\paragraph{\genamcPyFx:}
The \MGNLO[2.9.3] program is used to generate weak bosons with up to three additional partons in the final state at next-to-leading-order (NLO) accuracy, using the \nnpdfnnlolux PDF set~\cite{Bertone:2017bme}.
The different jet multiplicities are merged using the \FXFX NLO matrix element and parton shower merging prescription with a merging scale of \SI{20}{\GeV}.
The renormalisation and factorisation scales are set dynamically by the \FXFX prescription, from a $k_t$ clustering of each event back to the lowest-multiplicity process.
The calculation uses a five-flavour number scheme with massless $b$- and $c$-quarks at the matrix-element level.
The showering and subsequent hadronisation are performed using \PYTHIA[8.245] with the A14 tune, with massive $b$- and $c$-quarks in the shower.
Independent variations of the renormalisation and factorisation scales by factors of 0.5 and 2 in the matrix element are included as alternative event weights.
A similar set-up is studied in \Refn{\cite{PMGR-2021-01}}.

This sample provides the baseline modelling of the \Wplusc process.

\paragraph{\genSh:} This sample is used to assess systematic uncertainties associated with the modelling of \Wplusc production.
\Vjets events are simulated with the
\SHERPA[2.2.11] generator, except for $Z\to\tau\tau$ events,
which are simulated with \SHERPA[2.2.14] using the same set-up.
NLO-accurate matrix elements for up to two jets, and LO-accurate matrix elements for up to five jets in the five-flavour
scheme are calculated with the Comix~\cite{Gleisberg:2008fv} and
\OPENLOOPS~\cite{Buccioni:2019sur,Cascioli:2011va,Denner:2016kdg}
libraries.
The $b$- and $c$-quarks are treated
as massless at matrix element level and massive in the parton shower.
The Hessian \nnpdfnnlo PDF set~\cite{Ball:2014uwa} is used.
The default \SHERPA parton shower~\cite{Schumann:2007mg} based on
Catani--Seymour dipole factorisation and the cluster hadronisation model are used, with the dedicated set of tuned parameters developed by the
\SHERPA authors.
The NLO matrix elements of a given jet multiplicity are matched to the parton
shower (PS) using a colour-exact variant of the MC@NLO
algorithm~\cite{Hoeche:2011fd}. Different jet multiplicities are then merged
into an inclusive sample using an improved CKKW matching
procedure~\cite{Catani:2001cc,Hoeche:2009rj}, which is extended to NLO
accuracy using the MEPS@NLO prescription~\cite{Hoeche:2012yf}. The merging threshold
is set to \SI{20}{\GeV}.
Event weights are available~\cite{Bothmann:2016nao} for seven-point variations of the QCD
factorisation and renormalisation scales in the matrix elements by
factors of $0.5$ and $2$, avoiding variations in opposite directions,
and for variations of the
strong coupling constant $\alphas$ by $\pm 0.001$.
Additional details on the performance of these samples are available in
the same reference.

\subsubsection{\ttbar}
\label{sec:mc:ttbarSamples}

Several samples are used to model \ttbar production. In all samples, the top-quark mass is set to $\mtop = \SI{172.5}{\GeV}$.
\paragraph{\genPowPy:}
The production of \ttbar\ events is modelled using the \POWHEGBOX[v2]~\cite{Frixione:2007nw,Nason:2004rx,Frixione:2007vw,Alioli:2010xd}
generator, which provides matrix elements at NLO in the strong coupling constant \alphas
with the \nnpdfnlo PDF set and the \hdamp\ parameter\footnote{The \hdamp\ parameter is a resummation damping factor and one of the parameters that controls the matching of \POWHEG matrix elements
to the parton shower, and thus effectively regulates the high-\pt\ radiation against which the \ttbar\ system recoils.} set to 1.5~\mtop~\cite{ATL-PHYS-PUB-2016-020}.
The functional form of the renormalisation and factorisation scale is set to the default scale $\sqrt{m_{\textrm{top}}^2 + \pt^2}$, where \pt is the transverse momentum of the top quark.
The events are interfaced with \PYTHIA[8.230] for the parton shower and hadronisation,
using the A14 set of tuned parameters and the \nnpdftwo PDF set.
The recoil target for
secondary gluon emissions from the $b$-quark in the $t\rightarrow W b$ vertex is assigned to the $b$-quark~\cite{ATL-PHYS-PUB-2026-024}.\footnote{This corresponds to the setting \textit{recoil-to-colour=ON} in the TimeShower in \PYTHIA.}
The NLO \ttbar\ inclusive production cross section is corrected to the theory prediction at next-to-next-to-leading order (NNLO)
in QCD including the resummation of next-to-next-to-leading logarithmic (NNLL) soft-gluon terms calculated using
\textsc{Top++2.0}~\cite{Beneke:2011mq,Cacciari:2011hy,Baernreuther:2012ws,Czakon:2012zr,Czakon:2012pz,Czakon:2013goa,Czakon:2011xx}.
The uncertainty due to initial-state radiation (ISR) is estimated using the Var3c variations~\cite{ATL-PHYS-PUB-2017-007} of the A14 tune,
and the uncertainty due to final-state radiation (FSR) by varying the renormalisation scale for emissions from the parton shower up and down by a factor of two.
In addition, the renormalisation and factorisation scales in the matrix element are varied independently by factors of 0.5 and 2, and PDF uncertainties are evaluated.

This sample provides the baseline modelling of the \ttbar process, while those listed below are used to evaluate systematic uncertainties.

\paragraph{\genPowHseven:}
The impact of using a different parton shower and hadronisation model is evaluated
by comparing the nominal \ttbar sample with another event sample produced with the same
\POWHEGBOX set-up, interfaced with \HERWIG[7.1.3]~\cite{Bahr:2008pv,Bellm:2015jjp,Bellm:2017bvx},
using the \HERWIG[7.1] default set of tuned parameters and the
MMHT2014lo PDF set~\cite{Harland-Lang:2014zoa}.

\paragraph{\genaMCPy:}
The uncertainty in the matching of NLO matrix elements to the
parton shower is assessed by comparing the \genPowPy sample with events
simulated with \MGNLO[2.6.0] interfaced with
\PYTHIA[8.230]. The \MGNLO calculation uses the
\nnpdfnlo set of PDFs and \PYTHIA uses
the A14 set of tuned parameters and
the \nnpdftwo set of PDFs.

\subsubsection{Single-top}

The following samples are used to describe production processes that contain only one top quark:
\paragraph{$Wt$-channel single-top:}
Single-top $Wt$ associated production is modelled using the \POWHEGBOX[v2]~\cite{Re:2010bp}
generator, which provides matrix elements at NLO in the strong coupling constant \alphas\
in the five-flavour scheme with the \nnpdfnlo PDF set.
The renormalisation and factorisation scales are set to the top-quark mass.
The diagram-removal scheme~\cite{Frixione:2008yi} is employed to handle the interference with \ttbar\ production. The difference to a sample produced with the diagram subtraction scheme is taken as an uncertainty.
The events are interfaced with \PYTHIA[8.230] using the A14 tune and the \nnpdftwo PDF set.
The inclusive cross section is corrected to the theory prediction calculated at NLO in QCD with NNLL soft-gluon corrections~\cite{Kidonakis:2010ux,Kidonakis:2013zqa}.

\paragraph{$t$-channel single-top:}
Single-top $t$-channel production is modelled using the
\POWHEGBOX[v2]~\cite{Frederix:2012dh}
generator at NLO in QCD using the four-flavour scheme and the
corresponding \nnpdfnlo set of PDFs.  The events are
interfaced with \PYTHIA[8.230] using the A14
tune and the \nnpdftwo set of
PDFs.

\paragraph{$s$-channel single-top:}
Single-top  $s$-channel production is modelled using the \POWHEGBOX[v2]~\cite{Alioli:2009je} generator at NLO in QCD in the five-flavour scheme with the \nnpdfnlo PDF set. The events are interfaced with \PYTHIA[8.230] using the A14 tune  and
the \nnpdftwo set of PDFs.

For all single-top processes, the ISR, FSR, scale and PDF uncertainties are evaluated in the same way as for the baseline \ttbar sample.

\subsubsection{$\ttbar+V$}
The production of \ttbar events in association with a \Wboson boson, a \Zboson boson decaying into neutrinos or quarks, or a charged-lepton pair with $m_{\ell\ell} > \SI{5}{\GeV}$, is modelled using the \MGNLO[2.3.3] generator at NLO with the \nnpdfnlo PDF set.
The events are interfaced with \PYTHIA[8.210] using the A14 tune and the \nnpdftwo PDF set.
These samples form a negligibly small background and are included, together with the single-top samples, in a combined top-background component.
No modelling variations are applied to the $\ttbar+V$ samples. The modelling uncertainties of the combined component are derived from the single-top samples, as described above.

\subsubsection{Dibosons}

Diboson ($WW$, $WZ$ and $ZZ$) events with one boson decaying into quarks are simulated using \SHERPA[2.2.11].
Fully leptonically decaying diboson events, including electroweak diboson production in association with two jets, are simulated with the
\SHERPA[2.2.12] parton shower Monte Carlo
generator. Additional hard parton
emissions are matched to a parton shower
based on Catani--Seymour dipoles. The \nnpdfnnlo PDF set
as well as the dedicated set of tuned parton-shower parameters developed
by the \SHERPA authors for this version are used.
Different jet
multiplicities are merged into an inclusive sample using an improved CKKW matching procedure, which is extended to NLO
accuracy using the MEPS@NLO prescription. These
particular simulations are NLO accurate for up to one additional parton
and LO accurate for up to three additional parton emissions.
The virtual QCD corrections for matrix elements at NLO accuracy are
provided by the \OPENLOOPS\ library.
The calculation is performed in the $G_\mu$ scheme, ensuring an optimal
description of pure electroweak interactions at the electroweak scale.


%
\subsection{Particle-level Monte Carlo samples}
\label{sec:samples:mc_truthlevel}

The samples described in \Sect{\ref{sec:samples:mc}} were processed using full detector simulation and are input samples to the profile likelihood fit (\Sect{\ref{sec:massFit:profileLikelihood}}) and the unfolding (\Sect{\ref{sec:unfolding}}).
In \Sect{\ref{sec:results}}, the unfolded data are compared with the MC configurations of \Sects{\ref{sec:mc:VjetsSamples}}{\ref{sec:mc:ttbarSamples}} and with several additional configurations, which are described below.

\paragraph{\genamcPyNLO \Wplusc:}
\MGNLO[3.5.11] is used to generate
$W+c$-jet production at NLO accuracy.
A finite $c$-quark mass of $m_c=\SI{1.55}{\GeV}$ is used to regularise the cross section and a full CKM matrix is used to calculate the hard scattering
amplitudes.
The PDF set used for event generation is \nnpdfnnlo with $\alphas=0.118$.
The matrix element calculation is interfaced with \PYTHIA[8.315]
for the
modelling of the parton shower, hadronisation, and underlying event and
the \a14 tune is employed.
\PYTHIA[8.3] allows the user to calculate reweighting factors for several hadronisation
parameters, including $R_c$~\cite{Bierlich:2023fmh}.
This feature has been used during event generation to add weights corresponding to
Bowler parameter values of 1.0, 1.5 and 1.9 in addition to the \PYTHIA[8] default of 1.32.

\paragraph{\genamcHNLO \Wplusc:}
This sample uses the same \MGNLO configuration as the \genamcPyNLO \Wplusc
sample.  The matrix element calculation is interfaced with \HERWIG[7.3.0]~\cite{Bewick:2023tfi}.

\paragraph{\genPowPyTrec:}
This sample uses the same \POWHEGBOX configuration as the baseline \ttbar sample described in
\Sect{\ref{sec:mc:ttbarSamples}}.  Showering is performed using \PYTHIA[8.245]. The recoil target for secondary gluon emissions from the $b$-quark in the $t\rightarrow W b$ vertex
has been changed from the ATLAS default, \textit{recoil-to-b}, to \textit{recoil-to-top} (Trec).\footnote{This corresponds to the setting \textit{recoil-to-colour=OFF} in the TimeShower in \PYTHIA and  using the dedicated UserHook \enquote{recoilToTop} in \PYTHIA~\cite{Bierlich:2022pfr}.}

\paragraph{\ttbar Shower variations:}
This sample uses the same \POWHEGBOX configuration as the baseline \ttbar sample described in
\Sect{\ref{sec:mc:ttbarSamples}}.  Showering is performed using \PYTHIA[8.315].
Weights corresponding to Bowler parameter
$R_c$  values of 1.0, 1.5 and 1.9 have been added,
in addition to the \PYTHIA[8] default of 1.32.

\paragraph{\genShtwelve \ttbar:}
\SHERPA[2.2.12] is used to model \ttbar production
using matrix elements at NLO in QCD for up to one additional parton, and at LO in QCD for up to four partons calculated with the Comix and \OPENLOOPS libraries. These partons are matched with the \SHERPA parton shower using the \MEPSatNLO prescription. The \nnpdfnnlo set of PDFs is used.


%
\FloatBarrier
%
%


%
\section{Object reconstruction and event selection}
\label{sec:event_reconstruction}

The selection and categorisation of \WplusDmeson candidate events depend on the reconstruction and identification of electrons,
muons, tracks, and jets. Proton--proton interaction vertices are reconstructed from charged-particle tracks with $\pt > \SI{500}{\MeV}$
in the ID. The presence of at least one such vertex with a minimum of two associated tracks is required, and the vertex with the
largest sum of $\pt^2$ of associated tracks is chosen as the primary vertex (PV).

%
\subsection{Reconstruction of tracks, leptons, jets and \MET}
\label{sec:reconstruction:basicObjects}
\paragraph{Tracks:}
Charged-particle tracks are reconstructed using the ID. Tracks satisfying
$|\eta| < 2.5$ and $|z_0^{\text{BL}}\sin\theta| < \SI{5}{\mm}$ are used as input to both
the \Dmeson reconstruction and the \trackjet reconstruction. Here, $z_{0}^{\text{BL}}$ is the longitudinal impact parameter of the track with respect to the PV, i.e.\ the distance along the beamline between the PV and the point where the transverse impact parameter $d_{0}^{\text{BL}}$ is measured, and $\theta$ is the polar angle of the track.
For the \trackjets, the tracks are in addition required to be associated with the PV, as described below.
To remove background and poorly measured tracks,
\textit{loose} track quality requirements are applied~\cite{IDTR-2021-01}.

\paragraph{Leptons:}
To reduce the number of background events with non-prompt leptons, electrons and muons are required to have $\pt > \SI{30}{\GeV}$ and satisfy \textit{tight} identification criteria.
Leptons are
additionally required to satisfy the pseudorapidity requirements given below.
Tracks used in the electron and muon reconstruction are required to be associated with the PV,
using constraints on the transverse impact parameter significance ($\dzerosigbl$) and on the
longitudinal impact parameter ($z_{0}^{\text{BL}}$).
The transverse impact parameter significance is calculated with respect to the measured beamline position and
must satisfy $\dzerosigbl < 3.0$ for muons and $\dzerosigbl < 5.0$ for electrons. For both, tracks are required to have
$|z_{0}^{\text{BL}} \sin{\theta}| < \SI{0.5}{\mm}$.
In efficiency and background calculations, leptons arising from $\tau $ decays are classified as background.

Electron candidates are reconstructed from an isolated energy deposit in the electromagnetic calorimeter
matched to a track in the ID. They must satisfy the \textit{tight} likelihood-based working point, and their energy scale is calibrated, following \Refn{\cite{EGAM-2018-01}}.
The pseudorapidity of the electron's calorimeter energy cluster must satisfy $|\eta_{\mathrm{cl}}|<2.47$,
excluding the transition region $1.37 < |\eta_{\mathrm{cl}}| < 1.52$ between the calorimeter barrel and endcaps.
The \textit{tight} electrons are required to meet the tight isolation criteria,
based on a combination of the track-based and calorimeter-based isolation. The track-based isolation is
$\pt^{\mathrm{iso}}(\DeltaR_{\mathrm{var}} < 0.2)/\pt < 0.06$, with a variable cone size.
The tracks are required to have $\pt^{\text{trk}} > \SI{1}{\GeV}$ and are required to be associated with the
primary vertex. The calorimeter-based isolation is $E_{\mathrm{T}}^{\mathrm{cone20}}/\pt < 0.06$, where the quantity
$E_{\mathrm{T}}^{\mathrm{cone20}}$ is the sum of the transverse energy of positive-energy topological clusters whose
barycentre falls within a $\Delta R < 0.2$ cone centred around the electron, corrected for the energy leakage, \pileup,
and underlying event.

Muon candidates are reconstructed in the region $\abseta<2.5$ by matching tracks in the MS with those in the ID. The global
re-fitting algorithm~\cite{PERF-2015-10} is used to combine the information from the ID and MS subdetectors. Muons are identified using
the \textit{tight} quality criteria~\cite{MUON-2018-03}, characterised by the numbers of hits in the ID and MS subsystems.
The tight muons are required to satisfy the \textit{tight} isolation working point, based on a combination of the particle-flow-based and track-based
isolation. The requirement is
$(\pt^{\mathrm{iso}}(\DeltaR_{\mathrm{var}} < 0.3) + 0.4 \times E_{\mathrm{T}}^{\mathrm{neflow20}})/\pt < 0.045$, where the quantity $E_{\mathrm{T}}^{\mathrm{neflow20}}$ is the sum of the transverse energy of neutral particle-flow objects in a cone of size
$\Delta R < 0.2$ around the muon and
the track-based isolation uses a variable cone size with a maximum size of $\Delta R = 0.3$.
The tracks used in this calculation are required to have $\pt^{\text{trk}} > \SI{500}{\MeV}$ and are required to be associated with the primary vertex.
Muon momentum calibration is performed using the prescription in \Refn{\cite{MUON-2022-01}}.
Electrons and muons that satisfy all of the above requirements are referred to as \textit{tight} leptons.
\textit{Loose} leptons satisfy the same requirements except for the isolation. They are used in the data-driven estimate of the \MJ background (\Sect{\ref{sec:reconstruction:Wboson}}).

\paragraph{Jets:}
Jets are reconstructed from particle-flow objects using the \antikt jet reconstruction
algorithm with a radius parameter $R=0.4$. Candidate jets are required to have $\pt > \SI{20}{\GeV}$ and $|\eta| < 4.5$.
The JES calibration, which includes a pile-up subtraction based on the jet area~\cite{Cacciari:2007fd}, restores the jet energy on average to that of jets reconstructed at particle level,
as described in \Refn{\cite{JETM-2018-05}}. Jets from \pileup interactions are suppressed using the jet vertex tagger (JVT)~\cite{ATLAS-CONF-2014-018}.  These reconstructed jets are referred to as \enquote{pflow jets} in this paper. They are unfolded to particle jets (\Sect{\ref{sec:unfolding}}).

Jets with $\abseta < 2.5$ and $\pt > \SI{20}{\GeV}$ containing $b$-hadrons are identified by a deep neural network tagger, DL1r~\cite{FTAG-2018-01, ATL-PHYS-PUB-2017-013, FTAG-2019-07}, which uses displaced tracks, secondary vertices and decay topologies.
The chosen working point has 70\% efficiency for identifying \bjets in a simulated \ttbar sample and the measured rejection factor
(the inverse misidentification efficiency) for $c$-jets (light-jets) is about 11 (600). In simulation, jets are
labelled as \bjets if a $b$-hadron with $\pt > \SI{5}{\GeV}$ is found within a cone of size $\Delta R = 0.3$ around the jet axis;
otherwise they are labelled as $c$-jets if such a $c$-hadron is found, and as light-jets if neither is found.

\paragraph{\Trackjets:}
\Trackjets are reconstructed using the \antikt algorithm with a radius parameter $R$ from the selected tracks that are associated with the PV, excluding the track of the lepton from the \Wboson boson decay. A track is associated with the PV if it is used in the PV fit, or if it is not used in the fit of any vertex and satisfies $|z_{0}^{\text{BL}}\sin\theta| < \SI{3}{\mm}$. All tracks are assigned the charged-pion mass. No calibration is applied to \trackjets. The momentum of a \trackjet is the sum of the track momenta, and its uncertainty is obtained from the uncertainties of the tracks (\Sect{\ref{sec:massFit:systematics}}).   \Trackjets are unfolded to \chjets (\Sect{\ref{sec:unfolding}}).  \Trackjet collections are produced for three values of $R$: $R=0.6$, 0.8 and 1.0.  The smallest value of $R$ is chosen to be comparable to the typical opening angle of the decay products of a \Dmeson with $\ptD = \SI{8}{\GeV}$, the lowest transverse momentum \Dmeson considered in this analysis.\footnote{It should be noted that the ALICE collaboration has reported \Dmeson fragmentation measurements for values of $R$ as low as 0.2.  However, in the implementation of the \antikt algorithm used by ALICE, the tracks associated with the \Dmeson are removed and replaced by a pseudo-track with momentum equal to the momentum of the $c$-hadron before jet clustering.  The large size of the ATLAS data sample and the large number of \Dmeson candidates per event would make this approach too computationally heavy;  such a strategy has therefore not been pursued.}
A minimum transverse momentum cut of $\ptJ > \SI{5}{\GeV}$ is imposed on the \trackjets during reconstruction.

\paragraph{Missing transverse momentum:}
The missing transverse momentum (\MET) in the events is calculated as the
negative vector sum of the selected high-\pt calibrated objects (pflow jets, electrons and muons), plus a
\enquote{soft term} reconstructed from tracks associated with the PV but not with any of the calibrated objects~\cite{PERF-2016-07,JETM-2020-03}.

\paragraph{Overlap removal:}
To avoid cases where the detector response to a single physical object is reconstructed as two different final-state objects, e.g.,
an electron reconstructed as both an electron and a jet, an overlap removal strategy is used. First, if a reconstructed electron and muon share the
same ID track, the muon is rejected if it is calorimeter-tagged, meaning the muon is identified as a reconstructed ID track that
extrapolates to the calorimeter energy deposit of a minimum-ionising particle without an MS signal; otherwise the electron is rejected.
Next, all jets within $\DeltaR = 0.2$ of an electron are removed, and electrons within $\DeltaR = 0.4$ of a remaining jet are removed.
Finally, jets with fewer than three tracks are removed if they are within $\DeltaR = 0.2$ of a muon or if the muon ID track is ghost-associated
with them, and muons within $\DeltaR = 0.4$ of a remaining jet are removed.
\Trackjets are not included in this procedure. The track of the lepton is excluded from the \trackjet inputs, and the separation of the \trackjets from the lepton and from additional $b$-tagged pflow jets is required in the event selection (\Sect{\ref{sec:reconstruction:eventSelection}}).
%


%
\subsection{$W$ boson reconstruction}
\label{sec:reconstruction:Wboson}
\Wboson bosons are reconstructed based on their leptonic decays into either an electron or a muon,
\Wtoenu and \Wtomunu. While the charged lepton is reconstructed, the presence of a neutrino is inferred from the \MET. Events are required to have exactly one lepton with $\pt^{\ell} > \SI{30}{\GeV}$ that satisfies the \textit{loose} requirements given in \Sect{\ref{sec:reconstruction:basicObjects}}.
\Wboson boson candidates are required to have a lepton satisfying the \textit{tight} requirement, $\MET > \SI{30}{\GeV}$ and $\mT > \SI{60}{\GeV}$,
where the transverse mass \mT is defined as $\sqrt{2 \pt^{\ell} \MET (1 - \cos(\Delta\phi))}$
where $\Delta\phi$ is the azimuthal separation between the lepton and the missing momentum in the transverse plane.
Events with additional \textit{loose} leptons are rejected.

Multijet backgrounds are estimated using the data-driven matrix method~\cite{EGAM-2019-01}.
The method uses the number of leptons satisfying
\textit{anti-tight} and \textit{tight} selection criteria, together
with the efficiencies for real and fake leptons to satisfy the \textit{tight} criteria,
to determine the
fake background in the \textit{tight} signal region.
The real-lepton efficiency is determined from the data in auxiliary measurements~\cite{EGAM-2021-01} (\Sect{\ref{sec:reconstruction:basicObjects}}).
The fake-lepton efficiency is computed from the data in a dedicated control region (CR) enriched in fake and non-prompt leptons, called the \enquote{fake CR}.
The fake CR is constructed by inverting the \MET and \mT cuts in the \Wboson selection.
The \textit{anti-tight} lepton selection uses leptons that satisfy the \textit{loose} requirements but fail the \textit{tight} ones, with an additional anti-isolation cut to further reduce the fraction of signal events in the \textit{anti-tight} region.
The multijet background contributes similarly to the OS and SS samples, so it largely cancels in the OS--SS distributions.
It is nevertheless kept in the likelihood fit with its uncertainties.

%


%
\subsection{Charmed meson reconstruction}
\label{sec:reconstruction:Dmesons}

Events containing $c$-quarks are identified by explicitly reconstructing $c$-hadrons in charged, hadronic decay channels.
Two $c$-hadron decay channels are used: $\DtoKpipi$ and $\DstarplustoKpipi$.
\Dmeson candidates are required to have transverse momentum \ptD  in the range $\SI{8}{\GeV} \le \ptD < \SI{150}{\GeV}$
and pseudorapidity $|\etaD| < 2.2$. The \etaD requirement is applied to avoid the edge of the ID, where the amount of the detector material increases rapidly
and thus reduces the reconstruction efficiency and degrades the impact-parameter resolution. The upper $\pt$ requirement is applied to reject the
background from fake \Dmeson mesons at high momentum.

\paragraph{Common selection:}
\Dplus candidates are reconstructed from all selected ID tracks in the event (\Sect{\ref{sec:reconstruction:basicObjects}}) that have $\pt > \SI{800}{\MeV}$, and \Dzero candidates from those that have $\pt > \SI{600}{\MeV}$. They are associated with jets only afterwards (\Sect{\ref{sec:reconstruction:eventSelection}}).
Tracks corresponding to the leptons used for
the \Wboson boson candidates are excluded.
The \Dplus candidates are required to have three tracks with  total charge equal to $\pm 1$.
The two tracks with the same charge are assigned the charged-pion mass and the remaining track is assigned the charged-kaon mass.
The \Dzero candidates are required to have two tracks with total charge equal to zero.
One track is assigned the charged-pion mass and the other is assigned the charged-kaon mass.
Both possible choices for the mass assignment are retained until matching to the
prompt pion from the \DstarPlus decay is performed.
The tracks of each \Dplus or \Dzero candidate are fitted to a common secondary vertex (SV). The track parameters are refitted at the SV and the candidate momentum is computed from the refitted tracks. The fit $\ChiSquared$ is required to be
$< 8.0$ for \Dplus and $< 10.0$ for \Dzero candidates. To reduce the contribution from \pileup and from $b$-hadron decays, the transverse impact parameter
of the candidate's flight path with respect to the PV is required to satisfy $\dzeroabs < \SI{0.4}{\mm}$ and the
candidate is required to have a 3D impact parameter significance $\ImpactSig < 4.0$,  where \ImpactSig is the distance of closest
approach of the candidate's flight path to the PV divided by the uncertainty in that distance. These selection criteria and those
described below were determined by optimising the \OSminusSS signal significance, using MC predictions to estimate the signal, and
mass sidebands in the data to estimate the background.
In both channels, \MJ background with leptons from semileptonic $b$-hadron decays is reduced by requiring $\QCDBkgReject > 0.3$,
where $\ell$ is the lepton from the \Wboson boson decay.

\paragraph{\Dplus selection:}
Several requirements are placed on  the \Dplus candidates to reduce combinatorial background.
The angle $\theta^*(K)$ between the kaon momentum in the rest frame of the \Dplus candidate and the \Dplus candidate momentum in the
laboratory frame is required to satisfy $\CombBkgReject > -0.8$.
\Lxy, the distance between the SV and the PV in the transverse plane, is required to satisfy
a \ptD-dependent requirement that has been optimised
to give the highest signal significance.  The value of this requirement varies linearly with \pT from 1.3~\mm for $\ptD = \SI{8}{\GeV}$ to 5.3~\mm for $\ptD = \SI{150}{\GeV}$.
The geometric separation between the tracks is required to satisfy $\DeltaR < \Delta R_{\mathrm{max}}$, where $\Delta R_{\mathrm{max}}$ is a function of the form $a/\ptD - b/(\ptD)^2$ that decreases from 0.60 for $\ptD = \SI{8}{\GeV}$ to 0.064 for $\ptD = \SI{150}{\GeV}$.
Kinematic requirements are applied to ensure orthogonality
to other \Dmeson decays with similar final states. The contamination from \DstarplustoKpipi, which has the same final-state content as
the \DtoKpipi channel, is reduced by requiring \DstarBkgReject, well above the \DstarPlus-\Dzero mass difference of 142.0~\MeV. Background from the \DsubstoKKpi channel, with one of the kaons misidentified
as a pion, is removed by requiring the mass of each pair of oppositely charged particles, assuming the kaon mass hypothesis, to be \DsubsReject, where $m_{\phi}=\SI{1019.461}{\MeV}$ is the world-average mass of the $\phi$ meson from the Particle Data Group (PDG) database~\cite{ParticleDataGroup:2024cfk}.
Finally, a requirement is placed on the invariant mass of the \Dplus candidates, $\SI{1.7}{\GeV} < \mDplus < \SI{2.2}{\GeV}$.

\paragraph{\DstarPlus selection:}
The \DstarPlus candidates are reconstructed by combining \Dzero candidates with prompt tracks that are assigned the charged-pion mass.
Only combinations where the pion in the \Dzero candidate has the same charge as the prompt pion are considered.  The small mass difference between the \DstarPlus and \Dzero mesons restricts the phase space of this associated prompt pion, which has low momentum
in the \DstarPlus rest frame and hence is referred to as the slow pion, \SlowPi.
Slow pion tracks  are required to have $\pt > \SI{500}{\MeV}$ and
a transverse impact parameter of $\dzeroabs < \SI{1.0}{\mm}$ with respect to the primary vertex. An $\Lxy > \SI{0.4}{\mm}$ requirement is applied to \Dzero candidates.
The mass of the \Dzero  candidate must be within \SI{40}{\MeV} of the PDG world-average
value of the \Dzero mass, $m_{\Dzero}=\SI{1864.84}{\MeV}$.
Additionally, the angular separation between the \SlowPi and the \Dzero
meson must be small, $\SlowPiAngularSep < 0.3$, and the requirement
$\SI{140}{\MeV} < \mdiff < \SI{180}{\MeV}$ is imposed on the mass difference between the \DstarPlus and \Dzero candidates.

The selection requirements for \Dmeson
candidates are summarised in \Tab{\ref{tab:dmeson_selection}}.  This selection is similar to that used in \Refn{\cite{STDM-2019-22}}, except that no requirement is made on the \Dmeson isolation, since it would bias the fragmentation observables. To compensate for the larger combinatorial background, the requirements on the SV impact parameter and flight length in both channels, and on the \Dplus track angular separation and \Dsubstophipi rejection, were re-optimised.

\begin{table}[htpb]
\caption{\DmesonP object selection criteria. For \DstarPlus candidates, the requirements related to the SV reconstruction are applied to the corresponding \Dzero candidate.}%
\label{tab:dmeson_selection}
\centering
\small
\setlength\tabcolsep{3.2pt}
\begingroup
\renewcommand{\arraystretch}{1.2}
\begin{tabular}{ l | r | r }

\toprule

Requirement & \Dplus & \DstarPlus \\

\midrule

$N_{\mathrm{tracks}}$ at SV & $3$ & $2$ \\

SV charge & $\pm 1$ & $0$ \\

SV fit quality & $\ChiSquared < 8$ & $\ChiSquared < 10$ \\

Track $\pt$ & $\pt > \SI{800}{\MeV}$ & $\pt > \SI{600}{\MeV}$ \\

Track angular separation & \ptD-dependent & $\DeltaR < 0.6$ \\

Flight length & \ptD-dependent & $\Lxy > \SI{0.4}{\mm}$ \\

SV impact parameter & $|d_0| < \SI{0.4}{\mm}$ &  $|d_0| < \SI{0.4}{\mm}$ \\

SV 3D impact significance & $\ImpactSig < 4.0 $ & $\ImpactSig < 4.0 $ \\

Combinatorial background rejection & $\CombBkgReject > -0.8$ & \multicolumn{1}{c}{---} \\

\midrule

\Dsubstophipi rejection & \DsubsReject & \multicolumn{1}{c}{---}\\

\DstarPlus background rejection & \DstarBkgReject & \multicolumn{1}{c}{---} \\

\Dzero mass & \multicolumn{1}{c|}{---} & \DzeroMassCut \\

\midrule

\SlowPi $\pt$ & \multicolumn{1}{c|}{---} & $ \pt > \SI{500}{\MeV}$ \\

\SlowPi angular separation & \multicolumn{1}{c|}{---} & $ \SlowPiAngularSep < 0.3$ \\

\SlowPi $d_0$ & \multicolumn{1}{c|}{---} & $|d_0| < \SI{1.0}{\mm}$ \\

\midrule

Multijet background rejection & $\QCDBkgRejectDplus > 0.3$ & $\QCDBkgRejectDstar > 0.3$ \\

\midrule

\Dmeson \pt & $\SI{8}{\GeV} \le \pt(\Dplus) < \SI{150}{\GeV}$ & $\SI{8}{\GeV} \le \pt(\DstarPlus) < \SI{150}{\GeV}$ \\

\Dmeson $\eta$ & $|\eta(\Dplus)| < 2.2$ & $|\eta(\DstarPlus)| < 2.2$ \\

Invariant mass & $\SI{1.7}{\GeV} < \mDplus < \SI{2.2}{\GeV}$ & $\SI{140}{\MeV} < \Delta m(\Dzero, \SlowPi) < \SI{180}{\MeV}$ \\

\bottomrule
\end{tabular}
\endgroup
\end{table}

\FloatBarrier
%


%
\subsection{Event selection}
\label{sec:reconstruction:eventSelection}
This analysis measures the fragmentation properties of $c$-jets, i.e.\ the jets associated with a \Dmeson candidate
in events containing a \Wboson boson and a fully reconstructed \Dmeson satisfying the selection criteria described in \Sect{\ref{sec:reconstruction:Wboson}} and \Sect{\ref{sec:reconstruction:Dmesons}} respectively.  Measurements are performed separately for four jet collections: pflow jets with a radius parameter $R=0.4$ and \trackjets with $R=0.6$, 0.8 and 1.0.  \Dmeson candidates are associated with the jets using the geometric matching criterion $\DeltaR (\mathrm{Jet},\Dmeson) <R$, where $R$ is the radius parameter of the jet collection.
Candidates are categorised according to the number of \enquote{additional} $b$-tagged jets present.  An \enquote{additional} $b$-tagged jet is defined to be a pflow jet satisfying the $b$-tagging requirements described in
\Sect{\ref{sec:reconstruction:basicObjects}} that is not the jet containing the \Dmeson, i.e.\ that satisfies $\DeltaR (b\text{-tagged jet},\Dmeson)>0.4$. Three regions are defined:  0-tag (the \WplusDmeson enhanced region), 1-tag (a control region used in the likelihood fit to constrain in particular the single-top background)  and $\geq 2$-tag (the \ttbar enhanced region).

Candidates are required to satisfy the selections summarised in
\Tab{\ref{tab:event_selection:reco_selection:sel_table}}.
These requirements are applied separately for each jet collection, since
both the value of \DeltaR used when matching  \Dmeson candidates to jets
and the fiducial requirement on the jet $|\eta|$ depend on the choice of radius parameter $R$.
The requirement that the \Dmeson satisfy $\zt \geq 0.16$ removes candidates that fail
the fiducial requirements used for the measurements of fragmentation variables. These low-\zt candidates predominantly originate from background events.
For \trackjets, the requirement $\DeltaR(\mathrm{Jet},\ell) > 1.4R$ matches the fiducial definition given in \Sect{\ref{sec:unfolding}}. For pflow jets, no such requirement is needed, since the overlap removal already separates the lepton from all jets by $\DeltaR > 0.4$.
Candidates with an additional $b$-tagged pflow jet inside the cone of the jet associated with the \Dmeson, $\DeltaR(b\text{-tagged jet},\mathrm{Jet})<R$, are removed, so that all additional $b$-tagged jets are separated from that jet by $\DeltaR > R$. This requirement does not affect the 0-tag region, which has no additional $b$-tagged jets, but removes candidates in the 1-tag and $\geq 2$-tag regions.

\begin{table}[btph]
\caption{Summary of the selection cuts for this analysis.
The jet $|\eta|$ cut and the matching requirement between the jet and the
\Dmeson depend on the radius parameter $R$ used in the \antikt algorithm.
Separate \WplusDmeson and \ttbar signal regions (SRs), as well as a 1-tag CR, are defined based on the number of additional $b$-tagged jets in the event.
}
\centering
\begin{tabular}{l *{3}{>{\centering\arraybackslash}p{3.3cm}}}
\toprule
&           \multicolumn{3}{c}{Fit regions} \\
\midrule
Requirement       &  \WplusDmeson SR & 1-tag CR   & \ttbar SR \\
N(additional $b$-tagged jets)        &  0 & 1 & $\geq 2$ \\
\midrule
Lepton \pt & \multicolumn{3}{c}{\(>\SI{30}{\GeV}\)}                                       \\
Lepton $|\eta|$       & \multicolumn{3}{c}{$|\eta_{\mathrm{cl}}| < 2.47$, excluding $1.37 < |\eta_{\mathrm{cl}}| < 1.52$ ($e$); $|\eta| < 2.5$ ($\mu$)} \\
\midrule
N(\Dmeson)              & \multicolumn{3}{c}{$\geq 1$}                                                     \\
\Dmeson \pt             & \multicolumn{3}{c}{\(\SI{8}{\GeV} \le \pt(\Dmeson) < \SI{150}{\GeV}\)}                                             \\
\Dmeson \(|\eta|\)      & \multicolumn{3}{c}{\(< 2.2\)}                                                    \\
\midrule
Jet \(|\eta|\)      & \multicolumn{3}{c}{\(< 2.5-R\)}                                               \\
\DeltaR (Jet,\Dmeson) &  \multicolumn{3}{c}{$< R$}  \\
\DeltaR (Jet,$\ell$) &  \multicolumn{3}{c}{$> 1.4R$ (\trackjets only)}                                                    \\
$b$-tagged-jet veto  &  \multicolumn{3}{c}{No additional $b$-tagged pflow jet with $\DeltaR(b\text{-tagged jet},\mathrm{Jet})<R$}                                                    \\

\midrule
Fiducial selection &  \multicolumn{3}{c}{$0.16 \leq \zt < 1$}                                                  \\
\bottomrule
\end{tabular}
\label{tab:event_selection:reco_selection:sel_table}
\end{table}


%
\FloatBarrier
%
%


%
\section{\Dmeson yield determination}
\label{sec:massFit}

Signal and background yields are extracted using a statistical fitting procedure based on a profile likelihood formalism, implemented in the TRExFitter framework~\cite{TRExFitter} using the RooFit~\cite{RooFit} and RooStats~\cite{moneta2011roostats} packages.
The likelihood fit is used to estimate the background normalisations and to constrain systematic uncertainties in situ, using the measured \Dmeson candidate invariant mass distributions in the signal and control regions.
As described in \Sect{\ref{sec:introduction}}, the signal yield is extracted from the OS--SS difference, exploiting the charge correlation of the charged lepton and the $c$-quark.
As discussed in \Sect{\ref{sec:massFit:profileLikelihood}}, the OS and SS regions are fitted simultaneously.
The fit includes a common floating component that is configured to absorb charge-symmetric processes and that by design has no contribution to the OS--SS yield.
The fit results, namely the post-fit signal and background templates and the correlations of the nuisance parameters, are used in \Sect{\ref{sec:frag_observables}} to subtract the backgrounds from the distributions of the fragmentation observables, which are then unfolded to particle level (\Sect{\ref{sec:unfolding}}).

%
\subsection{Signal and background modelling}
\label{sec:massFit:signalAndBackgroundModeling}

MC samples are used to construct signal and background mass templates, except for the \MJ background, which is determined using a data-driven method.
For the two signal regions (\WplusDmeson and \ttbar), particle-level MC information is used to classify the origin of the \Dmeson candidate:
\begin{itemize}
\item \Dmeson signal: If all tracks originate from the signal $c$-hadron species (\Dplus or \DstarPlus) and are assigned
in the reconstruction to the correct particle species ($K^{\mp}\pi^{\pm}\pi^{\pm}$), then that reconstructed \Dmeson candidate is labelled as \Dmeson.
\item $c^{\mathrm{matched}}$: If all tracks originate either from a different $c$-hadron species (\Dzero, \Dsubs, or $c$-baryon)
or from a different decay mode of a signal $c$-hadron (e.g.\ \DplustoKKpi), the reconstructed \Dmeson candidate is labelled as $c^{\mathrm{matched}}$.
\item $c^{\mathrm{mis\text{-}matched}}$: If at least one but not all tracks belong to a single $c$-hadron, the reconstructed \Dmeson candidate
is labelled as $c^{\mathrm{mis\text{-}matched}}$.
\item \textit{jets}: if none of the tracks originate from a charmed particle,
the candidate is labelled \textit{jets}. This combinatorial background includes tracks from the underlying event and \pileup as well as tracks from non-charmed jets.
\end{itemize}

The \Dmeson signal templates are further
divided into fiducial and non-fiducial categories,
depending on whether the particle-level event satisfies the full fiducial selection of the measurement (\Tab{\ref{tab:unfolding:truthFiducial}}): the requirements on the lepton, on the \Dmeson matched to the
candidate (which must not originate from a $b$-hadron decay) on the jet containing it, on $\DeltaR(\mathrm{Jet},\ell)$ and on \zt.
\Dmeson candidates failing the fiducial selection are defined to be background.  Approximately 2\% of the matched candidates are non-fiducial, with a larger fraction in the lowest \ptJ interval.

Additional backgrounds modelled using MC simulation are single-top, $\ttbar V$, diboson ($VV$) and \Zjets production. They are combined into two groups, single top with $\ttbar V$ and diboson with \Zjets. Each group has one template, which contains all its \Dmeson candidates irrespective of their origin.

In the figures that show the fit results, only the fiducial \Dmeson signal category
of each signal process is shown separately, labelled \enquote{$W+D$} and
\enquote{$\ttbar$ ($D$)}. For \Wjets events, the non-fiducial,
$c^{\mathrm{matched}}$ and $c^{\mathrm{mis\text{-}matched}}$ categories are shown
together as \enquote{$W+c$ (other)} and the \textit{jets} category as
\enquote{\Wjets}. For \ttbar events, all other categories are shown together as
\enquote{$\ttbar$ (other)}. The \commonfloat described in
\Sect{\ref{sec:massFit:profileLikelihood}} is labelled \enquote{Common float}.

Separate mass templates are constructed for each of the four jet collections used
in this analysis and for each of the \ptJ intervals given in \Sect{\ref{sec:introduction}}, where \ptJ is the transverse momentum of the jet of that collection.


%
\subsection{Profile likelihood fit to the \Dmeson mass}
\label{sec:massFit:profileLikelihood}

A binned likelihood function, $\mathcal{L}(\vec{\mu}_{W{+}c}, \vec{\mu}_{t\bar{t}}, \vec{\theta})$, is constructed as the product of Poisson probability
terms for each bin of the input mass distributions, based on the number of data events and the expected signal and background yields.
The likelihood product is taken over the \ptJ bins and over the 0-tag, 1-tag and $\geq 2$-tag regions.
The reconstructed invariant mass of the \Dplus meson is used as input in the \Dplus channel and the mass difference \mdiff is
used in the \DstarPlus channel because it has better resolution than the \DstarPlus invariant mass. The invariant mass bins
are narrower in the peak region (with about 8 bins) and wider in the tails, where the shape is more uniform (up to 4 bins). The same binning is used for all regions, \ptJ intervals and jet collections.
Eight normalisation factors are introduced as parameters of interest in the fit: one for each of the four \ptJ bins
for both the combined $W{+}c$ process and the semileptonic \ttbar process with charm from $W$ boson decays,
denoted $\vec{\mu}_{W{+}c}$ and $\vec{\mu}_{t\bar{t}}$ respectively.
Each normalisation factor scales its process in all three tag regions, including the 1-tag CR.
The impact of systematic uncertainties is included via nuisance parameters (NPs), $\vec{\theta}$.
Separate likelihood fits are performed for the \Dplus and \DstarPlus channels
and for each jet collection. A likelihood equation describing this fitting procedure is given in
\Eqns{\ref{eq:fits:differential}}{\ref{eq:fits:differential:OS}}:

\begin{linenomath}
\begin{equation}
\begin{aligned}
\mathcal{L}(\vec{\mu}_{W{+}c}, \vec{\mu}_{t\bar{t}}, \vec{\theta}) =
\prod_{\alpha} \Bigg(
\prod_i^{\mathrm{OS},\,\alpha} \mathcal{L}^{\mathrm{OS},\,\alpha}_{i}(\mu_{W{+}c}^{\alpha}, \mu_{t\bar{t}}^{\alpha}, \vec{\theta}) \times
\prod_i^{\mathrm{SS},\,\alpha} \mathcal{L}^{\mathrm{SS},\,\alpha}_{i}(\mu_{W{+}c}^{\alpha}, \mu_{t\bar{t}}^{\alpha}, \vec{\theta}) \Bigg)
\times \mathcal{L}^{\mathrm{constr.}},
\end{aligned}
\label{eq:fits:differential}
\end{equation}
\end{linenomath}

\begin{linenomath}
\begin{equation}
\begin{aligned}
\mathcal{L}^{\mathrm{OS|SS},\,\alpha}_{i}
(\mu_{W{+}c}^{\alpha}, \mu_{t\bar{t}}^{\alpha}, \vec{\theta}) =
f \Bigg(
N^{\mathrm{OS|SS},\,\alpha}_i |
\gamma_i^{\mathrm{OS|SS},\,\alpha} \cdot \bigg(
\mathcal{S}^{\mathrm{OS|SS},\,\alpha}_i(\mu_{W{+}c}^{\alpha}, \mu_{t\bar{t}}^{\alpha}, \vec{\theta}) +
\mathcal{B}^{\mathrm{OS|SS},\,\alpha}_i(\mu_{W{+}c}^{\alpha}, \mu_{t\bar{t}}^{\alpha}, \vec{\theta})
\bigg)
+ \mathcal{C}_i^{\alpha} \Bigg),
\end{aligned}
\label{eq:fits:differential:OS}
\end{equation}
\end{linenomath}

where the superscript OS|SS denotes either the OS or the SS distribution, the index $i$ runs over the bins of the \Dmeson mass distribution and over the 0-, 1- and $\geq 2$-tag regions, and the
index $\alpha$ represents the detector-level \ptJ bins.
The expression $f(k | \lambda) = \lambda^{k} e^{-\lambda} / k!$ is the Poisson probability density function. Furthermore,
\begin{itemize}
\item $N^{\mathrm{OS|SS},\,\alpha}_i$ is the number of observed OS or SS events in mass bin $i$ and reconstructed \ptJ bin $\alpha$,
\item $\mathcal{S}^{\mathrm{OS|SS},\,\alpha}_i(\mu_{W{+}c}^{\alpha}, \mu_{t\bar{t}}^{\alpha}, \vec{\theta})$ is the total number of OS or SS signal events in mass bin $i$ and \ptJ bin $\alpha$, normalised to the expected cross sections times luminosity. This includes both the \WplusDmeson signal events in the 0-tag region and the \ttbar events with an identified \Dmeson meson from $W$ boson decays in the $\geq 2$-tag regions,
\item $\mathcal{B}^{\mathrm{OS|SS},\,\alpha}_i(\mu_{W{+}c}^{\alpha}, \mu_{t\bar{t}}^{\alpha}, \vec{\theta})$ is the total number of OS or SS background events in mass bin $i$ and \ptJ bin $\alpha$, normalised to the expected cross sections times luminosity,
\item $\mathcal{C}_i^{\alpha}$ is the \enquote{\commonfloat} in mass bin $i$ and reconstructed \ptJ bin $\alpha$ (a mathematical construct to enable likelihood minimisation in OS--SS; see below),
\item $\vec{\theta}$ represents all nuisance parameters that are profiled in the likelihood fit,
\item $\gamma_i^{\mathrm{OS|SS},\,\alpha}$ parameters are the Poisson-constrained parameters accounting for the statistical
uncertainties due to finite MC sample size in the combined signal-plus-background mass templates, following the simplified Beeston--Barlow technique~\cite{Barlow:1993dm}.
\end{itemize}

The term $\mathcal{L}^{\mathrm{constr.}}$ is the product of the constraint terms for the nuisance parameters of the fit:
one Gaussian constraint for each $\theta$ and one Poisson constraint for each $\gamma_i^{\mathrm{OS|SS},\,\alpha}$.
The nuisance parameters $\vec{\theta}$ have Gaussian constraints with a mean of $0$ and a
standard deviation that corresponds to the one-standard-deviation variations of the associated systematic uncertainties.
The $\gamma_i^{\mathrm{OS|SS},\,\alpha}$ parameters are centred
around $1$ and may deviate from unity within the corresponding Poisson constraints reflecting the combined
signal-plus-background statistical uncertainty in the invariant mass templates.

The distinction between signal and background processes in the fit is made because theory modelling uncertainties
affect these two categories differently. The signal processes are defined as the \WplusDmeson process in the 0-tag region
and the \ttbar process with an identified \Dmeson meson from the $W$ boson decays in the $\geq 2$-tag region. All other processes
are considered as background (for example, \WplusDmeson is considered as background in the $\geq 2$-tag region).
Theory modelling uncertainties are applied to the background processes (\Sect{\ref{sec:massFit:systematics}}), including \WplusDmeson and \ttbar production in the regions where they represent backgrounds.
Since the normalisation of each signal process in each \ptJ interval is a free parameter of the fit, no theory modelling uncertainties other than that of the \Dmeson decay branching fraction are included for the signal processes in their signal regions.
Instead, the signal modelling uncertainties of the measured distributions are evaluated in the unfolding stage by unfolding the data with alternative response matrices, as described in \Sect{\ref{sec:unfolding:uncertainties}}.

The treatment of the OS--SS subtraction in the likelihood fit follows the method of \Refn{\cite{STDM-2019-22}}.
Both the OS and SS
regions enter the likelihood function and a \commonfloat is added in both regions. This additive component, which is not a scaling of any simulated sample,
has one free parameter, the yield, per invariant mass bin. These parameters are
fully correlated between the corresponding OS and SS regions. The \commonfloat is configured to absorb all charge-symmetric processes,
which effectively translates the maximisation of separate OS and SS likelihoods into a maximisation of the OS--SS
likelihood. This is done because the OS--SS event yields, as differences of two Poisson-distributed numbers, do not follow a Poisson distribution, which is a
requirement for the data yields in the profile likelihood fit. Furthermore, this fitting procedure ensures that the yields
of the individual signal and background components remain positive in the fit even though their OS--SS difference
can be negative.

Many \Dmeson mesons in both the OS and SS regions
arise from decays of $b$-hadrons, primarily produced from gluon splitting
($g\rightarrow b\overline b$).
Because gluon splitting has the same kinematics for the $b$ and $\overline{b}$, these contributions largely cancel out in the OS--SS subtraction. Direct $W+b$ production in the absence of gluon splitting is negligible due to the small size of the CKM matrix elements $V_{ub}$ and $V_{cb}$.

%
%
%
%


%
\subsection{Systematic uncertainties relevant for the \Dmeson mass fit}
\label{sec:massFit:systematics}
The measurements in this analysis are affected by several categories of systematic uncertainty.
The first category, related to detector interaction and reconstruction processes, includes uncertainties
in lepton and jet reconstruction efficiency, energy resolution, and energy scale, in lepton identification, isolation, and
trigger efficiencies, in $b$-jet tagging efficiencies, in tracking efficiencies and resolution, and in the total integrated luminosity
and the treatment of \pileup. These uncertainties affect the  \WplusDmeson signal efficiency, the yield of the background processes estimated with MC simulation, and
the signal and background invariant mass templates used in the profile likelihood. They are
correlated between all samples and regions in the likelihood fit and are generally derived from auxiliary measurements.  These uncertainties are:

\textbf{Charged leptons:} Electron and muon reconstruction, isolation, identification, and trigger efficiencies,
and the energy/momentum scale and resolution are derived from data using large samples of $\jpsi \to \ell^+ \ell^-$
and $Z \to \ell^+ \ell^-$ events (\Sect{\ref{sec:reconstruction:basicObjects}}). Systematic variations of the MC efficiency
corrections and energy/momentum calibrations applied to MC samples are used to estimate the signal selection uncertainties.

\textbf{Pflow jets and missing transverse momentum:} Jet energy scale and energy resolution uncertainties affect the signal efficiency
and background yields indirectly by altering the reconstructed \MET in the event and hence
the selection efficiency of the \MET and \mT cuts. Systematic variations of the jet energy calibration
are applied to MC samples to estimate signal selection uncertainties.
For the measurements with pflow jets, these variations also change the measured \ptJ, and hence the selected jets and their \ptJ intervals, and the reconstructed fragmentation observables. These effects are included in the corresponding NPs and propagated to the unfolded results (\Sect{\ref{sec:unfolding:uncertainties}}).
In total, there are 20 independent jet energy scale variations and 8 independent jet energy
resolution variations. None of the single variations have an impact of more than \SI{1}{\percent} on
the signal selection efficiency. Similarly, dedicated variations are applied to the soft term of the \MET reconstruction. Furthermore,
a single nuisance parameter is included to model the uncertainty in the JVT selection efficiency~\cite{PERF-2014-03}.

\textbf{Tracks:} Uncertainties in the track reconstruction efficiency are assessed based on the studies documented in \Refn{\cite{PERF-2015-07}}.  Two main sources are considered: uncertainties in the amount of material and the choice of physics model used in simulation. The effects of these uncertainties are determined by comparing the efficiency in samples with the different configurations: the passive material of the ID is scaled by 5\%, the passive material of the IBL is scaled by 10\%, the passive material in the Patch Panel 0 (PP0) region is scaled by 25\%, and finally the hadronic physics model of \GEANT is varied.

Systematic uncertainties associated with \dzero and \zzero impact parameter resolutions are applied, based on measurements of minimum-bias data and $Z\rightarrow \mu^+\mu^-$ events and parameterised in \pt and $\eta$.  The effect of weak modes in the alignment, which bias the track impact parameters \dzero and \zzero and the track momenta (sagitta bias), was evaluated by applying the corresponding bias variations to the tracks as a function of their angular position~\cite{IDTR-2019-05}. It was found to be negligible and is not included in the fit.

\textbf{Track jets:} The uncertainties in the \trackjet efficiency and resolution are obtained by applying the track uncertainties described above to the tracks.

\textbf{Flavour tagging:} The uncertainty in the calibration of the $b$-tagging efficiencies and mis-tag rates
is derived from data using dileptonic \ttbar events for $b$-jets (\Sect{\ref{sec:reconstruction:basicObjects}}), semileptonic \ttbar events for $c$-jets~\cite{FTAG-2020-08}
and a data sample enriched in light-flavour jets for light-jets~\cite{FTAG-2019-02}.

\textbf{\Pileup and luminosity:} The uncertainty in the integrated luminosity is \SI{0.83}{\percent} (\Sect{\ref{sec:samples:data}}),
which is obtained using the LUCID--2 detector for the primary luminosity measurements.
MC samples are reweighted to match the distribution of the average number of interactions per bunch crossing
in \RunTwo data. To account for the uncertainty in the \pileup estimate, variations of the reweighting
are applied to the MC samples. In addition to affecting the background yields, it also has a small impact on
the resolution of the reconstructed \Dplus meson mass peak and the \mdiff mass difference.

\textbf{Secondary vertex fit:}  Potential mismodelling of the bias in the reconstructed \Dmeson mass distribution is accounted for in the fit by introducing nuisance parameters that shift the mean value of the reconstructed mass or change the  predicted mass resolution to ensure that the position and width of the mass peak in MC and data are consistent.
These NPs are decorrelated between the \WplusDmeson
and \ttbar processes, between the 0-tag, 1-tag and $\geq 2$-tag regions and between all \ptJ intervals in the fit.
The size of these variations is estimated with simulated single-\Dmeson samples in which the ID material and the \GEANT physics model are varied as described above for the track reconstruction efficiency.
These variations shift the \Dplus (\DstarPlus) mass (\mdiff) peak by up to 0.2~\MeV (0.05~\MeV) and broaden it by the equivalent of a Gaussian smearing of up to 4~\MeV (0.2~\MeV), where the smearing width is $\sqrt{\sigma_{\text{var}}^2-\sigma_{\text{nom}}^2}$ and $\sigma_{\text{nom}}$ ($\sigma_{\text{var}}$) is the fitted width of the peak in the nominal (varied) sample.
The mass templates shifted and smeared by these amounts define the one-standard-deviation ($\pm 1\sigma$) variations of the corresponding shape-only NPs.

The second category involves uncertainties related to  modelling of the signal and background
processes.
As described in \Sect{\ref{sec:massFit:profileLikelihood}}, these uncertainties are not applied to the signal processes in their signal regions, except for the \Dmeson decay branching fractions.
The signal-modelling uncertainties of the measured distributions, from the QCD scales and the choice of generator, are included in the unfolding through alternative response matrices (\Sect{\ref{section:prop_uncert}}).
The modelling uncertainties include:

{\textbf{\Dmeson\ decay branching fractions and charm production fractions:}}  The central values of these parameters and their uncertainties are taken from the world averages of the PDG for the branching fractions and of \Refn{\cite{Lisovyi:2015uqa}} for the production fractions.
These NPs are fully correlated between all samples and all regions of the fit.

{\textbf{QCD scale and radiation uncertainties:}}
For the \Vjets and diboson backgrounds, QCD scale uncertainties are evaluated using 7-point variations of the factorisation and renormalisation scales.  The scales are varied independently by factors of 0.5 and 2, avoiding cases where the factorisation and renormalisation
scales move in opposite directions.
For the \ttbar and single-top backgrounds, the renormalisation and factorisation scale variations enter as separate NPs. In addition, the ISR (A14 Var3c) and FSR variations described in \Sect{\ref{sec:mc:ttbarSamples}} are included.
Shape and normalisation uncertainties due to these variations are considered for each background sample.  They are correlated between the 0-tag, 1-tag and $\geq 2$-tag regions and, to allow maximum flexibility in the modelling of the \ptJ spectrum, are decorrelated between \ptJ intervals.

{\textbf{PDF uncertainties:}}
PDF uncertainties are included for all simulated background processes. They affect the shape and normalisation of the templates and are correlated between the 0-tag, 1-tag and $\geq 2$-tag regions and between \ptJ intervals.

{\textbf{Uncertainties associated with the choice of MC generator:}}
Shape uncertainties are assigned to the \Wjets background processes based on the difference between the predictions obtained with \genamcPyFx and \genSh (\Sect{\ref{sec:mc:VjetsSamples}}).  These NPs are decorrelated between the $W+c^{\text{mis-match}}$, $W+D^{\text{non-fid}}$ and \Wjets samples and between \ptJ intervals, but correlated between the 0-tag, 1-tag and $\geq 2$-tag regions.
Shape uncertainties in the modelling of the \ttbar and single-top processes are assessed using the difference between the predictions obtained using the baseline and alternative MC samples
described in \Sect{\ref{sec:mc:ttbarSamples}} and, for $Wt$ production, the diagram-subtraction sample.
These NPs are decorrelated between \ptJ intervals, but
are correlated between the 0-tag, 1-tag and $\geq 2$-tag regions.


%
\subsection{Results of the fit to the \Dmeson mass}

Signal and background yields are obtained separately for the \Dplus and \DstarPlus channels and separately for each jet collection.  The parameters of interest in the fit are
$\mu_{W{+}c}^{i}$ and $\mu_{\ttbar}^{i}$, the ratios of the fitted yields to the MC priors for the \WplusDmeson and \ttbar processes in each \ptJ interval $i$ (where $i$ runs from 0 to 3 for the \trackjets and from 2 to 3 for the pflow jets, with $i=0$ being candidates with $\SI{8}{\GeV} \le \ptJ < \SI{20}{\GeV}$ and $i=3$ being candidates with $50\le \ptJ < 150 \;\GeV$).

\begin{figure}[ptbh]
\centering
\subfloat[]{
\includegraphics[width=0.24\textwidth]{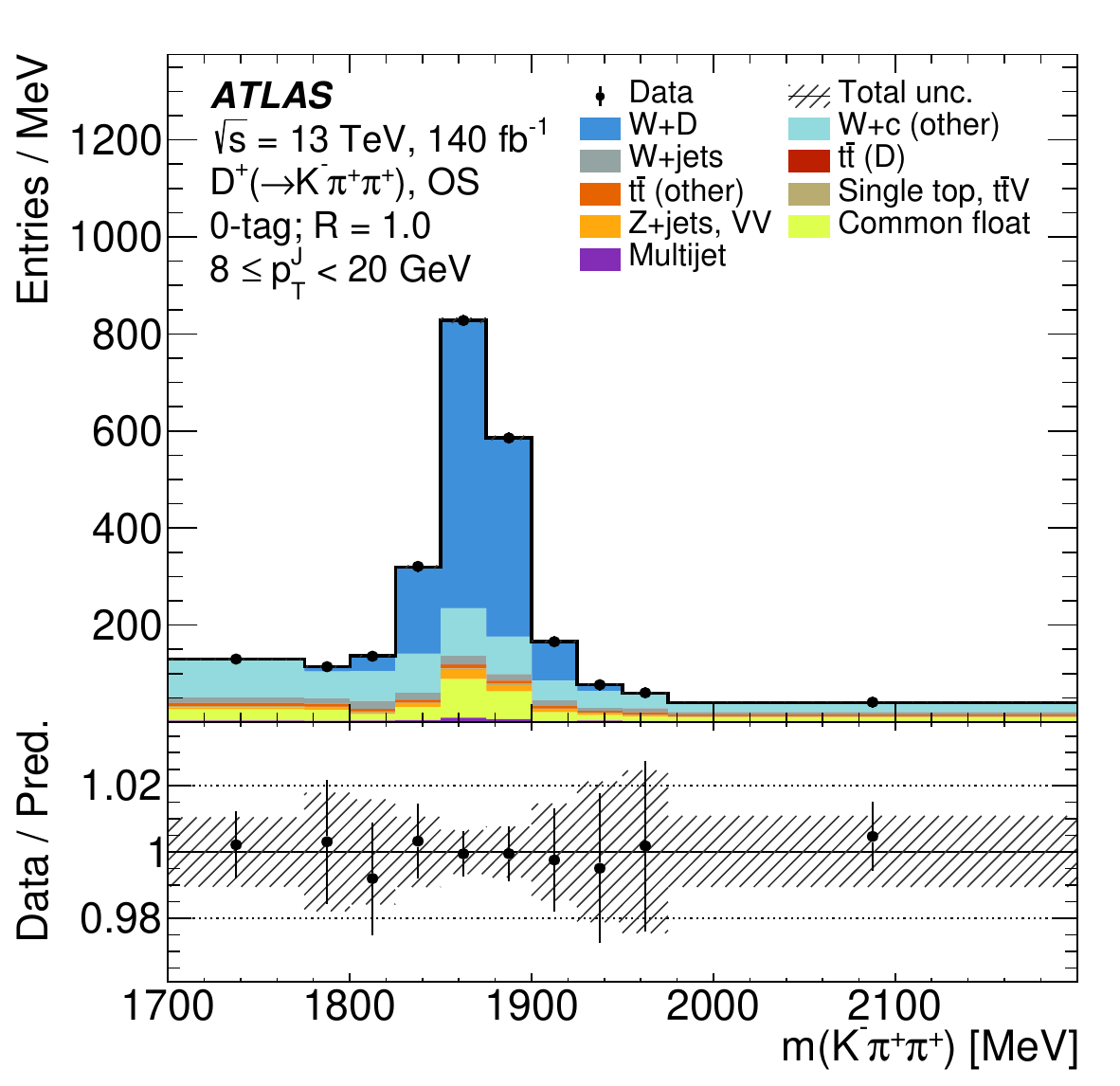}
}
\subfloat[]{
\includegraphics[width=0.24\textwidth]{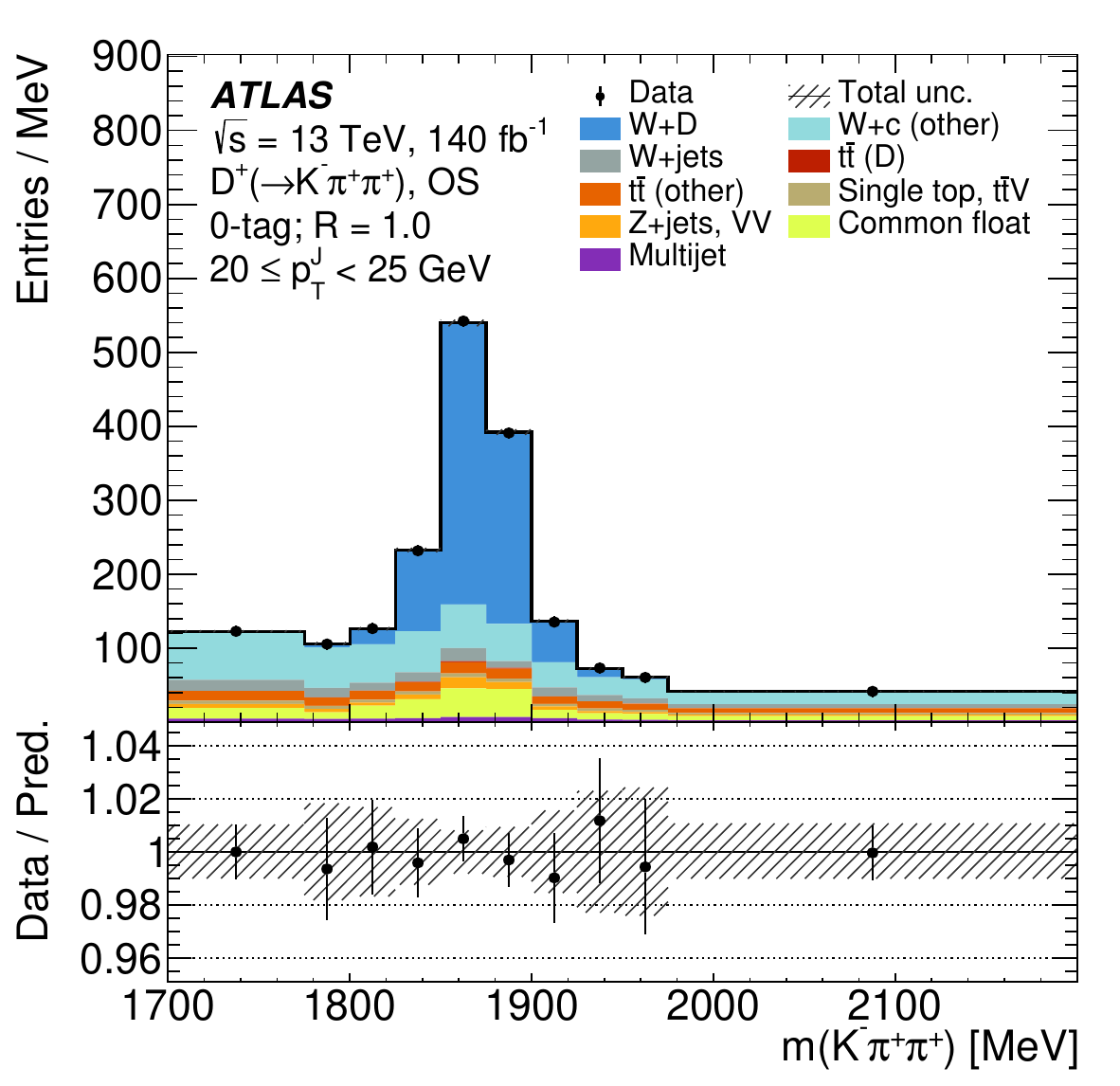}
}
\subfloat[]{
\includegraphics[width=0.24\textwidth]{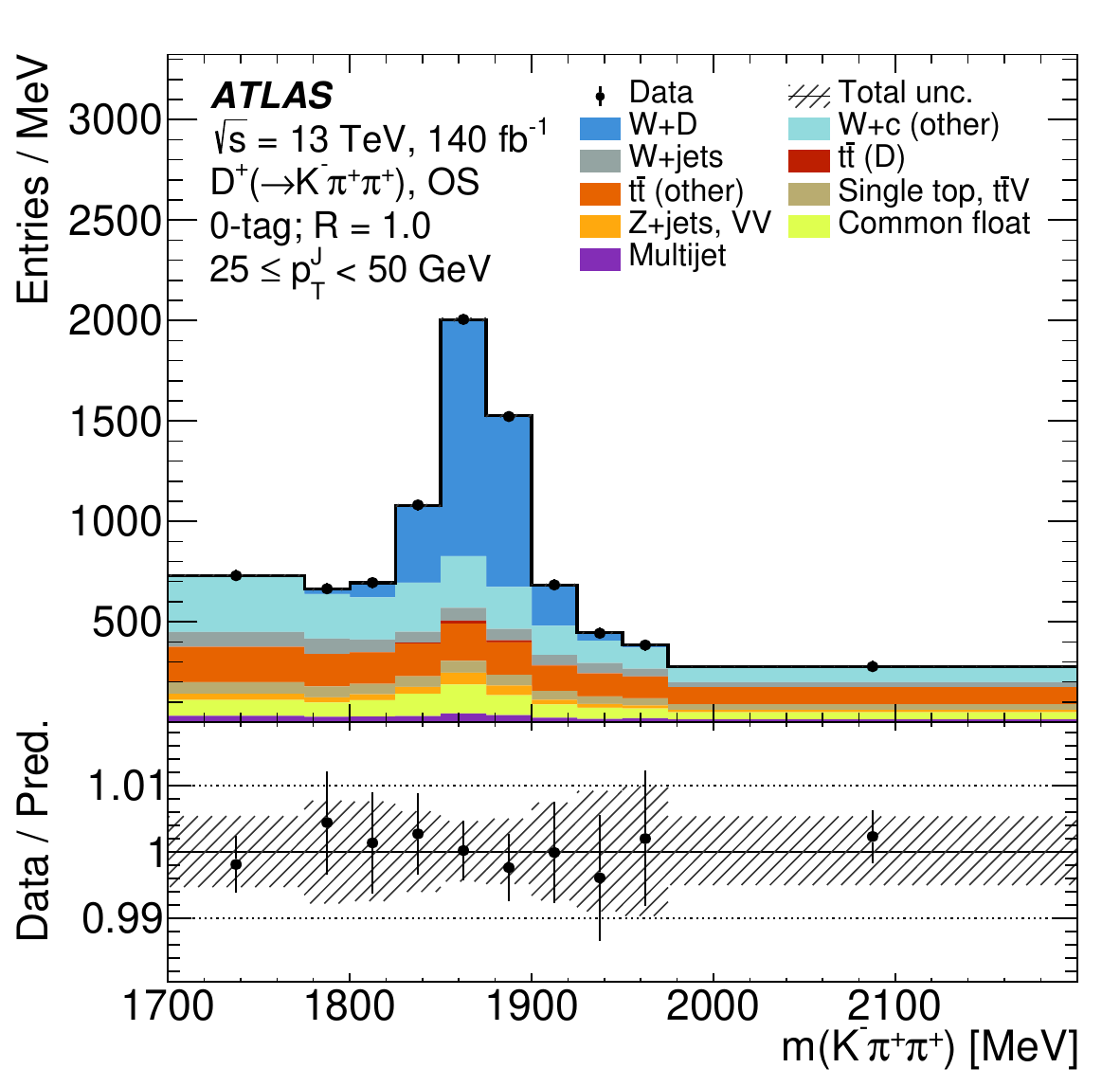}
}
\subfloat[]{
\includegraphics[width=0.24\textwidth]{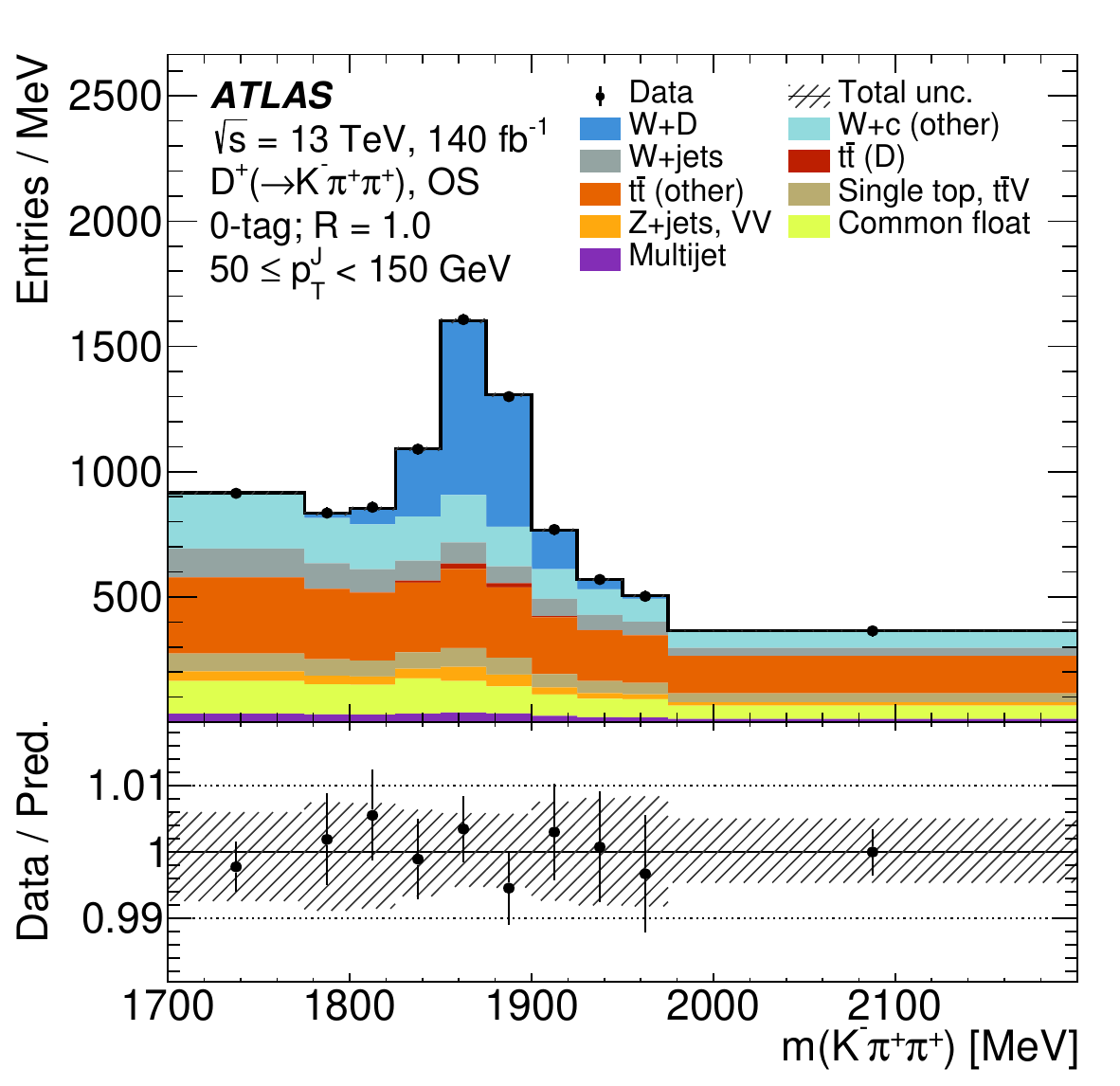}
}
\\
\subfloat[]{
\includegraphics[width=0.24\textwidth]{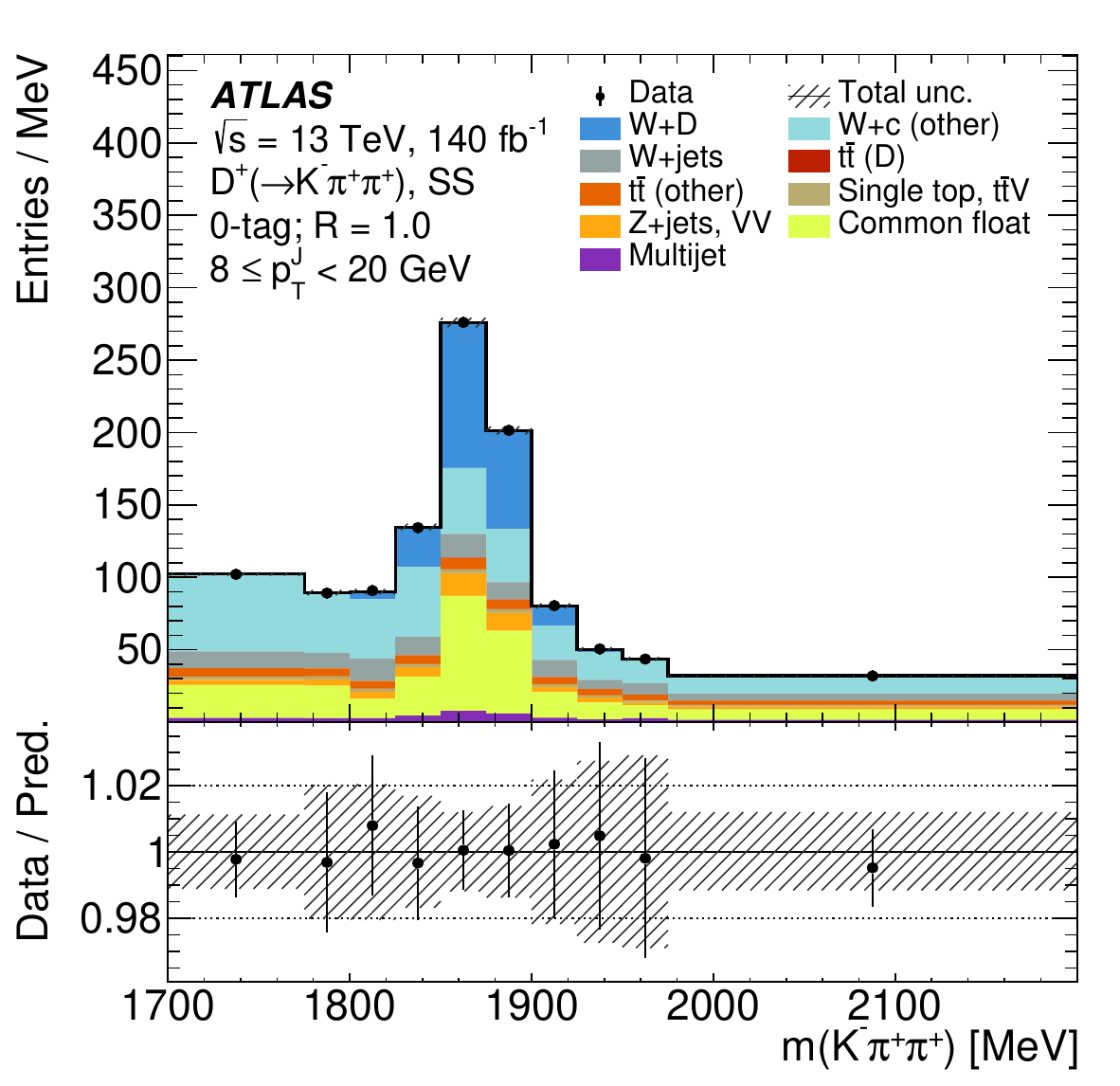}
}
\subfloat[]{
\includegraphics[width=0.24\textwidth]{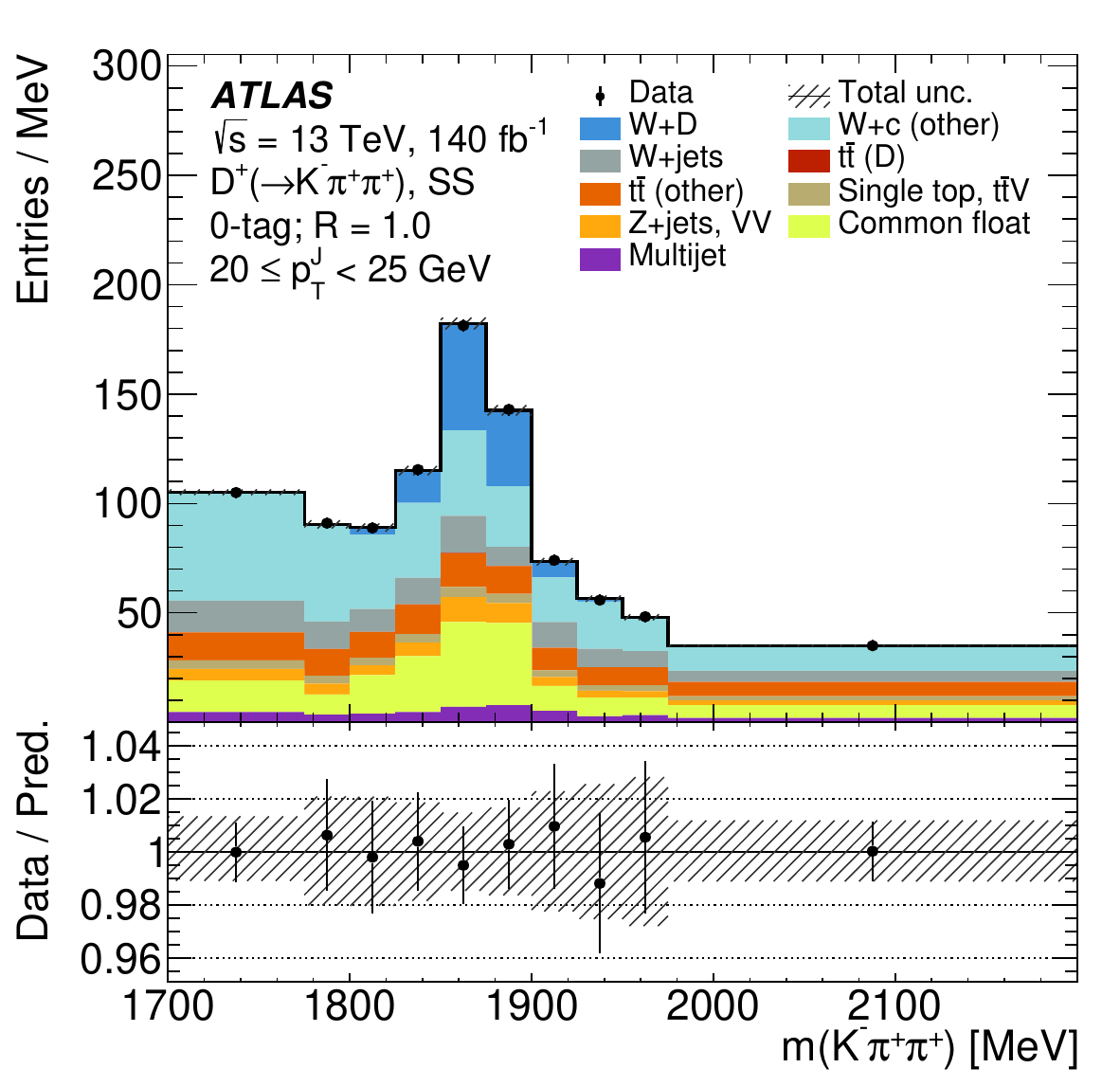}
}
\subfloat[]{
\includegraphics[width=0.24\textwidth]{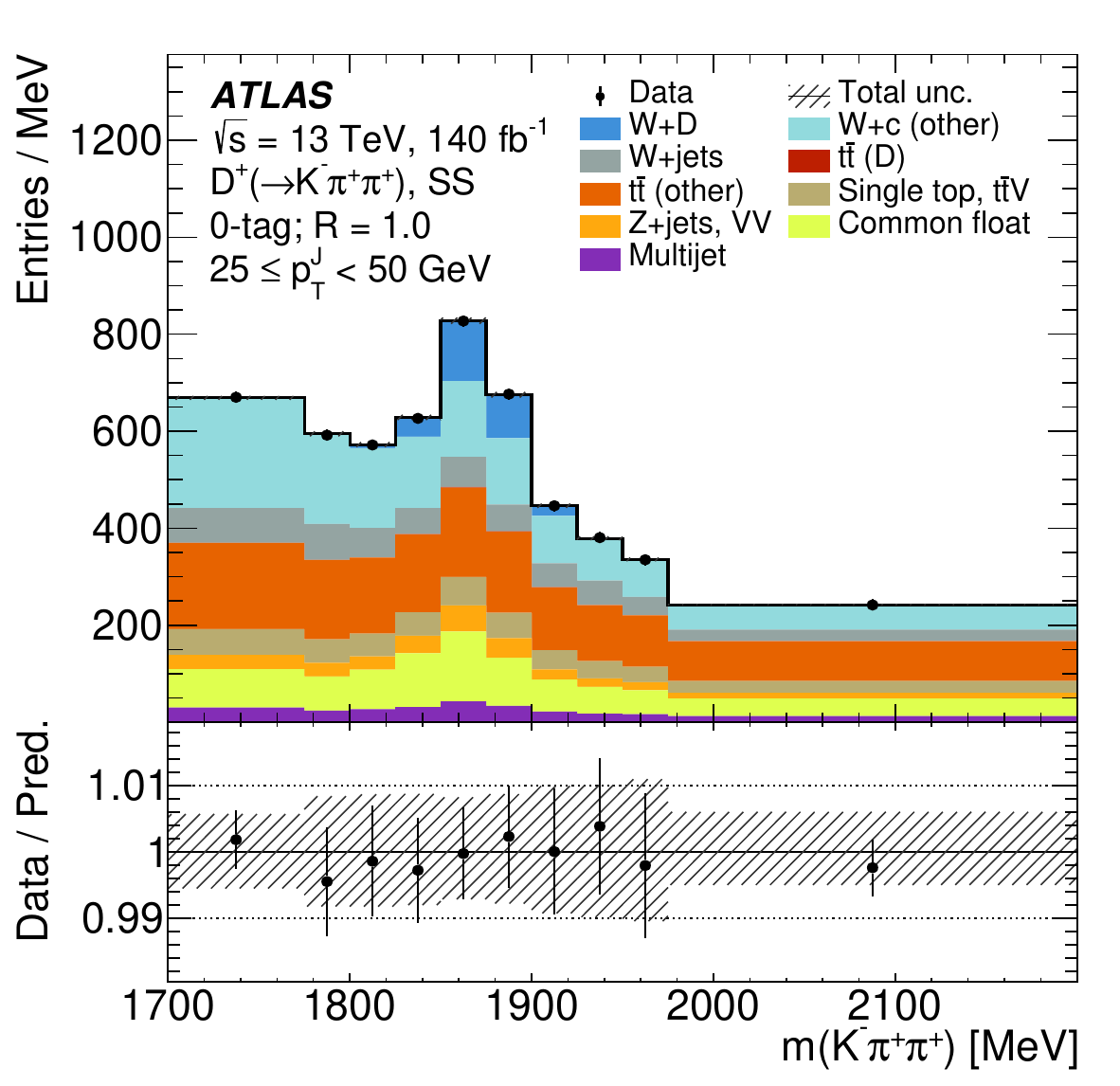}
}
\subfloat[]{
\includegraphics[width=0.24\textwidth]{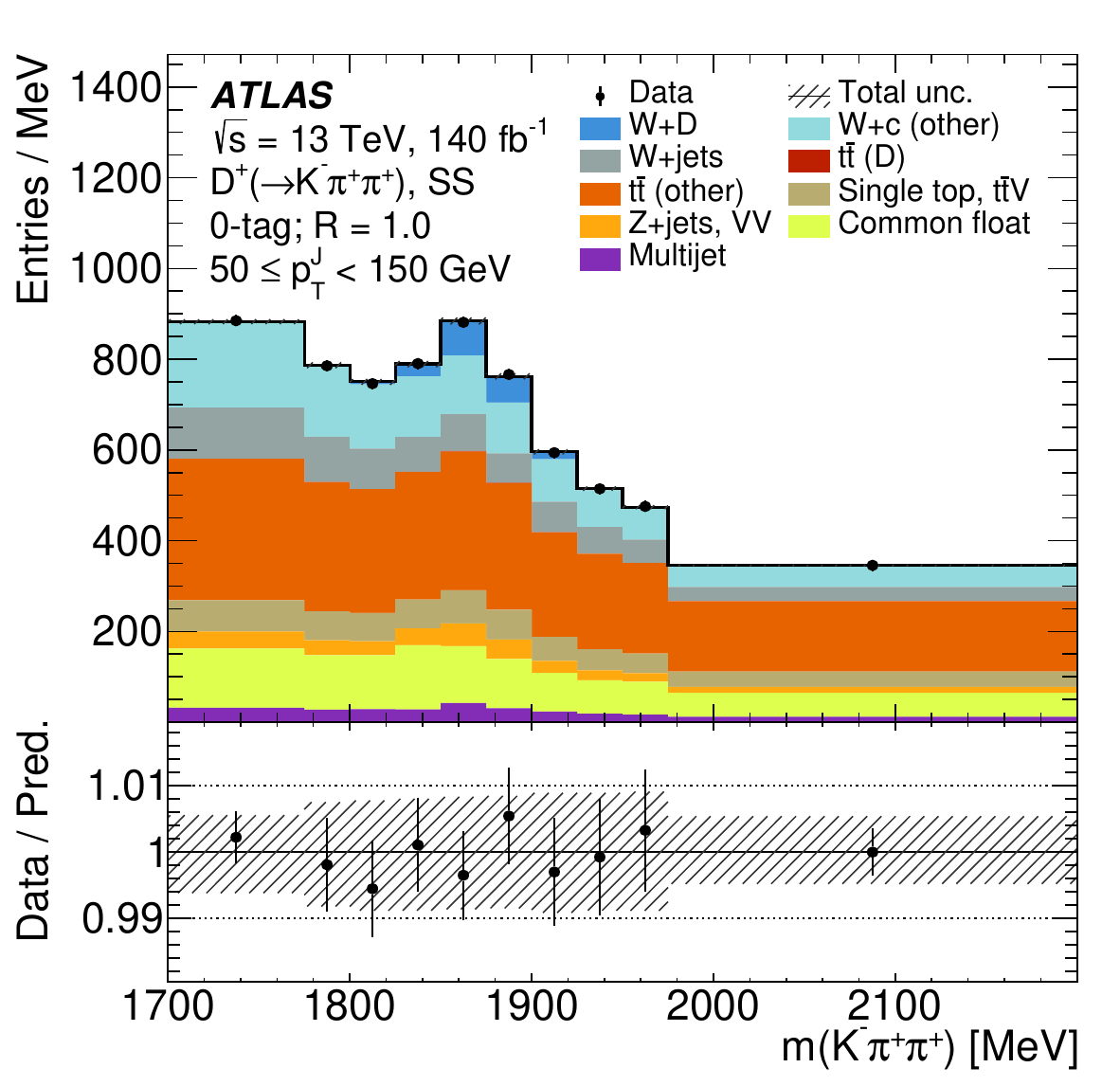}
}
\\
\subfloat[]{
\includegraphics[width=0.24\textwidth]{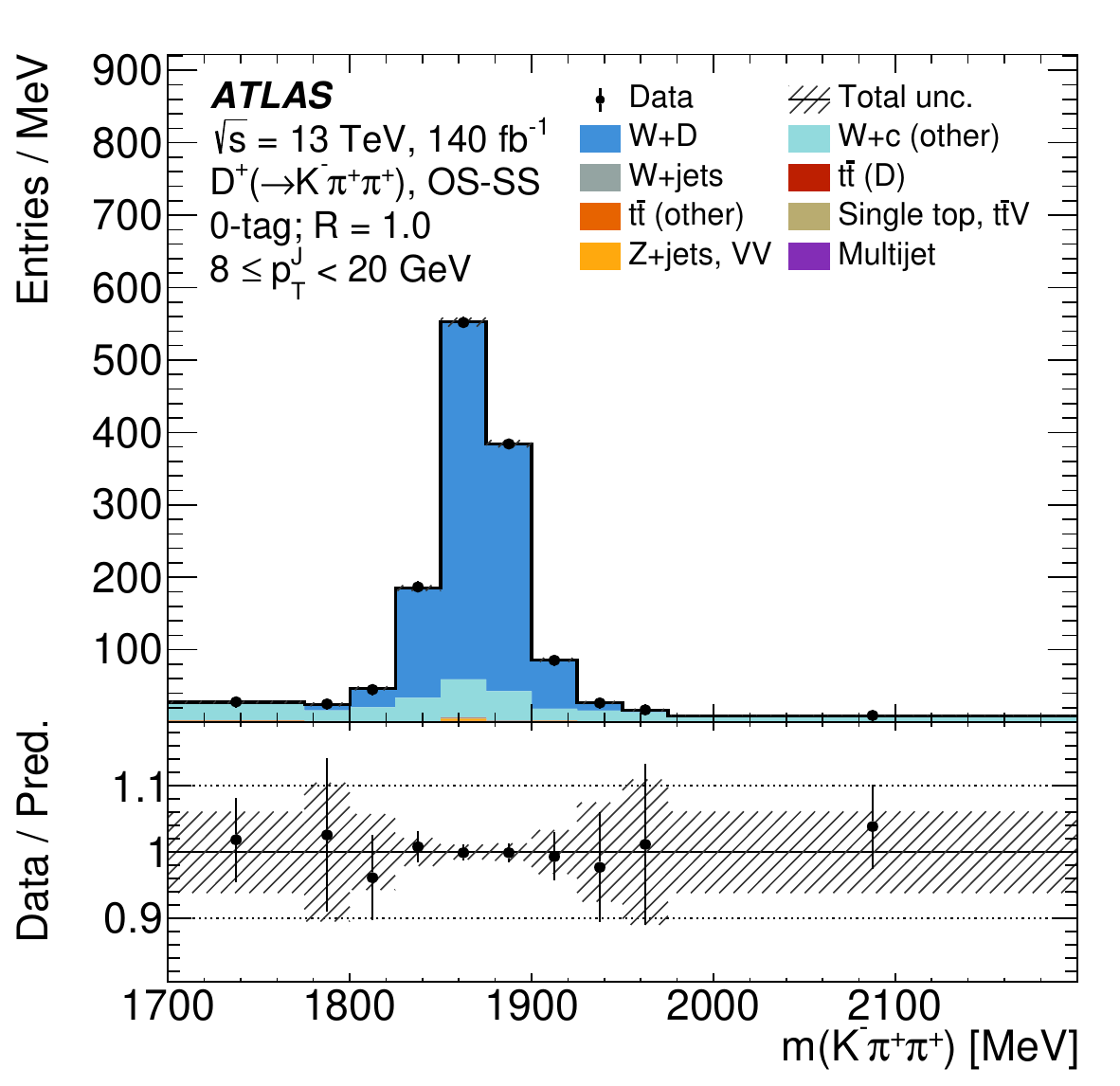}
}
\subfloat[]{
\includegraphics[width=0.24\textwidth]{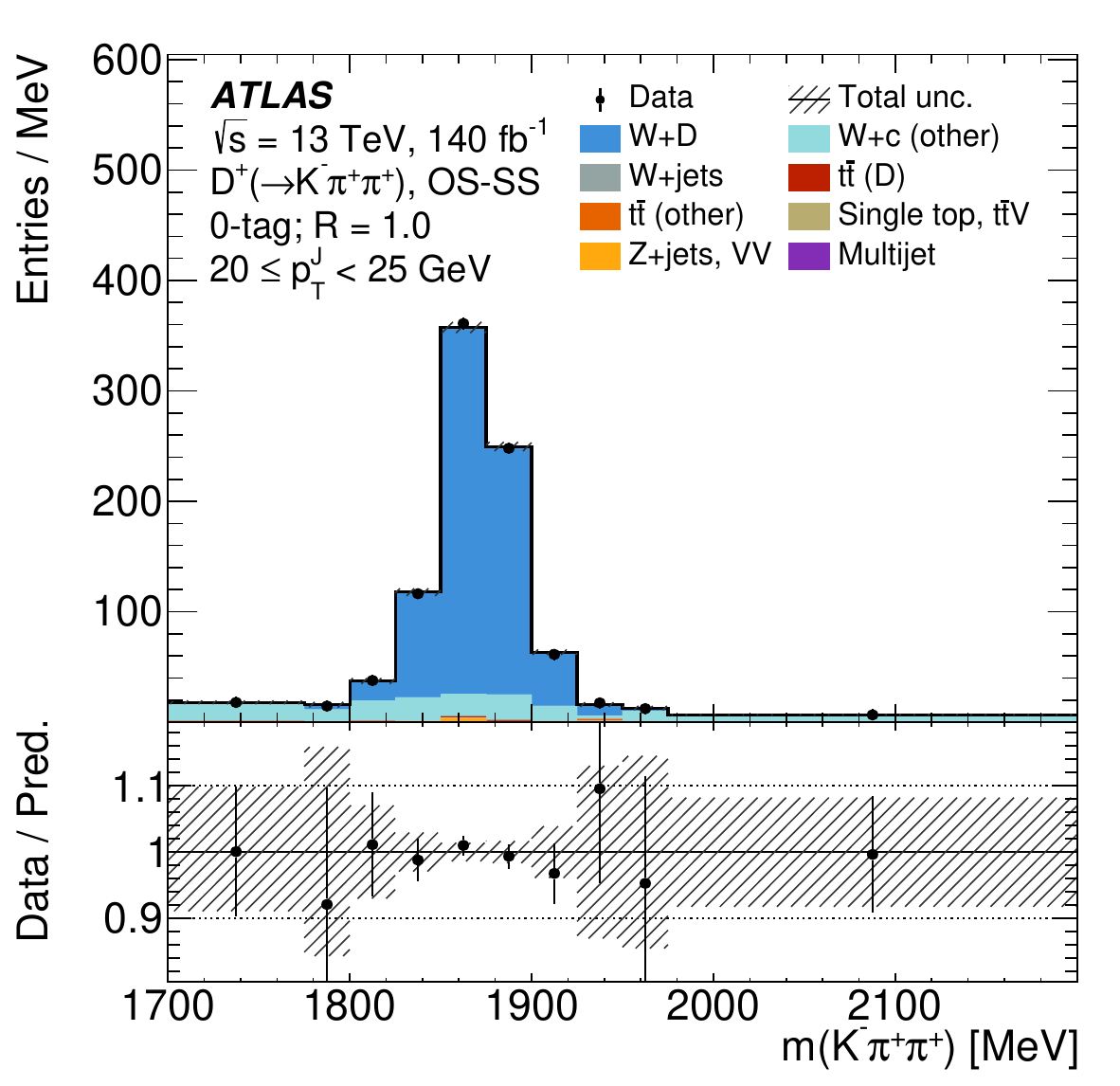}
}
\subfloat[]{
\includegraphics[width=0.24\textwidth]{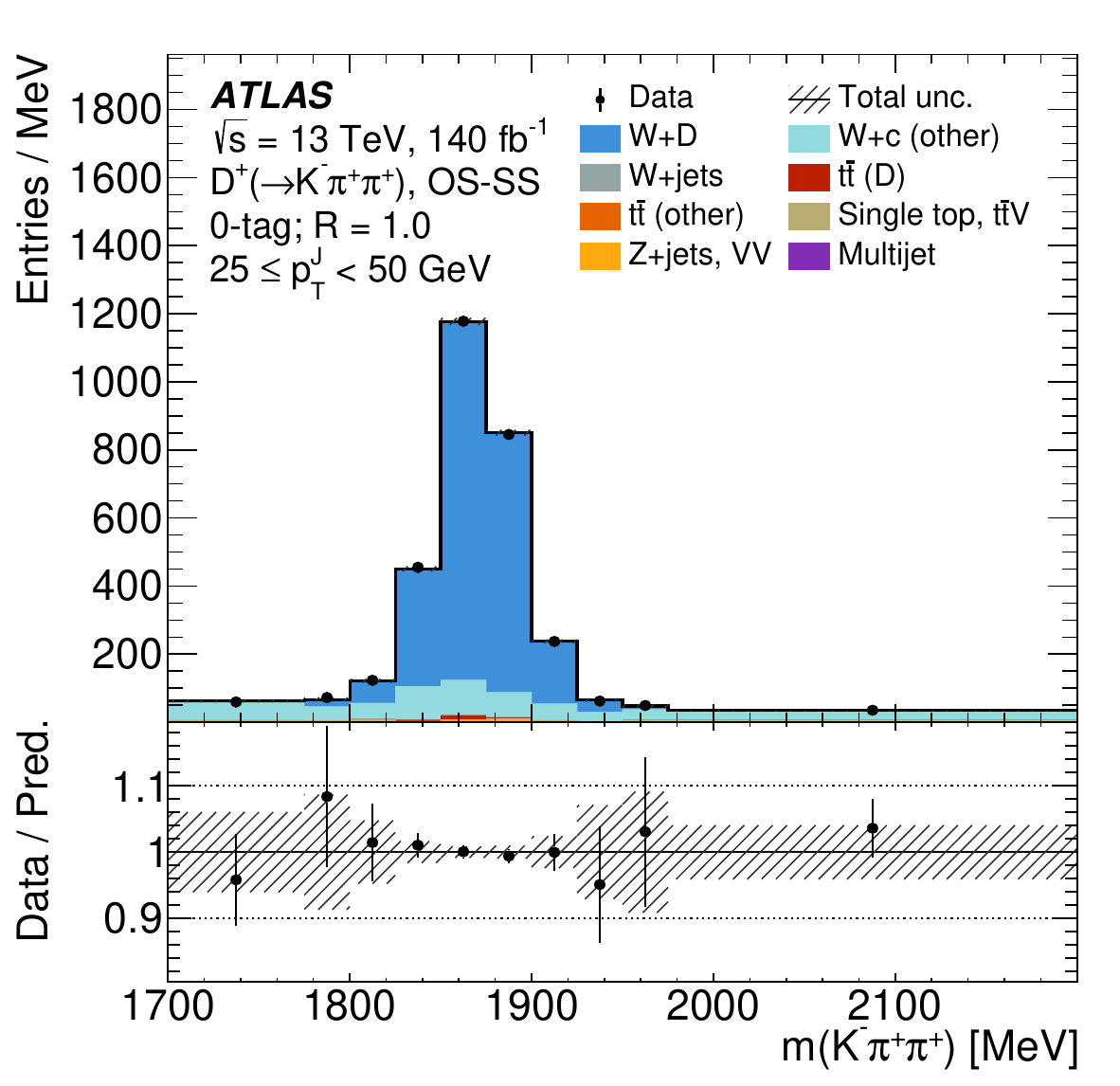}
}
\subfloat[]{
\includegraphics[width=0.24\textwidth]{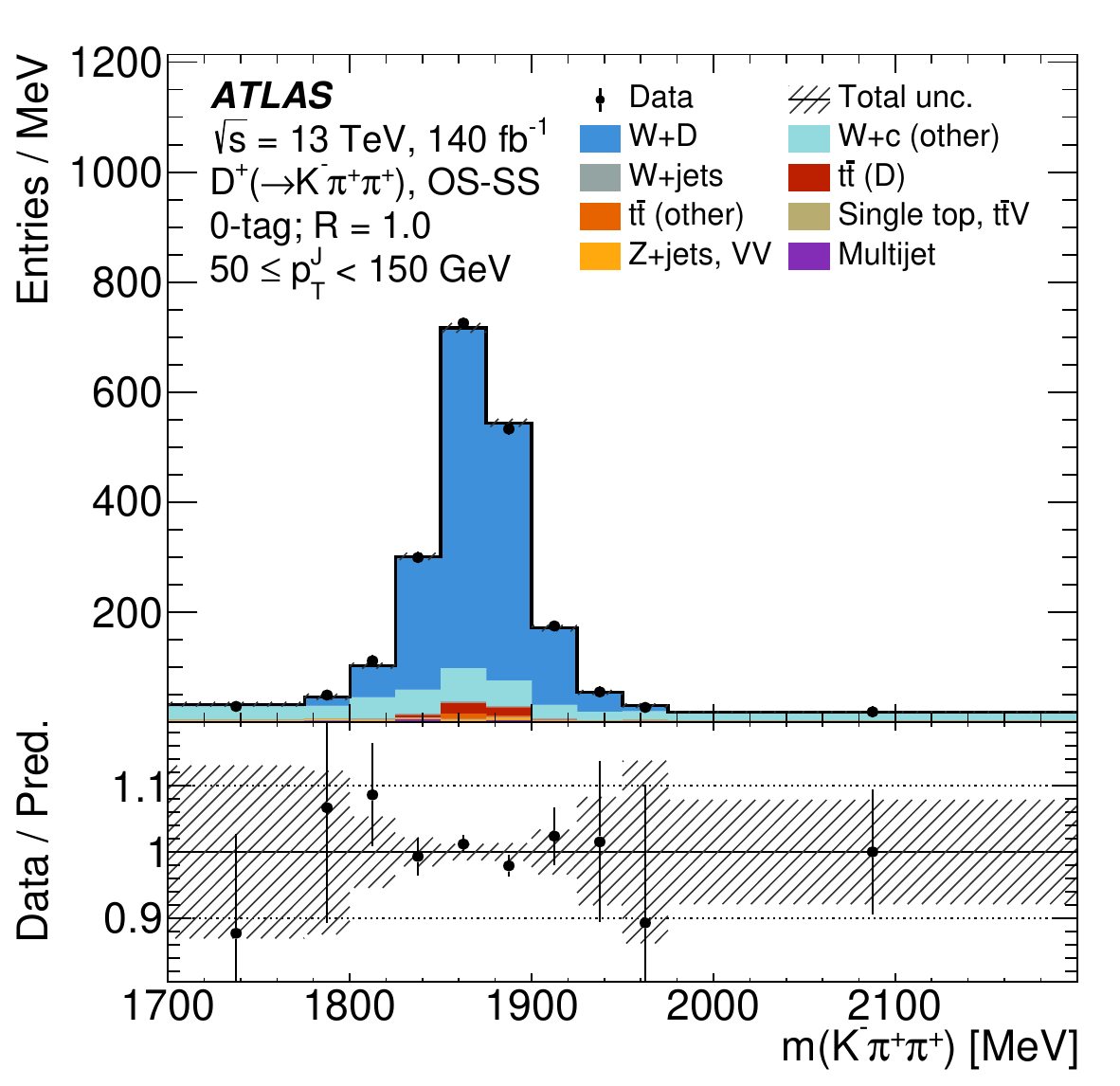}
}
\caption{Post-fit signal and background predictions (filled histograms) compared with data (black points) for the \Dplus invariant mass for candidates associated with $R=1.0$ \trackjets in the 0-tag region.
The top (middle) row shows the OS (SS) distribution obtained from the likelihood fit.
The bottom row shows the OS--SS distributions derived from the OS and SS fits.
Each column presents a different \ptJ interval:
$8 \le \ptJ<20$~\GeV (first column), $20\le \ptJ < 25$~\GeV (second column),
$25\le \ptJ < 50$~\GeV (third column) and $50\le \ptJ < 150$~\GeV (fourth column).
The error bars on the data show the statistical uncertainty; the hatched bands show the combined statistical and systematic uncertainty of the post-fit prediction.
The bins have different widths, and the entries are divided by the bin width in \MeV.
The stacked components are defined in \Sect{\ref{sec:massFit:signalAndBackgroundModeling}}.
}
\label{fig:mass_fit_dplus_R10:mass_fit}
\end{figure}

\begin{figure}[ptbh]
\centering
\subfloat[]{
\includegraphics[width=0.24\textwidth]{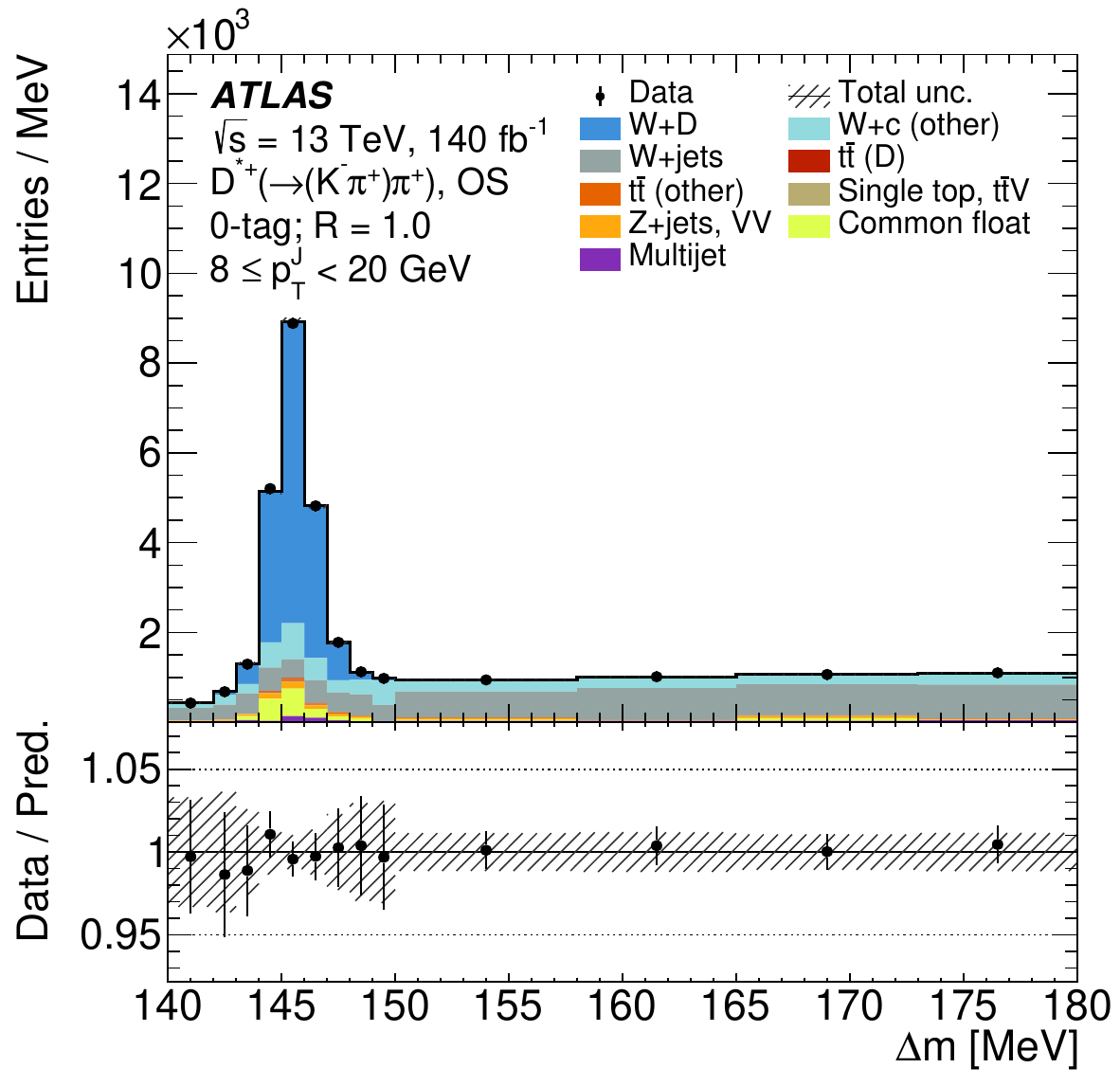}
}
\subfloat[]{
\includegraphics[width=0.24\textwidth]{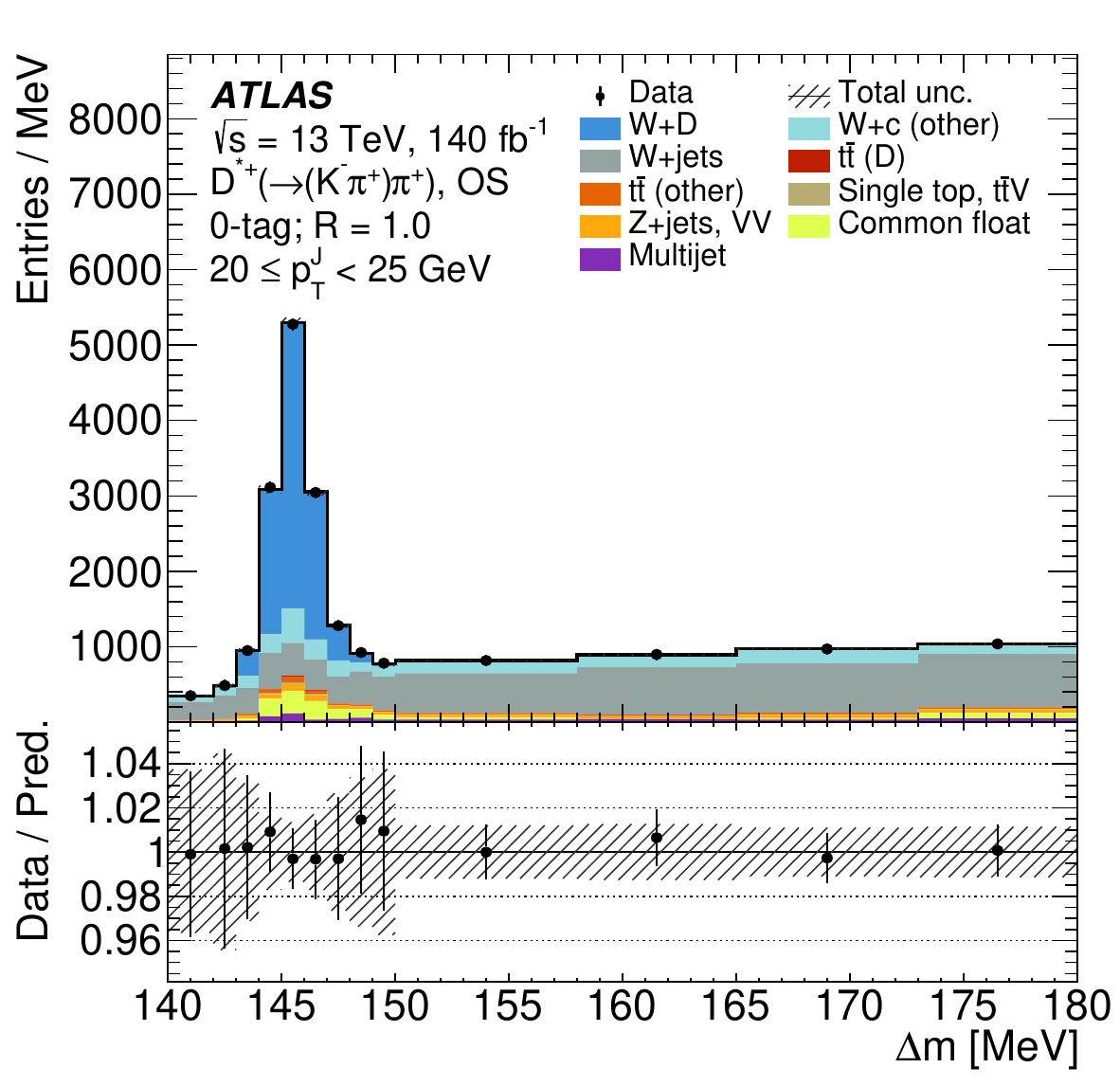}
}
\subfloat[]{
\includegraphics[width=0.24\textwidth]{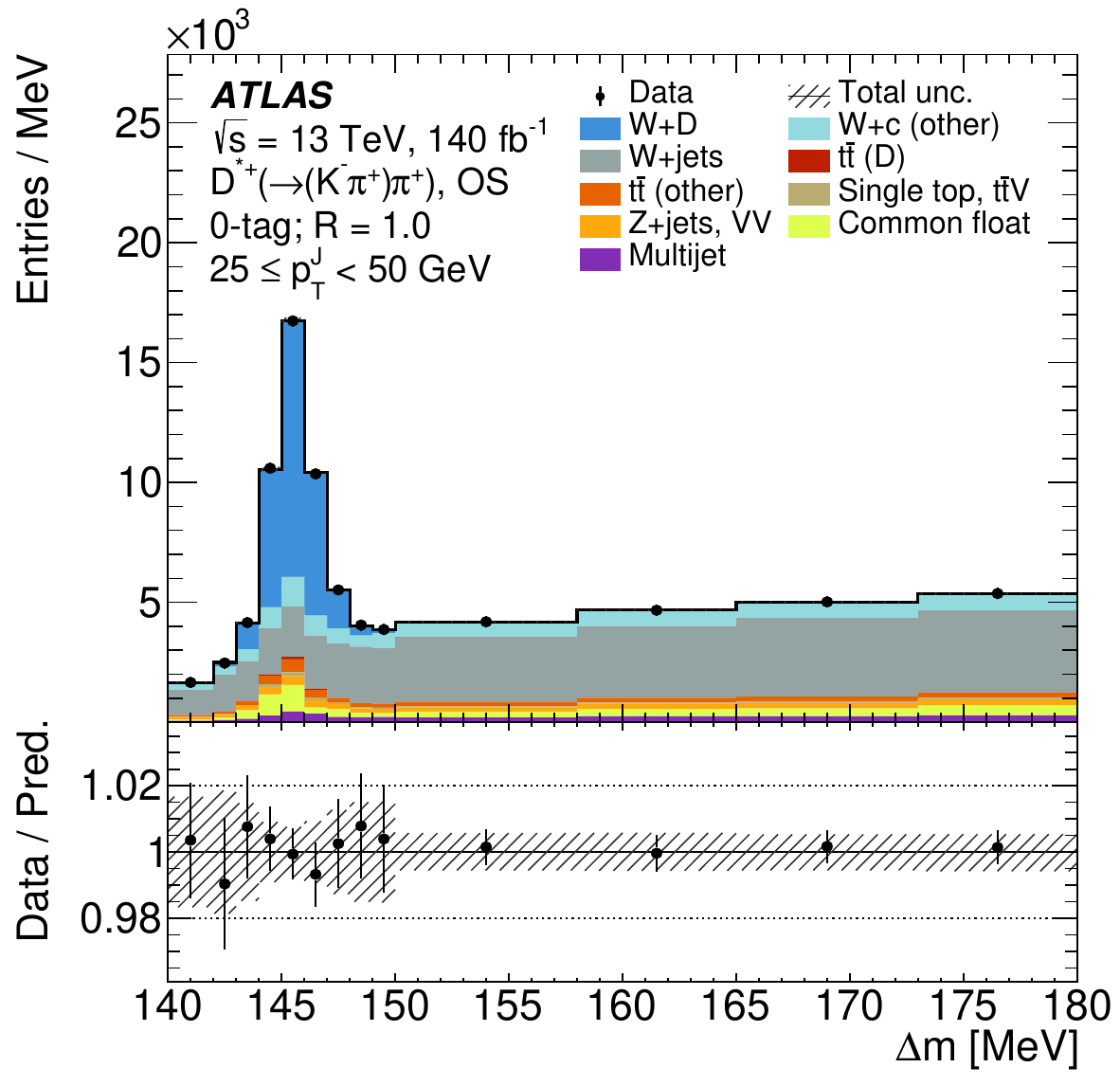}
}
\subfloat[]{
\includegraphics[width=0.24\textwidth]{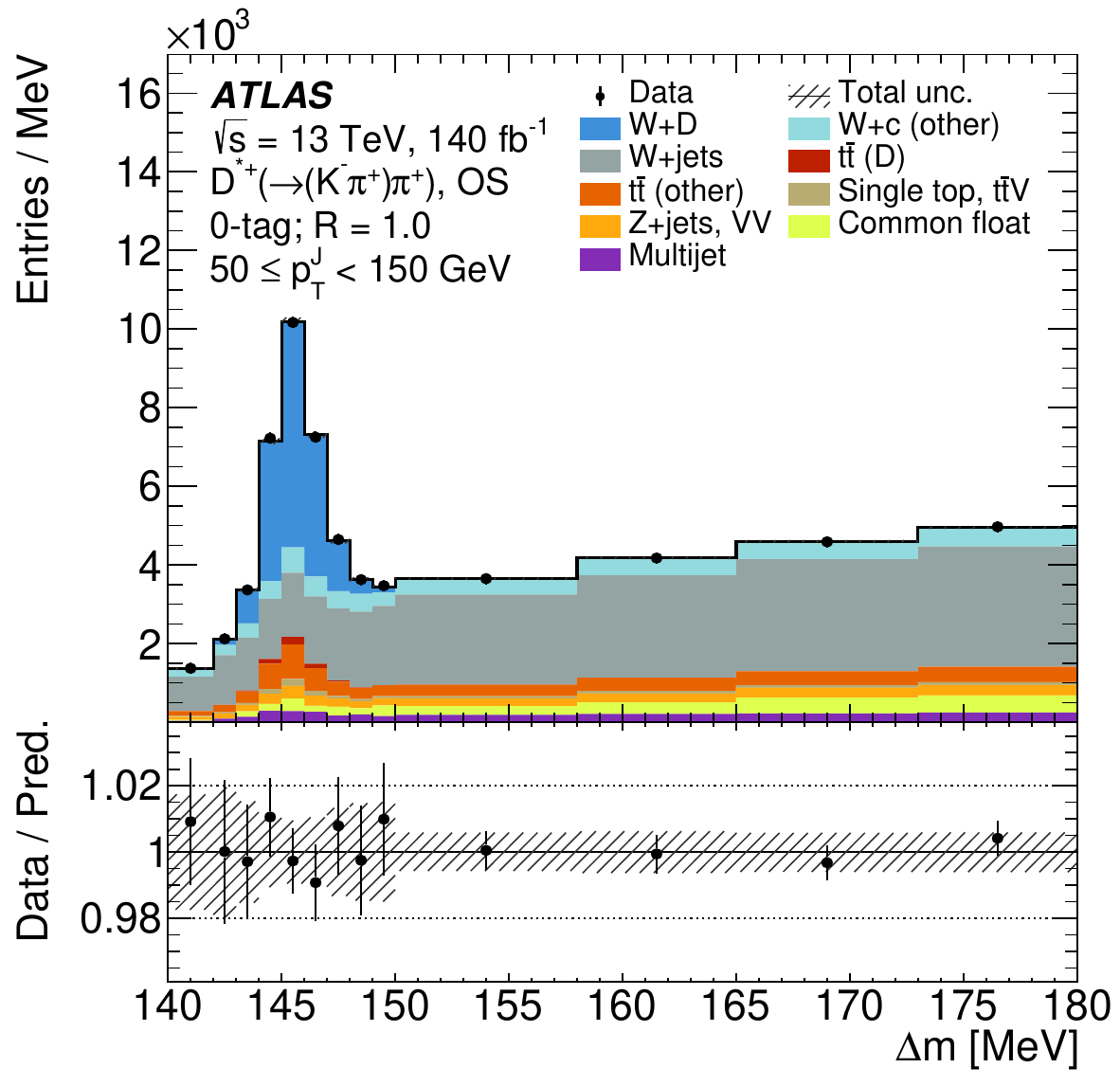}
}
\\
\subfloat[]{
\includegraphics[width=0.24\textwidth]{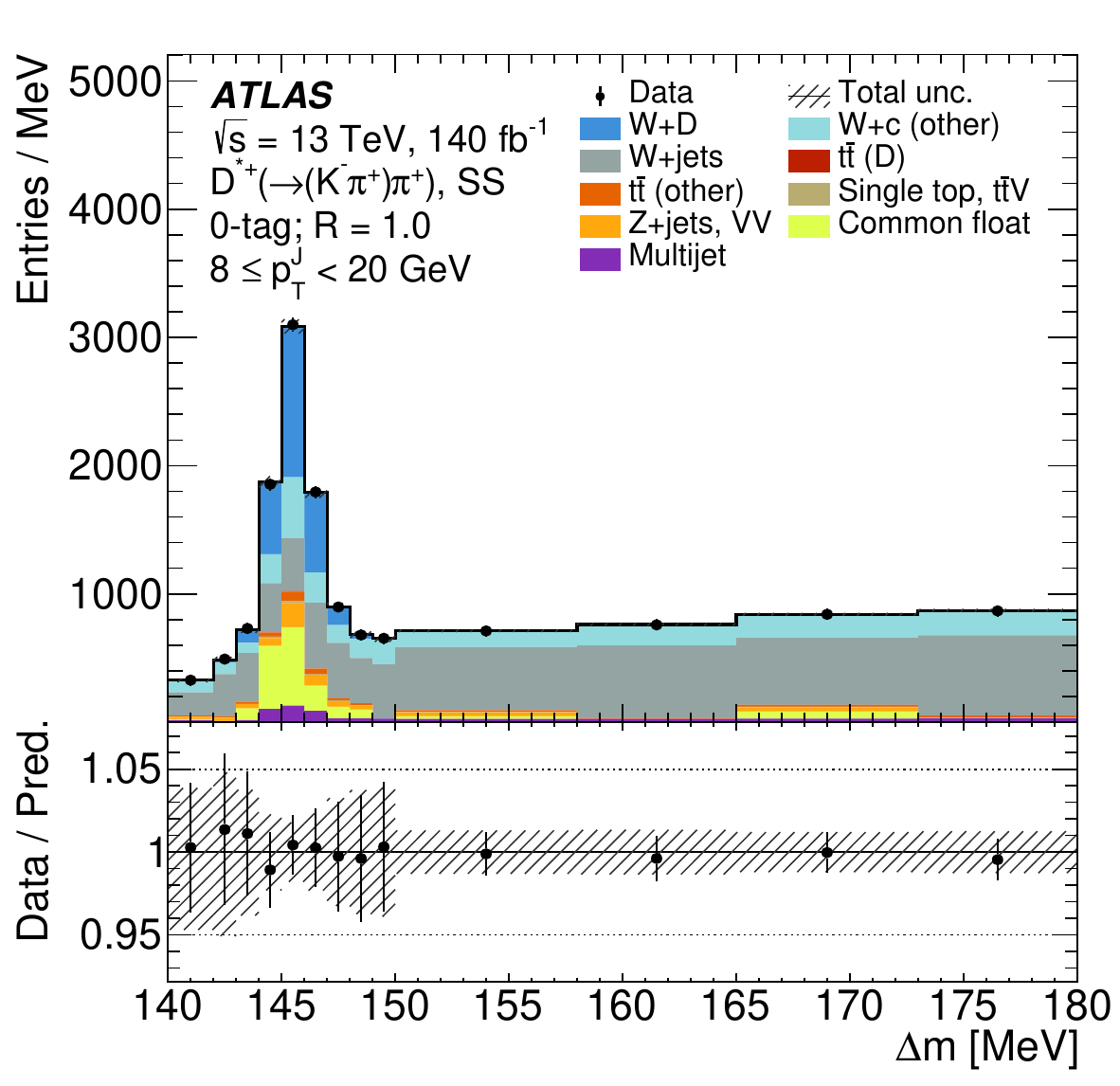}
}
\subfloat[]{
\includegraphics[width=0.24\textwidth]{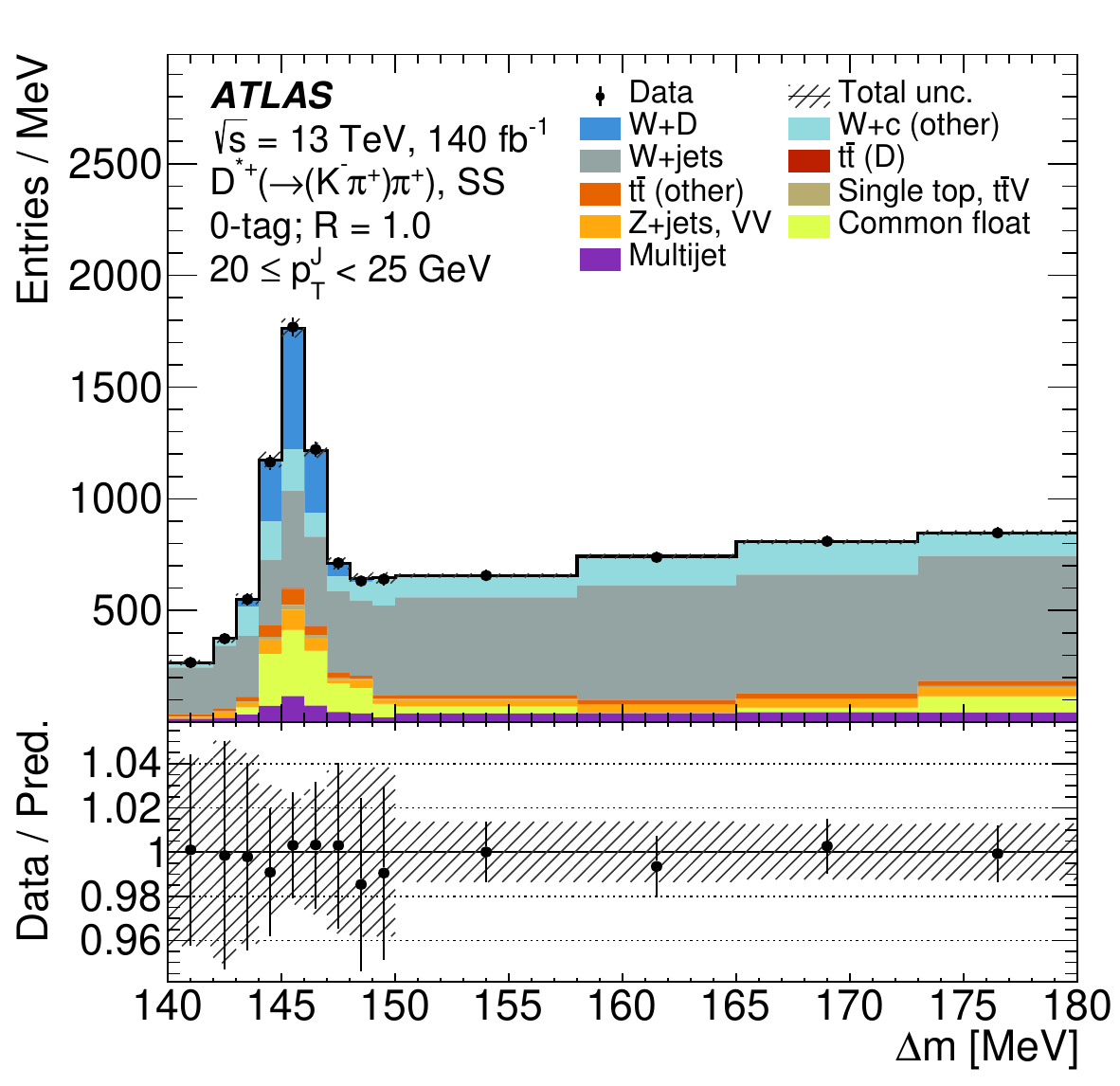}
}
\subfloat[]{
\includegraphics[width=0.24\textwidth]{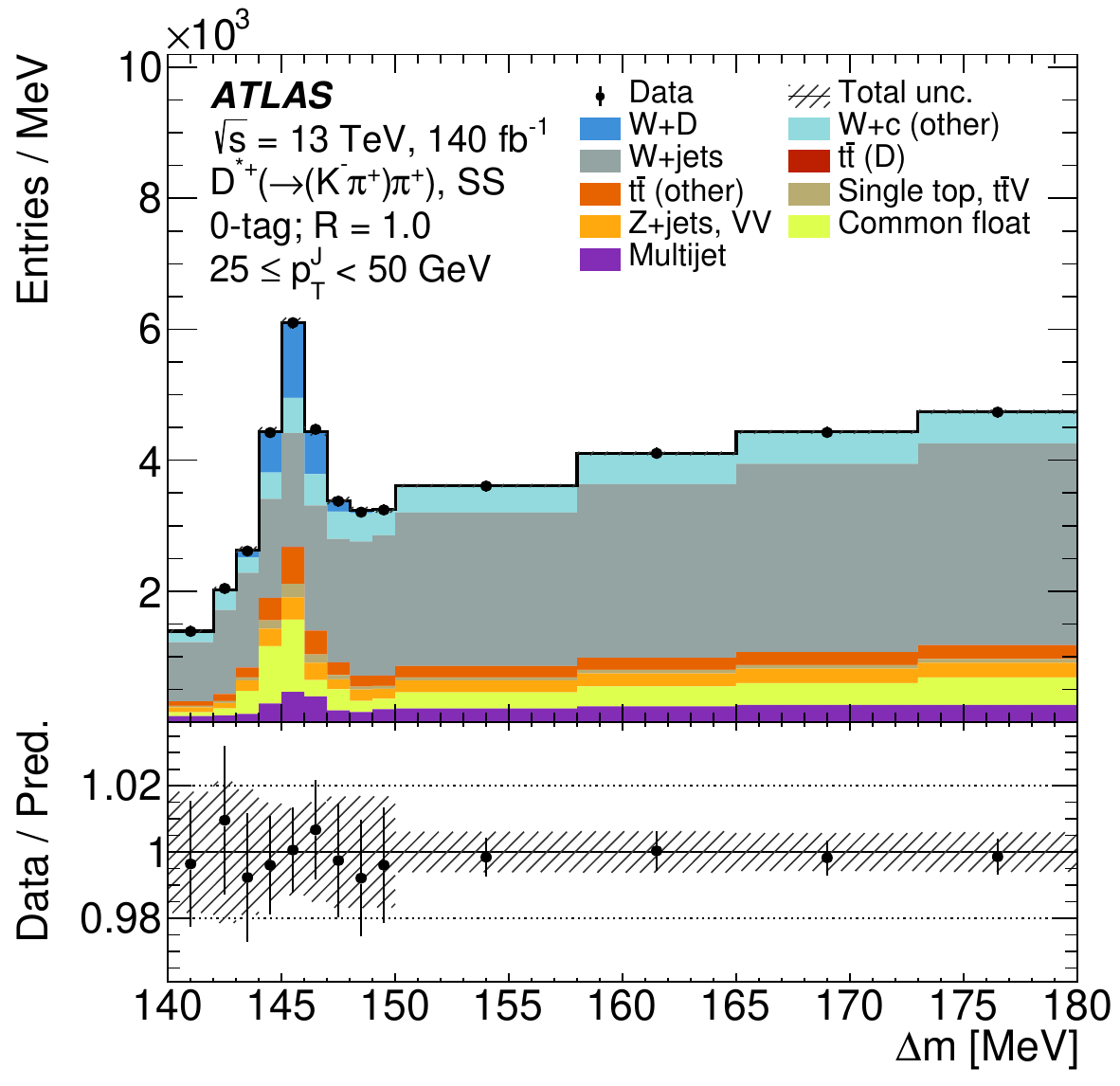}
}
\subfloat[]{
\includegraphics[width=0.24\textwidth]{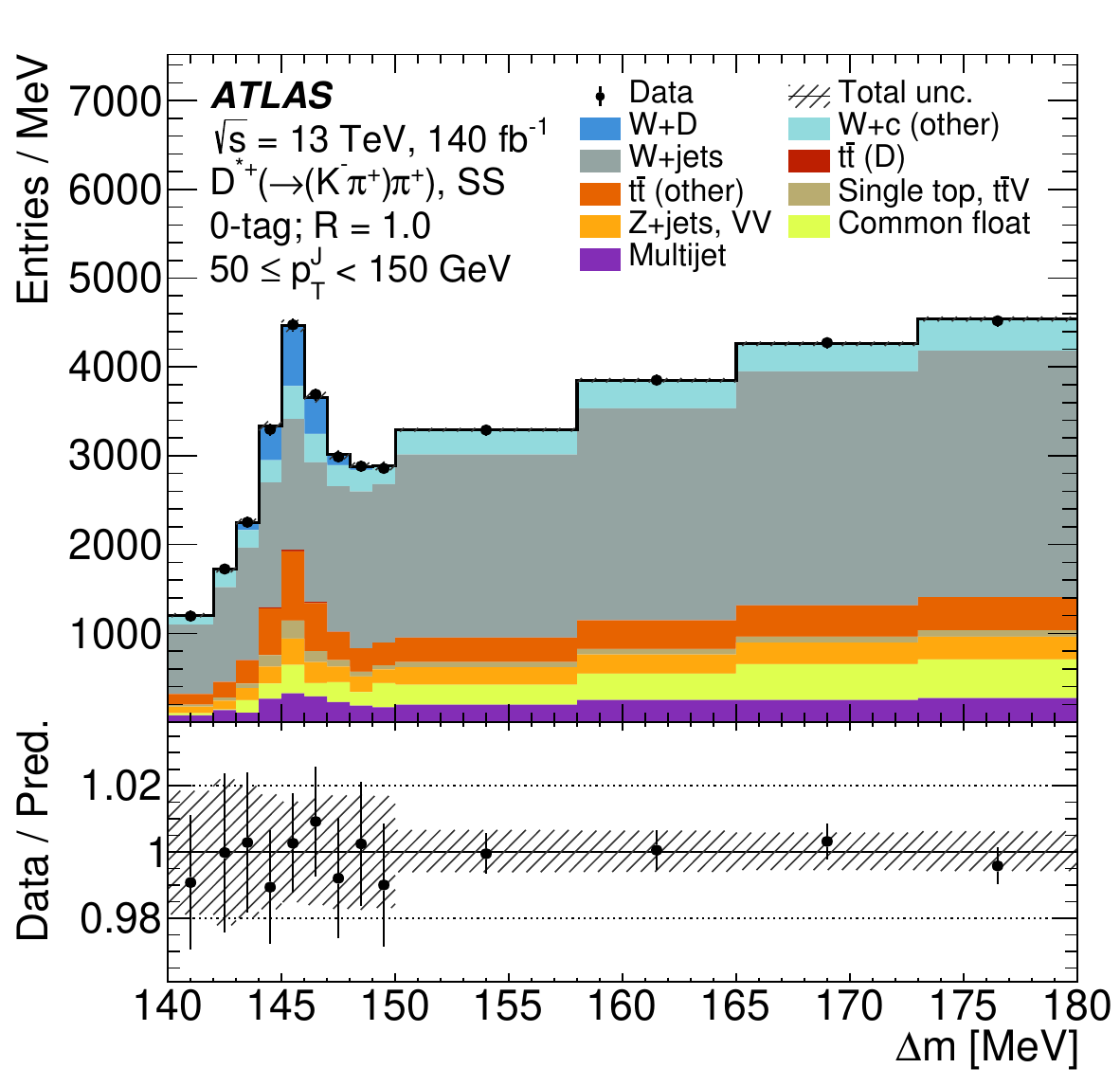}
}
\\
\subfloat[]{
\includegraphics[width=0.24\textwidth]{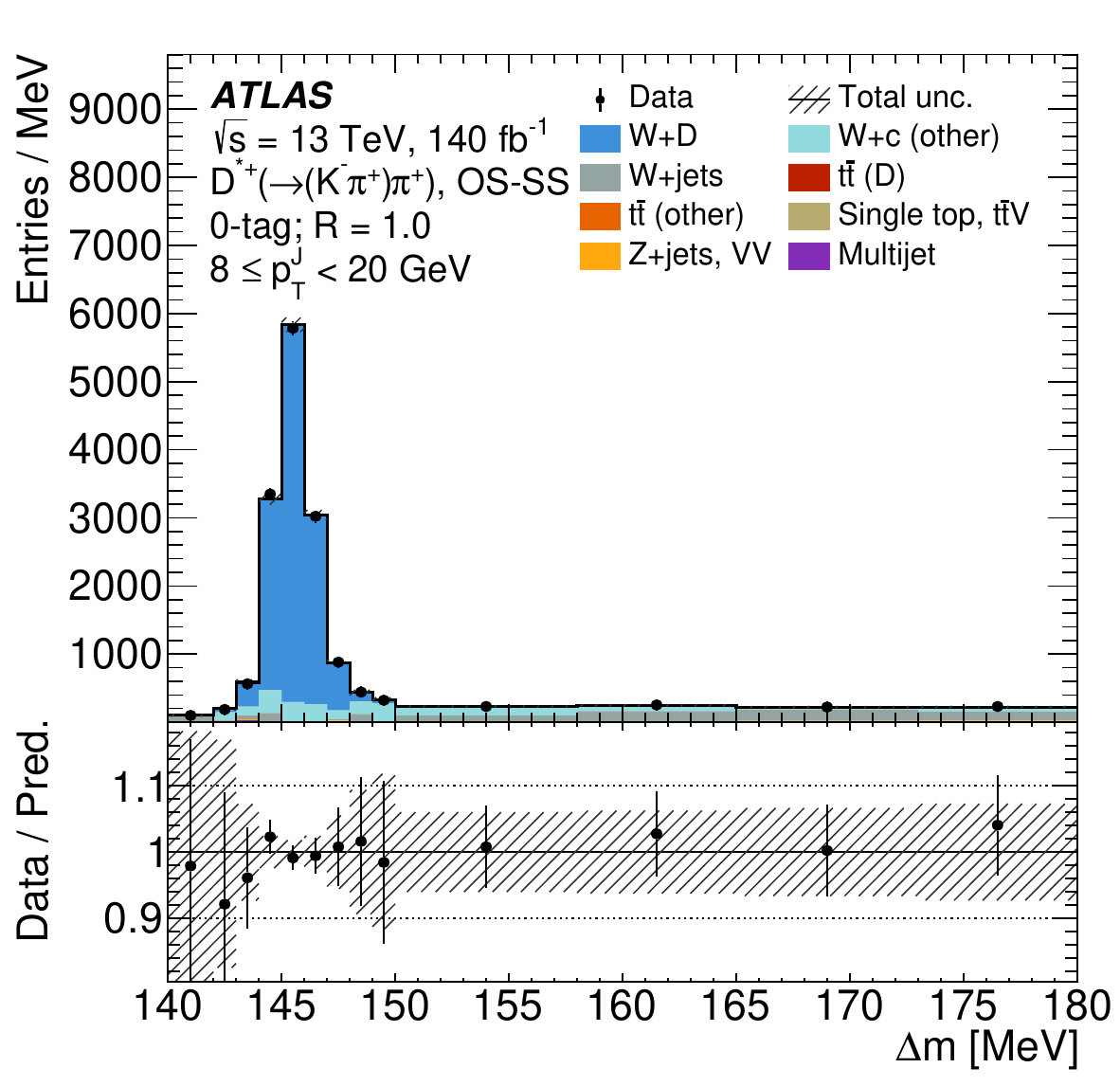}
}
\subfloat[]{
\includegraphics[width=0.24\textwidth]{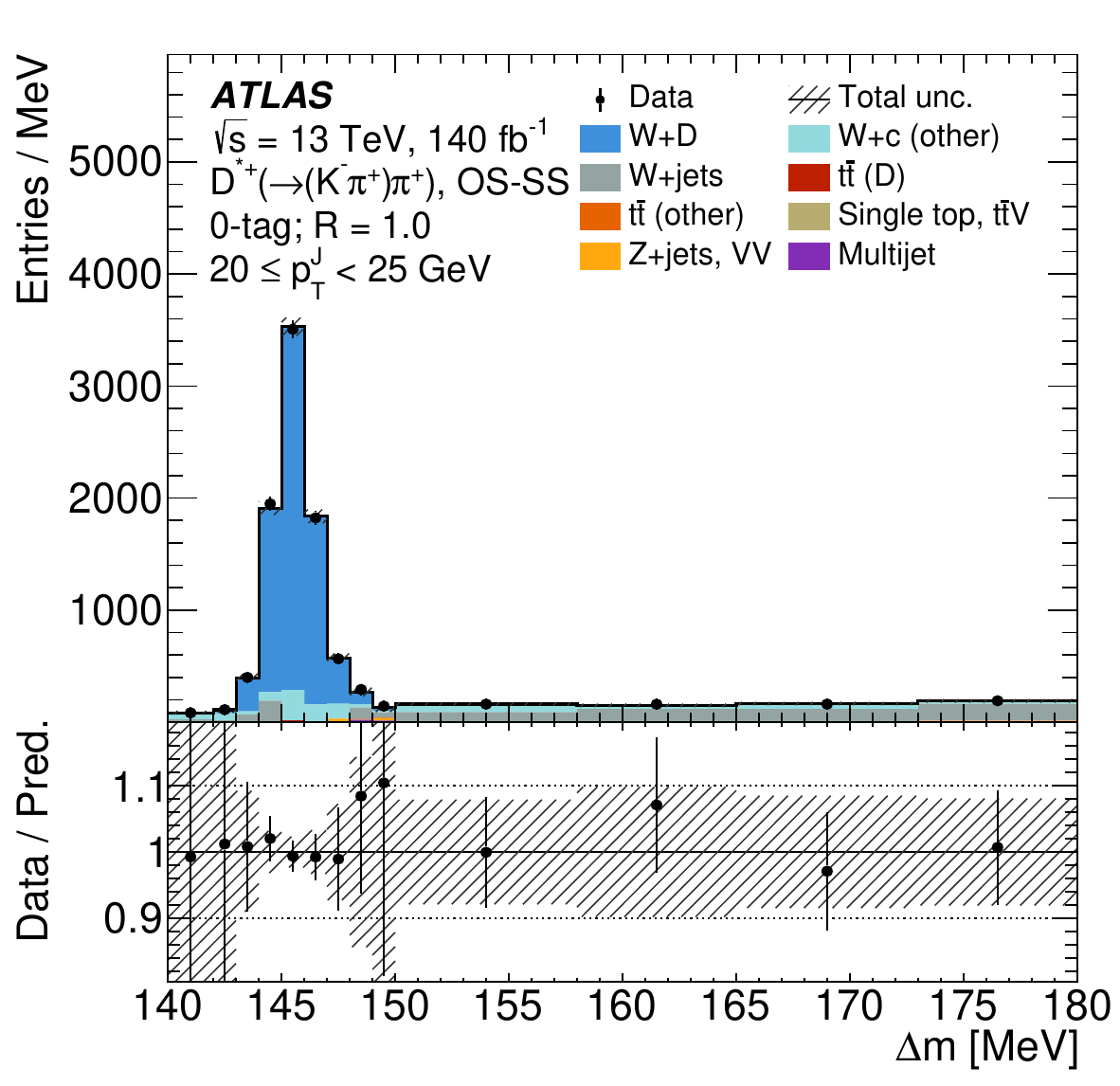}
}
\subfloat[]{
\includegraphics[width=0.24\textwidth]{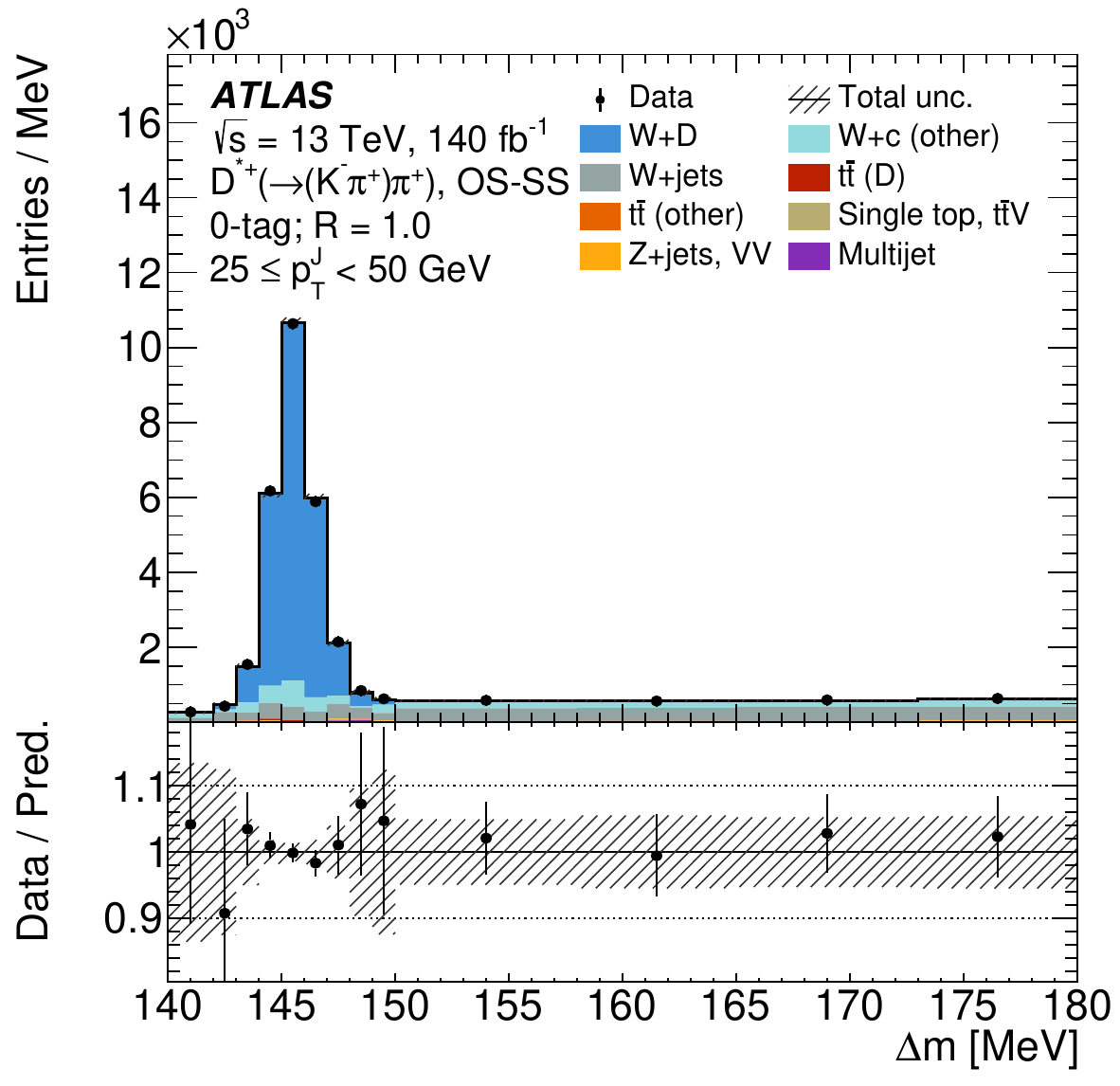}
}
\subfloat[]{
\includegraphics[width=0.24\textwidth]{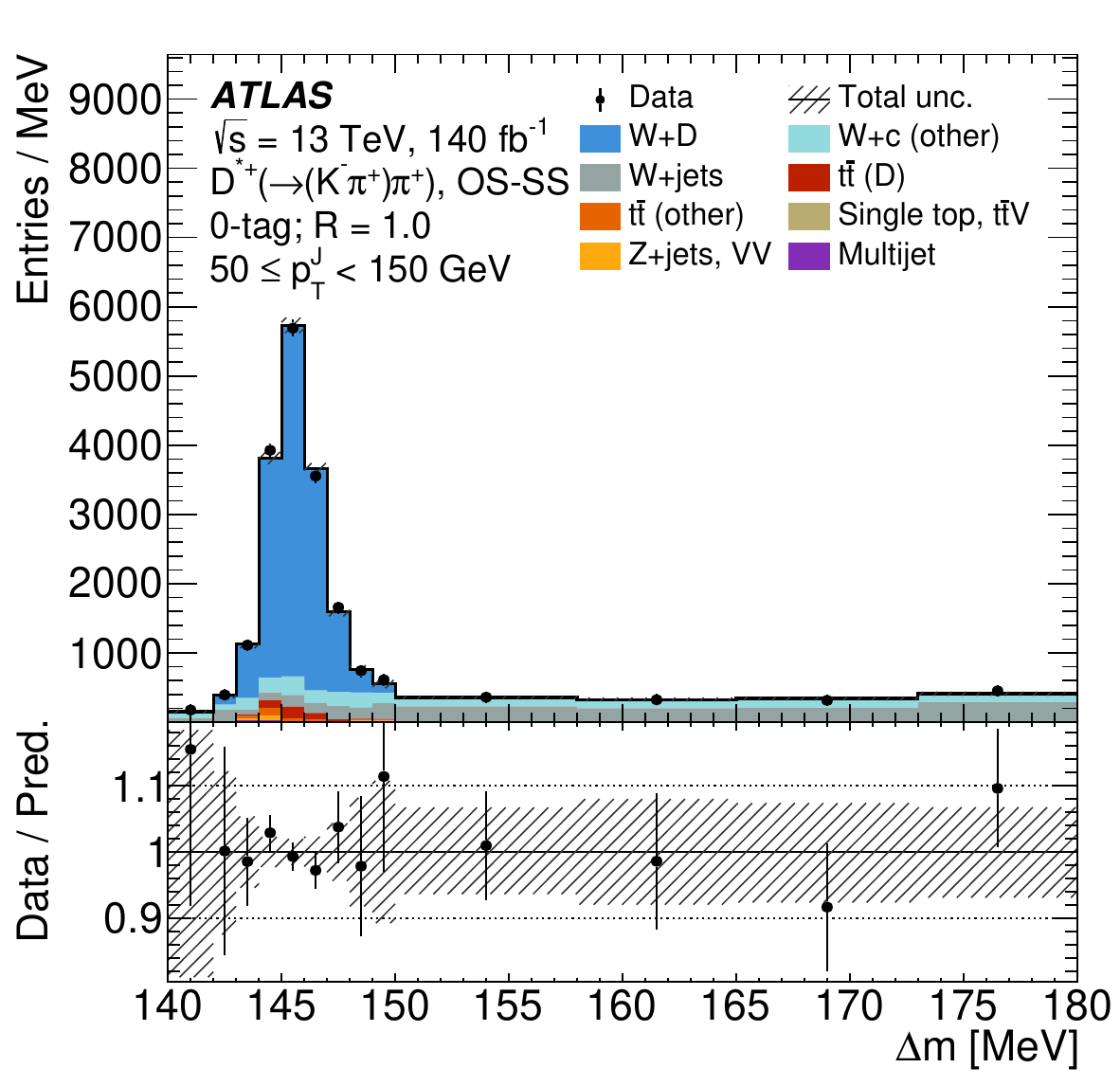}
}
\caption{Post-fit signal and background predictions (filled histograms) compared with data (black points) for the \DstarPlus mass difference \mdiff
for candidates associated with $R=1.0$ \trackjets
in the 0-tag region.
The top (middle) row shows the OS (SS) distribution obtained from the likelihood fit.
The bottom row shows the OS--SS distributions derived from the OS and SS fits.
Each column presents a different \ptJ interval:
$8 \le \ptJ<20$~\GeV (first column), $20\le \ptJ < 25$~\GeV (second column),
$25\le \ptJ < 50$~\GeV (third column) and $50\le \ptJ < 150$~\GeV (fourth column).
The error bars on the data show the statistical uncertainty; the hatched bands show the combined statistical and systematic uncertainty of the post-fit prediction.
The bins have different widths, and the entries are divided by the bin width in \MeV.
The stacked components are defined in \Sect{\ref{sec:massFit:signalAndBackgroundModeling}}.
}
\label{fig:mass_fit_dstar_R10:mass_fit}
\end{figure}

\begin{figure}[ptbh]
\centering
\subfloat[]{
\includegraphics[width=0.24\textwidth]{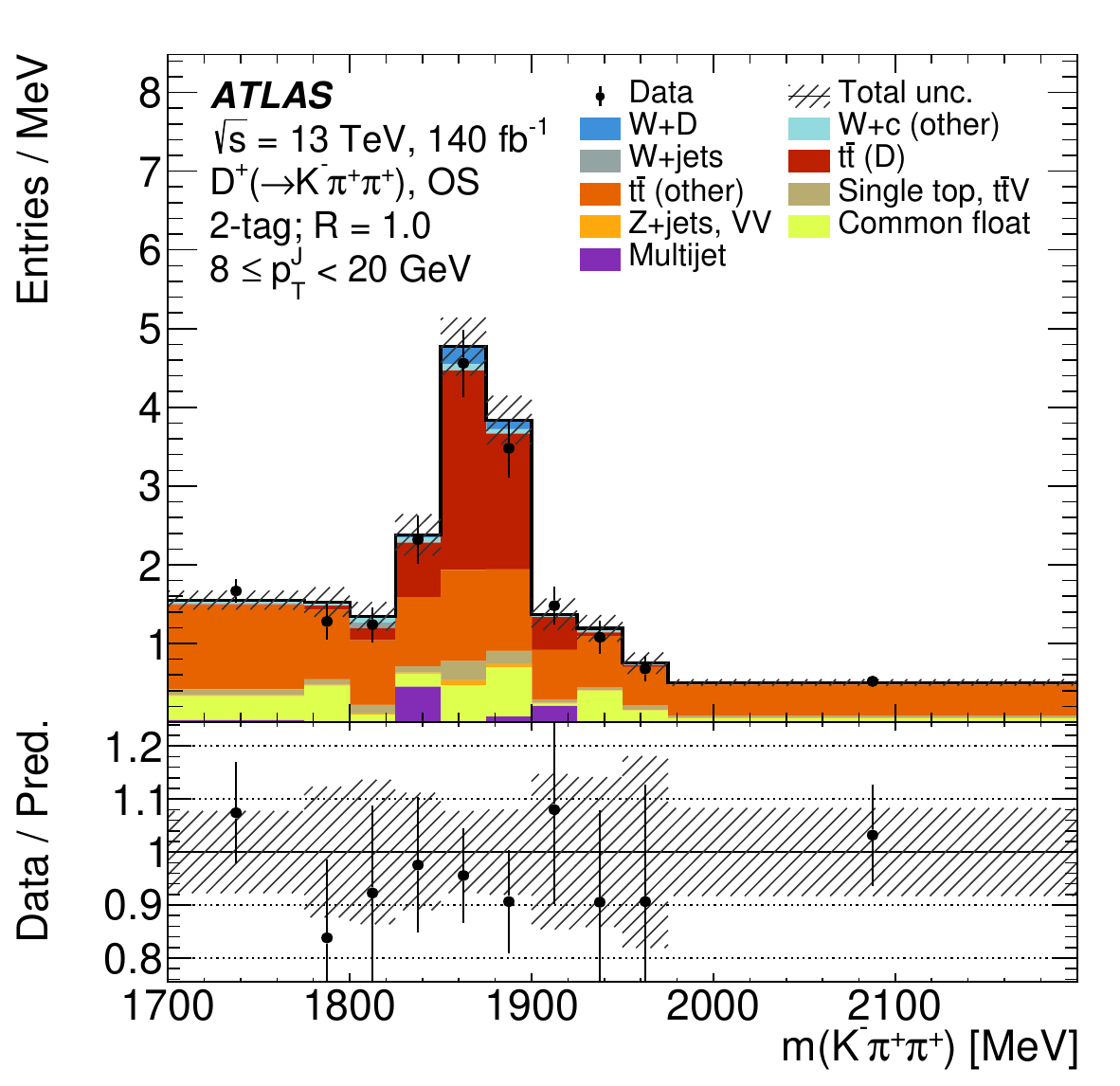}
}
\subfloat[]{
\includegraphics[width=0.24\textwidth]{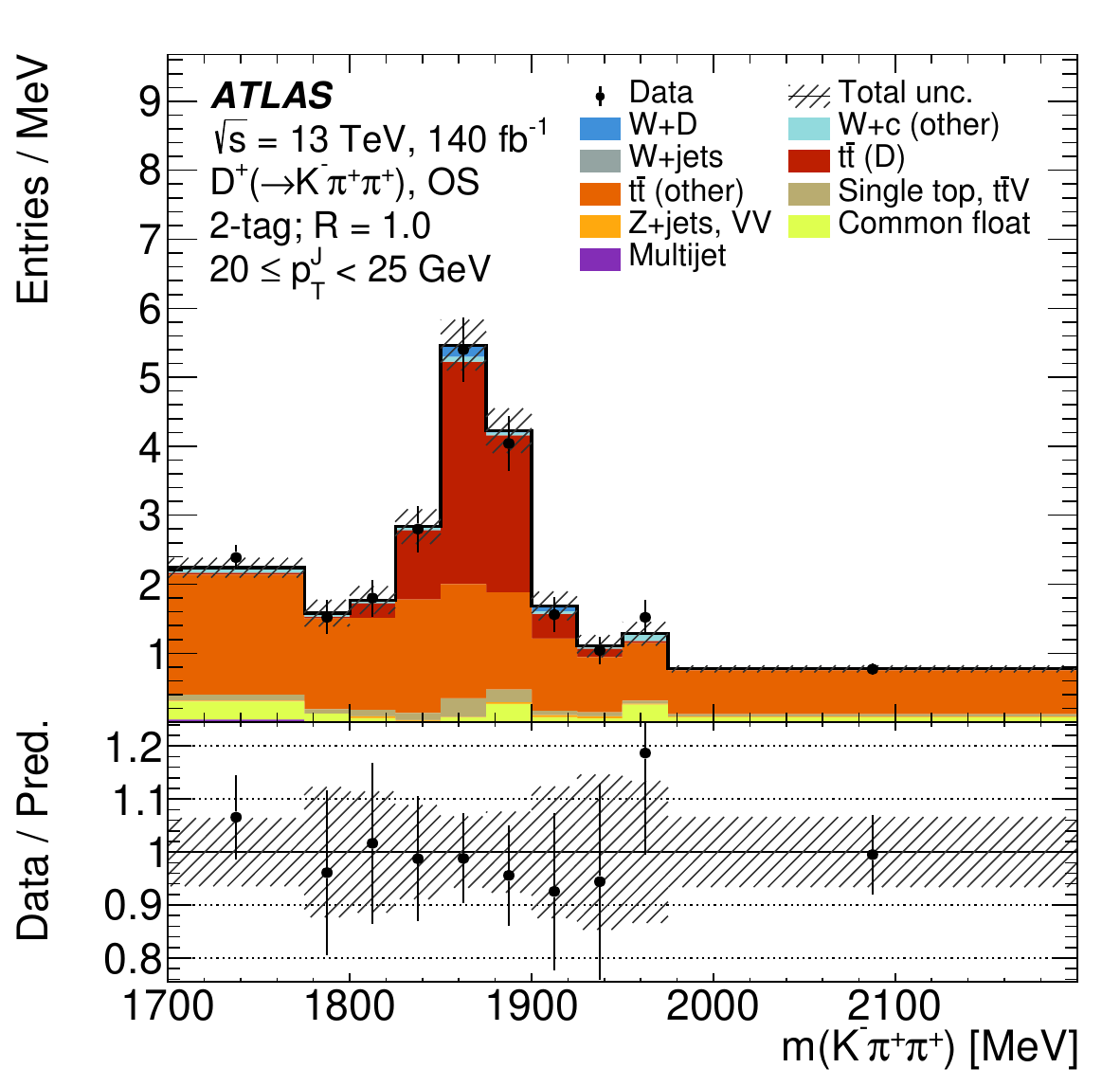}
}
\subfloat[]{
\includegraphics[width=0.24\textwidth]{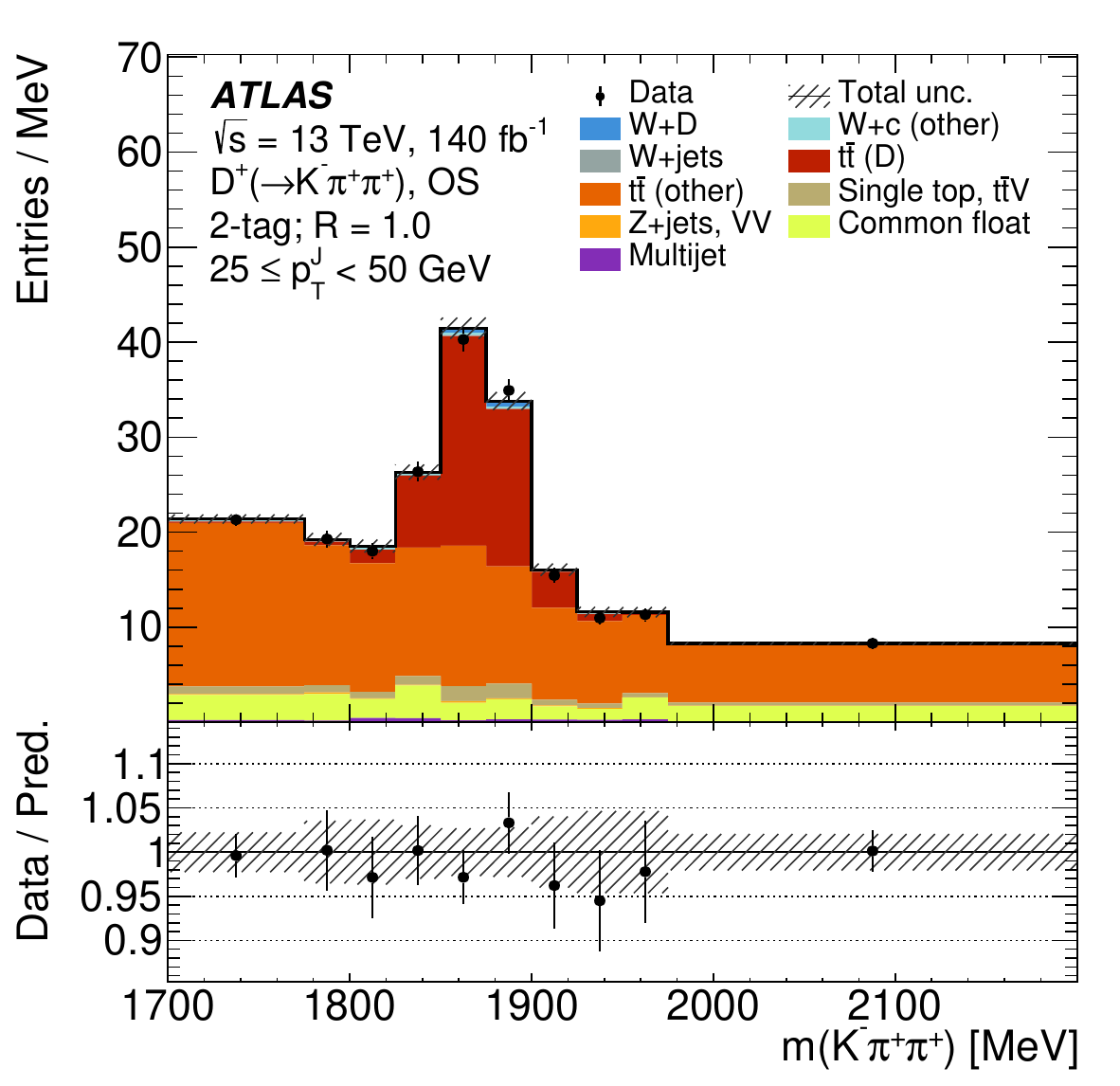}
}
\subfloat[]{
\includegraphics[width=0.24\textwidth]{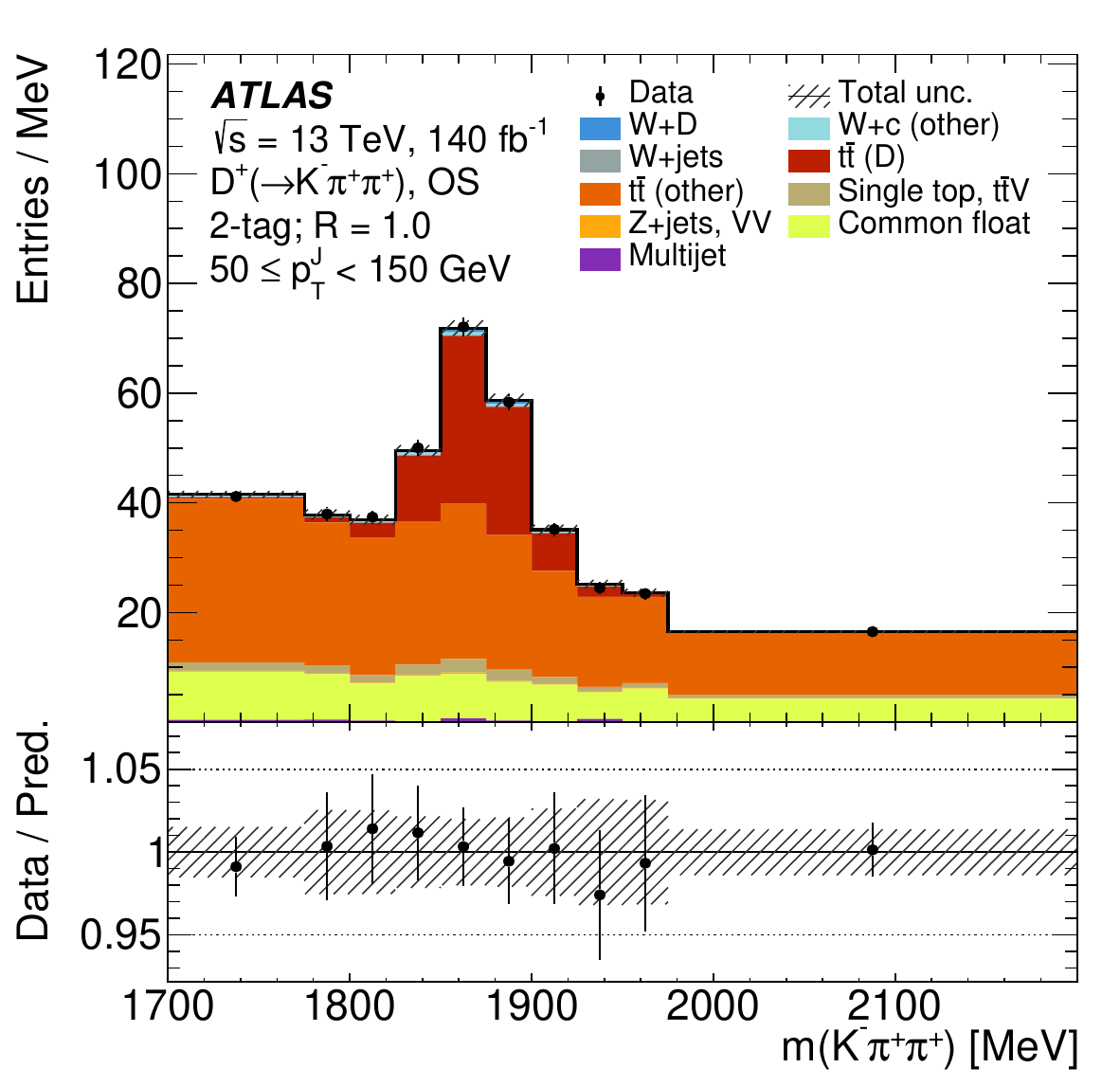}
}
\\
\subfloat[]{
\includegraphics[width=0.24\textwidth]{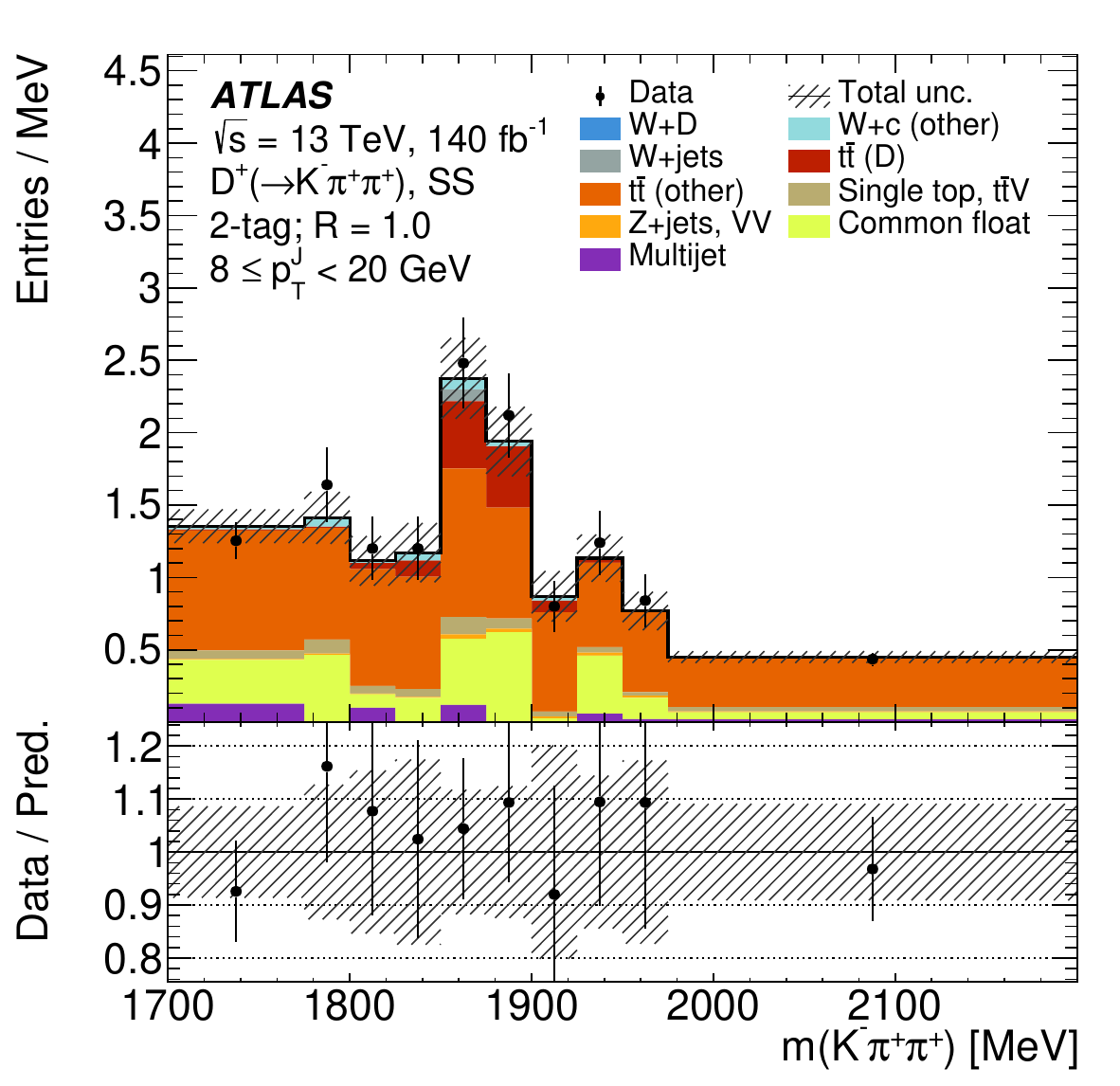}
}
\subfloat[]{
\includegraphics[width=0.24\textwidth]{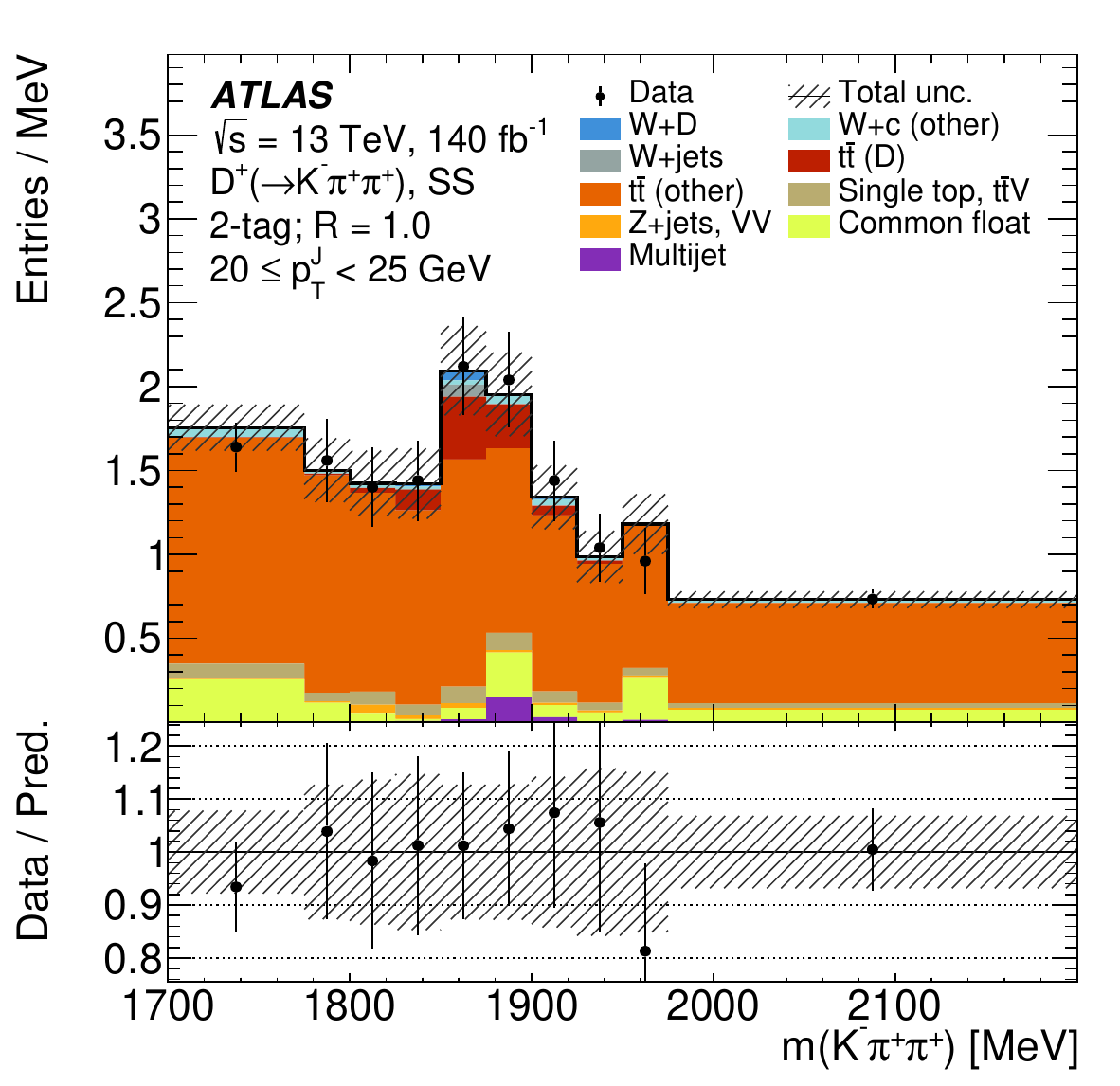}
}
\subfloat[]{
\includegraphics[width=0.24\textwidth]{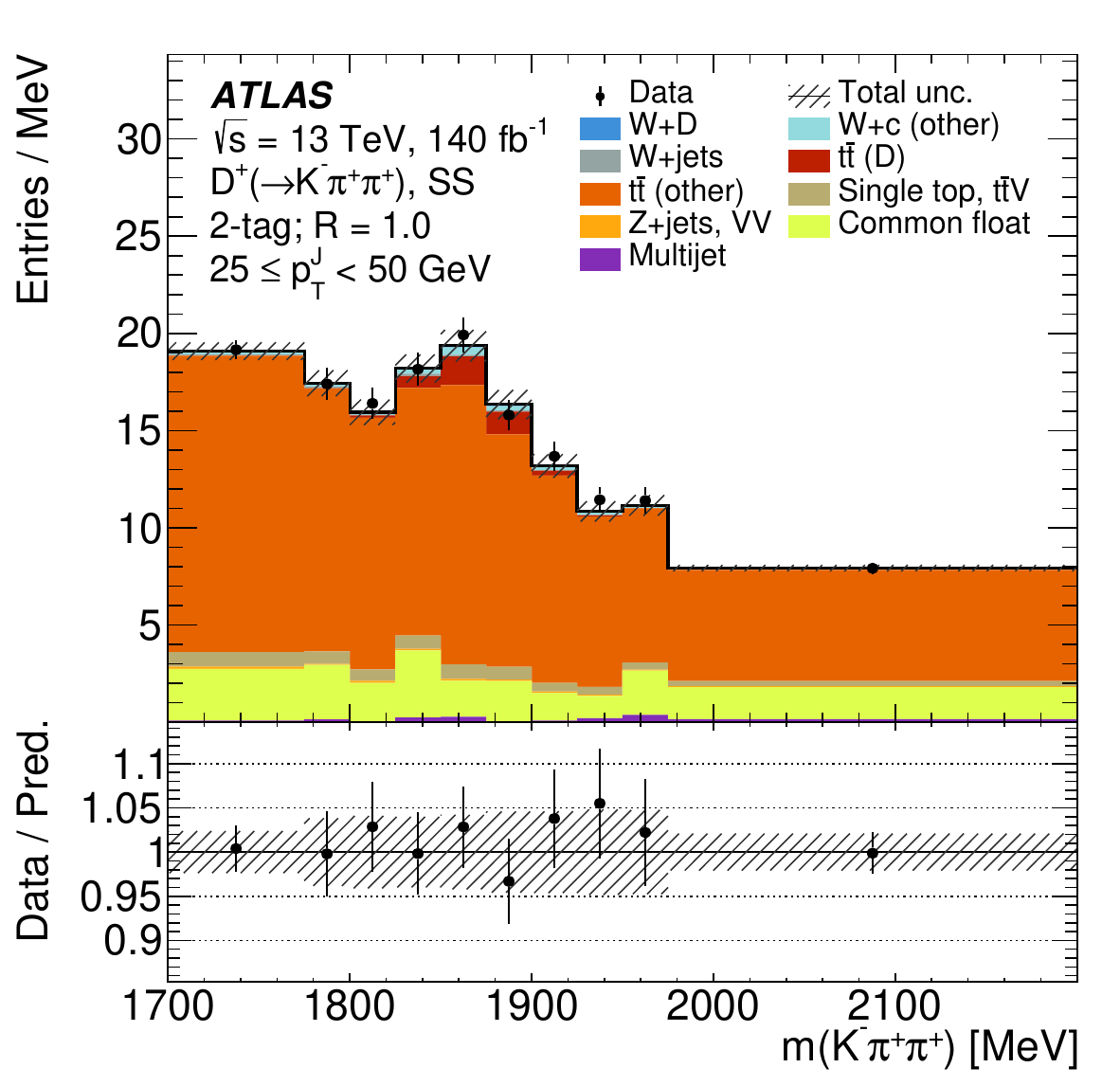}
}
\subfloat[]{
\includegraphics[width=0.24\textwidth]{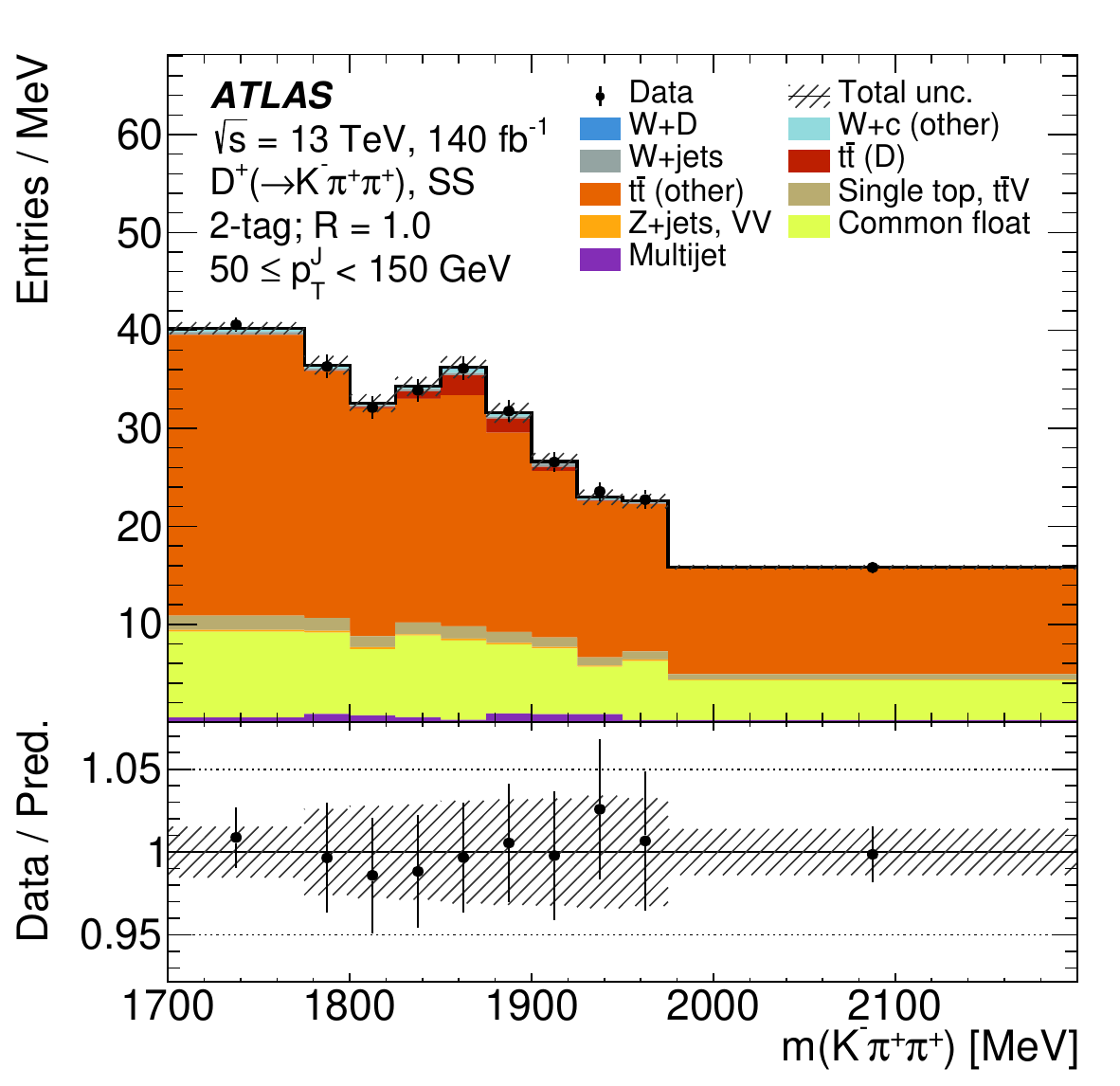}
}
\\
\subfloat[]{
\includegraphics[width=0.24\textwidth]{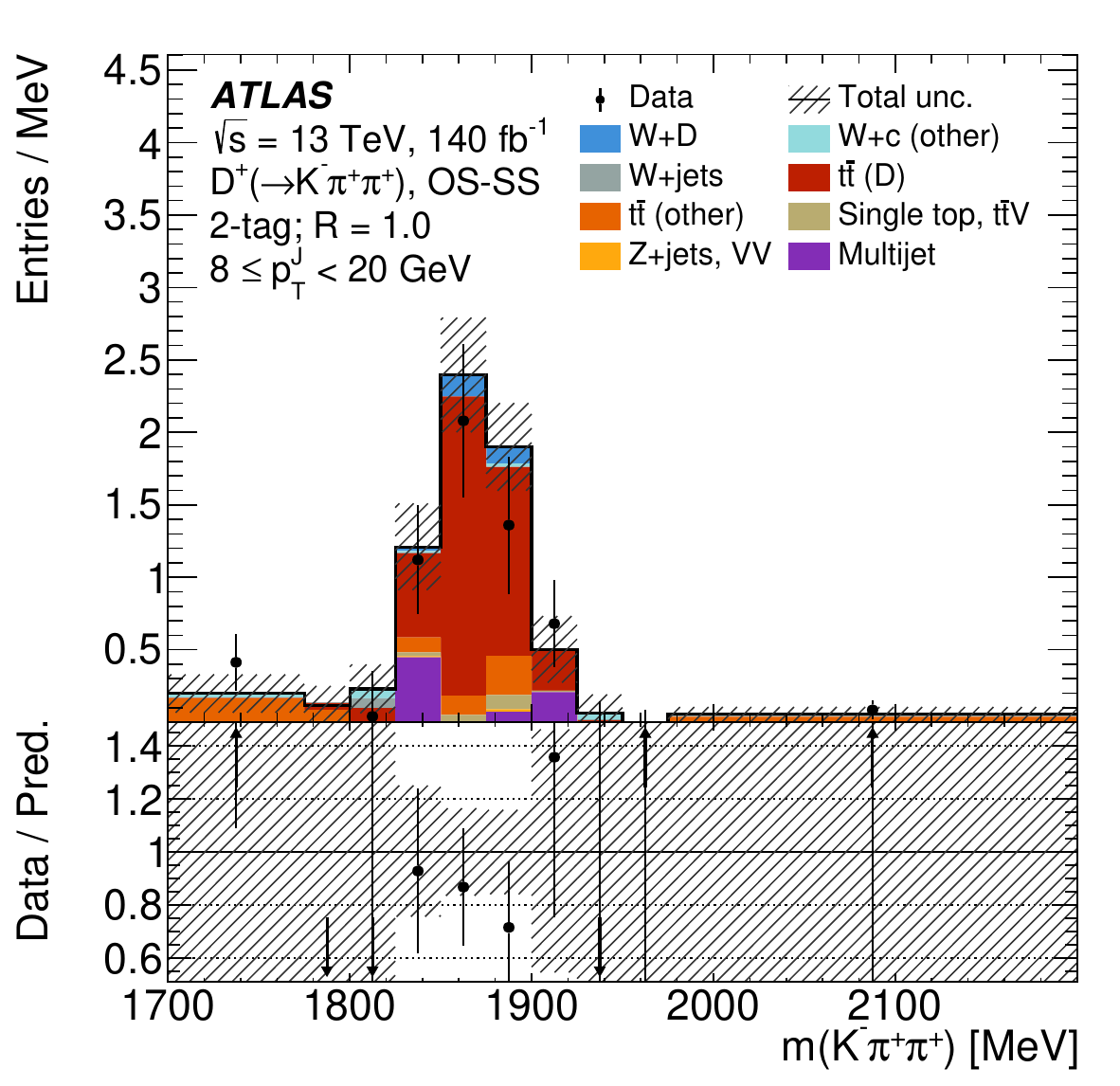}
}
\subfloat[]{
\includegraphics[width=0.24\textwidth]{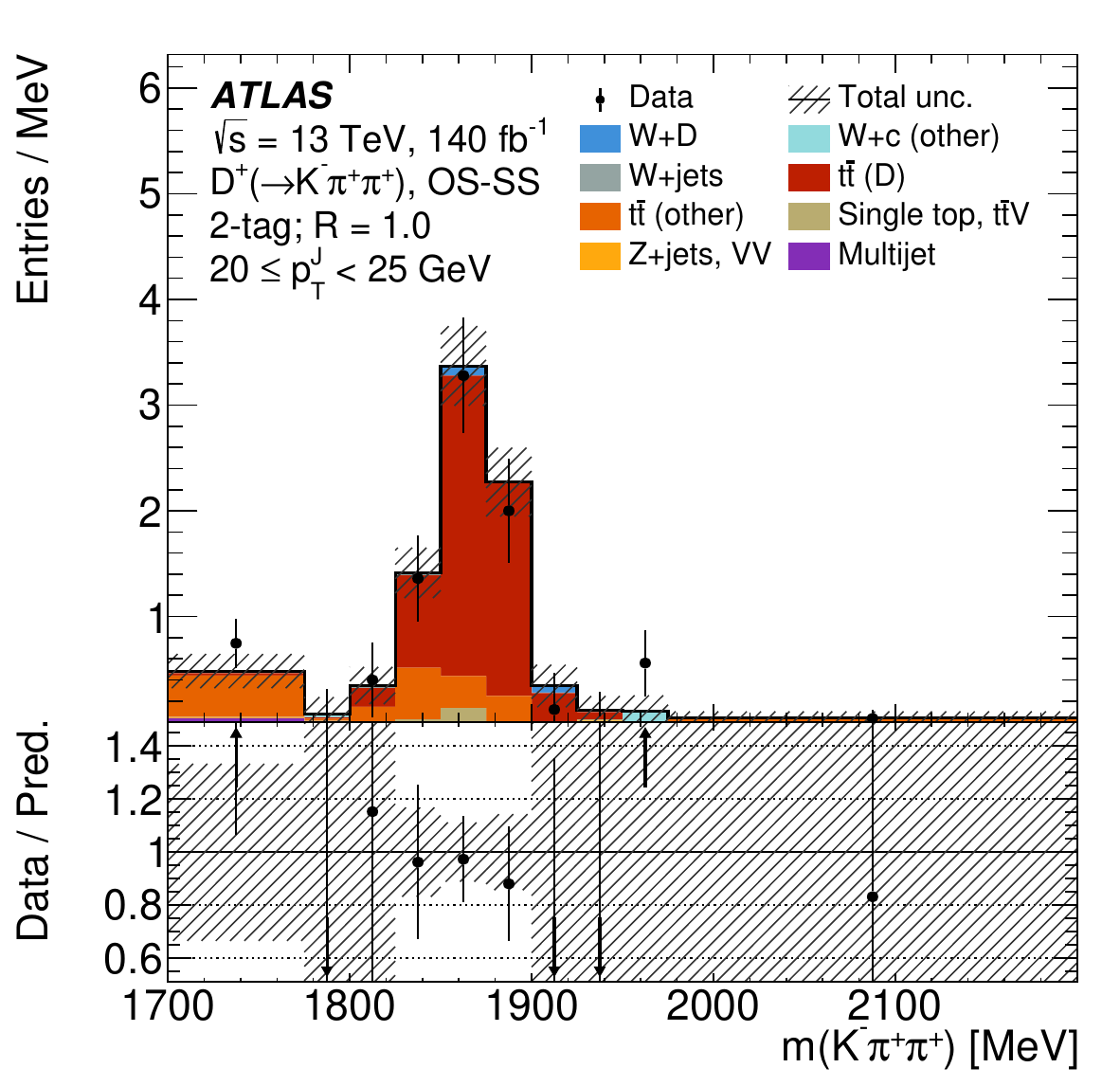}
}
\subfloat[]{
\includegraphics[width=0.24\textwidth]{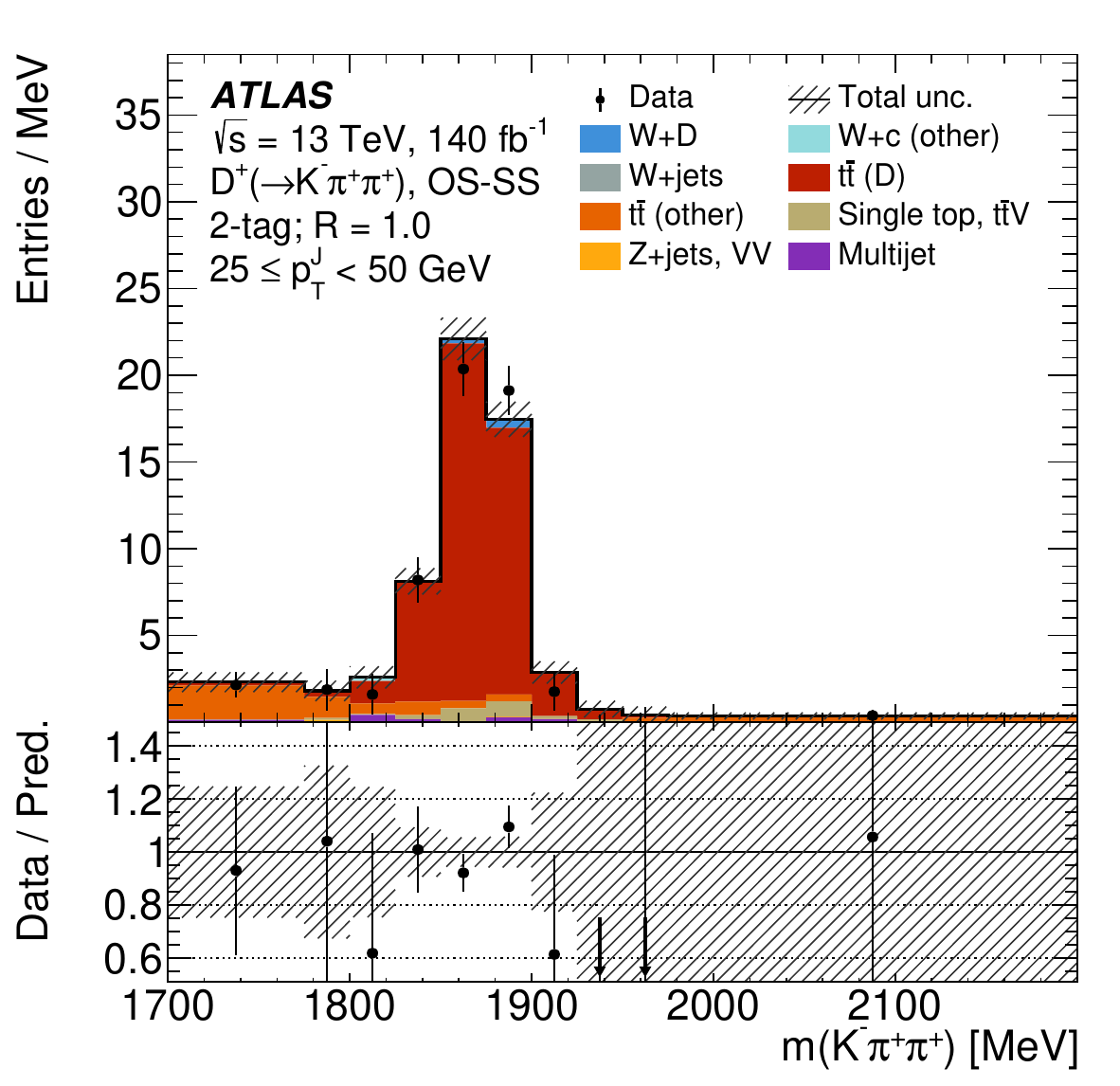}
}
\subfloat[]{
\includegraphics[width=0.24\textwidth]{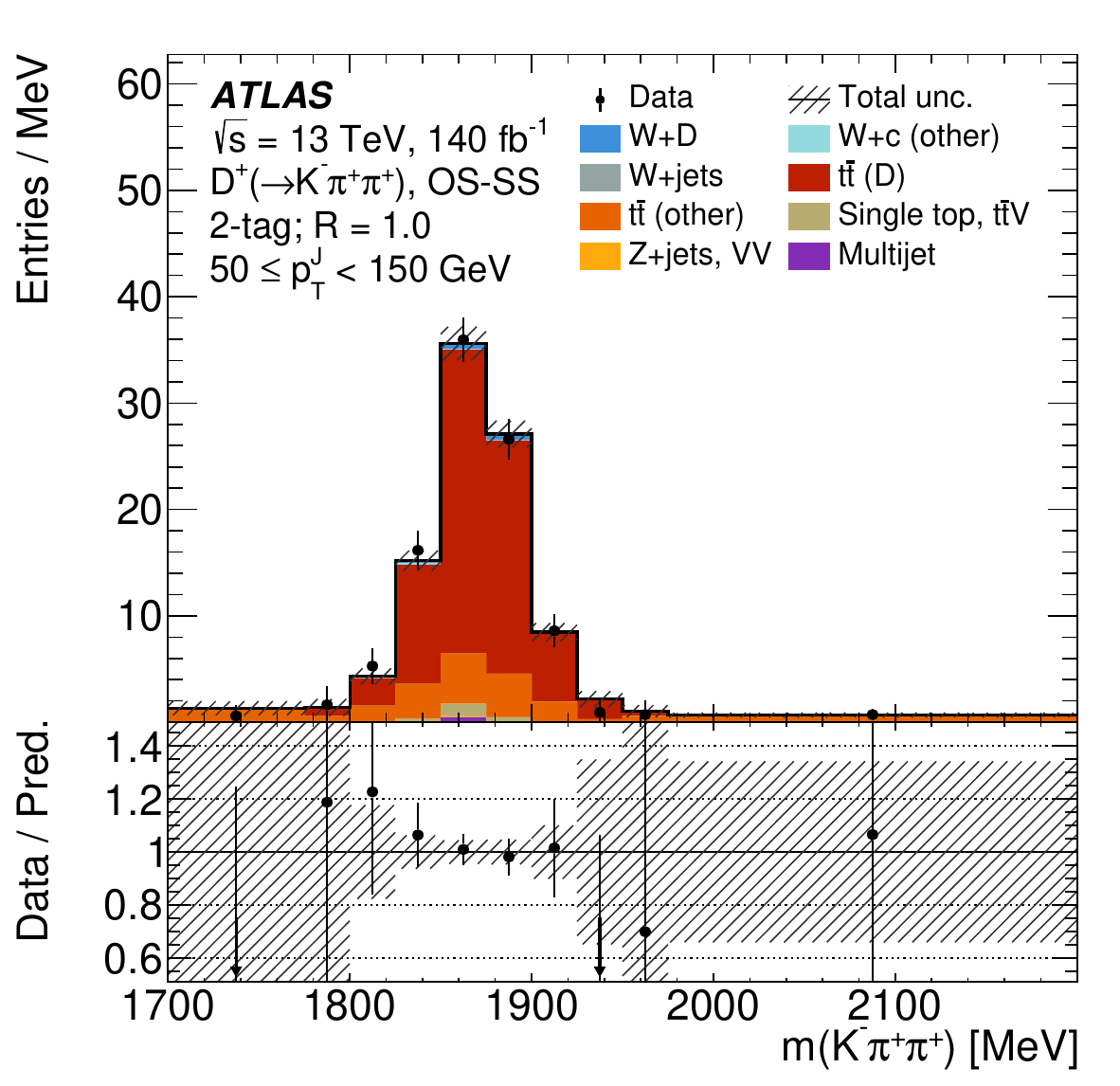}
}
\caption{Post-fit signal and background predictions (filled histograms) compared with data (black points) for the \Dplus invariant mass
for candidates associated with $R=1.0$ \trackjets
in the $\geq 2$-tag region.
The top (middle) row shows the OS (SS) distribution obtained from the likelihood fit.
The bottom row shows the OS--SS distributions derived from the OS and SS fits.
Each column presents a different \ptJ interval:
$8 \le \ptJ<20$~\GeV (first column), $20\le \ptJ < 25$~\GeV (second column),
$25\le \ptJ < 50$~\GeV (third column) and $50\le \ptJ < 150$~\GeV (fourth column).
The error bars on the data show the statistical uncertainty; the hatched bands show the combined statistical and systematic uncertainty of the post-fit prediction.
The bins have different widths, and the entries are divided by the bin width in \MeV.
The stacked components are defined in \Sect{\ref{sec:massFit:signalAndBackgroundModeling}}.
Arrows in the ratio panels indicate data points outside the displayed range.
}
\label{fig:mass_fit_dplus_R10-2tagmass_fit}
\end{figure}

\begin{figure}[ptbh]
\centering
\subfloat[]{
\includegraphics[width=0.24\textwidth]{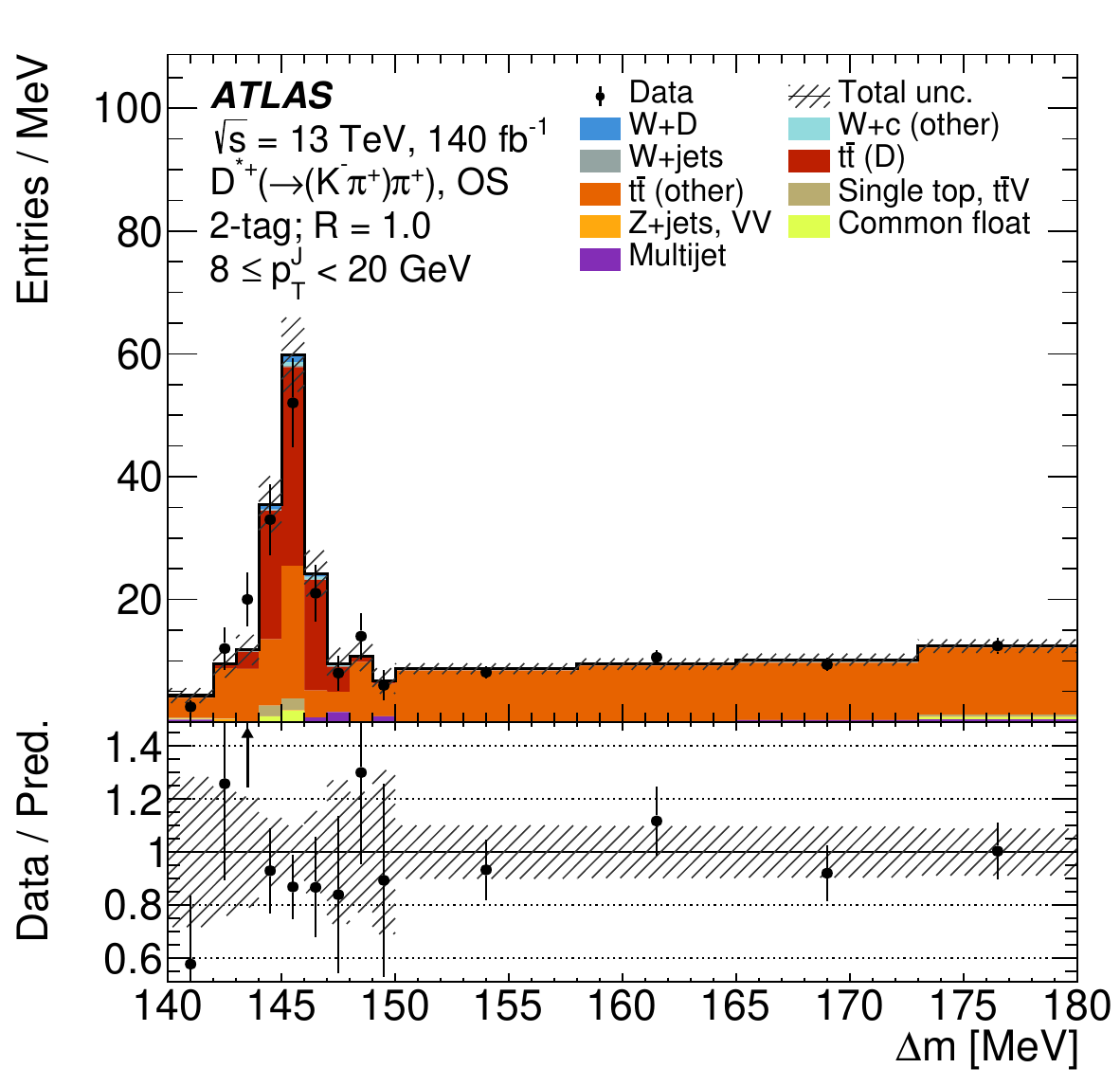}
}
\subfloat[]{
\includegraphics[width=0.24\textwidth]{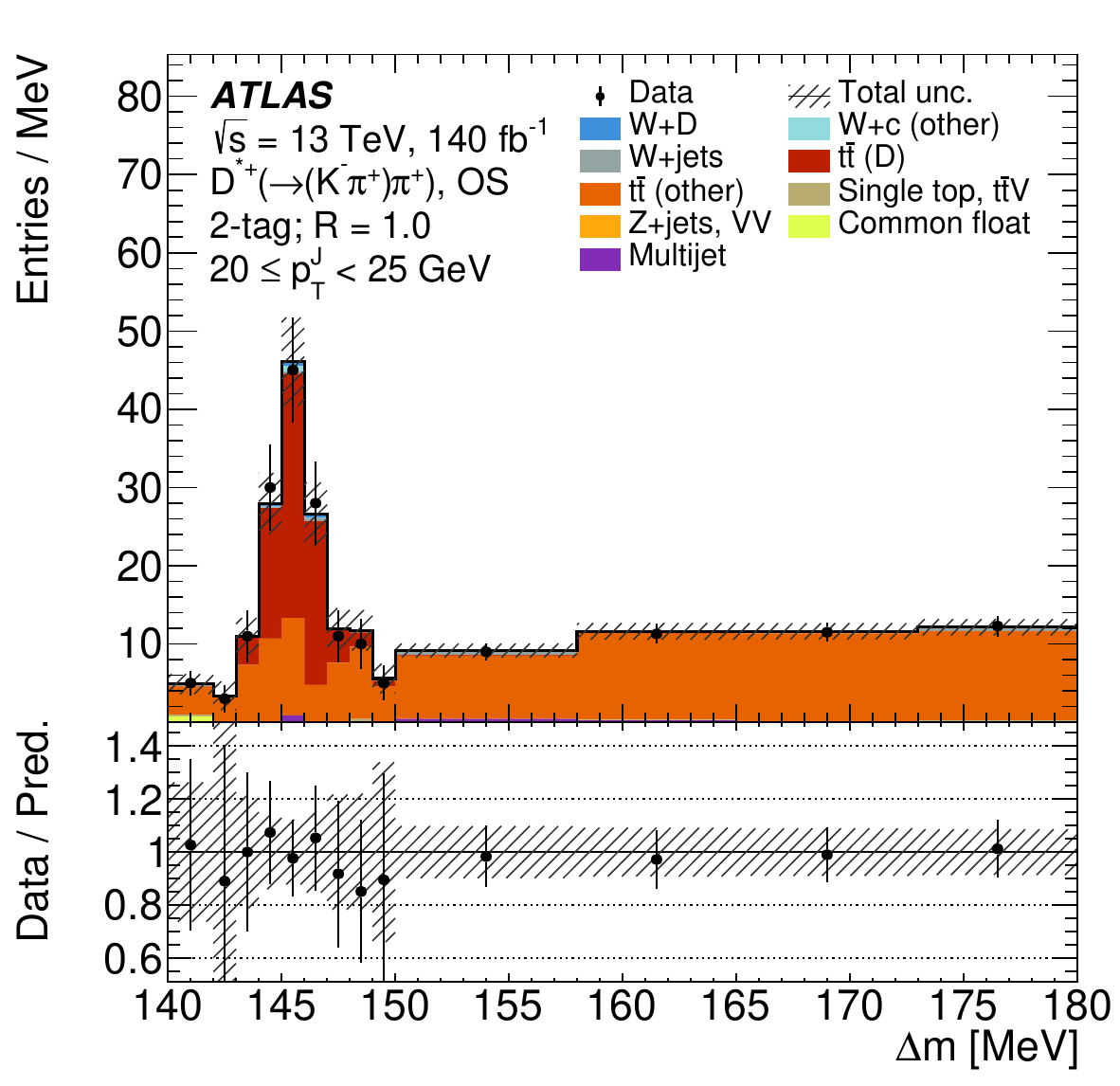}
}
\subfloat[]{
\includegraphics[width=0.24\textwidth]{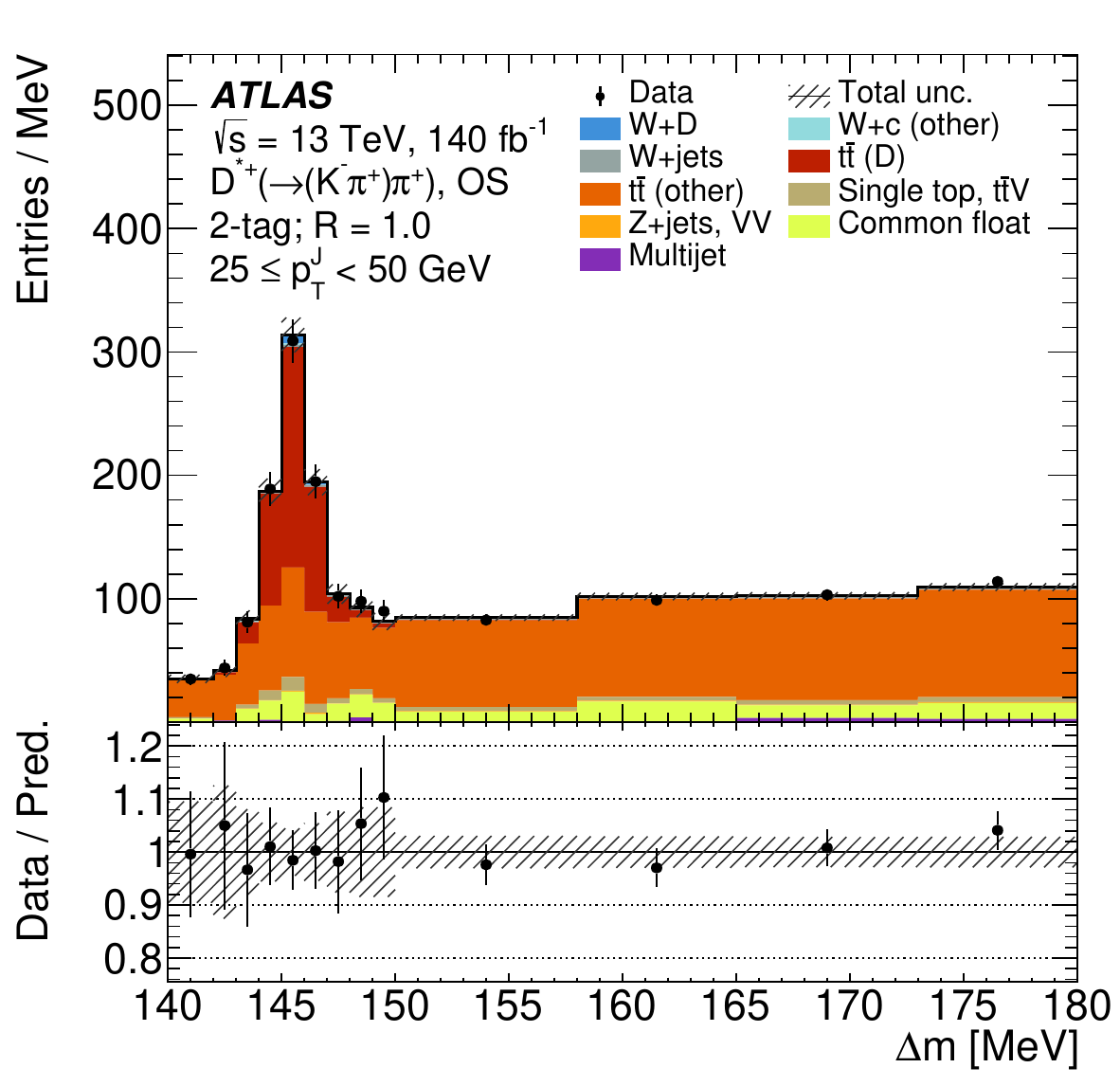}
}
\subfloat[]{
\includegraphics[width=0.24\textwidth]{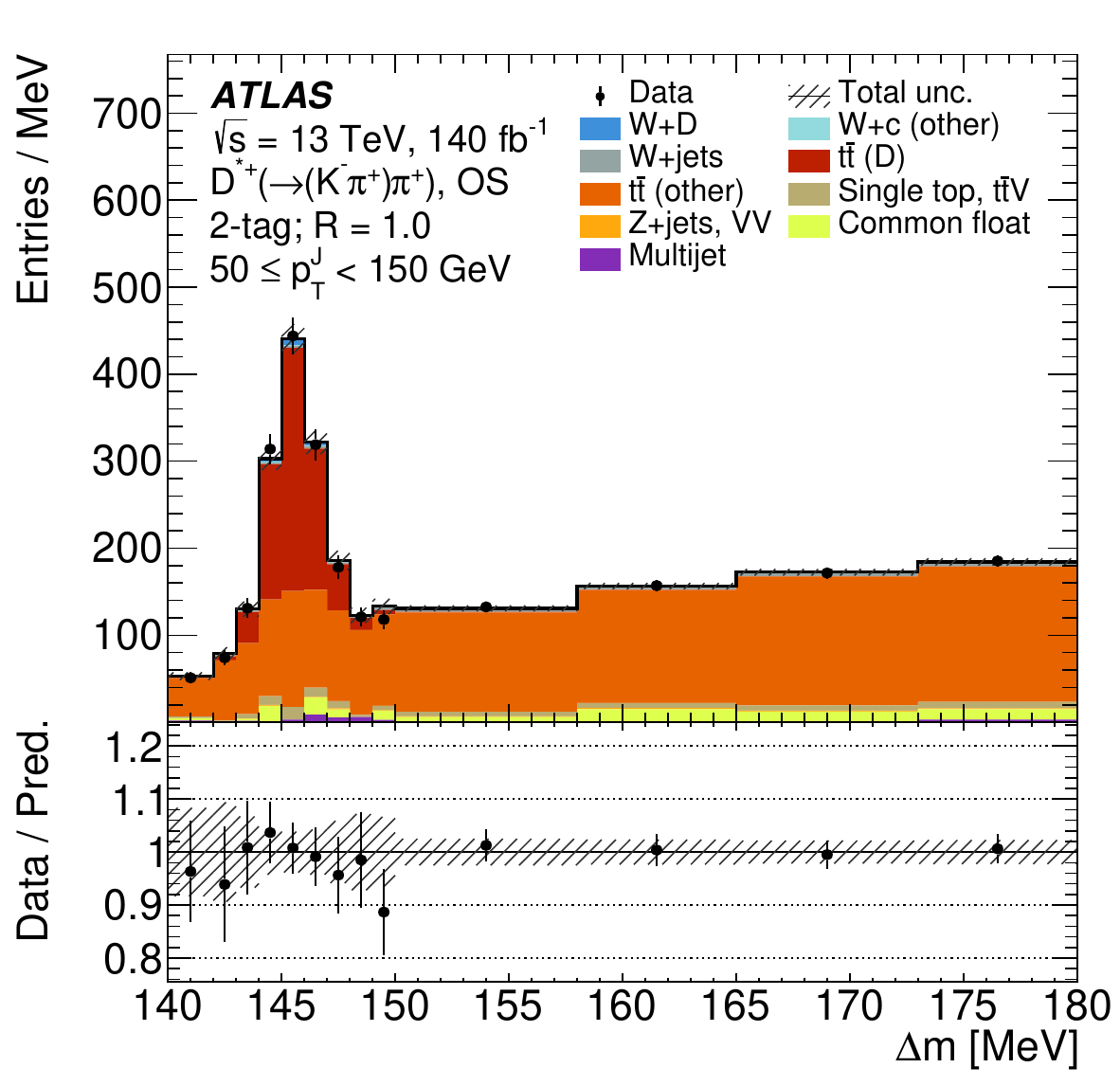}
}
\\
\subfloat[]{
\includegraphics[width=0.24\textwidth]{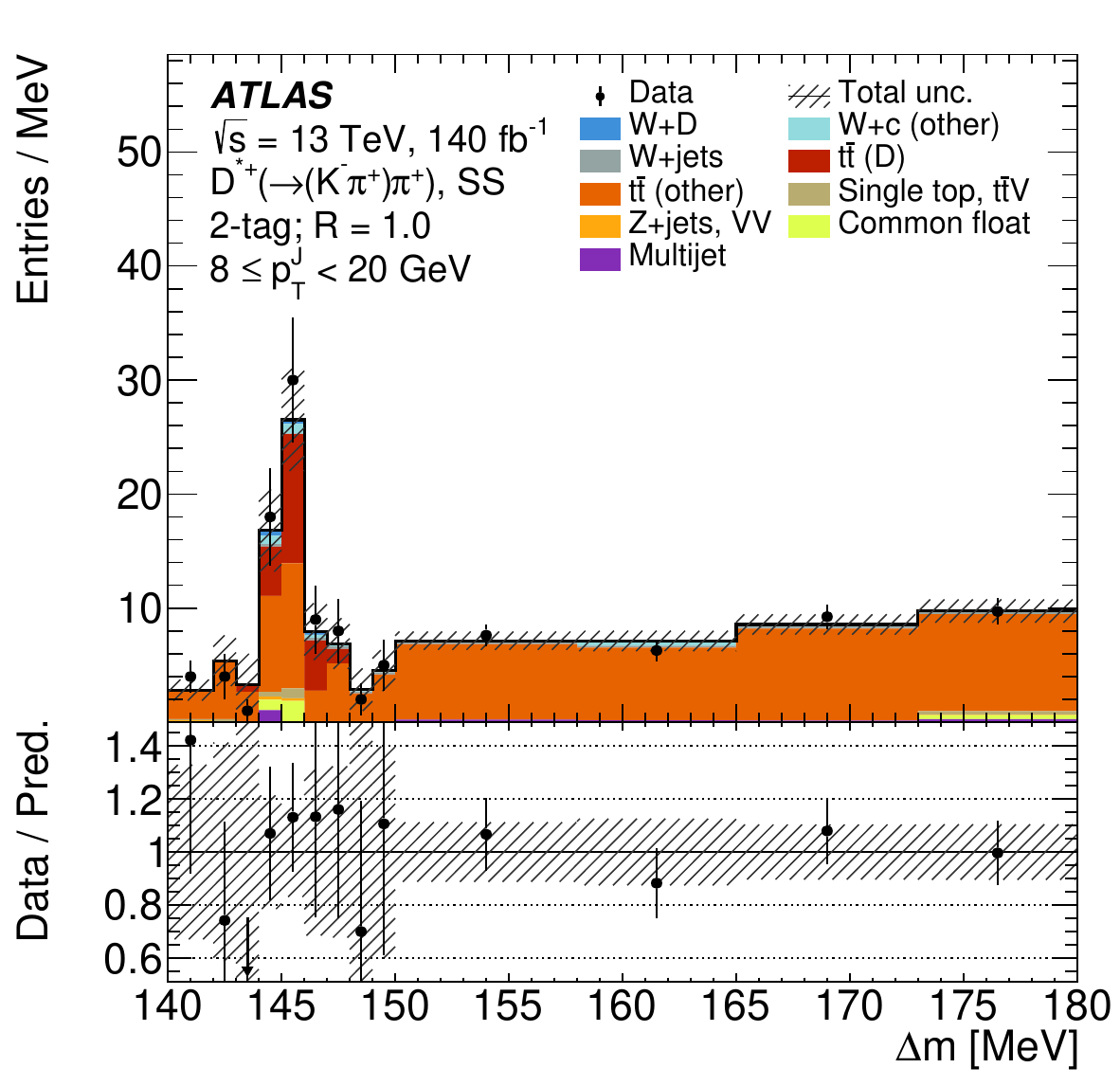}
}
\subfloat[]{
\includegraphics[width=0.24\textwidth]{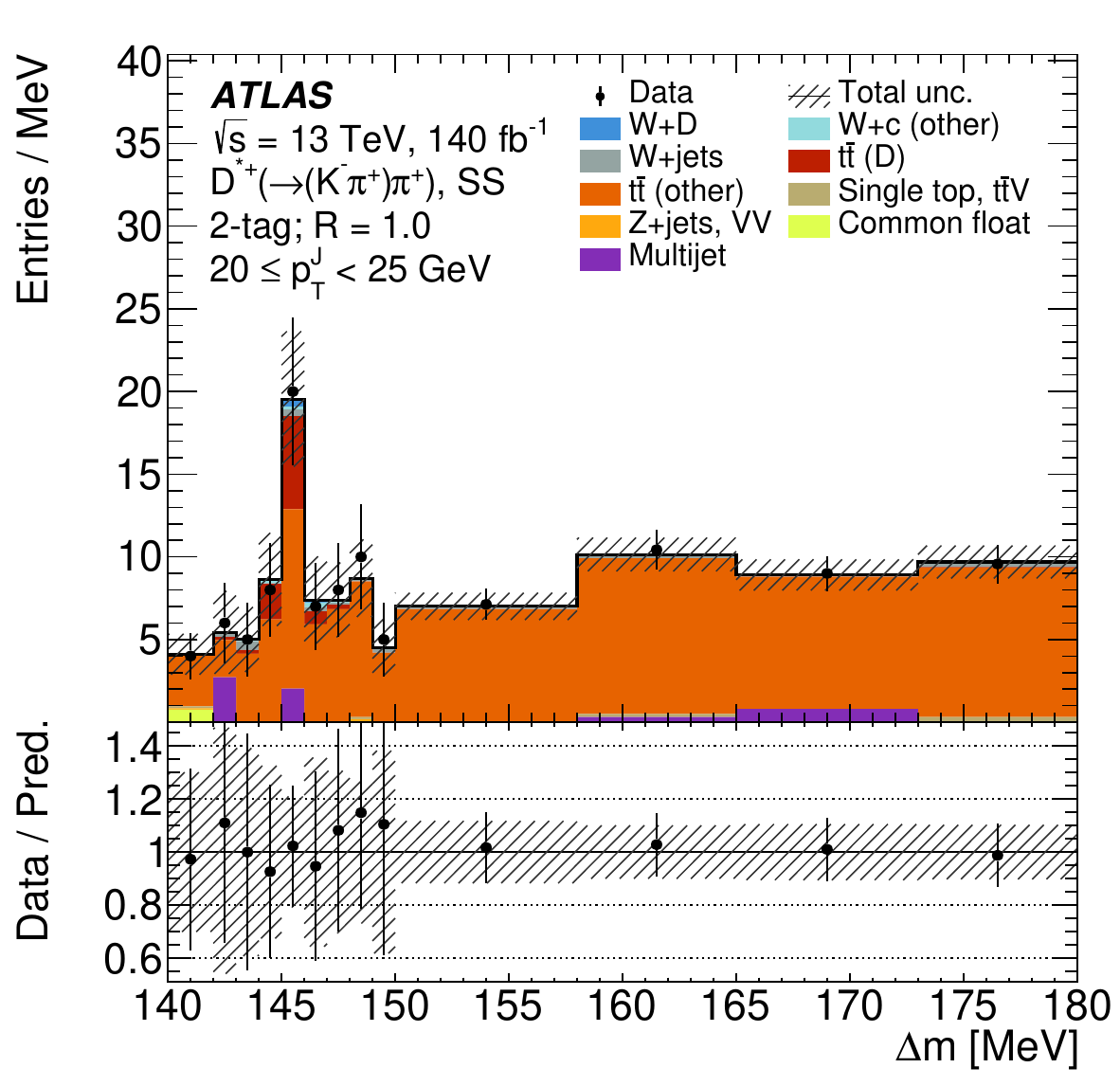}
}
\subfloat[]{
\includegraphics[width=0.24\textwidth]{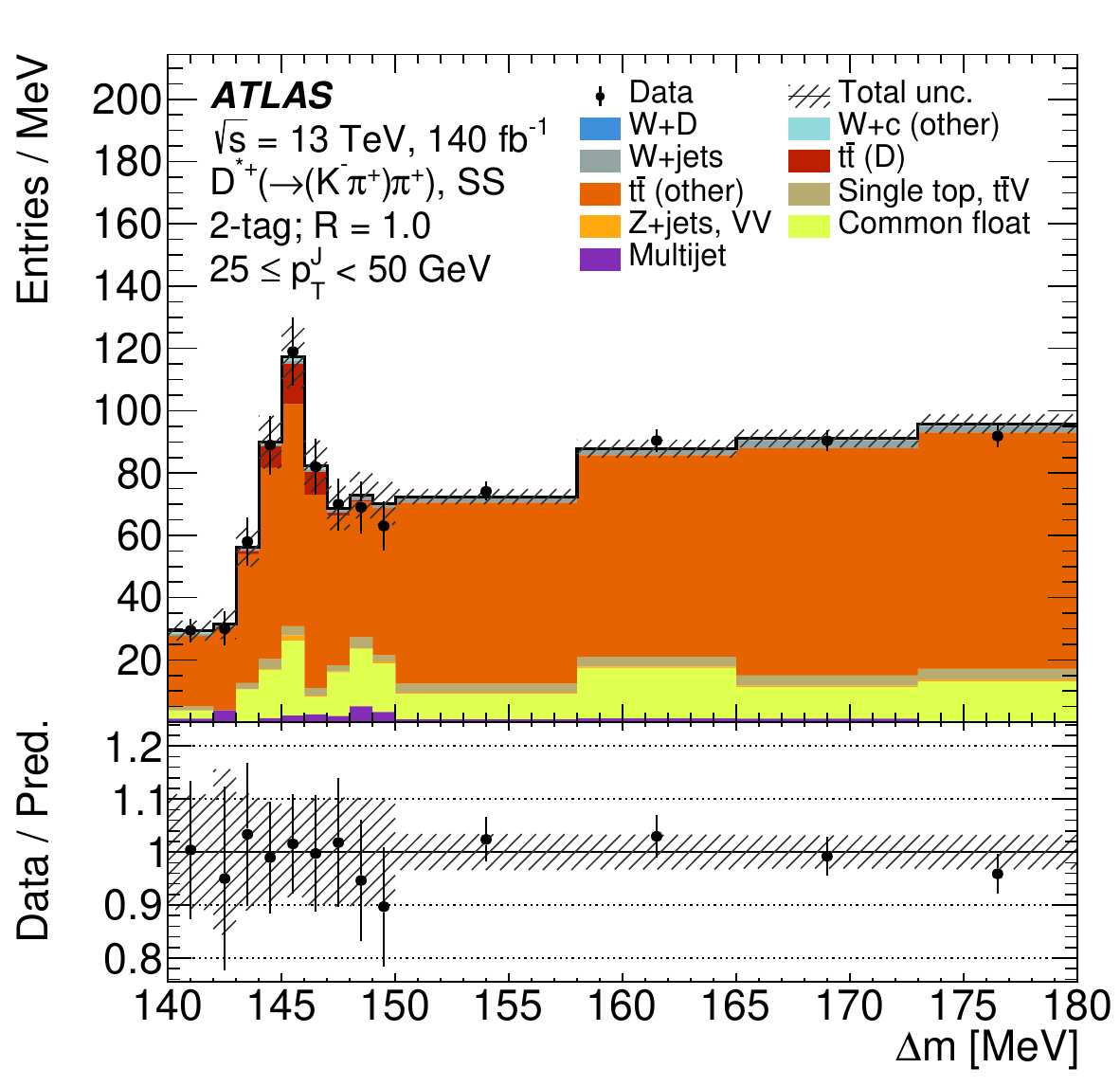}
}
\subfloat[]{
\includegraphics[width=0.24\textwidth]{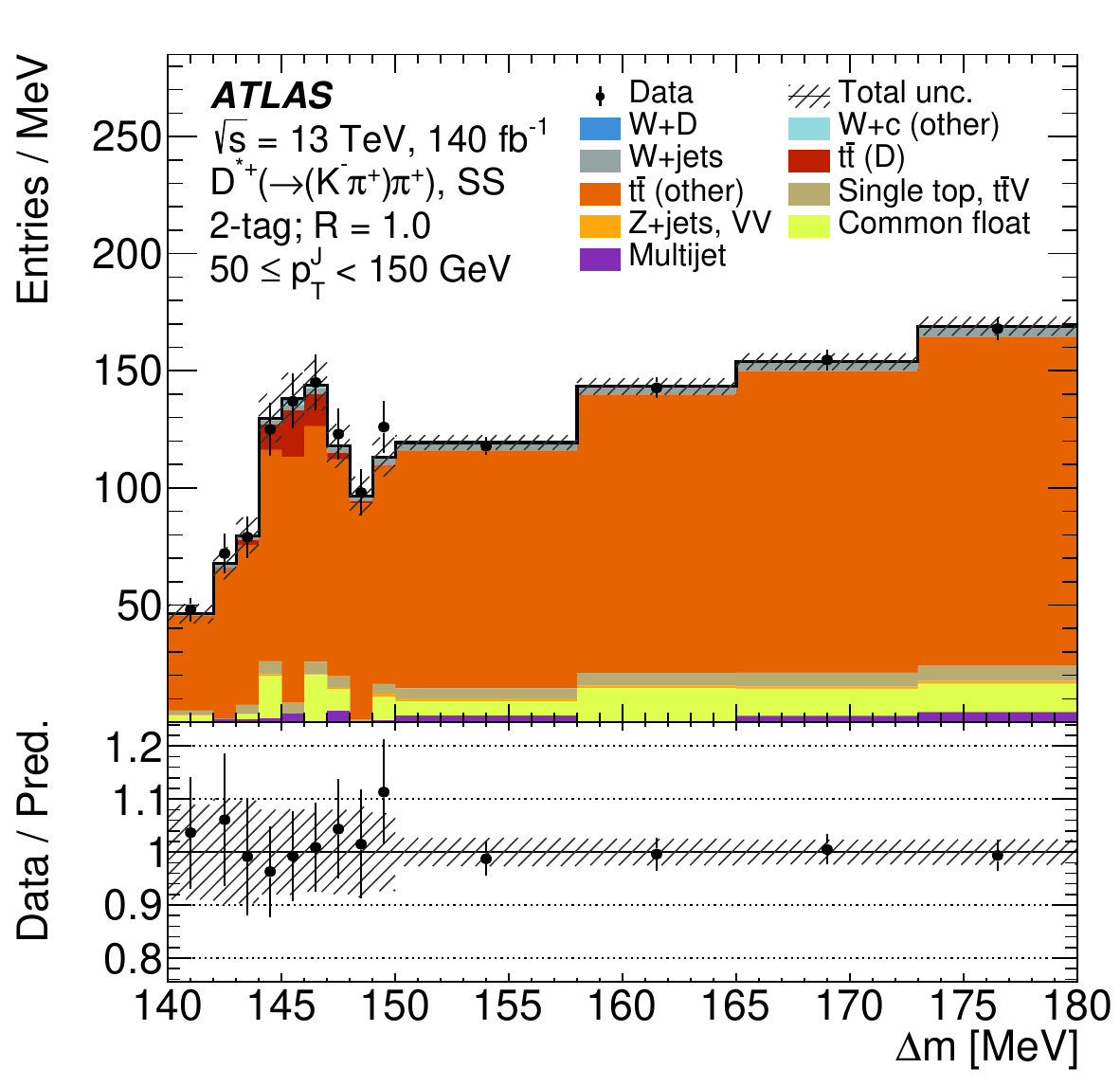}
}
\\
\subfloat[]{
\includegraphics[width=0.24\textwidth]{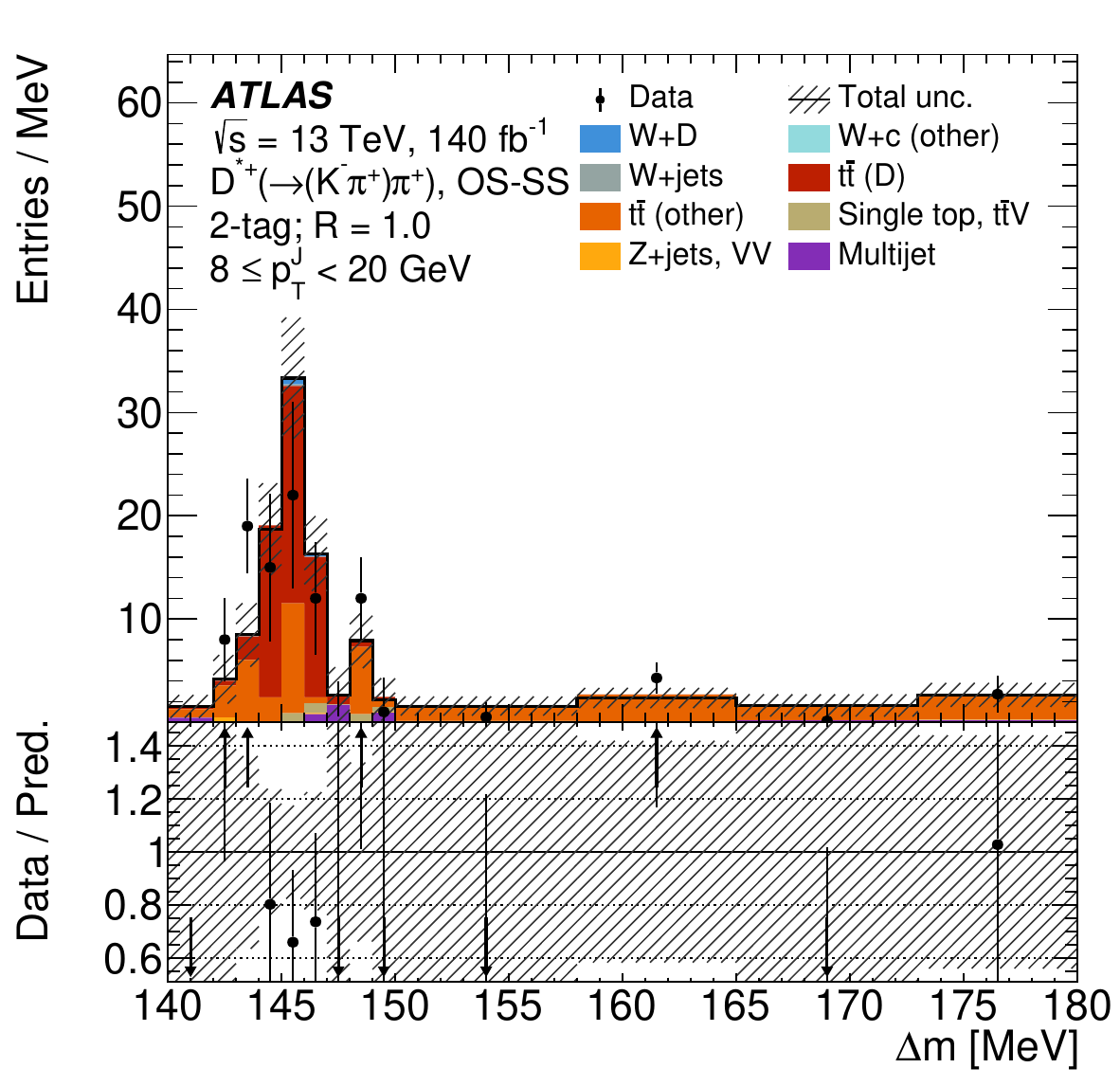}
}
\subfloat[]{
\includegraphics[width=0.24\textwidth]{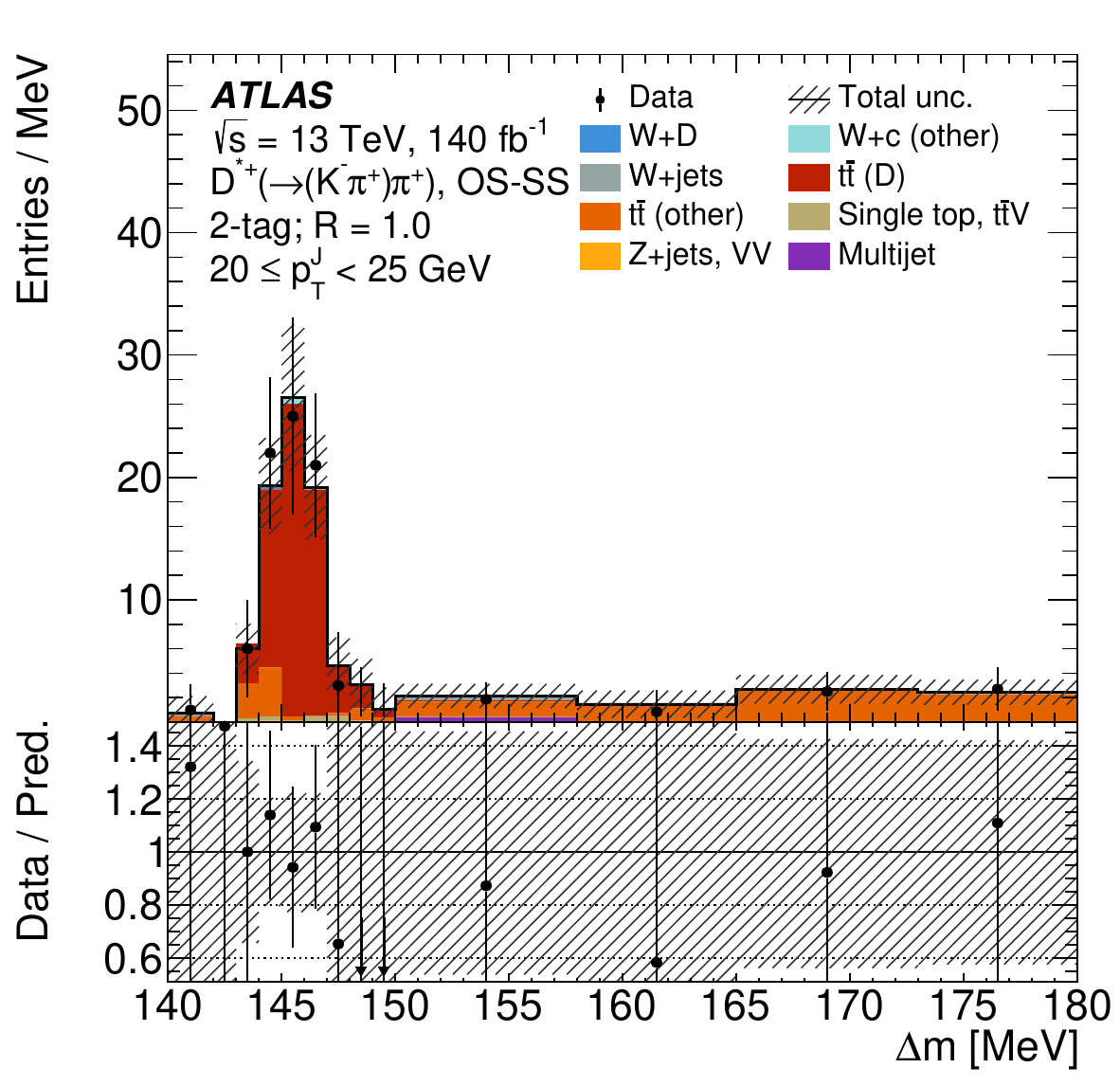}
}
\subfloat[]{
\includegraphics[width=0.24\textwidth]{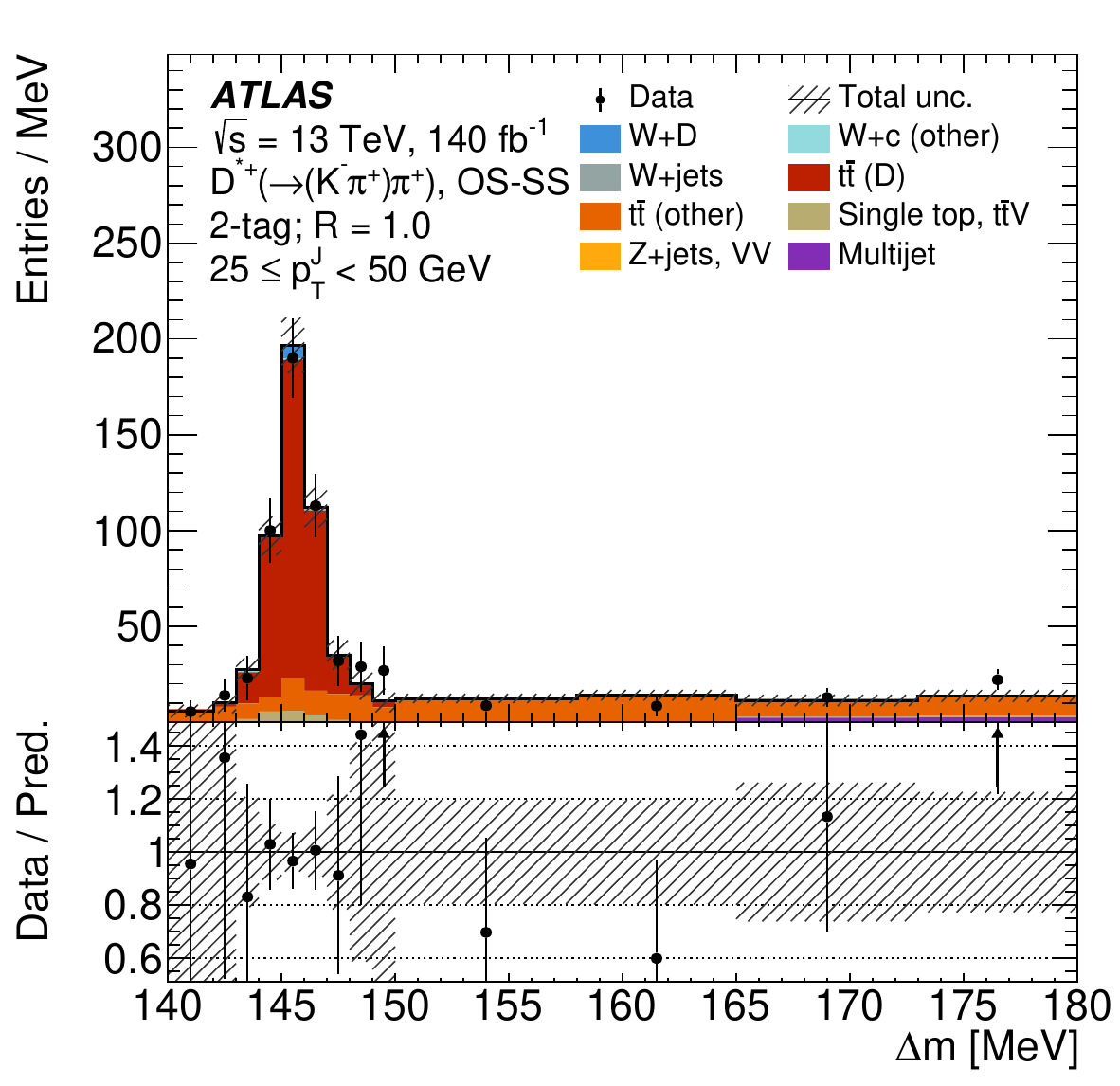}
}
\subfloat[]{
\includegraphics[width=0.24\textwidth]{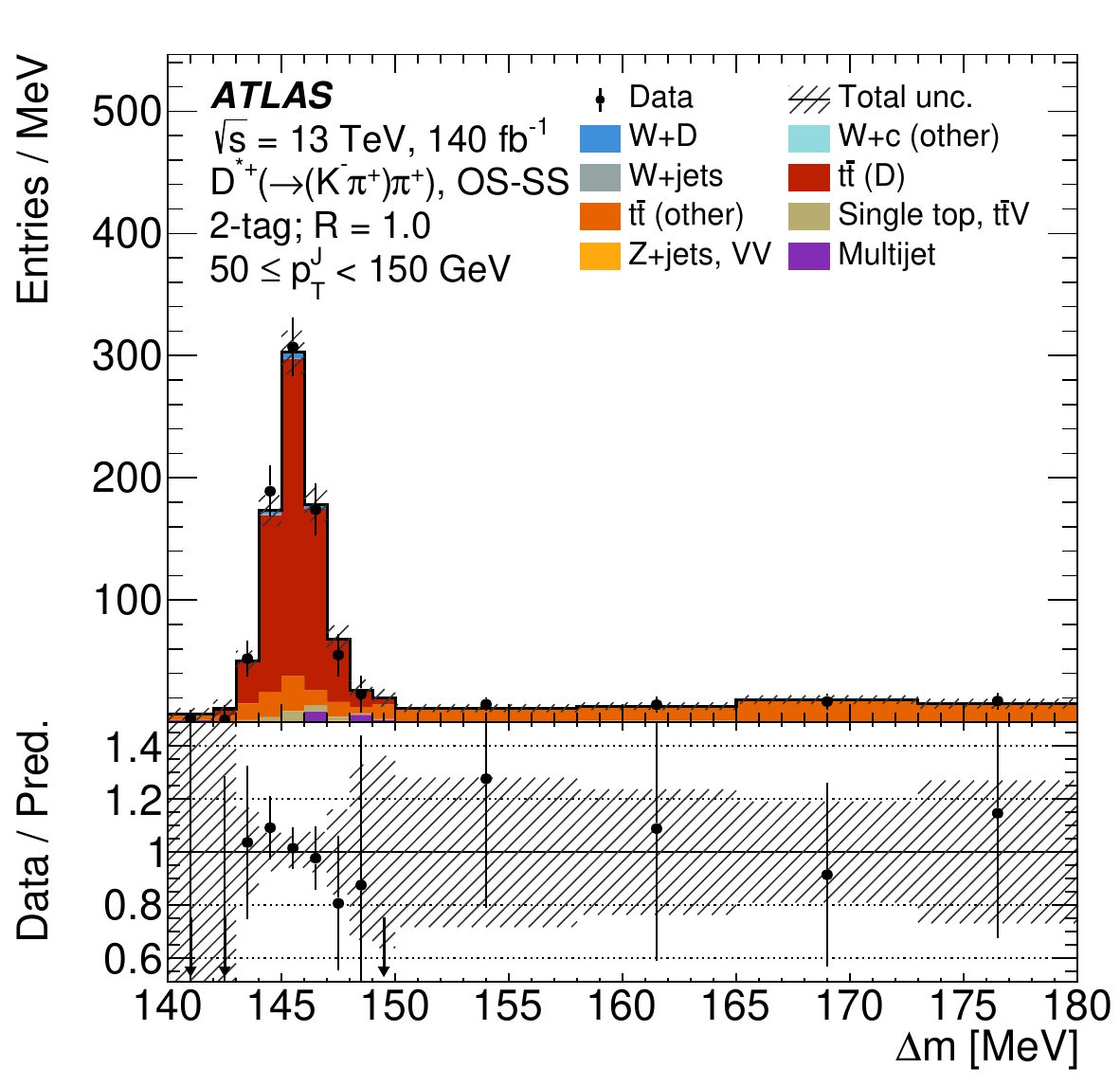}
}
\caption{Post-fit signal and background predictions (filled histograms) compared with data (black points) for the \DstarPlus mass difference \mdiff
for candidates associated with $R=1.0$ \trackjets
in the $\geq 2$-tag region.
The top (middle) row shows the OS (SS) distribution obtained from the likelihood fit.
The bottom row shows the OS--SS distributions derived from the OS and SS fits.
Each column presents a different \ptJ interval:
$8 \le \ptJ<20$~\GeV (first column), $20\le \ptJ < 25$~\GeV (second column),
$25\le \ptJ < 50$~\GeV (third column) and $50\le \ptJ < 150$~\GeV (fourth column).
The error bars on the data show the statistical uncertainty; the hatched bands show the combined statistical and systematic uncertainty of the post-fit prediction.
The bins have different widths, and the entries are divided by the bin width in \MeV.
The stacked components are defined in \Sect{\ref{sec:massFit:signalAndBackgroundModeling}}.
Arrows in the ratio panels indicate data points outside the displayed range.
}
\label{fig:mass_fit_dstar_R10-2tagmass_fit}
\end{figure}

The \Dplus (\DstarPlus) invariant mass (\mdiff) distributions for candidates associated with $R=1.0$ \trackjets for the four \ptJ intervals  are shown in
\Fig{\ref{fig:mass_fit_dplus_R10:mass_fit}} (\Fig{\ref{fig:mass_fit_dstar_R10:mass_fit}}) for the 0-tag signal region, together with the post-fit yields obtained from the likelihood fit.   The $\geq 2$-tag distributions are shown in \Fig{\ref{fig:mass_fit_dplus_R10-2tagmass_fit}} and \Fig{\ref{fig:mass_fit_dstar_R10-2tagmass_fit}}.
The figures illustrate the effectiveness of the OS--SS subtraction
in removing background and the ability of the classification into 0-tag signal, 1-tag control and $\geq 2$-tag signal regions to separate the \WplusDmeson and \ttbar signals.
In the OS--SS 0-tag region, for both the \DstarPlus and \Dplus channels, approximately 85\% of the candidates in the peak
region are \Wplusc signal, with most of the remaining candidates
resulting from vertices in \Wplusc events made entirely or partially from charm decay products. Backgrounds from \ttbar increase with \ptJ interval, but remain below 2.5\% even for large \ptJ.
In the OS--SS $\geq 2$-tag region, approximately 80\% of the candidates in the peak
are from \ttbar events with a \Dmeson meson from a \Wtocs decay, reconstructed in the signal decay mode, with most of the remaining background arising from other $c$-hadron decays in \ttbar events with a \Wtocs decay. Backgrounds from the \Wplusc process are less than a few percent.
Signal-to-background ratios for other jet collections are similar.

Although data from the 1-tag CR are not propagated to the unfolding procedure, this CR
provides useful constraints on the size of the single-top background.
In the OS--SS 1-tag CR, about 70--75\% of the candidates in the peak region are from \ttbar events, about 15\% from \Wplusc and about 10\% from single-top production, in both the \Dplus and \DstarPlus channels and for all jet collections.

\Figs{\ref{fig:mass_fit_dplus_R10-2tagmass_fit}}{\ref{fig:mass_fit_dstar_R10-2tagmass_fit}} show that the number of \Dmeson mesons reconstructed in the $\geq 2$-tag region with $\ptJ < 25$~\GeV is small.  Retaining these data in the likelihood fit to the mass is useful for constraining migration between \ptJ intervals.  However, in the $\geq 2$-tag region, only \ptJ intervals with $\ptJ > 25$~\GeV are unfolded to particle level.

\FloatBarrier


%
\section{Reconstruction-level measurements of fragmentation observables}
\label{sec:frag_observables}
This analysis targets three observables sensitive to charm
fragmentation, \zt, \zl and \ptRel,
each measured separately for \WplusDmeson production where the \Wboson decays leptonically\footnote{Here a leptonic \Wboson decay is defined as one where the boson decays directly to an $e$ or $\mu$.  Decays to a $\tau$ lepton that then decays to $e$ or $\mu$ are treated as background.}
and for \ttbar production where one \Wboson
decays leptonically and the other decays via the \Wtocs
mode.  The measurement is performed separately for four jet collections, in each case separating the data into \ptJ intervals.

The analysis proceeds in several steps.
Because the unfolding procedure to correct detector-level observables to
particle-level  must account for migration between
\ptJ intervals,
distributions are constructed
that combine the fragmentation observables and the \ptJ intervals
into the \enquote{unfolding observables}:
$\zt \otimes \ptJ$, $\zl \otimes \ptJ$ and $\ptRel \otimes \ptJ$.
Background subtraction is then performed on the detector-level unfolding
observables.
The accuracy of the background subtraction is validated using candidates in the \Dplus (\DstarPlus) mass (\mdiff) sidebands.  The background-subtracted
detector-level unfolding observables are then unfolded to particle level.
This section describes the procedure used to produce background-subtracted detector-level distributions.  The unfolding procedure is discussed in
\Sect{\ref{sec:unfolding}}.

%
\subsection{Definition of unfolding observables}
\label{sec:frag_observables:define_observables}
The profile likelihood fits described in \Sect{\ref{sec:massFit}} constrain the background yields by fitting the \Dplus (\DstarPlus) invariant mass (\mdiff) distributions over invariant mass regions that include background-dominated sidebands.
When measuring the fragmentation observables, \Dplus and \DstarPlus candidates are classified as coming from the peak (PR) or sideband (SB) regions.  Candidates in the PR are used to measure the detector-level
observables.  Candidates in the SB are used to validate the modelling of the background.
The \Dplus (\DstarPlus) PR is defined to be $1.8 \le m_{K\pi\pi} \le 1.95$~\GeV ($142.0 \le \mdiff \le 148.0$~\MeV).
The \Dplus SB consists of a left sideband, $1.7 \le m_{K\pi\pi} < 1.8$~\GeV, and a right sideband, $1.95 < m_{K\pi\pi} \le 2.1$~\GeV.
The \DstarPlus PR lies just above the kinematic threshold $\mdiff = m_{\pi^+}$, so only a right sideband, $148.0 < \mdiff \le 180.0$~\MeV, is used.

For each jet collection, the \Dplus and \DstarPlus PR and SB distributions of the
unfolding observables
$\zt \otimes \ptJ$, $\zl \otimes \ptJ$ and $\ptRel \otimes \ptJ$
are constructed.  Each of them represents a two-dimensional distribution of a fragmentation observable and \ptJ,
written as one histogram. The bins of the fragmentation observable are repeated for each \ptJ interval
in turn, starting with the lowest \ptJ interval.
For $\zt \otimes \ptJ$ and $\zl \otimes \ptJ$, each bin has a width of
0.04 in $z$.  Because the \ptRel distributions are rapidly falling,
the $\ptRel \otimes \ptJ$ distributions have variable bin width.
For $\ptRel \le 2.4$~\GeV a bin width of 0.3~\GeV is used in all cases.
For higher \ptRel,
the number of bins, bin boundaries and maximum value of \ptRel considered depend on the jet collection and on the \ptJ interval.

For each signal and background MC sample and for each fragmentation observable,
histograms containing the post-fit contribution of that sample to the observable for the PR and SB are created.  For each NP of the likelihood fit, additional histograms are constructed, providing the  bin-by-bin change to the yield that occurs when that NP is varied by one standard deviation ($\pm 1\sigma$).  Systematic uncertainties in the distributions of unfolding observables
are calculated using these histograms, with each NP variation taken to be fully correlated across the bins of the observable. The NPs are uncorrelated before the fit but become correlated through it. These correlations are taken into account using the correlation matrix returned by the profile likelihood fit (\Sect{\ref{sec:unfolding:uncertainties}}).

\Dmeson candidates are required to have $\ptD \geq \SI{8}{\GeV}$.  This minimum
\ptD requirement has important consequences for the reconstruction-level
distributions of the fragmentation observables for a given \ptJ interval.
If jets are required to have transverse momenta in the interval
$(\ptJ)_{\textrm{min}} \le \ptJ < (\ptJ)_{\textrm{max}}$, then the minimum value of \zt that can be measured is

$$
\zt^{\textrm{min}} = \frac{\SI{8}{\GeV}}{({\ptJ})_{\textrm{max}}}
$$

and the minimum value of \zt that is accessible for all jets in the interval is

$$
z^{\textrm{unbiased}} = \frac{\SI{8}{\GeV}}{(\ptJ)_{\textrm{min}}}\;.
$$

For values of \zt in the
range $\zt^{\textrm{min}} < \zt < z^{\textrm{unbiased}}$,
distributions of the fragmentation observables are highly sensitive to
the \ptJ distribution and the observed shape is sculpted by
the acceptance.  Therefore, only bins with $\zt > z^{\textrm{unbiased}}$ ($\zl > z^{\textrm{unbiased}}$)  are considered when studying the compatibility of data with MC predictions. For this comparison, data and predictions are normalised to unity over these bins. A summary of the \ptJ intervals and the values
of $\zt^{\textrm{min}}$ and $z^{\textrm{unbiased}}$ for each interval is
provided in \Tab{\ref{tab:jet_regions:jet_regions_table}}.
The interval boundaries are chosen, using the baseline simulation, such that the highest \ptJ interval contains enough candidates for the mass fit and the unfolding, and the values of $z^{\textrm{unbiased}}$ fall on bin boundaries of \zt.

Candidates having $\zt \geq 1$ can occur both at particle level and at reconstruction level.
At particle level, these cases result from jets that do not contain all the \Dmeson decay products.  At reconstruction level, in addition to missing decay products, such cases can occur as a result of jet energy resolution smearing.
For particle-level \chjets, the fraction of candidates
with $\zt \geq 1$ varies from 1.7\% for $R=0.6$
to 0.2\% for $R=1.0$. At reconstruction level, the fraction varies from 5.5\% for $R=0.6$ to
1.3\% for $R=1.0$.  A large fraction of these candidates fall into the lowest \ptJ bin.
For \antikt  $R=0.4$ jets, with the requirement of $\ptJ > \SI{20}{\GeV}$, 1.5\%
of the particle jet candidates and 0.6\% of the pflow jets have $\zt \geq 1$.
For candidates with $\zt \geq 1$, there is very little correlation between the particle-level and reconstruction-level values of \zt.  Therefore,
\Dmeson candidates are required to satisfy the fiducial requirement $\zt <1$.
For measurements of \zl, an additional requirement $\zl <1$ is imposed.

\begin{table}[htpb]
\caption{
Choice of bin boundaries for the \ptJ  regions used in the measurement of fragmentation observables.  The quantity $\zt^{\textrm{min}}$ is the minimum value
of $\zt = \ptD/\ptJ$ accessible for that bin and $z^{\textrm{unbiased}}$
is the minimum value of \zt that is accessible for all jets in the bin.
To reduce combinatorial background, candidates in the highest \ptJ bin are
required to have $\zt \geq 0.16$, so that $\zt^{\textrm{min}} = 0.16$ also in this bin.
}
\label{tab:jet_regions:jet_regions_table}
\centering
\begin{tabular}{l l l}
\toprule
\ptJ interval (\GeV) & $\zt^{\textrm{min}}$   & $z^{\textrm{unbiased}}$ \\
\midrule
8 -- 20 & 0.40  & --- \\
20 -- 25 & 0.32  & 0.40 \\
25 -- 50 & 0.16 & 0.32 \\
50 -- 150 & 0.16 & 0.16 \\
\bottomrule
\end{tabular}
\end{table}


%
\subsection{Reconstruction-level distributions of unfolding observables}

\begin{figure}[tbph]
\centering
\subfloat[]{
\includegraphics[width=0.31\textwidth]{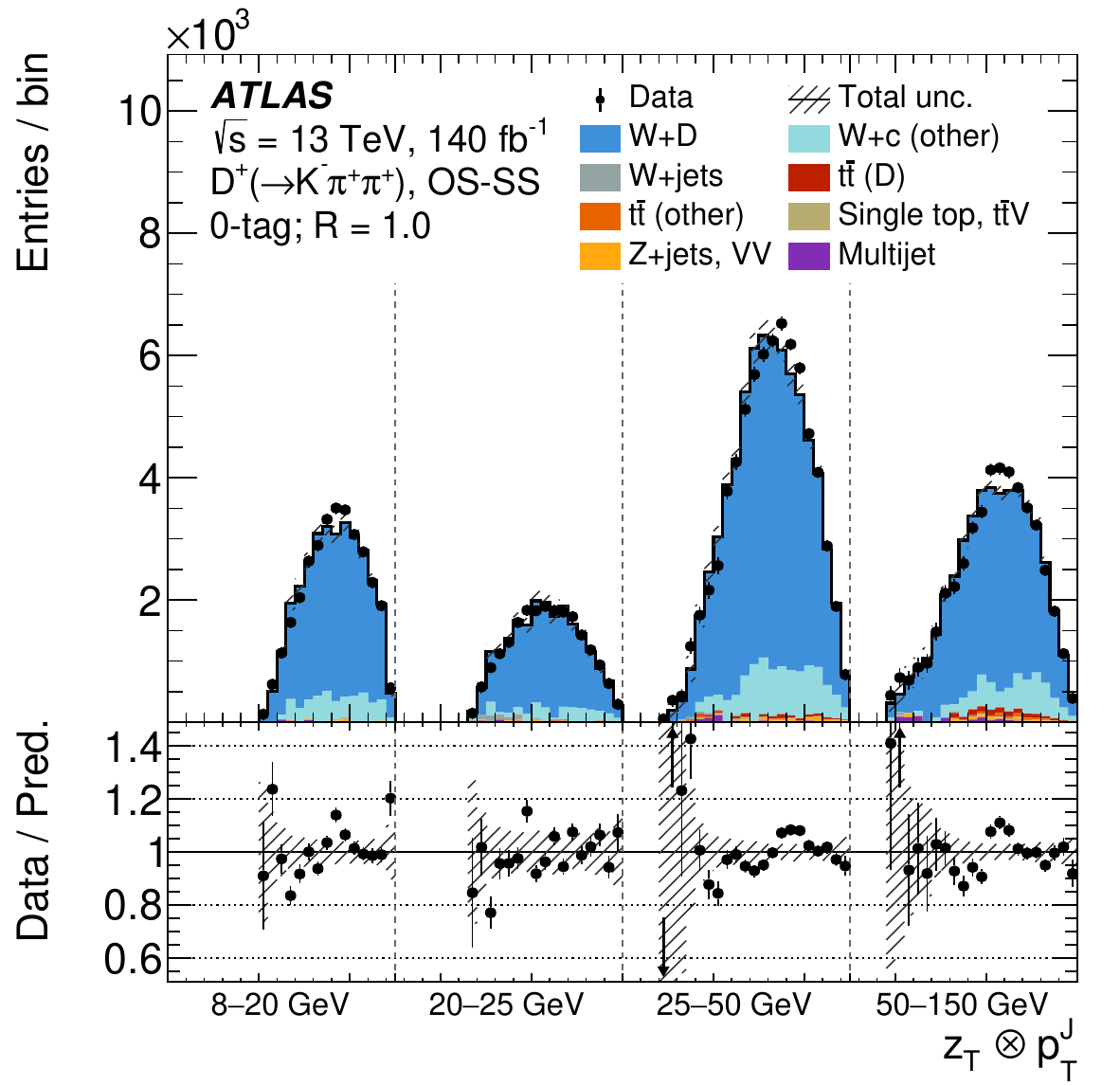}
}
\subfloat[]{
\includegraphics[width=0.31\textwidth]{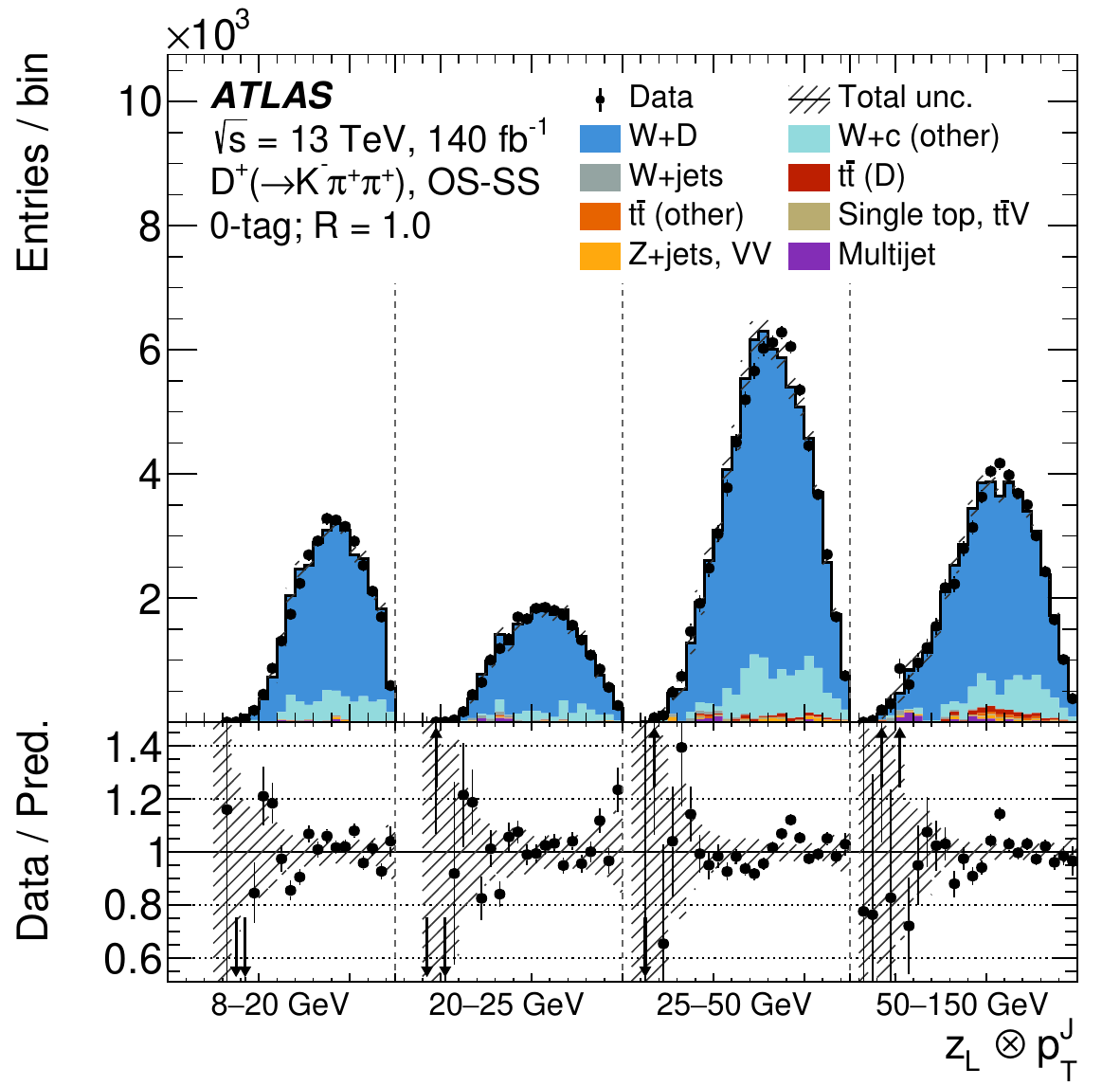}
}
\subfloat[]{
\includegraphics[width=0.31\textwidth]{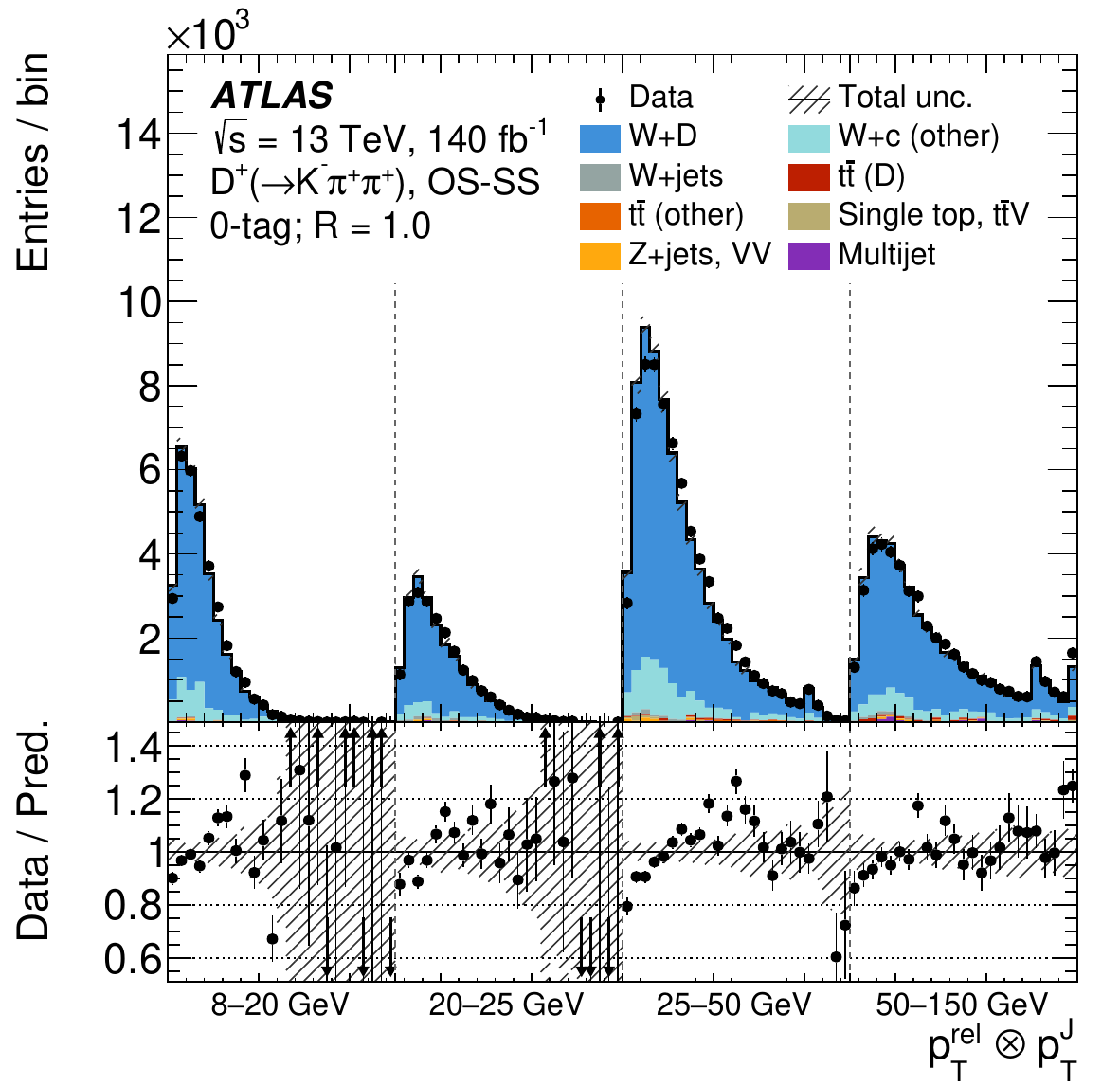}
}
\\
\subfloat[]{
\includegraphics[width=0.31\textwidth]{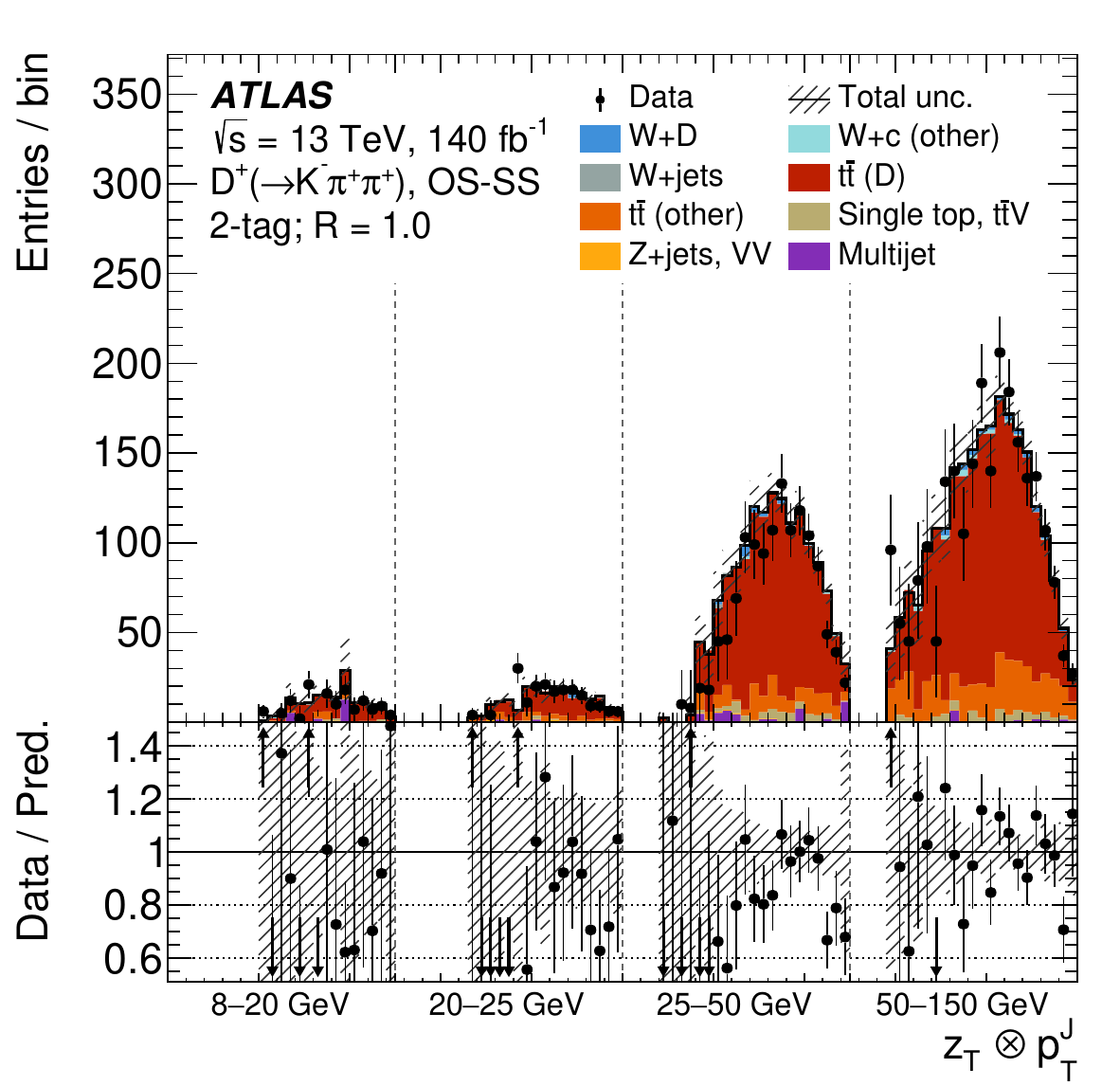}
}
\subfloat[]{
\includegraphics[width=0.31\textwidth]{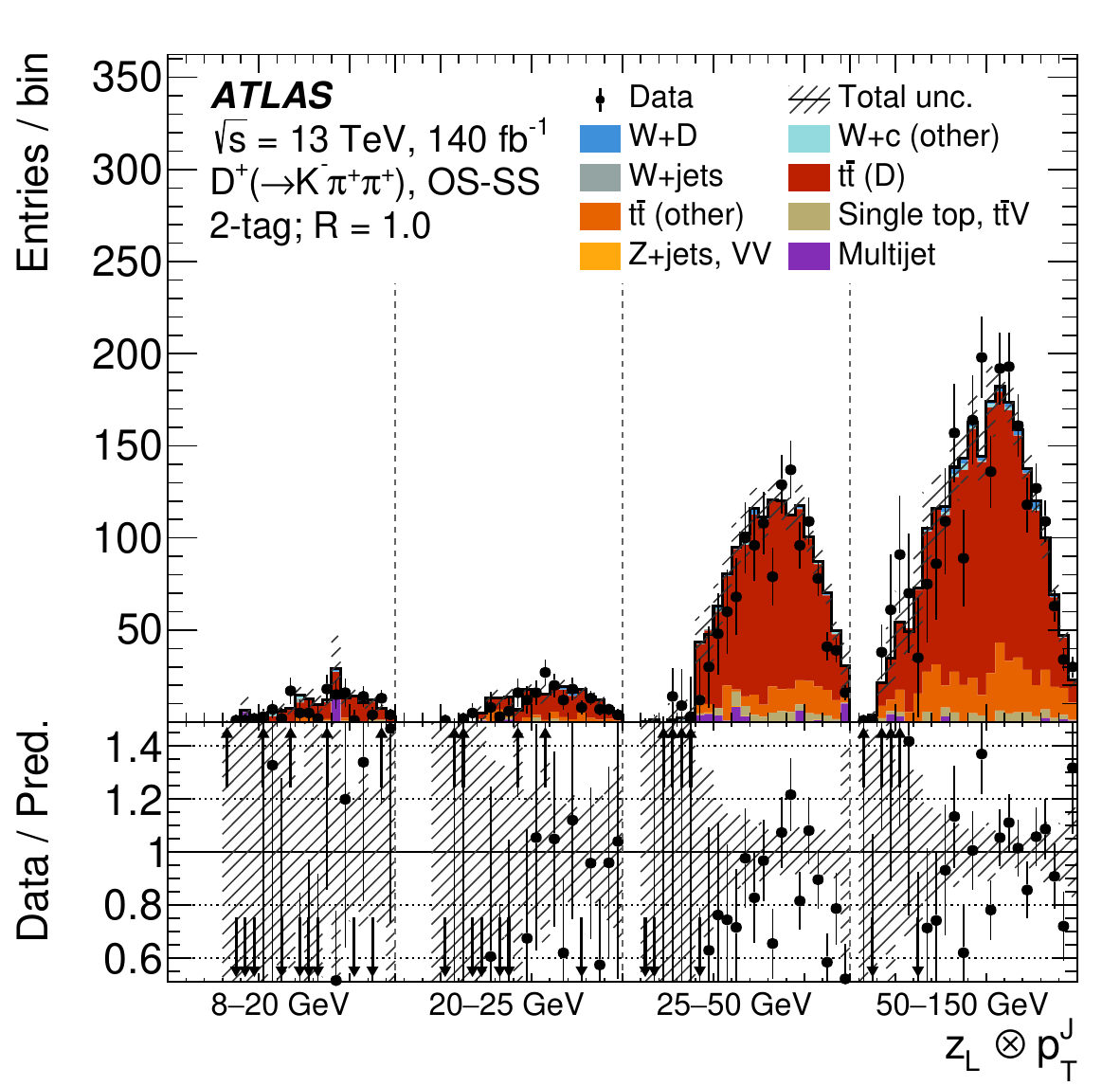}
}
\subfloat[]{
\includegraphics[width=0.31\textwidth]{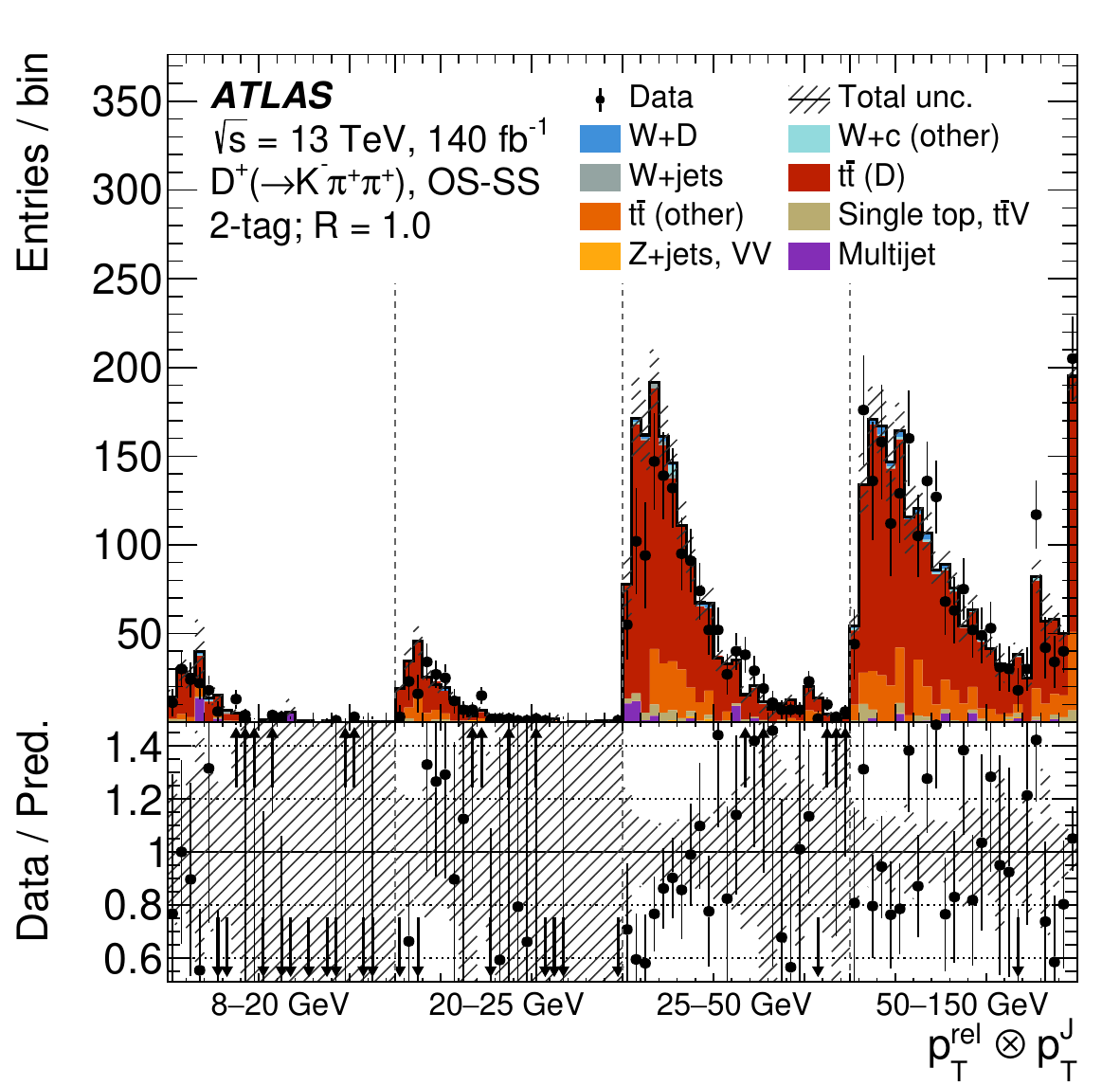}
}
\\
\caption{Post-fit signal and background predictions (filled histograms) compared with data (black points) for the \Dplus candidates associated with $R=1.0$ \trackjets in the PR.
The top (bottom) row shows the 0-tag ($\geq 2$-tag) distributions; the left, middle and right columns show the $\zt \otimes \ptJ$, $\zl \otimes \ptJ$ and $\ptRel \otimes \ptJ$ distributions.
The horizontal axis runs over the bins of the fragmentation observable for each \ptJ interval in turn (the intervals are labelled below the axis and separated by dashed lines); within each interval the observable increases from left to right.
The error bars on the data show the statistical uncertainty.
The hatched bands show the combined statistical and systematic uncertainty obtained from the profile likelihood fit to the invariant mass of the candidate secondary vertex.
The stacked components are defined in \Sect{\ref{sec:massFit:signalAndBackgroundModeling}}.
Arrows in the ratio panels indicate data points outside the displayed range.
}
\label{fig:frag_observables:R10_postfit_fragvar}
\end{figure}

\begin{figure}[tbph]
\centering
\subfloat[]{
\includegraphics[width=0.31\textwidth]{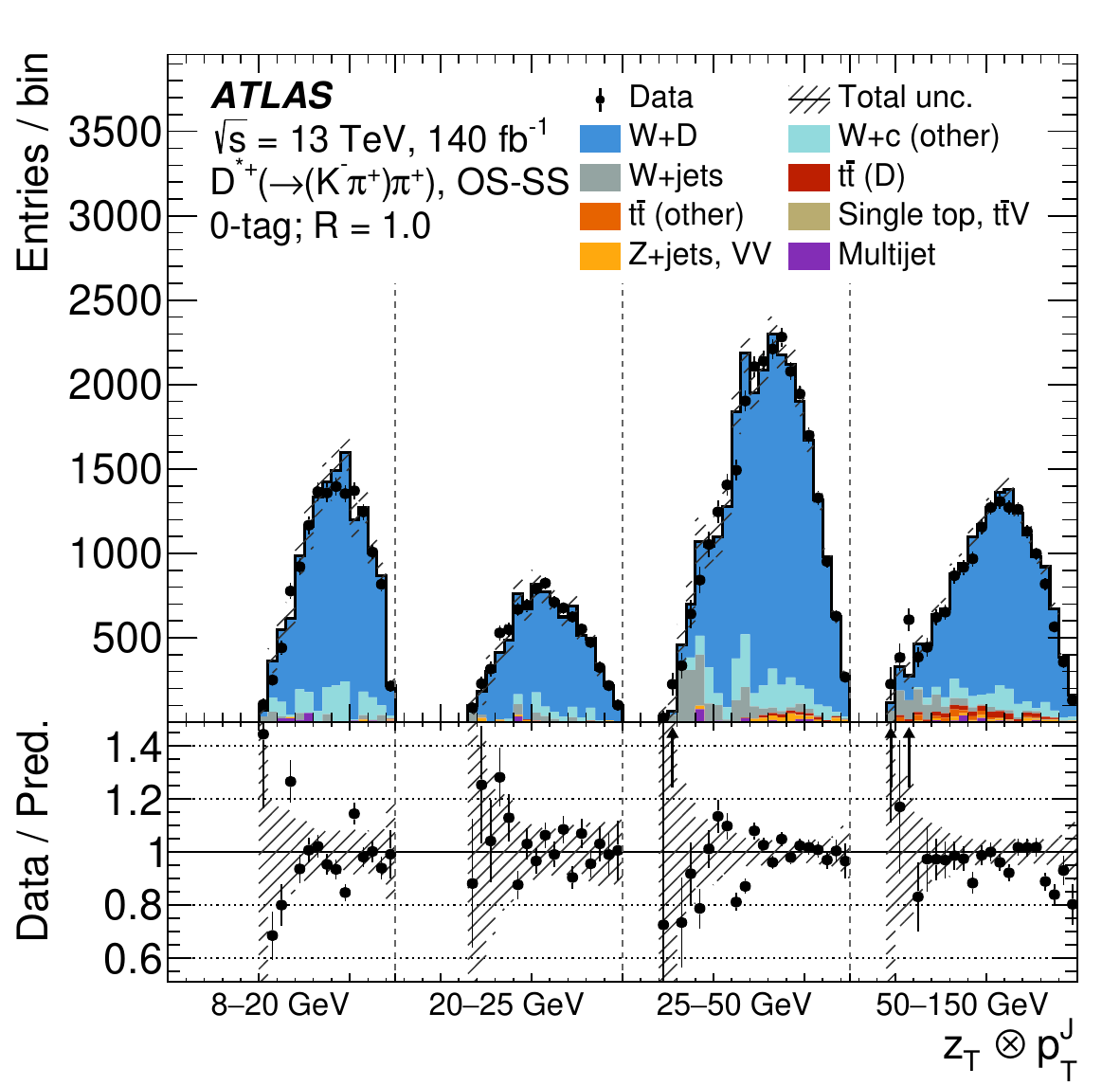}
}
\subfloat[]{
\includegraphics[width=0.31\textwidth]{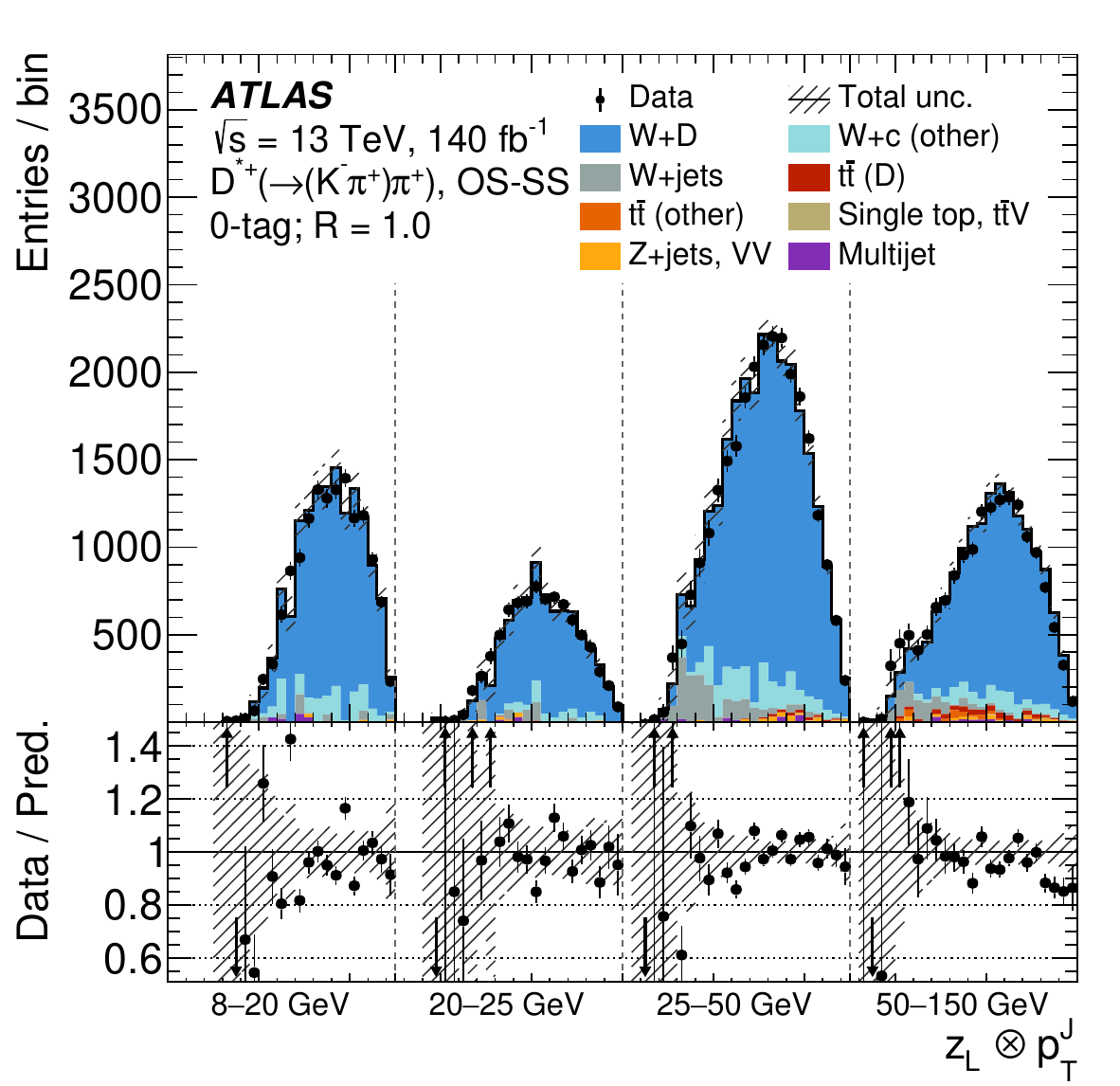}
}
\subfloat[]{
\includegraphics[width=0.31\textwidth]{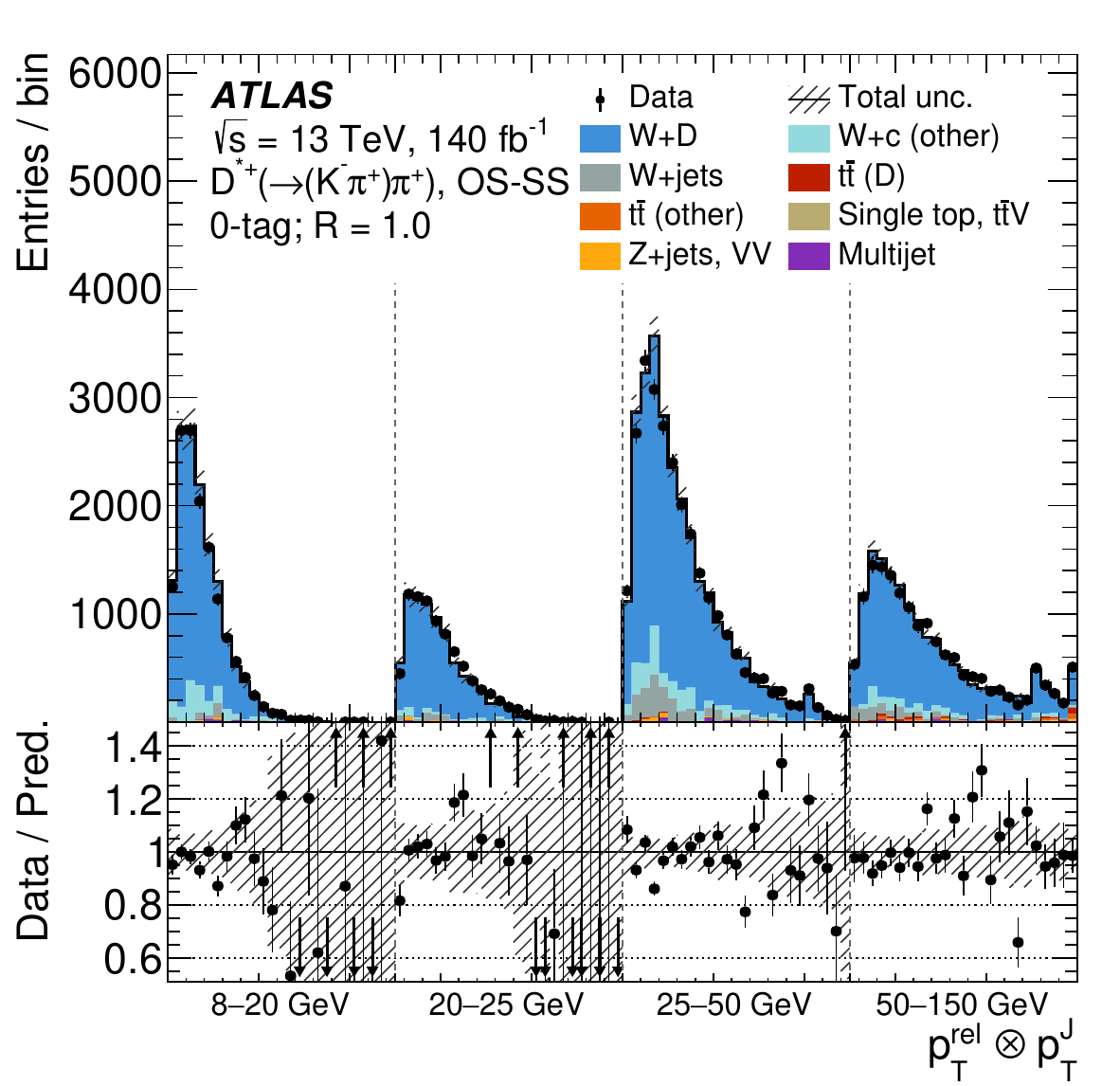}
}
\\
\subfloat[]{
\includegraphics[width=0.31\textwidth]{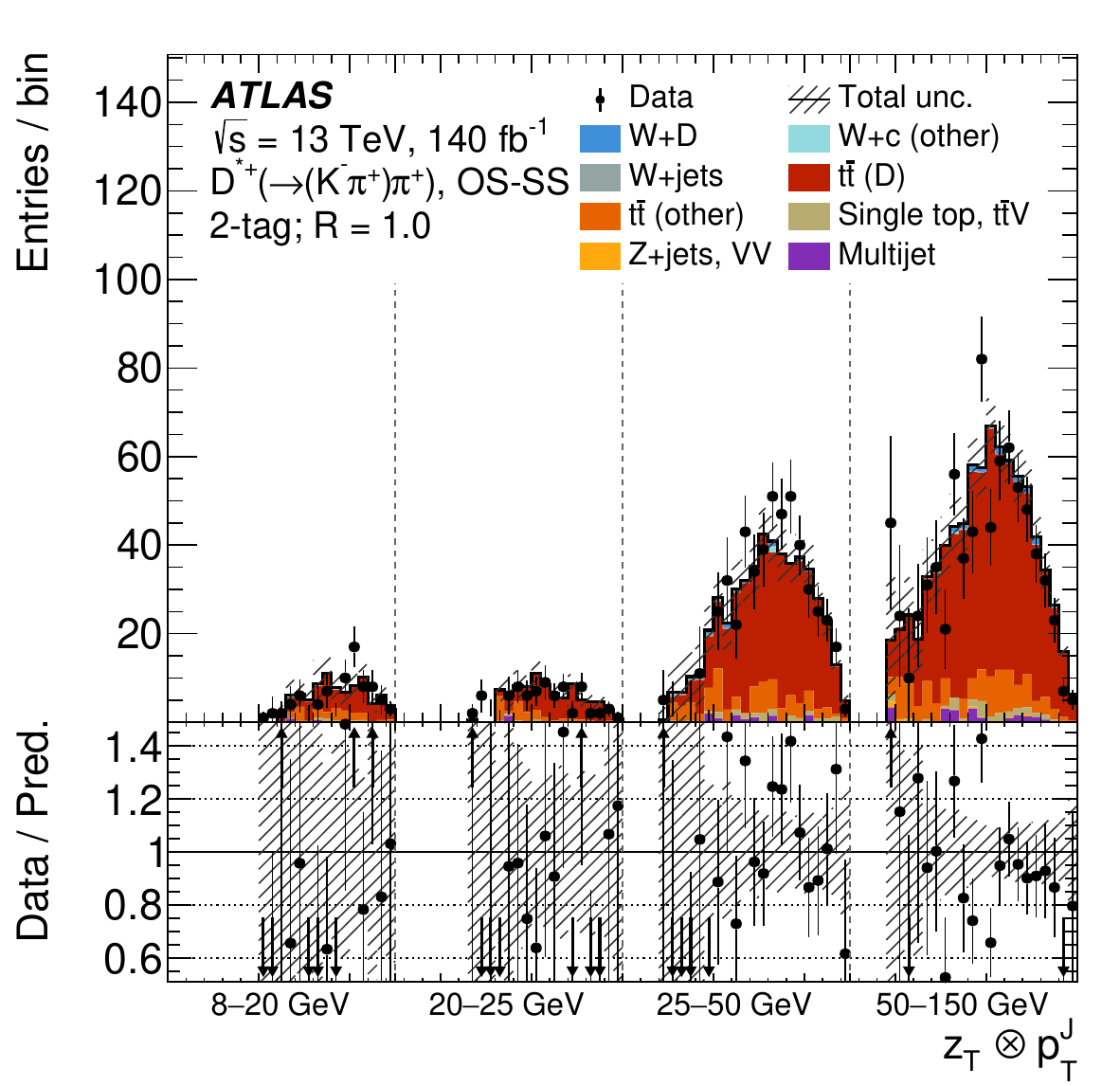}
}
\subfloat[]{
\includegraphics[width=0.31\textwidth]{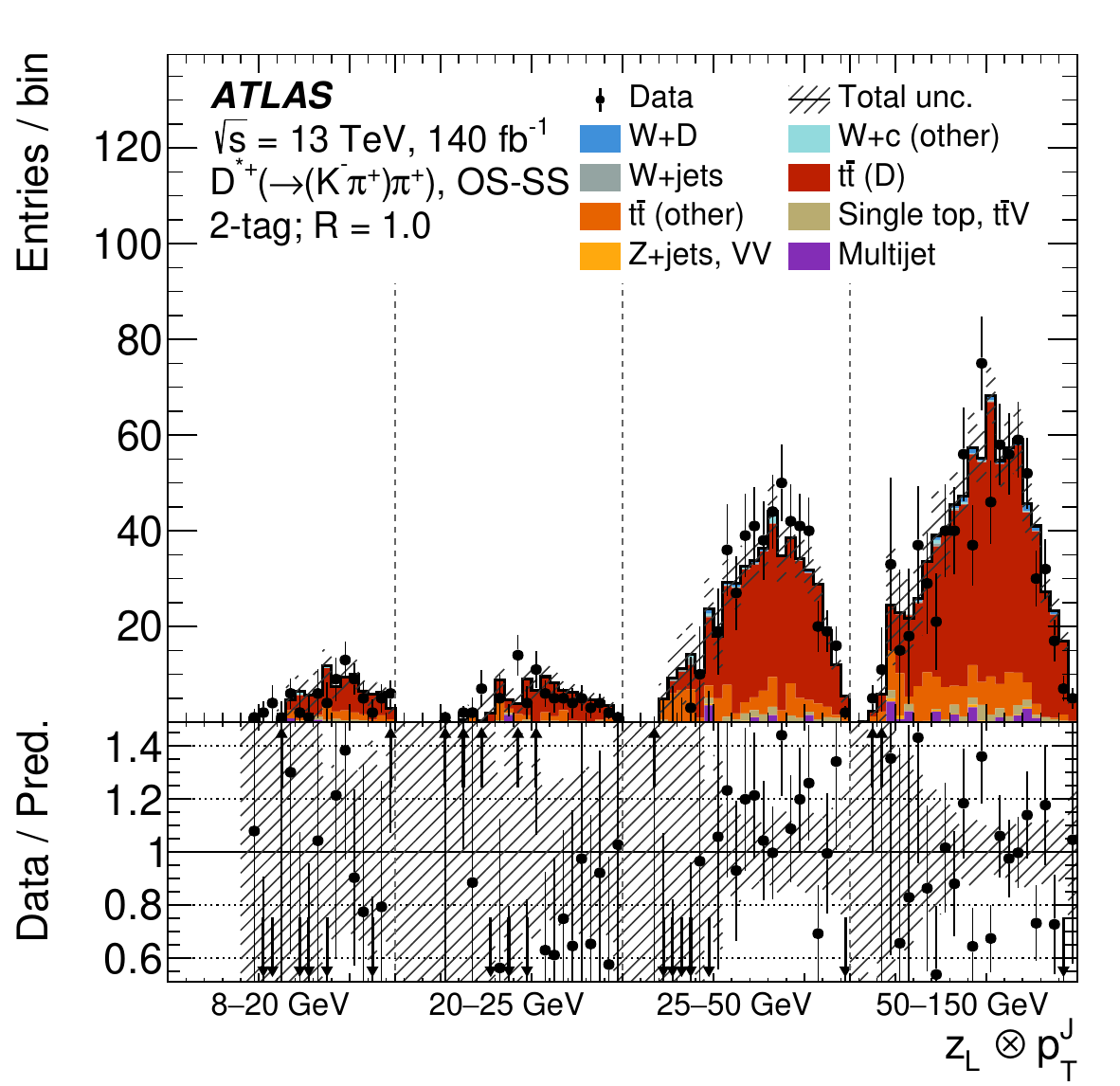}
}
\subfloat[]{
\includegraphics[width=0.31\textwidth]{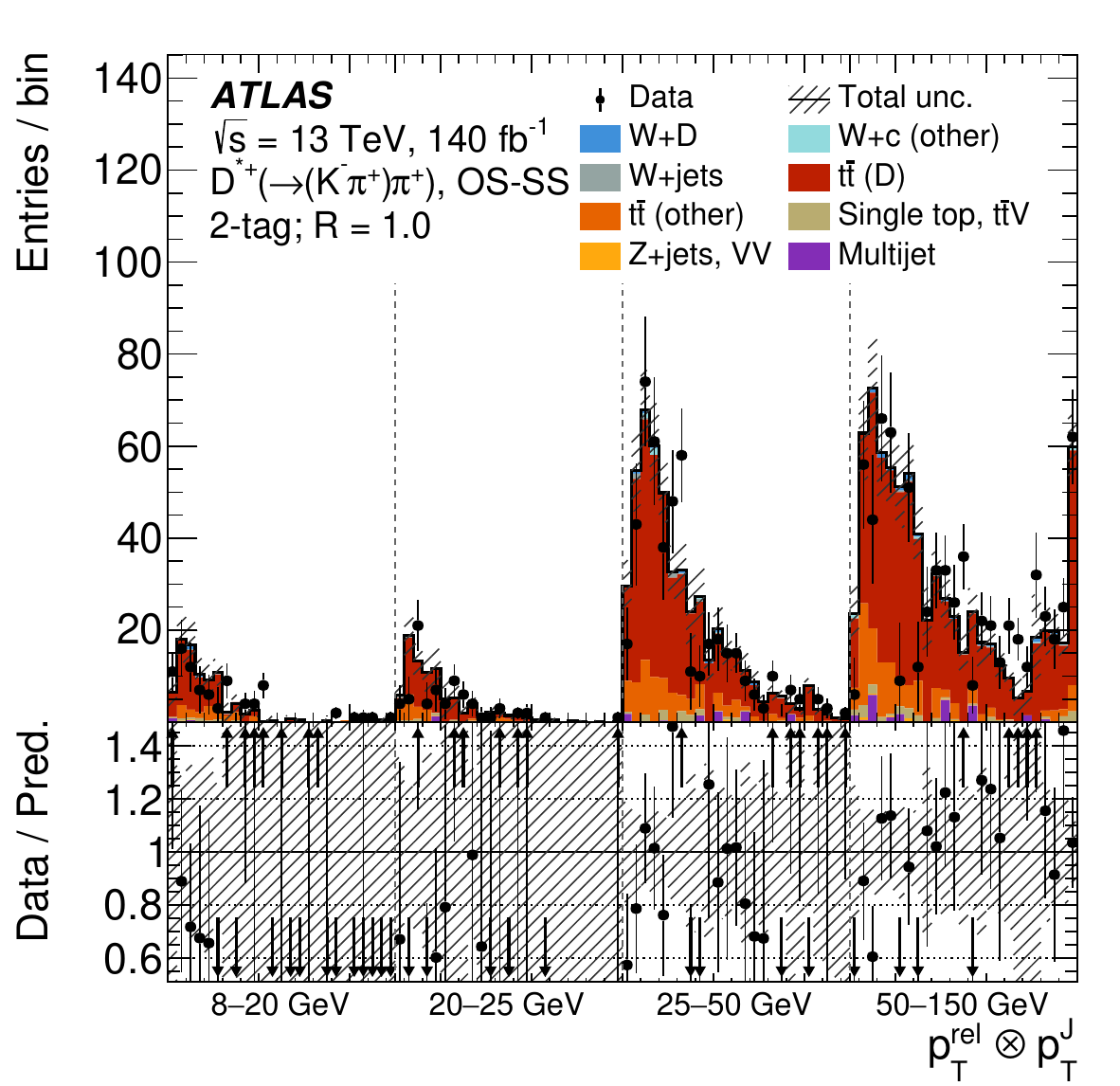}
}
\\
\caption{Post-fit signal and background predictions (filled histograms) compared with data (black points) for the \DstarPlus candidates associated with $R=1.0$ \trackjets in the PR.
The top (bottom) row shows the 0-tag ($\geq 2$-tag) distributions; the left, middle and right columns show the $\zt \otimes \ptJ$, $\zl \otimes \ptJ$ and $\ptRel \otimes \ptJ$ distributions.
The horizontal axis runs over the bins of the fragmentation observable for each \ptJ interval in turn (the intervals are labelled below the axis and separated by dashed lines); within each interval the observable increases from left to right.
The error bars on the data show the statistical uncertainty.
The hatched bands show the combined statistical and systematic uncertainty obtained from the profile likelihood fit to the invariant mass of the candidate secondary vertex.
The stacked components are defined in \Sect{\ref{sec:massFit:signalAndBackgroundModeling}}.
Arrows in the ratio panels indicate data points outside the displayed range.
}
\label{fig:frag_observables:R10_postfit_fragvar_dstar}
\end{figure}

Post-fit reconstruction-level distributions of the three fragmentation observables in the PR are shown for \Dmeson mesons associated with the $R=1.0$ \trackjet collection in \Figs{\ref{fig:frag_observables:R10_postfit_fragvar}}{\ref{fig:frag_observables:R10_postfit_fragvar_dstar}}.
Data and MC generally agree within the assigned uncertainties,
although the \ptRel distributions in data are slightly harder than in the MC.

\begin{figure}[tbph]
\centering
\subfloat[]{
\includegraphics[width=0.31\textwidth]{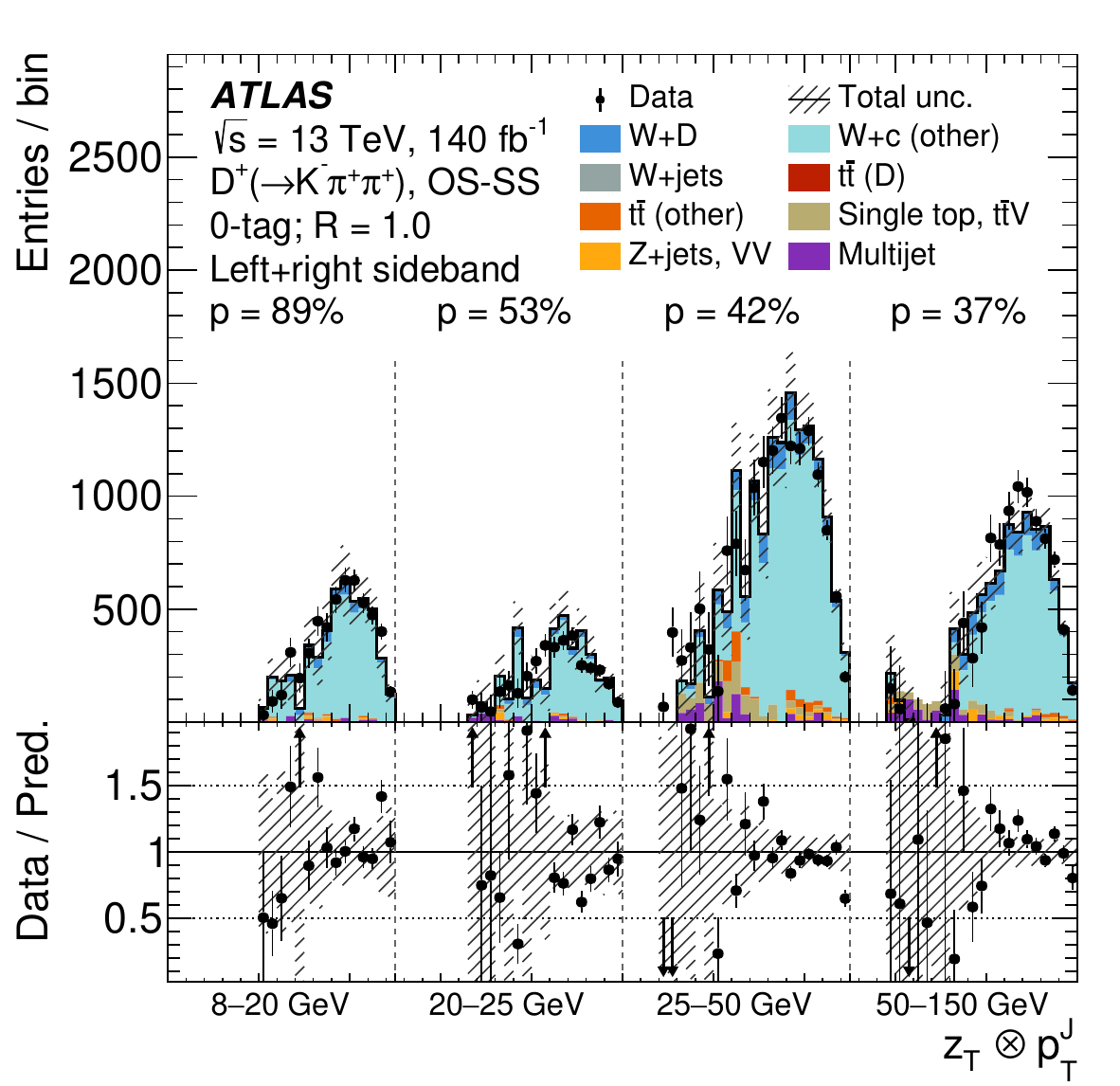}
}
\subfloat[]{
\includegraphics[width=0.31\textwidth]{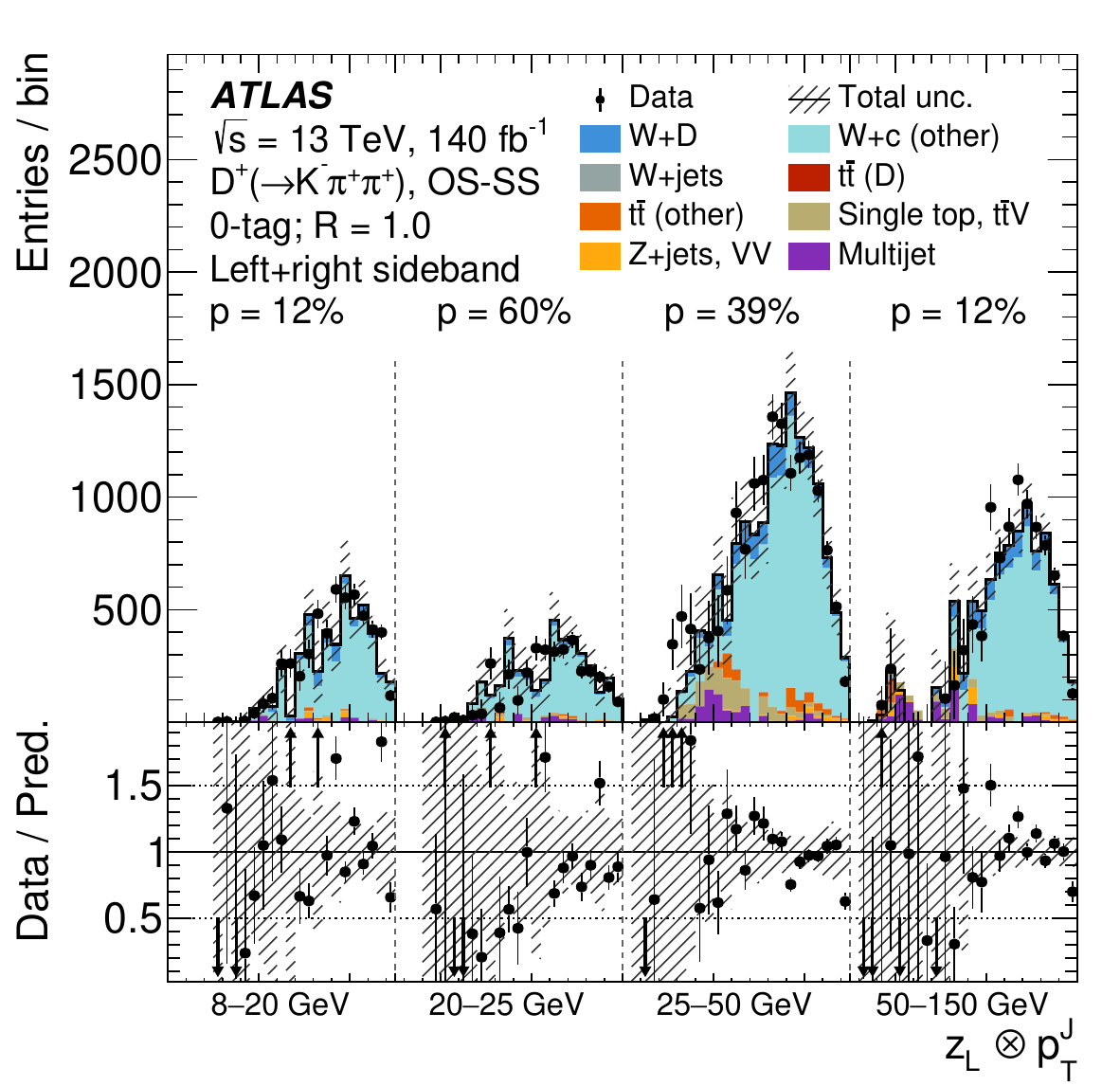}
}
\subfloat[]{
\includegraphics[width=0.31\textwidth]{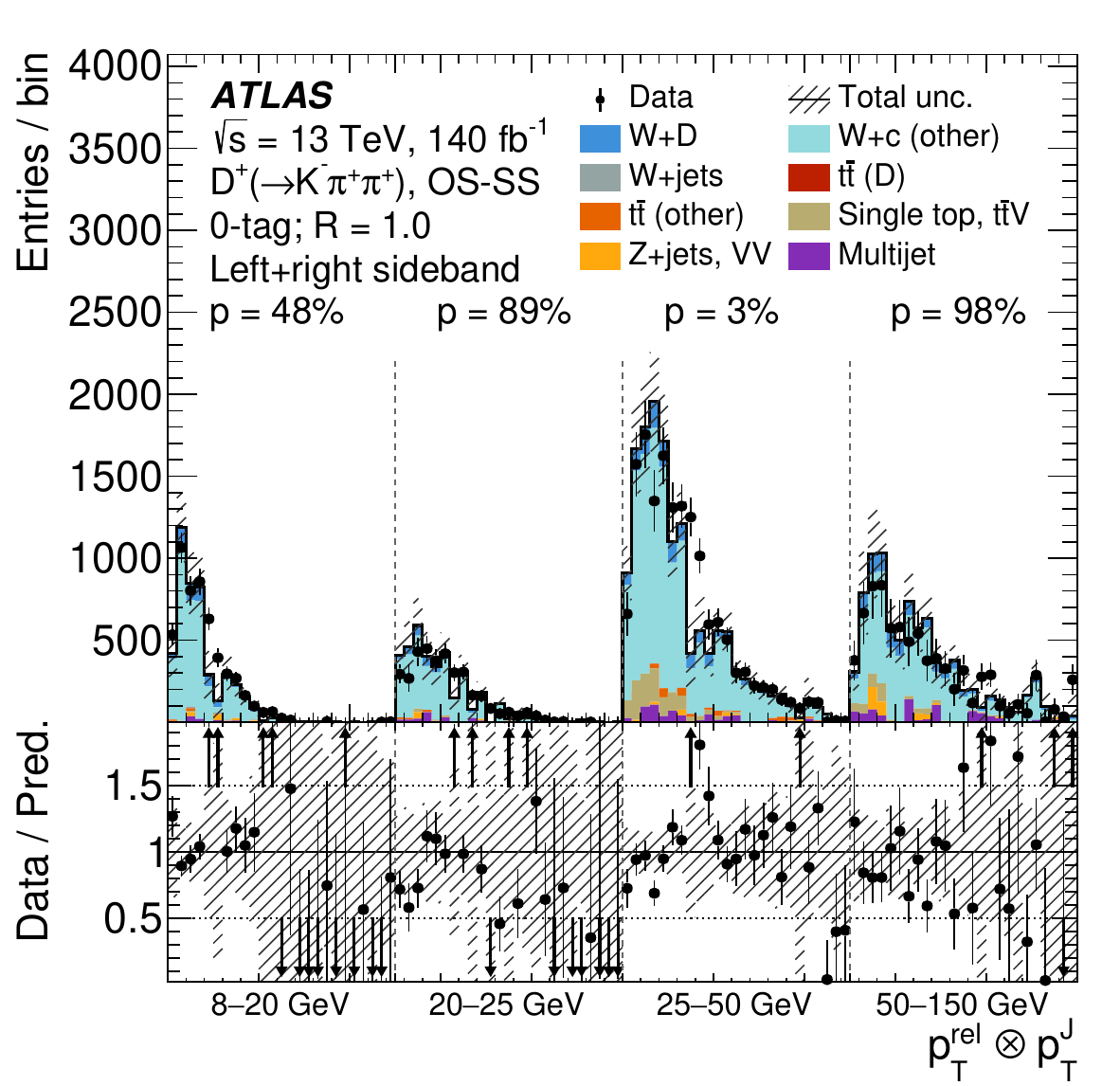}
}
\\
\subfloat[]{
\includegraphics[width=0.31\textwidth]{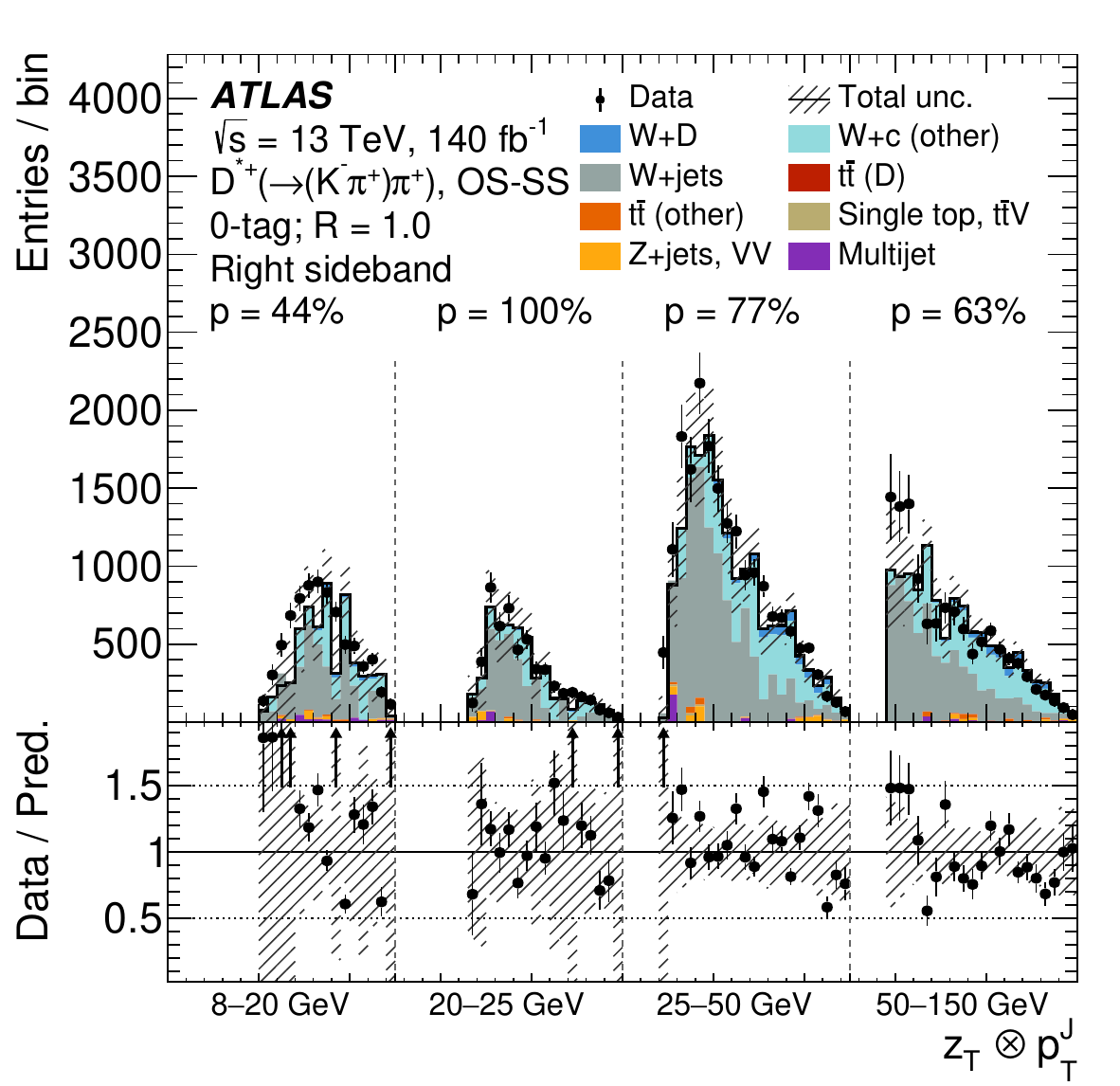}
}
\subfloat[]{
\includegraphics[width=0.31\textwidth]{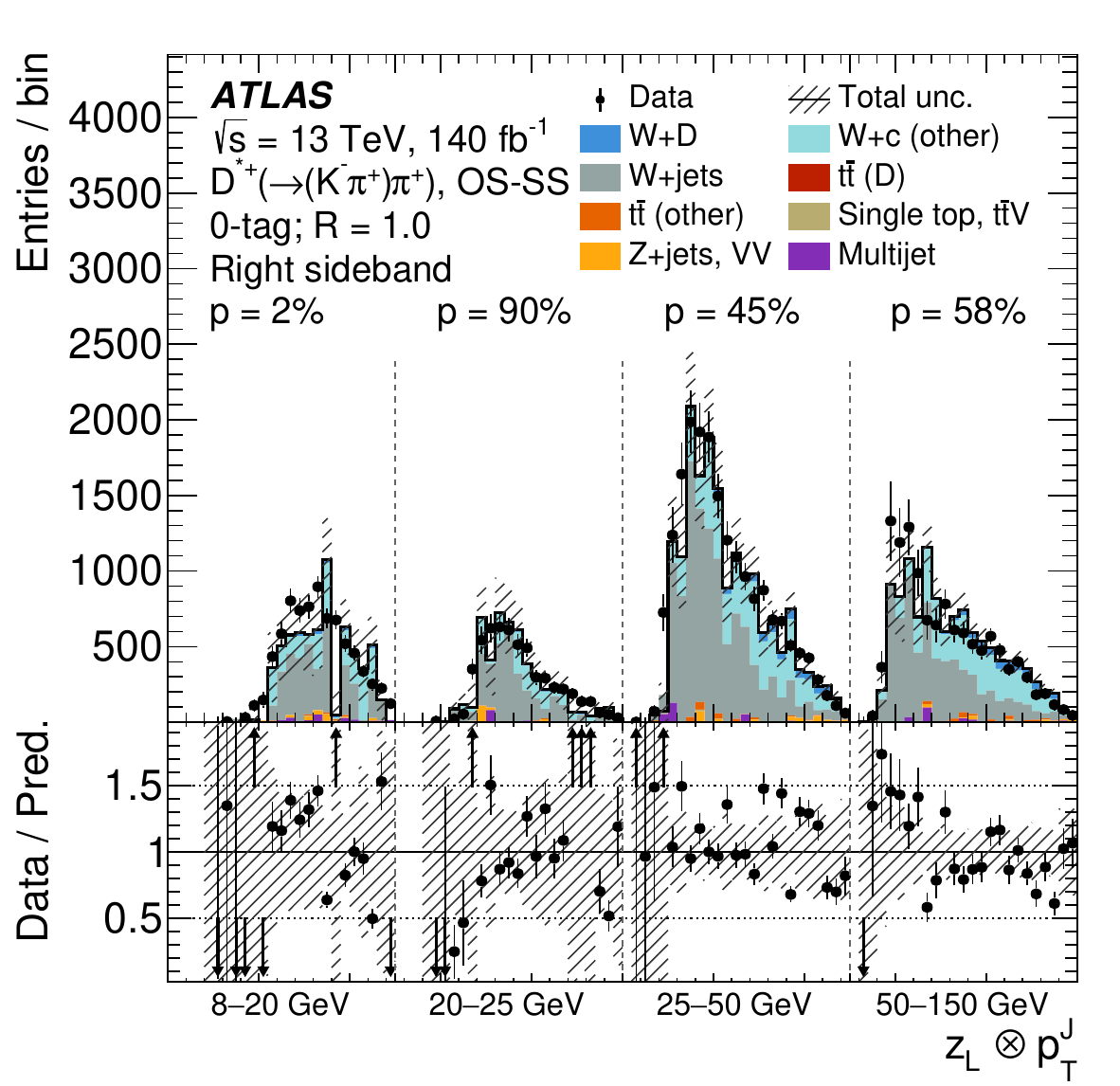}
}
\subfloat[]{
\includegraphics[width=0.31\textwidth]{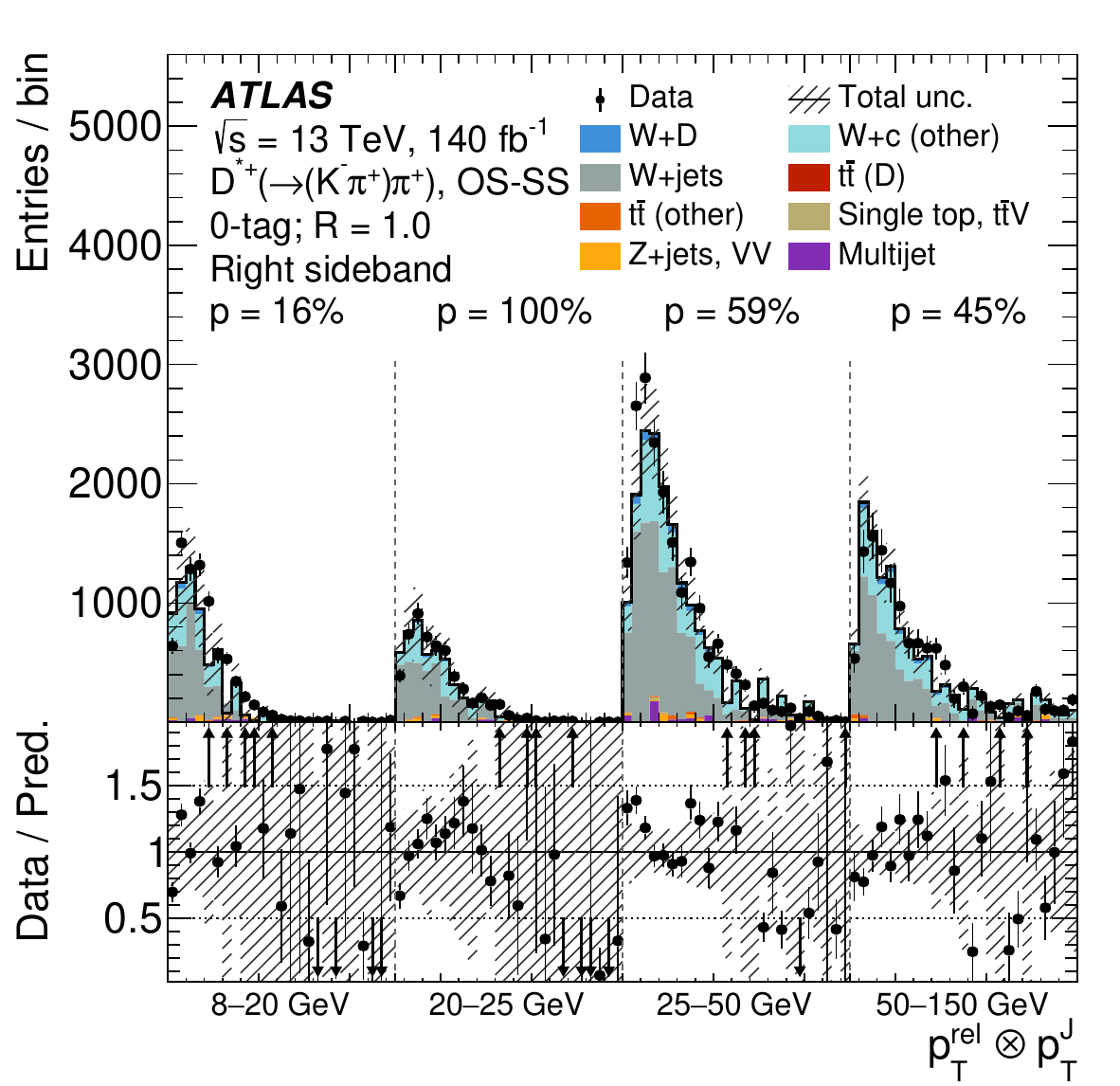}
}
\caption{Post-fit signal and background predictions (filled histograms) compared with data (black points)
in the \Dmeson mass sidebands for OS--SS candidates
associated with  $R=1.0$ \trackjets in the 0-tag region.
The left, middle and right columns show the $\zt \otimes \ptJ$, $\zl \otimes \ptJ$ and $\ptRel \otimes \ptJ$ distributions respectively.
The top row shows the \Dplus distributions in the combined left and right mass sidebands;
the bottom row shows the \DstarPlus distributions in the right mass sideband.
The horizontal axis runs over the bins of the fragmentation observable for each \ptJ interval in turn (the intervals are labelled below the axis and separated by dashed lines); within each interval the observable increases from left to right.
The error bars on the data show the statistical uncertainty.
The hatched bands show the combined statistical and systematic uncertainty obtained from the profile likelihood fit to the invariant mass of the candidate secondary vertex.
The stacked components are defined in \Sect{\ref{sec:massFit:signalAndBackgroundModeling}}.
For each \ptJ interval used in the measurement, the $p$-value of the post-fit $\chi^2$ is given; it is computed with the full covariance of the prediction from all bins entering the unfolding, including those with $z < z^{\textrm{unbiased}}$.
Arrows in the ratio panels indicate data points outside the displayed range.
}
\label{fig:frag_observables_R10:postfit_0tag_Sidebands}
\end{figure}

\Fig{\ref{fig:frag_observables_R10:postfit_0tag_Sidebands}}
shows the SB distributions of the three fragmentation observables for \Dplus and \DstarPlus
candidates associated with $R=1.0$ jets in the 0-tag  region.  For the \Dplus channel the left and right sidebands are combined, while for the \DstarPlus channel only the right SB is available (\Sect{\ref{sec:frag_observables:define_observables}}).
The figure gives, for each \ptJ interval used in the measurement, the post-fit $\chi^2$ probability between data and MC
computed with all bins entering the unfolding and the full covariance of the post-fit prediction.  For all observables, \Dmeson channels, jet collections and tag regions, they range from 1.4\% to 99.9\%, indicating that the fragmentation observables are sufficiently well modelled for the backgrounds.  Although the statistical uncertainties in these distributions are large, the statistical power of the background data in sidebands is larger than that of the background contribution in the PR.  Therefore no additional \textit{ad hoc} systematic uncertainty in the shape of the background is introduced.

\begin{figure}[tbph]
\centering
\subfloat[]{
\includegraphics[width=0.31\textwidth]{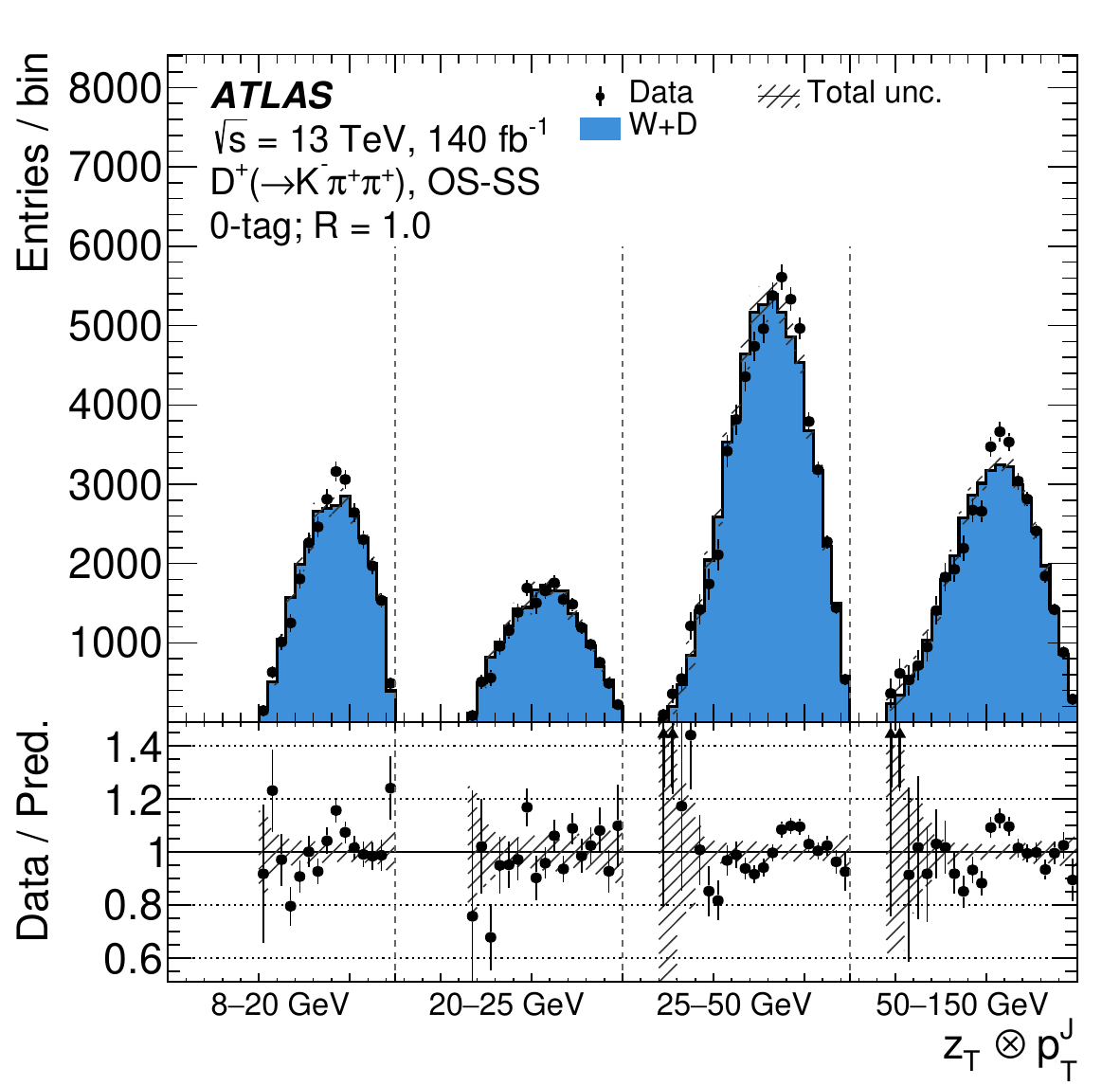}
}
\subfloat[]{
\includegraphics[width=0.31\textwidth]{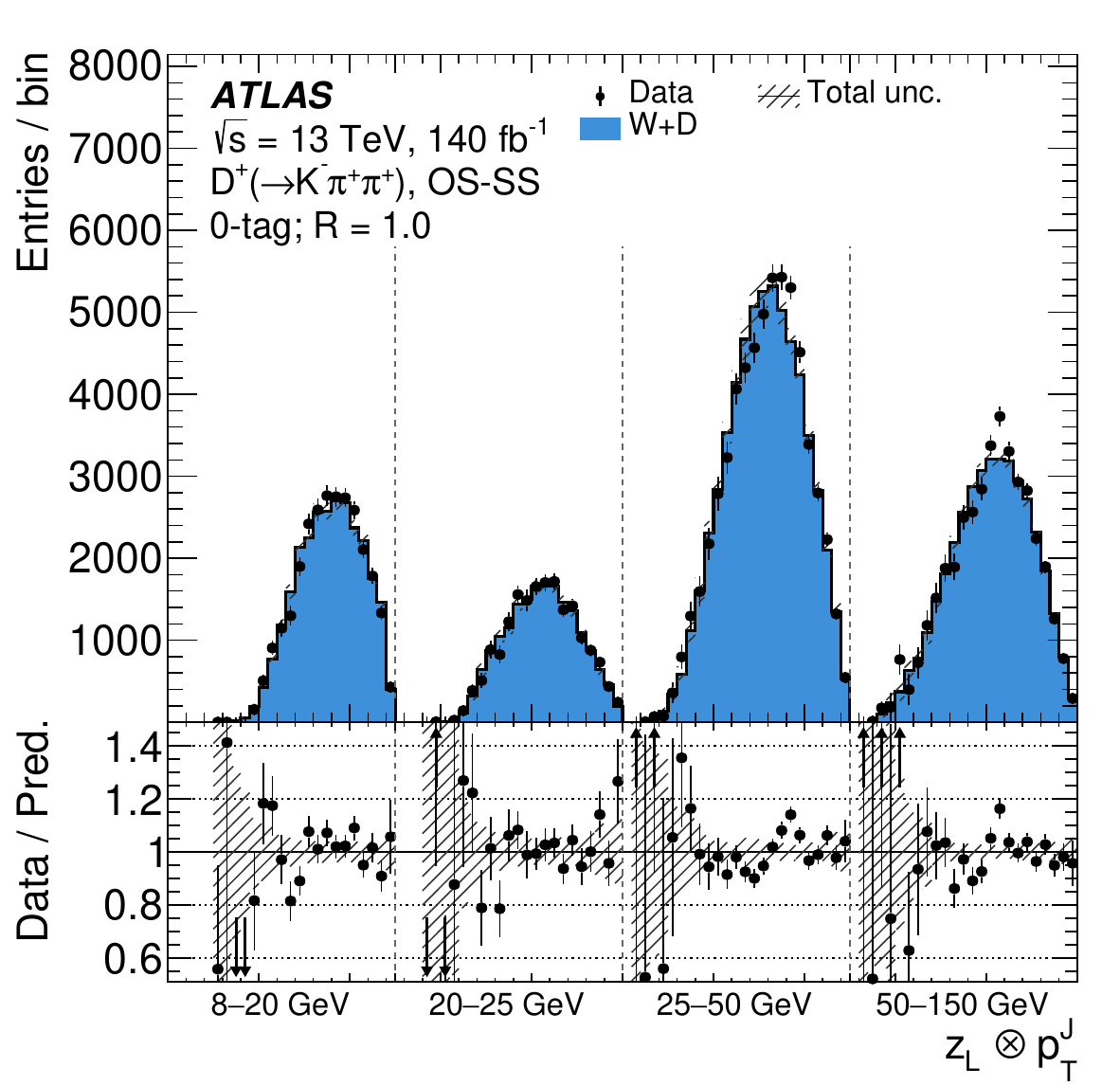}
}
\subfloat[]{
\includegraphics[width=0.31\textwidth]{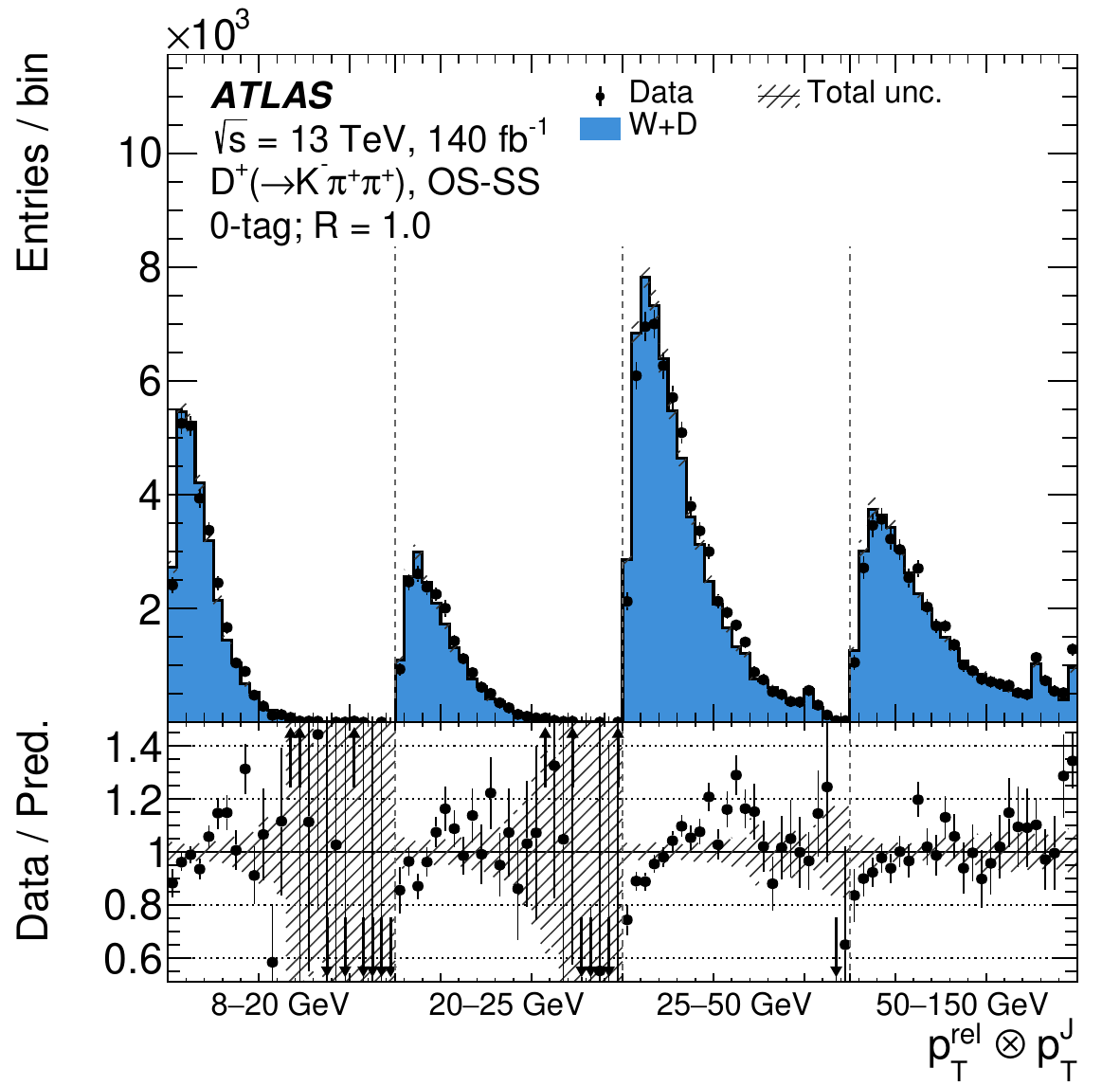}
}
\\
\subfloat[]{
\includegraphics[width=0.31\textwidth]{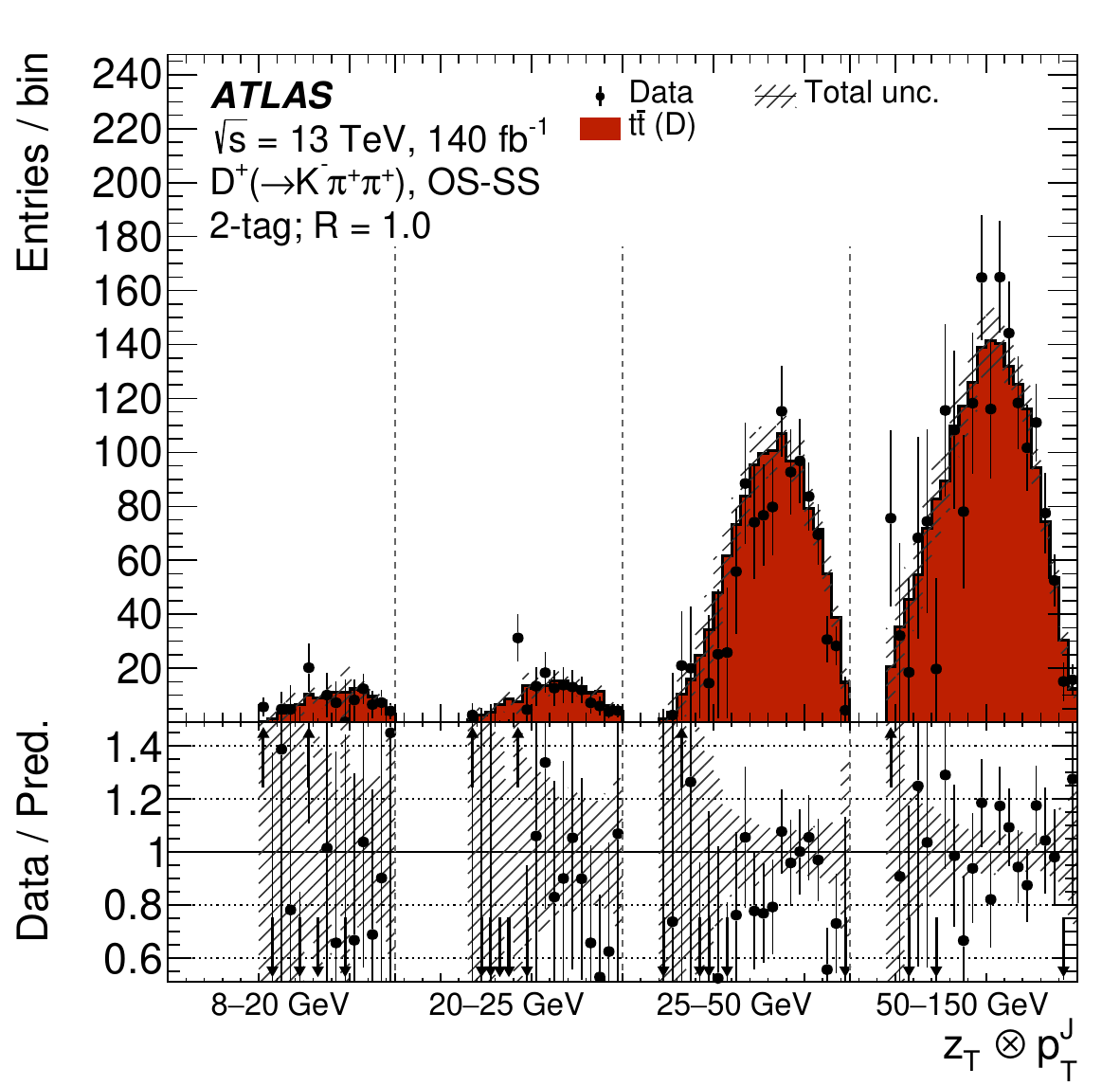}
}
\subfloat[]{
\includegraphics[width=0.31\textwidth]{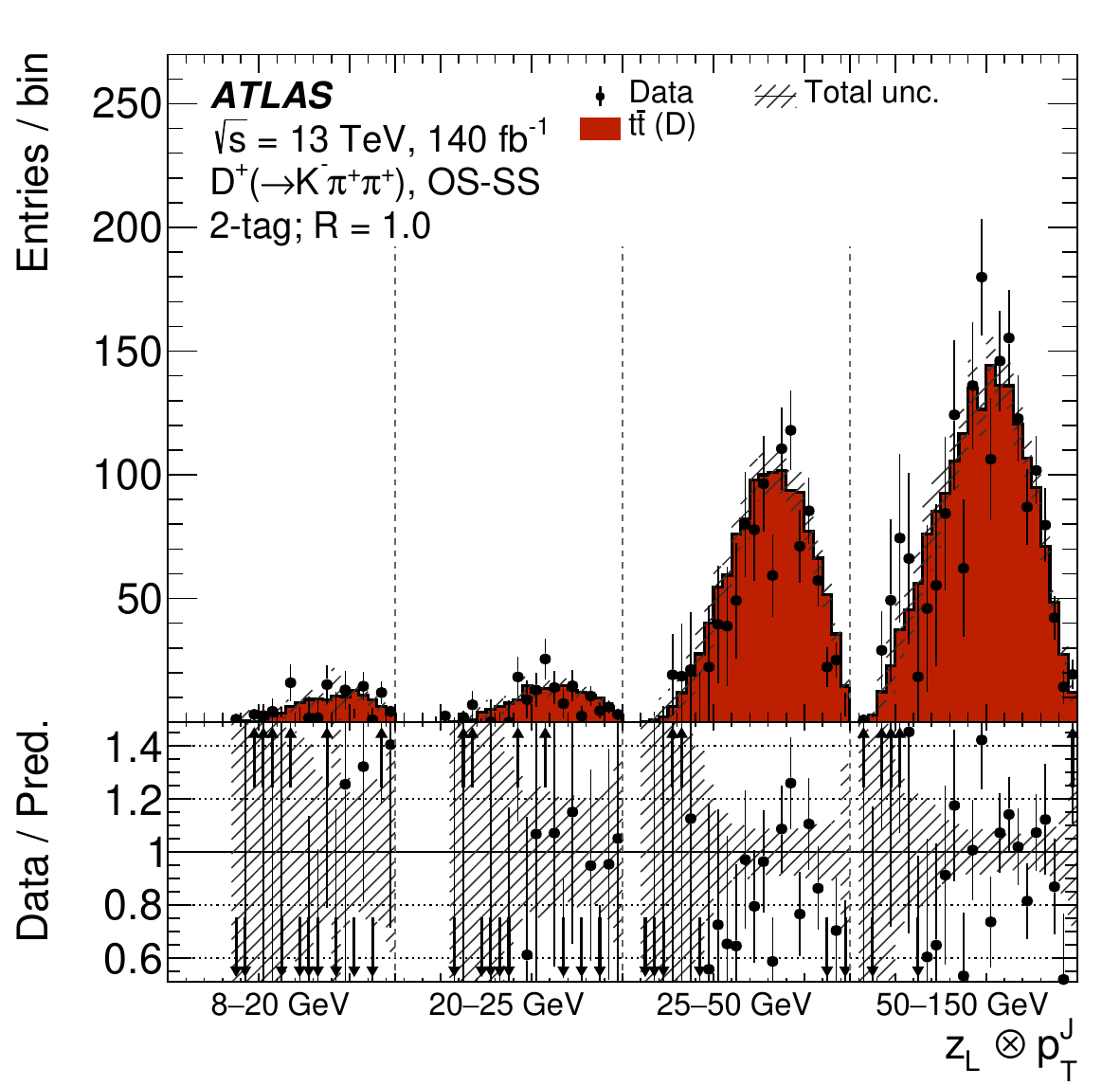}
}
\subfloat[]{
\includegraphics[width=0.31\textwidth]{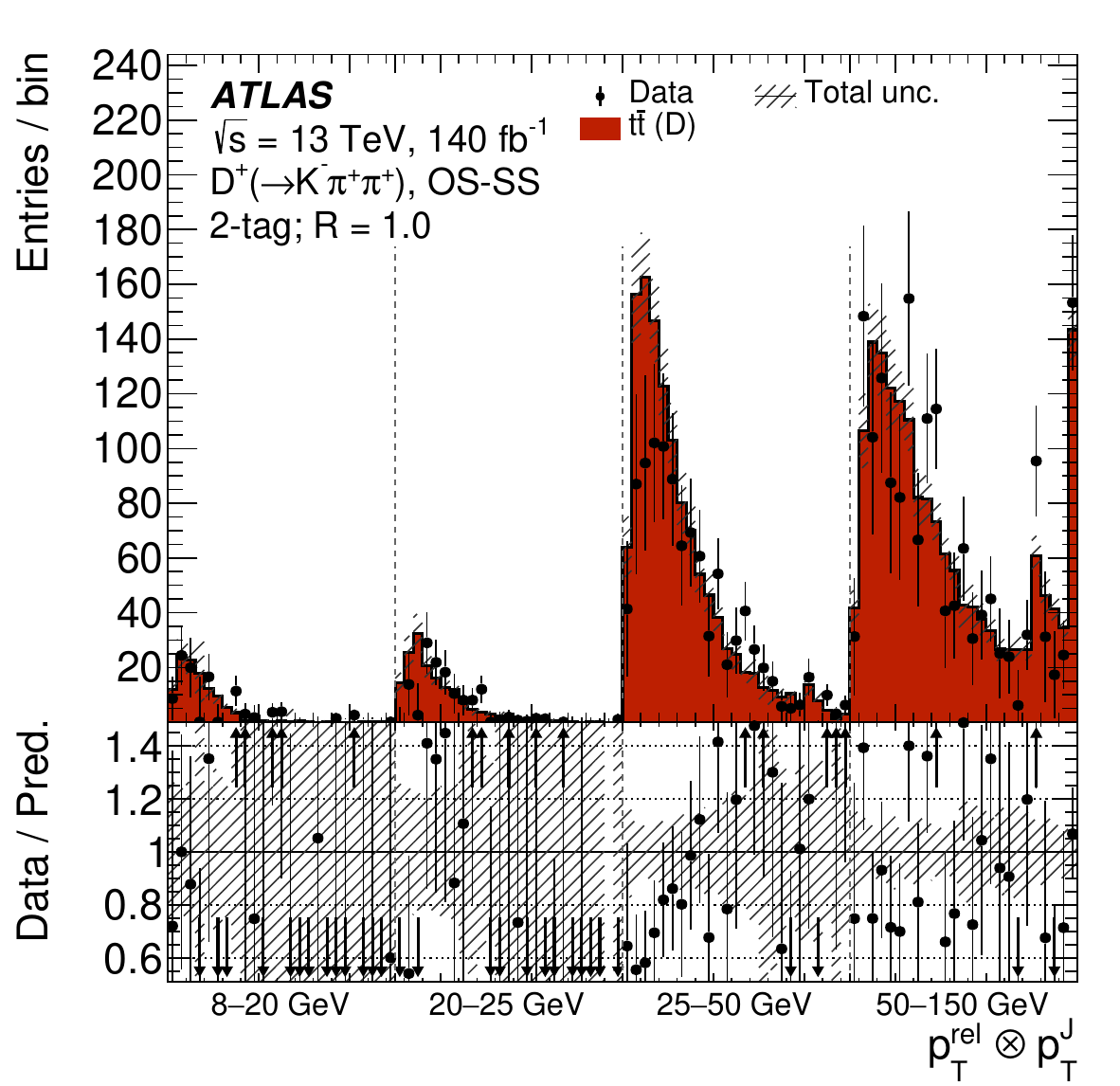}
}
\\
\caption{The background-subtracted data (black points) together with the post-fit MC signal templates (filled histograms) for the \Dplus candidates associated with $R=1.0$ \trackjets in the PR.
The top (bottom) row shows the 0-tag ($\geq 2$-tag) distributions; the left, middle and right columns show the $\zt \otimes \ptJ$, $\zl \otimes \ptJ$ and $\ptRel \otimes \ptJ$ distributions.
The horizontal axis runs over the bins of the fragmentation observable for each \ptJ interval in turn (the intervals are labelled below the axis and separated by dashed lines); within each interval the observable increases from left to right.
The error bars on the data include the statistical uncertainty of the subtracted background prediction.
The hatched bands show the combined statistical and systematic uncertainty obtained from the profile likelihood fit to the invariant mass of the candidate secondary vertex.
Arrows in the ratio panels indicate data points outside the displayed range.
}
\label{fig:frag_observables_R10:postfit_fragvar_subtracted}
\end{figure}

\begin{figure}[tbph]
\centering
\subfloat[]{
\includegraphics[width=0.31\textwidth]{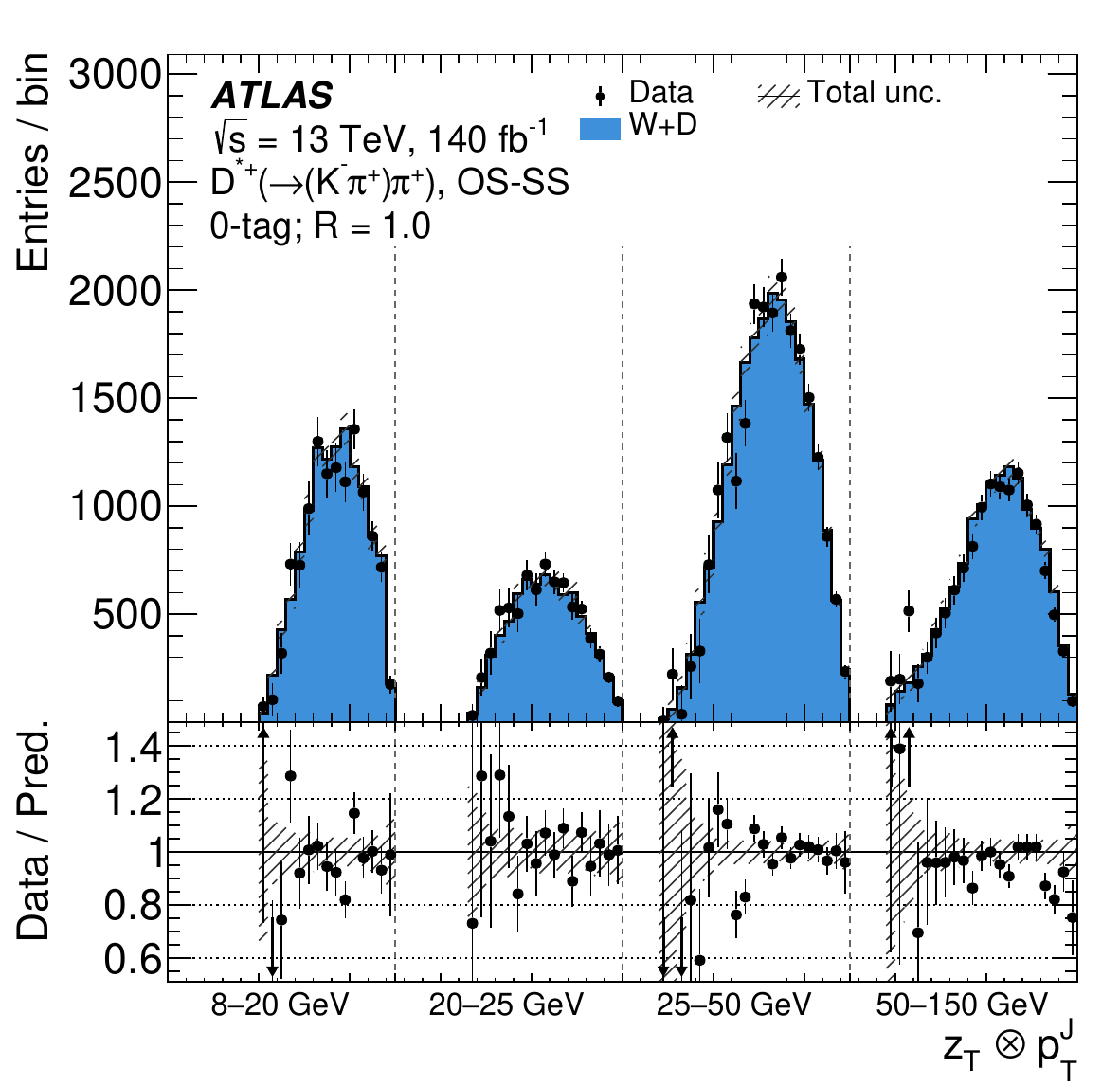}
}
\subfloat[]{
\includegraphics[width=0.31\textwidth]{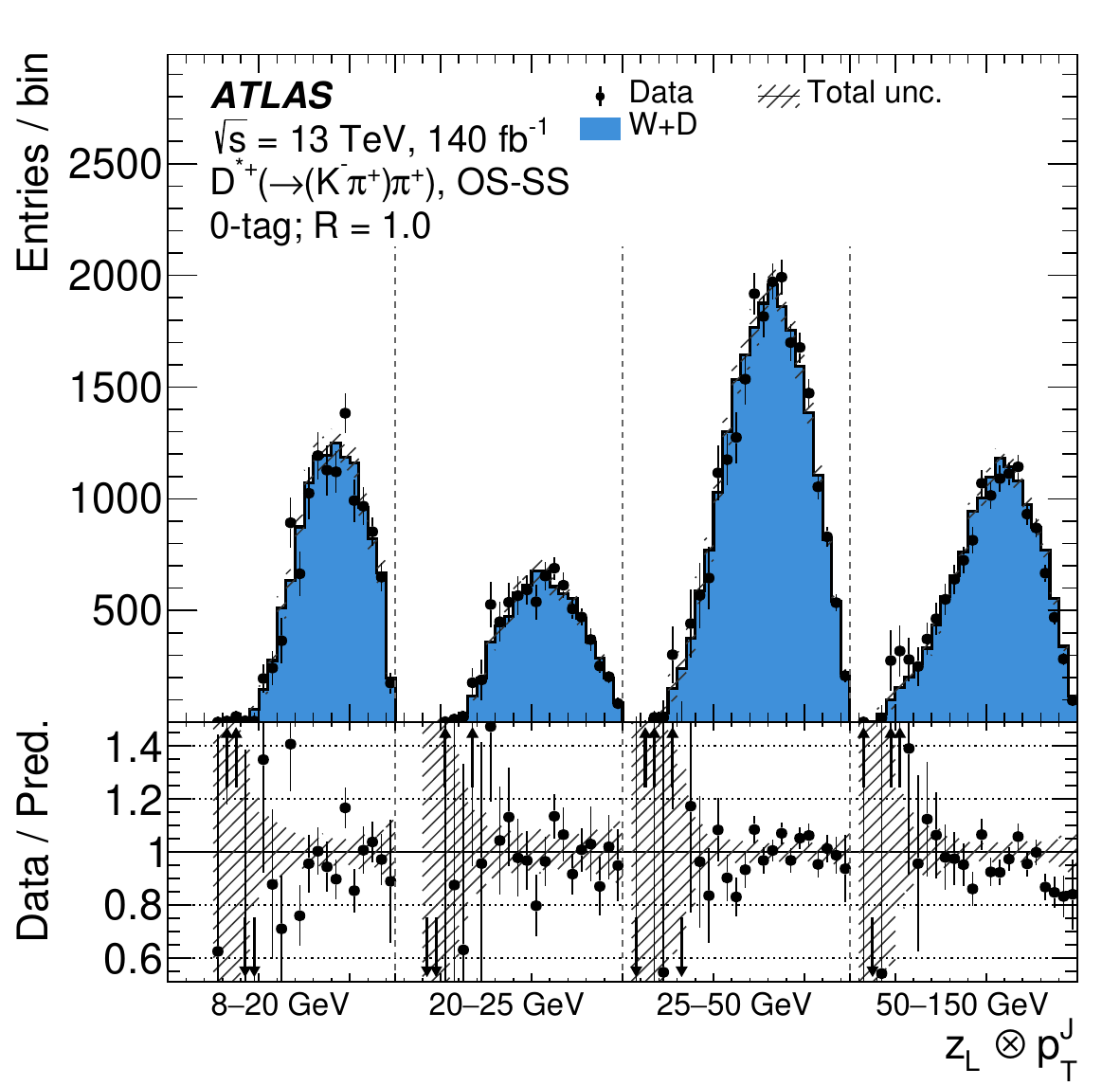}
}
\subfloat[]{
\includegraphics[width=0.31\textwidth]{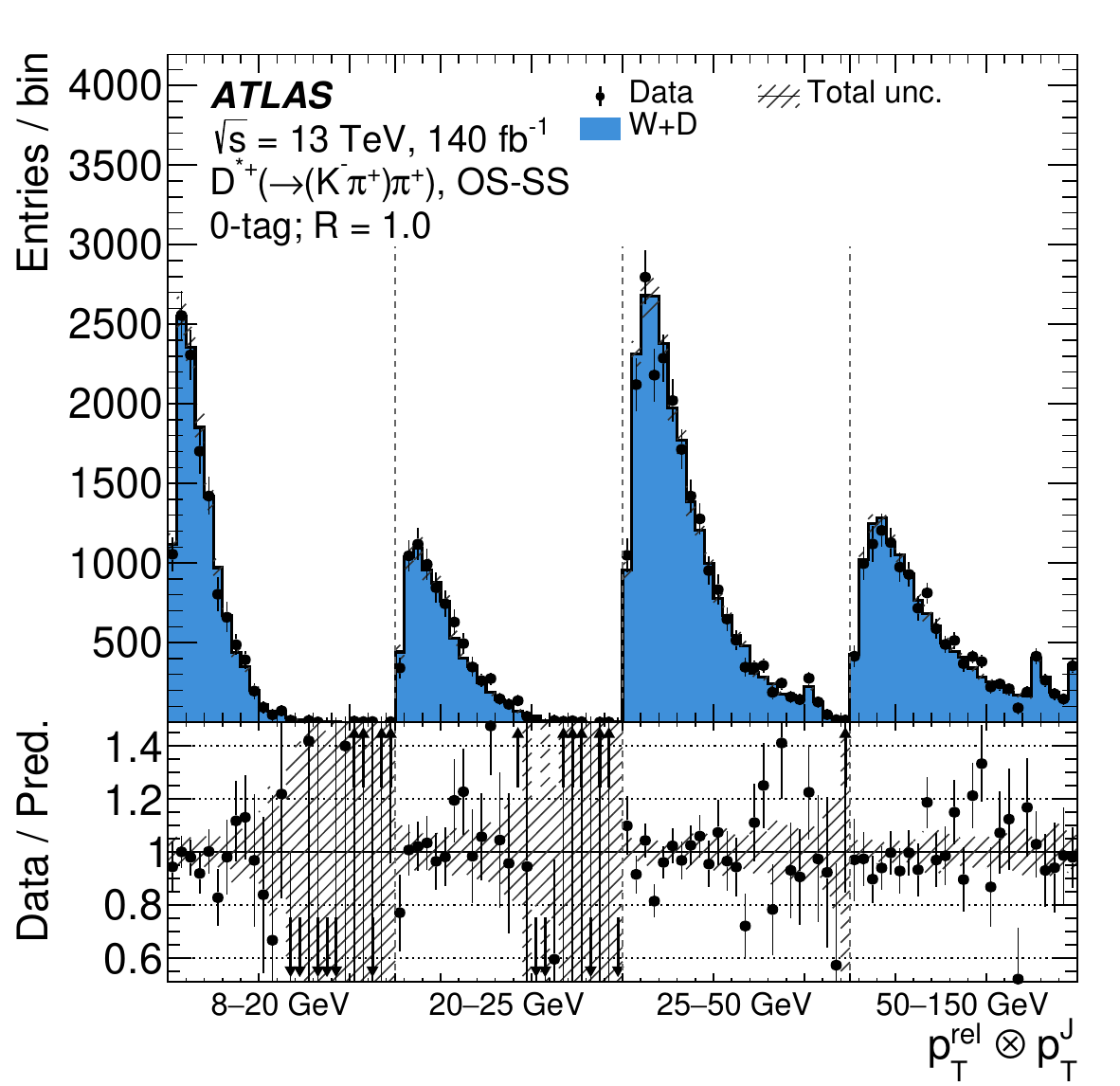}
}
\\
\subfloat[]{
\includegraphics[width=0.31\textwidth]{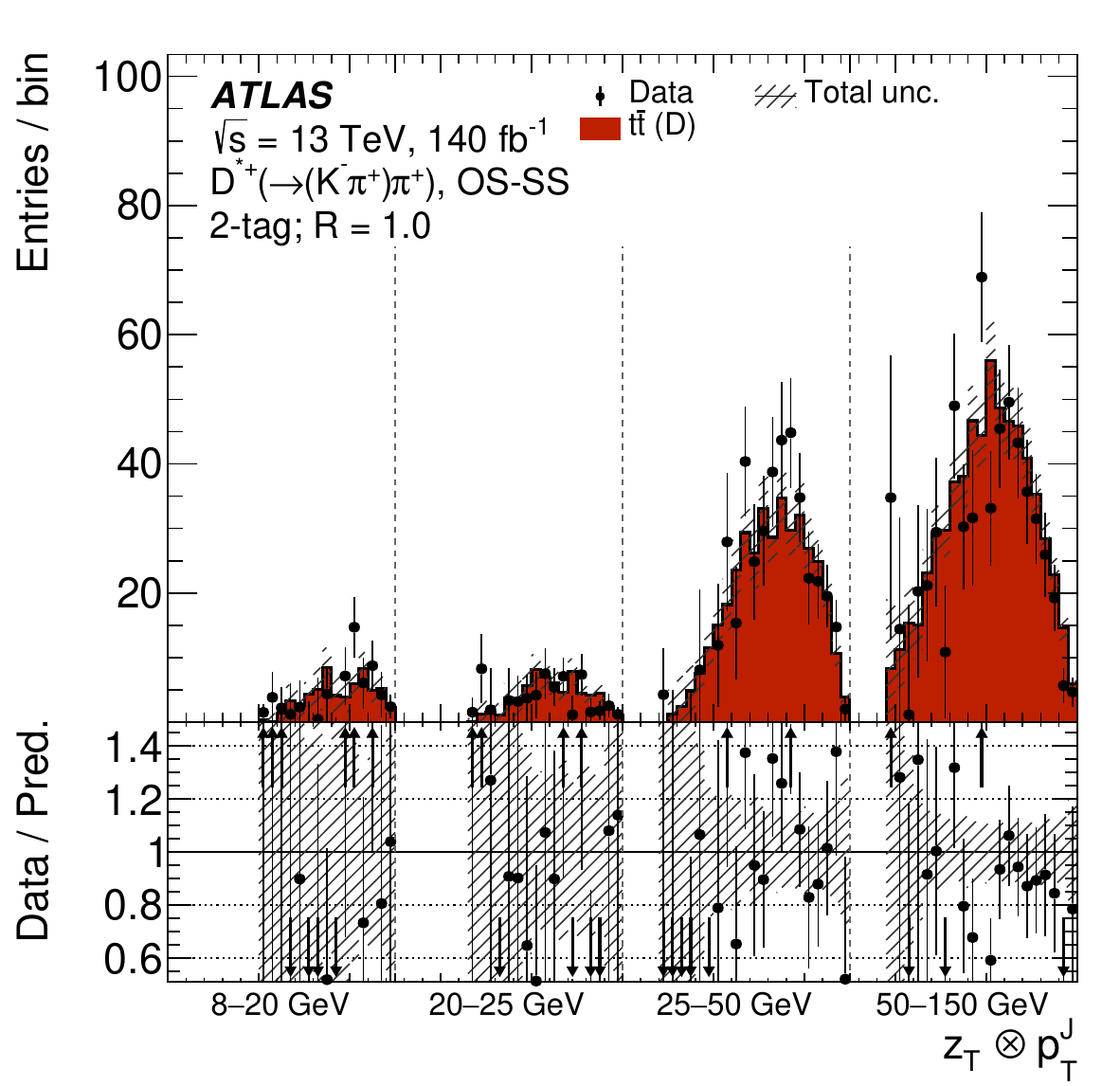}
}
\subfloat[]{
\includegraphics[width=0.31\textwidth]{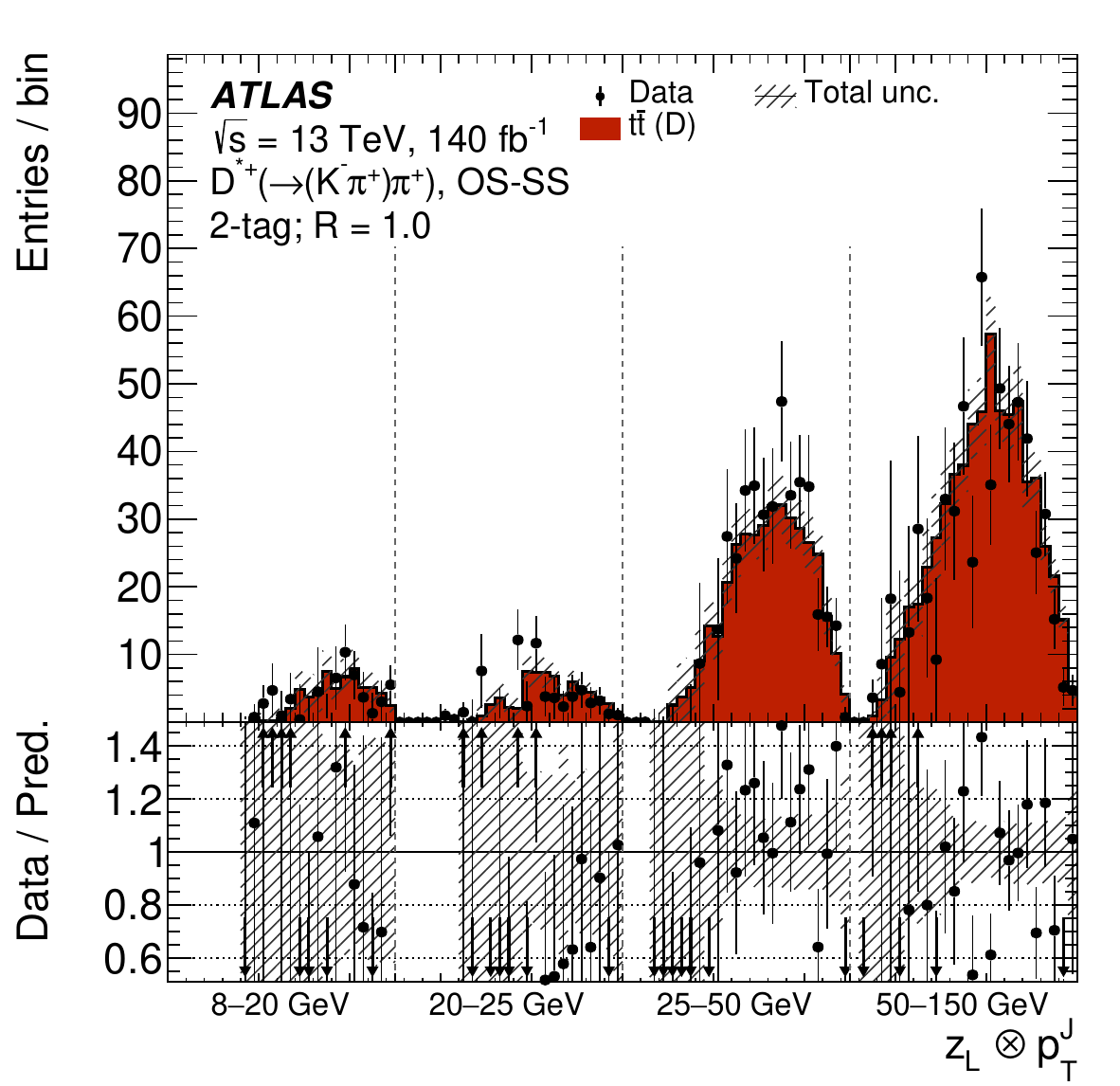}
}
\subfloat[]{
\includegraphics[width=0.31\textwidth]{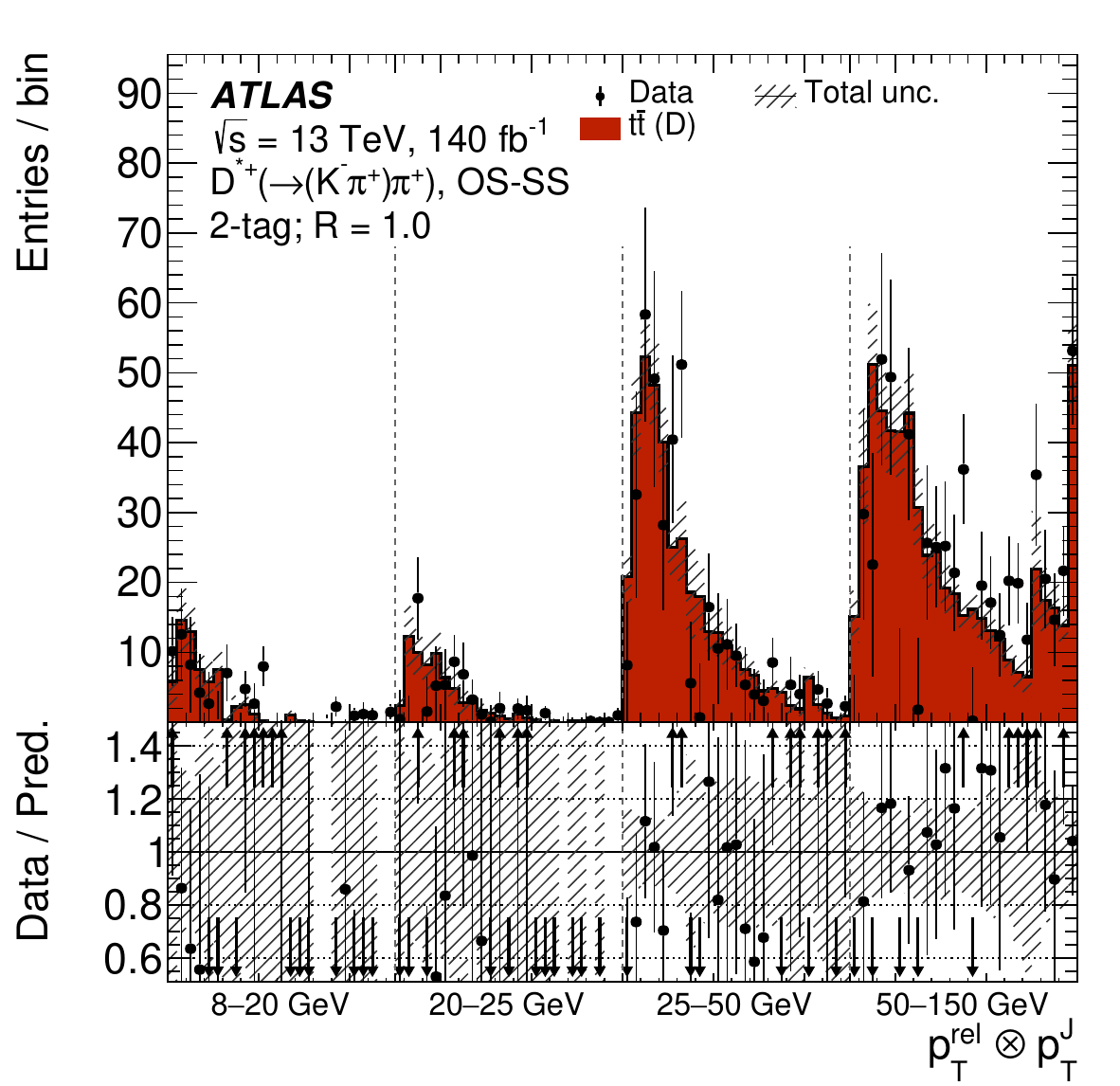}
}
\\
\caption{The background-subtracted data (black points) together with the post-fit MC signal templates (filled histograms) for the \DstarPlus candidates associated with $R=1.0$ \trackjets in the PR.
The top (bottom) row shows the 0-tag ($\geq 2$-tag) distributions; the left, middle and right columns show the $\zt \otimes \ptJ$, $\zl \otimes \ptJ$ and $\ptRel \otimes \ptJ$ distributions.
The horizontal axis runs over the bins of the fragmentation observable for each \ptJ interval in turn (the intervals are labelled below the axis and separated by dashed lines); within each interval the observable increases from left to right.
The error bars on the data include the statistical uncertainty of the subtracted background prediction.
The hatched bands show the combined statistical and systematic uncertainty obtained from the profile likelihood fit to the invariant mass of the candidate secondary vertex.
Arrows in the ratio panels indicate data points outside the displayed range.
}
\label{fig:frag_observables_R10:postfit_fragvar_subtracted_dstar}
\end{figure}

\Figs{\ref{fig:frag_observables_R10:postfit_fragvar_subtracted}}{\ref{fig:frag_observables_R10:postfit_fragvar_subtracted_dstar}}
show the
background-subtracted data, together with the post-fit MC signal template, for the distributions presented in \Figs{\ref{fig:frag_observables:R10_postfit_fragvar}}{\ref{fig:frag_observables:R10_postfit_fragvar_dstar}}.
The background-subtracted data are used in the unfolding procedure described in the next section.  The black points are the detector-level input data.  The coloured histograms (blue for the 0-tag case and red for the $\geq 2$-tag case) are the detector-level inputs to the response matrix.
Overall, the MC provides a reasonable description of the data, although the \Dplus \ptRel distributions peak at a higher value in data than in MC and the 0-tag \Dplus region \zt and \zl distributions show some differences in shape between data and MC.  Modelling in the \DstarPlus channel appears slightly better than in the \Dplus channel, although the statistical power of the \DstarPlus data is lower, making the comparisons less incisive.   Within the larger statistical uncertainties of the $\geq 2$-tag case, data and MC agree well.  Results for the other
jet collections show similar trends.

%
%

\FloatBarrier


%
\section{Unfolding}
\label{sec:unfolding}

Background-subtracted distributions of the three fragmentation observables (\Figs{\ref{fig:frag_observables_R10:postfit_fragvar_subtracted}}{\ref{fig:frag_observables_R10:postfit_fragvar_subtracted_dstar}}) are
unfolded to particle level,  correcting for detector effects such as
inefficiencies due to the \Dmeson selection criteria
and for migrations caused by the finite resolution of the detector.
The measured distribution of the unfolding variable $\mathbf{y}$
is related to the true particle-level distribution $\mathbf{x}$ of that
variable via the matrix equation

$$
\mathbf{
y = Ax
}
$$

where the matrix $\mathbf{A}$ is the response matrix, which is obtained from simulation.
Unfolding is performed using iterative Bayesian unfolding as implemented in the RooUnfold package~\cite{Adye:2011gm}.

For each jet collection, separate unfolding procedures are performed for each of the three fragmentation observables and separately for the \Dplus and \DstarPlus channels and for
the 0-tag and $\geq 2$-tag distributions.  Signal for the 0-tag distributions is defined to be jets produced in \Wplusc events associated with a \Dmeson
while the signal for the $\geq 2$-tag region is defined to be
jets in \ttbar events with a \Dmeson.

True particle-level distributions are constructed using MC events that pass the fiducial requirements described here.
Events are required to have an electron or muon that originates from a decay of the \Wboson boson (in \ttbar events, of the top quark) and not from the decay of a $\tau$ lepton. Events in which the \Wboson boson decays into a $\tau$ lepton are therefore outside the fiducial region and are subtracted as a background.
The lepton is dressed with nearby photons.
Jets are built with the \antikt algorithm from stable particles, defined as those with a mean proper decay length $c\tau > \SI{10}{\mm}$,
excluding particles from pile-up interactions.
Reconstruction-level \trackjets are unfolded to \chjets with the same radius parameter $R$, and reconstruction-level pflow jets
to particle jets with a radius parameter of $R=0.4$.
\Chjets are clustered from all stable charged particles except muons, and particle jets from all stable particles except
muons and neutrinos. No \pt threshold is applied to these particles.
\Dmeson mesons that do not originate from $b$-hadron decays are matched to the closest jet within $\DeltaR < R$.
No flavour labelling or $b$-tagging is applied at particle level. The $c$-jet is defined by the matched \Dmeson meson,
and the \Wplusc and \ttbar measurements are defined by the production process.
The requirement that the \Dmeson decay in the mode \DmesontoKpipi is imposed to ensure
that the \Dmeson decay does not include any neutral particles and that
therefore the full momentum of the
\Dmeson is included in the \trackjet reconstruction.
Since electrons are included in the particle-level jets and muons are not, the requirement $\DeltaR(\mathrm{Jet},\ell) > 1.4R$ removes jets close to the lepton, so that the measured distributions do not depend on the lepton flavour. In simulation, the ratio of the numbers of candidates in the electron and muon channels becomes independent of $\DeltaR(\mathrm{Jet},\ell)$ above about $1.4R$.
The particle-level fiducial event selection is summarised in \Tab{\ref{tab:unfolding:truthFiducial}}.
Reconstructed signal candidates whose particle-level event fails this selection are treated as a background in the likelihood fit (\Sect{\ref{sec:massFit:signalAndBackgroundModeling}}) and are therefore subtracted before the unfolding. The response matrix thus contains no fake contribution. Particle-level events that are not reconstructed are accounted for by the efficiency correction of the unfolding.

\begin{table}[tbhp]
\caption{Definition of the particle-level fiducial region.  Here $R$ is the radius parameter associated with the \antikt jet collection used for the measurement.  \Chjets are used for $R=0.6$, 0.8 and 1.0.  Particle jets (constructed from both charged and neutral particles) are used for $R=0.4$.}
\label{tab:unfolding:truthFiducial}
\renewcommand{\arraystretch}{1.3}
\centering
\begin{tabular}{ll}
\toprule
Object & Cut \\
\midrule
\multirow{3}{*}{Lepton} & From \Wboson decay, not via $\tau$ \\
& $\ptell > \SI{30}{\GeV}$ \\
& $ |\etaell|  < 2.5 $\\
\hline
\multirow{4}{*}{\Dmeson} & \DmesontoKpipi \\
& $\SI{8}{\GeV} \le \ptD < \SI{150}{\GeV}$ \\
& $|\etaD| < 2.2$ \\
& Not from $B$ decay \\
\hline
\multirow{2}{*}{\antikt \chjet} & $\SI{8}{\GeV} \le \ptJ < \SI{150}{\GeV}$ \\
& $ |\etaJ|  < 2.5 - R$ \\
\multirow{2}{*}{\antikt particle jet} & $\SI{20}{\GeV} \le \ptJ < \SI{150}{\GeV}$ \\
& $ |\etaJ|  < 2.5 - R$ \\
\midrule
Lepton--jet overlap & $\DeltaR($Jet,$\ell)>1.4R$ \\
\hline
\Dmeson + Jet & $ 0.16 \le \zt <  1.0 $\\
\bottomrule
\end{tabular}
\end{table}

\subsection{The response matrix}
The response matrix $\mathbf{A}$ and the particle-level prior $\mathbf{x}$
that enter the iterative Bayesian unfolding procedure are constructed
using MC samples.
For \Wplusc events, the baseline response matrix and particle-level prior are constructed
using the  \genamcPyFx \WplusDmeson samples; an alternative response matrix used to assess systematic uncertainties is created using the \genSh sample.
For jets containing a \Dmeson produced in \ttbar events, the baseline is constructed using the
\genPowPy \ttbar sample; alternatives are
constructed using the \genPowHseven and \genaMCPy \ttbar samples.

\begin{figure}[tbph]
\centering
\subfloat[]{
\includegraphics[width=0.33\textwidth]{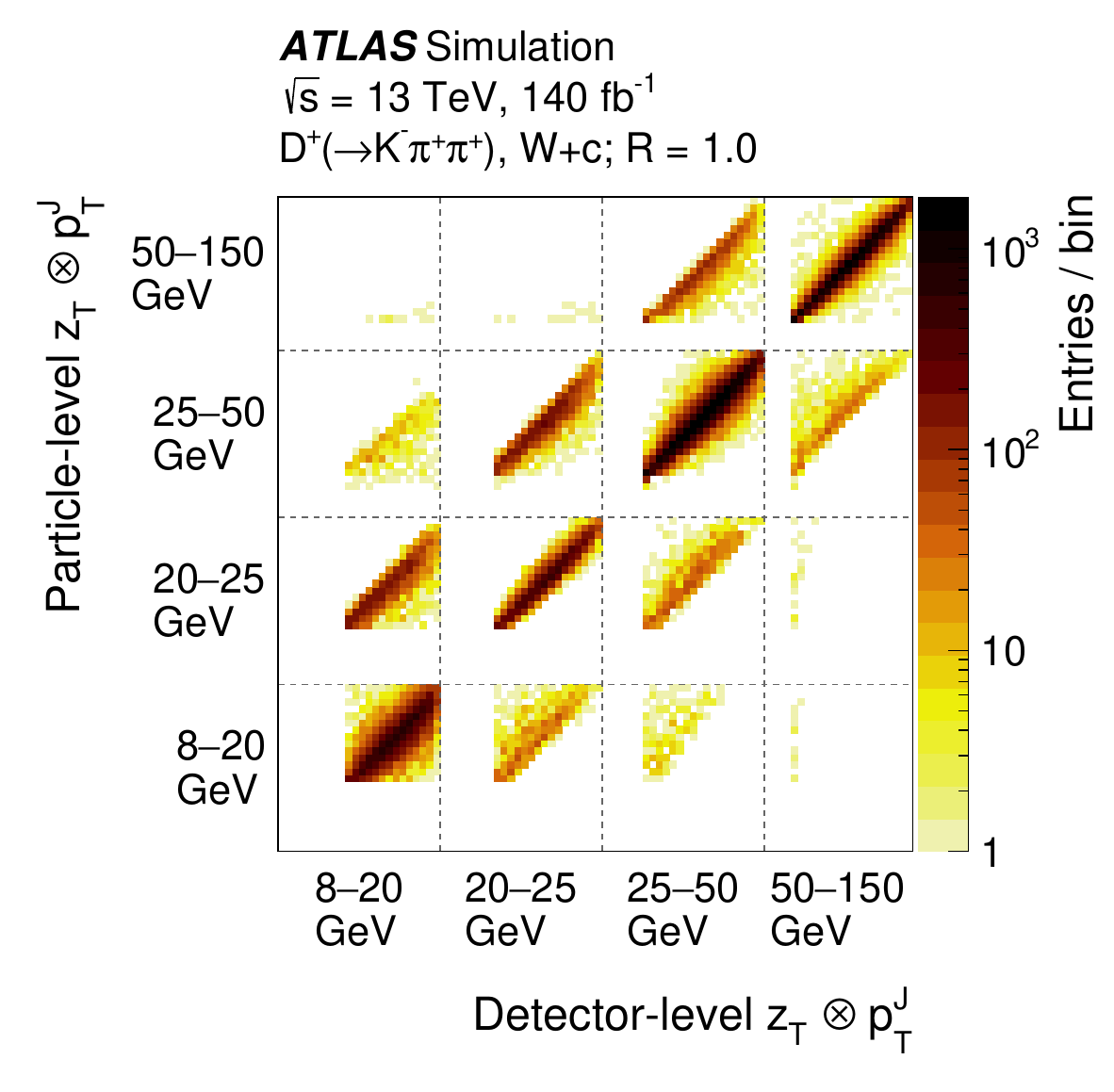}
\label{fig:unfolding:response_R10_MG_Dplus_0tag_zt}
}
\subfloat[]{
\includegraphics[width=0.33\textwidth]{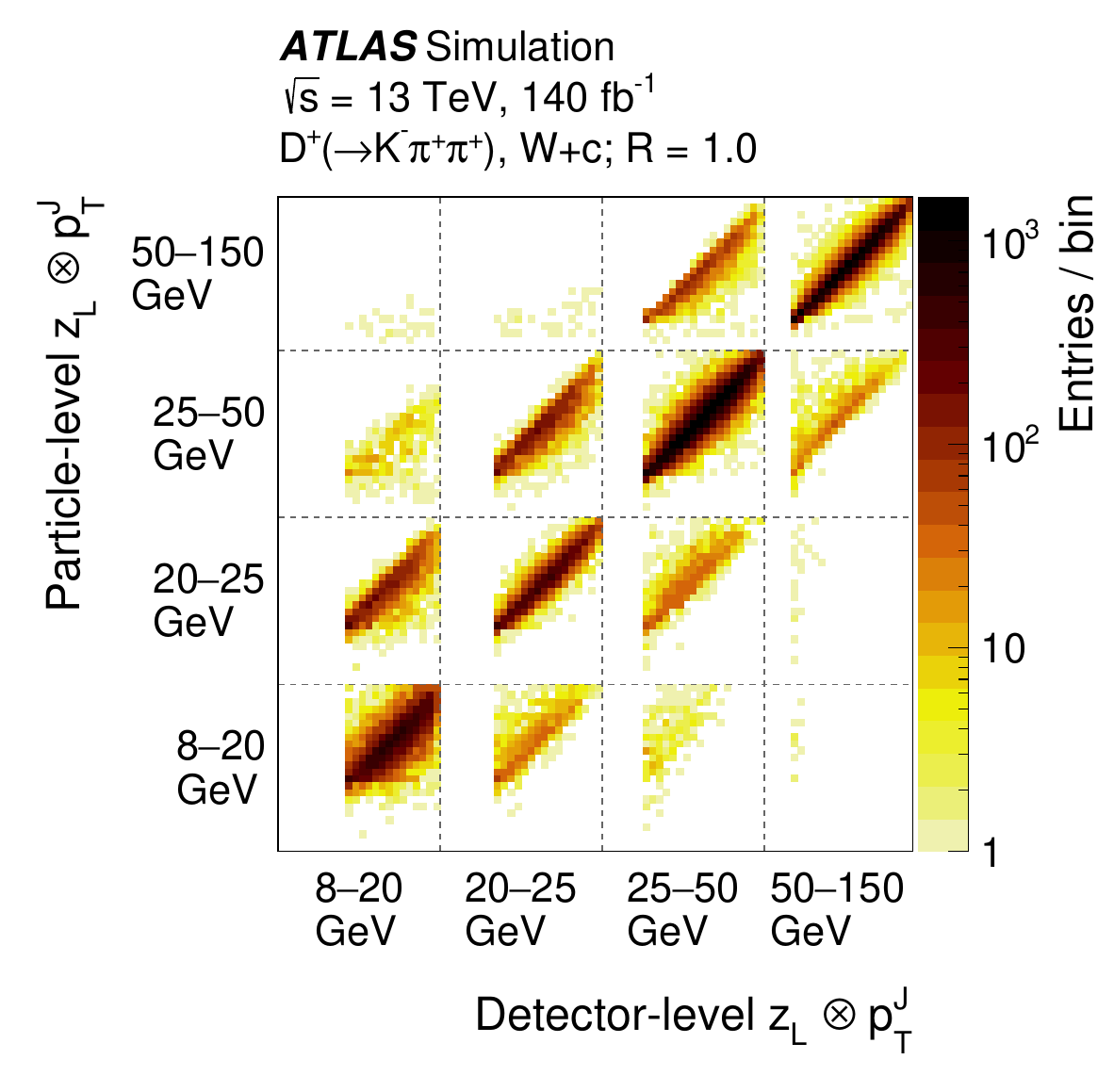}
\label{fig:unfolding:response_R10_MG_Dplus_0tag_zl}
}
\subfloat[]{
\includegraphics[width=0.33\textwidth]{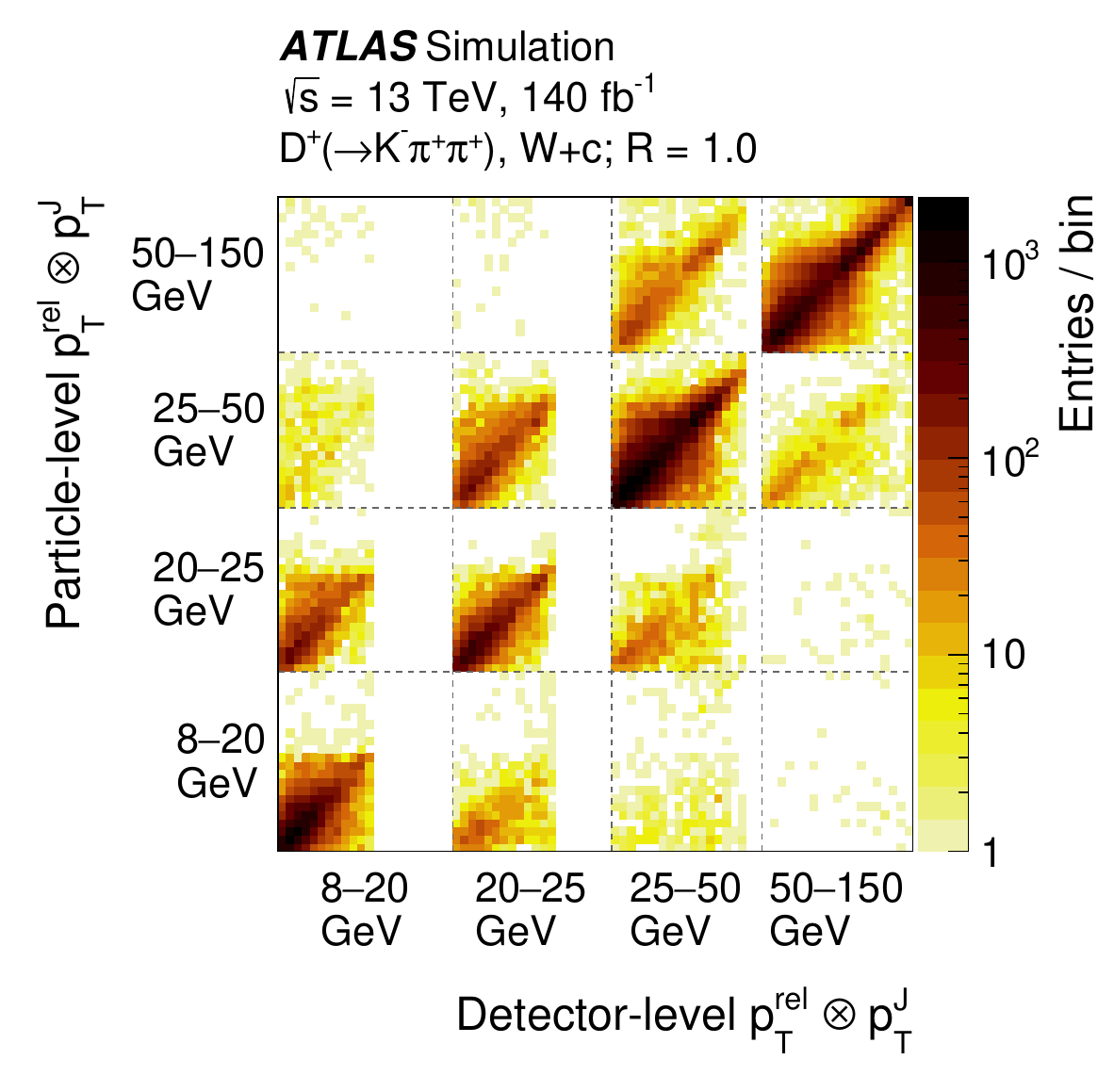}
\label{fig:unfolding:response_R10_MG_Dplus_0tag_ptRel}
}
\caption{The baseline response matrix for
\Dplus mesons associated with  $R=1.0$ \trackjets in the 0-tag region for
\protect\subref{fig:unfolding:response_R10_MG_Dplus_0tag_zt} \zt,
\protect\subref{fig:unfolding:response_R10_MG_Dplus_0tag_zl} \zl and
\protect\subref{fig:unfolding:response_R10_MG_Dplus_0tag_ptRel} \ptRel,
in the binning used in the unfolding (\Sect{\ref{section:final_config}}).
The detector-level (particle-level) unfolding observable is shown on the horizontal (vertical) axis:
the bins of the fragmentation observable are repeated for each \ptJ interval in turn, the intervals are labelled
at the axes and separated by dashed lines, and within each interval the observable increases from left to right
(bottom to top). The entries are the numbers of simulated signal candidates per bin, normalised to the integrated
luminosity of the data. Detector-level bins that are not used in the unfolding (at low \zt and \zl and at high \ptRel) are empty.
}
\label{fig:unfolding:response_R10_0tag}
\end{figure}

\Fig{\ref{fig:unfolding:response_R10_0tag}}  shows
the baseline response matrices associated with $R=1.0$ \trackjets for the three unfolding variables for the 0-tag case,
in the binning used in the unfolding (\Sect{\ref{section:final_config}}).
The response matrices consist of 16 blocks, corresponding to the four particle-level and four detector-level \ptJ intervals.  Each block is largely diagonal, although off-diagonal migration over multiple bins is observed.
Migration between \ptJ blocks is significant.
Response matrices associated with $R=0.6$ and $R=0.8$ \trackjet collections look similar to those for $R=1.0$.
Pflow jets with $R=0.4$ are only unfolded for $\ptJ \geq \SI{25}{\GeV}$. The response
matrices for these jets therefore have no entries in the two lowest \ptJ intervals.

\subsection{Propagation of uncertainties}
\label{sec:unfolding:uncertainties}
\label{section:prop_uncert}
Correlated uncertainties in the elements of the particle-level distribution $\mathbf{x}$
are provided as a covariance matrix that includes both statistical and systematic contributions.
The contributions to the covariance matrix are calculated as follows.

\textbf{Statistical uncertainties in the background-subtracted data:}
The regularisation provided by Bayesian iterative unfolding introduces correlations between bins of the unfolded distribution that depend on the statistical
uncertainty in each bin of the measured distribution.    The contribution of these uncertainties is propagated to the covariance matrix by generating
1000 replicas of the background-subtracted data where the number of entries in each measured bin is obtained from a normal distribution with mean equal to the measured number of background-subtracted events in the bin and with the standard deviation  equal to the uncertainty in that number.  Each replica is unfolded using the baseline response matrix and the covariance matrix is calculated from these unfolded replicas.

\textbf{Statistical uncertainties in the response matrix:}
Uncertainties in the response matrix due to finite MC sample size are also obtained using the bootstrap method.
One hundred replicas of the input MC sample are created by
replacing the event weight for each event with the product of the original weight and an integer drawn from a Poisson distribution with mean $N=1$.
Response matrices are constructed from these bootstrapped samples.  The covariance matrix is calculated using results obtained by
unfolding the background-subtracted data using these replicas.

\textbf{Nuisance parameter uncertainties obtained from the mass fit:}
The $N_{NP} \times N_{NP}$ correlation matrix returned by the profile likelihood fit
(where $N_{NP}$ is the number
of nuisance parameters) is used to
create a set of 1000 replica data samples.
Variations to signal and background yield-per-bin in the detector-level fragmentation distributions are drawn from a multivariate normal distribution where the $N_{NP}$ normally distributed variations all have mean values of zero and where their correlations are
defined by the correlation matrix returned by the profile likelihood fit.
These data replicas are then unfolded using the baseline response matrix and the covariance matrix for these replicas is calculated.

\textbf{Systematic uncertainties associated with the baseline signal MC:}
While the profile likelihood fit to the \Dmeson mass incorporates
nuisance parameters that describe QCD scale uncertainties in the background modelling, the signal yield in each \ptJ bin is a parameter of the fit and therefore is not profiled.  Uncertainties in the response matrix associated with the signal modelling are therefore introduced when the data are unfolded.
For each unfolding observable and jet collection, alternative response matrices are constructed by reweighting the signal MC samples using all eight combinations of variations of the renormalisation and factorisation scales by factors of 0.5 and 2, including those in opposite directions, and, for \ttbar, also the FSR variation with the parton-shower renormalisation scale multiplied by two and the A14 Var3c variations.  The data are then unfolded using these alternative response matrices.  The envelope of the variations of the unfolded samples is defined to be the $1\sigma$ uncertainty band.  The covariance matrix is calculated
using this $1\sigma$ band, assuming all bins in the unfolding observable are fully correlated.

\textbf{Difference in response between the baseline and alternative MC samples:}
Differences between the baseline MC and alternative MCs (see \Sect{\ref{sec:samples:mc}}) are evaluated
by constructing response matrices with the alternatives and
unfolding the data.
To isolate the effect of the difference in the detector response, the particle-level priors for the alternative samples are reweighted to match the baseline.
The covariance is calculated by taking
the difference between the unfolded result for the baseline and
for the alternative sample, taken to be fully correlated between
bins in the unfolding observable.

\textbf{Non-closure due to the choice of particle-level priors:}
The dependence of the unfolded result on the choice of particle-level prior is assessed by injecting alternative particle-level distributions.  For all three observables the alternatives are the variations of the Bowler parameter ($R_c = 1.0$, 1.5 and 1.9, \Sect{\ref{sec:samples:mc_truthlevel}}) available in the \genamcPyNLO sample.  Because none of the MC samples considered in this analysis  reproduce the observed \ptRel distributions, two additional alternatives are used for this observable, obtained by scaling the particle-level \ptRel of the baseline sample by 1.05 and 1.10. This scaling produces reconstruction-level distributions that match the central and $+1\sigma $ values of the mean \ptRel in the data.
Each varied particle-level distribution is folded with the nominal \PYTHIA[8] response and the resulting pseudo-data are unfolded using the nominal response with the number of iterations used for that distribution.  Because the pseudo-data are built from the nominal response, an unbiased procedure would recover the injected particle-level distribution. The residual difference, referred to as the non-closure, quantifies the sensitivity of the result to the fragmentation model used in the simulation.  The envelope of the non-closure over the set of variations is taken as a $1\sigma$ uncertainty and is added as an independent contribution to the covariance matrix.  Since the envelope is unsigned it defines no bin-to-bin correlation pattern, and this contribution is therefore taken to be uncorrelated between bins of the unfolding observable.

\textbf{Jet angular resolution:}
A potential mismodelling of the angular resolution was studied using MC and data events where the same \Dmeson is associated with a pflow jet and with an $R=0.6$ \trackjet.
The distribution of the difference in the
reconstructed $\cos\theta$ and $\phi$ for the pflow and \trackjet is compared with MC.  By attributing any difference in the width between data and MC to mismodelling of the pflow JAR, a $1\sigma$ uncertainty
is obtained.
The effect of this JAR uncertainty is propagated to the pflow jets
by smearing the jet $\phi$ and $\cos\theta$ leaving the magnitude of \ptJ constant and recalculating the RooUnfold response object using the modified jet parameters. The data are then
unfolded using this modified response object and the
difference between the unfolded result for the baseline and
for the modified sample, taken to be fully correlated between
bins in the unfolding observable, is used to calculate the covariance.
This uncertainty applies only to the $R=0.4$ particle jets. For \chjets, the jet axis is determined by the tracks and its uncertainty is covered by the tracking uncertainties (\Sect{\ref{sec:massFit:systematics}}).
The JAR uncertainty does not affect the \zt observable and its effect on \zl is small.
For \ptRel, the uncertainty can be as high as 5\%, but the JAR term is never the dominant uncertainty in the measurement.

\begin{figure}[tbph]
\centering
\subfloat[]{\includegraphics[width=0.49\textwidth]{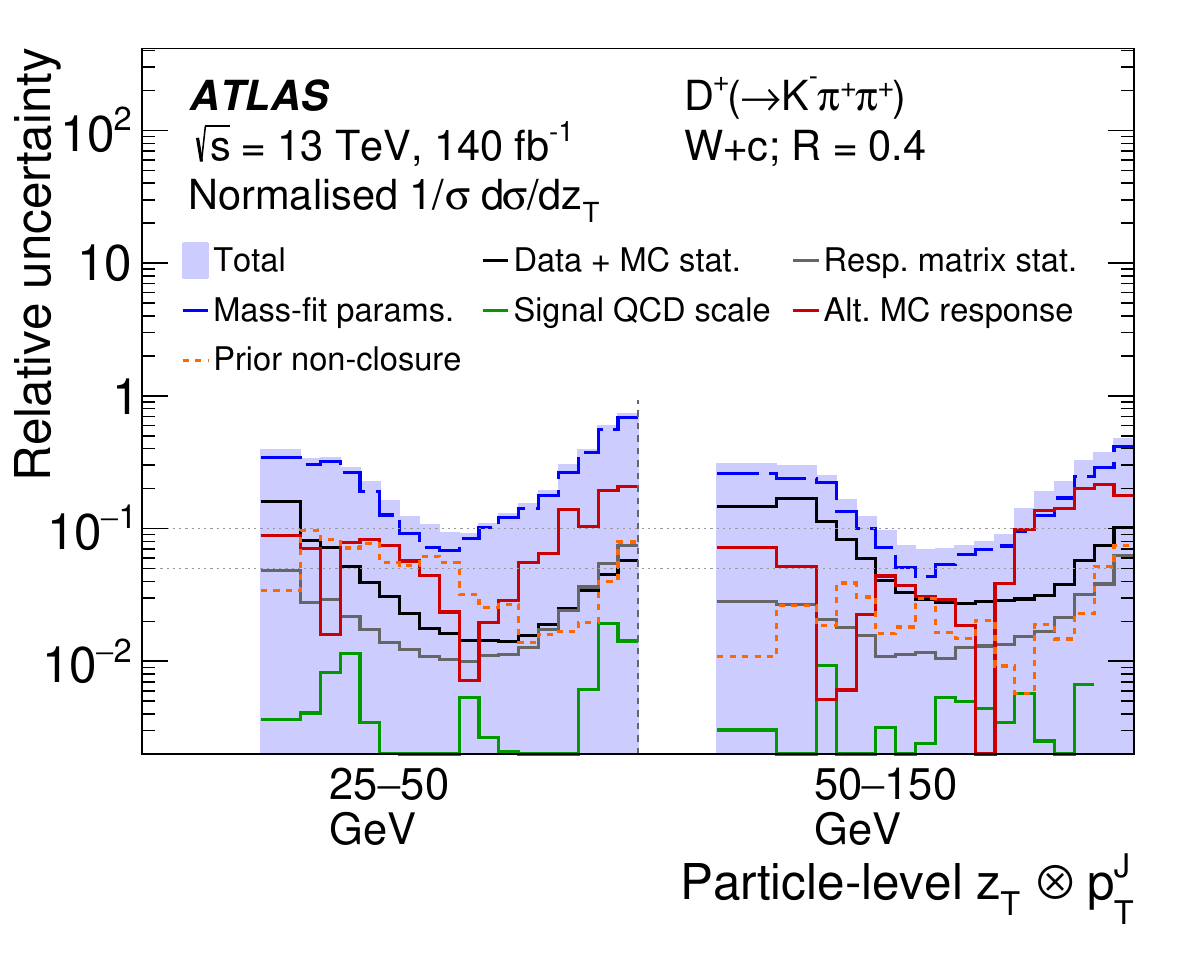}}
\subfloat[]{\includegraphics[width=0.49\textwidth]{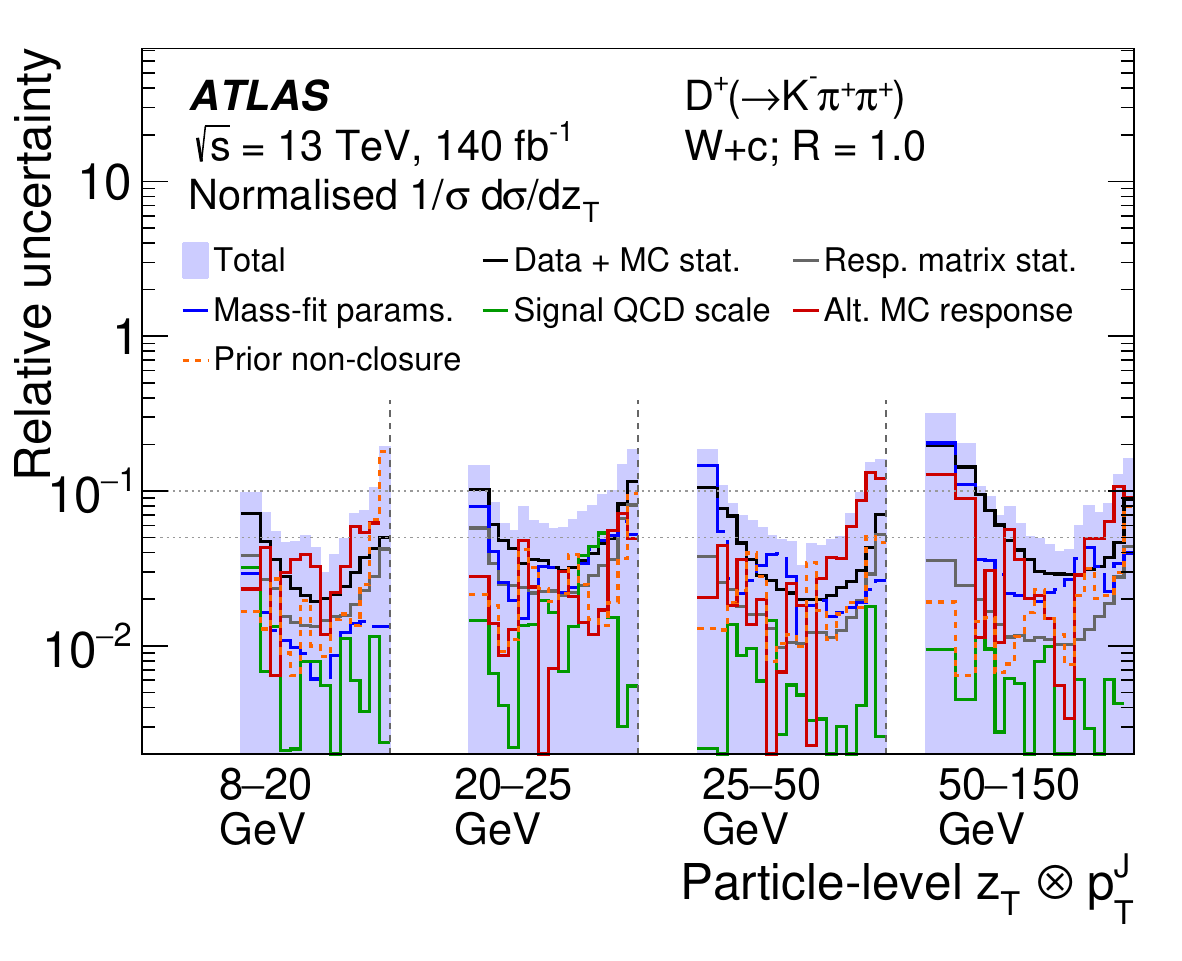}}
\\
\subfloat[]{\includegraphics[width=0.49\textwidth]{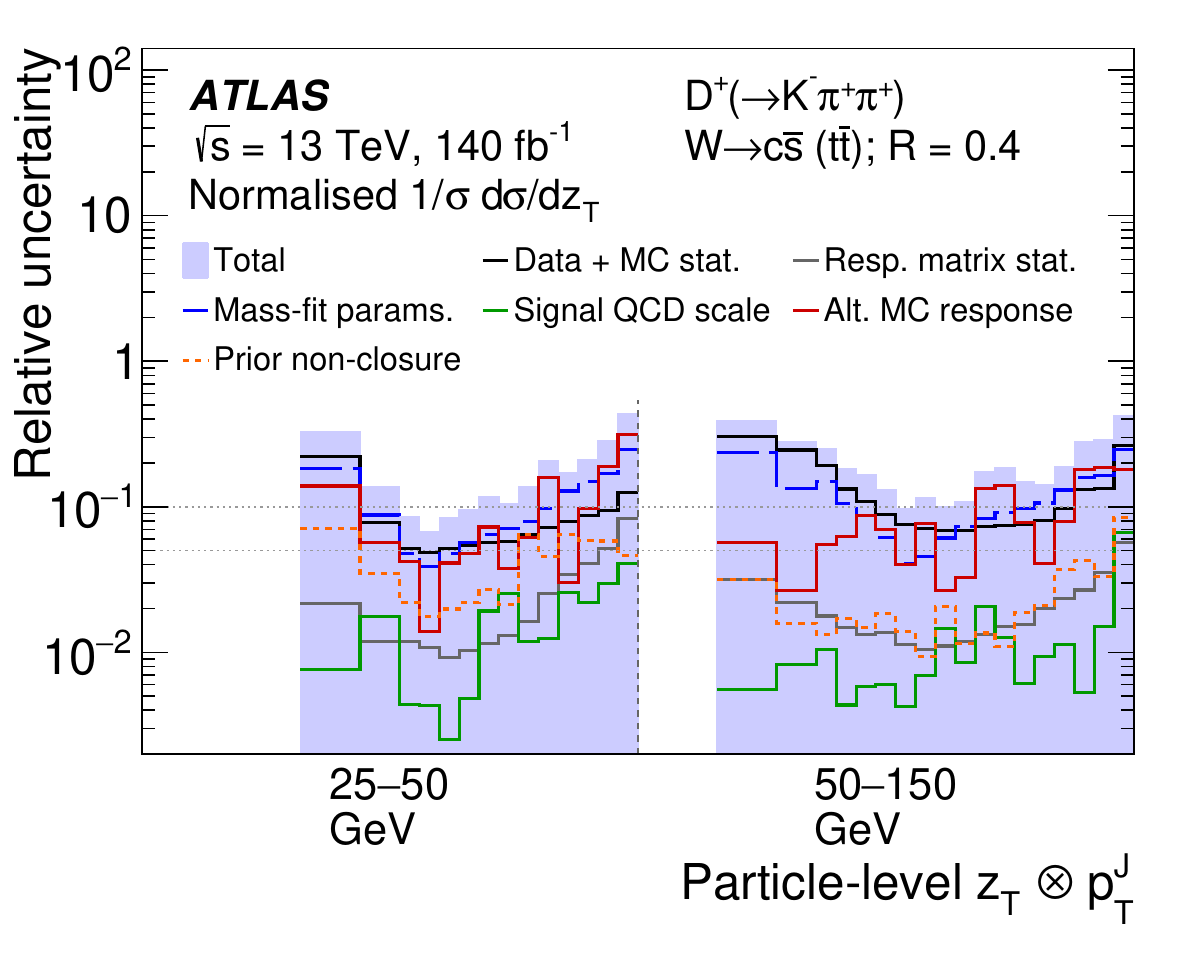}}
\subfloat[]{\includegraphics[width=0.49\textwidth]{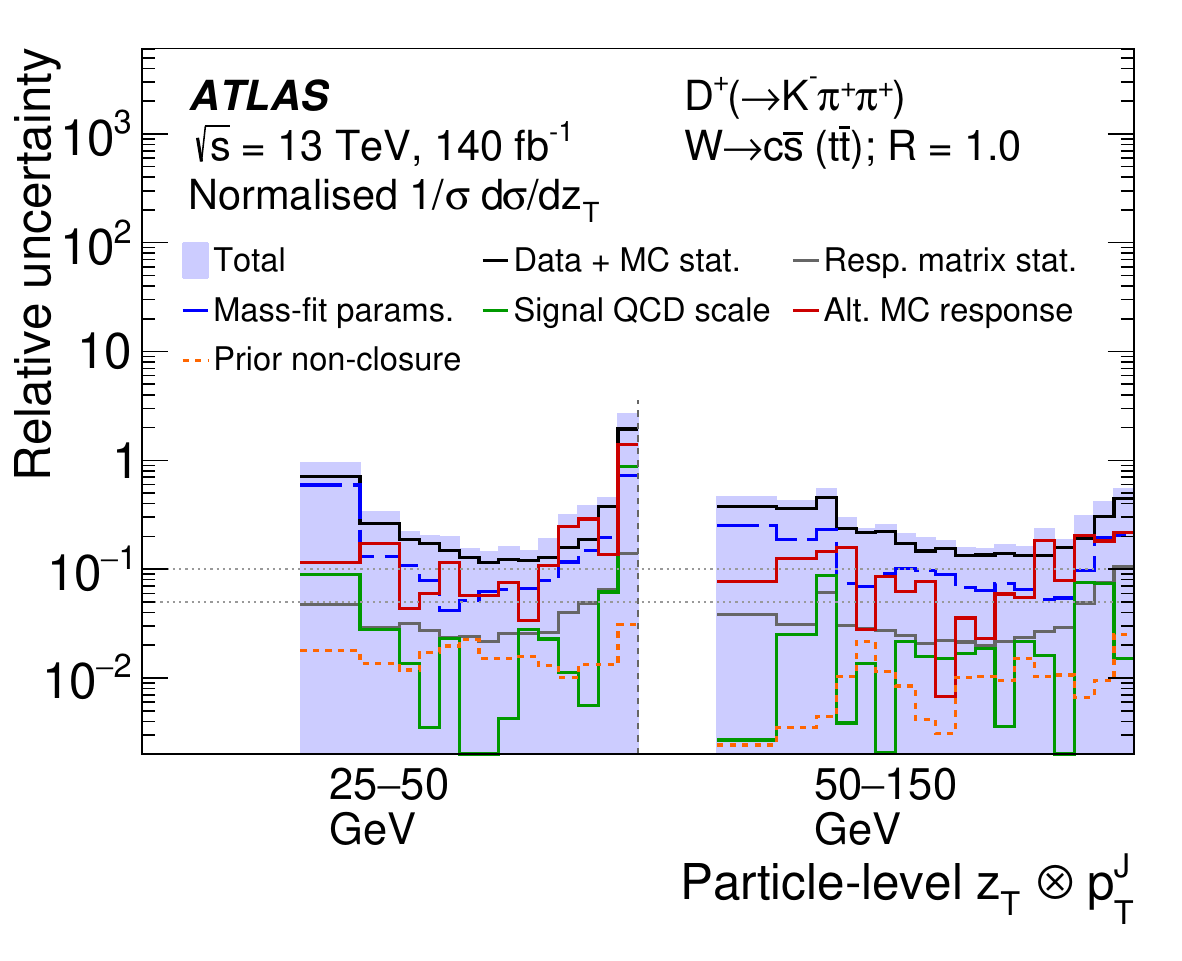}}
\caption{Relative uncertainty in the normalised particle-level cross sections for \zt in the \Dplus channel, for
$R=0.4$ particle jets (left) and $R=1.0$ \chjets (right), in \Wplusc events (top) and for \Wtocs decays in \ttbar events
(bottom).
The thin lines show the contributions of the individual sources of uncertainty listed in \Sect{\ref{section:prop_uncert}} and the shaded band is the total uncertainty corresponding to their sum in quadrature.  The horizontal axis has one block per measured \ptJ interval, labelled below the axis (the two lowest intervals are not
measured for $R=0.4$ particle jets and in \ttbar events). Within each block \zt runs from 0 to 1 in the bins of the
measured cross section; bins that are not measured are left empty.
The breakdowns for the other combinations of \Dmeson channel, jet collection and fragmentation observable are
given in \App{\ref{app:systematics}}.}
\label{fig:unfolding:sys_breakdown_examples}
\end{figure}

Representative breakdowns of the contributions listed above into the relative uncertainty in the normalised particle-level cross sections are shown in \Fig{\ref{fig:unfolding:sys_breakdown_examples}}. The breakdowns for the other combinations of \Dmeson decay channel, jet collection, fragmentation observable and tag region are provided in \App{\ref{app:systematics}}.
For \chjets in \Wplusc events, the statistical uncertainty in the background-subtracted data is the largest contribution in most bins, followed by the difference in the response between the baseline and the alternative MC samples (\PYTHIA vs \SHERPA), which becomes comparable to it towards the edges of the distributions.
For $R=0.4$ particle jets in \Wplusc events, the NP uncertainties from the mass fit, which include the JES and JER uncertainties, are the dominant contribution for \zt and \zl. For \ptRel, they are of similar size to the statistical uncertainty and to the non-closure.
For \Dmeson mesons from \Wtocs decays produced in \ttbar events, the statistical uncertainty and the difference in the response between the baseline and the alternative \ttbar samples are the two leading contributions for all jet collections.  The statistical uncertainty is the larger of the two for \chjets, in particular in the \Dplus channel, while for $R=0.4$ particle jets the response difference is the larger.  The statistical and systematic uncertainties are both substantially larger in this region than in \Wplusc events.
Statistical uncertainties for the \DstarPlus channel are significantly larger than for the \Dplus channel in both the \Wplusc and \ttbar via \Wtocs regions.

\subsection{Final unfolding configuration}
\label{section:final_config}

Before unfolding the data, an additional bin merging step is performed.
Neighbouring bins in the unfolding observable are combined in cases where the statistical uncertainties are large enough to yield negative bins in the replicas used to assess systematic uncertainties.  In addition, bins at the kinematic boundaries where the statistical uncertainty of the data is too large are dropped to avoid instabilities in the unfolding.  The merging targets the boundary bins with the fewest candidates: the low-$z$ edge for \zt and \zl, and the high-\ptRel edge for \ptRel.
After merging, the binning for \zt and \zl is constructed to be identical for both variables, for all jet collections, and for both the \Dplus and \DstarPlus channels.  The \ptRel binning depends on the jet collection due to the different kinematic reach. The \Dplus and \DstarPlus channels share the same binning.

The number of iterations used in the Bayesian iterative unfolding is chosen using closure tests with pseudo-data created from the baseline MC, including tests with the prior reweighted to match the unfolded data, and using the dependence of the unfolded data on the number of iterations.
For most distributions, two iterations are sufficient.
With further iterations, changes are small compared with the statistical uncertainty, but the statistical uncertainty itself grows with each further iteration.
For the 0-tag pflow jets and for \ptRel \trackjet distributions, however, the unfolded result changes between two and four iterations and stabilises only after four to six iterations.  The final unfolding configuration uses two iterations for all $\geq 2$-tag distributions and for the \zt and \zl \trackjet distributions. Six iterations are used for \zt and \zl for 0-tag pflow jets and for all 0-tag \ptRel distributions, with one exception. For the \DstarPlus channel with $R=0.6$ \chjets, the 0-tag \ptRel distribution is unfolded with two iterations, because with more iterations statistical fluctuations of the data drive the unfolded distribution in the high-\ptRel tail towards zero.

The particle-level normalised cross sections
$\frac{1}{\sigma} \frac{d\sigma}{d\zt}$,
$\frac{1}{\sigma} \frac{d\sigma}{d\zl}$, and
$\frac{1}{\sigma} \frac{d\sigma}{d\ptRel}$
for each \ptJ interval
are obtained from the unfolded distributions by normalising
each distribution to the number of entries in that \ptJ interval
and correcting for the bin width.
Uncertainties in these distributions are obtained using the standard
propagation of error formulae using as input the full statistical-plus-systematic
covariance matrix obtained from the unfolding procedure.

\FloatBarrier


%
\section{Results}
\label{sec:results}

This section highlights a subset of the particle-level measurements and provides detailed comparisons between data and MC.
\Sect{\ref{sec:results:normalized}} shows the normalised differential cross sections
for the two highest \ptJ intervals for \zl and \ptRel for $c$-jets produced in \Wplusc events and for $c$-jets produced in \ttbar events.
The other particle-level results are given in \App{\ref{app:all_unfolded_results}}.
\Sect{\ref{sec:results:compatibility}} studies the compatibility of the particle-level distributions obtained for \Wplusc and for \ttbar with each other and with the predictions of several MC generator configurations.
\Sect{\ref{sec:results:moments}} summarises the measurements by providing the first three moments of the fragmentation variable distributions for \Dplus mesons in \Wplusc events in the two highest \ptJ intervals
and comparing these moments with MC predictions.  Additional moment distributions are
provided in \App{\ref{app:moments}}.
All results can also be accessed via HEPData and compared with theory predictions using the provided \textsc{Rivet} routine.
\subsection{Normalised cross sections}
\label{sec:results:normalized}

\begin{figure}[tbph]
\centering
\subfloat[]{
\includegraphics[width=0.32\textwidth]{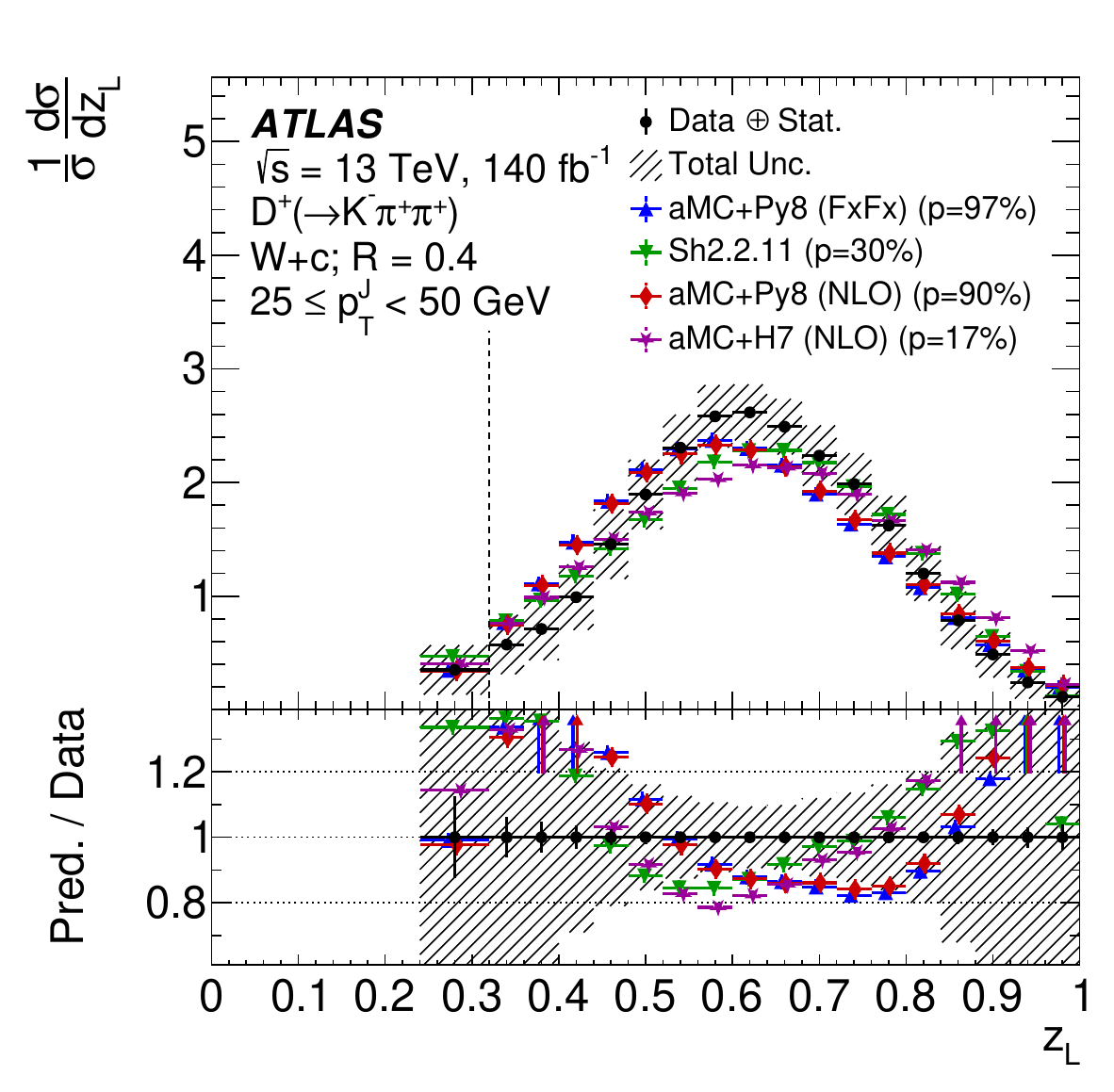}
}
\subfloat[]{
\includegraphics[width=0.32\textwidth]{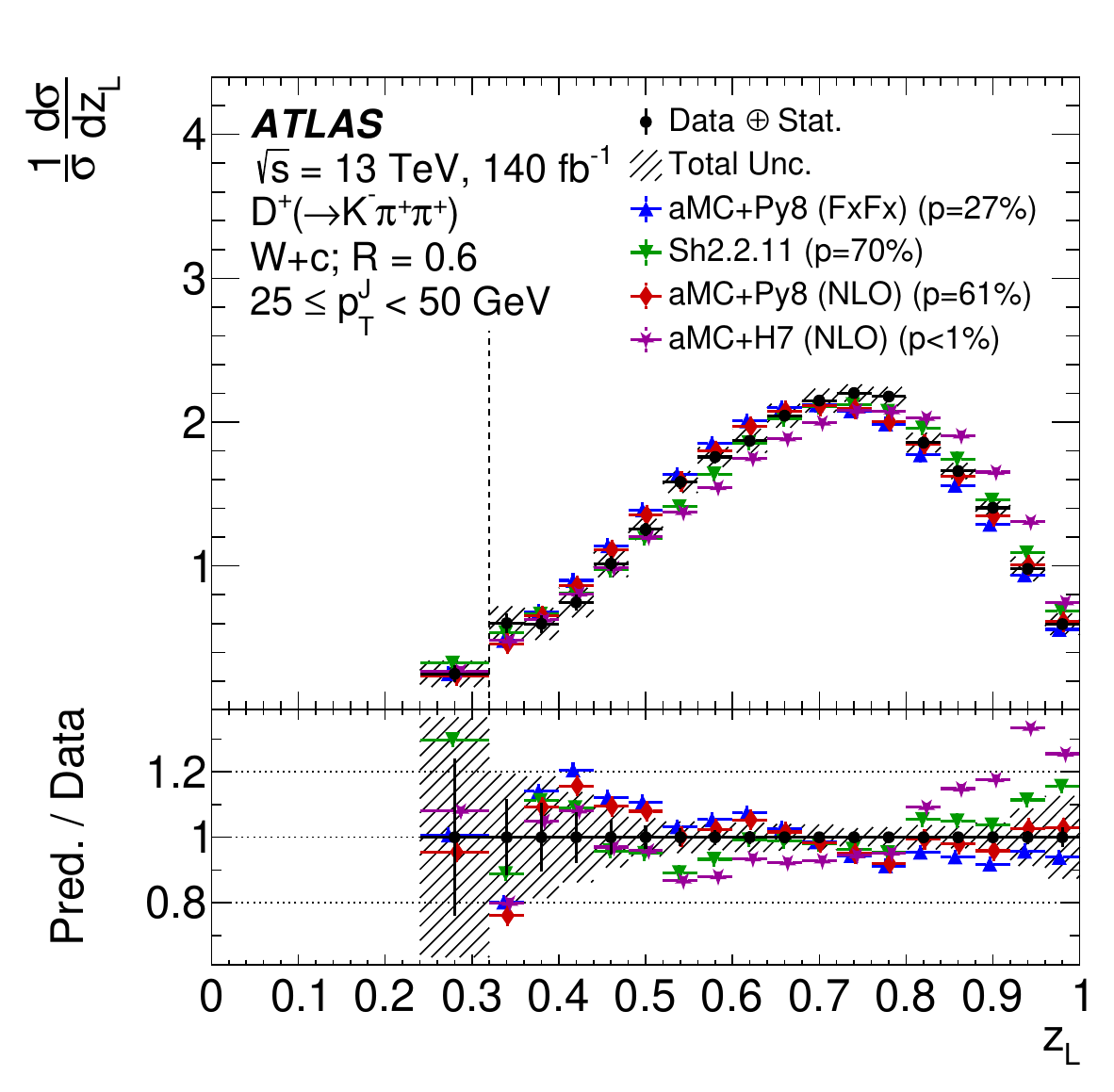}
}
\subfloat[]{
\includegraphics[width=0.32\textwidth]{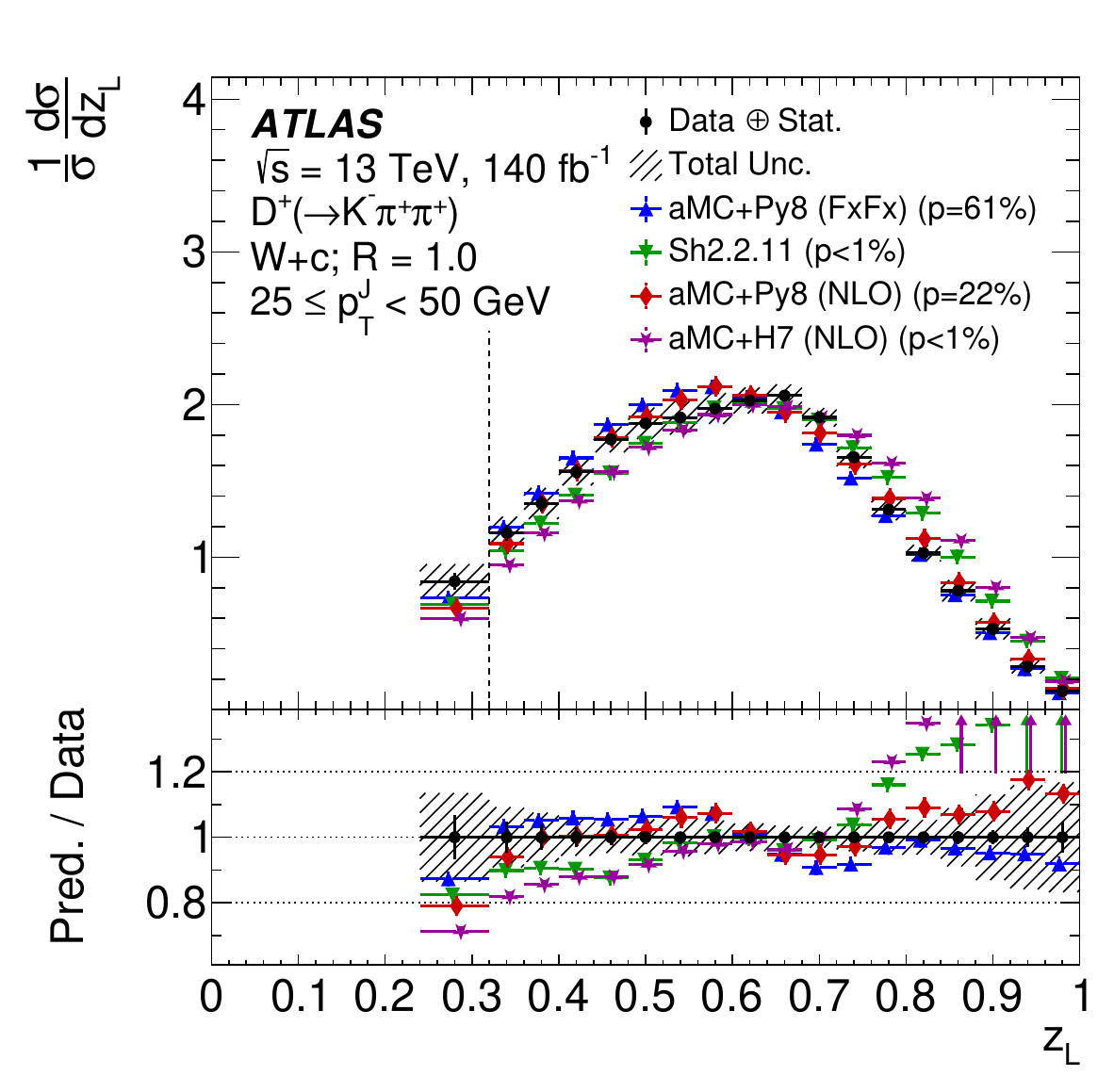}
}
\\
\subfloat[]{
\includegraphics[width=0.32\textwidth]{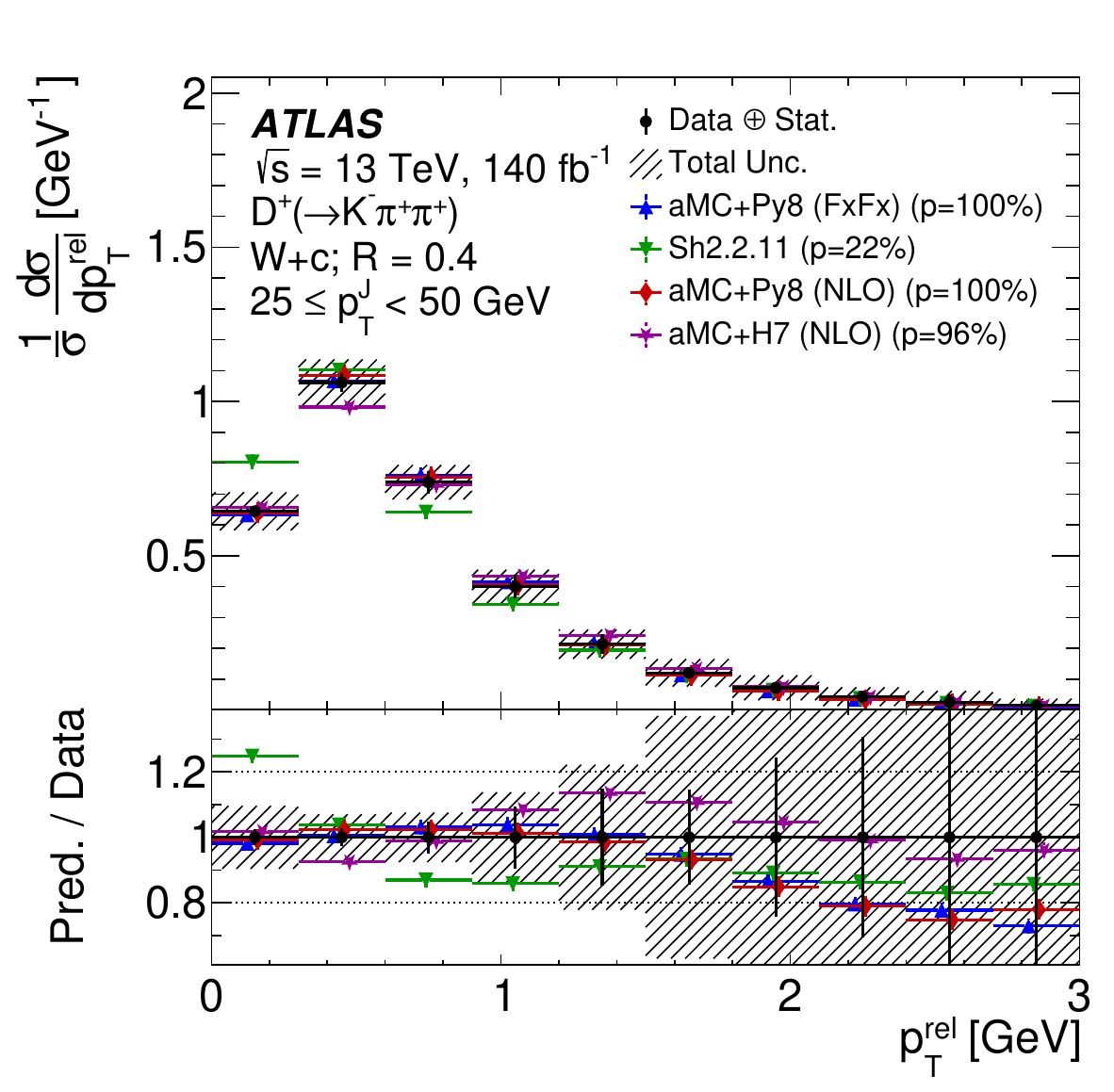}
}
\subfloat[]{
\includegraphics[width=0.32\textwidth]{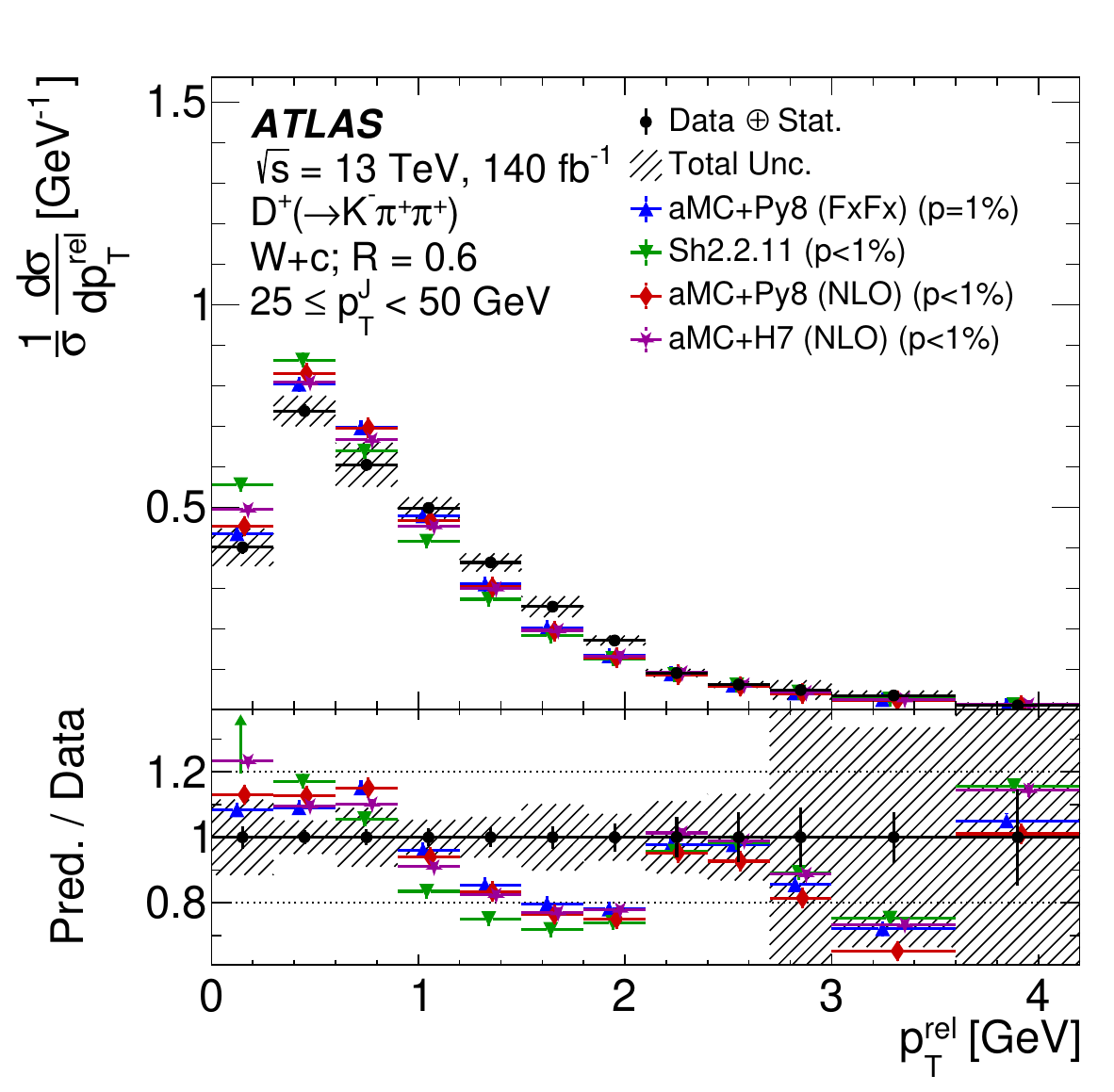}
}
\subfloat[]{
\includegraphics[width=0.32\textwidth]{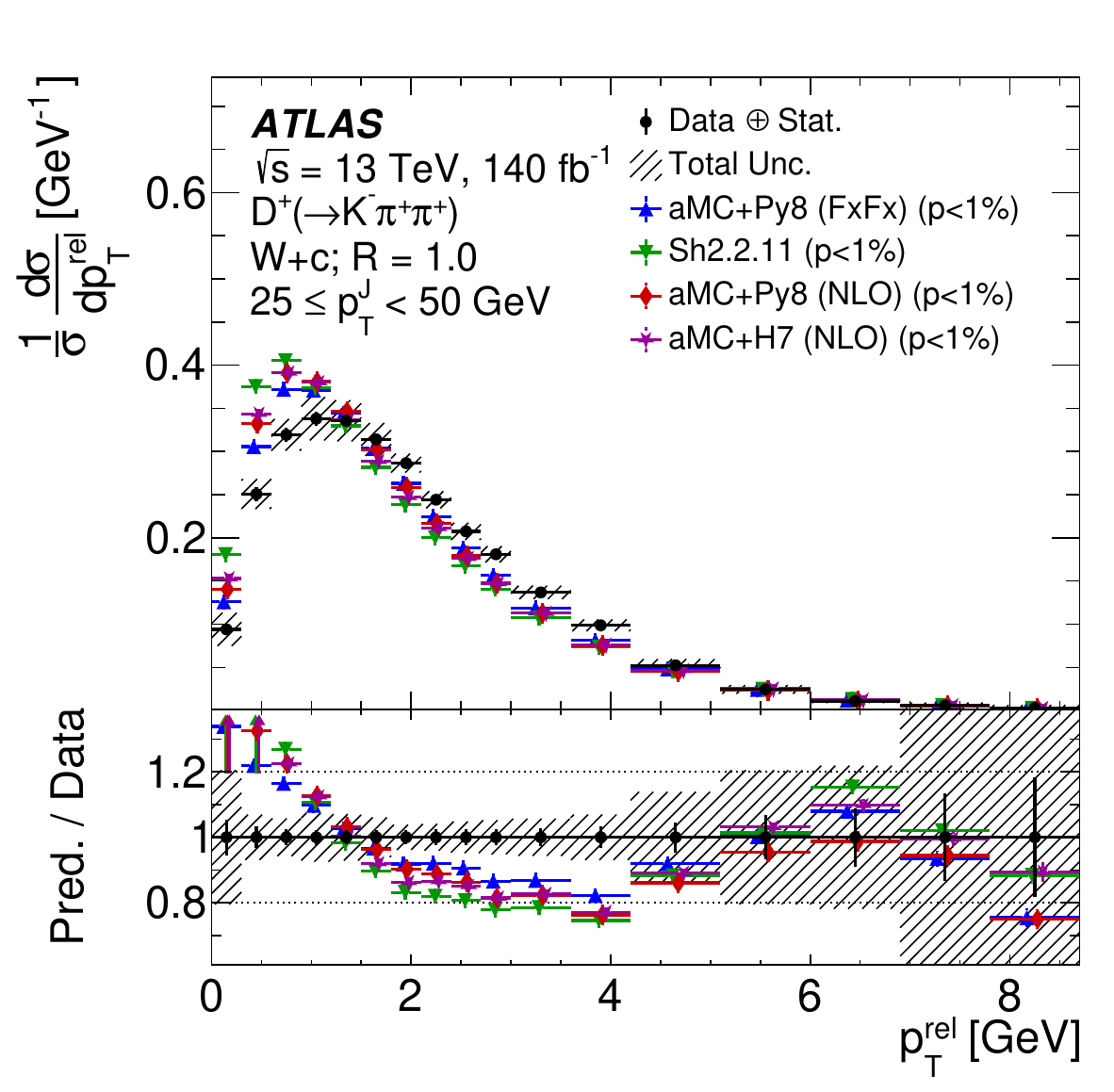}
}
\\
\caption{Particle-level measurements of the normalised cross sections for \Dplus mesons associated with jets in the interval $\SI{25}{\GeV} \le \ptJ < \SI{50}{\GeV}$, for \Wplusc events as a function of \zl (top row) and \ptRel (bottom row), for $R=0.4$ particle jets (left), $R=0.6$ \chjets (centre) and $R=1.0$ \chjets (right); the $R=0.8$ results are shown in \Fig{\ref{fig:results:Dplus_R8-bin34}}. The hatched bands show the total uncertainty of the measurement. The vertical dotted lines indicate the minimum value of the fragmentation variable that is accessible to all jets in the \ptJ interval. The $p$-values shown in the figure legends are the $\chi^2$ probabilities of the compatibility of the data with the corresponding MC prediction, as defined in \Sect{\ref{sec:results:compatibility}}. Arrows in the ratio panels indicate predictions outside the displayed range.}
\label{fig:resultsSection:Dplus_bin3}
\end{figure}

\begin{figure}[tbph]
\centering
\subfloat[]{
\includegraphics[width=0.32\textwidth]{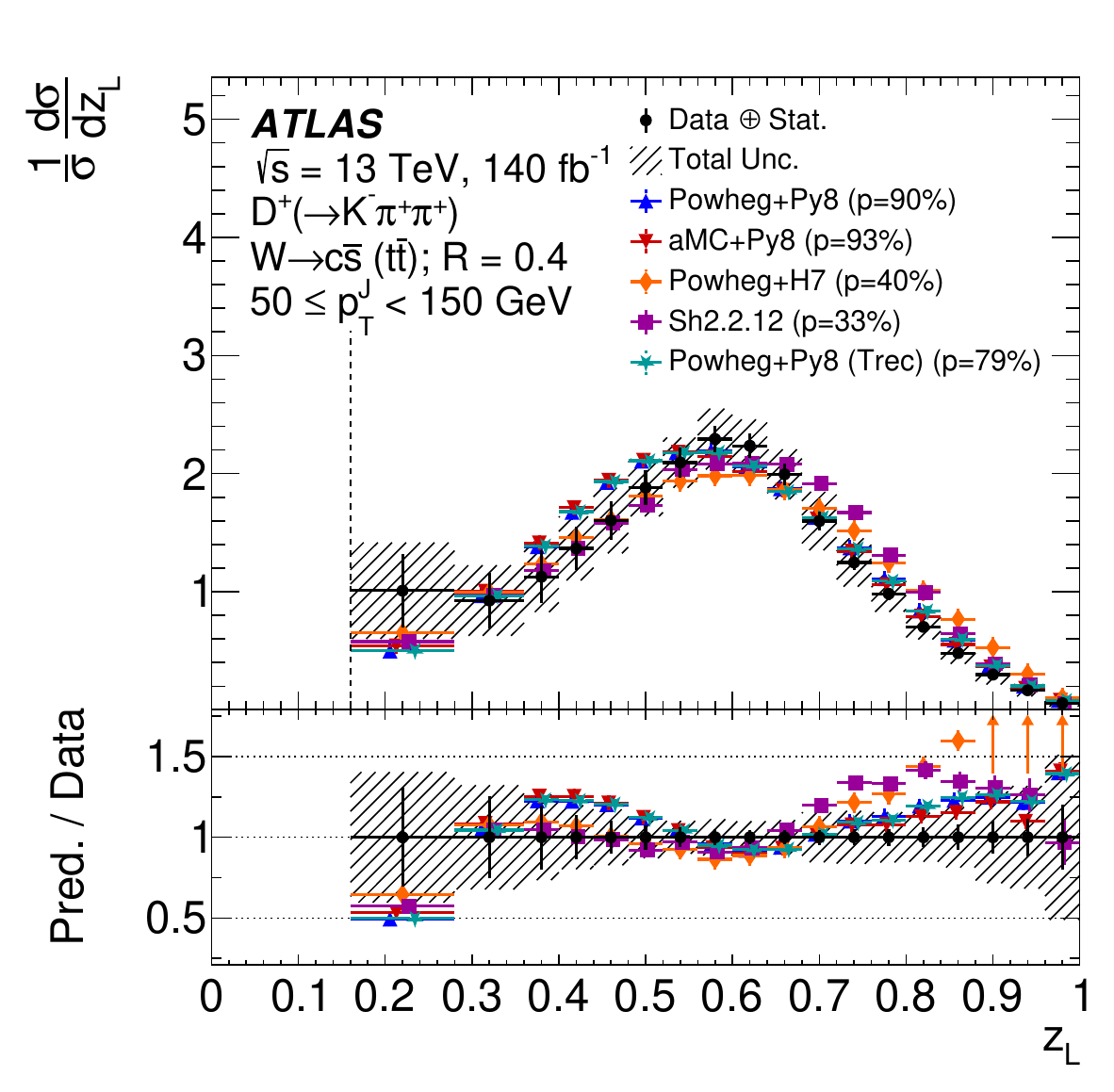}
}
\subfloat[]{
\includegraphics[width=0.32\textwidth]{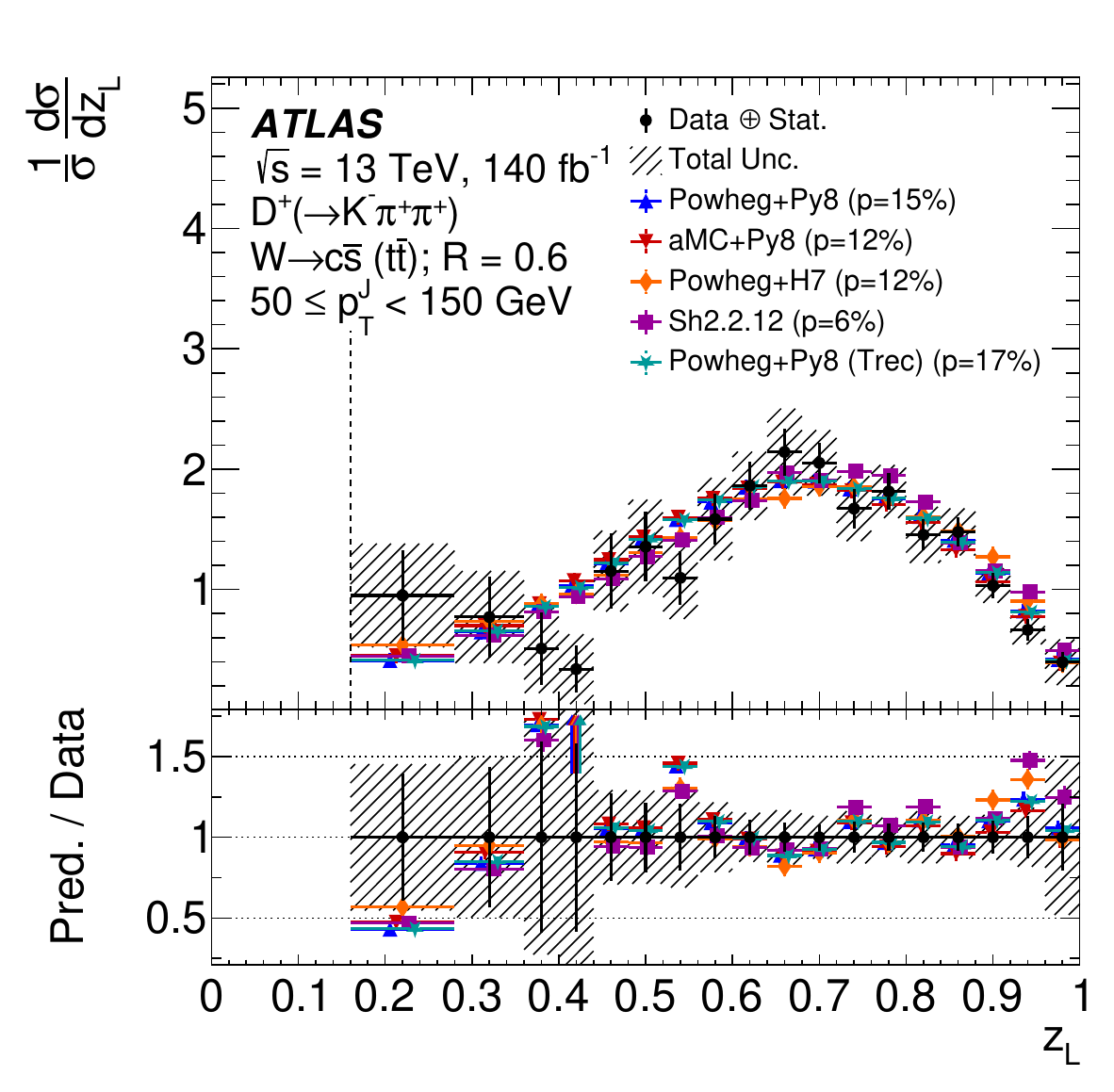}
}
\subfloat[]{
\includegraphics[width=0.32\textwidth]{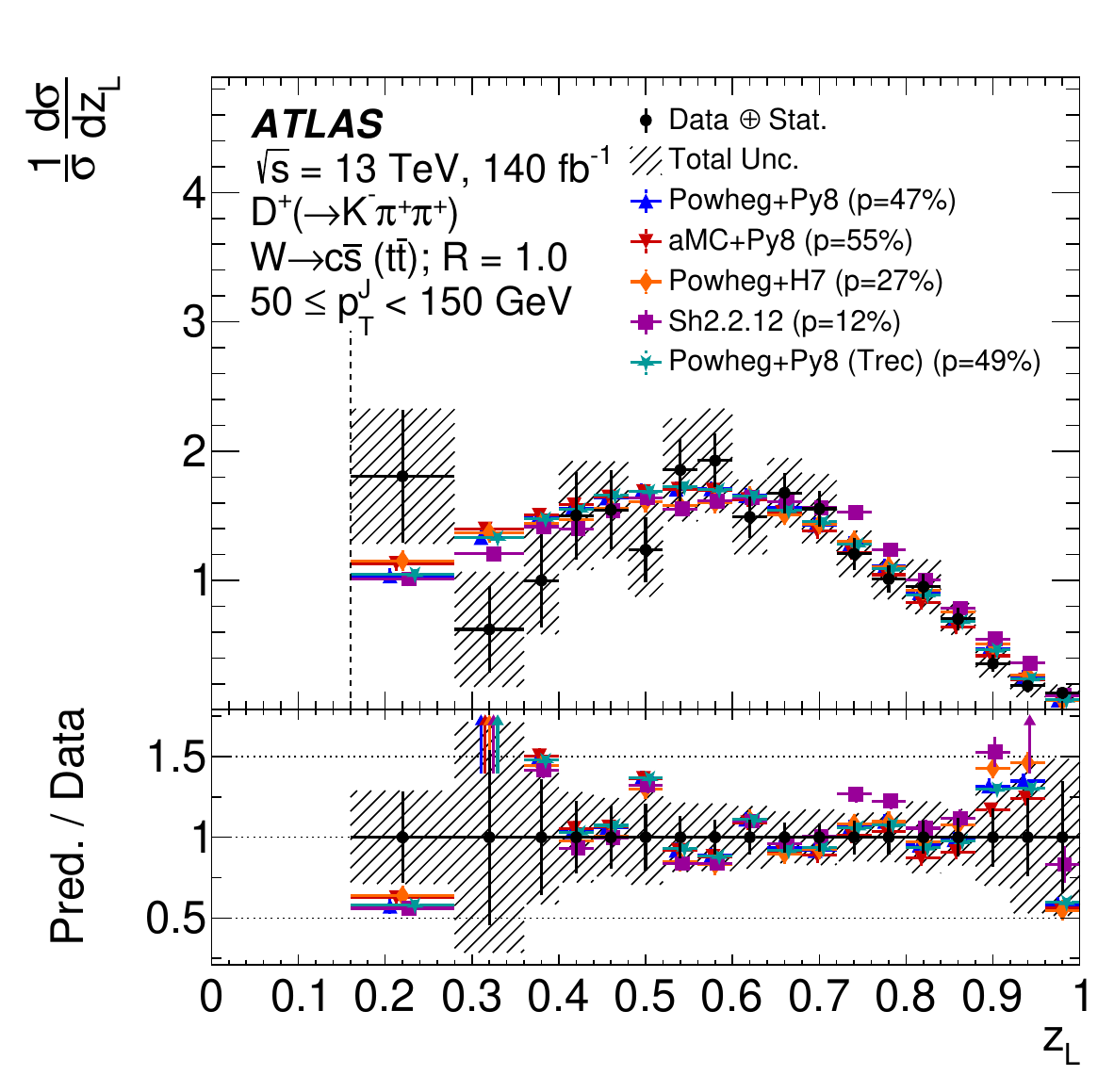}
}
\\
\subfloat[]{
\includegraphics[width=0.32\textwidth]{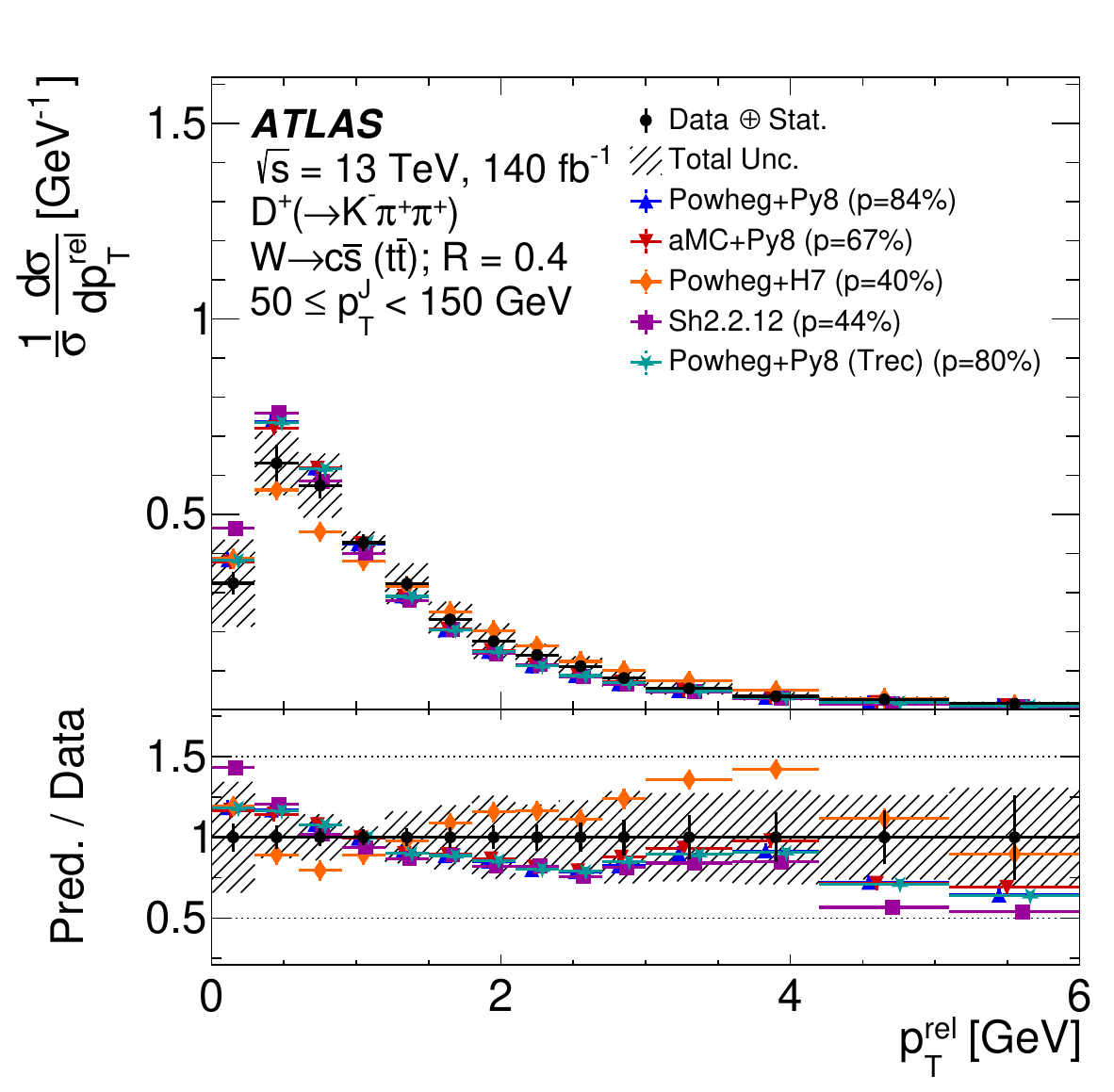}
}
\subfloat[]{
\includegraphics[width=0.32\textwidth]{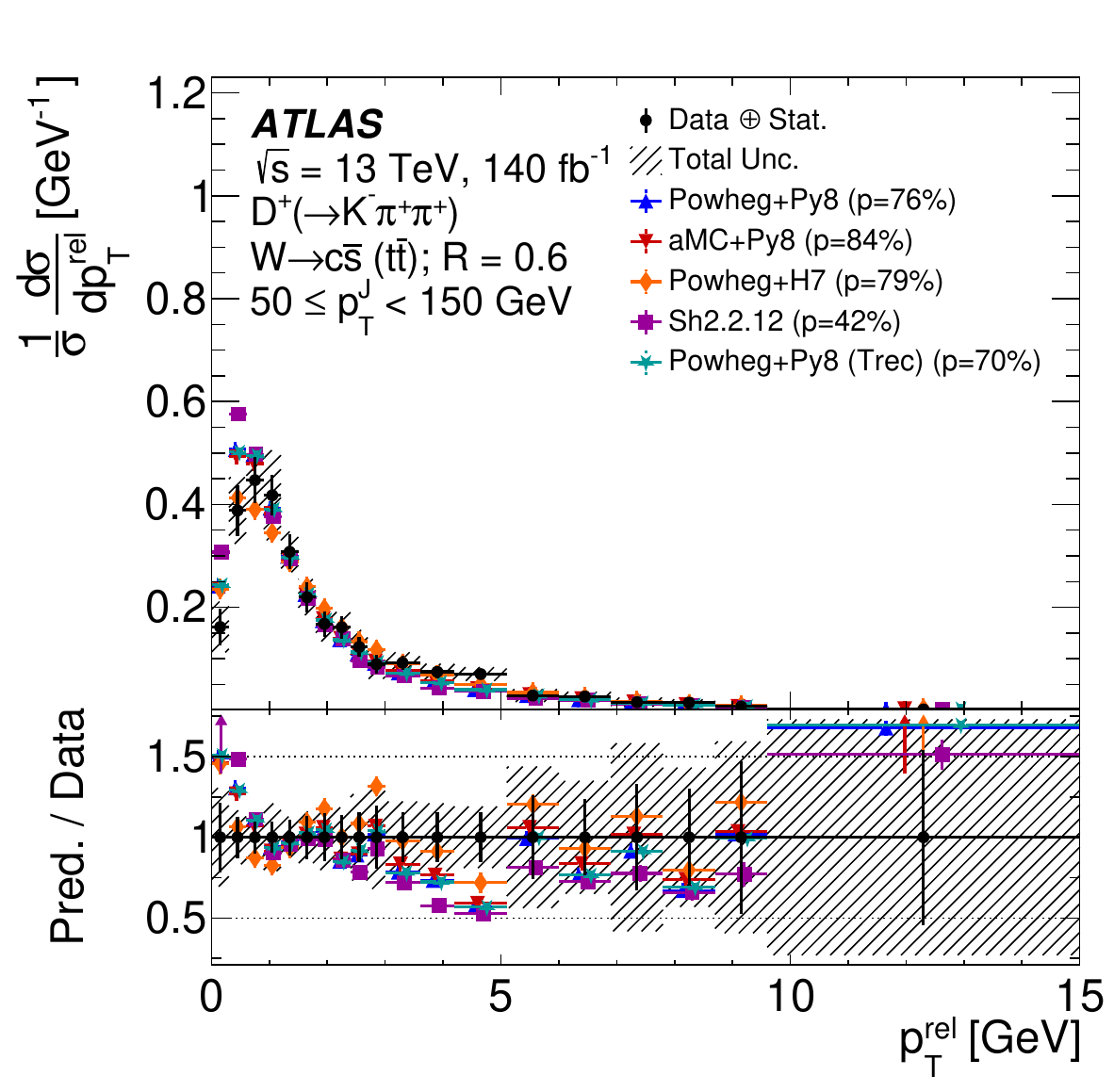}
}
\subfloat[]{
\includegraphics[width=0.32\textwidth]{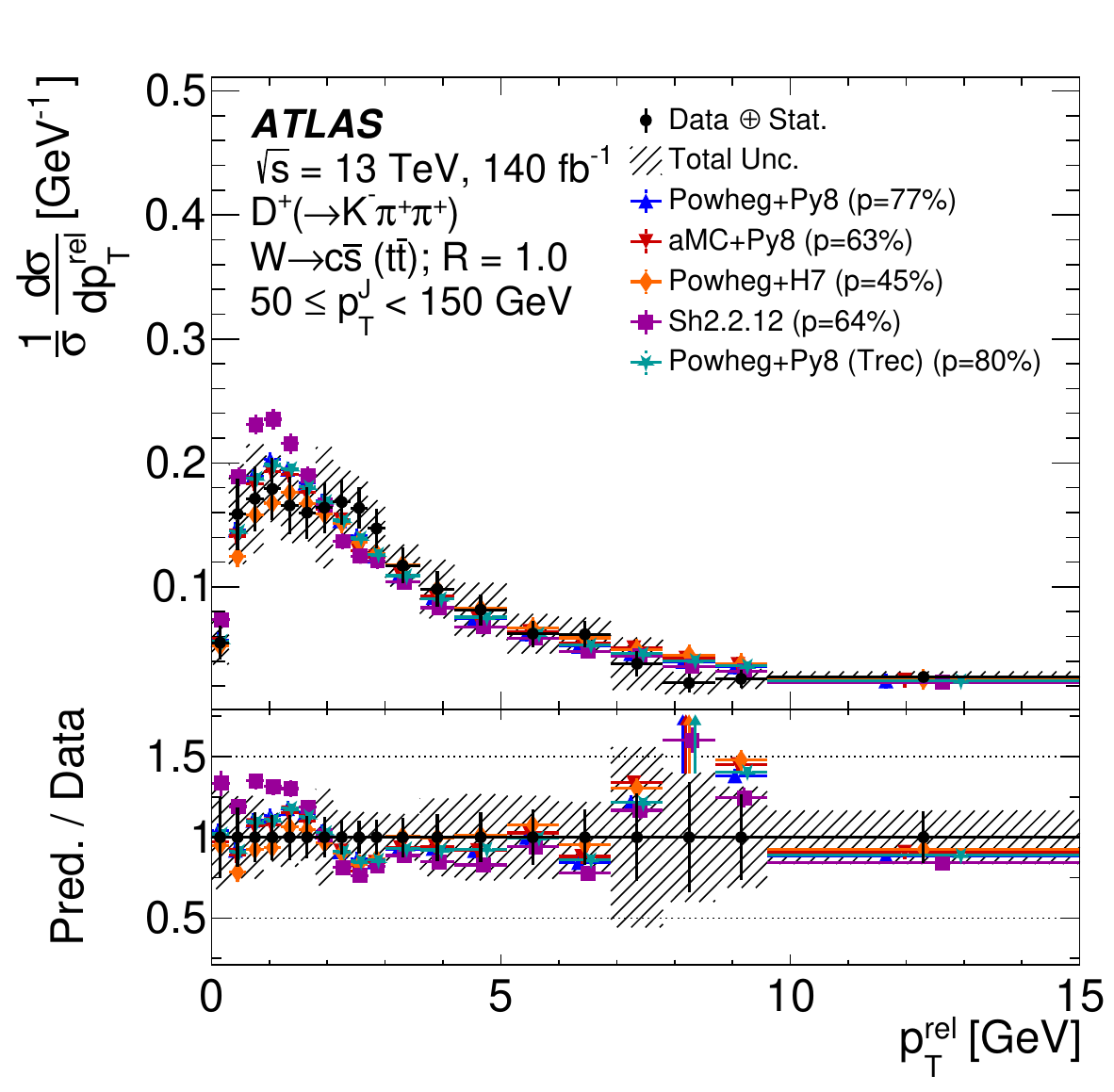}
}
\\
\caption{Particle-level measurements of the normalised cross sections for \Dplus mesons associated with jets in the interval $\SI{50}{\GeV} \le \ptJ < \SI{150}{\GeV}$, for \Wtocs decays in \ttbar events as a function of \zl (top row) and \ptRel (bottom row), for $R=0.4$ particle jets (left), $R=0.6$ \chjets (centre) and $R=1.0$ \chjets (right); the $R=0.8$ results are shown in \Fig{\ref{fig:results:Dplus_R8-bin34}}. The hatched bands show the total uncertainty of the measurement. The vertical dotted lines indicate the minimum value of the fragmentation variable that is accessible to all jets in the \ptJ interval. The $p$-values shown in the figure legends are the $\chi^2$ probabilities of the compatibility of the data with the corresponding MC prediction, as defined in \Sect{\ref{sec:results:compatibility}}. Arrows in the ratio panels indicate predictions outside the displayed range.}
\label{fig:resultsSection:Dplus_bin4_ttbar}
\end{figure}

Particle-level longitudinal (\zl) and transverse (\ptRel) fragmentation properties of $c$-jets produced in \Wplusc events (unfolded from the 0-tag distributions) and \ttbar events (unfolded from the $ \geq 2$-tag distributions) are presented in \Figrange{\ref{fig:resultsSection:Dplus_bin3}}{\ref{fig:resultsSection:Dplus_bin4_ttbar}} for the $R=0.4$ particle jets and for the $R=0.6$ and $R=1.0$ \chjets; the $R=0.8$ results are shown in \Fig{\ref{fig:results:Dplus_R8-bin34}}.  These figures
show the normalised cross sections,
together with the predictions obtained using the MC configurations described in \Sects{\ref{sec:samples:mc}}{\ref{sec:samples:mc_truthlevel}} for the \Dplus mesons associated with jets in the highest two
\ptJ intervals.

\begin{figure}[tbph]
\centering
\subfloat[]{
\includegraphics[width=0.32\textwidth]{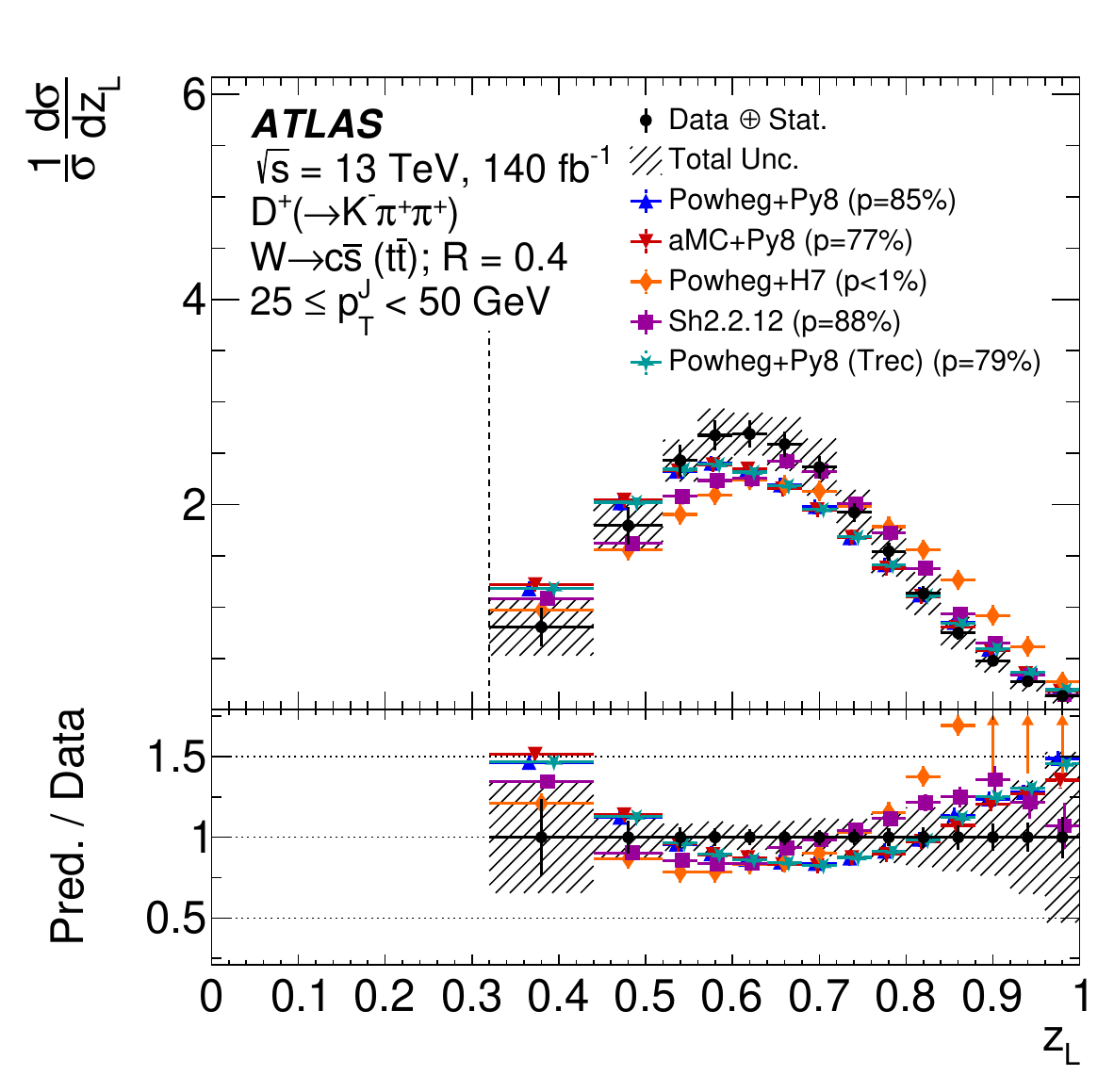}
}
\subfloat[]{
\includegraphics[width=0.32\textwidth]{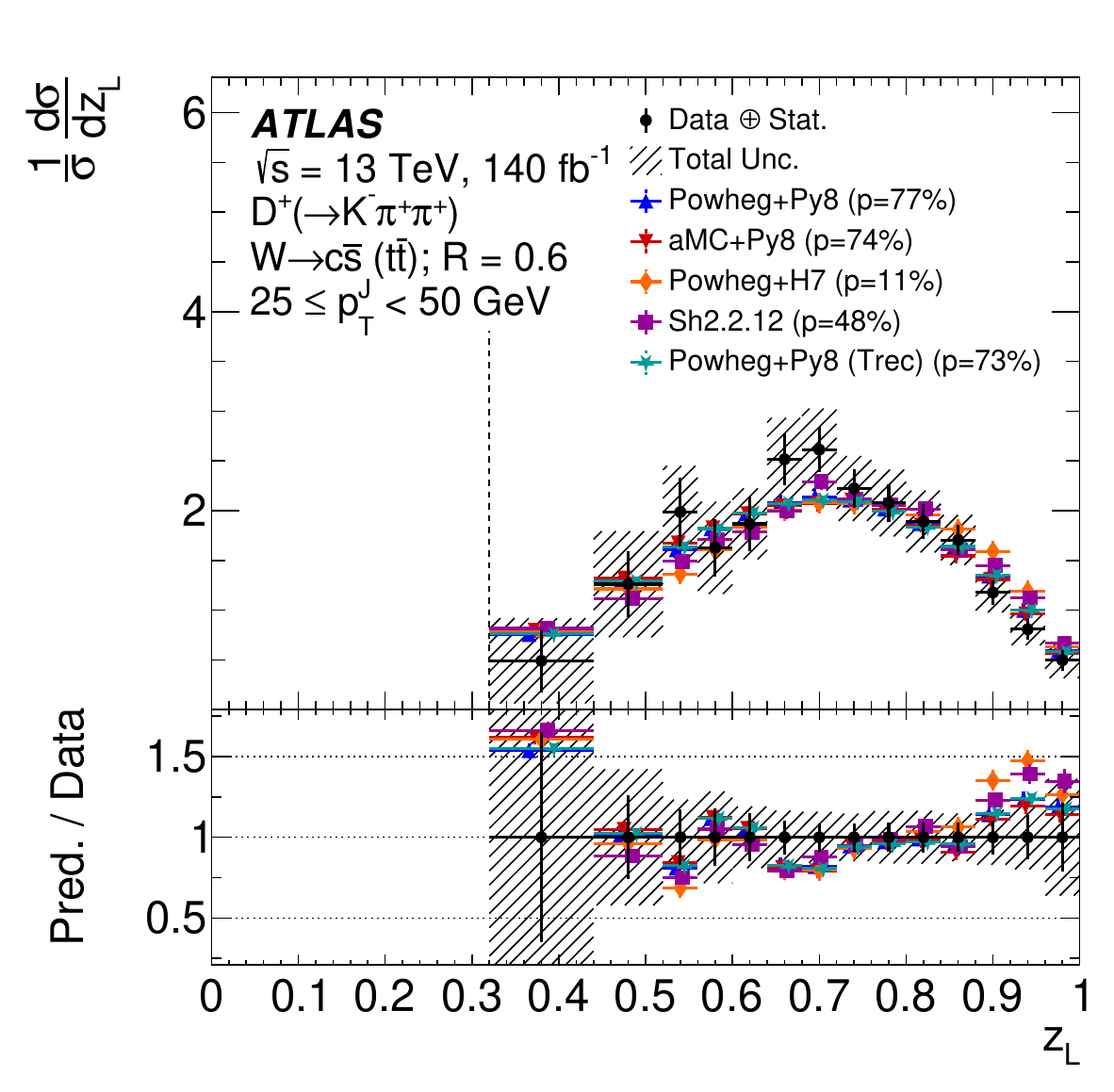}
}
\subfloat[]{
\includegraphics[width=0.32\textwidth]{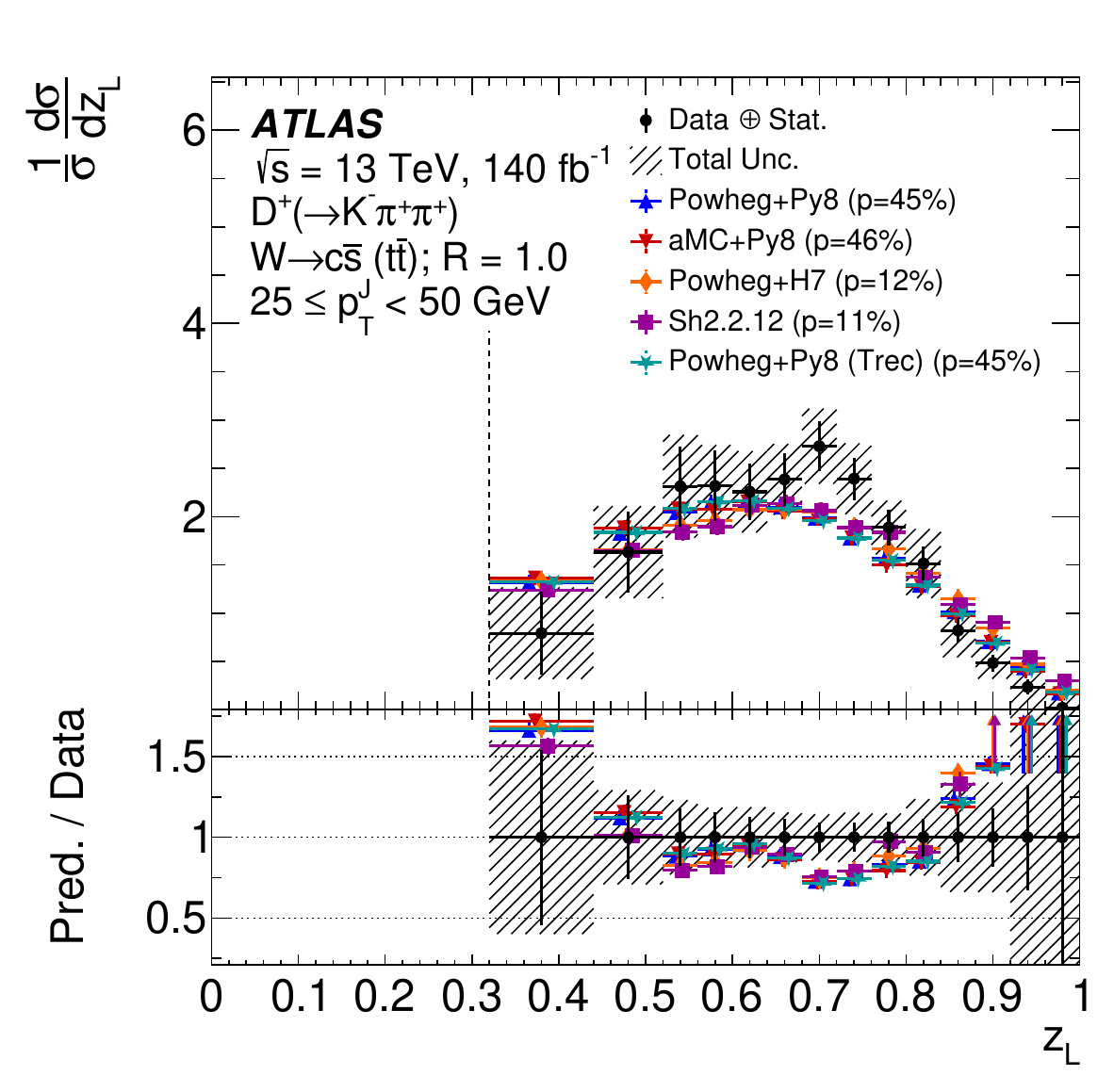}
}
\\
\subfloat[]{
\includegraphics[width=0.32\textwidth]{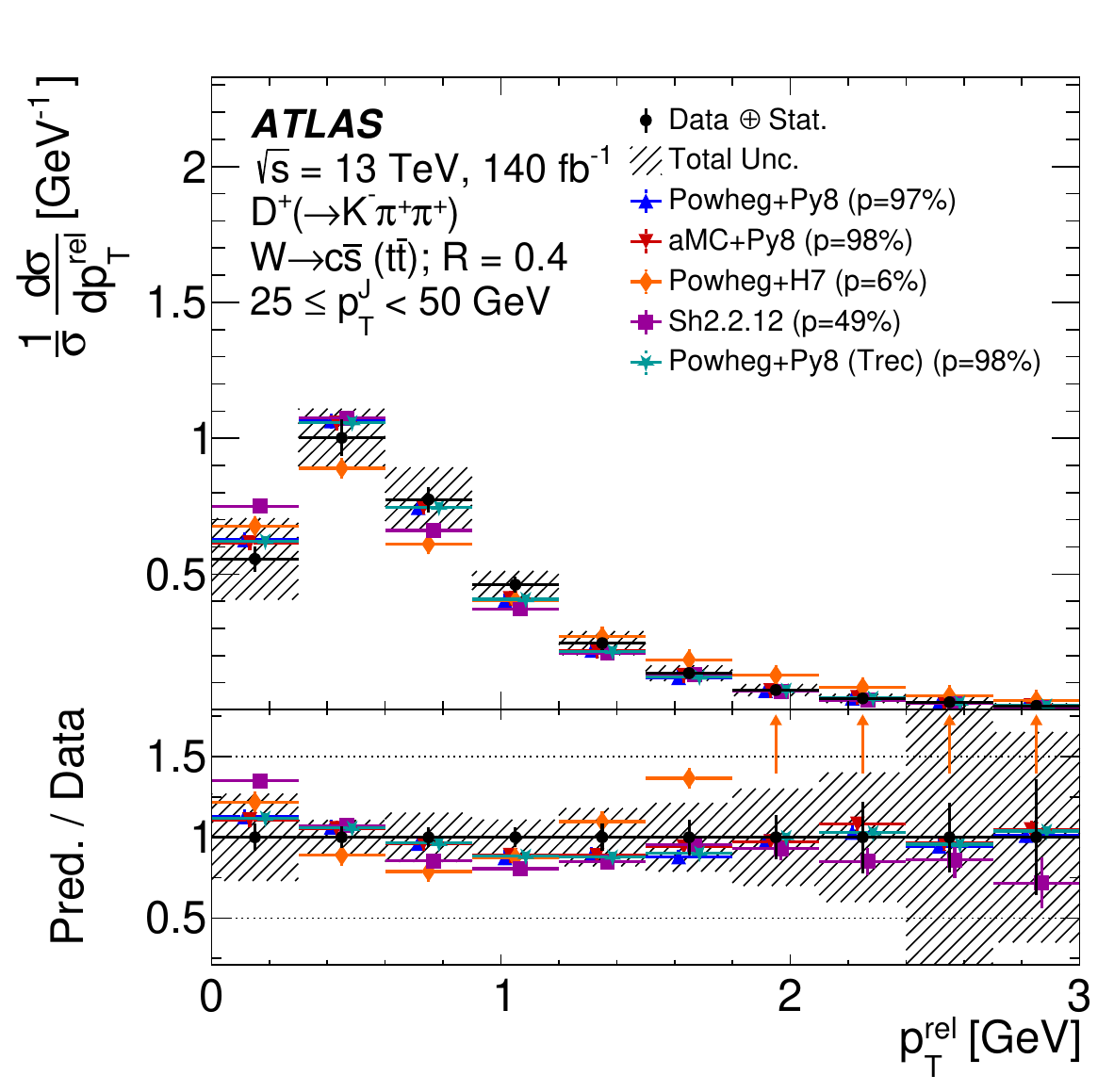}
}
\subfloat[]{
\includegraphics[width=0.32\textwidth]{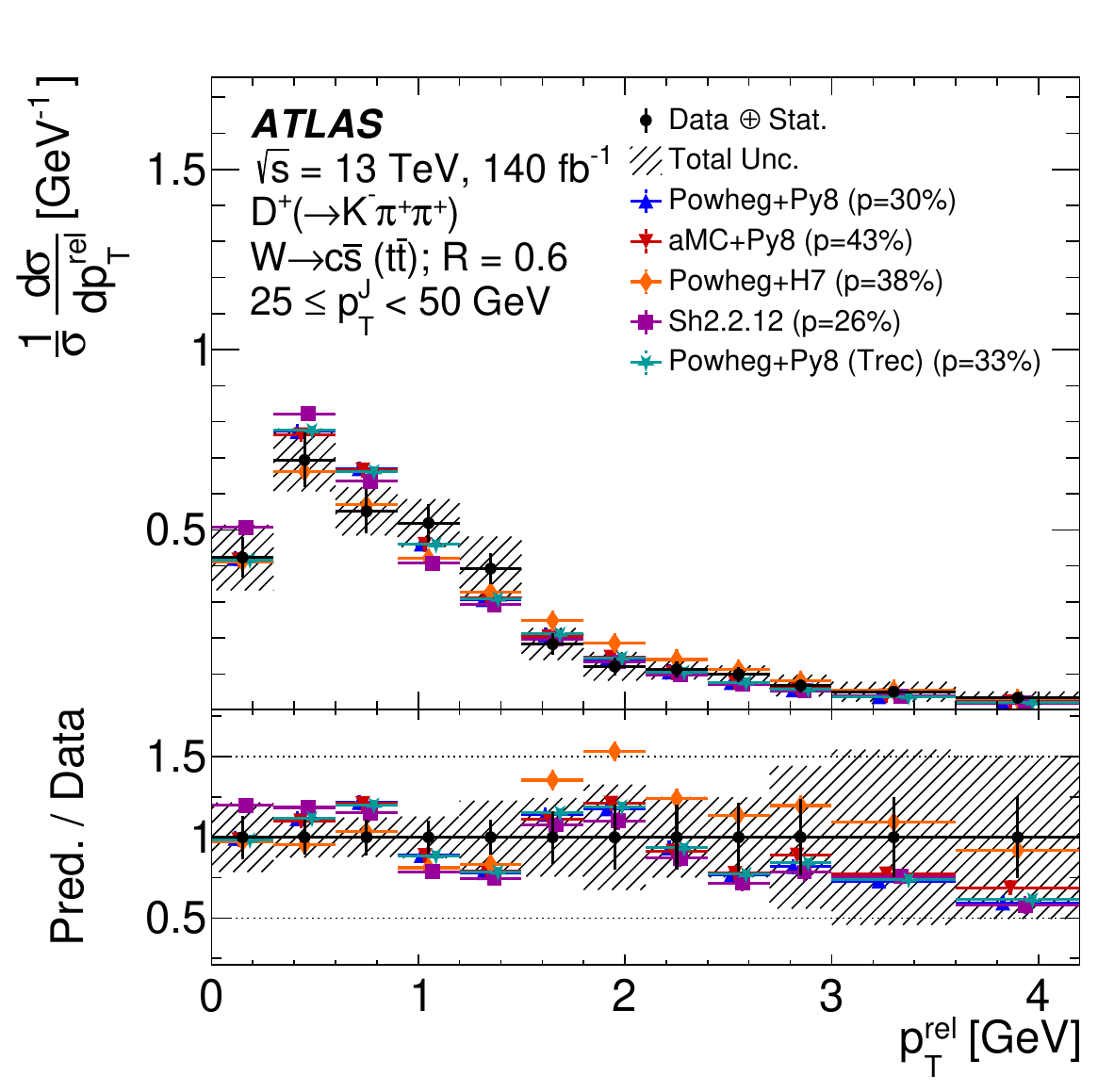}
}
\subfloat[]{
\includegraphics[width=0.32\textwidth]{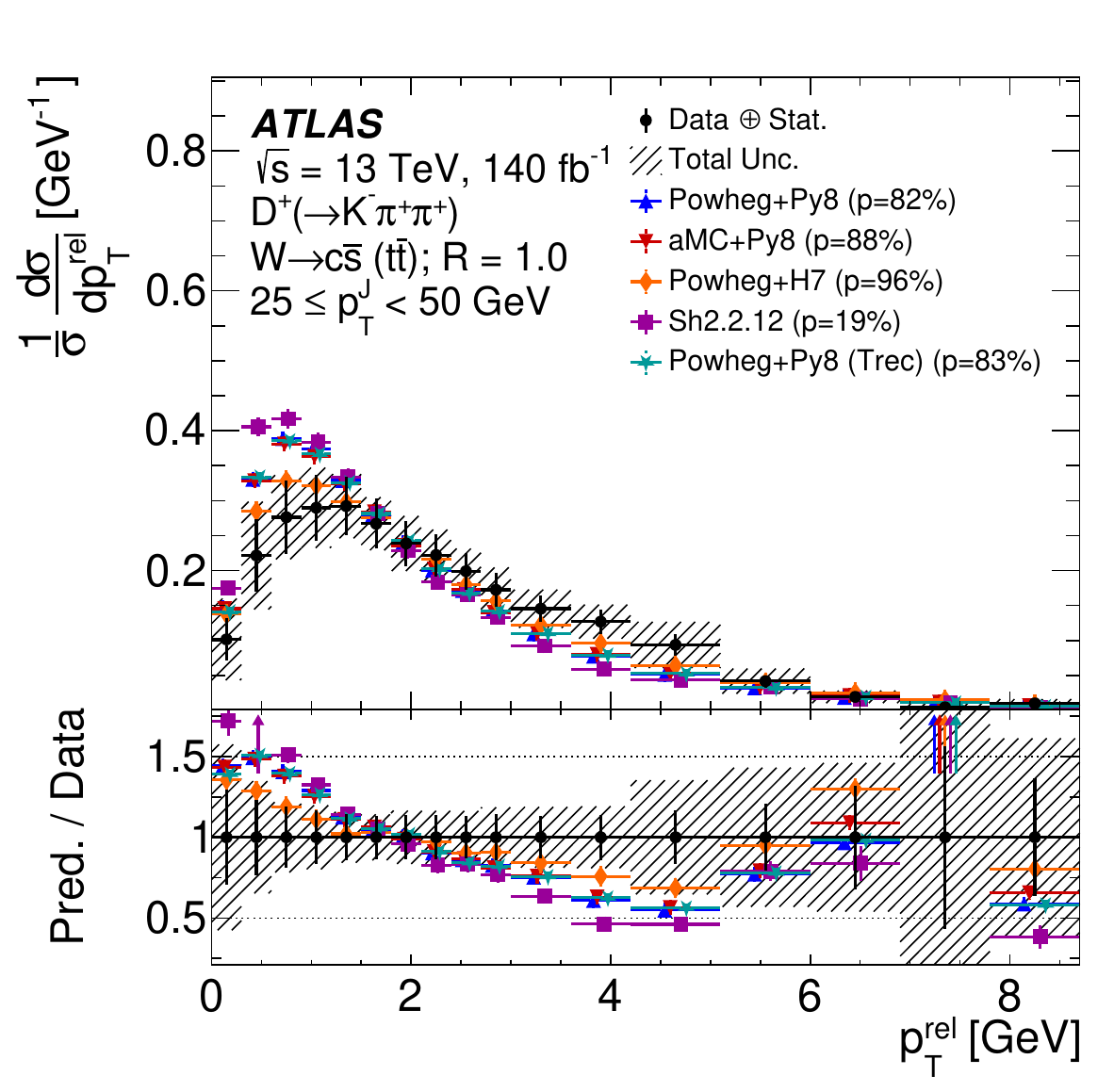}
}
\\
\caption{Particle-level measurements of the normalised cross sections for \Dplus mesons associated with jets in the interval $\SI{25}{\GeV} \le \ptJ < \SI{50}{\GeV}$, for \Wtocs decays in \ttbar events as a function of \zl (top row) and \ptRel (bottom row), for $R=0.4$ particle jets (left), $R=0.6$ \chjets (centre) and $R=1.0$ \chjets (right); the $R=0.8$ results are shown in \Fig{\ref{fig:results:Dplus_R8-bin34}}. The hatched bands show the total uncertainty of the measurement. The vertical dotted lines indicate the minimum value of the fragmentation variable that is accessible to all jets in the \ptJ interval. The $p$-values shown in the figure legends are the $\chi^2$ probabilities of the compatibility of the data with the corresponding MC prediction, as defined in \Sect{\ref{sec:results:compatibility}}. Arrows in the ratio panels indicate predictions outside the displayed range.}
\end{figure}

\begin{figure}[tbph]
\centering
\subfloat[]{
\includegraphics[width=0.32\textwidth]{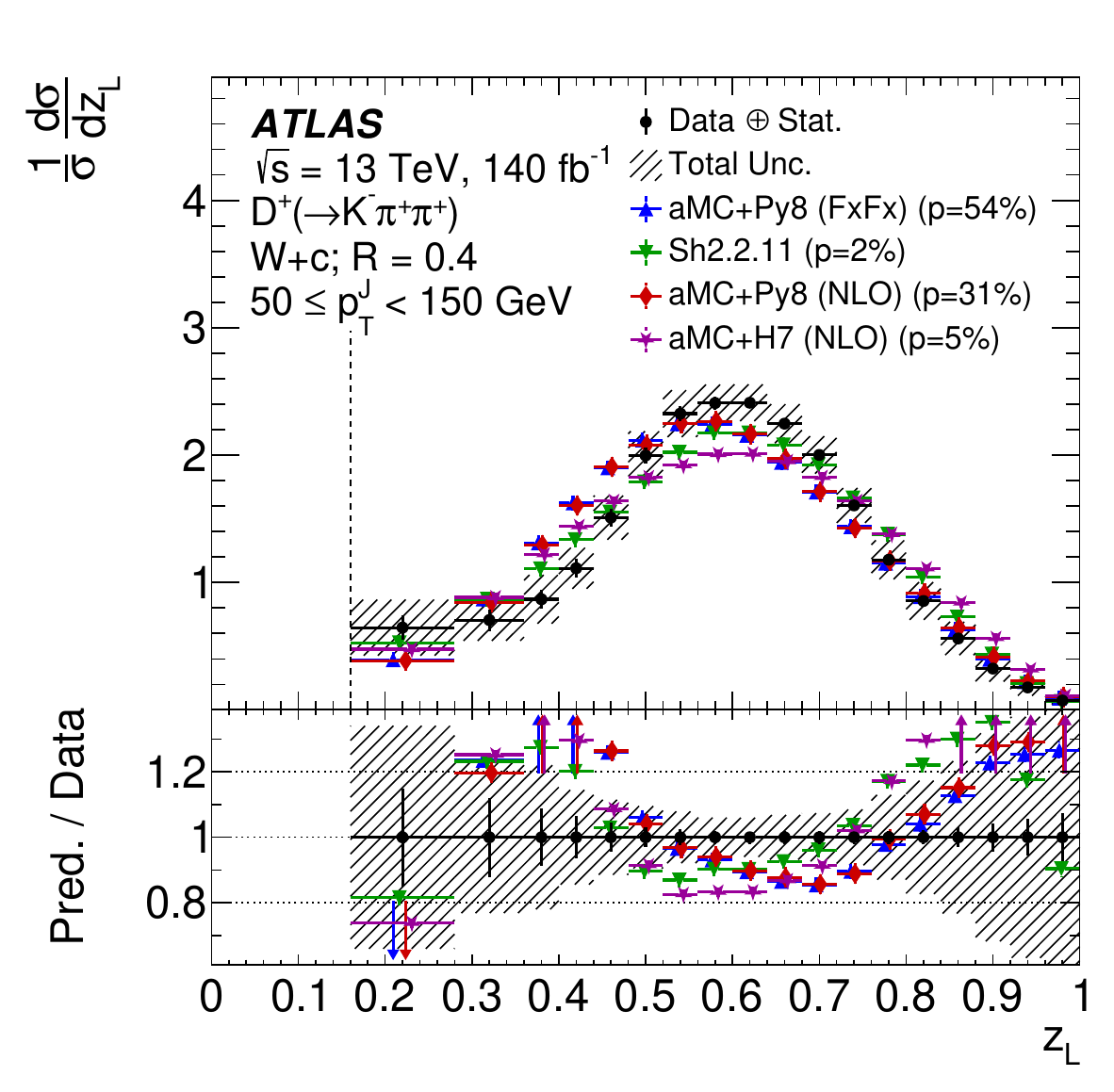}
}
\subfloat[]{
\includegraphics[width=0.32\textwidth]{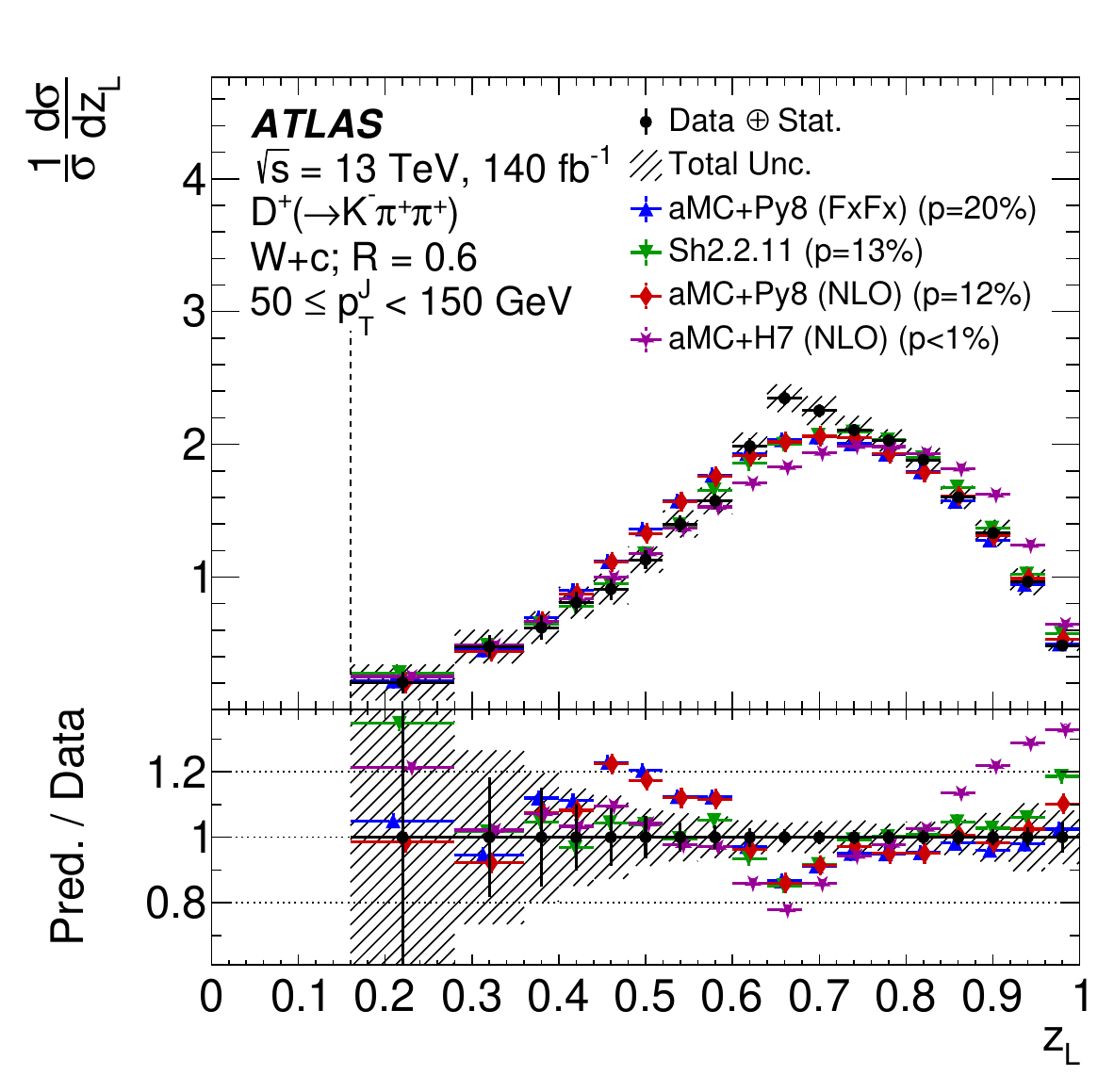}
}
\subfloat[]{
\includegraphics[width=0.32\textwidth]{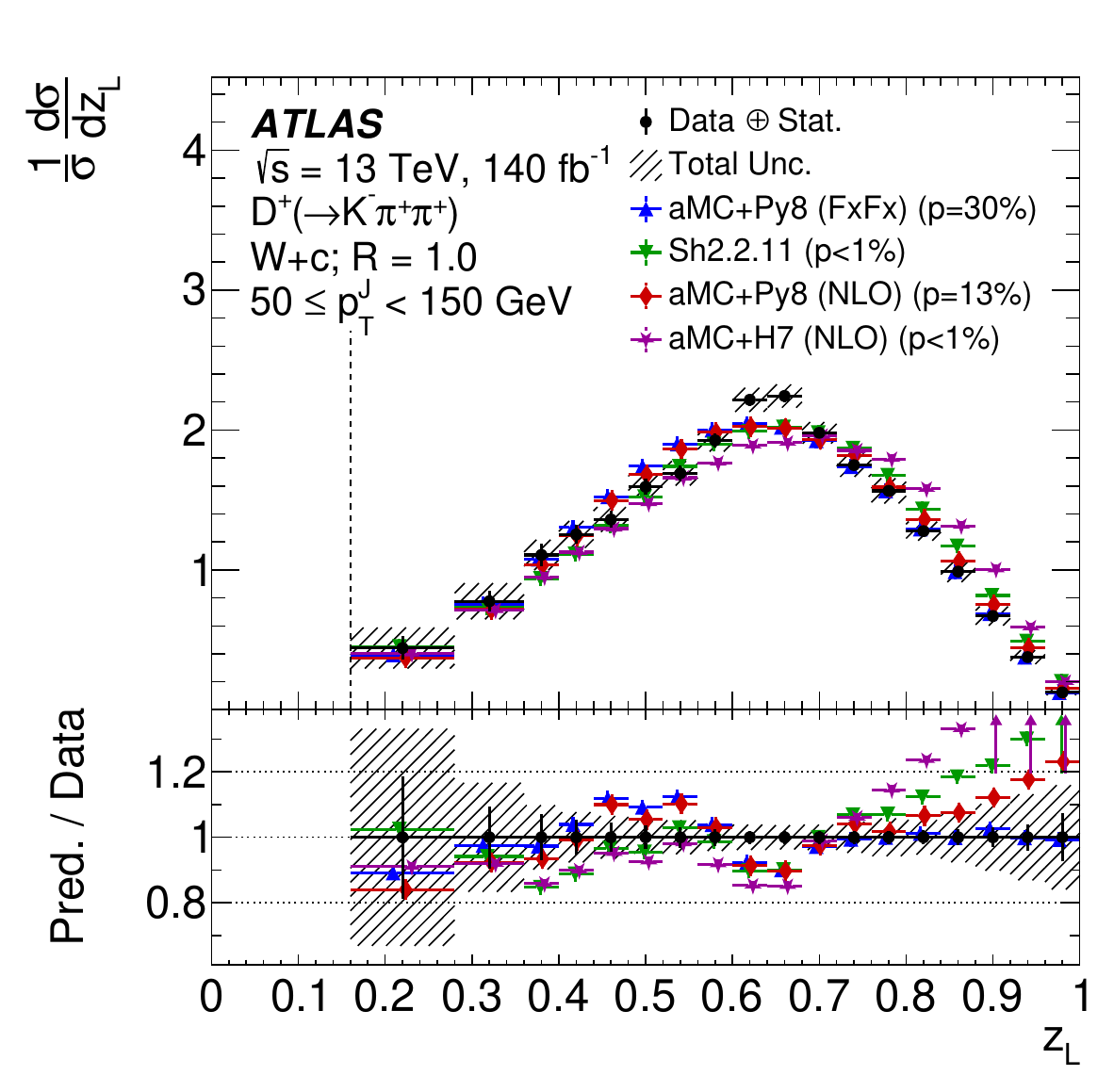}
}
\\
\subfloat[]{
\includegraphics[width=0.32\textwidth]{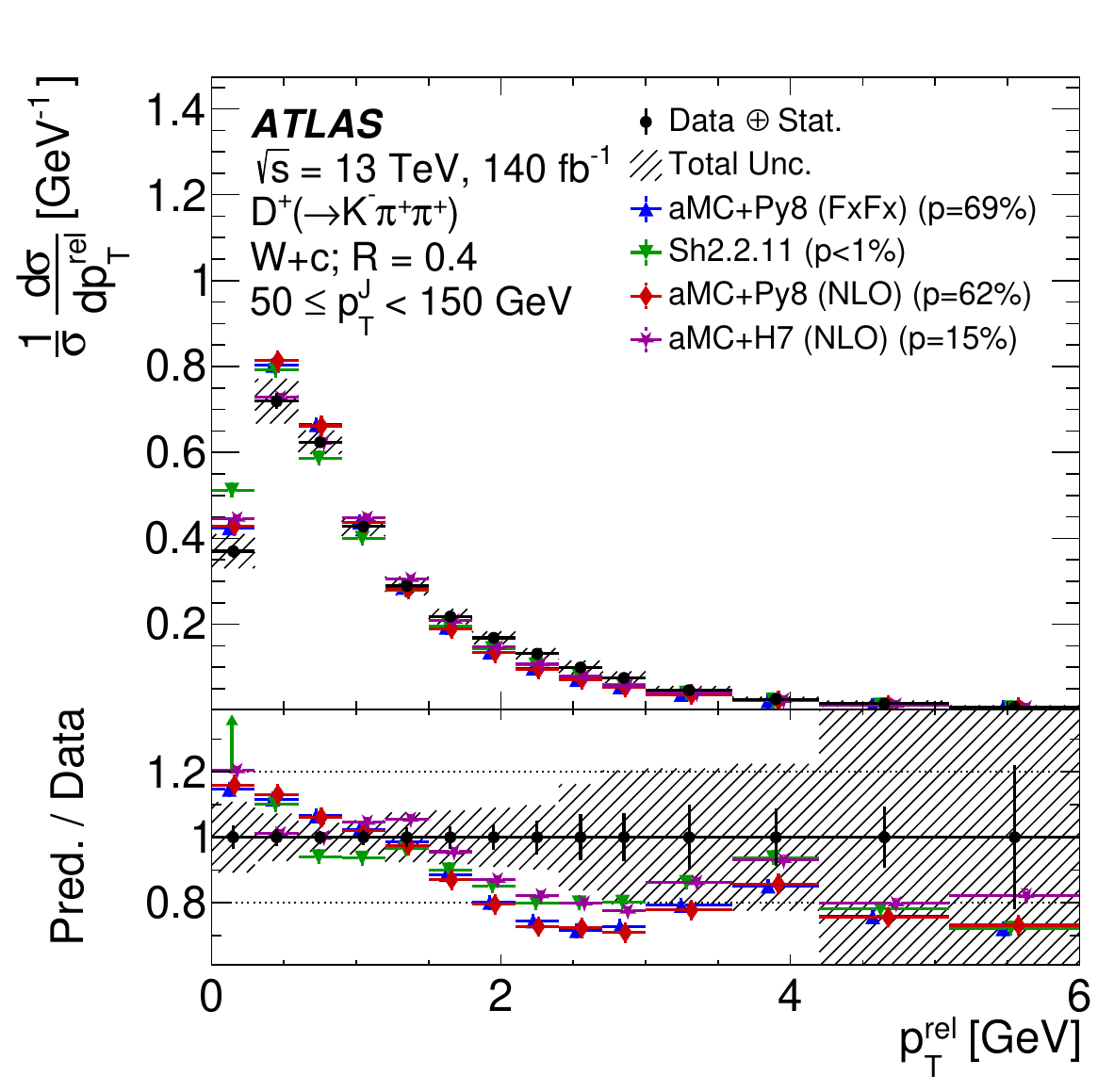}
}
\subfloat[]{
\includegraphics[width=0.32\textwidth]{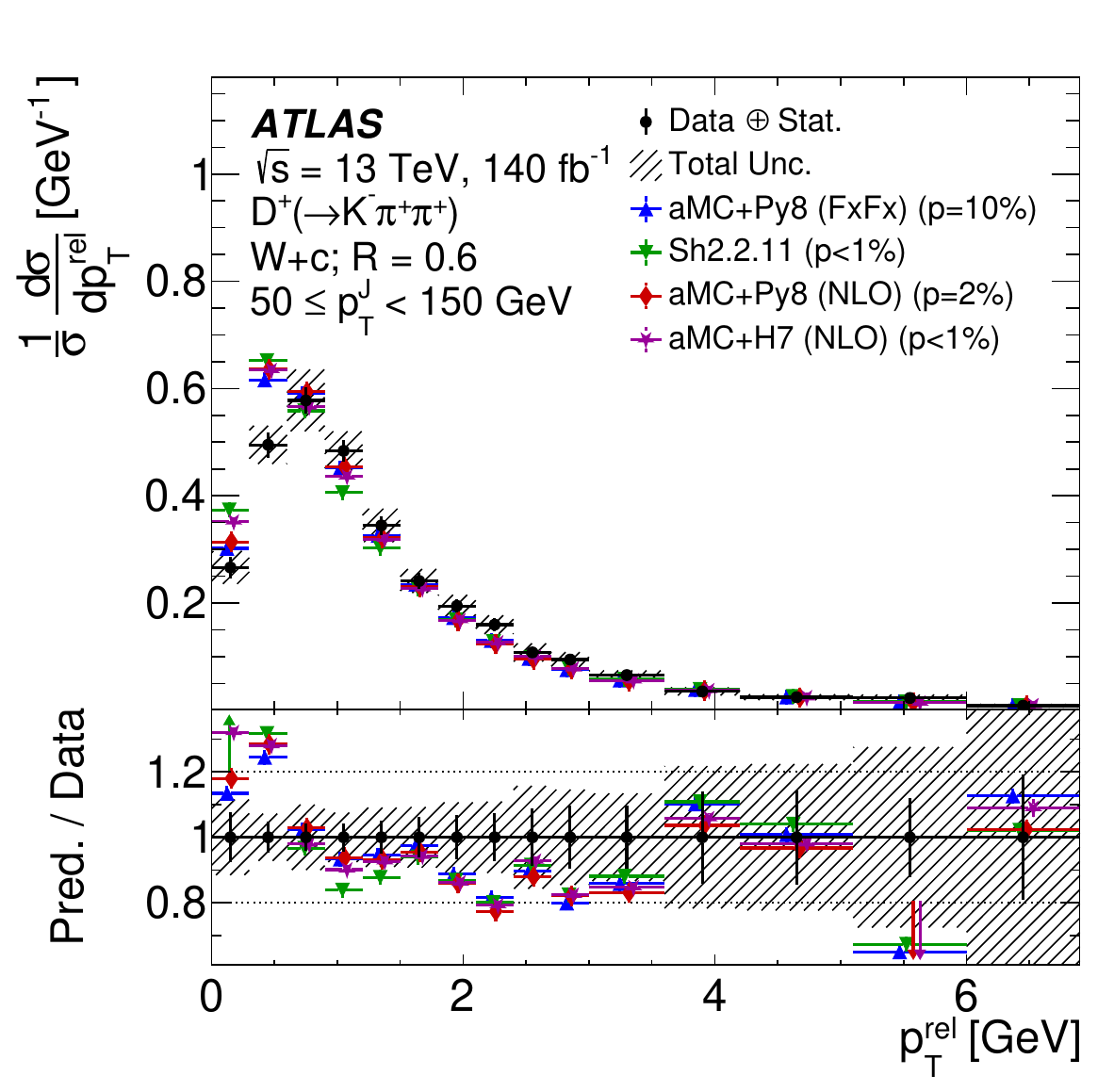}
}
\subfloat[]{
\includegraphics[width=0.32\textwidth]{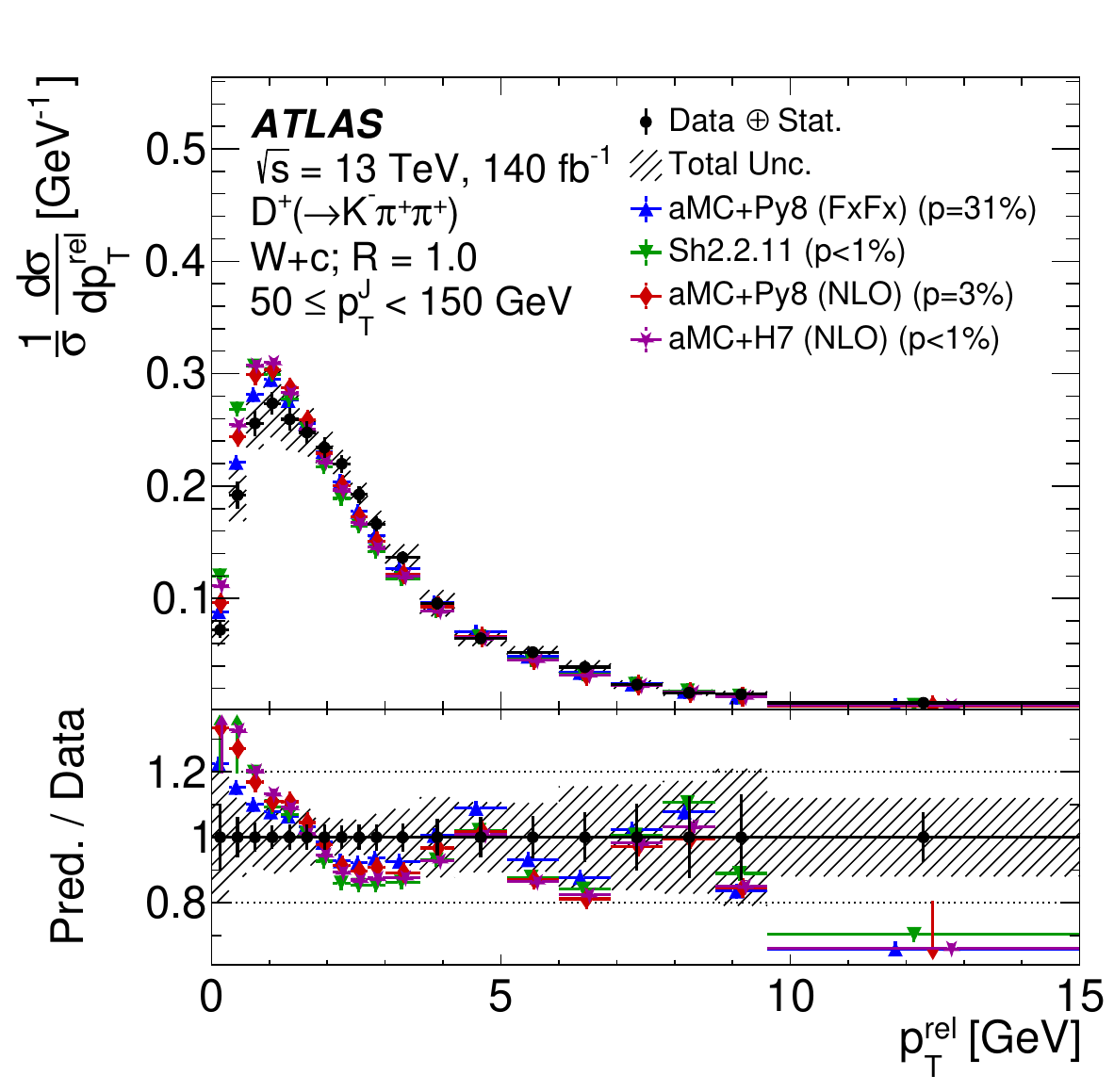}
}
\\
\caption{Particle-level measurements of the normalised cross sections for \Dplus mesons associated with jets in the interval $\SI{50}{\GeV} \le \ptJ < \SI{150}{\GeV}$, for \Wplusc events as a function of \zl (top row) and \ptRel (bottom row), for $R=0.4$ particle jets (left), $R=0.6$ \chjets (centre) and $R=1.0$ \chjets (right); the $R=0.8$ results are shown in \Fig{\ref{fig:results:Dplus_R8-bin34}}. The hatched bands show the total uncertainty of the measurement. The vertical dotted lines indicate the minimum value of the fragmentation variable that is accessible to all jets in the \ptJ interval. The $p$-values shown in the figure legends are the $\chi^2$ probabilities of the compatibility of the data with the corresponding MC prediction, as defined in \Sect{\ref{sec:results:compatibility}}. Arrows in the ratio panels indicate predictions outside the displayed range.}
\end{figure}

\subsection{Compatibility of the measurements with each other and with MC predictions}
\label{sec:results:compatibility}

Two distributions, either the measurements in \Wplusc and \ttbar events or the data and an MC prediction, are compared
separately for each \ptJ interval with a $\chi^2$ built from the differences between the two normalised distributions.
Only bins with unfolded data enter, and in the comparison of the \Wplusc and \ttbar measurements only bins measured in both.
For \ptRel, the measured bins depend on the \ptJ interval. For \zt and \zl, only the bins with $z > z^{\textrm{unbiased}}$ are used.
Both distributions are normalised over the bins that enter.
The covariance matrix of the $\chi^2$ is the sum of the covariance matrices of the two distributions, both propagated through this normalisation.
For the unfolded data, this is the full covariance matrix, including statistical and systematic uncertainties and their
bin-to-bin correlations. For an MC prediction, it is the statistical covariance matrix.
Because of the normalisation, the covariance matrix is singular. The $\chi^2$ is therefore computed with its pseudo-inverse,
which gives the same value as removing any one bin and inverting the covariance matrix of the remaining bins.
The number of degrees of freedom is the number of bins used minus one, and the quoted $p$-value is the probability of
obtaining a larger $\chi^2$ for this number of degrees of freedom.

The compatibility of the fragmentation observables obtained in \Wplusc events and in \ttbar events is assessed first.
These compatibility tests are summarised in \Tab{\ref{tab:results:compare_0tagvs2tag_all}}.
Because the 0-tag and $ \geq 2$-tag regions are unfolded separately, the $\chi^2$ test does not account for correlations in systematic uncertainties between the two.  However, the two leading uncertainties in the $\geq 2$-tag case are the statistical uncertainty, which is independent of the 0-tag region, and the difference in the response between the baseline and alternative \ttbar samples, which affects the 0-tag region only through the small \ttbar background. Such correlations are therefore not expected to have a significant effect on the results.
In the interval $\SI{25}{\GeV} \le \ptJ < \SI{50}{\GeV}$, the unfolded \Wplusc and \ttbar distributions are compatible with each other for all jet collections.
In the highest \ptJ interval, they are compatible for $R=0.4$ particle jets. As the radius parameter increases, an excess of candidates appears at large \ptRel for the \ttbar
events relative to the \Wplusc events, and the \zt and \zl distributions are softer in the \ttbar events. For $R=1.0$ \chjets, the $p$-values are between 0.2\% and 2.7\%, except for the \DstarPlus \zl distribution, and for \Dplus mesons the mean \zt is $0.53\pm 0.03$ in \ttbar events and $0.60\pm 0.01$ in \Wplusc events. The behaviours for the \Dplus and \DstarPlus are similar, although the statistical power is greater for the \Dplus.  These results suggest that the fragmentation observables in the \ttbar events are affected by the presence of nearby jets.

\begin{table}[tbhp]
\caption{Compatibility of the particle-level distributions for $W+c$ (unfolded from the 0-tag distributions) and $t\overline t$ (unfolded from the $\geq 2$-tag distributions). The table shows the $\chi^2$ probability, for the number of degrees of freedom, obtained by comparing unfolded data for the two distributions.  The $\chi^2$ calculation uses the covariance matrices for the distributions, assuming the two are uncorrelated.}
\label{tab:results:compare_0tagvs2tag_all}
\centering
\scriptsize
\begin{tabular}{llrrrr}
\toprule
\multicolumn{6}{c}{\Dplus}\\
\midrule
\multicolumn{1}{c}{Variable} & \multicolumn{1}{c}{\ptJ range} & \multicolumn{1}{c}{particle jet}   & \multicolumn{1}{c}{\chjet}   & \multicolumn{1}{c}{\chjet}  & \multicolumn{1}{c}{\chjet}  \\
& \multicolumn{1}{c}{(\GeV)} & \multicolumn{1}{c}{$R=0.4$}  & \multicolumn{1}{c}{$R=0.6$}  &  \multicolumn{1}{c}{$R=0.8$} &  \multicolumn{1}{c}{$R=1.0$} \\
\midrule
\multirow{2}{*}{\zt}
&  $25- 50$ & 99.9\% & 94.1\% & 92.0\% & 95.6\%\\
& $50- 150$ & 94.8\% & 4.1\% & 25.2\% & 2.7\% \\
\midrule
\multirow{2}{*}{\zl}
& $25- 50$  & 100.0\% & 78.4\% & 97.8\% & 62.6\% \\
& $50- 150$ & 88.3\% & 18.6\% & 16.7\% & 2.1\% \\
\midrule
\multirow{2}{*}{\ptRel}
& $25- 50$ & 99.9\% & 22.4\% & 90.1\% & 97.4\% \\
& $50- 150$ & 96.7\% & 10.3\% & 12.1\% & 1.9\% \\
\midrule
\midrule
\multicolumn{6}{c}{\DstarPlus}\\
\midrule
\multicolumn{1}{c}{Variable} & \multicolumn{1}{c}{\ptJ range} & \multicolumn{1}{c}{particle jet}   & \multicolumn{1}{c}{\chjet}   & \multicolumn{1}{c}{\chjet}  & \multicolumn{1}{c}{\chjet}  \\
& \multicolumn{1}{c}{(\GeV)} & \multicolumn{1}{c}{$R=0.4$}  & \multicolumn{1}{c}{$R=0.6$}  &  \multicolumn{1}{c}{$R=0.8$} &  \multicolumn{1}{c}{$R=1.0$} \\
\midrule
\multirow{2}{*}{\zt}
& $25- 50$ & 99.8\% & 62.2\% & 79.1\% & 78.3\% \\
& $50- 150$ & 85.9\% & 25.3\% & 27.6\% & 2.1\% \\
\midrule
\multirow{2}{*}{\zl}
& $25- 50$ & 99.9\% & 72.8\% & 95.7\% & 82.0\% \\
& $50- 150$ & 38.4\% & 73.4\% & 62.6\% & 24.0\% \\
\midrule
\multirow{2}{*}{\ptRel}
& $25- 50$  & 95.4\% & 87.5\% & 99.5\% & 84.2\% \\
& $50- 150$ & 99.6\% & 29.0\% & 57.3\% & 0.2\% \\
\bottomrule
\end{tabular}
\end{table}


The compatibility of the data with MC predictions is given
in  \Tabrange{\ref{tab:results:compare_0tag_zt_MCtoData}}{\ref{tab:results:compare_2tag_ptRel_MCtoData}} and summarised below.
For \Wplusc events and the \Dplus channel, the MC configurations that use \PYTHIA with the A14 tune agree reasonably with the data for \zt and \zl. Their $p$-values are below 2\% only in the highest \ptJ interval, for $R=0.6$ and $R=0.8$ \chjets.
Among the three observables, \ptRel shows the largest discrepancies between the data and \PYTHIA. For \chjets in the interval $25\le \ptJ < 50$~\GeV, the $p$-values are at most 1.1\% for \genamcPyFx and at most $5\times 10^{-4}$ for \genamcPyNLO.
For the less precise \DstarPlus channel, the \PYTHIA configurations agree well with the data for all three fragmentation observables.
In the \Dplus channel, \genSh predictions for \zt and \zl are compatible with the data for $R=0.4$ particle jets and $R=0.6$ \chjets, with the lowest $p$-values, about 2\%, in the highest \ptJ interval, but the compatibility degrades as $R$ increases, with $p$-values below 1\% in most \ptJ intervals for $R=0.8$ and $R=1.0$ \chjets.
For \ptRel, the disagreement between \genSh and data is severe for all \chjet collections and, in the highest \ptJ interval, also for $R=0.4$ particle jets.
For the \DstarPlus channel, data and \genSh show poor compatibility for the $R=0.4$ particle jets, with $p$-values below 2\% except for \ptRel.  For \chjets, the $p$-values for \zt and \zl again decrease with increasing $R$, from above 26\% for $R=0.6$ to between 0.2\% and 13\% for $R=1.0$. For \ptRel, the compatibility is poor for $R=0.6$ \chjets in the two highest \ptJ intervals.
In the \Dplus channel, \genamcHNLO has acceptable agreement with the data for all observables for $R=0.4$ particle jets, but shows poor agreement with the data for all three \chjet collections, for all fragmentation observables except \ptRel in the lowest \ptJ interval.  In the less precise \DstarPlus channel, \genamcHNLO describes \ptRel acceptably, but \zt and \zl poorly for $R=0.8$ and $R=1.0$ \chjets, with $p$-values below 1\% in most \ptJ intervals.

For \ttbar events, all MC configurations that utilise \PYTHIA and the A14 tune agree well with the measurements. The lowest $p$-values, between 1.4\% and 2.4\%, are found for \zl in the \DstarPlus channel with $R=0.4$ particle jets in the highest \ptJ interval.  The results are not sensitive to differences in the choice of \ttbar recoil scheme.
The effects of colour reconnection and of the underlying event on the \ttbar predictions are also studied at particle level, for the mean \zt. Alternative colour-reconnection models~\cite{ATL-PHYS-PUB-2017-008} change it by less than 1\%, and the A14 Var1 variations by less than 1.5\%. These changes are smaller than the measurement uncertainties in the mean \zt, which are 2.4--11\%, and all of these predictions describe the measured \zt distributions with $p$-values of at least 8\%.
\genShtwelve is also consistent with data.
In the \Dplus channel, agreement between the data and \genPowHseven is poor for $R=0.4$ particle jets.
Agreement using \chjets is reasonable for all three observables.
Measurements for the \DstarPlus channel are less precise and agree within uncertainties with all the MC configurations, except that \genPowHseven is disfavoured for \ptRel with $R=0.4$ particle jets in the highest \ptJ interval ($p = 0.3\%$).

\begin{table}[htbp]
\caption{Compatibility of the normalised particle-level \zt distributions for \Dmeson mesons
associated with $W+c$ production with the predictions of several MC generators.
The table shows the $\chi^2$ probability, for the number of degrees of freedom, obtained by comparing the MC predictions to the unfolded data (\Sect{\ref{sec:results:compatibility}}).}
\label{tab:results:compare_0tag_zt_MCtoData}
\centering
\scriptsize
\begin{tabular}{llrrrr}
\toprule
\multicolumn{6}{c}{\Dplus, \zt, \Wplusc}\\
\midrule
\multicolumn{1}{c}{Prediction} & \multicolumn{1}{c}{\ptJ range} & \multicolumn{1}{c}{particle jet}   & \multicolumn{1}{c}{\chjet}   & \multicolumn{1}{c}{\chjet}  & \multicolumn{1}{c}{\chjet}  \\
& \multicolumn{1}{c}{(\GeV)} & \multicolumn{1}{c}{$R=0.4$}  & \multicolumn{1}{c}{$R=0.6$} &  \multicolumn{1}{c}{$R=0.8$} &  \multicolumn{1}{c}{$R=1.0$} \\
\midrule
\multirow{3}{*}{\genamcPyFx}
& $20-25$ & \multicolumn{1}{c}{--} & 99.3\% & 84.3\% & 98.8\% \\
& $25-50$ & 95.6\% & 14.1\% & 51.3\% & 43.2\% \\
& $50-150$ & 65.1\% & 1.4\% & 0.3\% & 25.1\% \\
\midrule
\multirow{3}{*}{{\genSh}}
& $20-25$ & \multicolumn{1}{c}{--} & 10.6\% & 10.0\% & 0.2\% \\
& $25-50$  & 25.6\% & 77.9\% & 0.6\% & $<10^{-5}$ \\
& $50-150$ & 33.2\% & 1.7\% & 1$\times 10^{-5}$ & 1$\times 10^{-4}$ \\
\midrule
\multirow{3}{*}{\genamcPyNLO}
& $20-25$ & \multicolumn{1}{c}{--} & 95.9\% & 97.7\% & 96.7\% \\
& $25-50$ & 89.9\% & 36.9\% & 33.0\% & 26.4\% \\
& $50-150$ & 49.7\% & 0.9\% & 0.1\% & 10.3\% \\
\midrule
\multirow{3}{*}{\genamcHNLO}
& $20-25$ & \multicolumn{1}{c}{--} & 2$\times 10^{-5}$ & 0.3\% & 2.5\% \\
& $25-50$ & 9.3\% & 3$\times 10^{-4}$ & $<10^{-5}$ & $<10^{-5}$\\
& $50-150$ & 4.1\% & $<10^{-5}$ & $<10^{-5}$ & $<10^{-5}$\\
\midrule
\midrule
\multicolumn{6}{c}{\DstarPlus, \zt, \Wplusc}\\
\midrule
\multicolumn{1}{c}{Prediction} & \multicolumn{1}{c}{\ptJ range} & \multicolumn{1}{c}{particle jet}   & \multicolumn{1}{c}{\chjet}   & \multicolumn{1}{c}{\chjet}  & \multicolumn{1}{c}{\chjet}  \\
& \multicolumn{1}{c}{(\GeV)} & \multicolumn{1}{c}{$R=0.4$}  & \multicolumn{1}{c}{$R=0.6$} &  \multicolumn{1}{c}{$R=0.8$} &  \multicolumn{1}{c}{$R=1.0$} \\
\midrule
\multirow{3}{*}{\genamcPyFx}
& $20-25$ &\multicolumn{1}{c}{--} & 94.6\% & 99.3\% & 100.0\% \\
& $25-50$ & 84.9\% & 93.8\% & 69.7\% & 40.8\% \\
& $50-150$ & 87.4\% & 50.7\% & 45.4\% & 68.1\% \\
\midrule
\multirow{3}{*}{{\genSh}}
& $20-25$ & \multicolumn{1}{c}{--} & 72.1\% & 37.3\% & 3.6\% \\
& $25-50$  & 0.1\% & 42.2\% & 1.6\% & 0.2\% \\
& $50-150$ & 2$\times 10^{-4}$ & 26.8\% & 15.2\% & 1.6\% \\
\midrule
\multirow{3}{*}{\genamcPyNLO}
& $20-25$ & \multicolumn{1}{c}{--} & 63.6\% & 97.4\% & 95.2\% \\
& $25-50$ & 58.8\% & 79.7\% & 28.0\% & 22.2\% \\
& $50-150$ & 87.5\% & 34.2\% & 17.8\% & 27.2\% \\
\midrule
\multirow{3}{*}{\genamcHNLO}
& $20-25$ &  \multicolumn{1}{c}{--} & 37.2\% & 19.1\% & 8.1\% \\
& $25-50$ & 3.2\% & 0.8\% & $<10^{-5}$ & 2$\times 10^{-4}$ \\
& $50-150$ & 0.1\% & 6.3\% & 0.3\% & 1$\times 10^{-3}$ \\
\bottomrule
\end{tabular}
\end{table}


\begin{table}[htbp]
\caption{Compatibility of the normalised particle-level \zl distributions for \Dmeson mesons
associated with $W+c$ production with the predictions of several MC generators.
The table shows the $\chi^2$ probability, for the number of degrees of freedom, obtained by comparing the MC predictions to the unfolded data (\Sect{\ref{sec:results:compatibility}}).}
\centering
\scriptsize
\begin{tabular}{llrrrr}
\toprule
\multicolumn{6}{c}{\Dplus, \zl, \Wplusc}\\
\midrule
\multicolumn{1}{c}{Prediction} & \multicolumn{1}{c}{\ptJ range} & \multicolumn{1}{c}{particle jet}   & \multicolumn{1}{c}{\chjet}   & \multicolumn{1}{c}{\chjet}  & \multicolumn{1}{c}{\chjet}  \\
& \multicolumn{1}{c}{(\GeV)} & \multicolumn{1}{c}{$R=0.4$}  & \multicolumn{1}{c}{$R=0.6$} &  \multicolumn{1}{c}{$R=0.8$} &  \multicolumn{1}{c}{$R=1.0$} \\
\midrule
\multirow{3}{*}{\genamcPyFx}
& $20-25$ &  \multicolumn{1}{c}{--} & 99.6\% & 97.8\% & 99.6\% \\
& $25- 50$ & 97.4\% & 27.2\% & 67.4\% & 60.9\% \\
& $50- 150$ & 53.6\% & 19.7\% & 2.3\% & 30.3\% \\
\midrule
\multirow{3}{*}{{\genSh}}
& $20-25$ & \multicolumn{1}{c}{--} & 12.8\% & 5.6\% & 1.7\% \\

& $25- 50$ & 29.9\% & 69.7\% & 0.2\% & $<10^{-5}$ \\
& $50- 150$ &  1.8\% & 12.6\% & 7$\times 10^{-5}$ & 1$\times 10^{-4}$ \\
\midrule
\multirow{3}{*}{\genamcPyNLO}
& $20-25$ &  \multicolumn{1}{c}{--} & 99.8\% & 84.2\% & 62.4\% \\
& $25- 50$ & 90.2\% & 60.5\% & 64.1\% & 21.8\% \\
& $50- 150$ & 31.3\% & 11.9\% & 2.2\% & 13.4\% \\
\midrule
\multirow{3}{*}{\genamcHNLO}
& $20-25$ &  \multicolumn{1}{c}{--} & 7$\times 10^{-5}$ & 1$\times 10^{-4}$ & 0.9\% \\
& $25- 50$ & 16.5\% & $<10^{-5}$ & $<10^{-5}$ & $<10^{-5}$ \\
& $50- 150$ & 5.2\% & 5$\times 10^{-5}$ & $<10^{-5}$ & $<10^{-5}$\\
\midrule
\midrule
\multicolumn{6}{c}{\DstarPlus, \zl, \Wplusc}\\
\midrule
\multicolumn{1}{c}{Prediction} & \multicolumn{1}{c}{\ptJ range} & \multicolumn{1}{c}{particle jet}   & \multicolumn{1}{c}{\chjet}   & \multicolumn{1}{c}{\chjet}  & \multicolumn{1}{c}{\chjet}  \\
& \multicolumn{1}{c}{(\GeV)} & \multicolumn{1}{c}{$R=0.4$}  & \multicolumn{1}{c}{$R=0.6$} &  \multicolumn{1}{c}{$R=0.8$} &  \multicolumn{1}{c}{$R=1.0$} \\
\midrule
\multirow{3}{*}{\genamcPyFx}
& $20-25$ &  \multicolumn{1}{c}{--} & 44.6\% & 98.4\% & 98.5\% \\
&  $25- 50$ & 95.6\% & 97.5\% & 99.5\% & 96.7\% \\
& $50- 150$ & 71.8\% & 75.7\% & 72.4\% & 88.0\% \\
\midrule
\multirow{3}{*}{{\genSh}}
& $20-25$ & \multicolumn{1}{c}{--} & 42.8\% & 28.1\% & 1.0\% \\
& $25- 50$  & 0.2\% & 76.8\% & 1.9\% & 13.2\% \\
& $50- 150$ & 1.6\% & 53.0\% & 28.0\% & 5.2\% \\
\midrule
\multirow{3}{*}{\genamcPyNLO}
& $20-25$ &  \multicolumn{1}{c}{--} & 37.6\% & 85.5\% & 81.1\% \\
& $25- 50$ & 76.3\% & 97.9\% & 68.8\% & 94.7\% \\
& $50- 150$ & 71.9\% & 60.7\% & 37.9\% & 61.8\% \\
\midrule
\multirow{3}{*}{\genamcHNLO}
& $20-25$ &  \multicolumn{1}{c}{--} & 12.4\% & 20.3\% & 1.1\% \\
& $25- 50$ & 4.7\% & 5.0\% & 2$\times 10^{-4}$ & 3.8\% \\
& $50- 150$ & 2.8\% & 12.1\% & 0.1\% & 5$\times 10^{-4}$ \\
\bottomrule
\end{tabular}
\end{table}


\begin{table}[htbp]
\caption{Compatibility of the normalised particle-level \ptRel distributions for \Dmeson mesons
associated with $W+c$ production with the predictions of several MC generators.
The table shows the $\chi^2$ probability, for the number of degrees of freedom, obtained
by comparing the MC predictions to the unfolded data (\Sect{\ref{sec:results:compatibility}}).}
\centering
\scriptsize
\begin{tabular}{llrrrr}
\toprule
\multicolumn{6}{c}{\Dplus, \ptRel, \Wplusc}\\
\midrule
\multicolumn{1}{c}{Prediction} & \multicolumn{1}{c}{\ptJ range} & \multicolumn{1}{c}{particle jet}   & \multicolumn{1}{c}{\chjet}   & \multicolumn{1}{c}{\chjet}  & \multicolumn{1}{c}{\chjet}  \\
& \multicolumn{1}{c}{(\GeV)} & \multicolumn{1}{c}{$R=0.4$}  & \multicolumn{1}{c}{$R=0.6$}  &  \multicolumn{1}{c}{$R=0.8$} &  \multicolumn{1}{c}{$R=1.0$} \\
\midrule
\multirow{3}{*}{\genamcPyFx}
& $20-25$ &  \multicolumn{1}{c}{--} & 22.6\% & 39.7\% & 69.2\% \\
& $25-50$ & 100.0\% & 1.1\% & 2$\times 10^{-5}$ & 0.3\% \\
& $50-150$ & 68.9\% & 10.0\% & 43.3\% & 30.9\% \\
\midrule
\multirow{3}{*}{{\genSh}}
& $20-25$ &  \multicolumn{1}{c}{--} & $<10^{-5}$ & $<10^{-5}$ & 9$\times 10^{-4}$\\
& $25- 50$  & 22.2\% & $<10^{-5}$ & $<10^{-5}$ & $<10^{-5}$  \\
& $50- 150$ & 0.4\% & 2$\times 10^{-5}$ & 0.1\% & 3$\times 10^{-4}$ \\
\midrule
\multirow{3}{*}{\genamcPyNLO}
& $20-25$ & \multicolumn{1}{c}{--} & 8.5\% & 8.8\% & 23.8\% \\
& $25- 50$ & 100.0\% & 5$\times 10^{-4}$ & $<10^{-5}$ & $<10^{-5}$ \\
& $50- 150$ & 61.7\% & 1.6\% & 6.7\% & 2.6\% \\
\midrule
\multirow{3}{*}{\genamcHNLO}
& $20-25$ & \multicolumn{1}{c}{--} & 5.1\% & 5.3\% & 27.5\% \\
& $25- 50$ & 96.3\% & 1$\times 10^{-4}$ & $<10^{-5}$ & $<10^{-5}$\\
& $50- 150$ & 15.1\% & 0.1\% & 0.3\% & 0.3\%\\
\midrule
\midrule
\multicolumn{6}{c}{\DstarPlus, \ptRel, \Wplusc}\\
\midrule
\multicolumn{1}{c}{Prediction} & \multicolumn{1}{c}{\ptJ range} & \multicolumn{1}{c}{particle jet}   & \multicolumn{1}{c}{\chjet}   & \multicolumn{1}{c}{\chjet}  & \multicolumn{1}{c}{\chjet}  \\
& \multicolumn{1}{c}{(\GeV)} & \multicolumn{1}{c}{$R=0.4$}  & \multicolumn{1}{c}{$R=0.6$} &  \multicolumn{1}{c}{$R=0.8$} &  \multicolumn{1}{c}{$R=1.0$} \\
\midrule
\multirow{3}{*}{\genamcPyFx}
& $20-25$ & \multicolumn{1}{c}{--} & 91.1\% & 92.4\% & 90.3\% \\
& $25-50$ & 94.4\% & 83.4\% & 95.0\% & 98.0\% \\
& $50-150$  & 51.8\% & 22.8\% & 80.5\% & 100.0\% \\
\midrule
\multirow{3}{*}{{\genSh}}
& $20-25$ & \multicolumn{1}{c}{--} & 38.8\% & 12.7\% & 0.6\% \\
& $25-50$  & 8.4\% & 0.6\% & 2.3\% & 78.4\% \\
& $50-150$ & 4.9\% & 3$\times 10^{-4}$ & 6.1\% & 61.9\% \\
\midrule
\multirow{3}{*}{\genamcPyNLO}
& $20-25$ & \multicolumn{1}{c}{--} & 72.4\% & 86.9\% & 69.8\% \\
& $25-50$ & 95.6\% & 70.3\% & 67.9\% & 95.5\% \\
& $50-150$ & 39.5\% & 4.5\% & 49.9\% & 93.4\% \\
\midrule
\multirow{3}{*}{\genamcHNLO}
& $20-25$ & \multicolumn{1}{c}{--} & 63.1\% & 72.3\% & 25.4\% \\
& $25-50$ & 27.3\% & 57.5\% & 44.3\% & 91.0\% \\
& $50-150$ & 85.4\% & 3.0\% & 26.8\% & 71.9\% \\
\bottomrule
\end{tabular}
\end{table}


\begin{table}[htbp]
\caption{Compatibility of the normalised particle-level \zt distributions for \Dmeson mesons from \Wtocs decays in \ttbar events
with the predictions of several MC generators.
The table shows the $\chi^2$ probability, for the number of degrees of freedom, obtained by comparing the MC predictions to the unfolded data (\Sect{\ref{sec:results:compatibility}}).}
\centering
\scriptsize
\begin{tabular}{llrrrr}
\toprule
\multicolumn{6}{c}{\Dplus, \zt, \Wtocs (\ttbar)}\\
\midrule
\multicolumn{1}{c}{Prediction} & \multicolumn{1}{c}{\ptJ range} & \multicolumn{1}{c}{particle jet}   & \multicolumn{1}{c}{\chjet}   & \multicolumn{1}{c}{\chjet}  & \multicolumn{1}{c}{\chjet}  \\
& \multicolumn{1}{c}{(\GeV)} & \multicolumn{1}{c}{$R=0.4$}  & \multicolumn{1}{c}{$R=0.6$} &  \multicolumn{1}{c}{$R=0.8$} &  \multicolumn{1}{c}{$R=1.0$} \\
\midrule
\multirow{2}{*}{\genaMCPy}
& $25-50$ & 94.7\% & 96.4\% & 84.4\% & 85.4\% \\
& $50-150$ & 86.8\% & 11.7\% & 84.9\% & 74.6\% \\
\midrule
\multirow{2}{*}{\genPowPy}
& $25-50$ & 96.3\% & 96.0\% & 81.4\% & 88.3\% \\
& $50-150$ & 80.6\% & 9.8\% & 92.3\% & 72.2\% \\
\midrule
\multirow{2}{*}{\genPowHseven}
& $25-50$ & 0.8\% & 53.8\% & 29.1\% & 79.9\% \\
& $50-150$ & 9.3\% & 4.4\% & 95.5\% & 67.9\% \\
\midrule
\multirow{2}{*}{\genShtwelve}
& $25-50$ & 92.5\% & 86.5\% & 45.0\% & 89.7\% \\
& $50-150$ & 25.0\% & 2.1\% & 35.0\% & 36.9\% \\
\midrule
\multirow{2}{*}{\genPowPyTrec}
& $25-50$ & 95.7\% & 96.2\% & 83.1\% & 90.8\% \\
& $50-150$ & 77.8\% & 10.2\% & 88.4\% & 70.2\% \\
\midrule
\midrule
\multicolumn{6}{c}{\DstarPlus, \zt, \Wtocs (\ttbar)}\\
\midrule
\multicolumn{1}{c}{Prediction} & \multicolumn{1}{c}{\ptJ range} & \multicolumn{1}{c}{particle jet}   & \multicolumn{1}{c}{\chjet}   & \multicolumn{1}{c}{\chjet}  & \multicolumn{1}{c}{\chjet}  \\
& \multicolumn{1}{c}{(\GeV)} & \multicolumn{1}{c}{$R=0.4$}  & \multicolumn{1}{c}{$R=0.6$} &  \multicolumn{1}{c}{$R=0.8$} &  \multicolumn{1}{c}{$R=1.0$} \\
\midrule
\multirow{2}{*}{\genaMCPy}
& $25-50$ & 98.1\% & 69.2\% & 83.5\% & 79.9\% \\
& $50-150$ & 69.6\% & 49.1\% & 81.5\% & 85.9\% \\
\midrule
\multirow{2}{*}{\genPowPy}
& $25-50$  & 98.7\% & 50.8\% & 90.4\% & 77.8\% \\
& $50-150$ & 69.0\% & 44.0\% & 35.4\% & 50.9\% \\
\midrule
\multirow{2}{*}{\genPowHseven}
& $25-50$ & 36.3\% & 61.8\% & 93.9\% & 67.3\% \\
& $50-150$ & 58.6\% & 60.1\% & 85.9\% & 88.4\% \\
\midrule
\multirow{2}{*}{\genShtwelve}
& $25-50$ & 46.7\% & 74.2\% & 88.6\% & 42.9\% \\
& $50-150$ & 23.4\% & 63.9\% & 34.1\% & 52.1\% \\
\midrule
\multirow{2}{*}{\genPowPyTrec}
& $25-50$ & 98.9\% & 62.5\% & 82.1\% & 83.0\% \\
& $50-150$ & 67.6\% & 40.2\% & 48.8\% & 48.1\% \\
\bottomrule
\end{tabular}
\end{table}


\begin{table}[htbp]
\caption{Compatibility of the normalised particle-level \zl distributions for \Dmeson mesons  from \Wtocs decays in \ttbar events
with the predictions of several MC generators.
The table shows the $\chi^2$ probability, for the number of degrees of freedom, obtained
by comparing the MC predictions to the unfolded data (\Sect{\ref{sec:results:compatibility}}).}
\centering
\scriptsize
\begin{tabular}{llrrrr}
\toprule
\multicolumn{6}{c}{\Dplus, \zl, \Wtocs (\ttbar)}\\
\midrule
\multicolumn{1}{c}{Prediction} & \multicolumn{1}{c}{\ptJ range} & \multicolumn{1}{c}{particle jet}   & \multicolumn{1}{c}{\chjet}   & \multicolumn{1}{c}{\chjet}  & \multicolumn{1}{c}{\chjet}  \\
& \multicolumn{1}{c}{(\GeV)} & \multicolumn{1}{c}{$R=0.4$}  & \multicolumn{1}{c}{$R=0.6$}  &  \multicolumn{1}{c}{$R=0.8$} &  \multicolumn{1}{c}{$R=1.0$} \\
\midrule
\multirow{2}{*}{\genaMCPy}
& $25- 50$ & 77.1\% & 73.8\% & 74.1\% & 45.8\% \\
& $50- 150$ & 92.6\% & 11.6\% & 49.4\% & 54.6\% \\
\midrule
\multirow{2}{*}{\genPowPy}
& $25- 50$ & 85.2\% & 76.9\% & 65.4\% & 45.2\% \\
& $50- 150$ & 90.3\% & 14.7\% & 49.6\% & 47.2\% \\
\midrule
\multirow{2}{*}{\genPowHseven}
& $25- 50$ & 4$\times 10^{-4}$ & 10.8\% & 11.1\% & 11.7\% \\
& $50- 150$ & 40.1\% & 11.9\% & 48.0\% & 27.4\% \\
\midrule
\multirow{2}{*}{\genShtwelve}
& $25- 50$ & 88.3\% & 48.3\% & 18.9\% & 11.1\% \\
& $50- 150$ & 33.1\% & 5.8\% & 7.4\% & 12.0\% \\
\midrule
\multirow{2}{*}{\genPowPyTrec}
& $25- 50$ & 79.2\% & 73.1\% & 68.5\% & 45.3\% \\
& $50- 150$ & 79.4\% & 17.3\% & 52.9\% & 49.5\% \\
\midrule
\midrule
\multicolumn{6}{c}{\DstarPlus, \zl, \Wtocs (\ttbar)}\\
\midrule
\multicolumn{1}{c}{Prediction} & \multicolumn{1}{c}{\ptJ range} & \multicolumn{1}{c}{particle jet}   & \multicolumn{1}{c}{\chjet}   & \multicolumn{1}{c}{\chjet}  & \multicolumn{1}{c}{\chjet}  \\
& \multicolumn{1}{c}{(\GeV)} & \multicolumn{1}{c}{$R=0.4$}  & \multicolumn{1}{c}{$R=0.6$}  &  \multicolumn{1}{c}{$R=0.8$} &  \multicolumn{1}{c}{$R=1.0$} \\
\midrule
\multirow{2}{*}{\genaMCPy}
&  $25- 50$ & 99.7\% & 66.0\% & 94.6\% & 51.2\% \\
& $50- 150$ & 2.4\% & 77.1\% & 68.8\% & 66.8\% \\
\midrule
\multirow{2}{*}{\genPowPy}
& $25- 50$  & 96.8\% & 61.5\% & 95.4\% & 50.1\% \\
& $50- 150$ & 1.4\% & 68.5\% & 51.3\% & 57.9\% \\
\midrule
\multirow{2}{*}{\genPowHseven}
& $25- 50$ & 76.0\% & 62.6\% & 96.3\% & 30.6\% \\
& $50- 150$ & 5.8\% & 82.5\% & 73.0\% & 70.9\% \\
\midrule
\multirow{2}{*}{\genShtwelve}
& $25- 50$ & 79.8\% & 73.4\% & 89.2\% & 48.9\% \\
& $50- 150$ & 6.6\% & 67.2\% & 19.2\% & 31.4\% \\
\midrule
\multirow{2}{*}{\genPowPyTrec}
& $25- 50$ & 99.2\% & 68.9\% & 94.9\% & 69.9\% \\
& $50- 150$ & 2.2\% & 68.6\% & 45.6\% & 43.6\% \\
\bottomrule
\end{tabular}
\end{table}


\begin{table}[htbp]
\caption{Compatibility of the normalised particle-level \ptRel distributions for \Dmeson mesons
from \Wtocs decays in \ttbar events
with the predictions of several MC generators.
The table shows the $\chi^2$ probability, for the number of degrees of freedom, obtained
by comparing the MC predictions to the unfolded data (\Sect{\ref{sec:results:compatibility}}).}
\label{tab:results:compare_2tag_ptRel_MCtoData}
\centering
\scriptsize
\begin{tabular}{llrrrr}
\toprule
\multicolumn{6}{c}{\Dplus, \ptRel, \Wtocs (\ttbar)}\\
\midrule
\multicolumn{1}{c}{Prediction} & \multicolumn{1}{c}{\ptJ range} & \multicolumn{1}{c}{particle jet}   & \multicolumn{1}{c}{\chjet}   & \multicolumn{1}{c}{\chjet}  & \multicolumn{1}{c}{\chjet}  \\
& \multicolumn{1}{c}{(\GeV)} & \multicolumn{1}{c}{$R=0.4$}  & \multicolumn{1}{c}{$R=0.6$} &  \multicolumn{1}{c}{$R=0.8$} &  \multicolumn{1}{c}{$R=1.0$} \\
\midrule
\multirow{2}{*}{\genaMCPy}
& $25-50$ & 98.2\% & 43.1\% & 92.1\% & 87.9\% \\
& $50-150$ & 66.9\% & 83.7\% & 99.7\% & 62.7\% \\
\midrule
\multirow{2}{*}{\genPowPy}
& $25-50$ & 97.4\% & 30.5\% & 87.3\% & 81.5\% \\
& $50-150$ & 84.2\% & 75.9\% & 98.6\% & 77.4\% \\
\midrule
\multirow{2}{*}{\genPowHseven}
& $25-50$ & 6.4\% & 38.2\% & 99.0\% & 95.8\% \\
& $50-150$ & 40.3\% & 78.6\% & 99.7\% & 44.6\% \\
\midrule
\multirow{2}{*}{\genShtwelve}
& $25-50$ & 49.4\% & 26.0\% & 38.9\% & 18.5\% \\
& $50-150$ & 43.6\% & 41.6\% & 65.4\% & 64.0\% \\
\midrule
\multirow{2}{*}{\genPowPyTrec}
& $25-50$ & 97.6\% & 33.1\% & 89.5\% & 83.3\% \\
& $50-150$ & 80.3\% & 70.5\% & 98.8\% & 79.9\% \\
\midrule
\midrule
\multicolumn{6}{c}{\DstarPlus, \ptRel, \Wtocs (\ttbar)}\\
\midrule
\multicolumn{1}{c}{Prediction} & \multicolumn{1}{c}{\ptJ range} & \multicolumn{1}{c}{particle jet}   & \multicolumn{1}{c}{\chjet}   & \multicolumn{1}{c}{\chjet}  & \multicolumn{1}{c}{\chjet}  \\
& \multicolumn{1}{c}{(\GeV)} & \multicolumn{1}{c}{$R=0.4$}  & \multicolumn{1}{c}{$R=0.6$} &  \multicolumn{1}{c}{$R=0.8$} &  \multicolumn{1}{c}{$R=1.0$} \\
\midrule
\multirow{2}{*}{\genaMCPy}
&  $25-50$ & 96.1\% & 64.4\% & 94.8\% & 87.6\% \\
& $50-150$ & 76.9\% & 89.1\% & 88.7\% & 63.1\% \\
\midrule
\multirow{2}{*}{\genPowPy}
& $25-50$  & 97.9\% & 77.6\% & 82.6\% & 92.2\% \\
& $50-150$ & 87.0\% & 87.6\% & 87.9\% & 67.0\% \\
\midrule
\multirow{2}{*}{\genPowHseven}
& $25-50$ & 18.4\% & 32.8\% & 73.5\% & 52.4\% \\
& $50-150$ & 0.3\% & 59.3\% & 86.1\% & 56.8\% \\
\midrule
\multirow{2}{*}{\genShtwelve}
& $25-50$ & 45.8\% & 24.3\% & 40.8\% & 37.4\% \\
& $50-150$ & 13.2\% & 54.7\% & 80.5\% & 26.1\% \\
\midrule
\multirow{2}{*}{\genPowPyTrec}
& $25-50$ & 96.6\% & 77.9\% & 88.9\% & 87.2\% \\
& $50-150$ & 90.3\% & 86.9\% & 88.0\% & 68.4\% \\
\bottomrule
\end{tabular}
\end{table}


\FloatBarrier

\subsection{Moments of the fragmentation observables}
\label{sec:results:moments}
Moments of the fragmentation observables provide a complementary method for comparing data and MC predictions.
Three moments are considered here, the mean ($\mu$), root mean square (RMS, $\sigma$) and skewness ($\gamma_1$):

$$
\mu \equiv \; \frac{\sum\limits_{i\in S} x_i \, y_i}{Y} ,
\qquad
\sigma \equiv \sqrt{\frac{\sum\limits_{i\in S} \left (x_i-\mu \right)^2\, y_i }{Y}} ,
\qquad
\gamma_1 \equiv
\frac{\sum\limits_{i\in S} \left (x_i - \mu \right)^3 \, y_i}{\sigma^3 Y} ,
$$

where $y_i$ is the unfolded content of bin $i$, i.e.\ the number of events in the bin
without any bin-width correction,
$x_i$ is the bin centre of the $i$-th bin, $S$ is the set of bins used, namely the bins with $z > z^{\textrm{unbiased}}$ for \zt and \zl
(\Sect{\ref{sec:frag_observables:define_observables}}) and all measured bins for \ptRel, and $Y = \sum_{i\in S} y_i$.
The moments are evaluated separately in each \ptJ interval, so both $S$ and $Y$ refer to
the bins of a single interval.
In contrast to the normalised differential cross sections presented above, the $y_i$ are
not divided by the bin width. Since the moments depend only on the ratios $y_i/Y$, the
overall normalisation of the distribution is irrelevant.
Uncertainties in the moments are calculated by propagating the correlated uncertainties encapsulated in the covariance matrix of the unfolded distributions.
MC moments are calculated using the same bin boundaries and choices for $S$ as the data.

\begin{figure}[tbph]
\centering
\subfloat[]{
\includegraphics[width=0.32\textwidth]{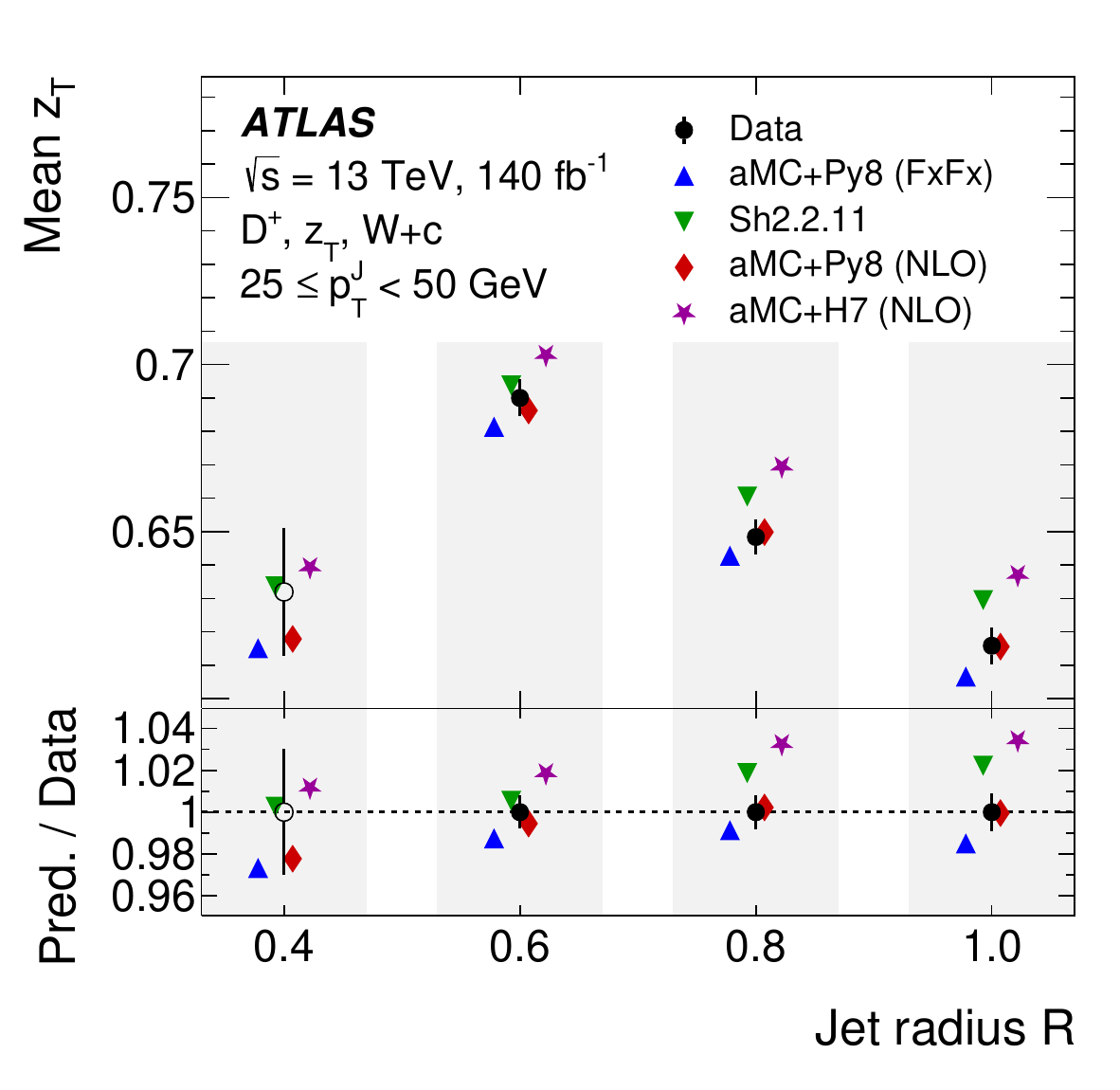}
}
\subfloat[]{
\includegraphics[width=0.32\textwidth]{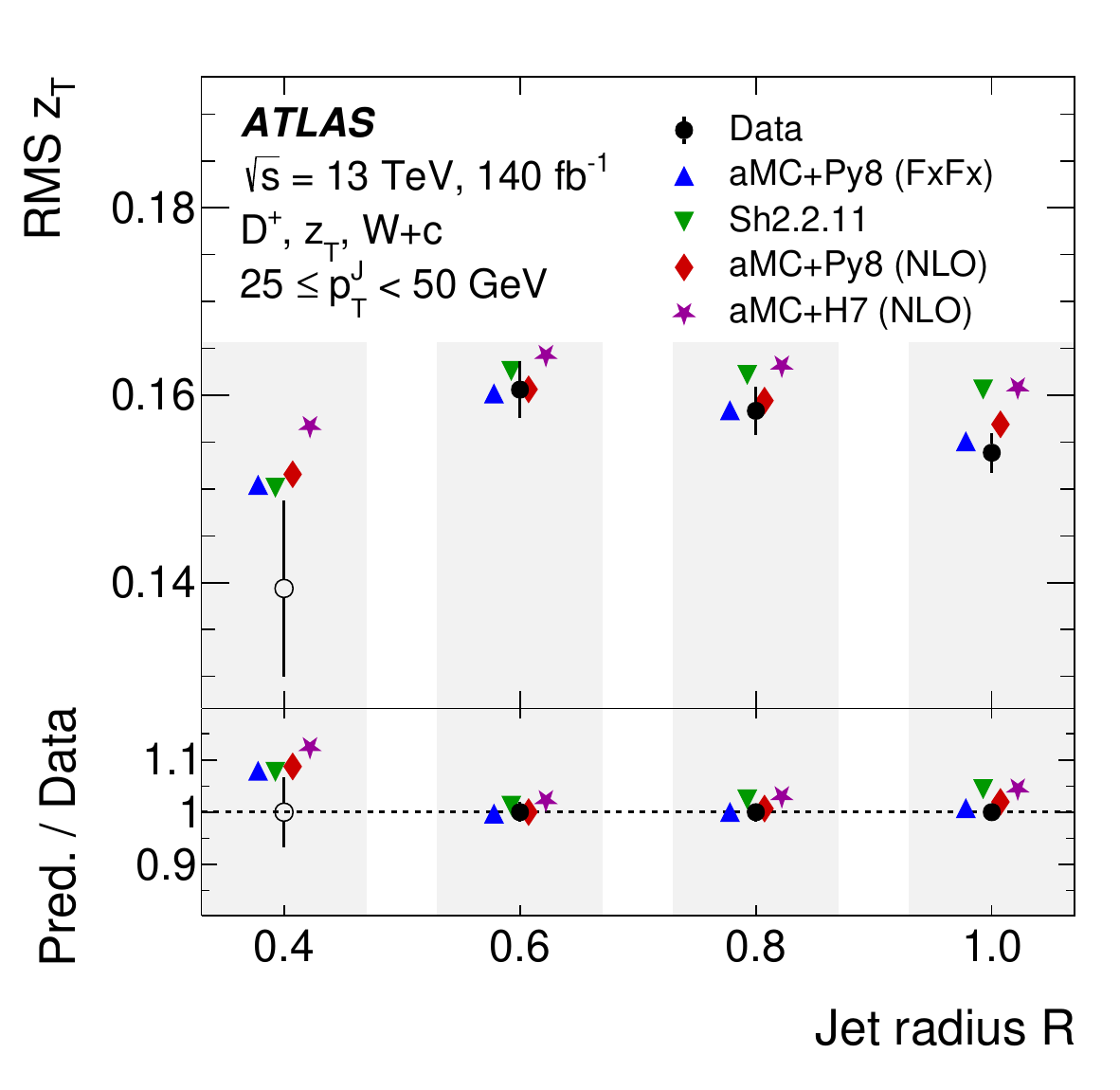}
}
\subfloat[]{
\includegraphics[width=0.32\textwidth]{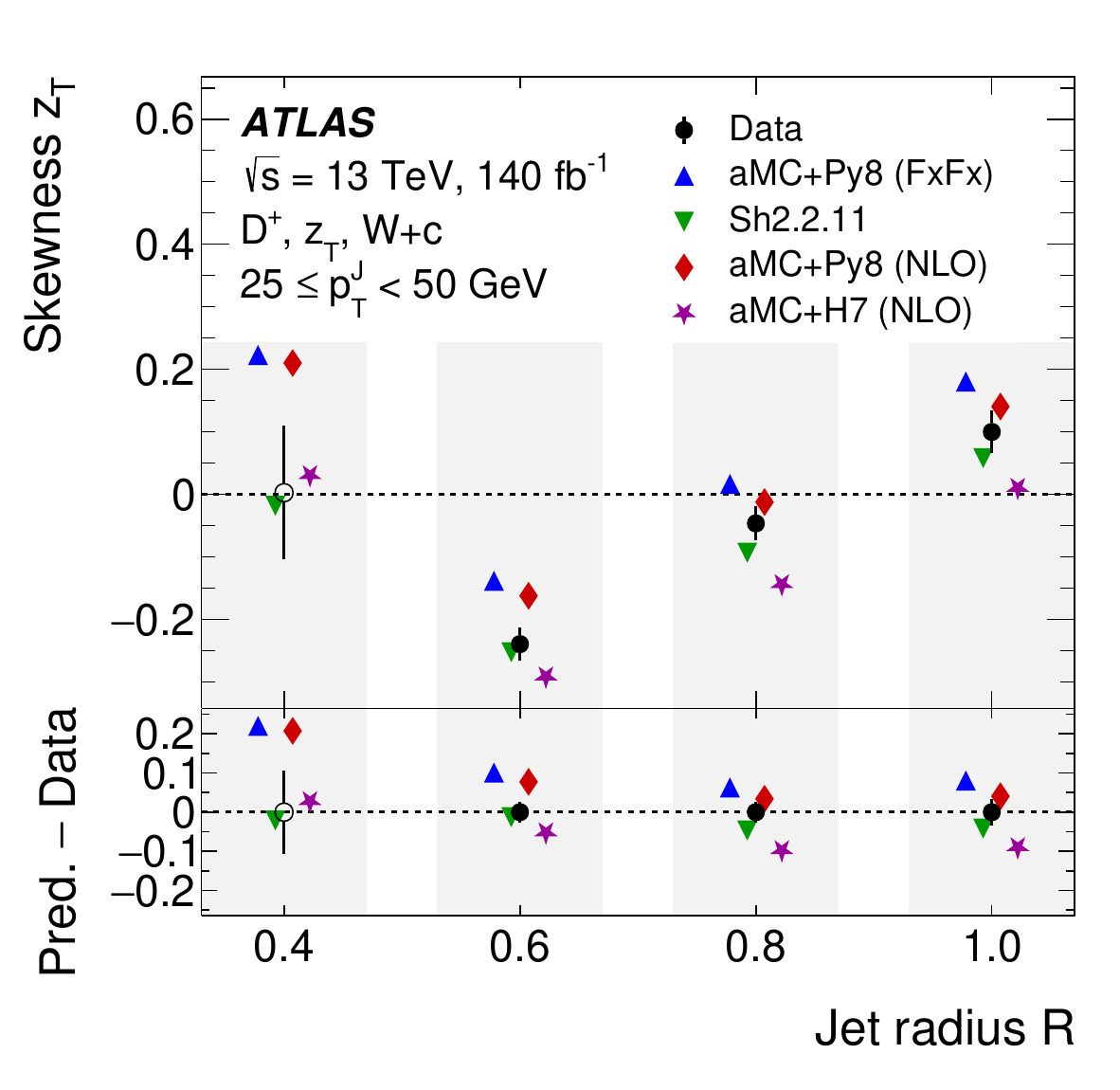}
}
\\
\subfloat[]{
\includegraphics[width=0.32\textwidth]{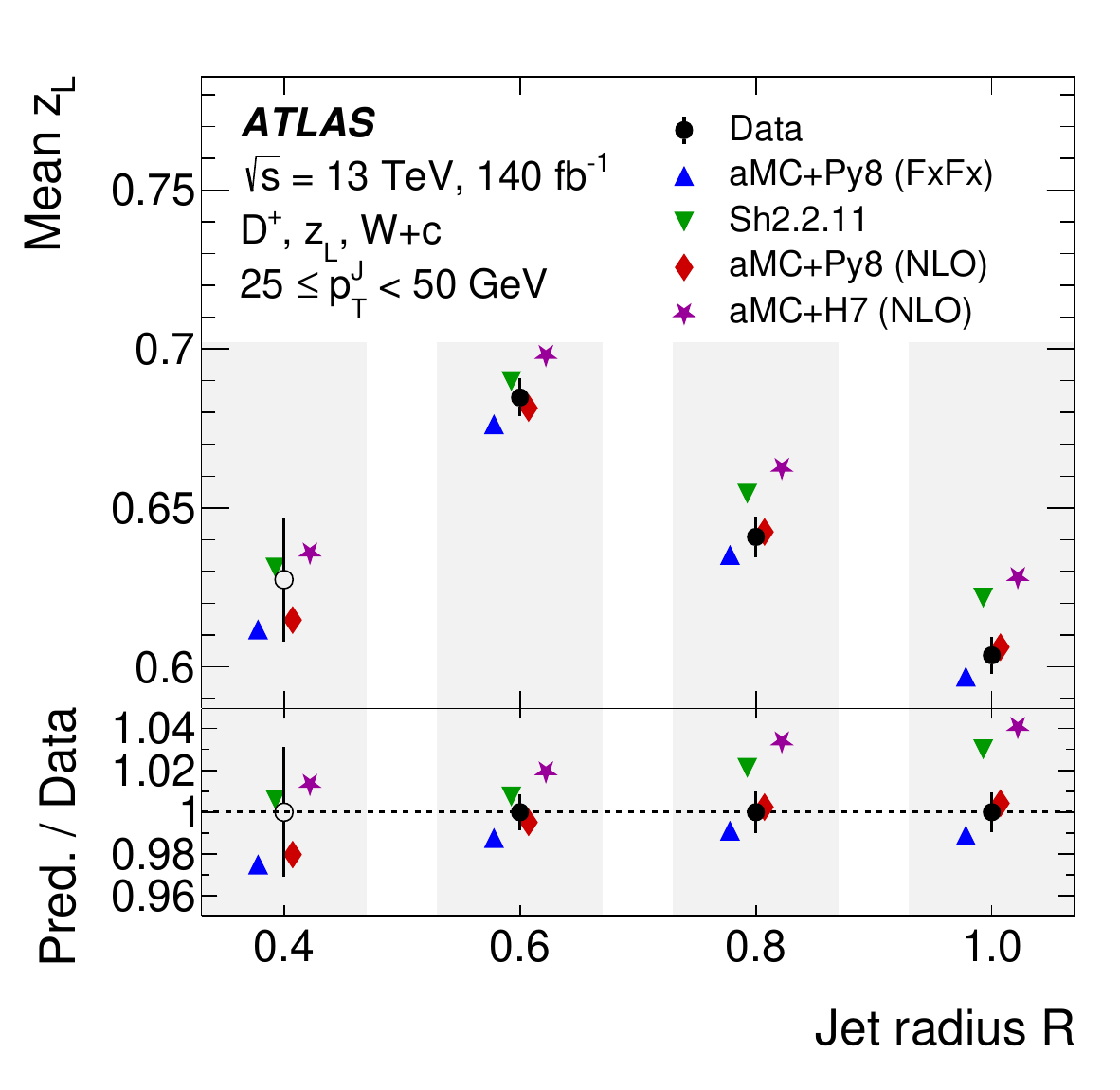}
}
\subfloat[]{
\includegraphics[width=0.32\textwidth]{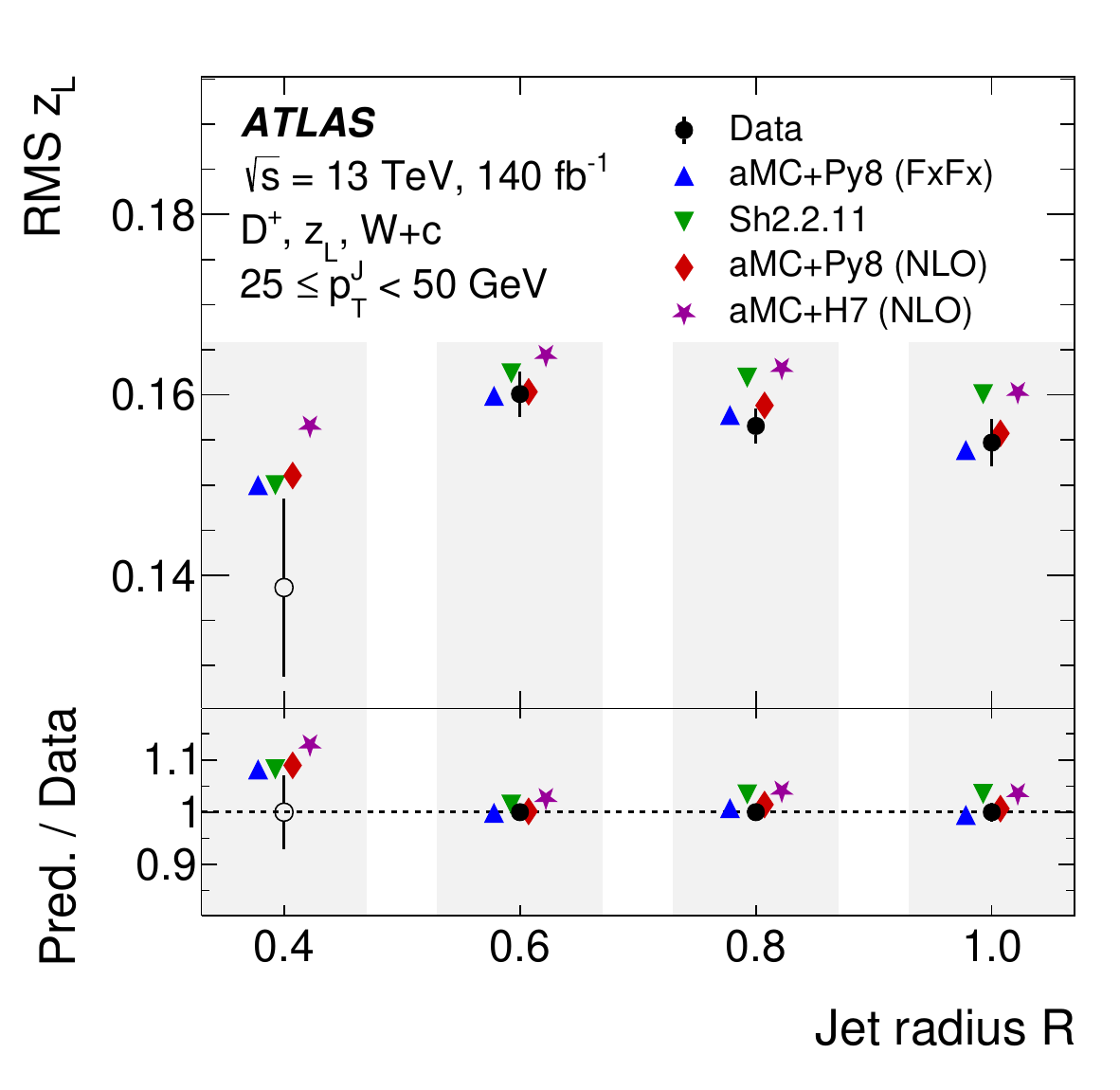}
}
\subfloat[]{
\includegraphics[width=0.32\textwidth]{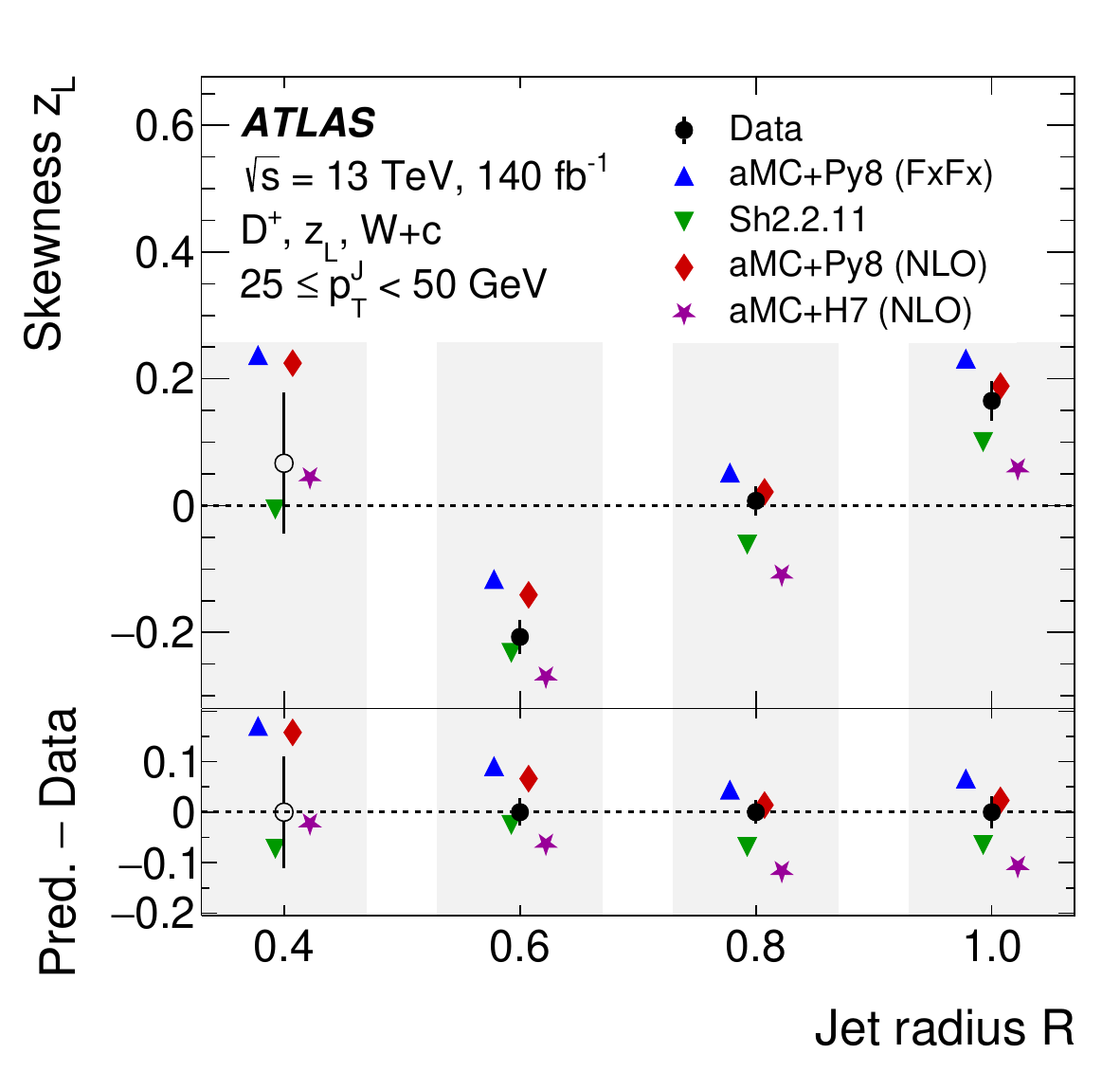}
}
\\
\subfloat[]{
\includegraphics[width=0.32\textwidth]{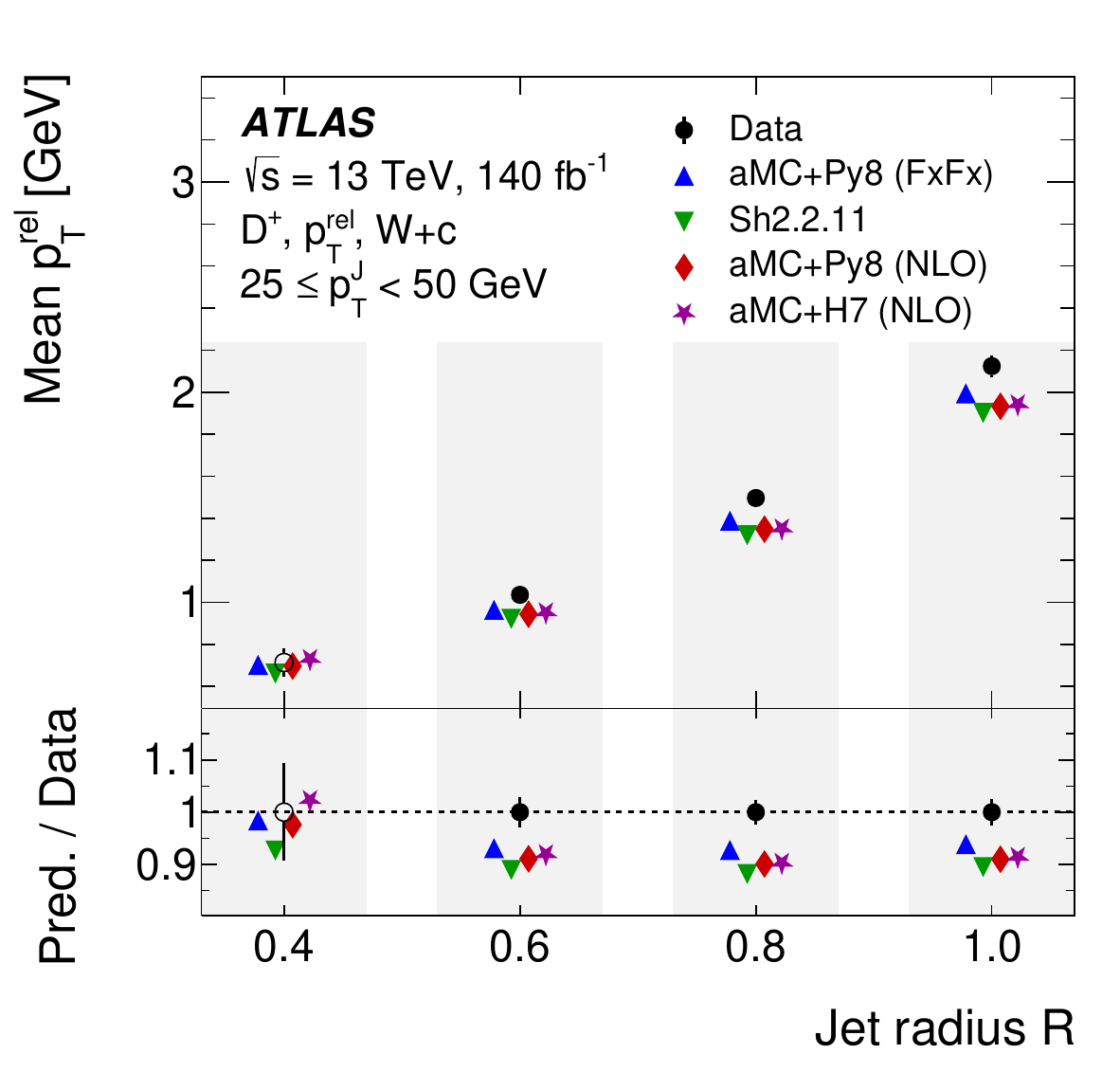}
}
\subfloat[]{
\includegraphics[width=0.32\textwidth]{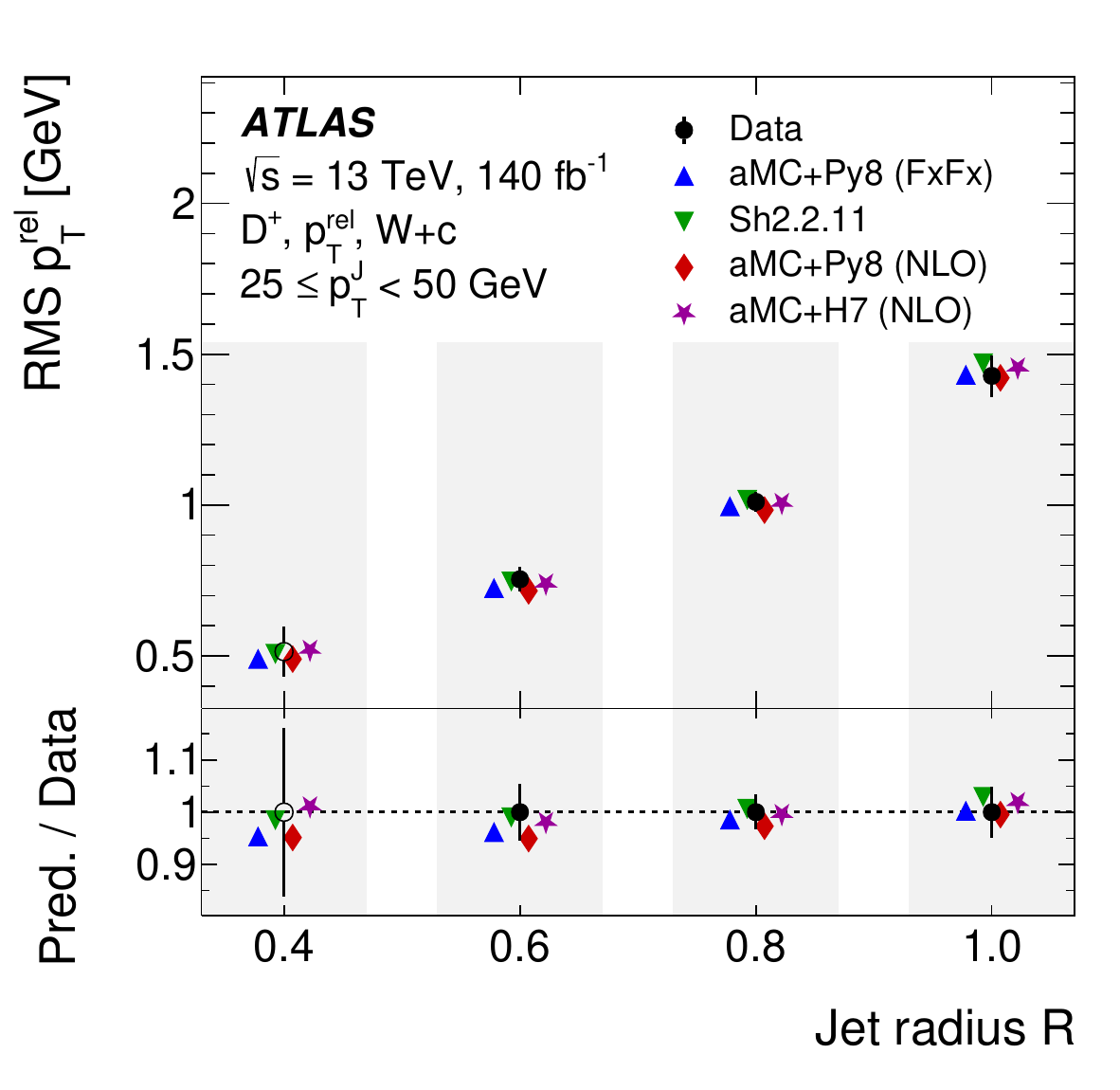}
}
\subfloat[]{
\includegraphics[width=0.32\textwidth]{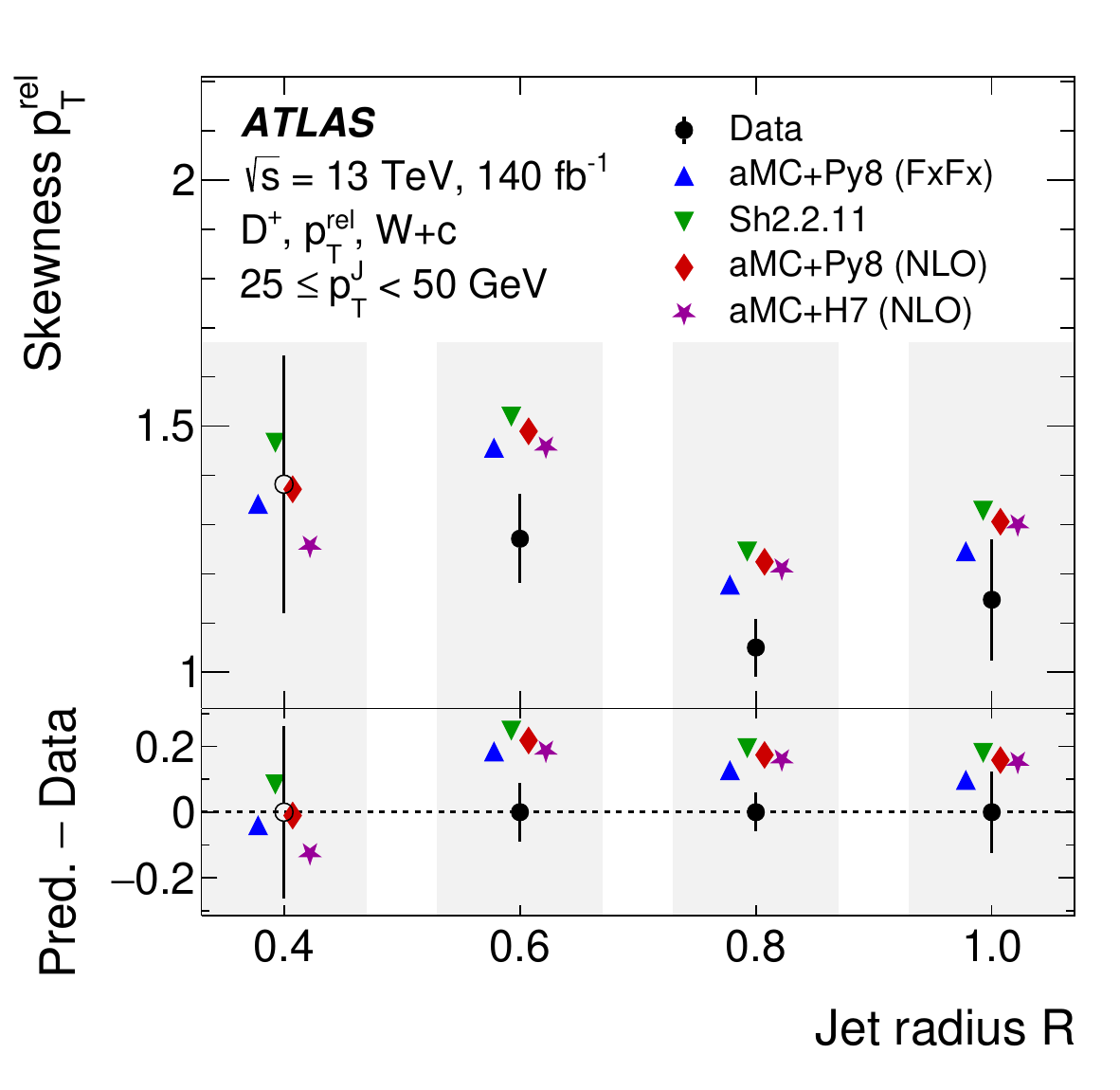}
}
\\
\caption{
Mean (left), RMS (middle), and skewness (right)  of the fragmentation observables measured using  the \Dplus channel and \ptJ interval  $25 \le \ptJ<50$~\GeV as a function of jet radius $R$ for \Wplusc events.
The top, middle and bottom rows show the moments of the \zt, \zl and \ptRel distributions respectively.
The data points include the total uncertainties propagated from the unfolding covariance matrix.
MC predictions are overlaid; the lower panel shows the ratio to data (mean, RMS) or the difference (skewness).
For visual clarity the prediction points are shifted horizontally around the data point; a grey band around each jet radius groups the data point and the predictions for that radius.
}
\label{fig:results:moments_Dplus_0tag_bin2}
\end{figure}

\begin{figure}[tbph]
\centering
\subfloat[]{
\includegraphics[width=0.32\textwidth]{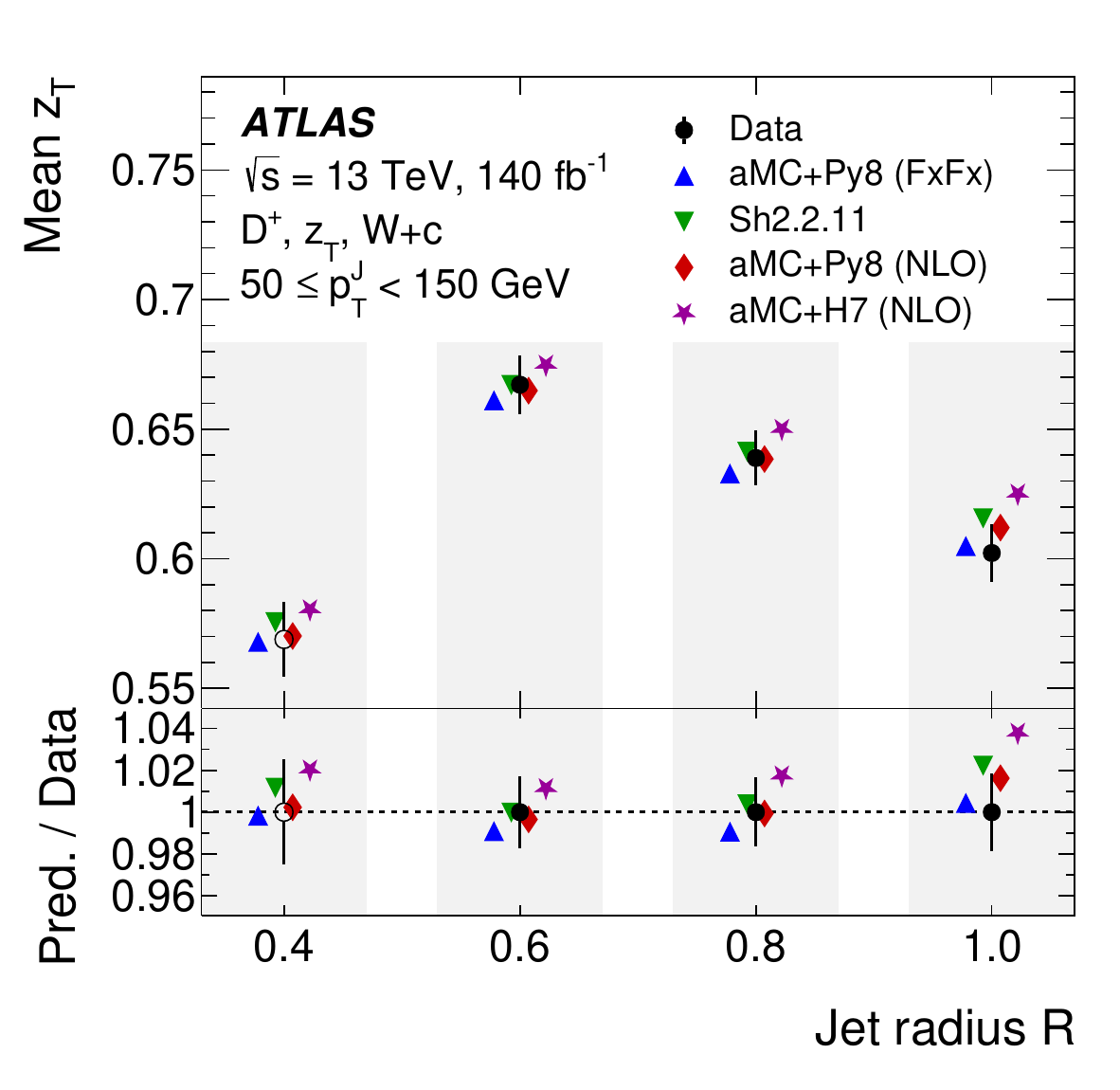}
}
\subfloat[]{
\includegraphics[width=0.32\textwidth]{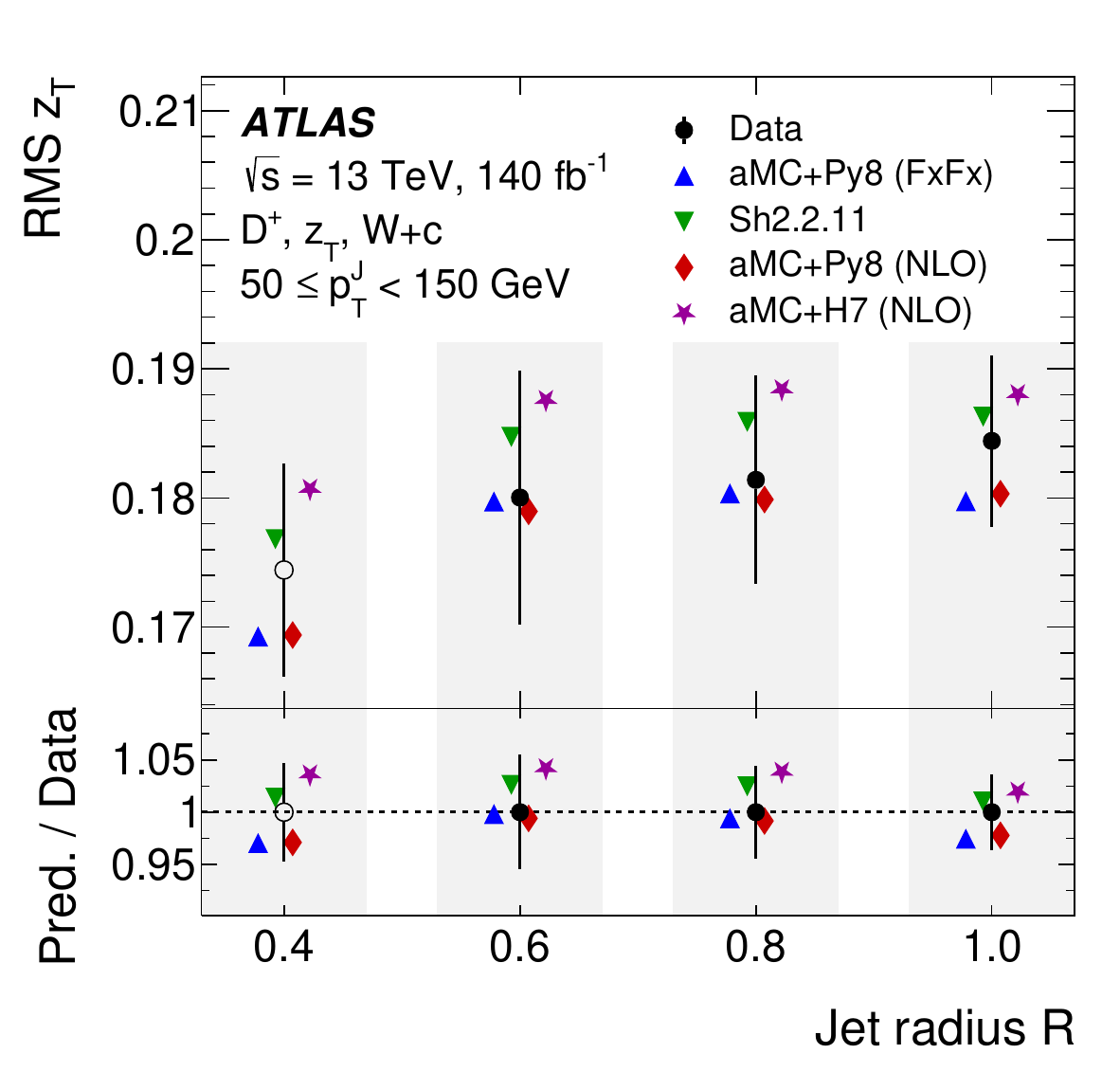}
}
\subfloat[]{
\includegraphics[width=0.32\textwidth]{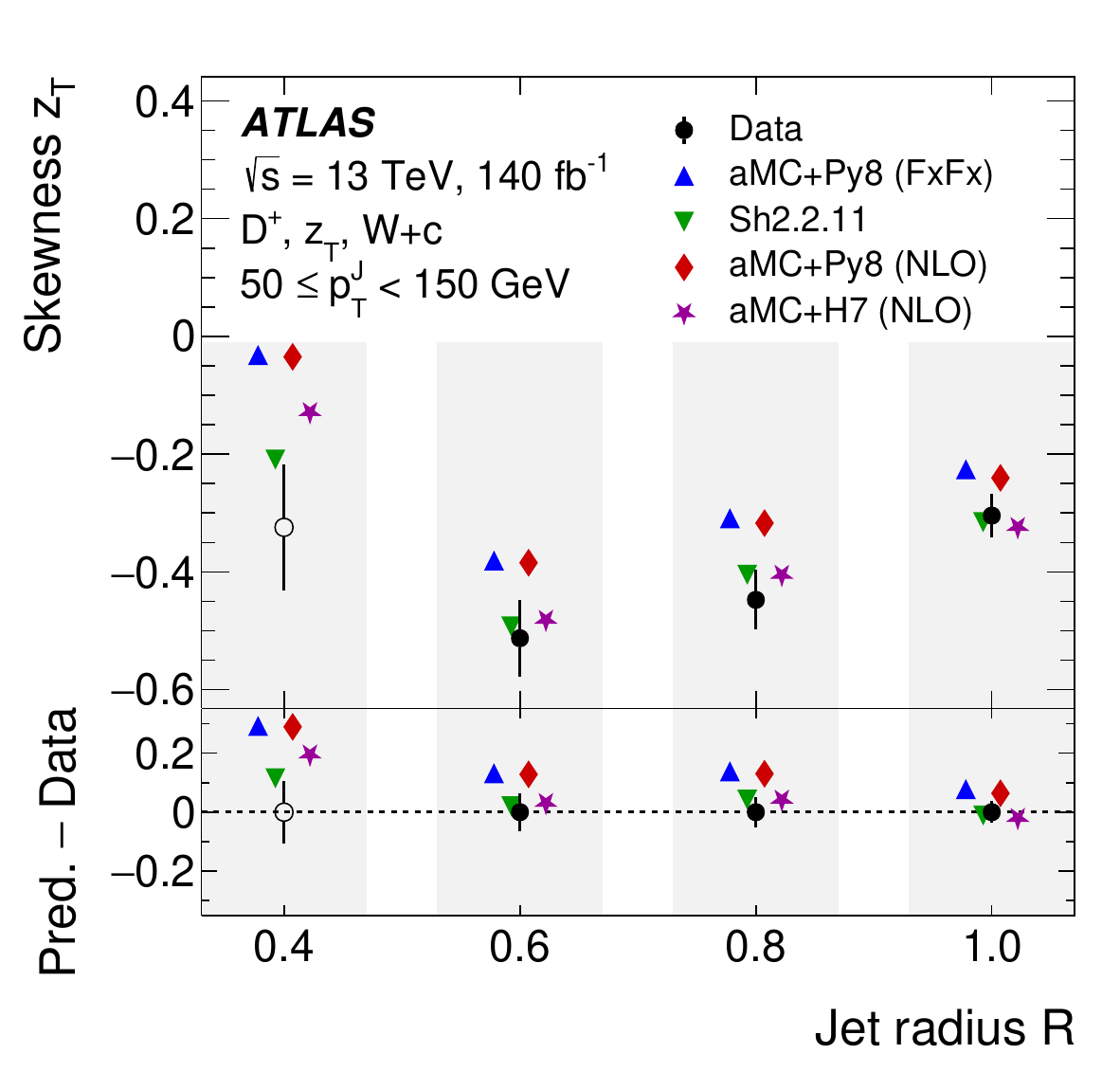}
}
\\
\subfloat[]{
\includegraphics[width=0.32\textwidth]{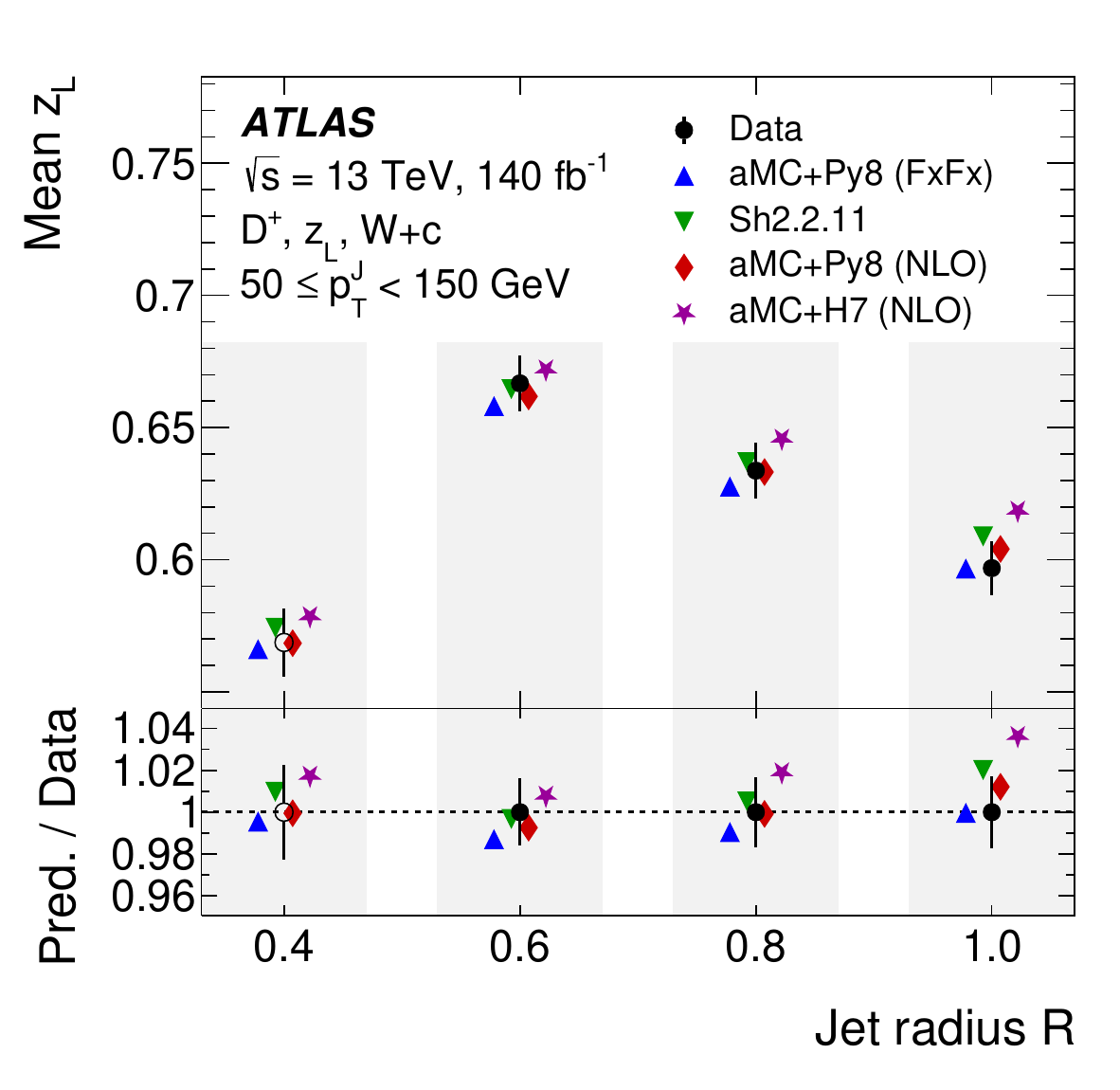}
}
\subfloat[]{
\includegraphics[width=0.32\textwidth]{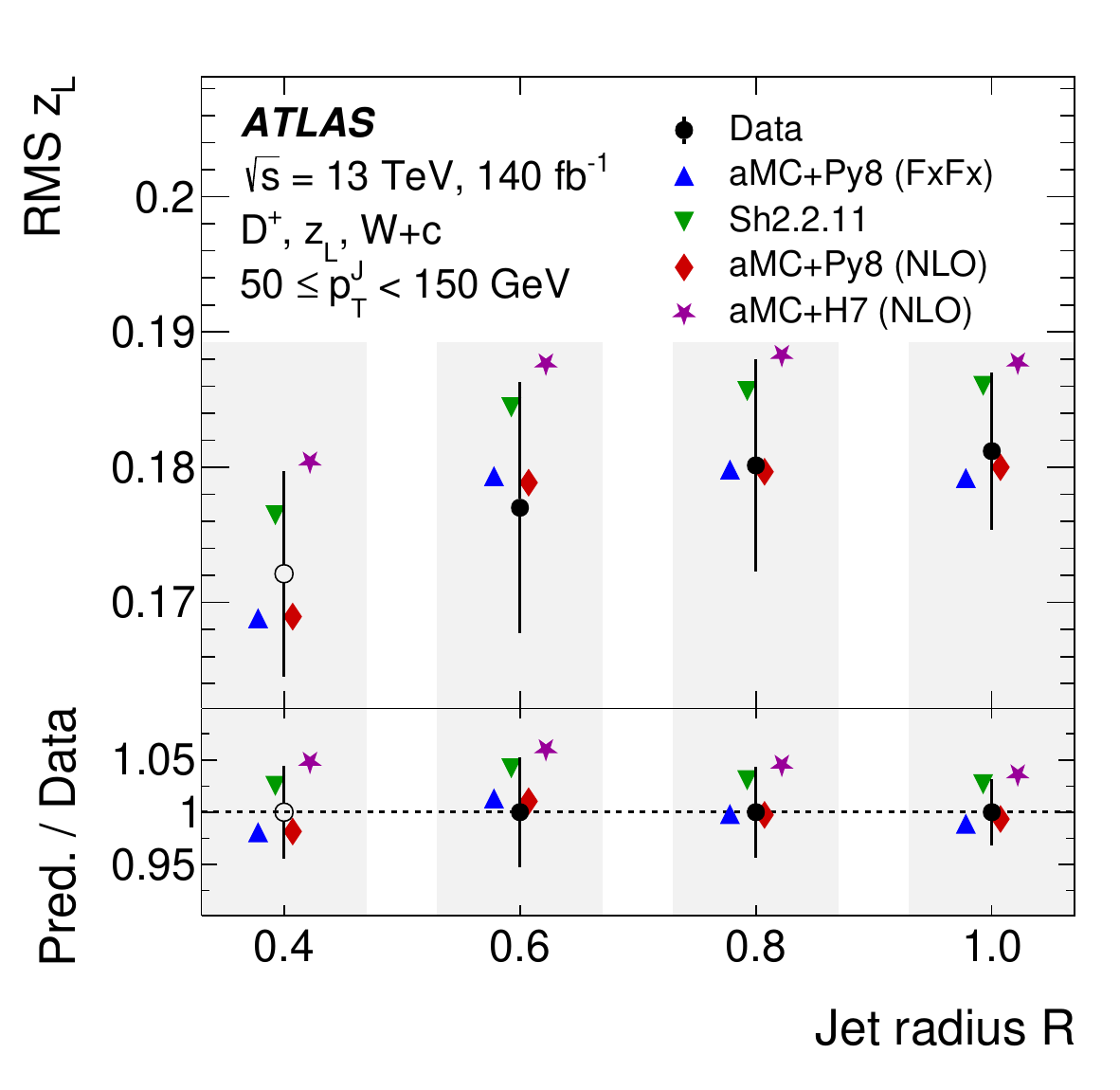}
}
\subfloat[]{
\includegraphics[width=0.32\textwidth]{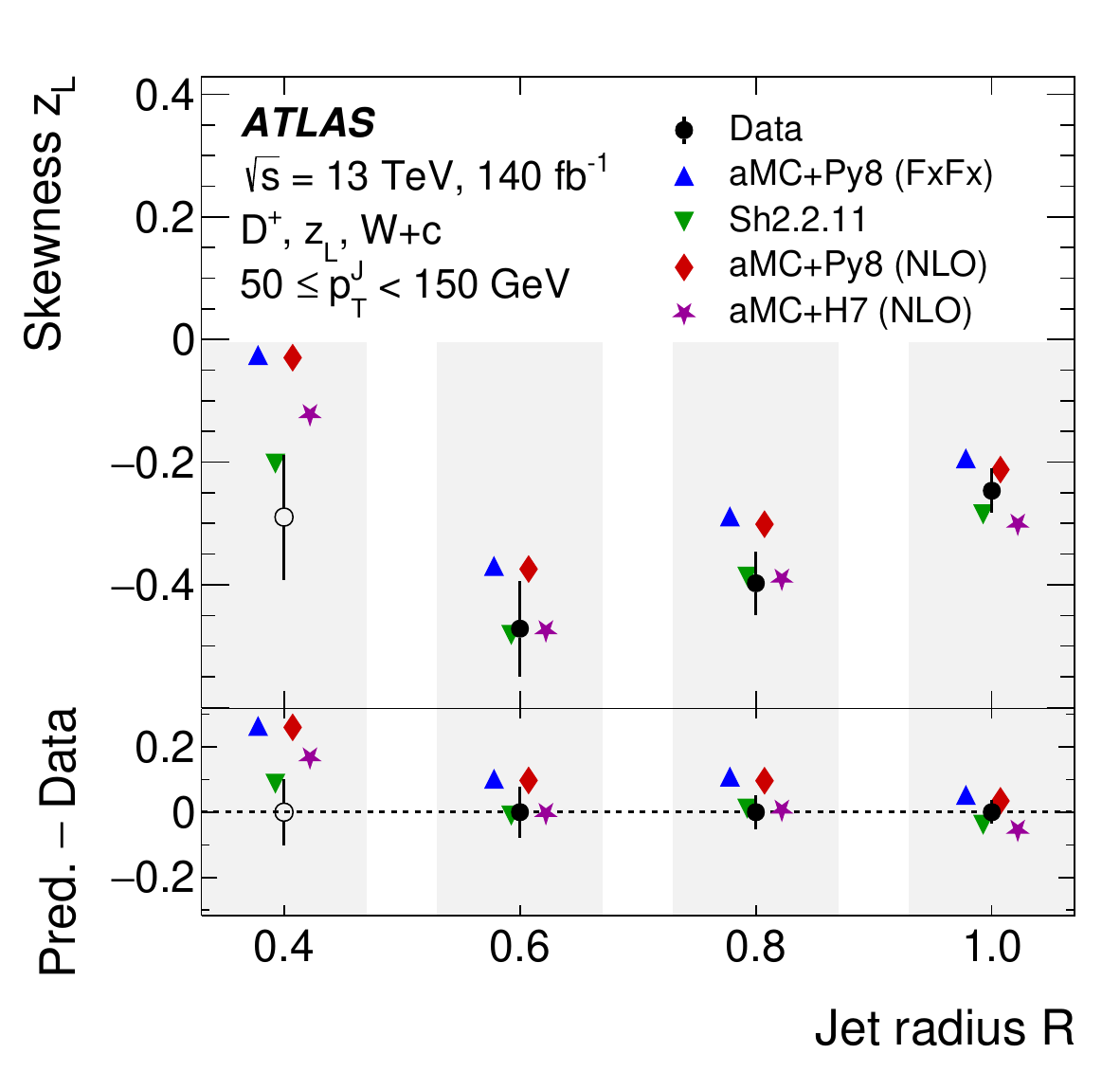}
}
\\
\subfloat[]{
\includegraphics[width=0.32\textwidth]{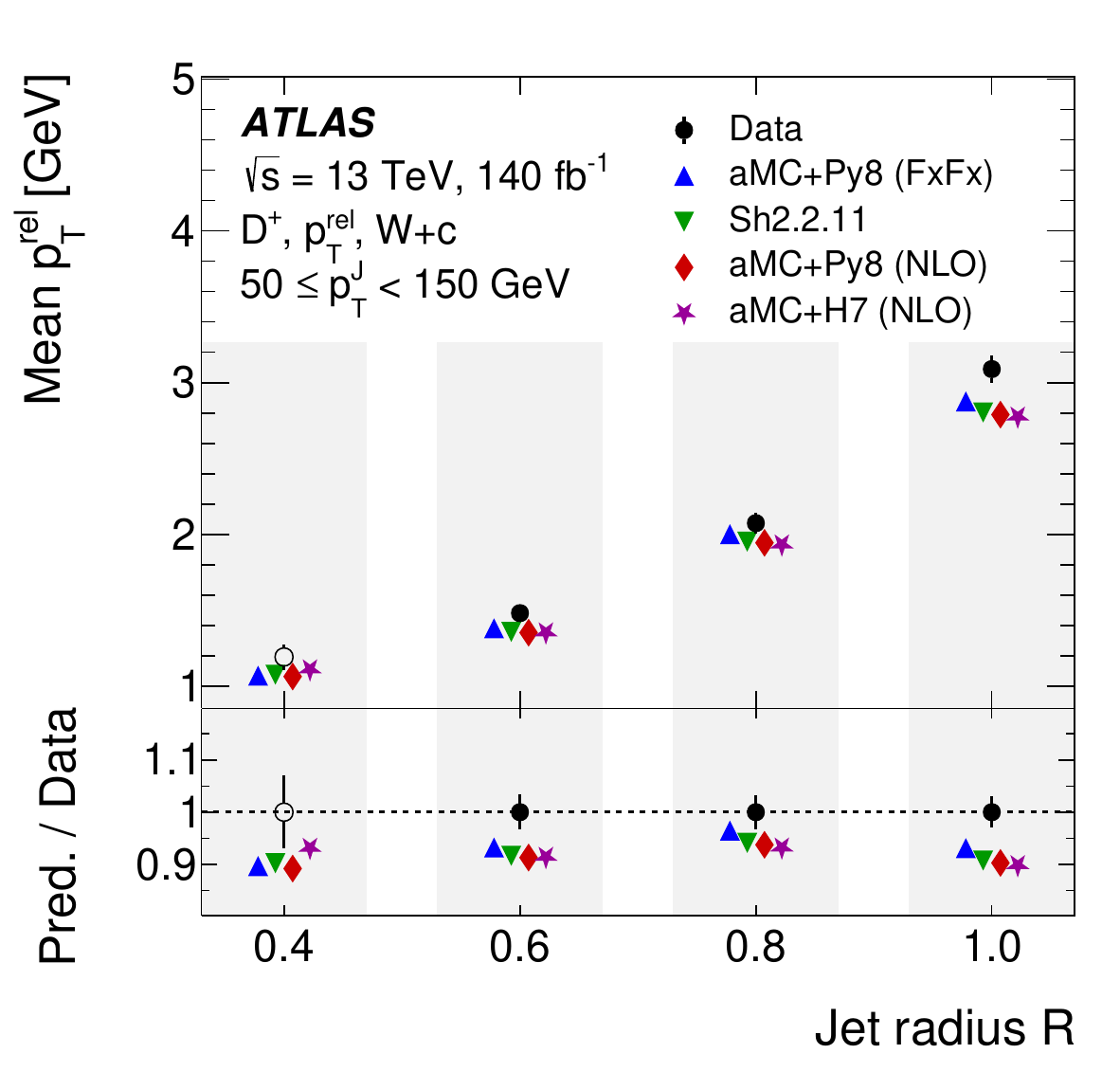}
}
\subfloat[]{
\includegraphics[width=0.32\textwidth]{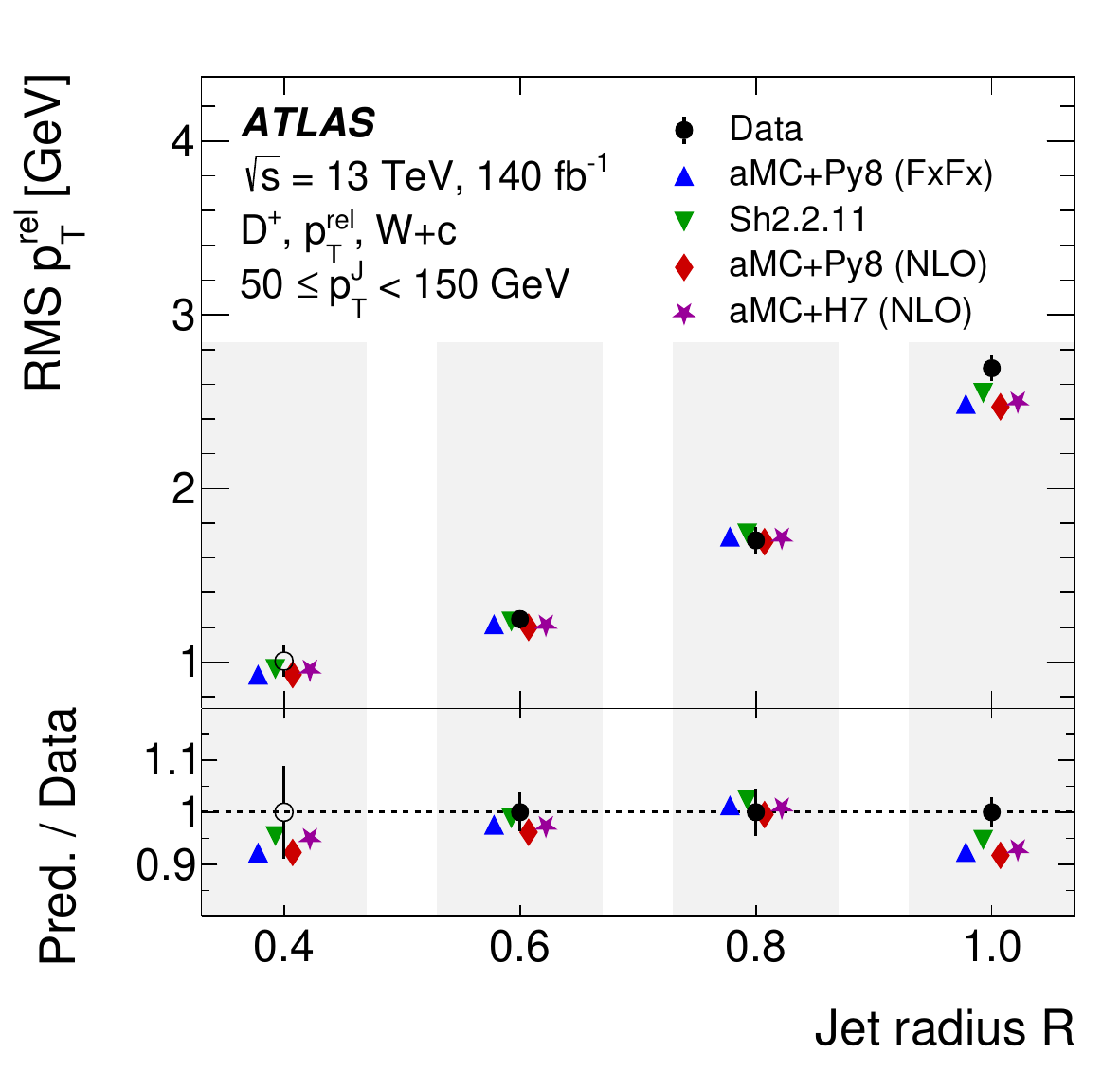}
}
\subfloat[]{
\includegraphics[width=0.32\textwidth]{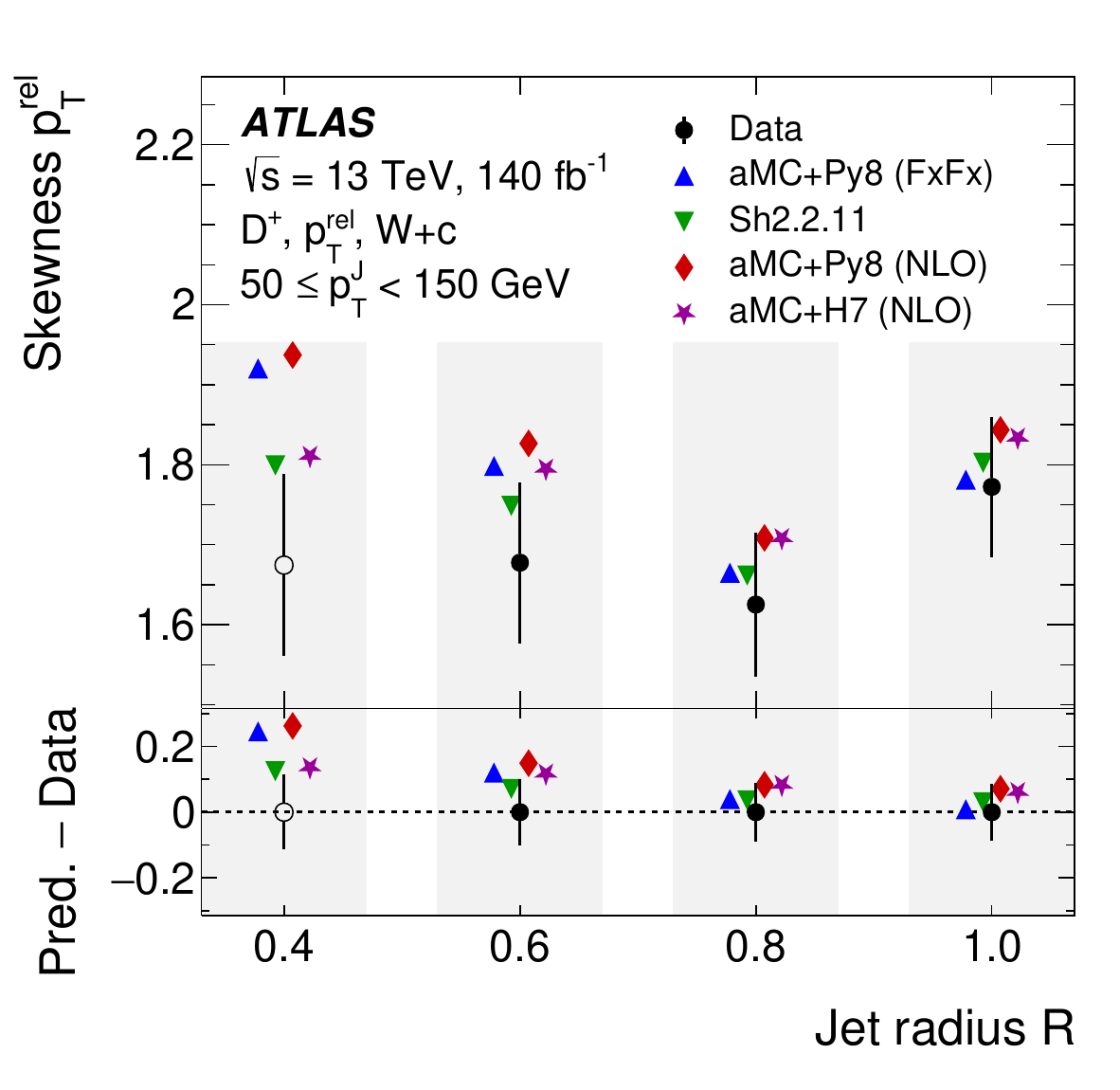}
}
\\
\caption{
Mean (left), RMS (middle), and skewness (right)  of the fragmentation observables measured using  the \Dplus channel and \ptJ interval  $50 \le \ptJ<150$~\GeV as a function of jet radius $R$ for  \Wplusc events.
The top, middle and bottom rows show the moments of the \zt, \zl and \ptRel distributions respectively.
The data points include the total uncertainties propagated from the unfolding covariance matrix.
MC predictions are overlaid; the lower panel shows the ratio to data (mean, RMS) or the difference (skewness).
For visual clarity the prediction points are shifted horizontally around the data point; a grey band around each jet radius groups the data point and the predictions for that radius.
}
\label{fig:results:moments_Dplus_0tag_bin3}
\end{figure}

\paragraph{\Wplusc events:}
\Figs{\ref{fig:results:moments_Dplus_0tag_bin2}}{\ref{fig:results:moments_Dplus_0tag_bin3}} present these moments for the \zt, \zl and \ptRel distributions associated with  \Dplus mesons produced in the  \Wplusc events for the \ptJ intervals $\SI{25}{\GeV} \le \ptJ < \SI{50}{\GeV}$ and $\SI{50}{\GeV} \le \ptJ < \SI{150}{\GeV}$.   Results for all \ptJ intervals above \SI{20}{\GeV} and both meson channels for both \Wplusc and \ttbar events are provided in \App{\ref{app:moments}}.
No moments are provided for the $\SI{8}{\GeV} \le \ptJ < \SI{20}{\GeV}$ interval, for which $z^{\textrm{unbiased}} = 1$.
In \Wplusc events, $R=0.4$ particle jets have smaller mean values for \zt and \zl than $R=0.6$ \chjets, and smaller RMS values than all \chjet collections, because, for particle jets, the denominator in the definition of these observables includes the momentum of neutral particles, which is not included for \chjets.
The measured mean \zt and \zl decrease with increasing \chjet radius $R$ for all \ptJ intervals, as expected, since larger jets capture more soft radiation, which reduces the momentum fraction carried by the $c$-hadron.
The RMS of the \zt and \zl distributions for \chjets depends only weakly on $R$. It decreases slightly with increasing $R$ for $\ptJ < 50$~\GeV and is independent of $R$ within the uncertainties in the highest \ptJ interval.
The mean \ptRel increases strongly with $R$. As $R$ increases, more additional activity is included in the jet, which makes it increasingly likely that the jet axis deviates from the direction of the $c$-hadron.

For \Dplus mesons in \Wplusc events, \PYTHIA describes the mean \zt and \zl within two standard deviations of the data for all jet collections and \ptJ intervals.  Differences between \genamcPyFx and \genamcPyNLO are in general small.
\genSh and \genamcHNLO systematically overestimate the mean \zt and \zl for \chjets, mainly for $\ptJ < 50$~\GeV.
There, the mean \zt obtained from \genSh for \Dplus exceeds the data by two to four standard deviations for
$R\geq 0.8$ \chjets, while \genamcHNLO shows larger deviations of about four standard deviations.
For $R=0.4$ particle jets  where the systematic uncertainties are larger, all generators are more compatible with the data.
These results indicate that the fragmentation functions in \genSh and \genamcHNLO are harder than observed in data.  The \PYTHIA configurations describe the RMS of the \zt and \zl distributions within two standard deviations, while \genSh and \genamcHNLO predict broader distributions than observed for $R\geq 0.8$ \chjets with $\ptJ < 50$~\GeV, by up to three standard deviations.  In the interval $20\le \ptJ < 25$~\GeV, \PYTHIA describes the skewness well, while \genSh and \genamcHNLO predict a smaller skewness than observed. For $\ptJ \geq 25$~\GeV, \PYTHIA predicts a larger skewness than observed, by up to four standard deviations, and \genSh and \genamcHNLO describe the skewness better in the highest \ptJ interval.
For \ptRel, all generators underestimate the mean for \Dplus \chjets, indicating that the
transverse momentum of the \Dplus relative to the jet axis is larger in data than predicted by any of the MCs.
This effect is most pronounced for \genSh, where the mean \ptRel falls below the data
by four to five standard deviations for $R=0.6$ and $R=0.8$ \chjets with $\ptJ < 50$~\GeV.
\PYTHIA shows a smaller but still significant deficit of two to four standard deviations in the same region, consistent with the tension observed in the inclusive \ptRel $\chi^2$ values.
In the highest \ptJ interval, all generators also predict a smaller RMS of the \ptRel distribution than observed for $R=1.0$ \chjets, by two to three standard deviations.
The \DstarPlus moments follow trends similar to those of the \Dplus moments. In addition, in the highest \ptJ interval, all generators, including \PYTHIA, overestimate the mean \zt and \zl of the \DstarPlus for \chjets, by 1.6 to 3.6 standard deviations.

\begin{figure}[tbph]
\centering
\subfloat[]{
\includegraphics[width=0.32\textwidth]{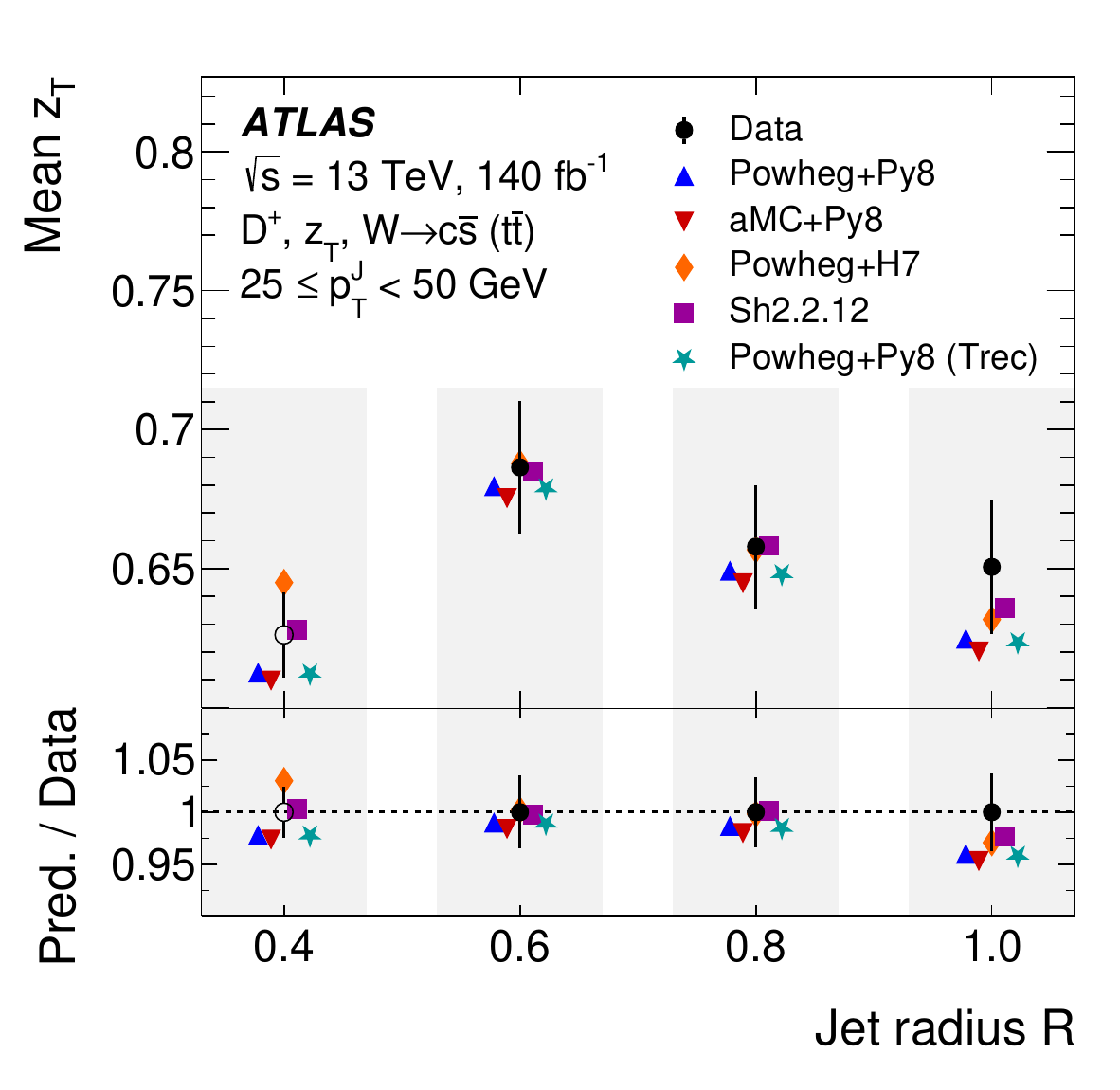}
}
\subfloat[]{
\includegraphics[width=0.32\textwidth]{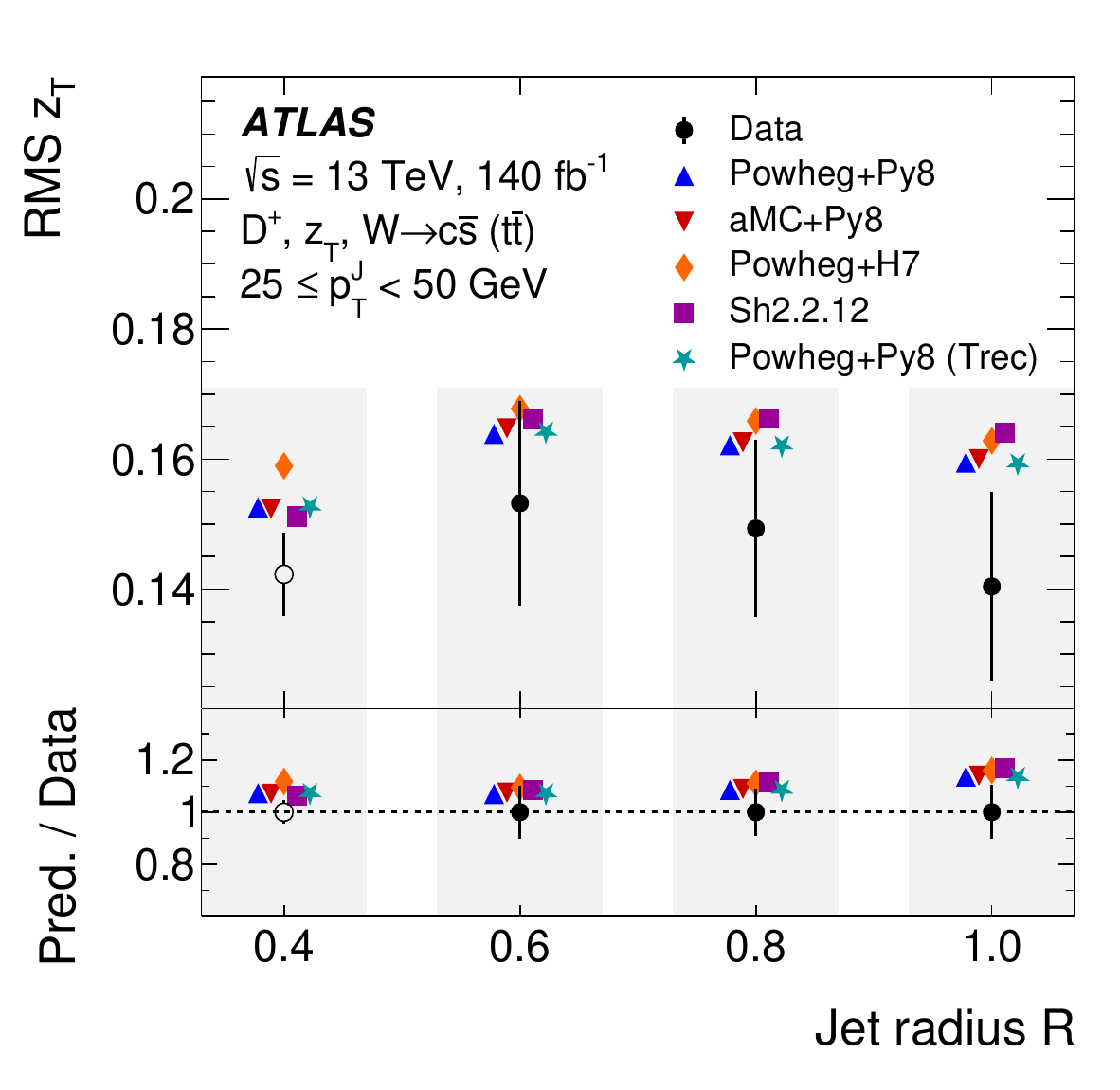}
}
\subfloat[]{
\includegraphics[width=0.32\textwidth]{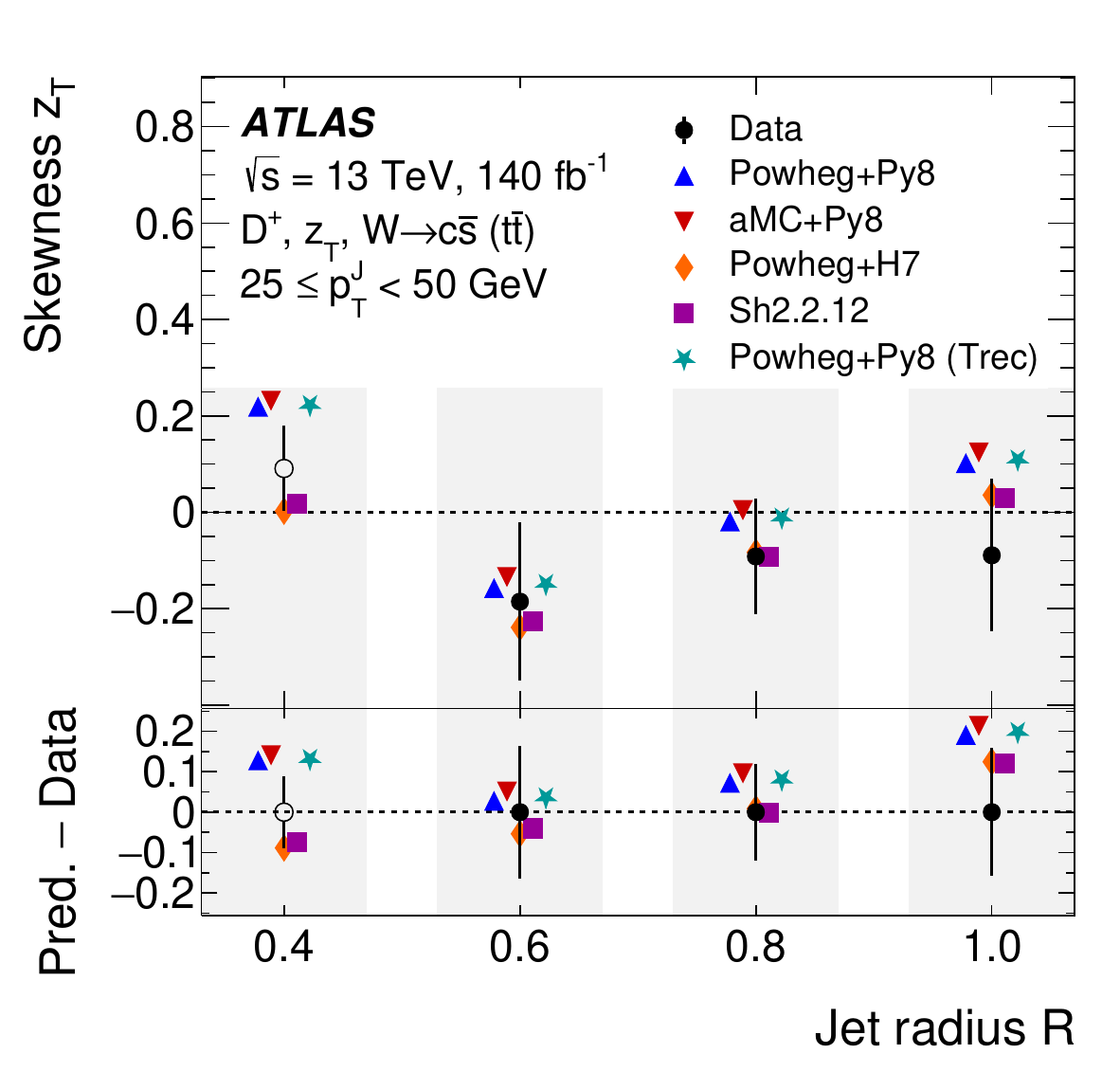}
}
\\
\subfloat[]{
\includegraphics[width=0.32\textwidth]{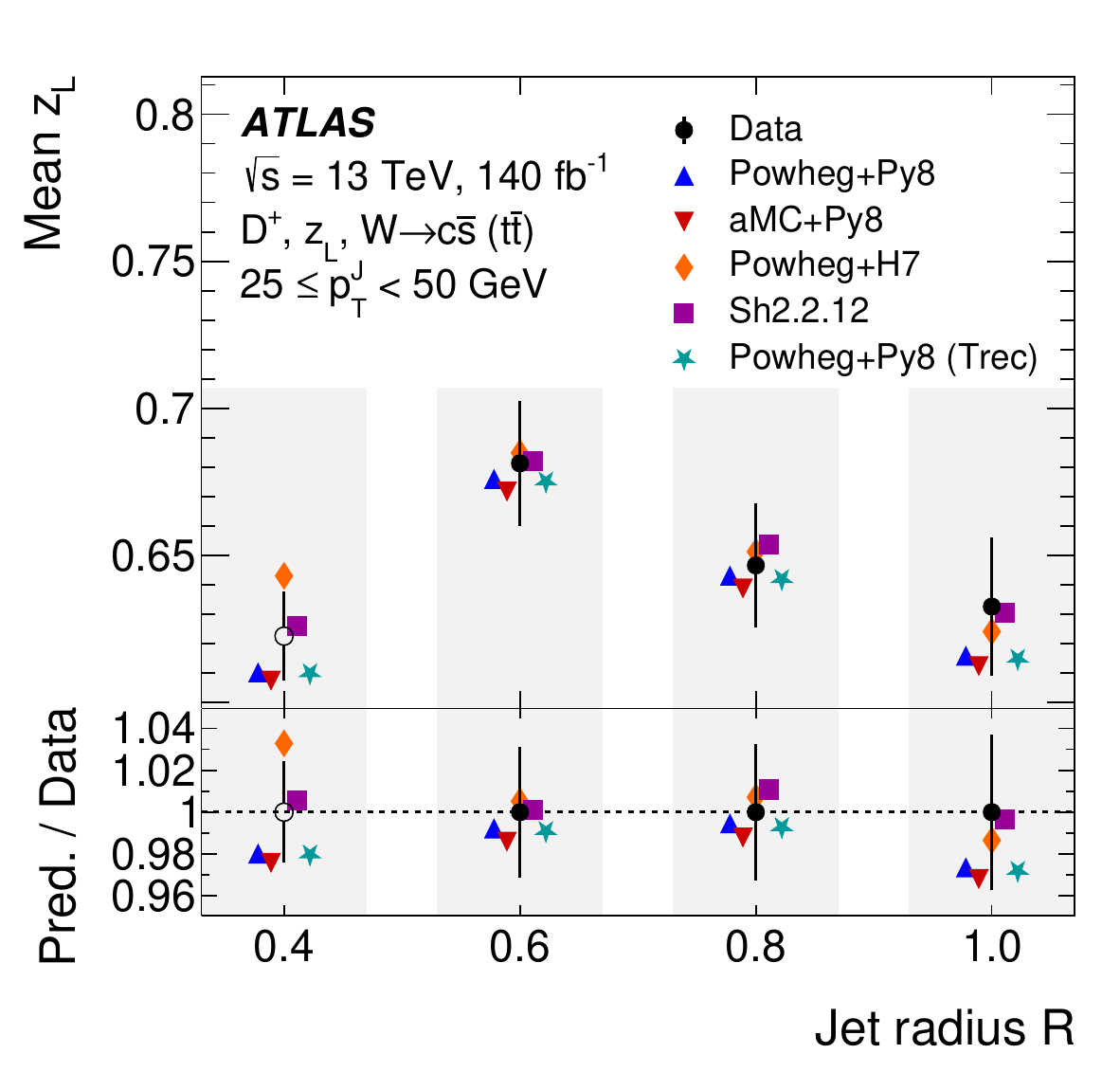}
}
\subfloat[]{
\includegraphics[width=0.32\textwidth]{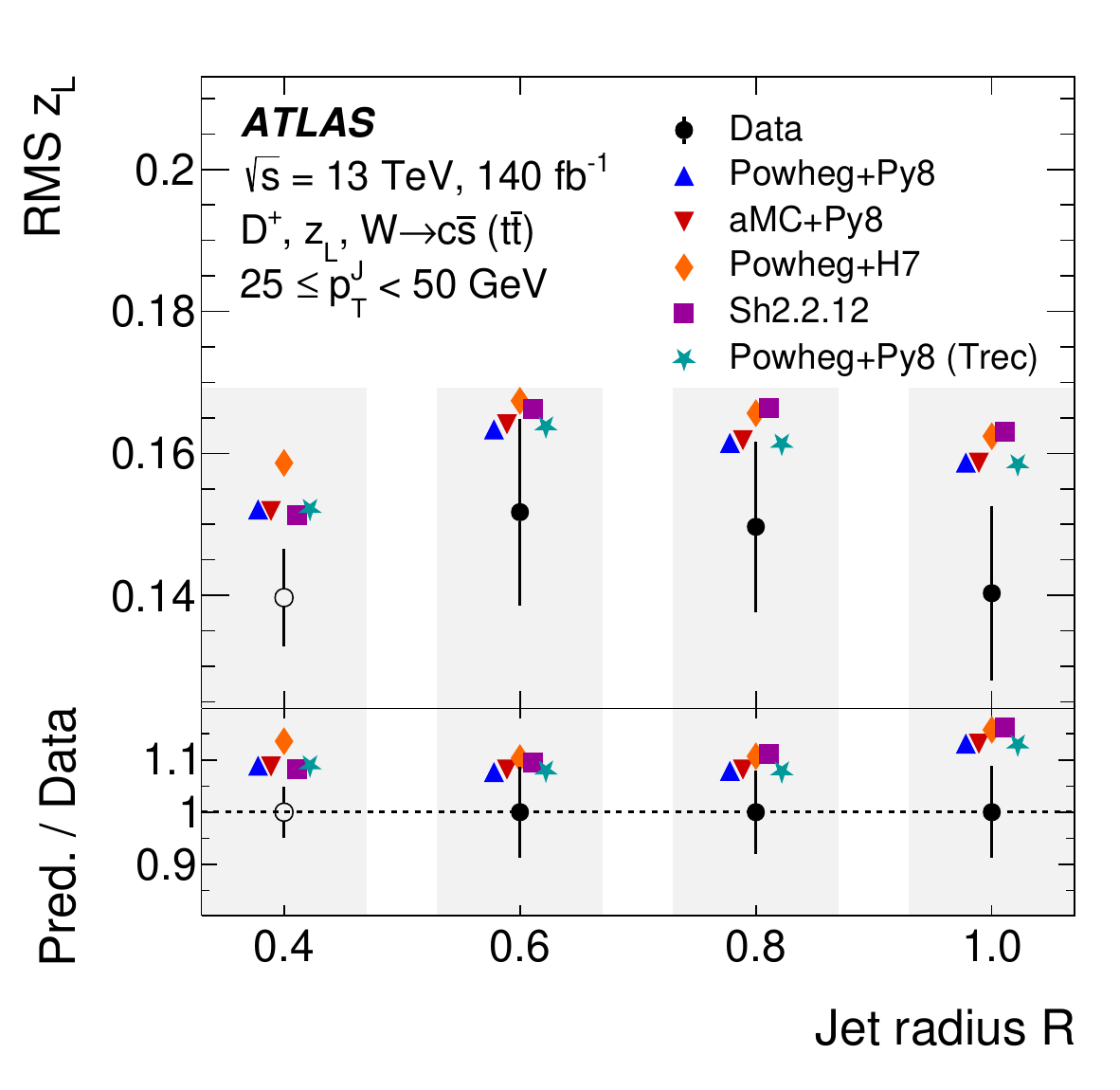}
}
\subfloat[]{
\includegraphics[width=0.32\textwidth]{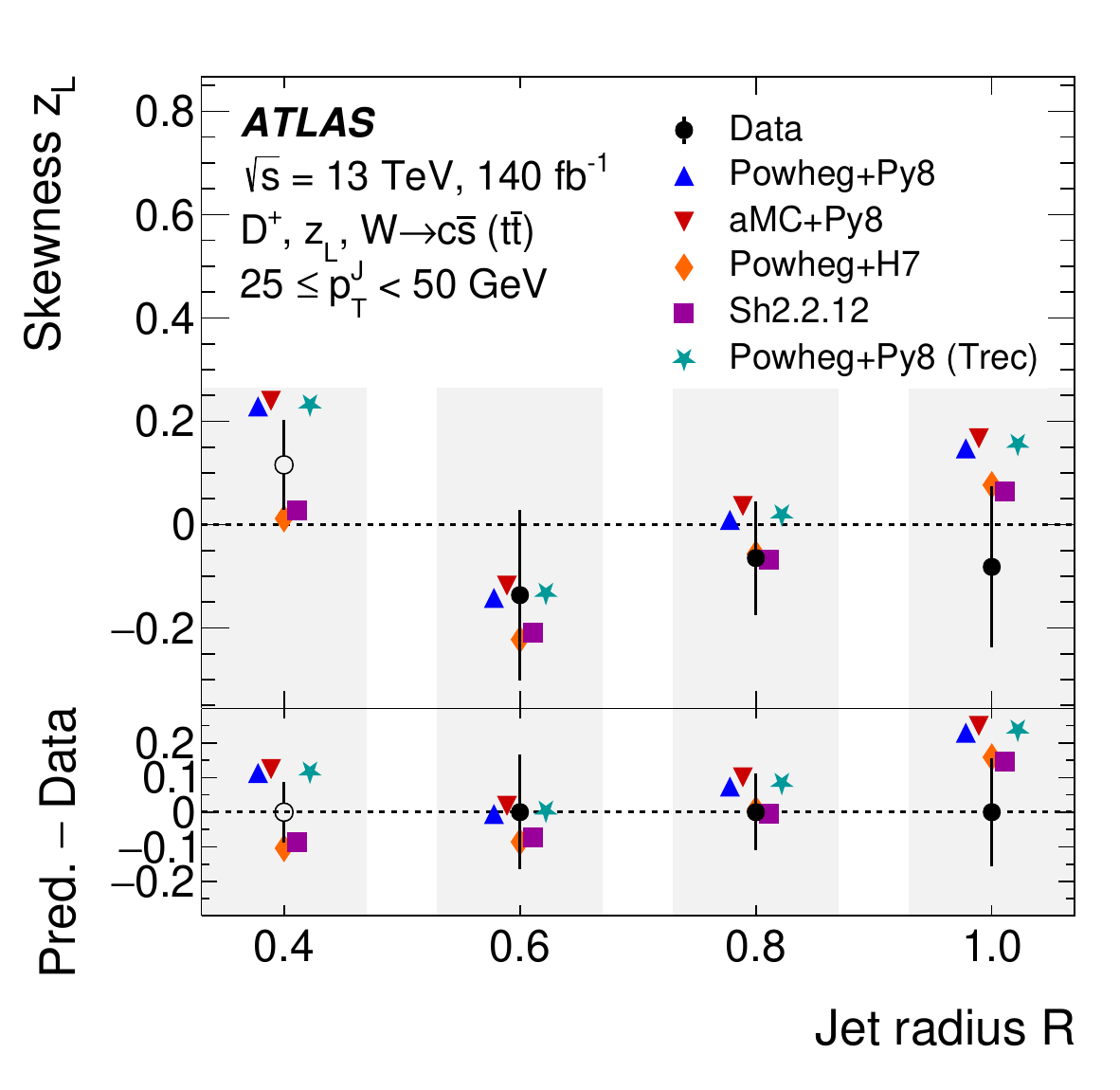}
}
\\
\subfloat[]{
\includegraphics[width=0.32\textwidth]{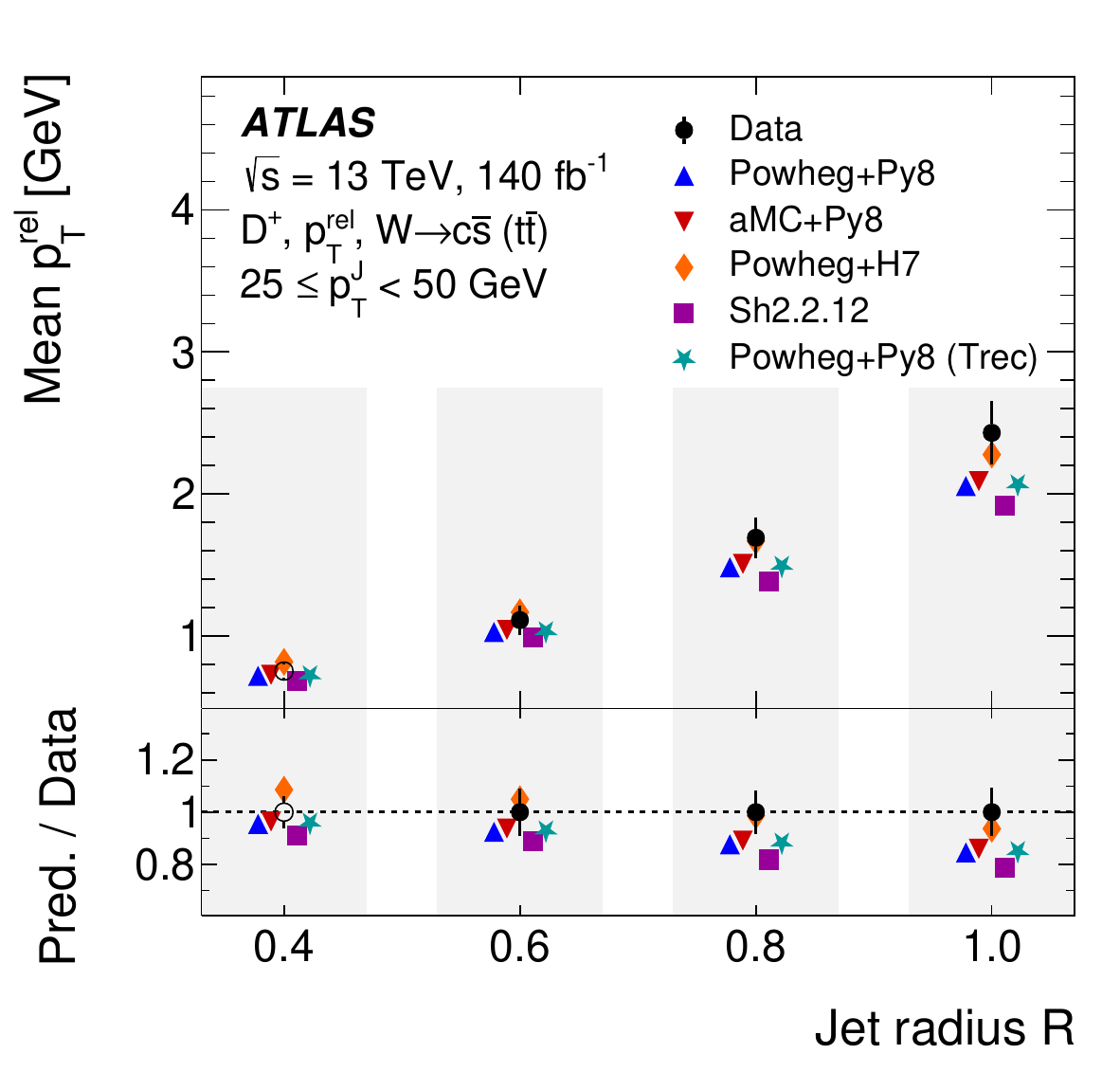}
}
\subfloat[]{
\includegraphics[width=0.32\textwidth]{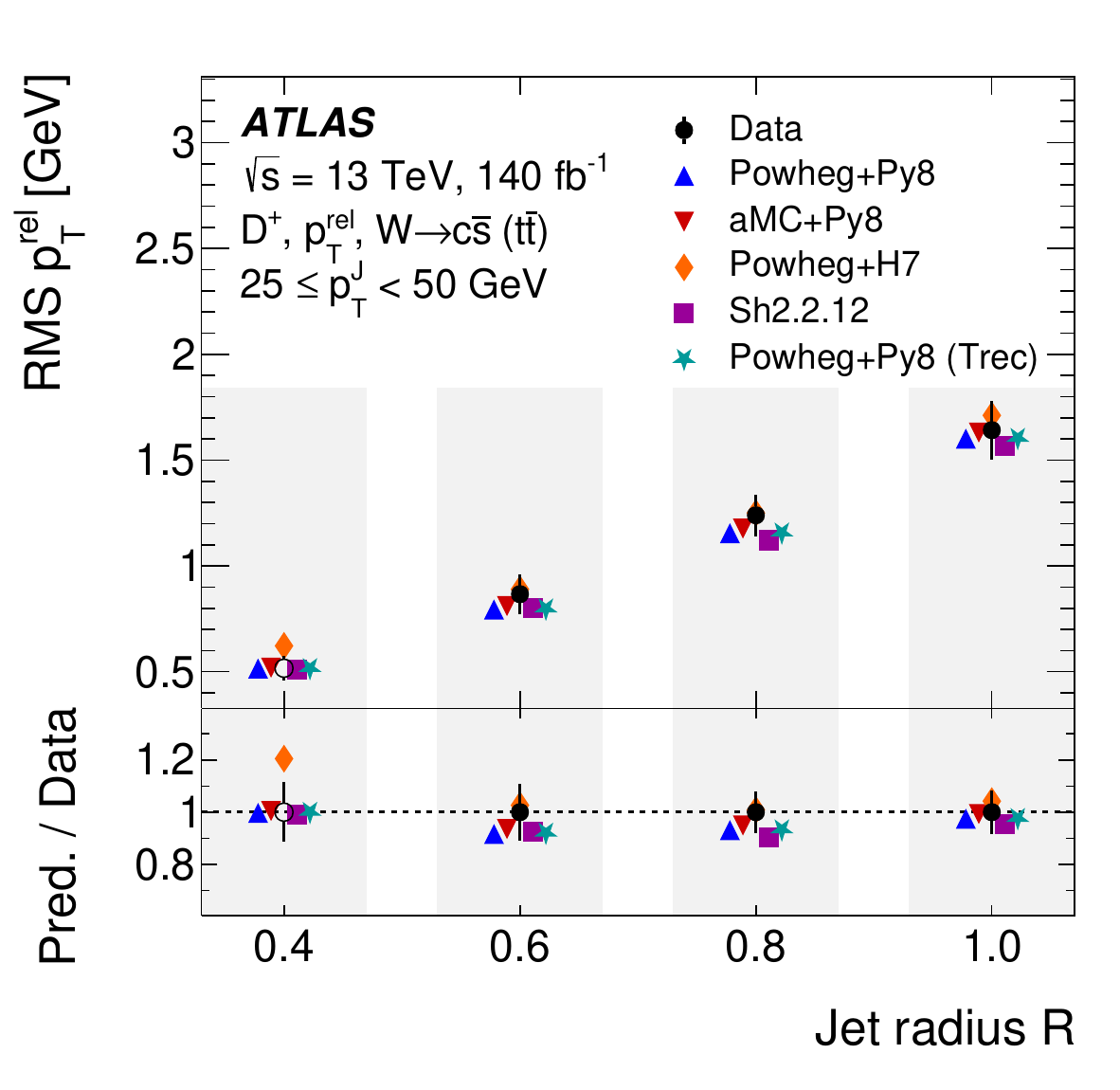}
}
\subfloat[]{
\includegraphics[width=0.32\textwidth]{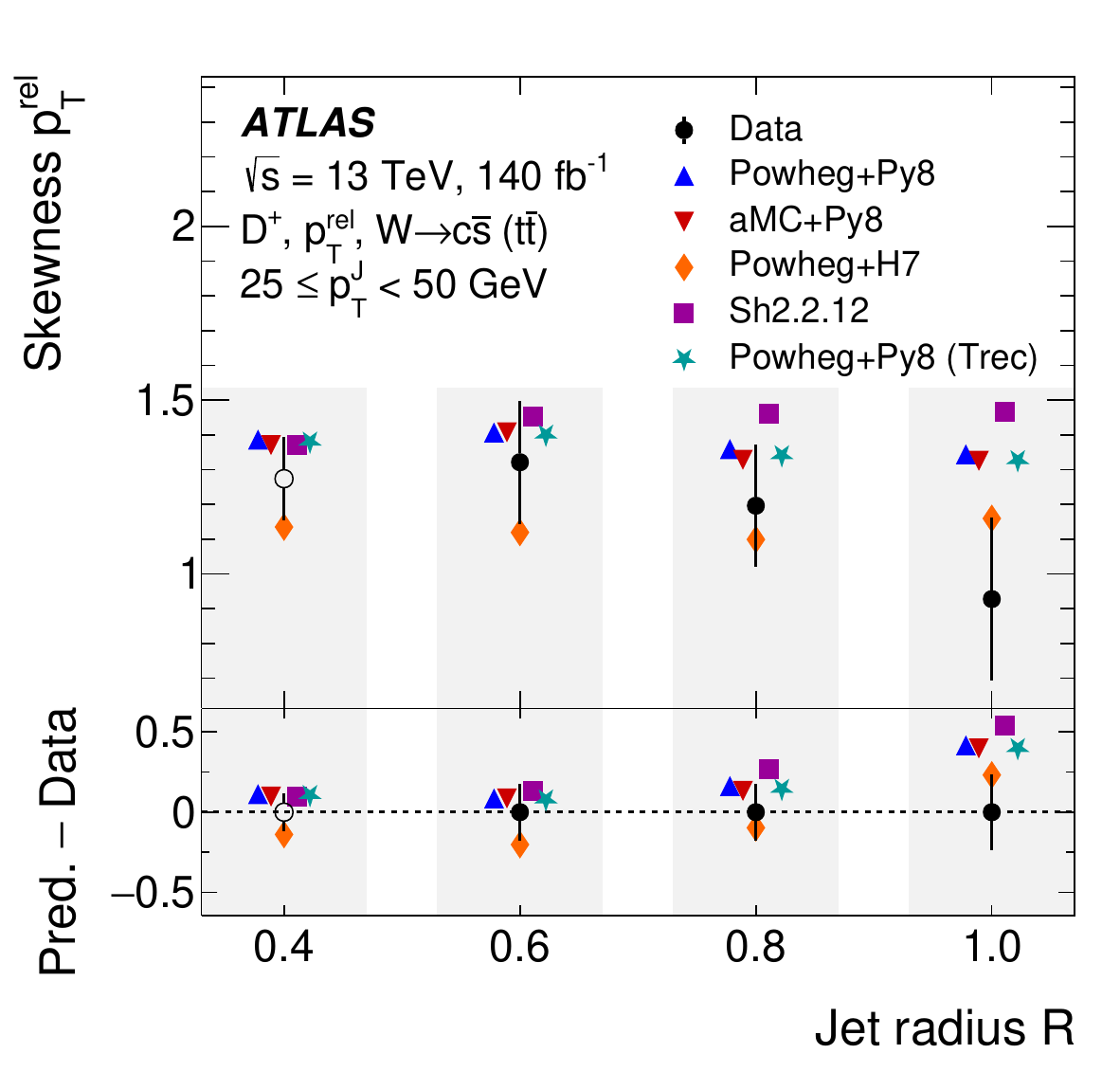}
}
\\
\caption{
Mean (left), RMS (middle), and skewness (right)  of the fragmentation observables measured using  the \Dplus channel and \ptJ interval  $25 \le \ptJ<50$~\GeV as a function of jet radius $R$ for jets produced in \Wtocs decays in \ttbar events.
The top, middle and bottom rows show the moments of the \zt, \zl and \ptRel distributions respectively.
The data points include the total uncertainties propagated from the unfolding covariance matrix.
MC predictions are overlaid; the lower panel shows the ratio to data (mean, RMS) or the difference (skewness).
For visual clarity the prediction points are shifted horizontally around the data point; a grey band around each jet radius groups the data point and the predictions for that radius.
}
\label{fig:results:moments_Dplus_2tag_bin2}
\end{figure}

\begin{figure}[tbph]
\centering
\subfloat[]{
\includegraphics[width=0.32\textwidth]{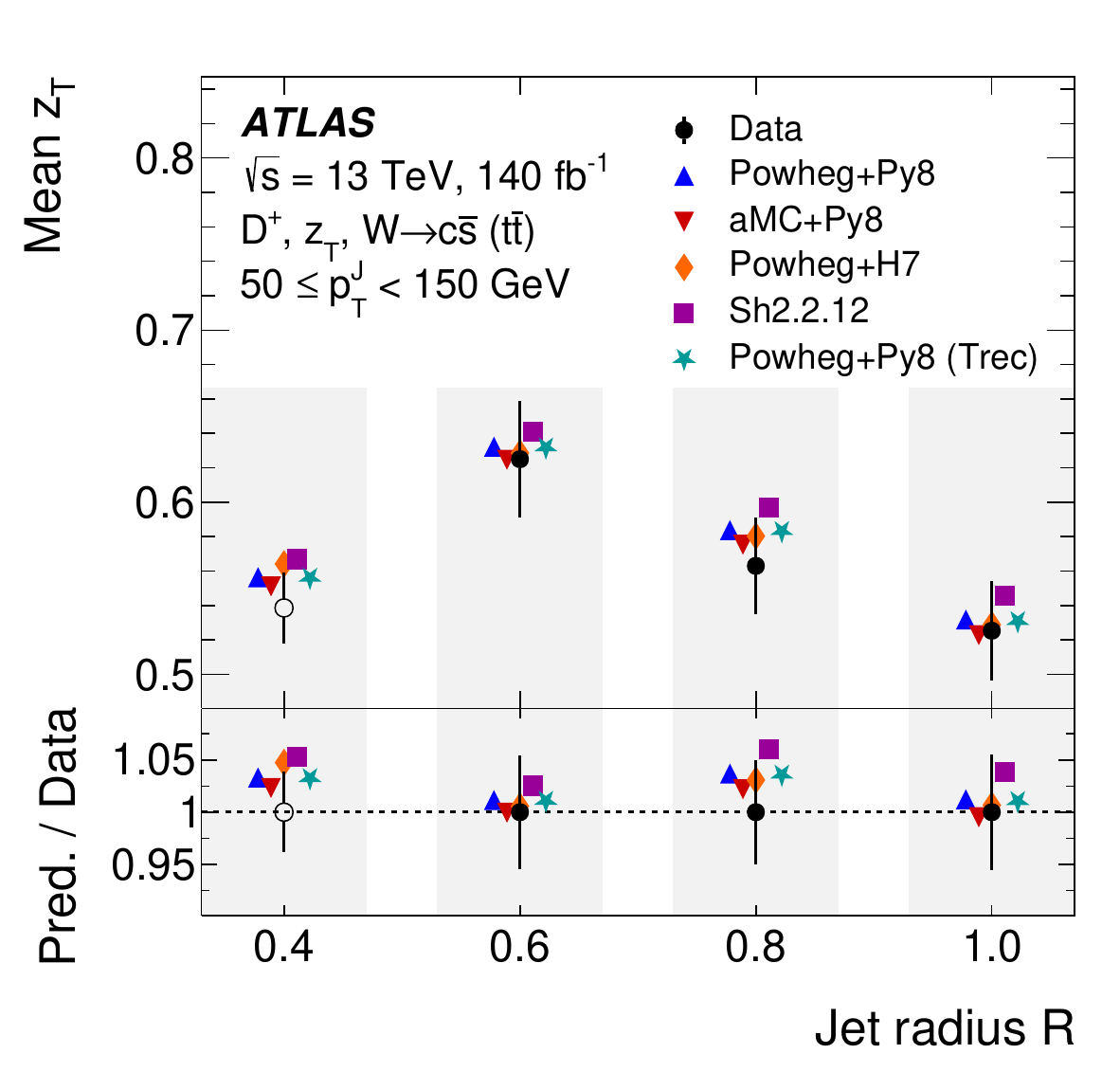}
}
\subfloat[]{
\includegraphics[width=0.32\textwidth]{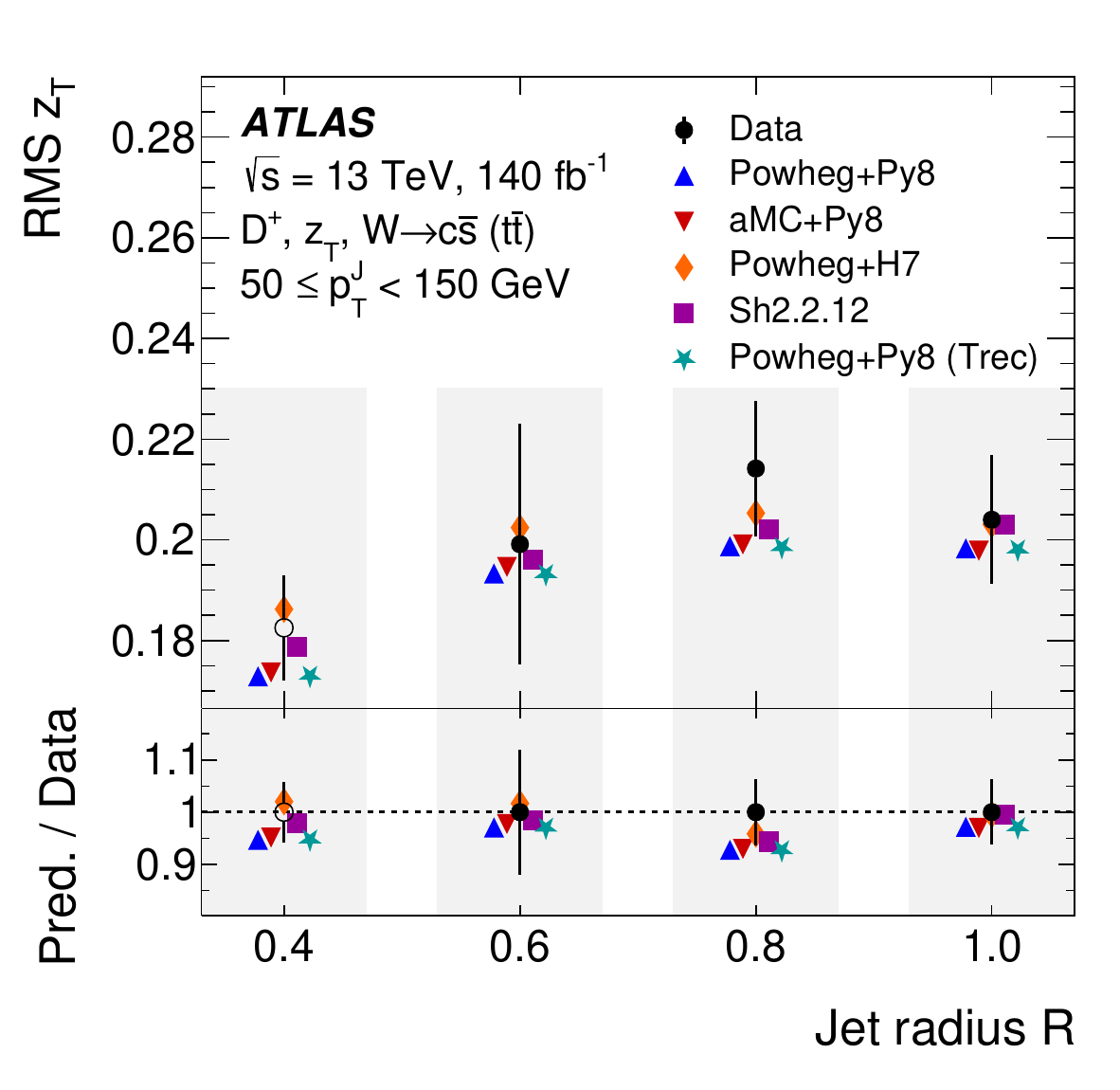}
}
\subfloat[]{
\includegraphics[width=0.32\textwidth]{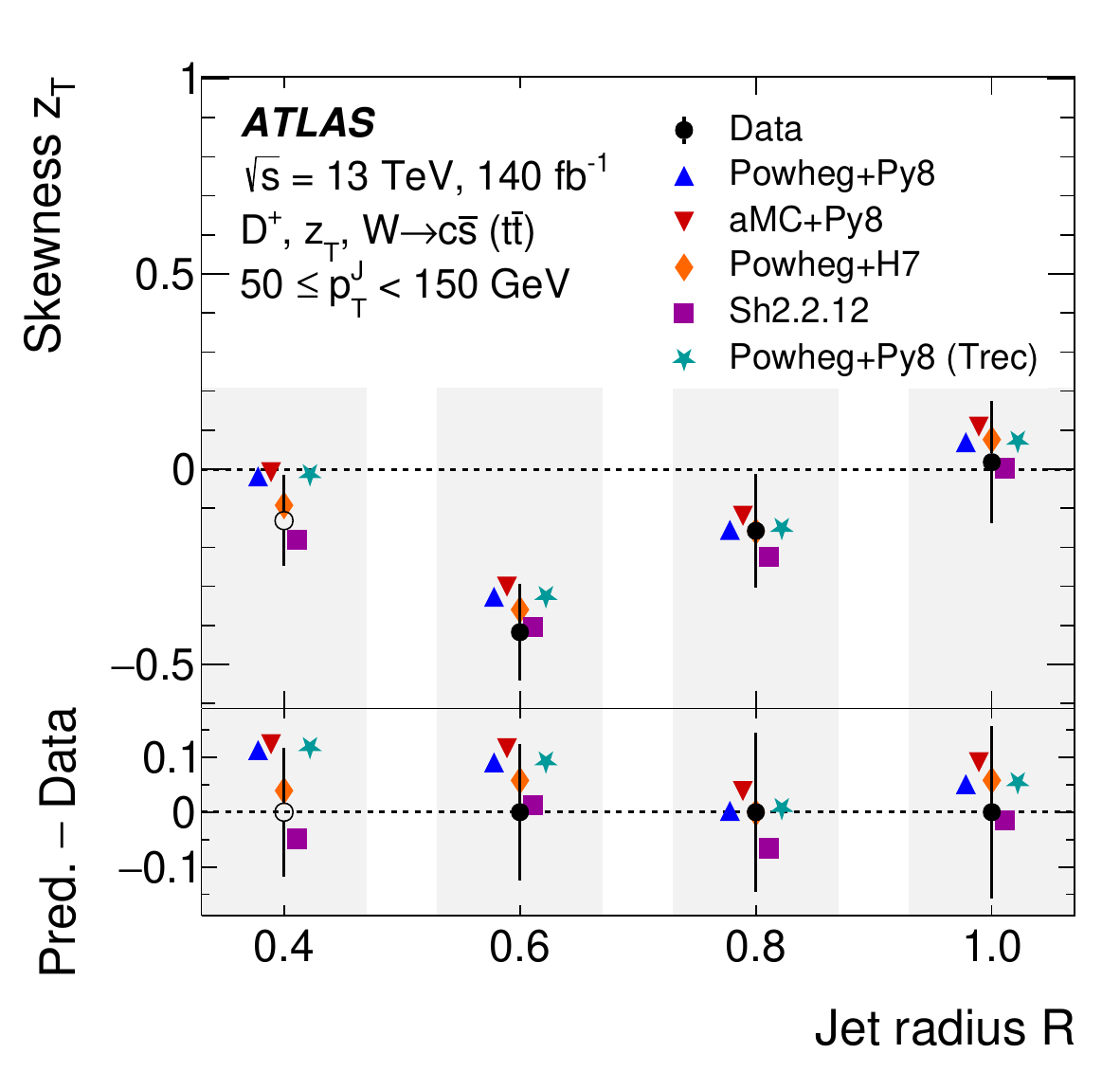}
}
\\
\subfloat[]{
\includegraphics[width=0.32\textwidth]{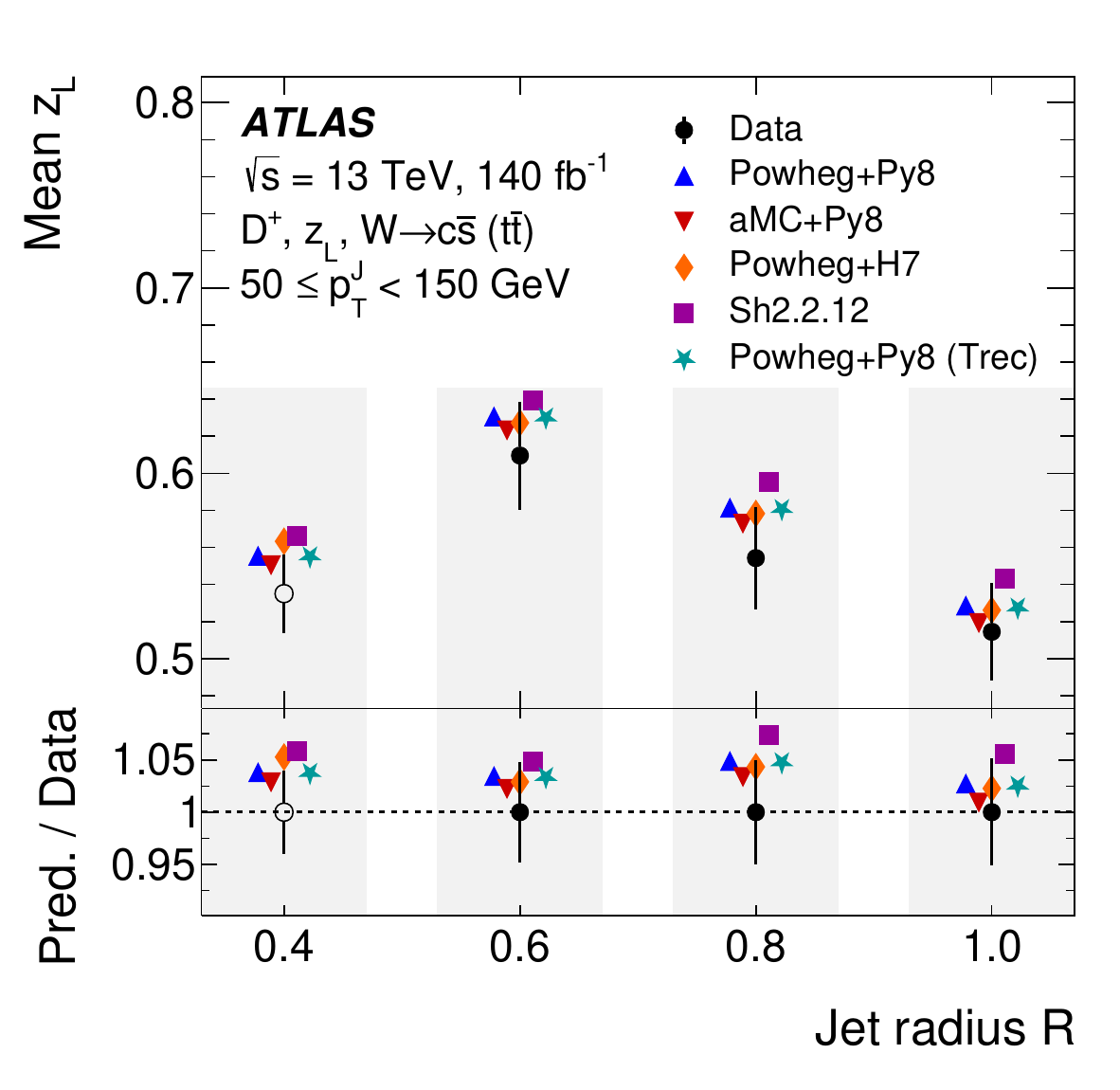}
}
\subfloat[]{
\includegraphics[width=0.32\textwidth]{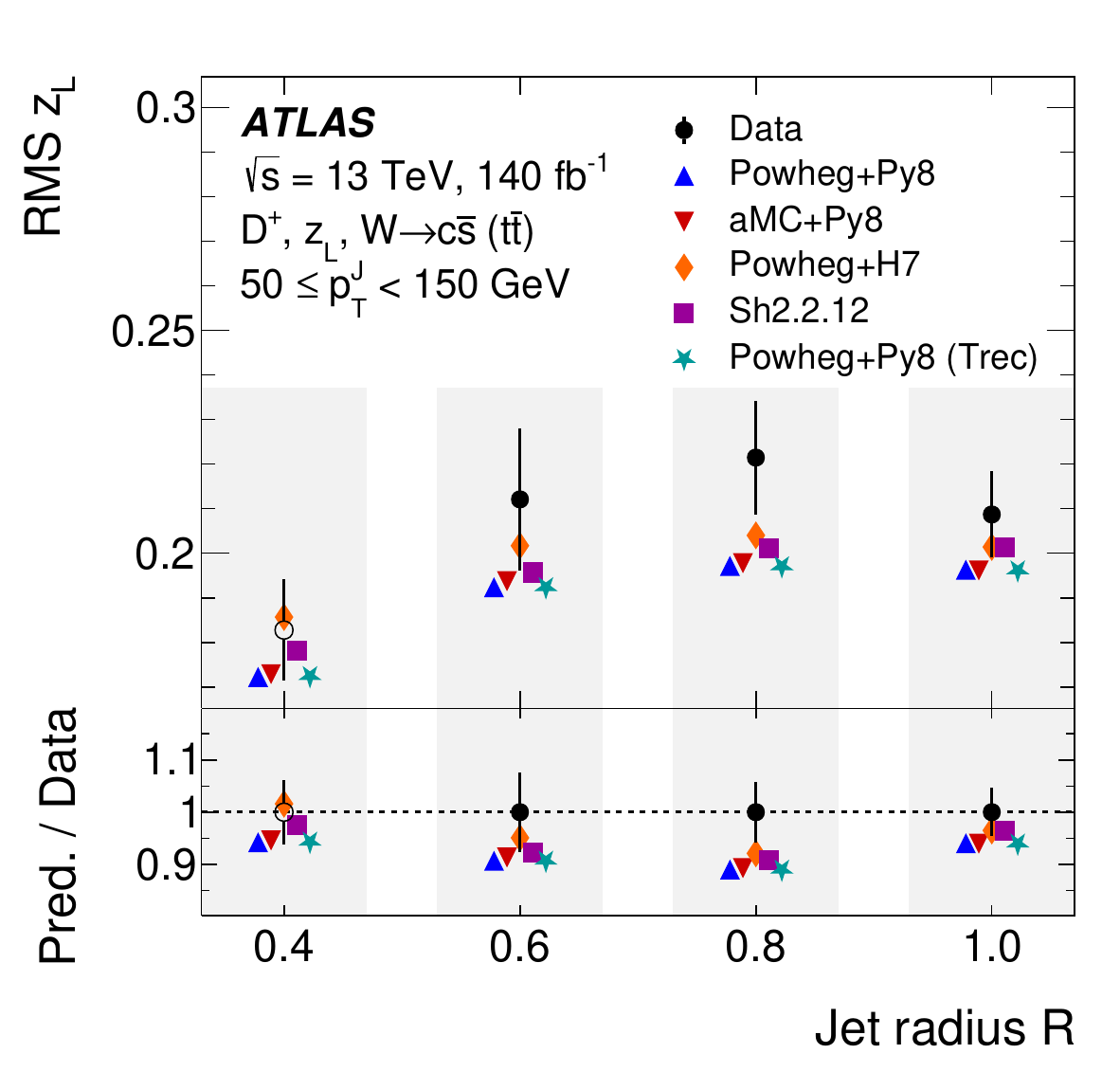}
}
\subfloat[]{
\includegraphics[width=0.32\textwidth]{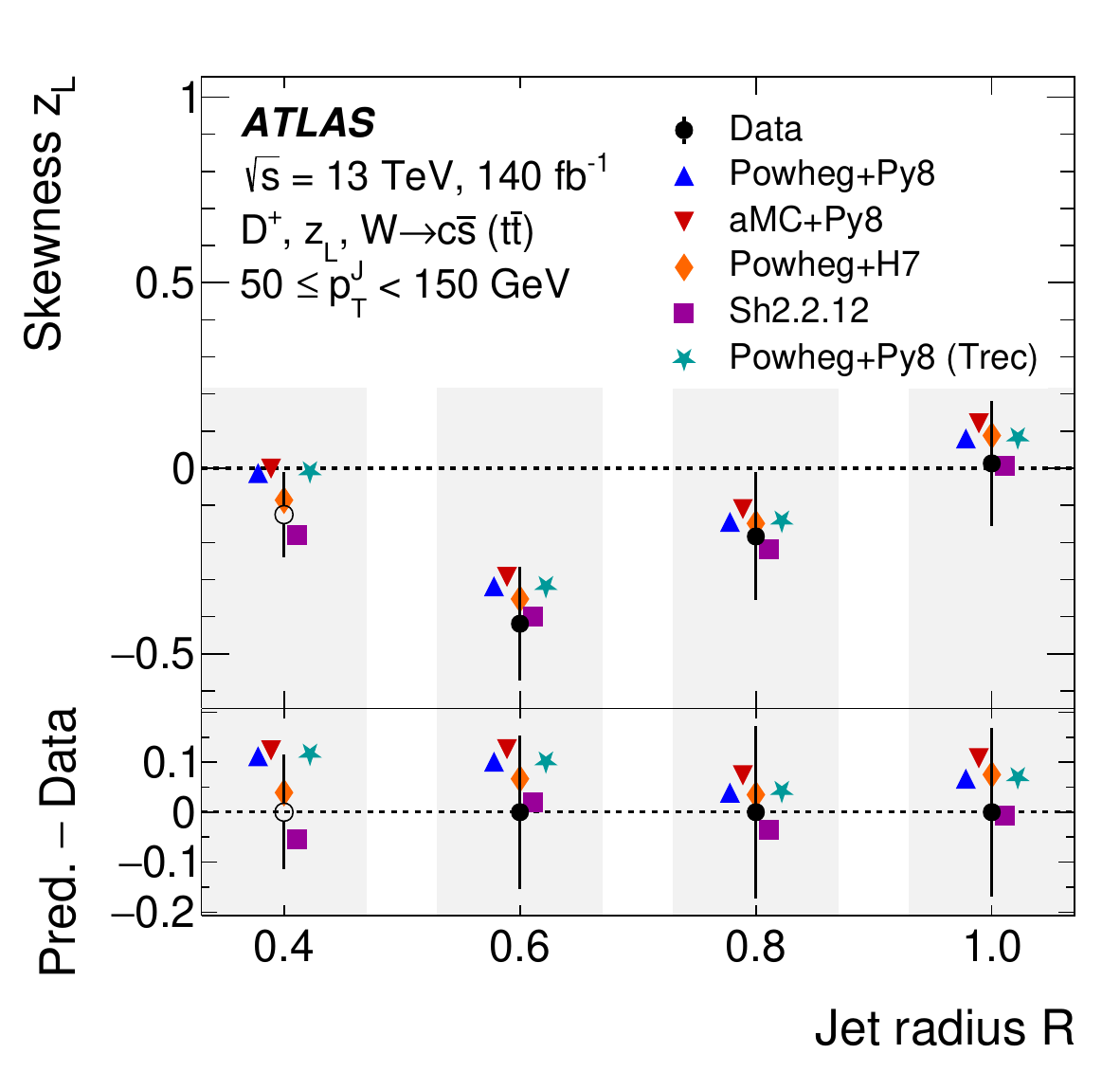}
}
\\
\subfloat[]{
\includegraphics[width=0.32\textwidth]{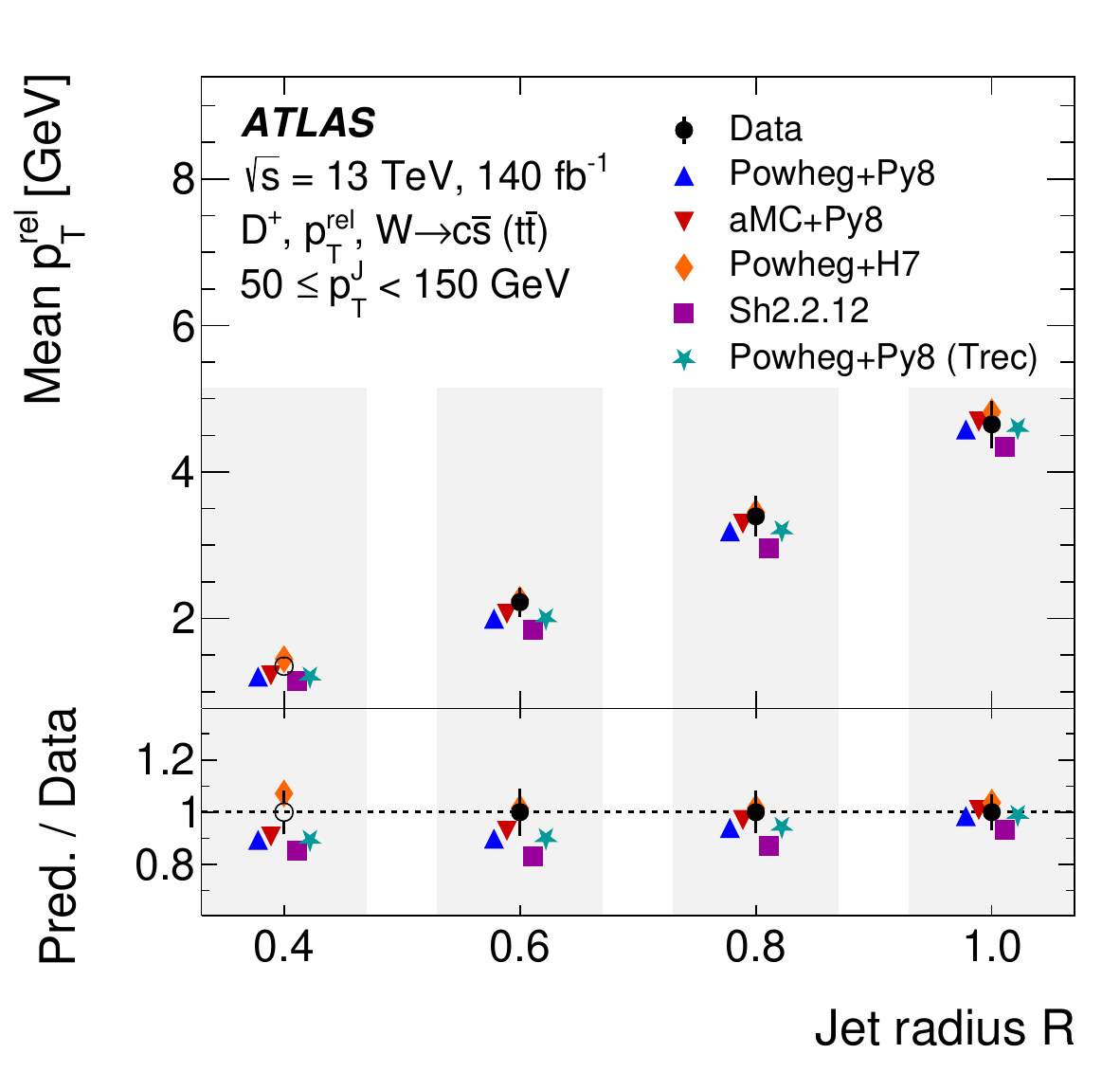}
}
\subfloat[]{
\includegraphics[width=0.32\textwidth]{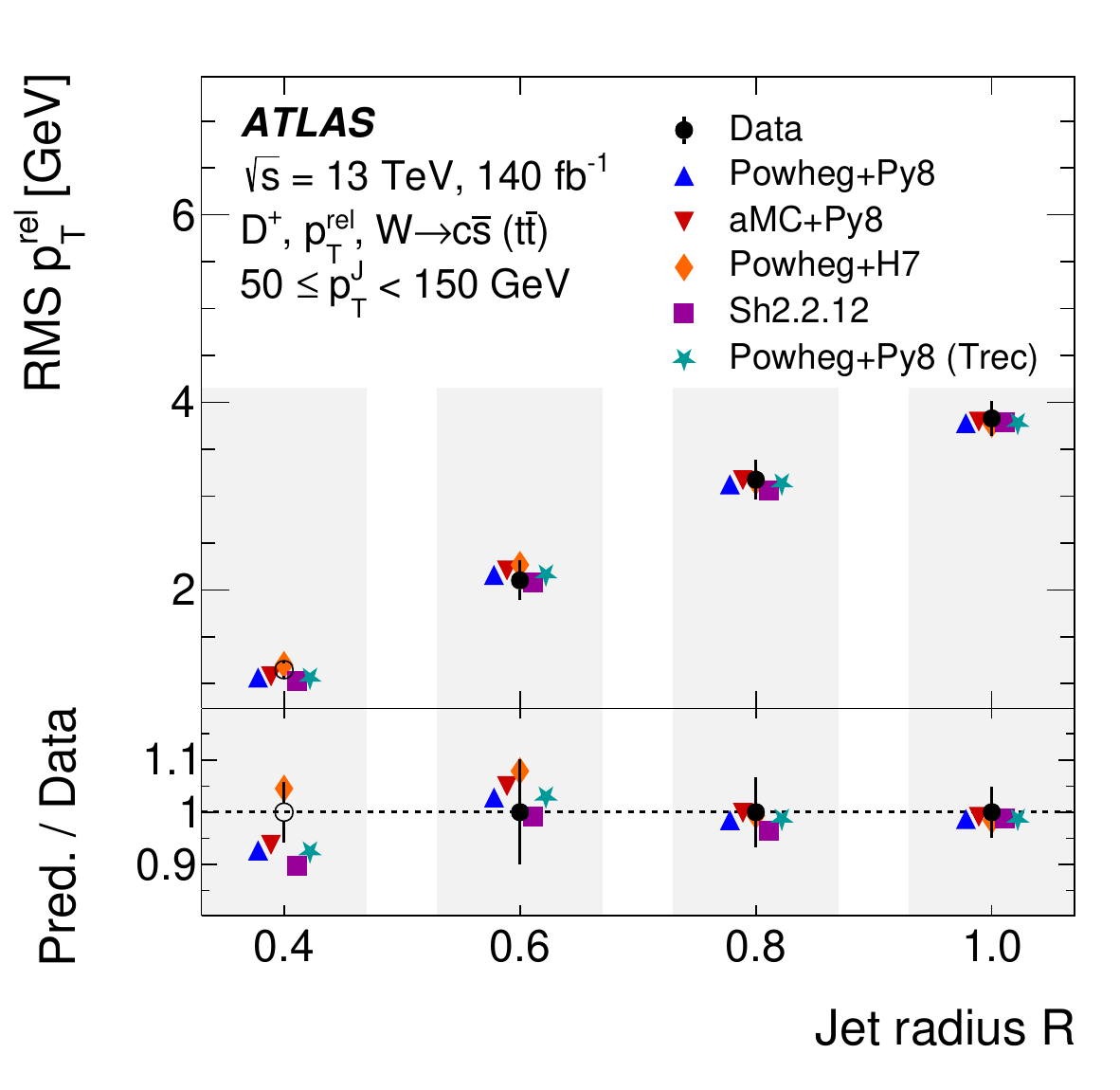}
}
\subfloat[]{
\includegraphics[width=0.32\textwidth]{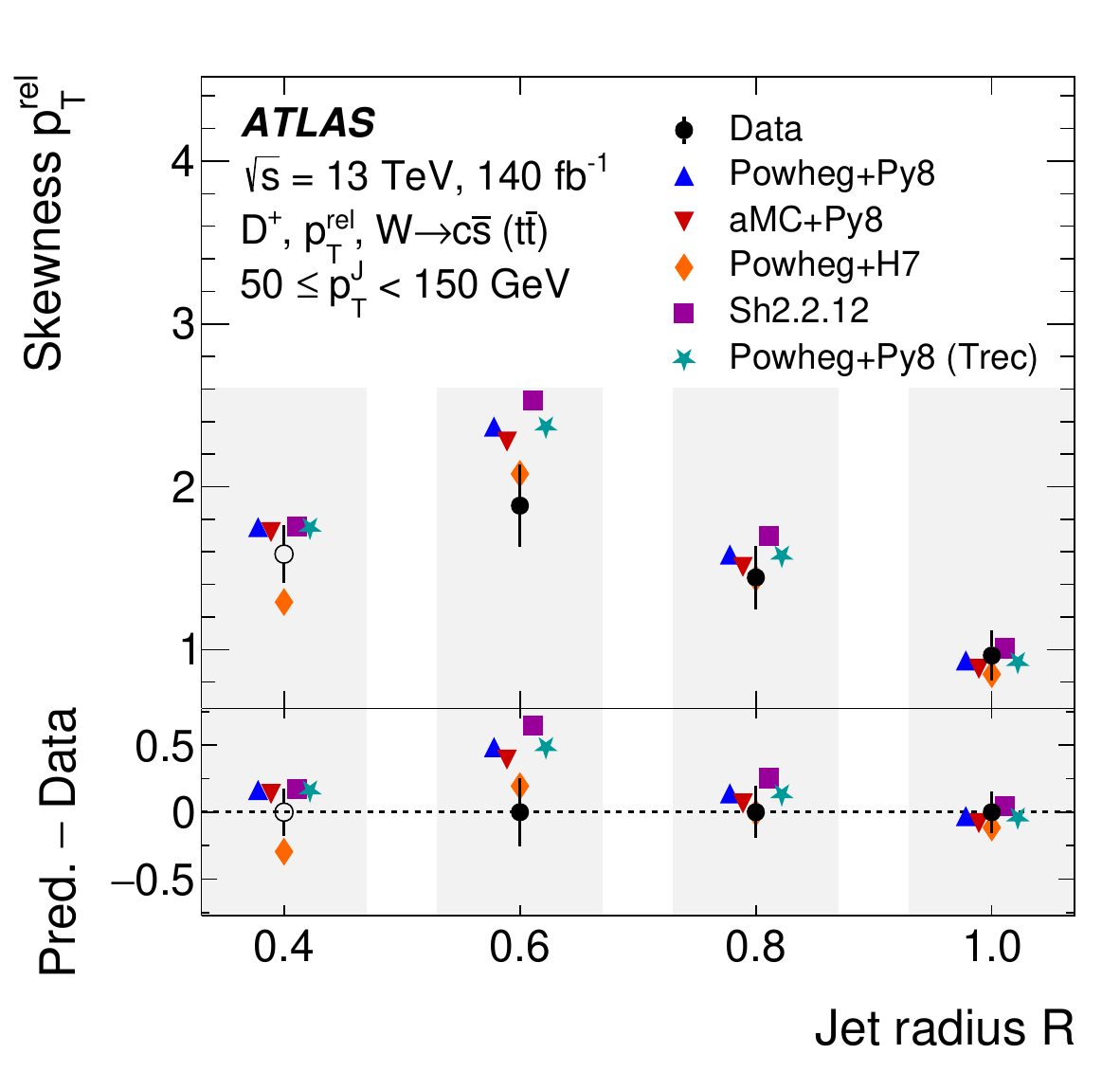}
}
\\
\caption{
Mean (left), RMS (middle), and skewness (right)  of the fragmentation observables measured using  the \Dplus channel and \ptJ interval  $50 \le \ptJ<150$~\GeV as a function of jet radius $R$ for jets produced in \Wtocs decays in \ttbar events.
The top, middle and bottom rows show the moments of the \zt, \zl and \ptRel distributions respectively.
The data points include the total uncertainties propagated from the unfolding covariance matrix.
MC predictions are overlaid; the lower panel shows the ratio to data (mean, RMS) or the difference (skewness).
For visual clarity the prediction points are shifted horizontally around the data point; a grey band around each jet radius groups the data point and the predictions for that radius.
}
\label{fig:results:moments_Dplus_2tag_bin3}
\end{figure}

\paragraph{\ttbar events:}
\Figs{\ref{fig:results:moments_Dplus_2tag_bin2}}{\ref{fig:results:moments_Dplus_2tag_bin3}} provide these moments for the \zt, \zl and \ptRel distributions associated with  \Dplus mesons produced in \Wtocs decays in \ttbar events
for the \ptJ intervals $\SI{25}{\GeV} \le \ptJ < \SI{50}{\GeV}$ and $\SI{50}{\GeV} \le \ptJ < \SI{150}{\GeV}$.
The statistical precision of these moments is lower than for the \Wplusc events and most generators are compatible with the data within uncertainties. Some tension is seen in the RMS of \zt and \zl for $R=0.4$ particle jets, where \genPowHseven predicts a broader distribution than observed.

\begin{figure}[tbph]
\centering
\subfloat[]{%
\includegraphics[width=0.32\textwidth]{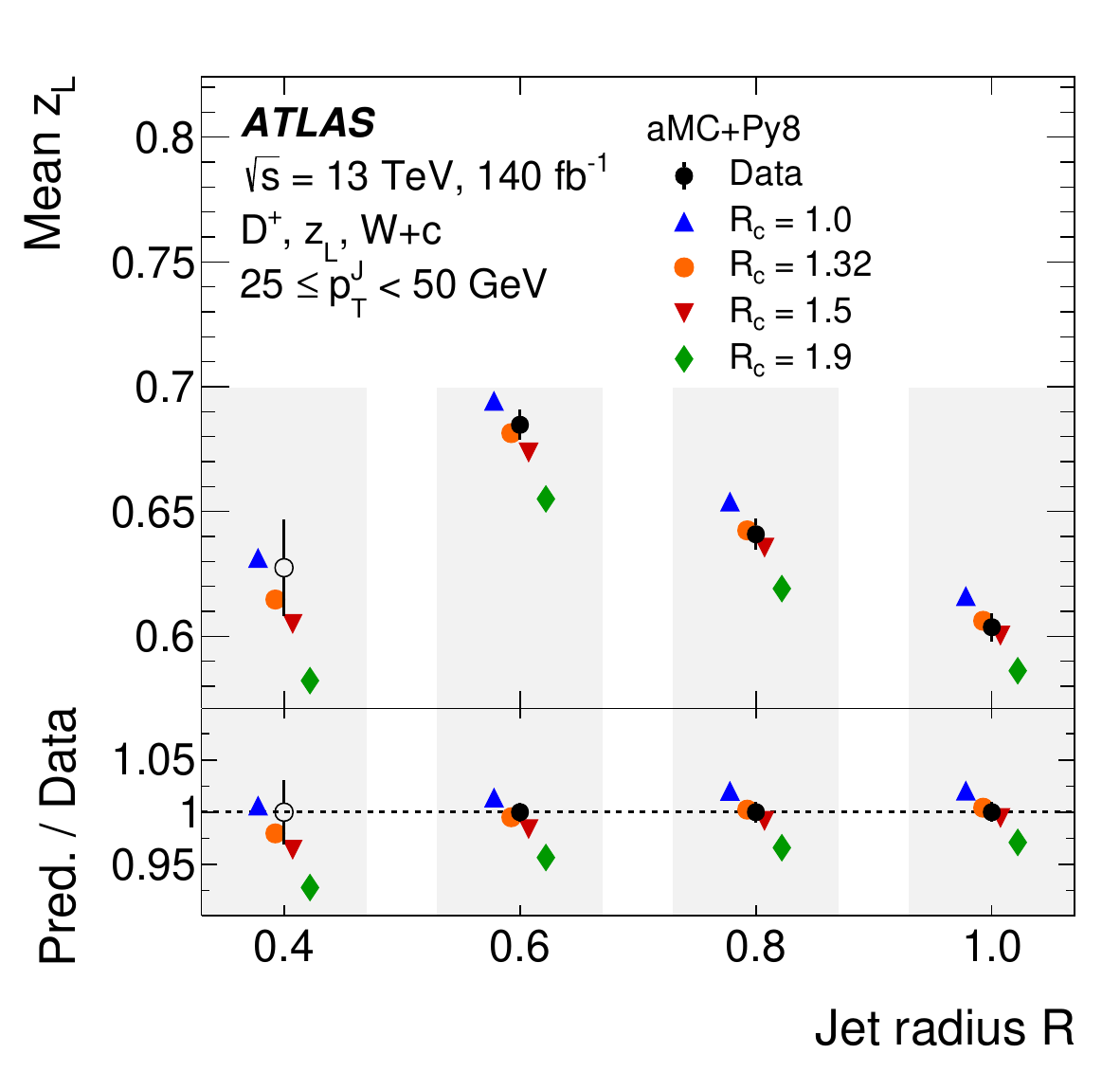}%
}
\subfloat[]{%
\includegraphics[width=0.32\textwidth]{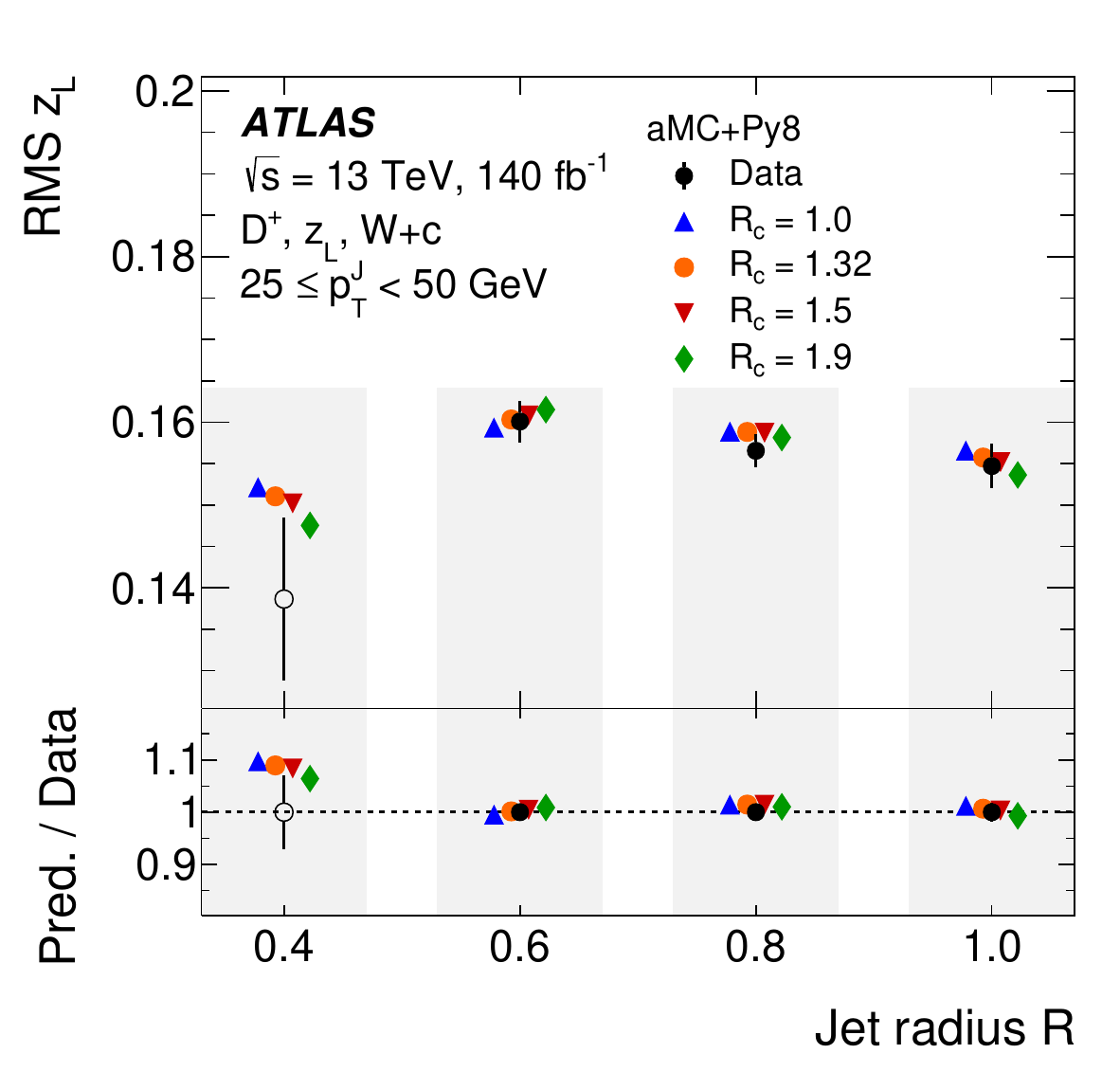}%
}
\subfloat[]{%
\includegraphics[width=0.32\textwidth]{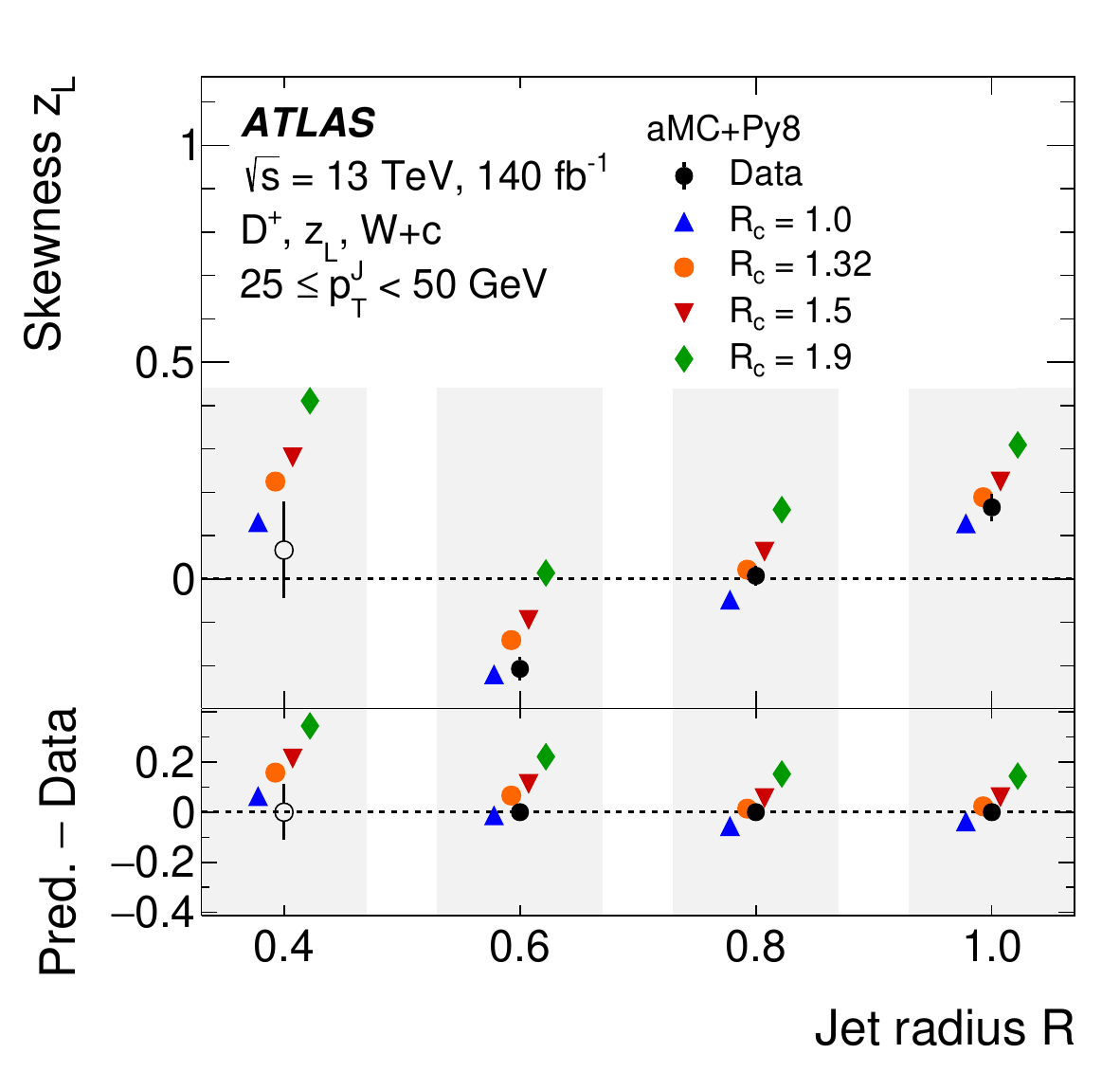}%
}
\\
\subfloat[]{%
\includegraphics[width=0.32\textwidth]{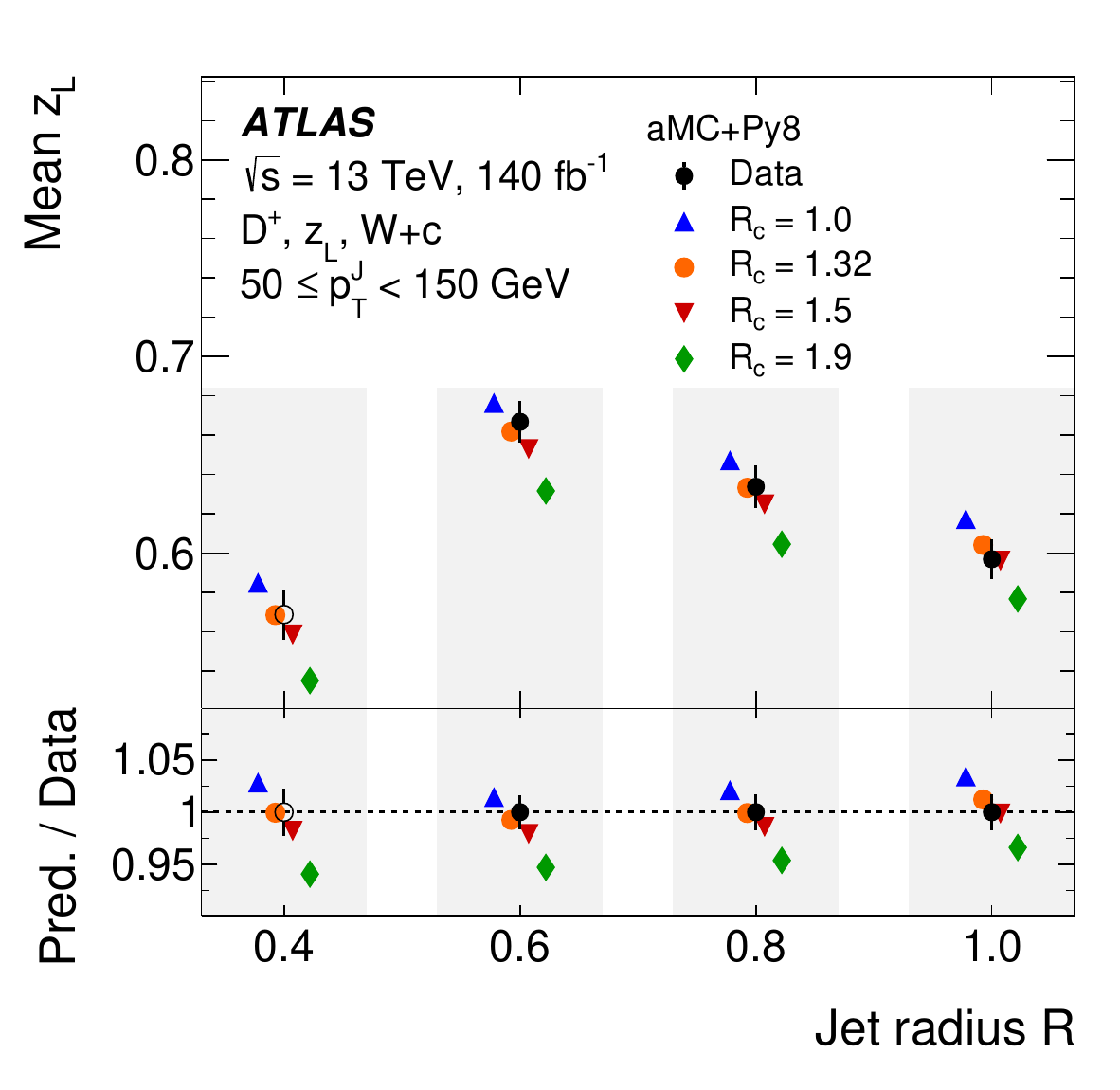}%
}
\subfloat[]{%
\includegraphics[width=0.32\textwidth]{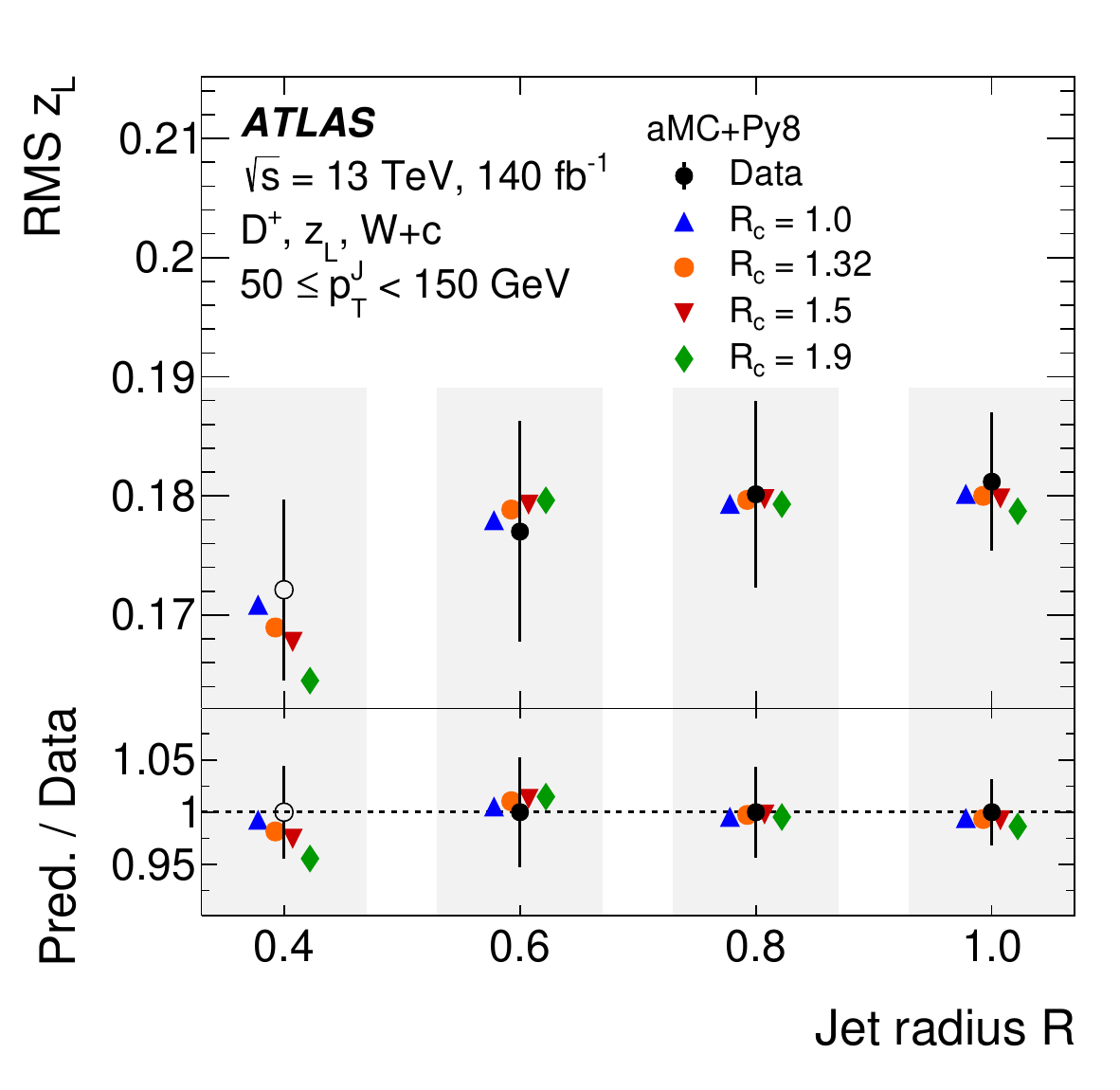}%
}
\subfloat[]{%
\includegraphics[width=0.32\textwidth]{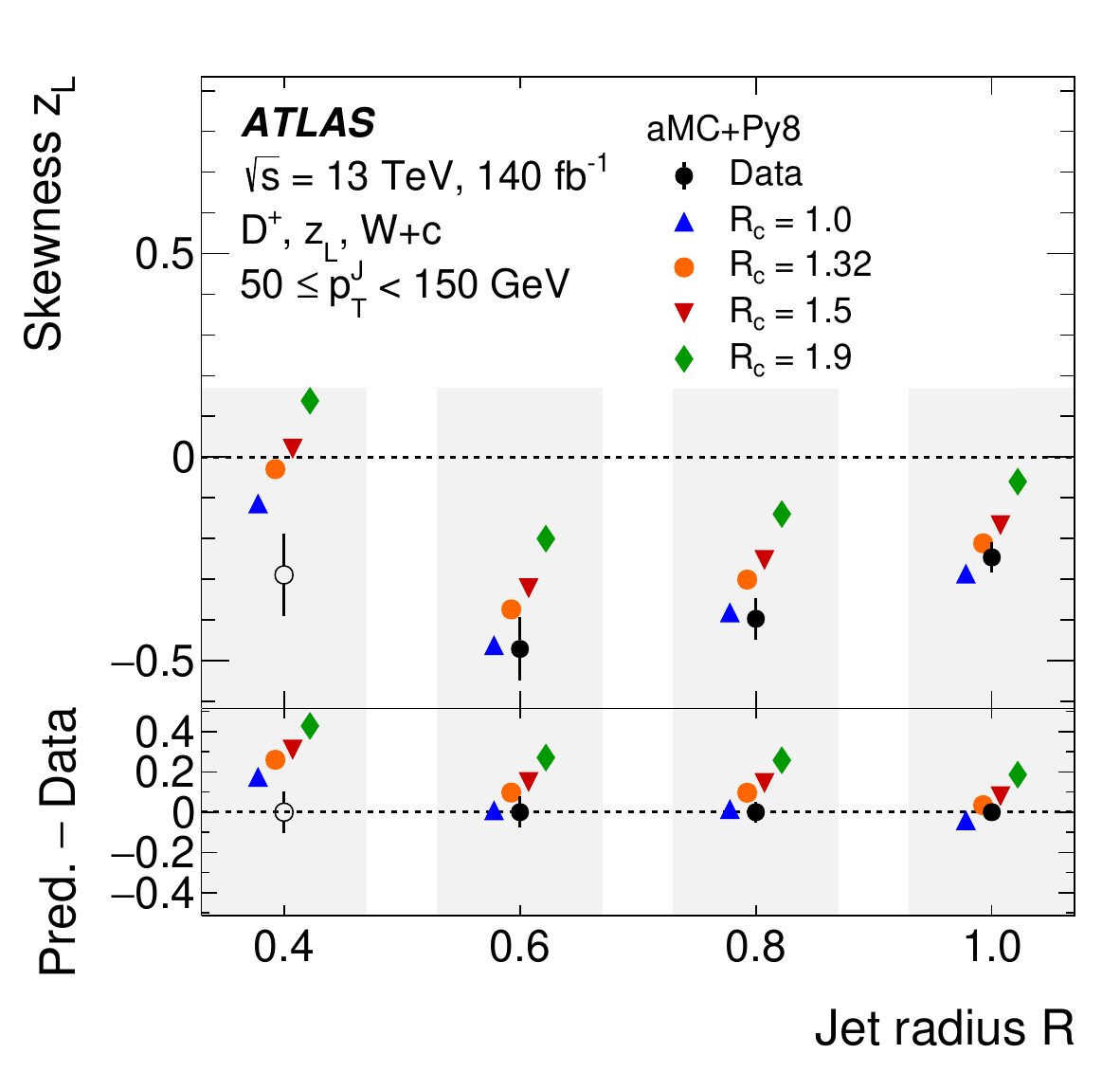}%
}
\\
\caption{Mean (left), RMS (middle), and skewness (right) of \zl for \Dplus as a function of jet radius $R$ for $c$-jets produced in the \Wplusc process together with \genamcPyNLO predictions obtained with different values of the Bowler parameter $R_c$.
Top and bottom rows correspond to
$\SI{25}{\GeV} \le \ptJ < \SI{50}{\GeV}$  and
$\SI{50}{\GeV} \le \ptJ < \SI{150}{\GeV}$.
The data points include the total uncertainties propagated from the unfolding covariance matrix.
The lower panel shows the ratio to data for the mean and RMS, and the difference for the skewness.
For visual clarity the prediction points are shifted horizontally around the data point; a grey band around each jet radius groups the data point and the predictions for that radius.
}
\label{fig:results:moments_Dplus_0tag_zl_rcVar}
\end{figure}

\begin{figure}[tbph]
\centering
\subfloat[]{%
\includegraphics[width=0.32\textwidth]{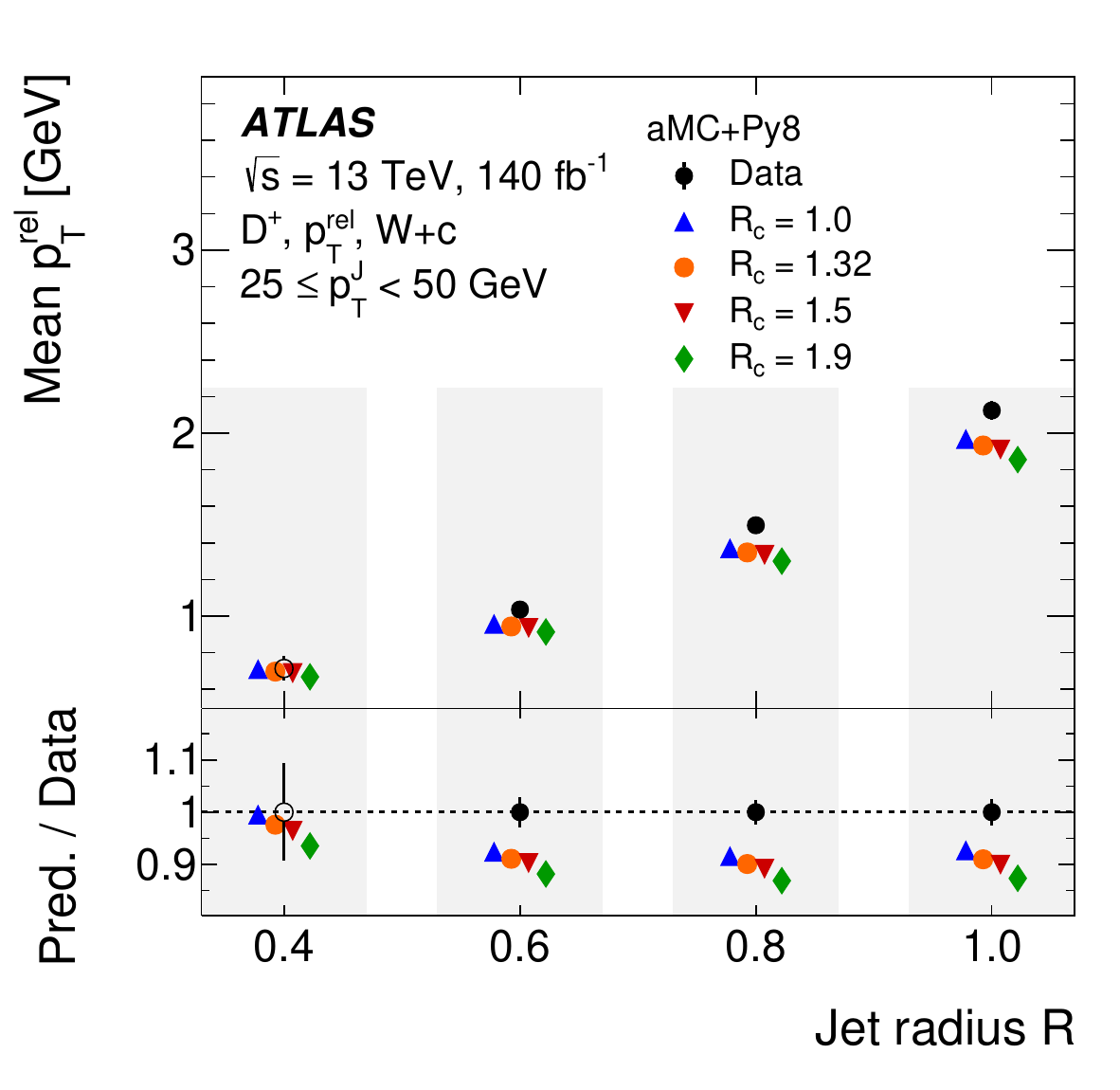}%
}
\subfloat[]{%
\includegraphics[width=0.32\textwidth]{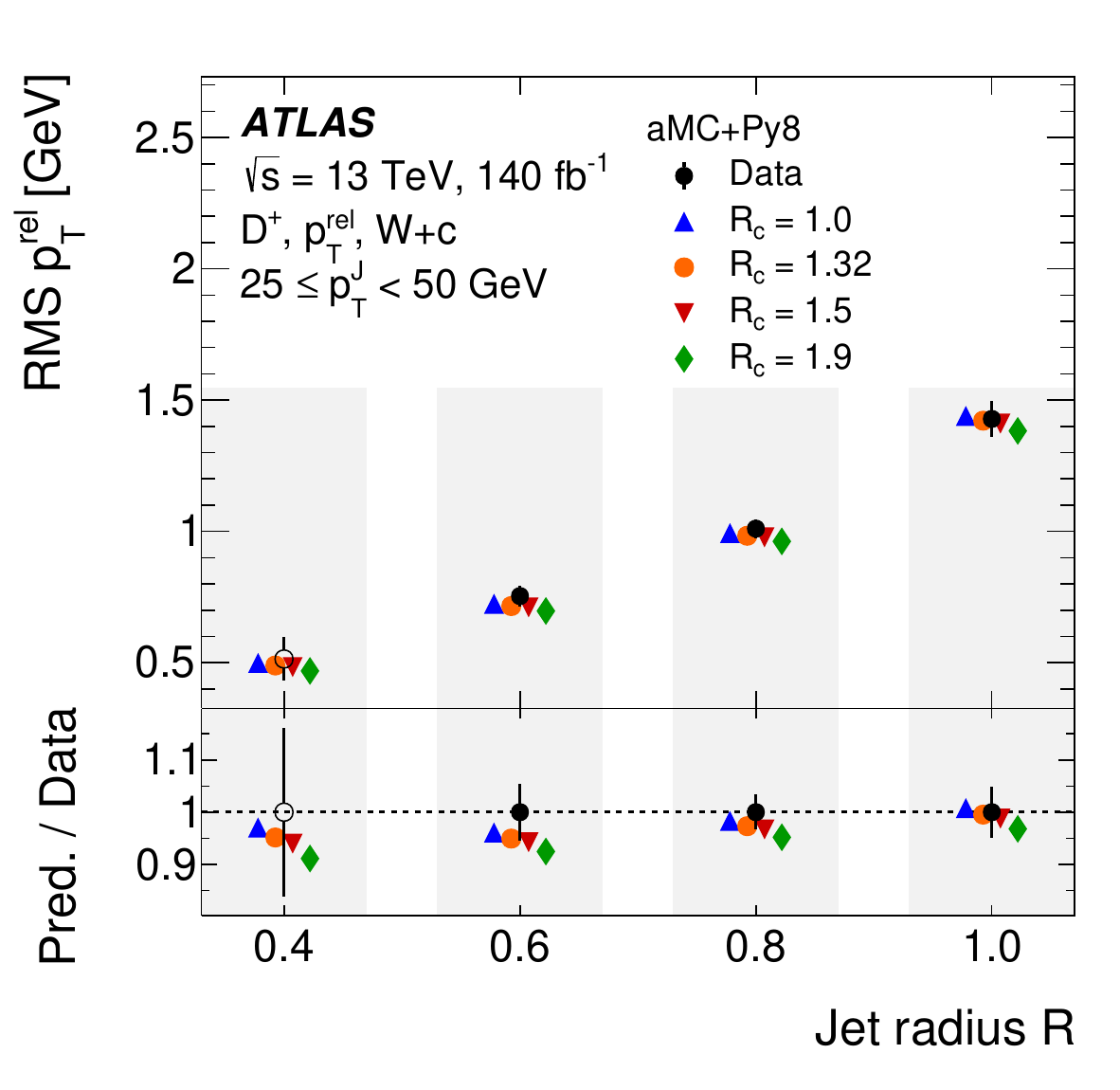}%
}
\subfloat[]{%
\includegraphics[width=0.32\textwidth]{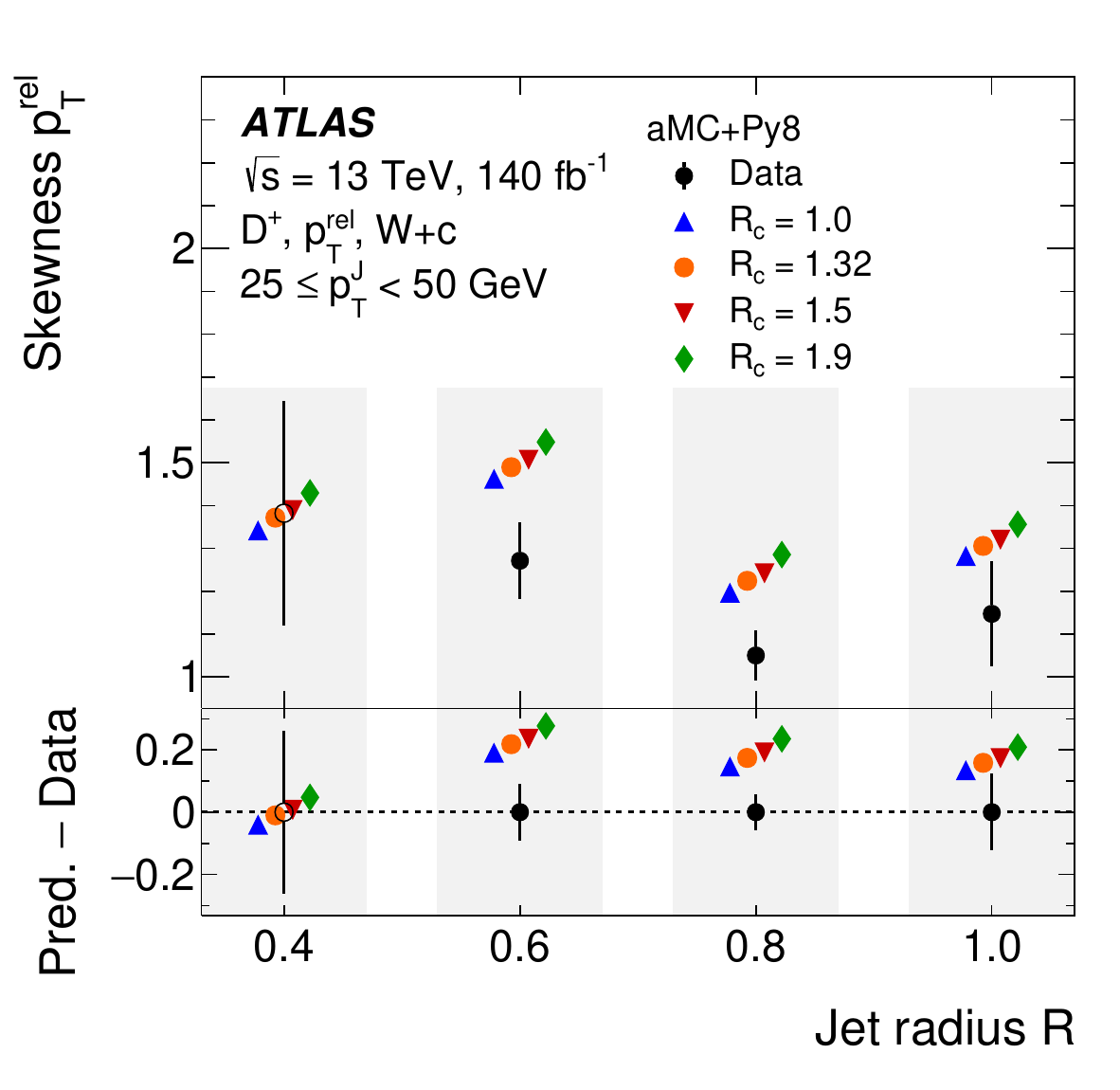}%
}
\\
\subfloat[]{%
\includegraphics[width=0.32\textwidth]{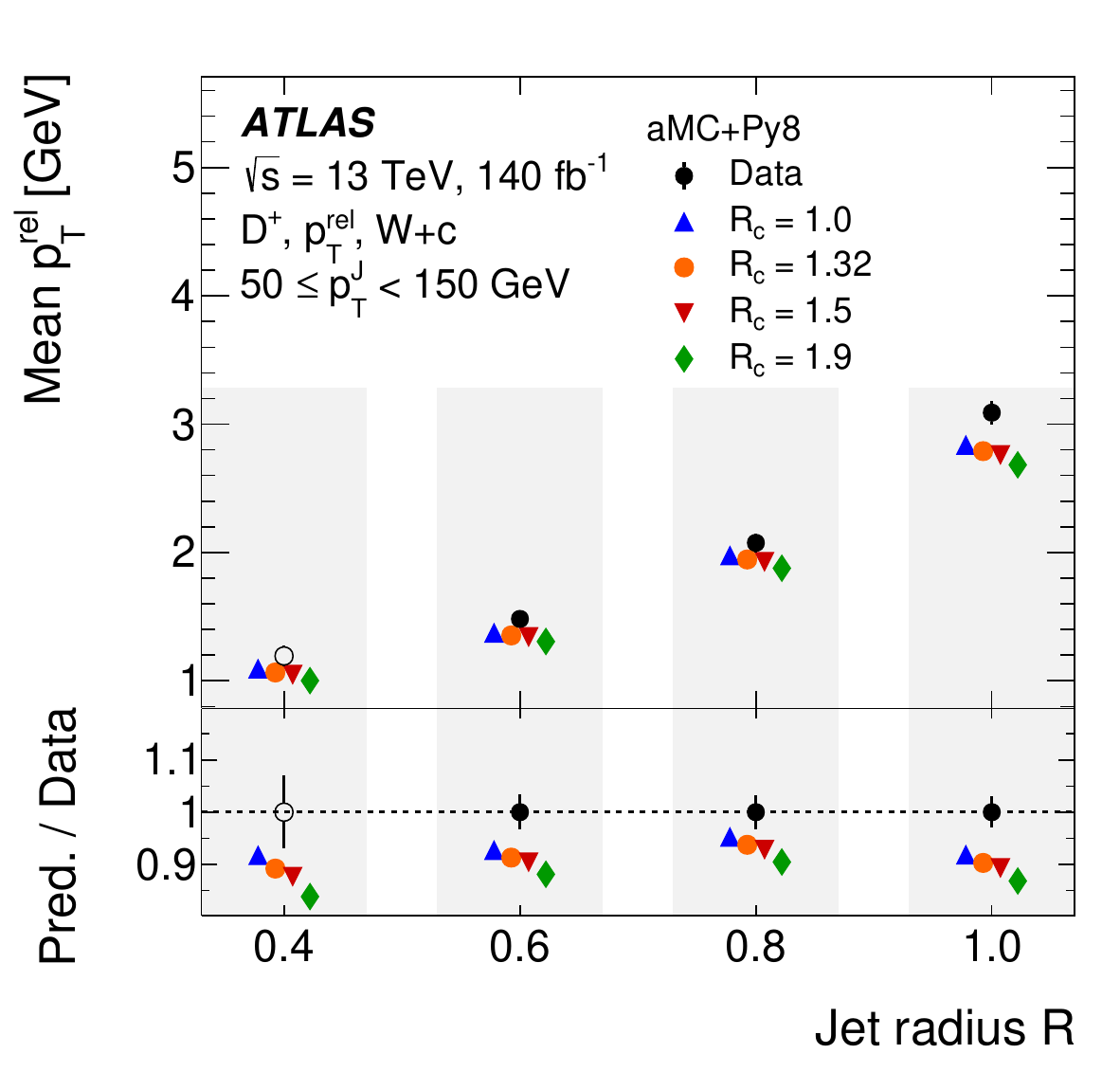}%
}
\subfloat[]{%
\includegraphics[width=0.32\textwidth]{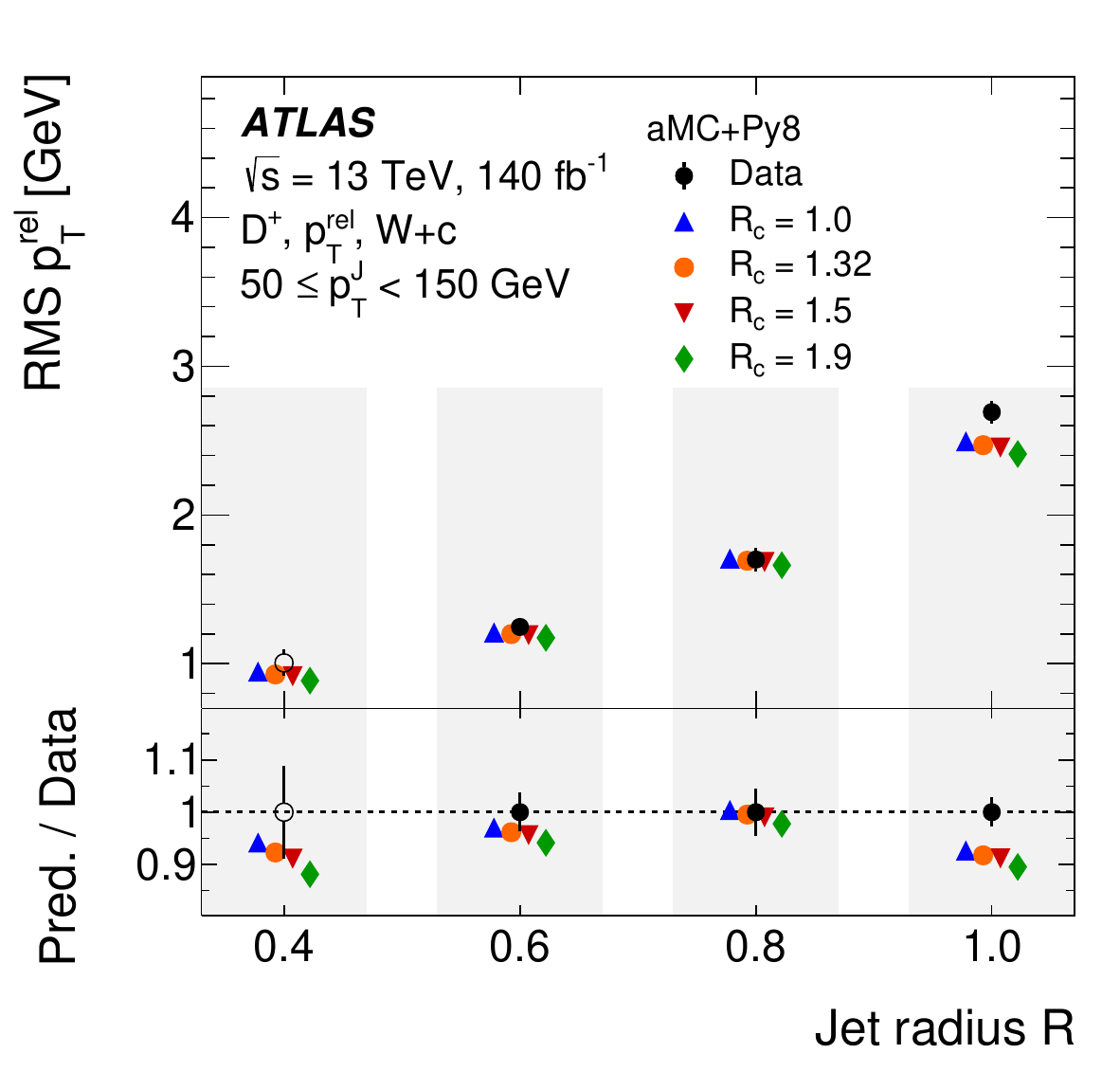}%
}
\subfloat[]{%
\includegraphics[width=0.32\textwidth]{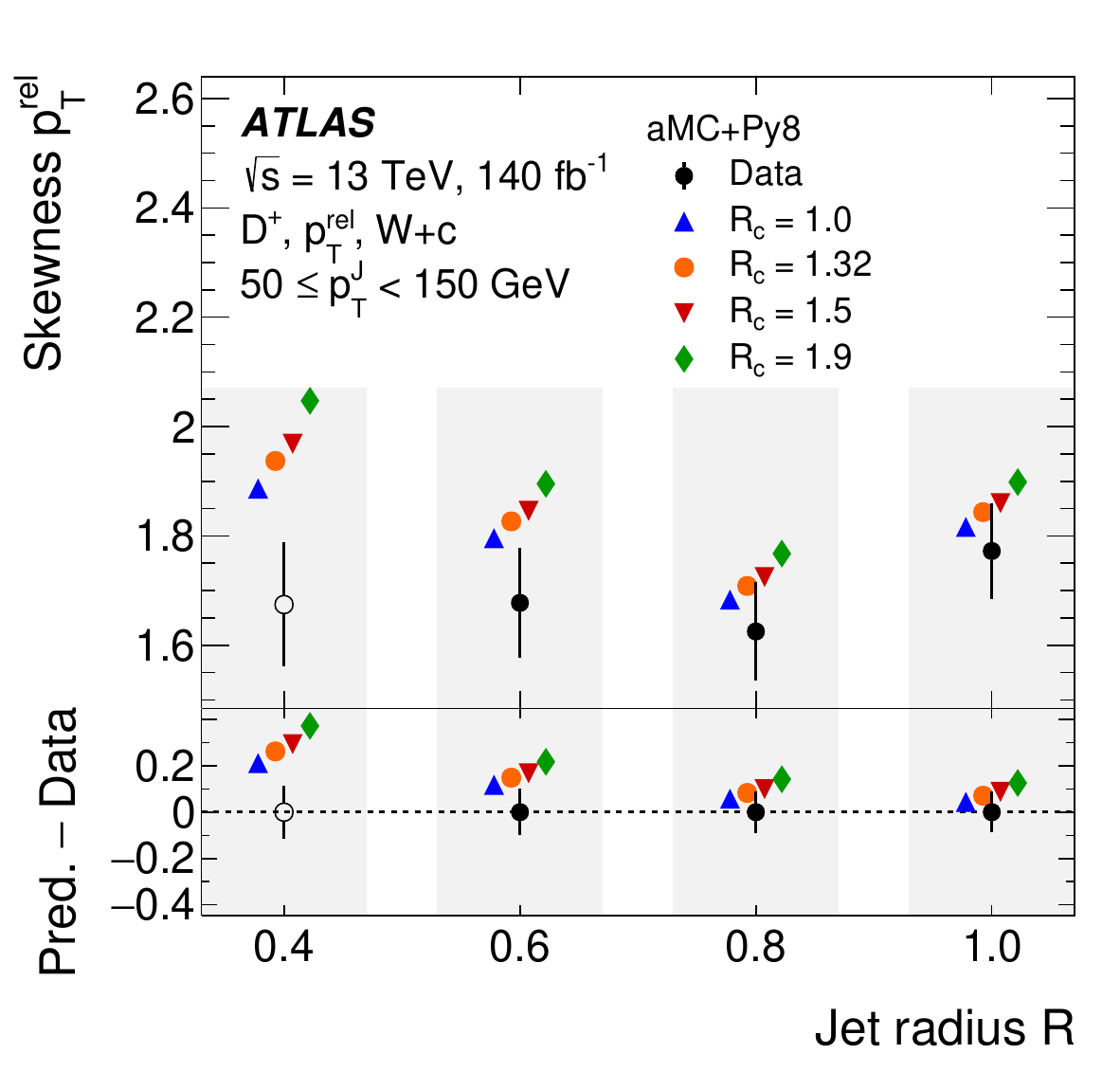}%
}
\\
\caption{Mean (left), RMS (middle), and skewness (right) of \ptRel for \Dplus as a function of jet radius $R$ for $c$-jets produced in the \Wplusc process together with \genamcPyNLO predictions obtained with different values of the Bowler parameter $R_c$.
Top and bottom rows correspond to
$\SI{25}{\GeV} \le \ptJ < \SI{50}{\GeV}$ and
$\SI{50}{\GeV} \le \ptJ < \SI{150}{\GeV}$.
The data points include the total uncertainties propagated from the unfolding covariance matrix.
The lower panel shows the ratio to data for the mean and RMS, and the difference for the skewness.
For visual clarity the prediction points are shifted horizontally around the data point; a grey band around each jet radius groups the data point and the predictions for that radius.
}
\label{fig:results:moments_Dplus_0tag_ptRel_rcVar}
\end{figure}

\paragraph{Bowler parameter $R_c$:}
The effect of varying the Bowler parameter $R_c$ in \PYTHIA
on the predicted longitudinal (\zl) and transverse (\ptRel) distributions
is studied for the \Wplusc events using \genamcPyNLO.  Results for the \Dplus channel for the highest two \ptJ intervals are presented in
\Figs{\ref{fig:results:moments_Dplus_0tag_zl_rcVar}}{\ref{fig:results:moments_Dplus_0tag_ptRel_rcVar}}.  The default \PYTHIA value of $R_c = 1.32$, together with the A14 tune, provides a good description of the mean and RMS values of \zl. The skewness is in most cases better described by $R_c = 1.0$, which, however, predicts a larger mean \zl than measured. Lowering $R_c$ to 1.0 also reduces the $\chi^2$ of the \ptRel distributions for \chjets and slightly reduces the deficit in the predicted mean \ptRel. The predicted mean \ptRel nevertheless remains below the data, by up to about four standard deviations for \chjets.

%
%
%

\FloatBarrier



%
%
\FloatBarrier

%
\section{Conclusions}
\label{sec:conclusions}
The longitudinal and transverse fragmentation properties of jets containing
$c$-hadrons are studied using \SI{140}{\ifb} of $\sqrt{s}=\SI{13}{\TeV}$ proton--proton collision data collected with the ATLAS detector at the Large Hadron Collider.
Events are required to have a \Wboson boson candidate and a reconstructed $c$-hadron.  The $c$-hadrons are reconstructed in the decay modes \DtoKpipi and \DstarplustoKpipi and their charge conjugates.
Three observables sensitive to charm fragmentation are studied: \zt, \zl and \ptRel.
The results are unfolded to particle level and
the three observables are measured separately for
\WplusDmeson production where the \Wboson decays
leptonically ($e$ or $\mu$, not via a $\tau$ lepton) and
for \ttbar production where one \Wboson
decays leptonically and the other decays via the \Wtocs
mode.  The measurement is performed separately for four jet collections,
in each case dividing the data into separate \ptJ intervals (for \Wplusc, four intervals for \chjets and two for particle jets; for \ttbar, two intervals for all jet collections).

The analysis exploits the charge correlation of the charged lepton and the $c$-quark to remove charge-symmetric backgrounds, including those from gluon splitting into heavy-flavour pairs and from $b$-jets produced in top-quark decays.
The OS--SS technique strongly reduces the impact of systematic uncertainties associated with the modelling of gluon splitting, and the resulting measurement provides constraints on the fragmentation of $c$-quarks produced in the hard scattering process or in \Wboson boson decays.

Particle-level measurements are compared with the predictions of several MC generators.
Among the generators tested, \MGNLO interfaced to \PYTHIA[8] with the A14 tune provides the best description of $c$-jets arising from \WplusDmeson production, with acceptable agreement for the \zt and \zl distributions for most jet collections.
The agreement is equally good for samples generated using FxFx merging and for \Wplusc samples calculated at NLO accuracy.
Tensions remain, particularly for \ptRel and in the highest \ptJ interval for \chjets.
For \Dplus mesons, \SHERPA[2.2.11] describes the \zt and \zl distributions for $R=0.4$ particle jets and $R=0.6$ \chjets, but the agreement degrades with increasing $R$, and the \ptRel distribution is strongly disfavoured, in particular for \chjets.  As shown by the moments of the distributions, \SHERPA predicts a smaller mean \ptRel than measured. For \chjets with $\ptJ < 50$~\GeV, it also predicts larger mean values of \zt and \zl than measured, corresponding to a fragmentation function that is harder than observed in data.
A comparison of the NLO \Wplusc predictions of \MGNLO interfaced to \PYTHIA[8] or to \HERWIG[7], which isolates the effect of the parton shower and hadronisation model at equal matrix element accuracy, shows that the \HERWIG[7] configuration is strongly disfavoured by the data for \Dplus mesons in \chjets.
In \Wplusc events, all generators predict a smaller mean \ptRel than measured for \Dplus mesons in \chjets.
Variations of the Bowler $R_c$ parameter in \PYTHIA with the A14 tune were also compared with the data.
For \Dplus mesons in \Wplusc events, the default value, $R_c=1.32$, describes the mean values of the \zt and \zl distributions within one standard deviation in all \ptJ intervals and jet collections.
For $\ptJ \geq 25$~\GeV, their skewness is in most cases better described by $R_c=1.0$, which, however, predicts larger mean values than measured.
This value also slightly reduces the deficit in the predicted mean \ptRel, but does not remove it.
None of the four values tested describes the mean and skewness of \zt and \zl and the mean \ptRel at the same time.

For charm produced via \Wtocs in \ttbar events, the measured precision is lower due to the smaller number of reconstructed events.  The measurements are consistent with predictions obtained with \POWHEGBOX and with \MGNLO, both interfaced to \PYTHIA[8] with the A14 tune.  The agreement with \POWHEGBOX interfaced to \HERWIG[7] is poor for $R=0.4$ particle jets.
A comparison of the fragmentation of $c$-jets produced in \Wplusc events to those
produced via \Wtocs decays in \ttbar events  shows that the measured fragmentation observables are compatible in the interval $25 \le \ptJ < 50$~\GeV.
In the highest \ptJ interval they are compatible for $R=0.4$ particle jets, while at larger $R$ the \Wtocs distributions appear to be affected by nearby jet activity.

These measurements complement those in $e^+e^-$ annihilation, in which the fragmentation variable is defined with respect to the beam energy. At a hadron collider, the fragmentation observables are defined with respect to jets. Measuring them for several jet radii and for both particle jets and \chjets probes the charm fragmentation together with the radiation around the $c$-quark.
They extend the jet transverse-momentum range of earlier LHC measurements of the momentum fraction carried by $c$-hadrons in jets up to 150~\GeV. They are also the first measurements of observables sensitive to the fragmentation of $c$-quarks produced in \Wplusc and \ttbar events.
Together with their covariance matrices, they can be used to tune the modelling of charm fragmentation in current and future MC generators, and thereby to improve the description of $c$-jets in LHC analyses.


%
%
%
%
%
\section*{Acknowledgements}
%

%

%
%

%
%

We thank CERN for the very successful operation of the LHC and its injectors, as well as the support staff at
CERN and at our institutions worldwide without whom ATLAS could not be operated efficiently.

The crucial computing support from all WLCG partners is acknowledged gratefully, in particular from CERN, the ATLAS Tier-1 facilities at TRIUMF/SFU (Canada), NDGF (Denmark, Norway, Sweden), CC-IN2P3 (France), KIT/GridKA (Germany), INFN-CNAF (Italy), NL-T1 (Netherlands), PIC (Spain), RAL (UK) and BNL (USA), the Tier-2 facilities worldwide and large non-WLCG resource providers. Major contributors of computing resources are listed in Ref.~\cite{ATL-SOFT-PUB-2026-001}.

We gratefully acknowledge the support of ANPCyT, Argentina; YerPhI, Armenia; ARC, Australia; BMWFW and FWF, Austria; ANAS, Azerbaijan; CNPq and FAPESP, Brazil; NSERC, NRC and CFI, Canada; CERN; ANID, Chile; CAS, MOST, NSFC and FRFCU, China; Minciencias, Colombia; MEYS CR, Czech Republic; DNRF and DNSRC, Denmark; IN2P3-CNRS and CEA-DRF/IRFU, France; SRNSFG, Georgia; BMFTR, HGF and MPG, Germany; GSRI, Greece; RGC and Hong Kong SAR, China; ICHEP and Academy of Sciences and Humanities, Israel; INFN, Italy; MEXT and JSPS, Japan; CNRST, Morocco; NWO, Netherlands; RCN, Norway; MNiSW, Poland; FCT, Portugal; MNE/IFA, Romania; MSTDI, Serbia; MSSR, Slovakia; ARIS and MVZI, Slovenia; DSI/NRF, South Africa; MICIU/AEI, Spain; SRC and Wallenberg Foundation, Sweden; SERI, SNSF and Cantons of Bern and Geneva, Switzerland; NSTC, Taipei; TENMAK, T\"urkiye; STFC/UKRI, United Kingdom; DOE and NSF, United States of America.

Individual groups and members have received support from BCKDF, CANARIE, CRC and DRAC, Canada; CERN-CZ and PRIMUS, Czech Republic; COST, ERC, ERDF, Horizon 2020 and Marie Sk{\l}odowska-Curie Actions, European Union; Investissements d'Avenir Labex, Investissements d'Avenir Idex and ANR, France; DFG and AvH Foundation, Germany; Herakleitos, Thales and Aristeia programmes co-financed by EU-ESF and the Greek NSRF, Greece; BSF-NSF and MINERVA, Israel; NCN and NAWA, Poland; La Caixa Banking Foundation, CERCA and AGAUR programs from Generalitat de Catalunya and PROMETEO and GenT Programmes Generalitat Valenciana, Spain; G\"{o}ran Gustafssons Stiftelse, Sweden; The Royal Society and Leverhulme Trust, United Kingdom; Eric and Wendy Schmidt Fund for Strategic Innovation, United States of America.

In addition, individual members wish to acknowledge support from Chile: Agencia Nacional de Investigaci\'on y Desarrollo (ECOS 250025, FONDECYT 1230812, FONDECYT 1230987, FONDECYT 1240721, FONDECYT 1240864, FONDECYT 3240661); China: Fundamental Research Funds for the Central Universities (010-63263105), Chinese Ministry of Science and Technology (MOST-2023YFA1605700), National Natural Science Foundation of China (NSFC-W2543003, NSFC-W2543005); Czech Republic: Czech Science Foundation (GACR - 24-11373S), Ministry of Education Youth and Sports (ERC-CZ-LL2327, FORTE CZ.02.01.01/00/22\_008/0004632); EU: H2020 European Research Council (ERC - 101002463); European Union: European Research Council (BARD No. 101116429, ERC - 101219398, ERC 101089007), European Regional Development Fund (HE COFUND GA No.101081355, ERDF), Marie Sklodowska-Curie Actions (GAP-101168829); France: Agence Nationale de la Recherche (ANR-22-EDIR-0002, ANR-24-CE31-0504-01); China: Research Grants Council (GRF); Italy: Istituto Nazionale di Fisica Nucleare (LHC-MIUR - 28003/2025), Ministero dell'Università e della Ricerca (SOE2024\_0000023); Japan: Japan Society for the Promotion of Science (JSPS KAKENHI  JP25H0063, JSPS KAKENHI JP22H04944, JSPS KAKENHI JP24K23939, JSPS KAKENHI JP24KK0251, JSPS KAKENHI JP25H00650, JSPS KAKENHI JP25H01291, JSPS KAKENHI JP25K01011, JSPS KAKENHI JP25K01023, JSPS KAKENHI JP25KK0047); Poland: Polish National Agency for Academic Exchange (BPN/ULM/2025/1/00241/DEC/I), Polish National Science Centre (NCN OPUS 2023/51/B/ST2/02507, NCN OPUS nr 2022/47/B/ST2/03059, UMO-2019/34/E/ST2/00393, UMO-2021/42/E/ST2/00350, UMO-2022/47/O/ST2/00148, UMO-2023/49/B/ST2/04085, UMO-2023/51/B/ST2/00920, UMO-2024/53/N/ST2/00869); Spain: Agència de Gestió d'Ajuts Universitaris i de Recerca. (AGAUR - 2023 BP 00141), Ministry of Science and Innovation (RYC2019-028510-I, RYC2020-030254-I, RYC2021-031273-I, RYC2022-038164-I); Sweden: Carl Trygger Foundation (CTS 22:2312), Swedish Research Council (VR 2021-03651, VR 2022-03845, VR 2022-04683, VR 2023-03403, VR 2023-04654, VR 2024-05311, VR 2024-05451, VR 2025-05940), Knut and Alice Wallenberg Foundation (KAW 2023.0366); United Kingdom: Royal Society (NIF-R1-231091); United States of America: U.S. Department of Energy (ECA DE-AC02-76SF00515), John Templeton Foundation (John Templeton Foundation 63206), Neubauer Family Foundation.

%
%


%
%
%
\atlasdatapolicy{hepdatatext=true, hepdataexist=true, athenatext=true}
\printatlasdatapolicy

\clearpage
\appendix
\part*{Appendix}
\addcontentsline{toc}{part}{Appendix}
%

%

\section{Breakdown of uncertainties in the fragmentation observables}
\label{app:systematics}

This appendix gives the breakdown of the uncertainty in the measured
\emph{normalised} particle-level cross sections
$\frac{1}{\sigma}\frac{d\sigma}{d\zt}$, $\frac{1}{\sigma}\frac{d\sigma}{d\zl}$
and $\frac{1}{\sigma}\frac{d\sigma}{d\ptRel}$ into the individual contributions
described in \Sect{\ref{section:prop_uncert}}.  Every contribution is propagated
through the same per-\ptJ-interval normalisation that is applied to the measured
cross sections, so the total shown in the figures is the uncertainty band of the
results in \Sect{\ref{sec:results}} and the individual curves add in quadrature
to that total.  The labels used in the figures correspond to the contributions
of \Sect{\ref{sec:unfolding}} as follows:

\begin{itemize}
\item \enquote{Data + MC stat.}: statistical uncertainty in the
background-subtracted data, including the MC statistical uncertainty of the
subtracted backgrounds;
\item \enquote{Resp.\ matrix stat.}: statistical uncertainty in the response
matrix;
\item \enquote{Mass-fit params.}: uncertainty propagated from the nuisance
parameters of the profile likelihood fit, which include the jet energy scale
and resolution uncertainties;
\item \enquote{Signal QCD scale}: QCD scale uncertainty in the baseline signal
MC sample used to build the response matrix;
\item \enquote{Alt.\ MC response}: difference in the response between the baseline
and the alternative MC samples;
\item \enquote{Prior non-closure}: non-closure associated with the choice of
particle-level prior;
\item \enquote{JAR}: jet angular resolution uncertainty,
evaluated for particle jets only.
\end{itemize}

In every panel the thin lines show the contributions listed above and the shaded band is the total
uncertainty corresponding to their sum in quadrature.
The horizontal axis has one block per \ptJ interval, labelled below the axis. Within a block the
fragmentation observable runs on the binning of the cross-section figures, from 0 to 1 for \zt
and \zl and from 0 to the upper edge of the last measured bin for \ptRel, so that each block can
be compared bin by bin with the corresponding cross-section panel. Bins that are not measured
are left empty, and \ptJ intervals without measured bins (the two lowest intervals for $R=0.4$
particle jets and in the $\geq 2$-tag region) are not shown.

\begin{figure}[tbph]
\centering
\includegraphics[width=0.46\textwidth]{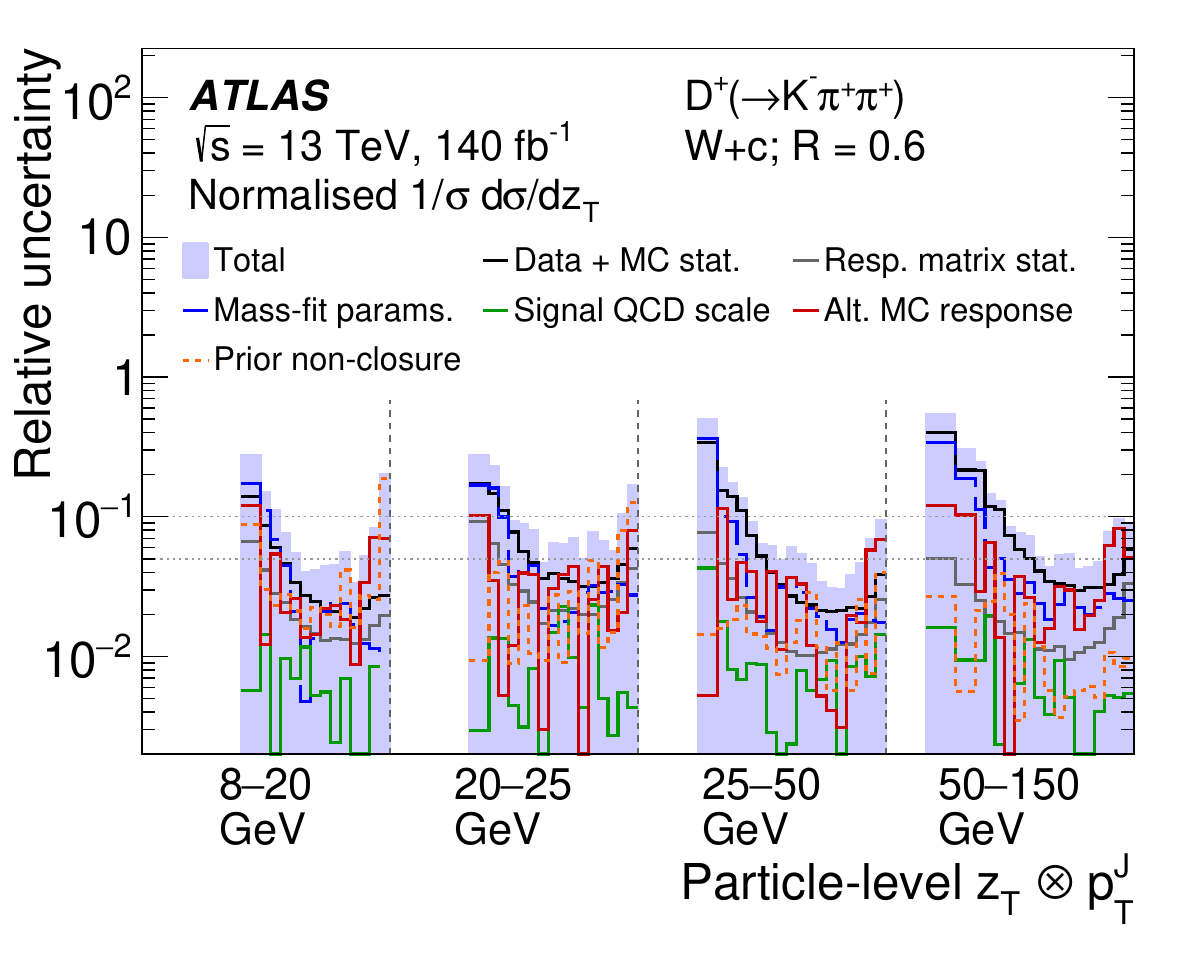}
\includegraphics[width=0.46\textwidth]{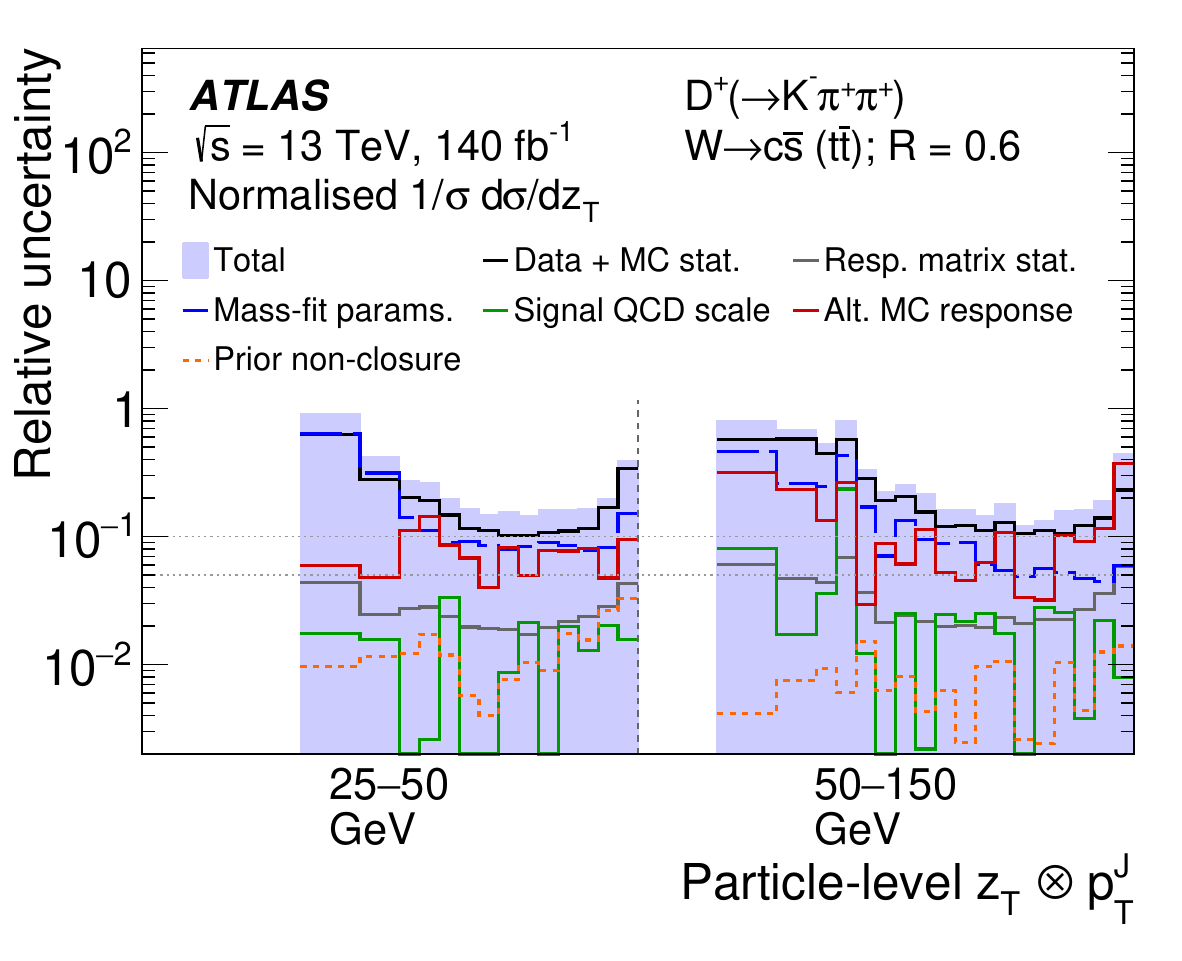}
\\
\includegraphics[width=0.46\textwidth]{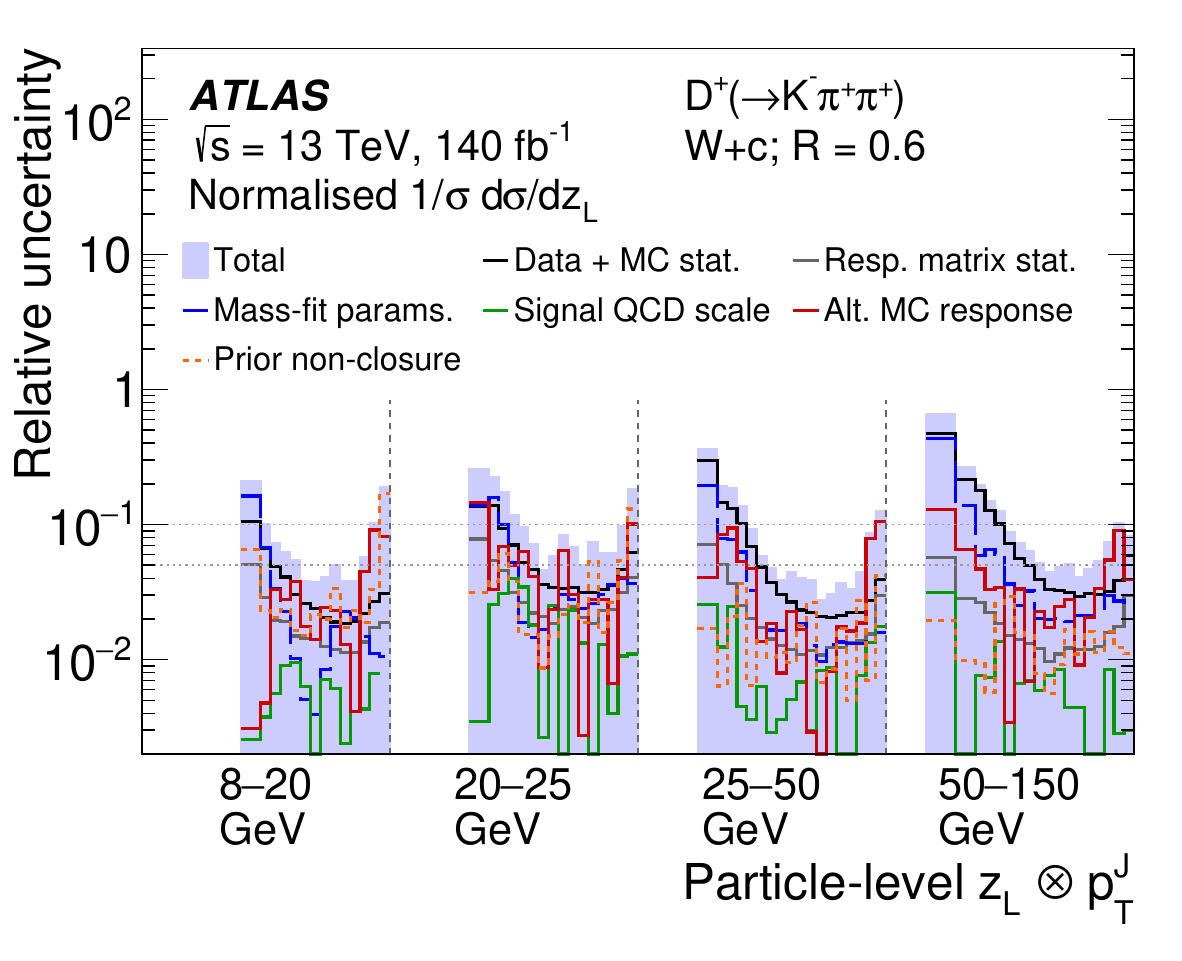}
\includegraphics[width=0.46\textwidth]{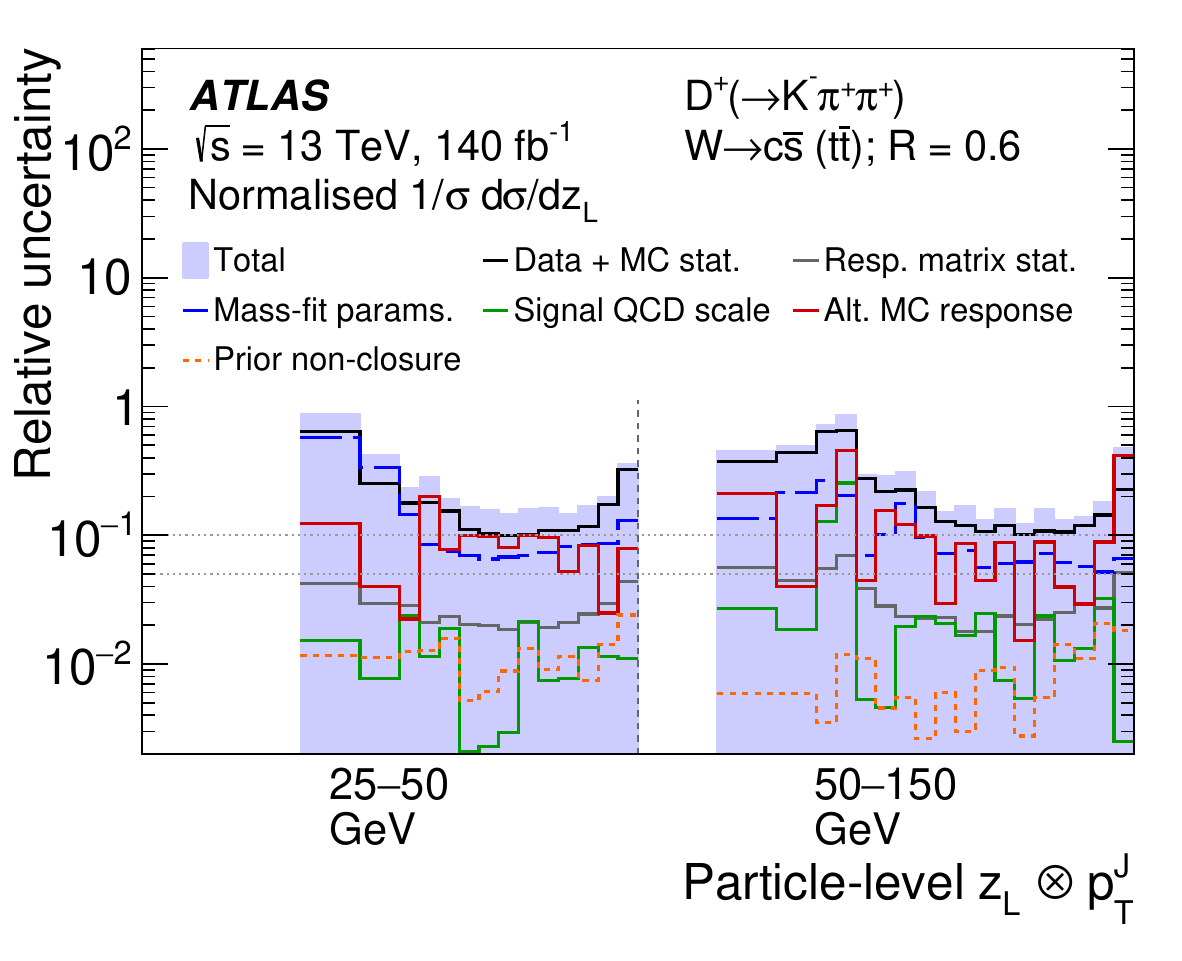}
\\
\includegraphics[width=0.46\textwidth]{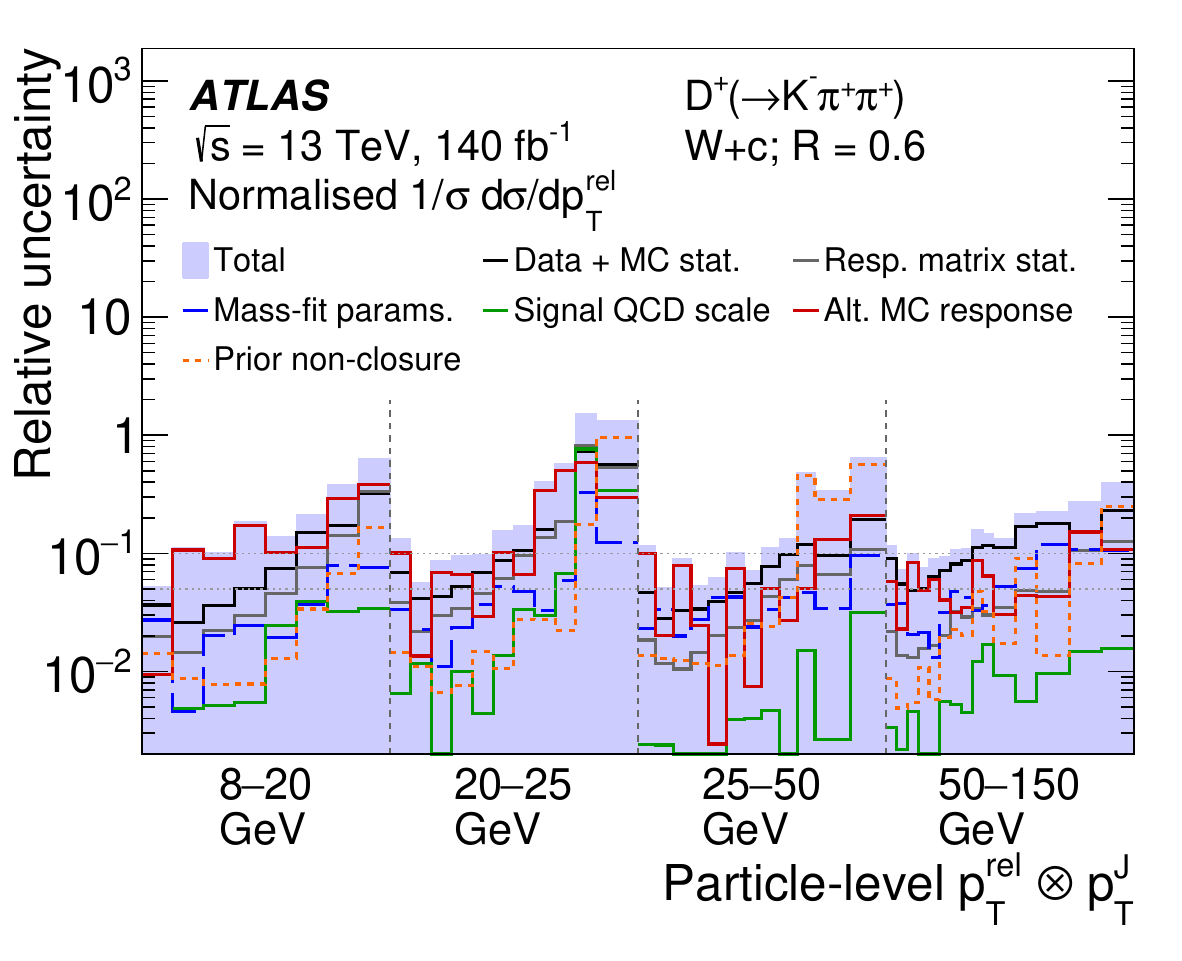}
\includegraphics[width=0.46\textwidth]{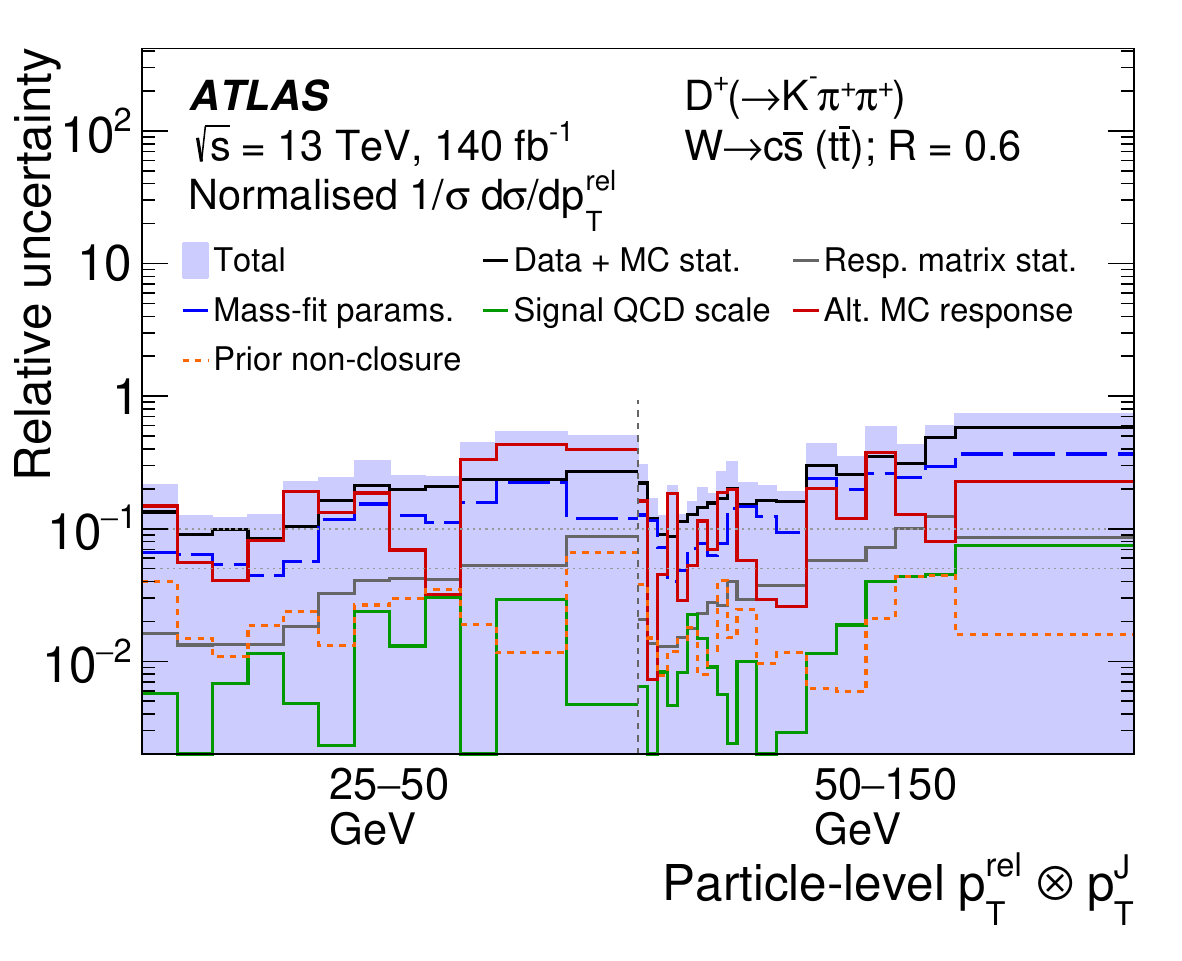}
\\
\caption{
Relative uncertainty in the normalised particle-level cross sections in the
\Dplus channel with $R=0.6$ \chjets, for \zt (top), \zl (middle) and \ptRel (bottom), in \Wplusc events
(0-tag, left) and in \Wtocs decays in \ttbar events ($\geq 2$-tag, right).
The thin lines show the contributions of the individual sources of uncertainty and the shaded band is the total uncertainty corresponding to their sum in quadrature.
The horizontal axis has one block per measured \ptJ interval, labelled below the axis.
Within each block the observable is shown in the bins of the measured cross section:
\zt and \zl from 0 to 1, and \ptRel from 0 to the upper edge of the last measured bin, which is
2.4, 3.6, 4.2 and 6.9~\GeV in the four \ptJ intervals for \Wplusc events and 4.2 and 15.0~\GeV in the two
intervals for \ttbar events. Bins that are not measured are left empty.
}
\label{app:systematics:dplus_r6}
\end{figure}

\begin{figure}[tbph]
\centering
\includegraphics[width=0.46\textwidth]{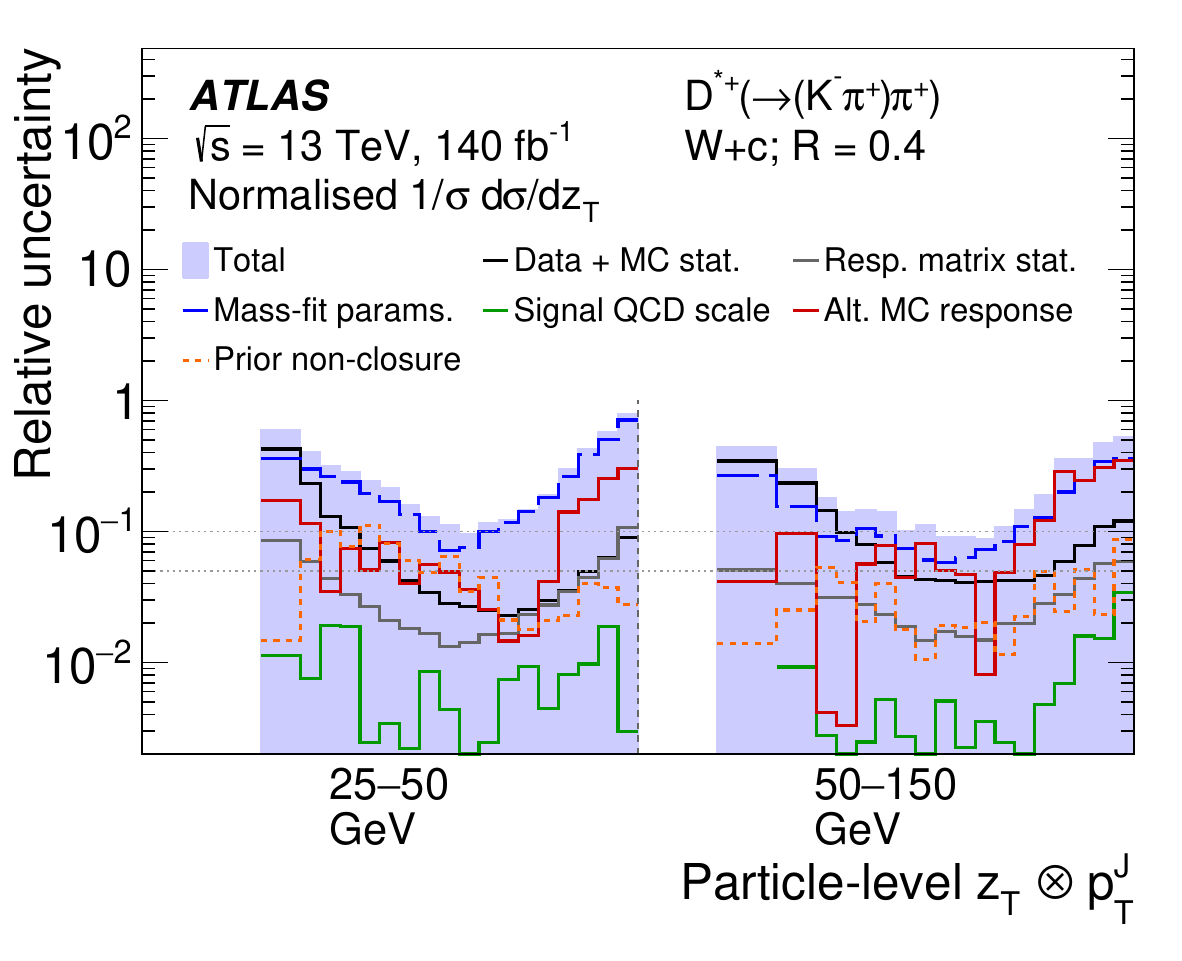}
\includegraphics[width=0.46\textwidth]{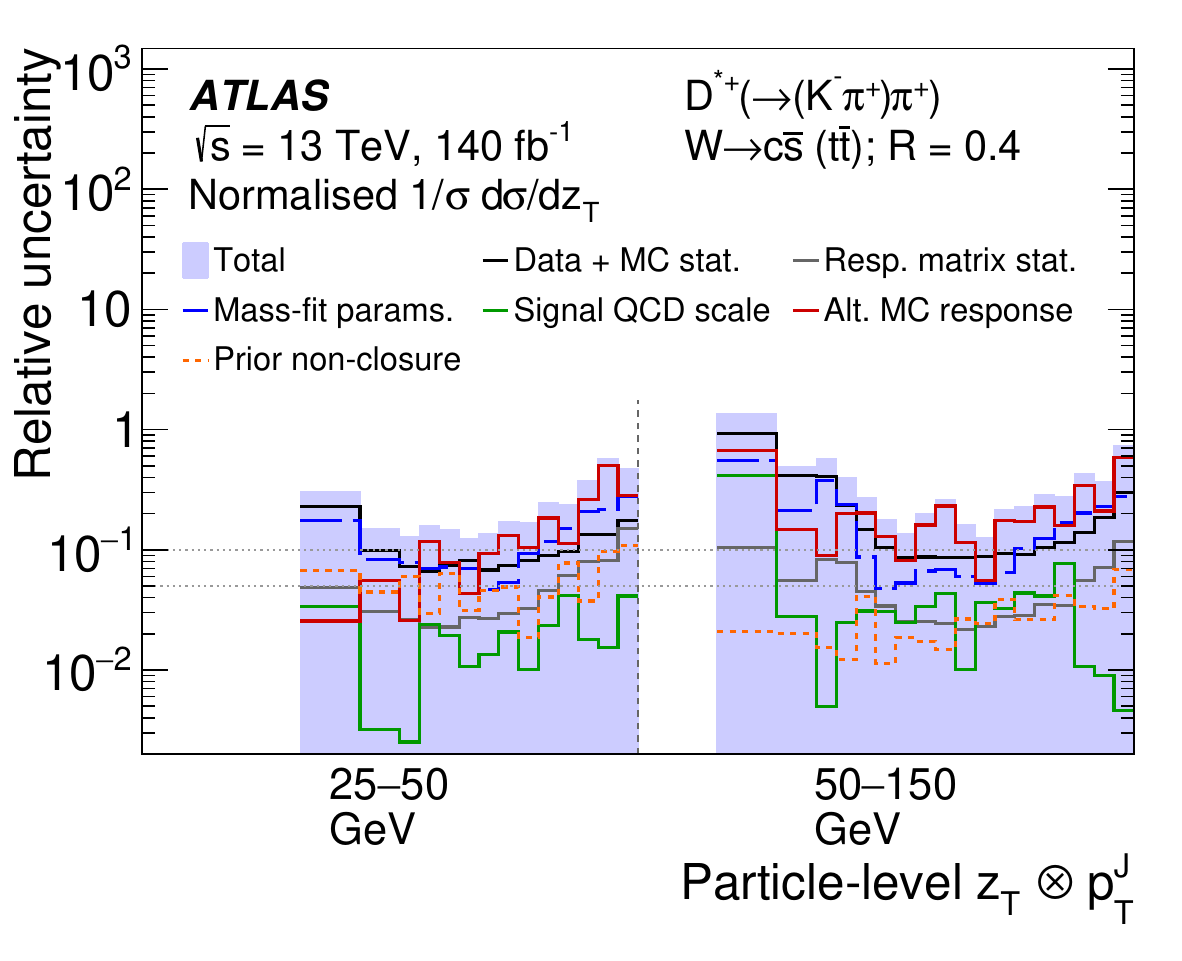}
\\
\includegraphics[width=0.46\textwidth]{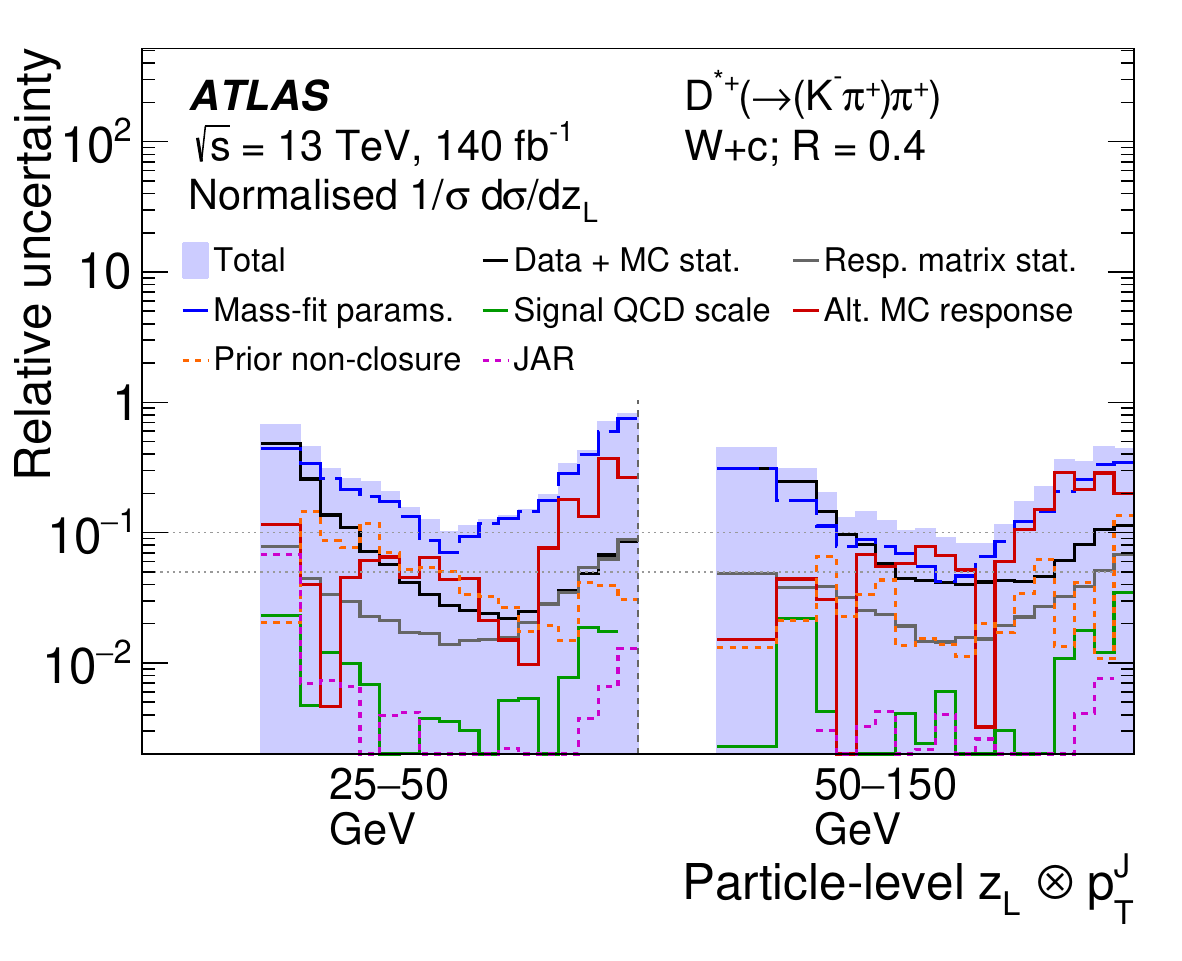}
\includegraphics[width=0.46\textwidth]{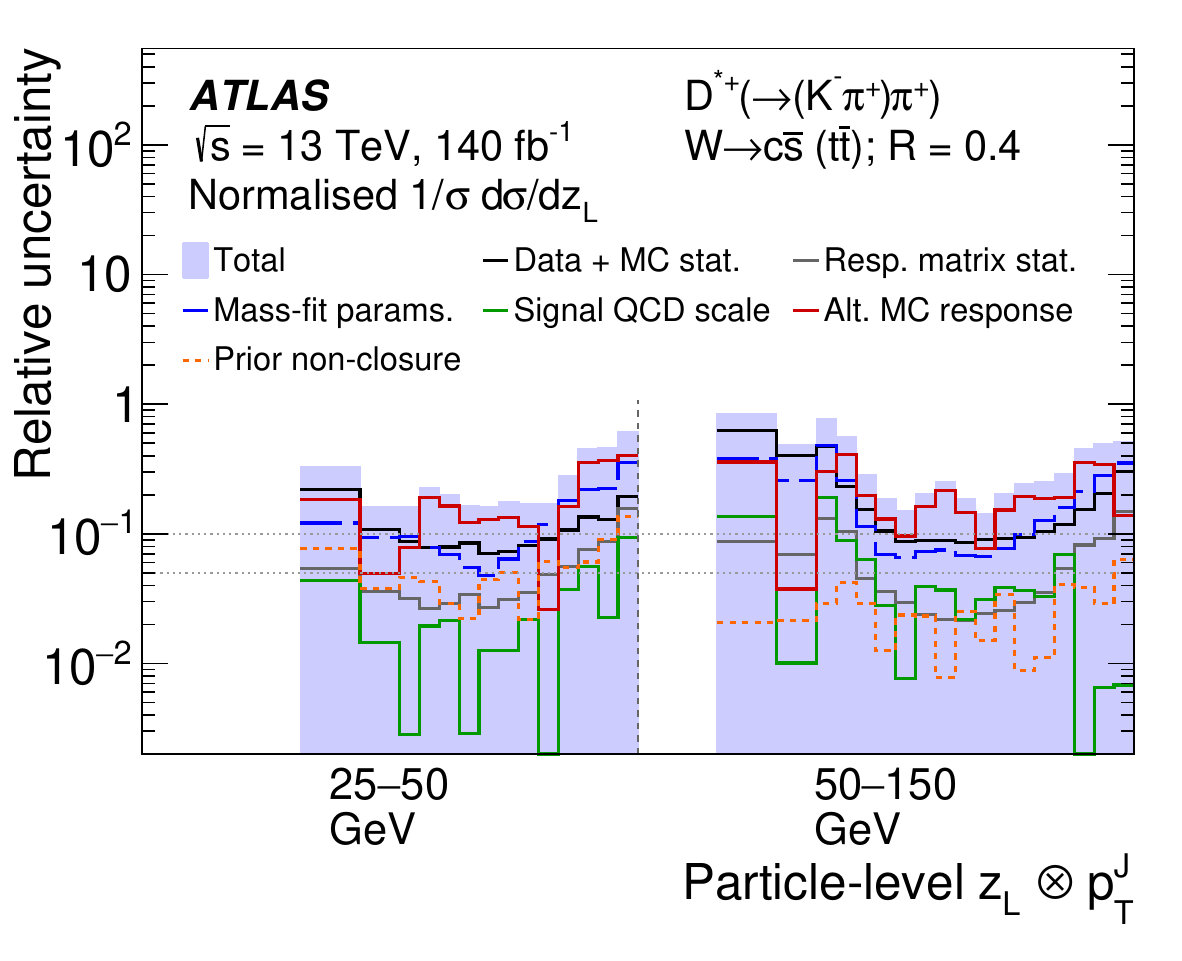}
\\
\includegraphics[width=0.46\textwidth]{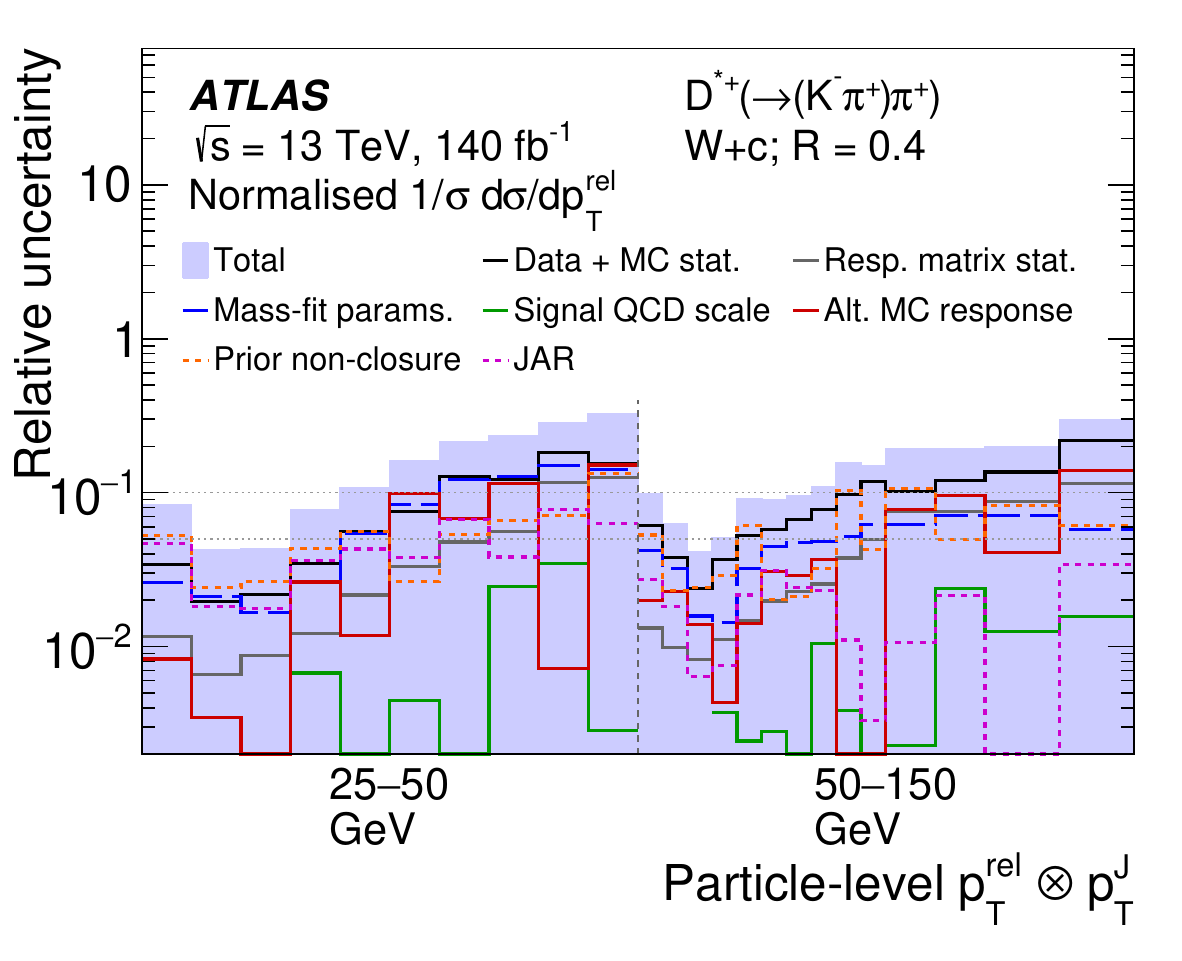}
\includegraphics[width=0.46\textwidth]{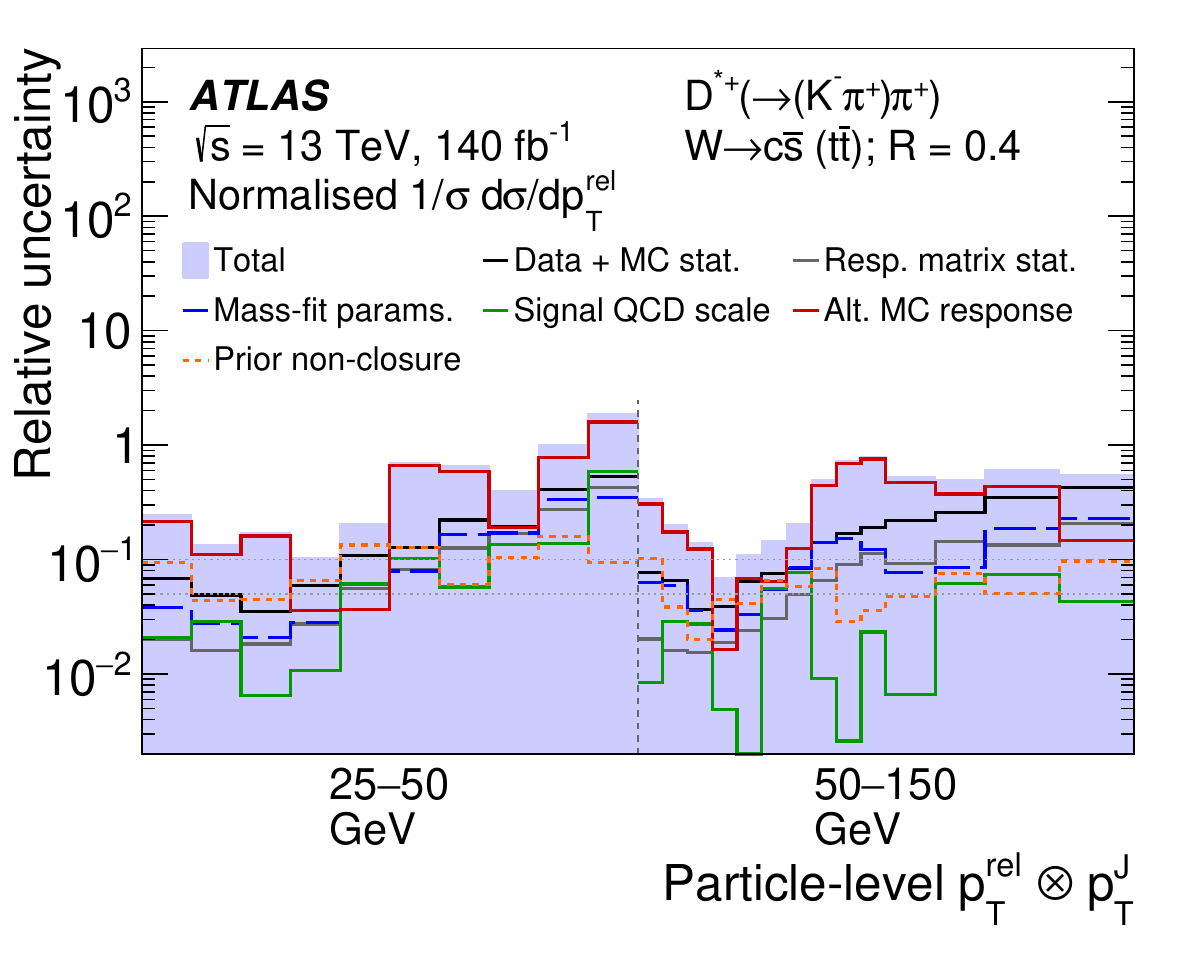}
\\
\caption{
Relative uncertainty in the normalised particle-level cross sections in the
\DstarPlus channel with $R=0.4$ particle jets, for \zt (top), \zl (middle) and \ptRel (bottom), in \Wplusc events
(0-tag, left) and in \Wtocs decays in \ttbar events ($\geq 2$-tag, right).
The thin lines show the contributions of the individual sources of uncertainty and the shaded band is the total uncertainty corresponding to their sum in quadrature.
The horizontal axis has one block per measured \ptJ interval, labelled below the axis.
Within each block the observable is shown in the bins of the measured cross section:
\zt and \zl from 0 to 1, and \ptRel from 0 to the upper edge of the last measured bin, which is
3.0 and 6.0~\GeV in the two \ptJ intervals for \Wplusc events and 3.0 and 6.0~\GeV in the two
intervals for \ttbar events. Bins that are not measured are left empty.
}
\label{app:systematics:dstar_pflow}
\end{figure}

\Figrange{\ref{app:systematics:dplus_r6}}{\ref{app:systematics:dstar_pflow}} show the breakdown
for both \Dmeson decay channels, all four jet collections, all three
fragmentation observables and both tag regions, except the four \zt cases already shown in
\Fig{\ref{fig:unfolding:sys_breakdown_examples}} (\Dplus, $R=0.4$ particle jets and $R=1.0$ \chjets).

\begin{figure}[tbph]
\centering
\includegraphics[width=0.46\textwidth]{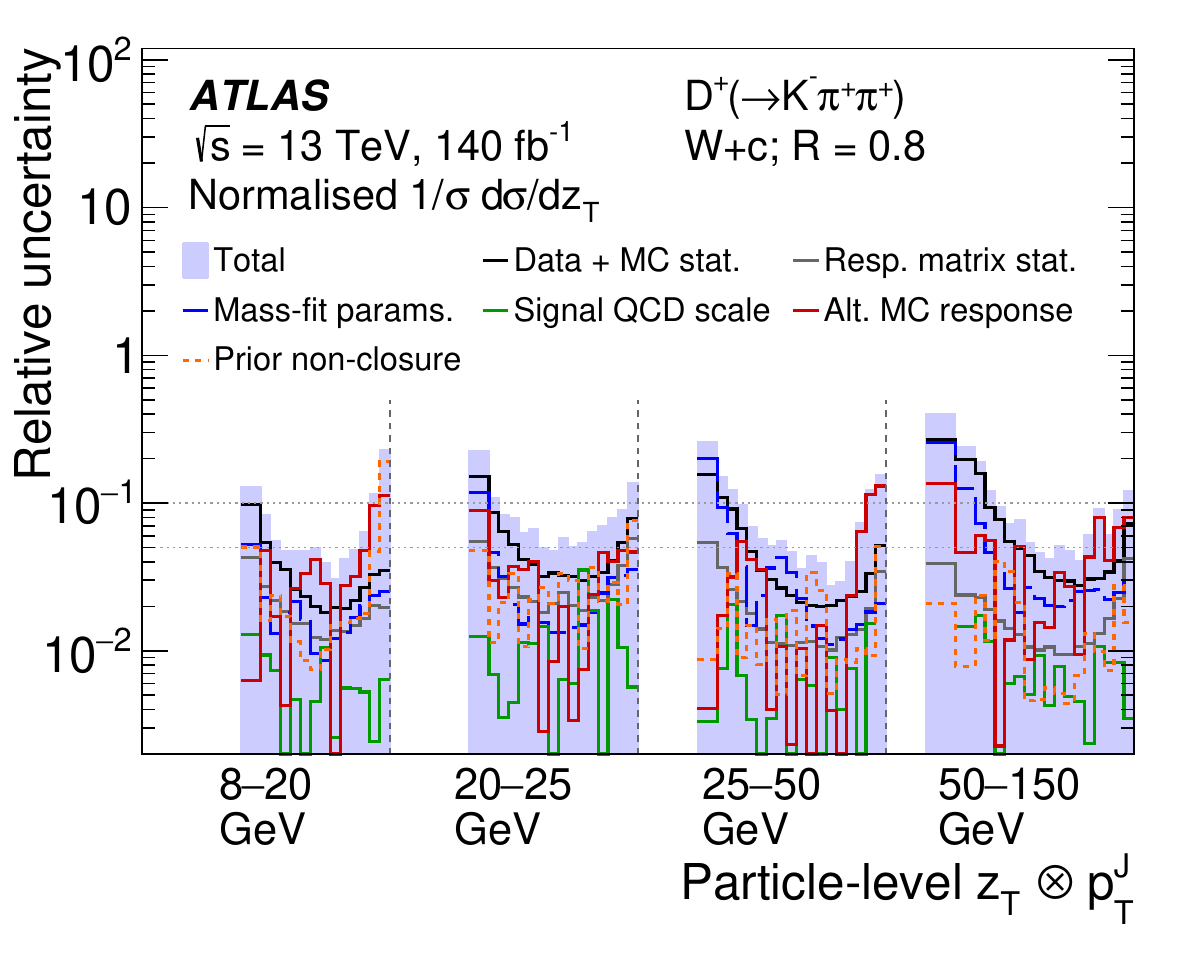}
\includegraphics[width=0.46\textwidth]{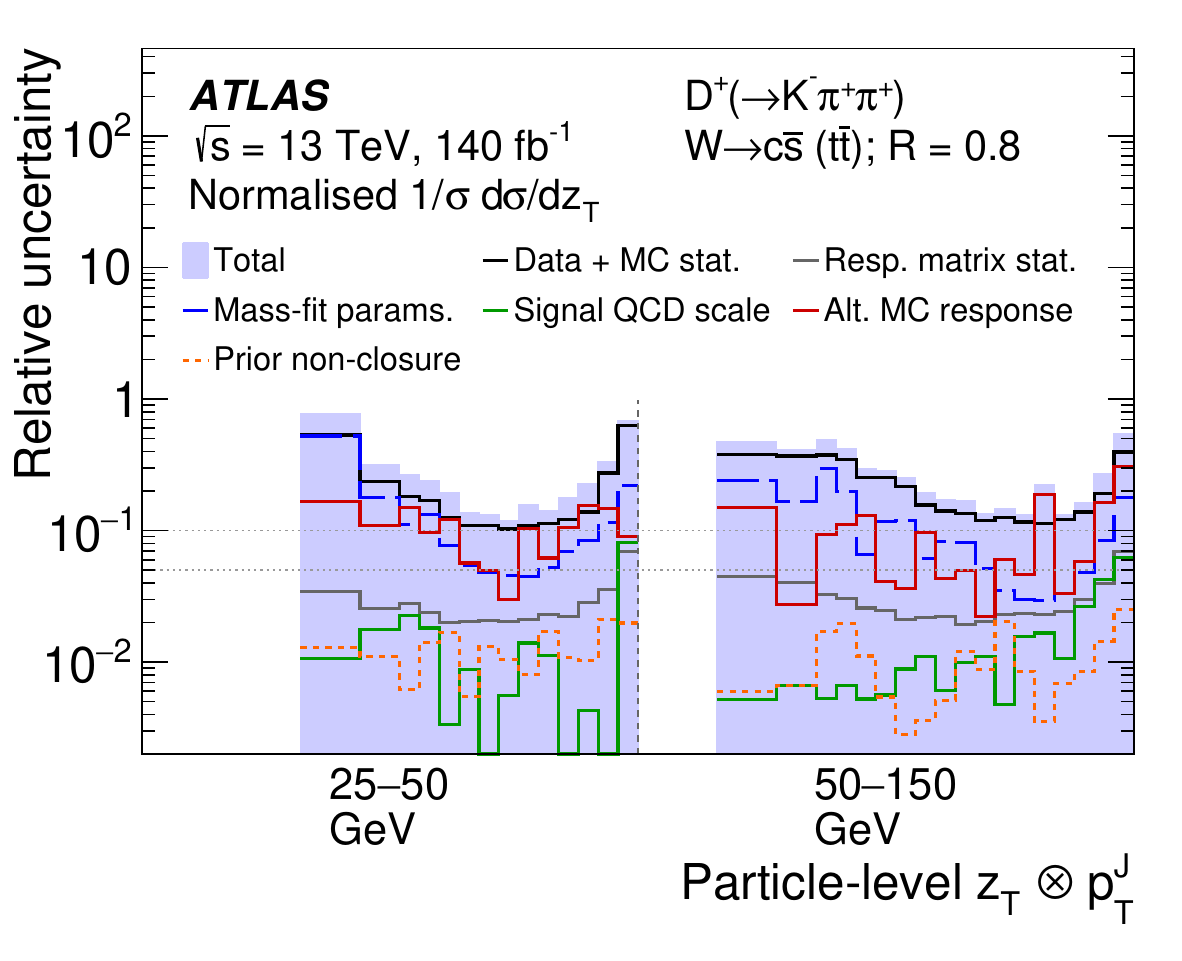}
\\
\includegraphics[width=0.46\textwidth]{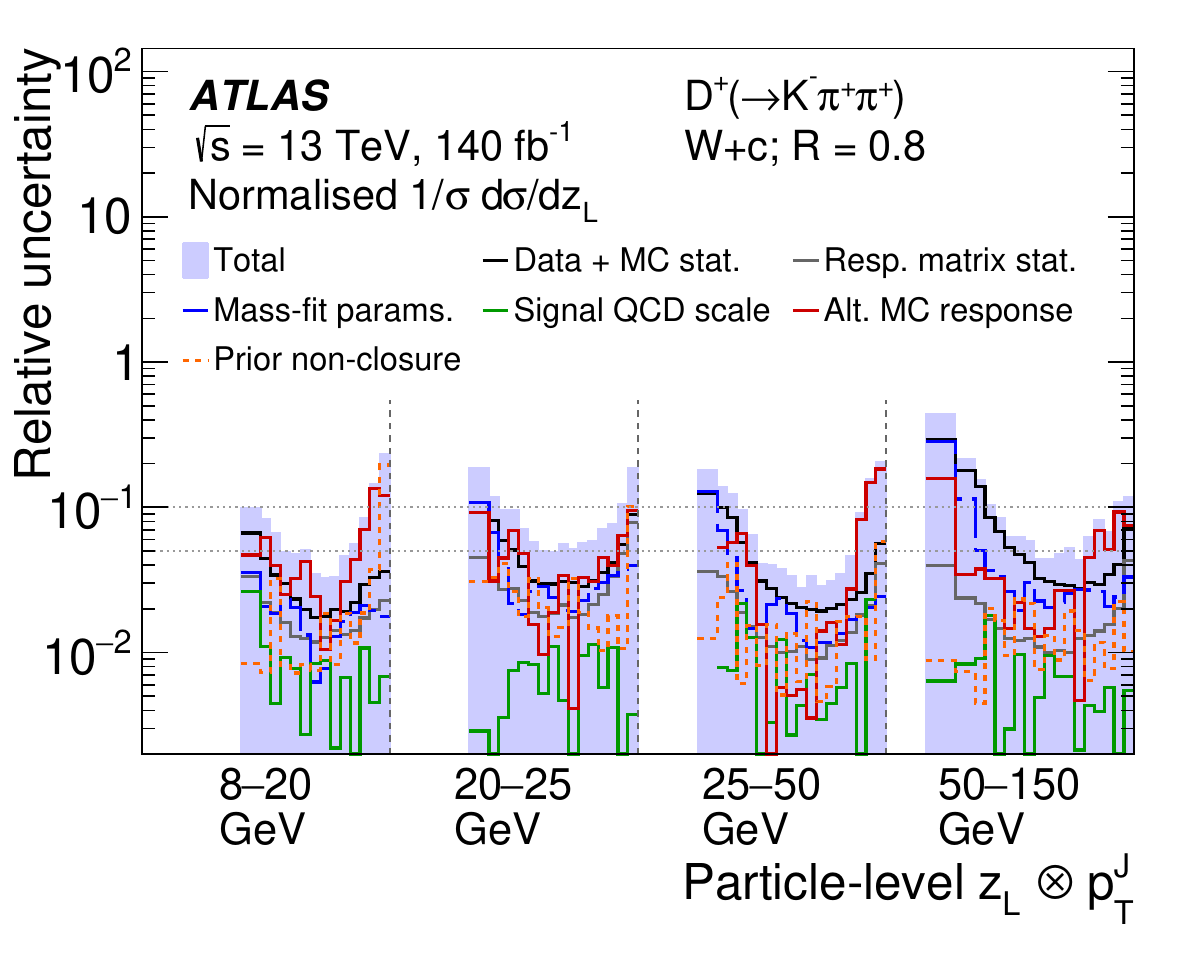}
\includegraphics[width=0.46\textwidth]{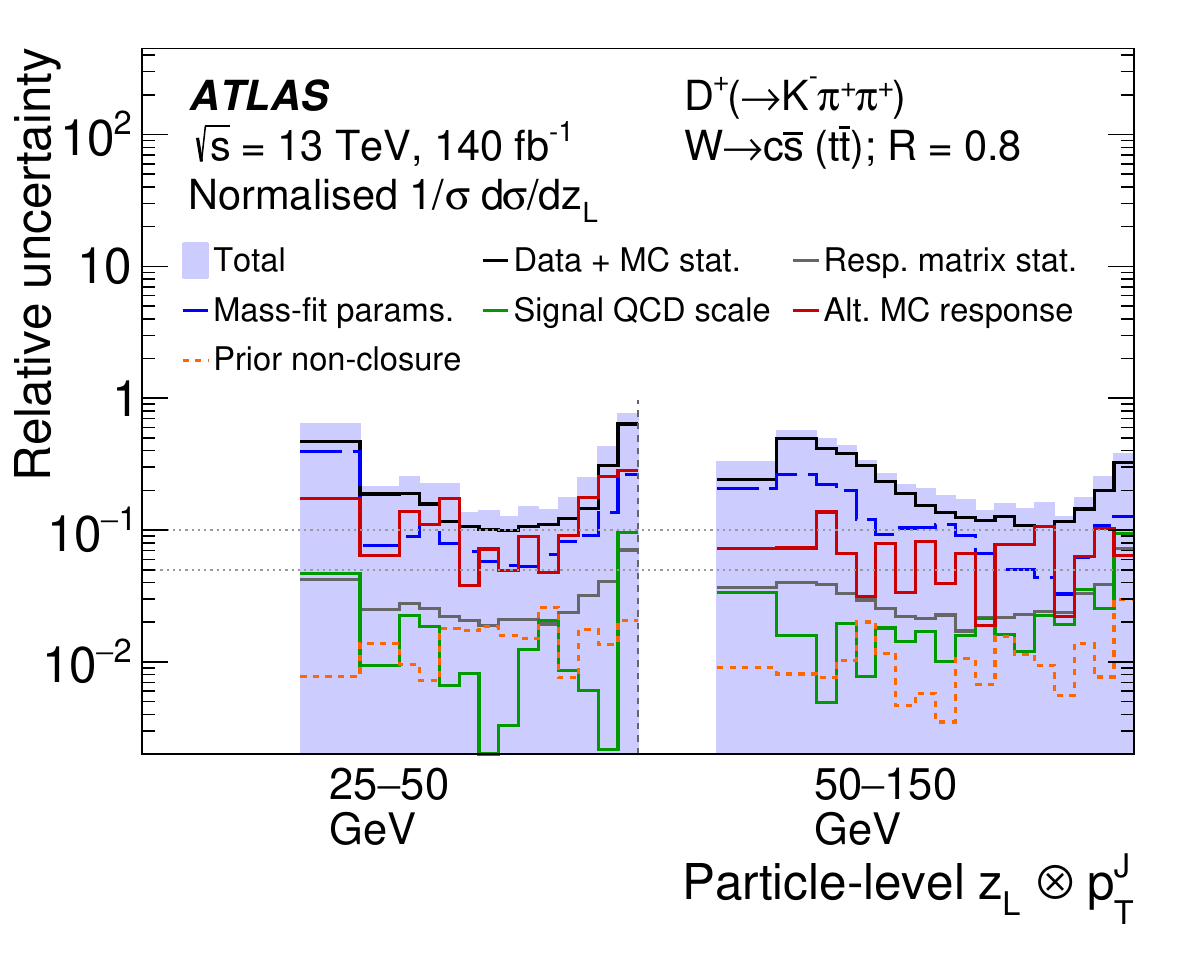}
\\
\includegraphics[width=0.46\textwidth]{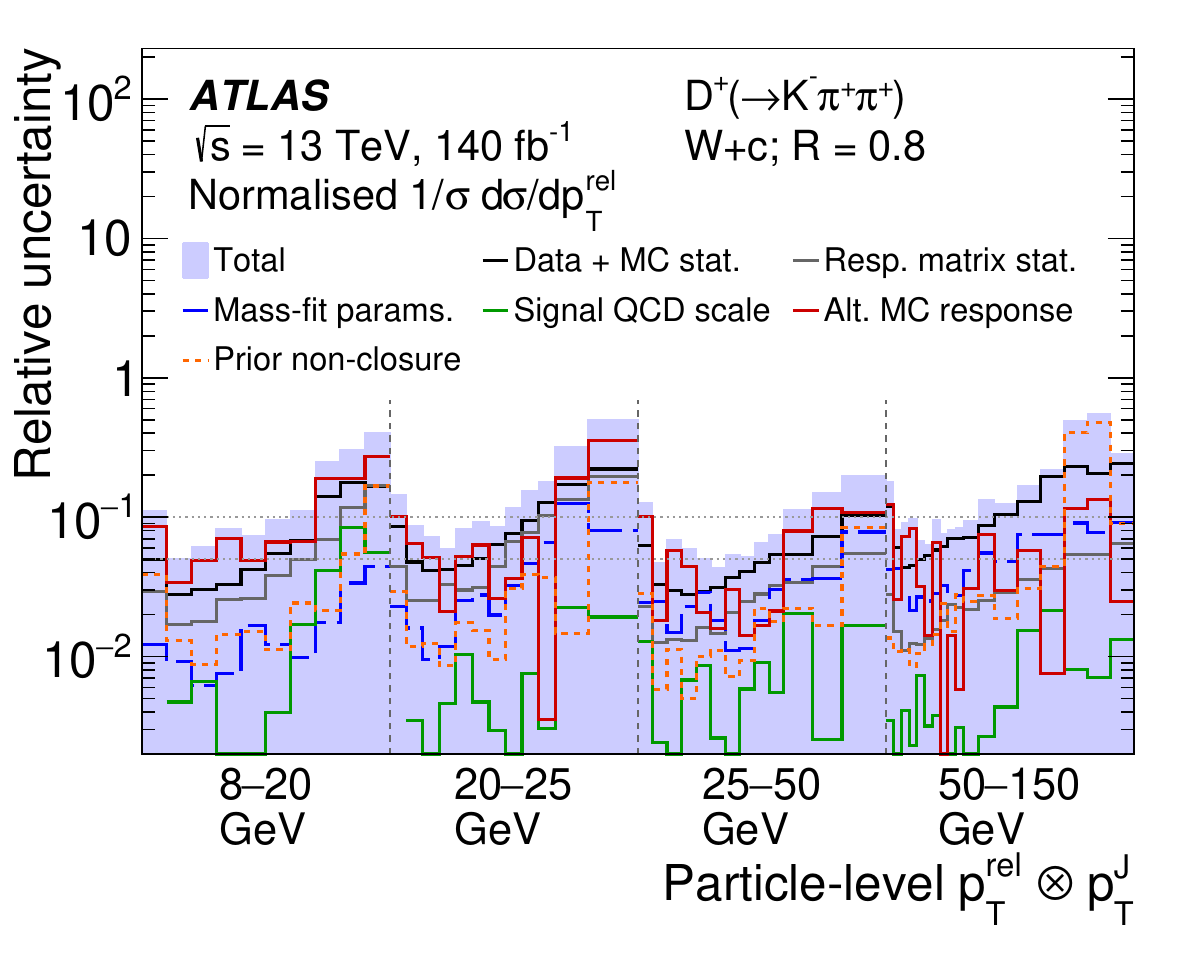}
\includegraphics[width=0.46\textwidth]{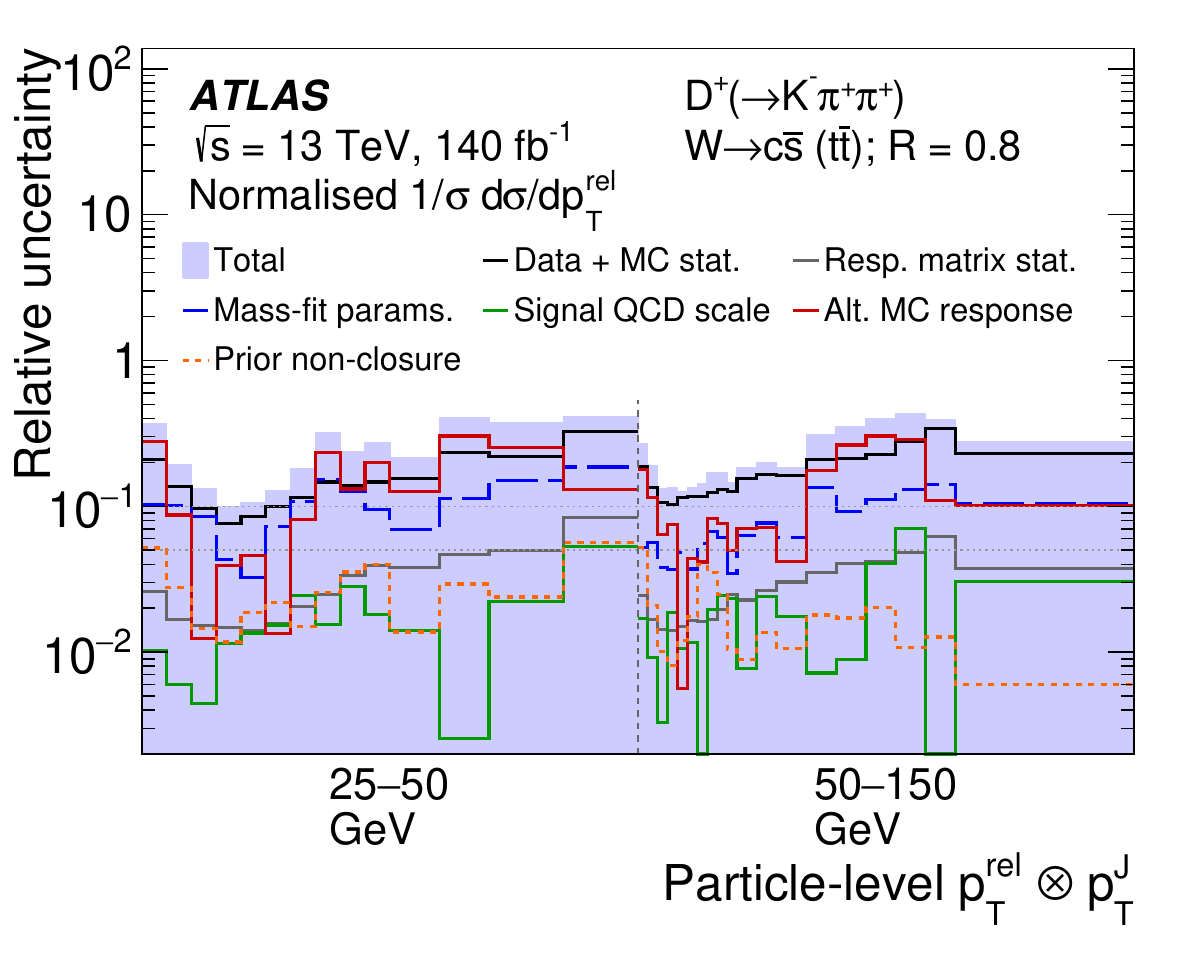}
\\
\caption{
Relative uncertainty in the normalised particle-level cross sections in the
\Dplus channel with $R=0.8$ \chjets, for \zt (top), \zl (middle) and \ptRel (bottom), in \Wplusc events
(0-tag, left) and in \Wtocs decays in \ttbar events ($\geq 2$-tag, right).
The thin lines show the contributions of the individual sources of uncertainty and the shaded band is the total uncertainty corresponding to their sum in quadrature.
The horizontal axis has one block per measured \ptJ interval, labelled below the axis.
Within each block the observable is shown in the bins of the measured cross section:
\zt and \zl from 0 to 1, and \ptRel from 0 to the upper edge of the last measured bin, which is
3.0, 4.5, 5.1 and 9.6~\GeV in the four \ptJ intervals for \Wplusc events and 6.0 and 15.0~\GeV in the two
intervals for \ttbar events. Bins that are not measured are left empty.
}
\end{figure}

\begin{figure}[tbph]
\centering
\includegraphics[width=0.46\textwidth]{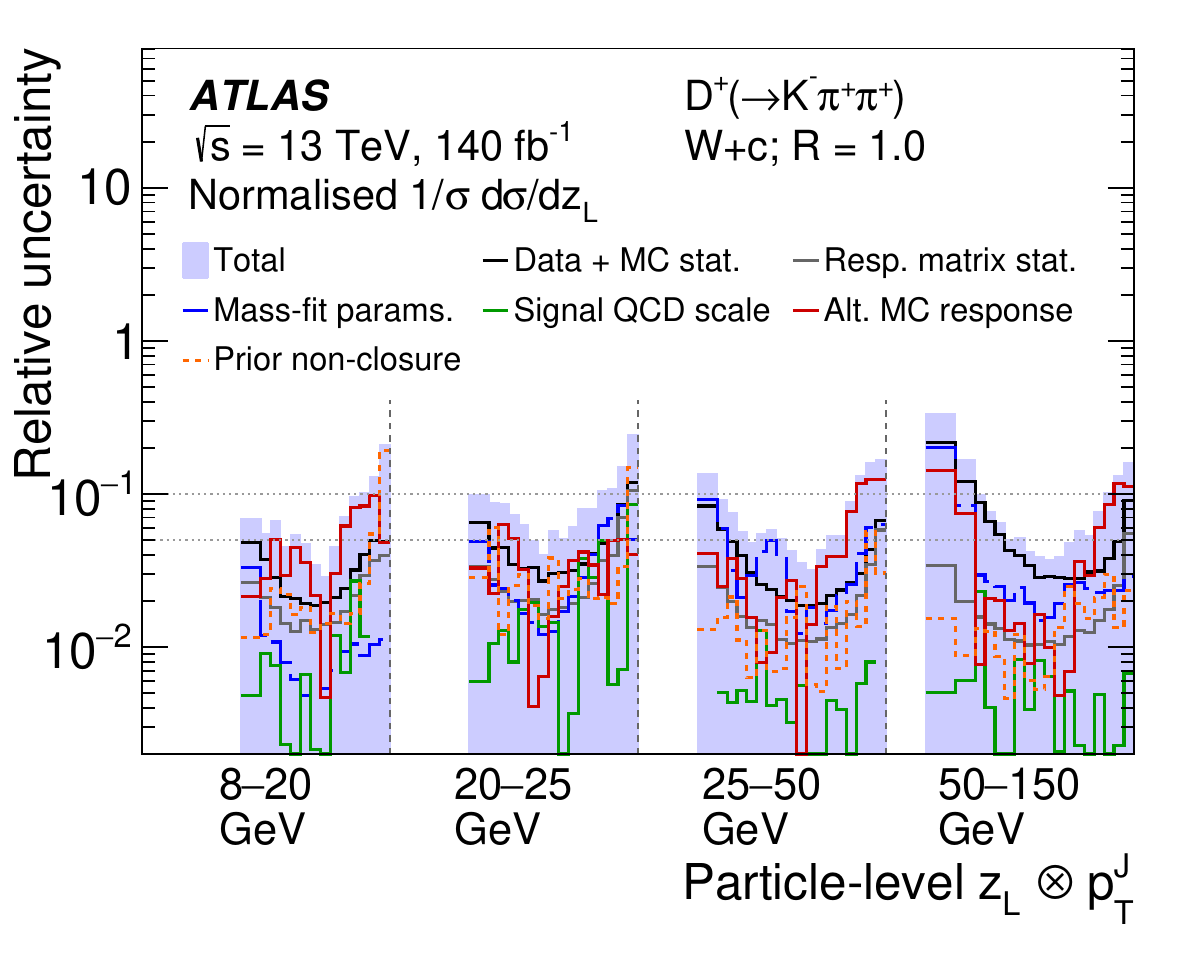}
\includegraphics[width=0.46\textwidth]{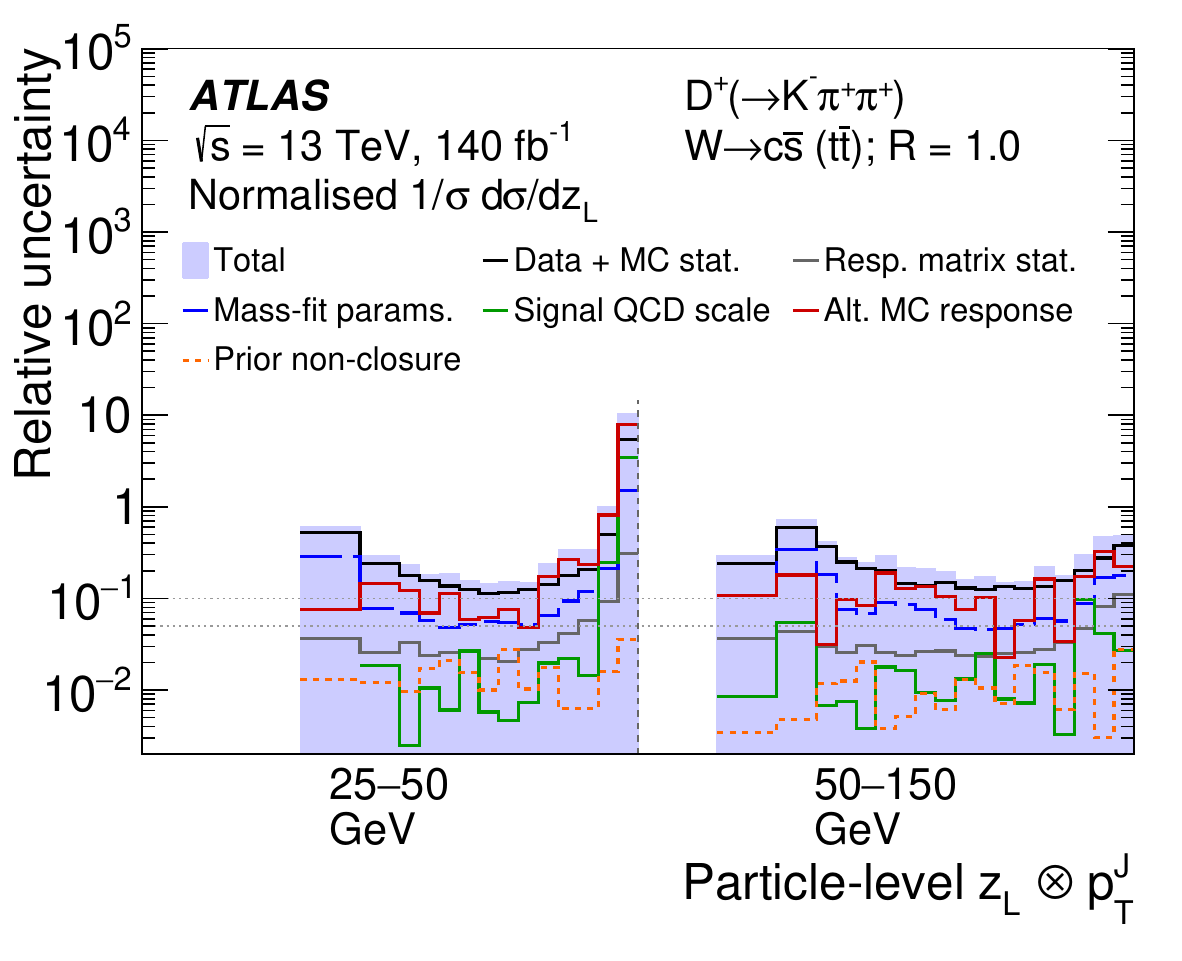}
\\
\includegraphics[width=0.46\textwidth]{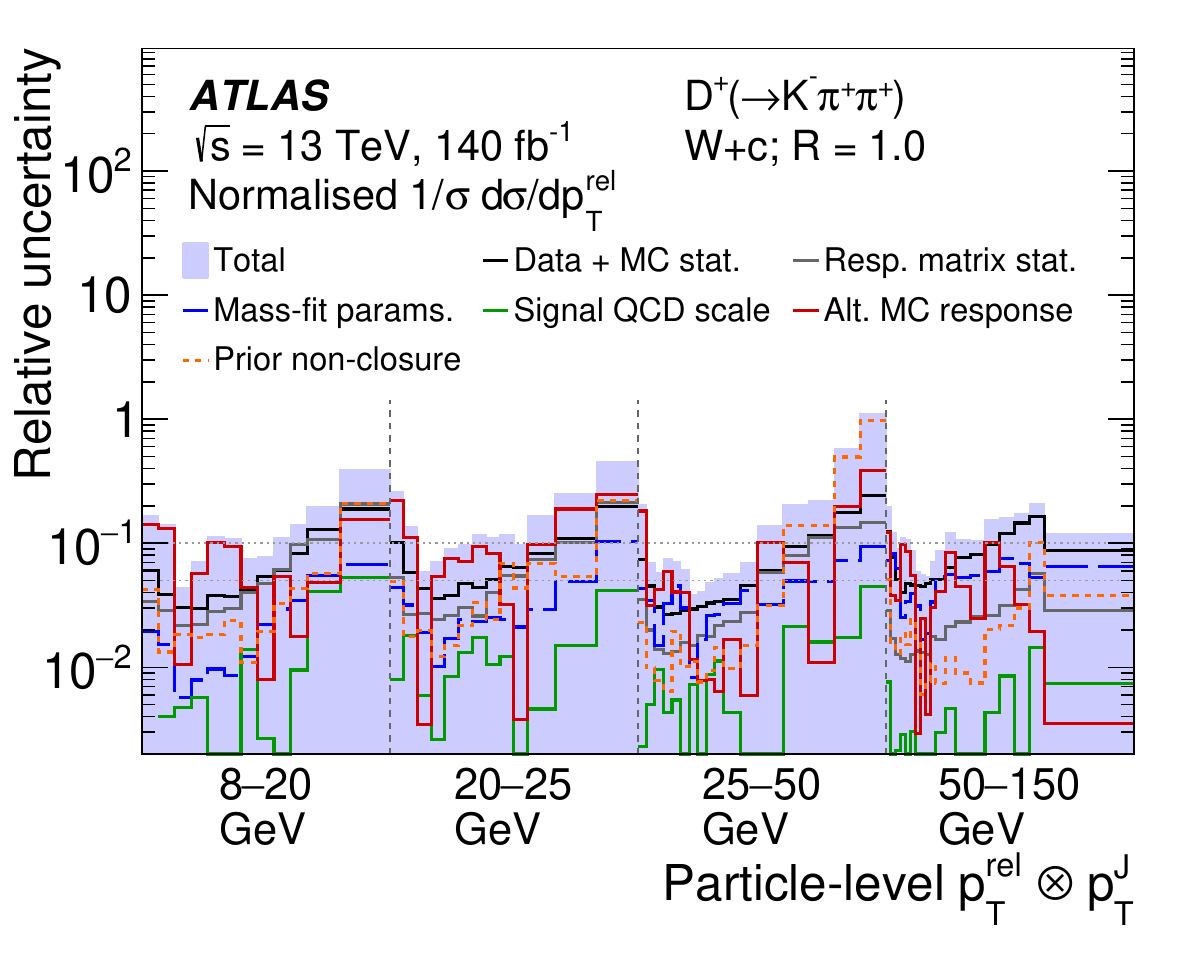}
\includegraphics[width=0.46\textwidth]{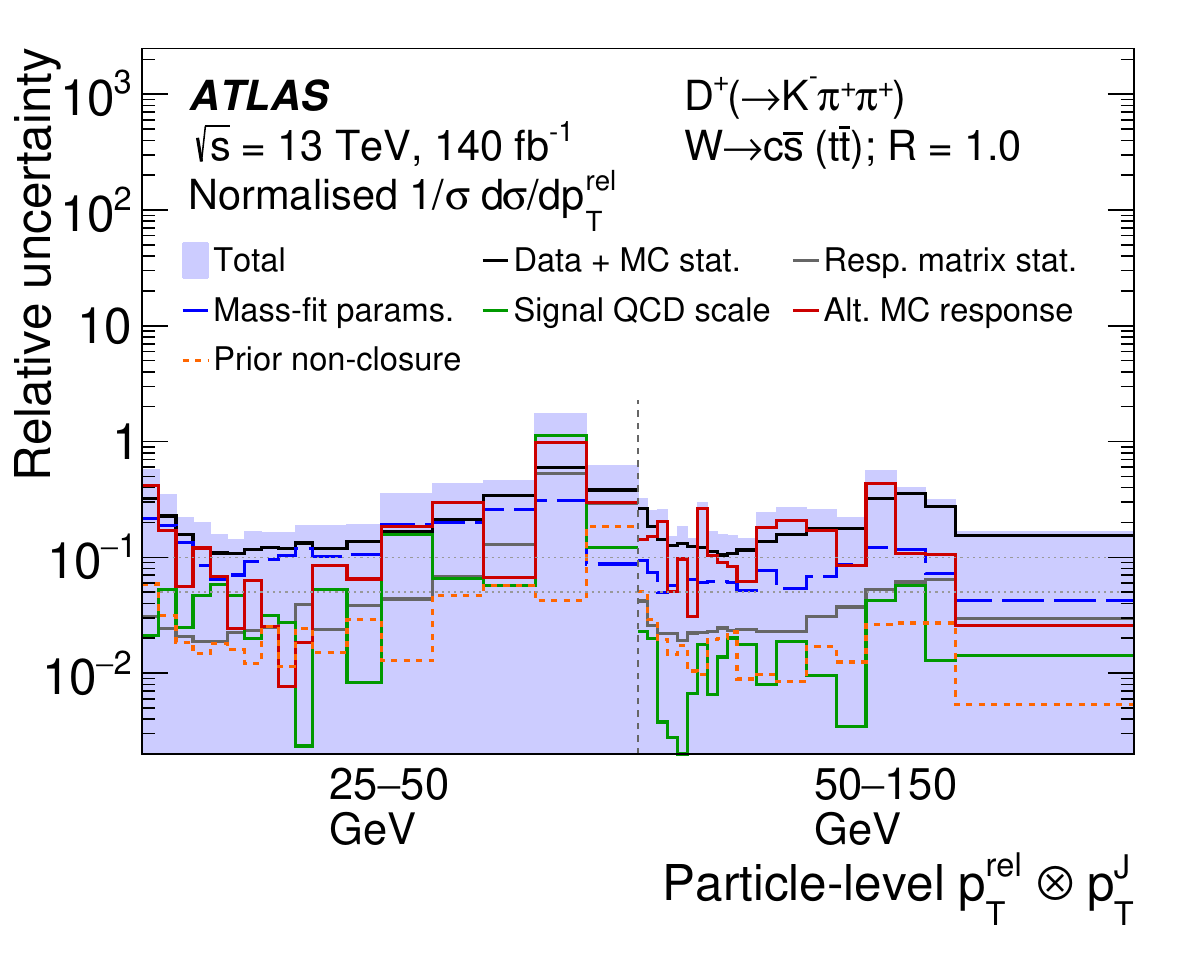}
\\
\caption{
Relative uncertainty in the normalised particle-level cross sections in the
\Dplus channel with $R=1.0$ \chjets, for \zl (top) and \ptRel (bottom), in \Wplusc events
(0-tag, left) and in \Wtocs decays in \ttbar events ($\geq 2$-tag, right).
The thin lines show the contributions of the individual sources of uncertainty and the shaded band is the total uncertainty corresponding to their sum in quadrature.
The horizontal axis has one block per measured \ptJ interval, labelled below the axis.
Within each block the observable is shown in the bins of the measured cross section:
\zl from 0 to 1, and \ptRel from 0 to the upper edge of the last measured bin, which is
4.5, 5.4, 8.7 and 15.0~\GeV in the four \ptJ intervals for \Wplusc events and 8.7 and 15.0~\GeV in the two
intervals for \ttbar events. Bins that are not measured are left empty. The \zt breakdown for this jet collection is shown in \Fig{\ref{fig:unfolding:sys_breakdown_examples}}.
}
\end{figure}

\begin{figure}[tbph]
\centering
\includegraphics[width=0.46\textwidth]{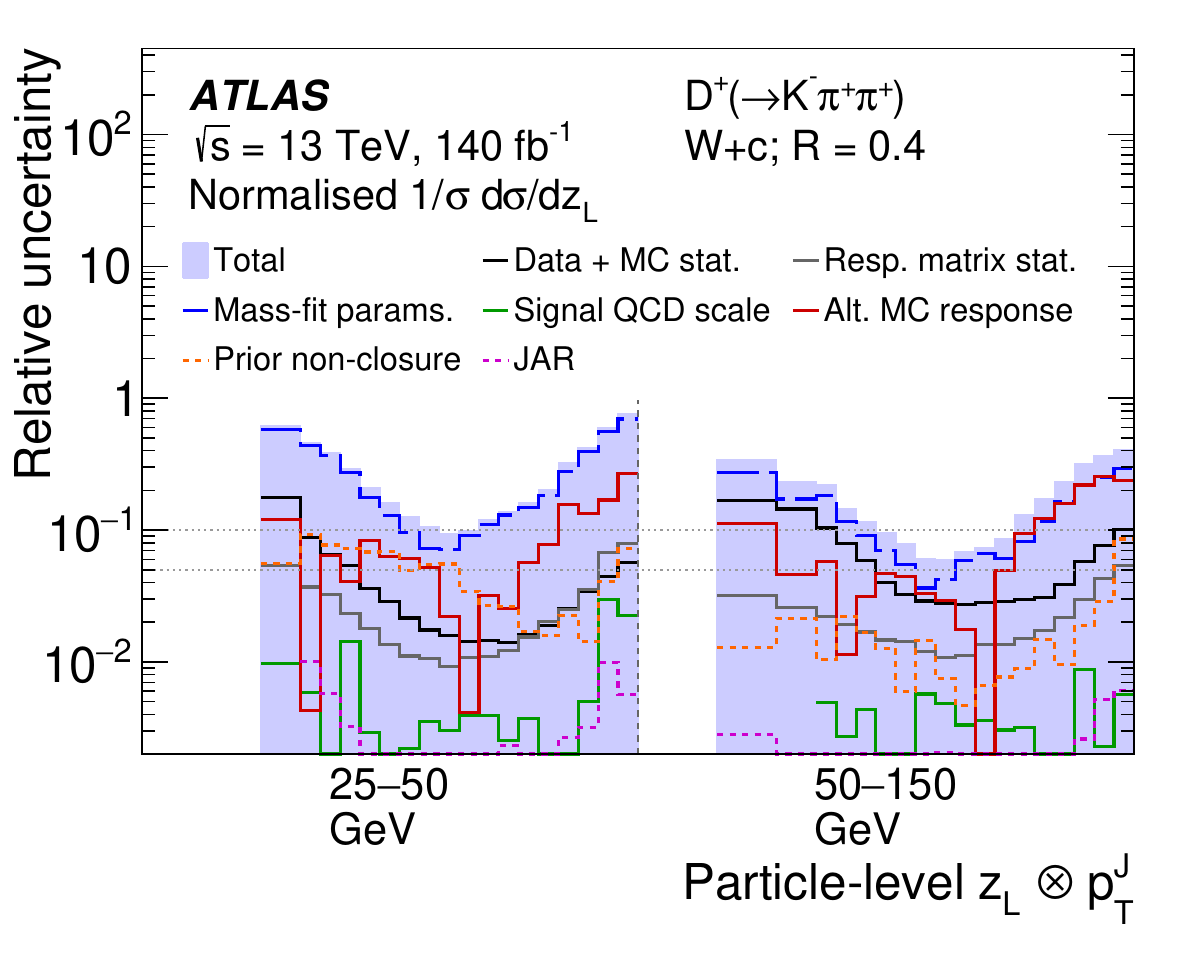}
\includegraphics[width=0.46\textwidth]{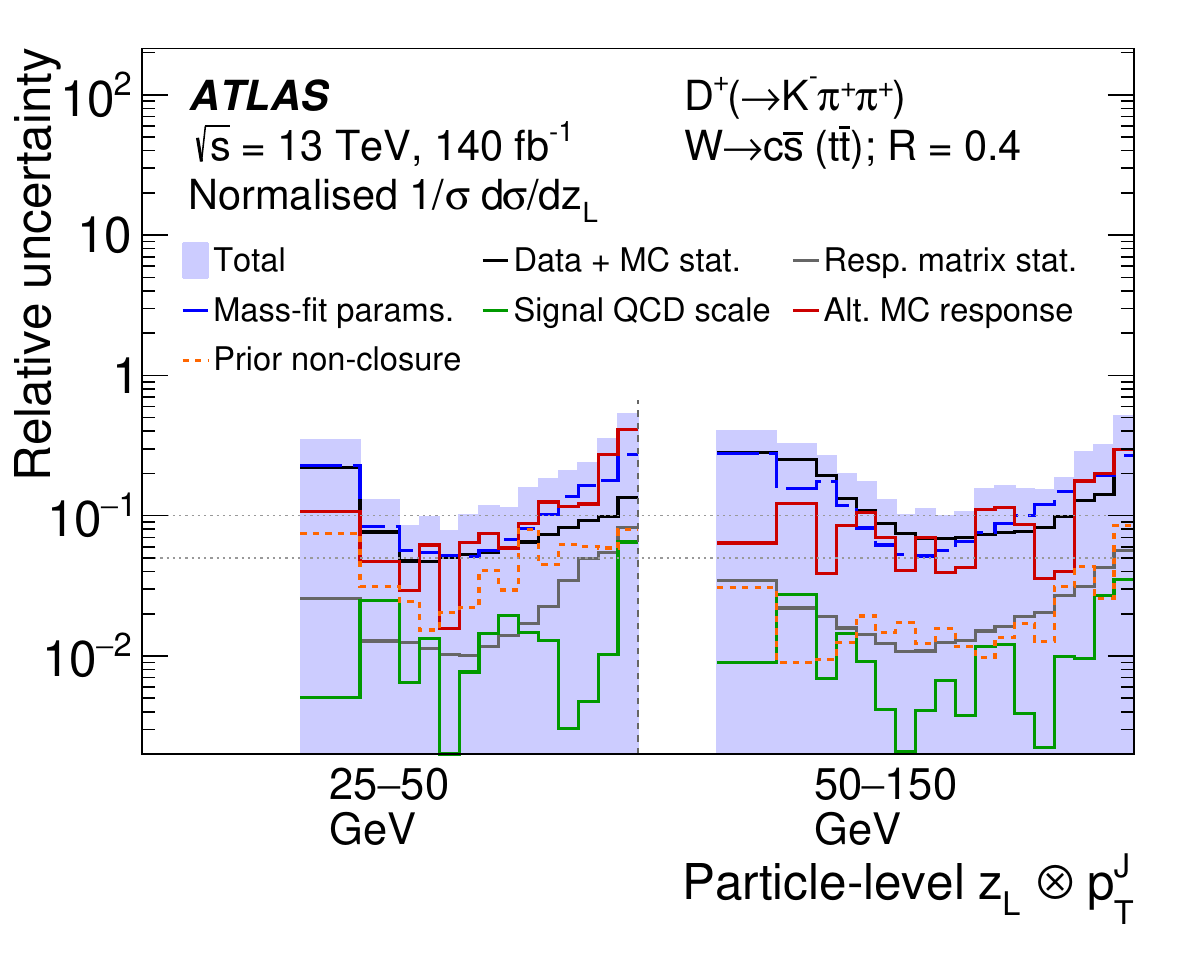}
\\
\includegraphics[width=0.46\textwidth]{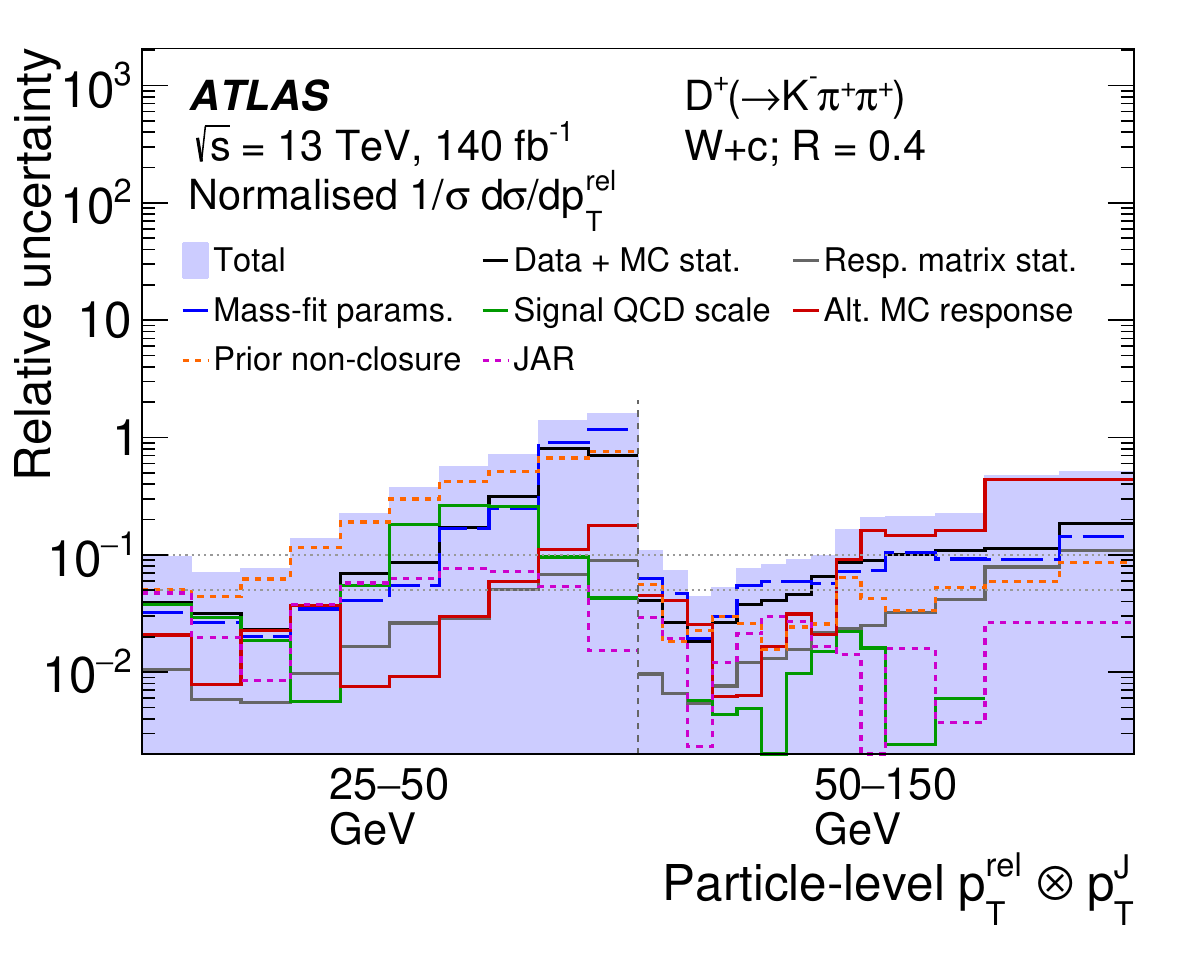}
\includegraphics[width=0.46\textwidth]{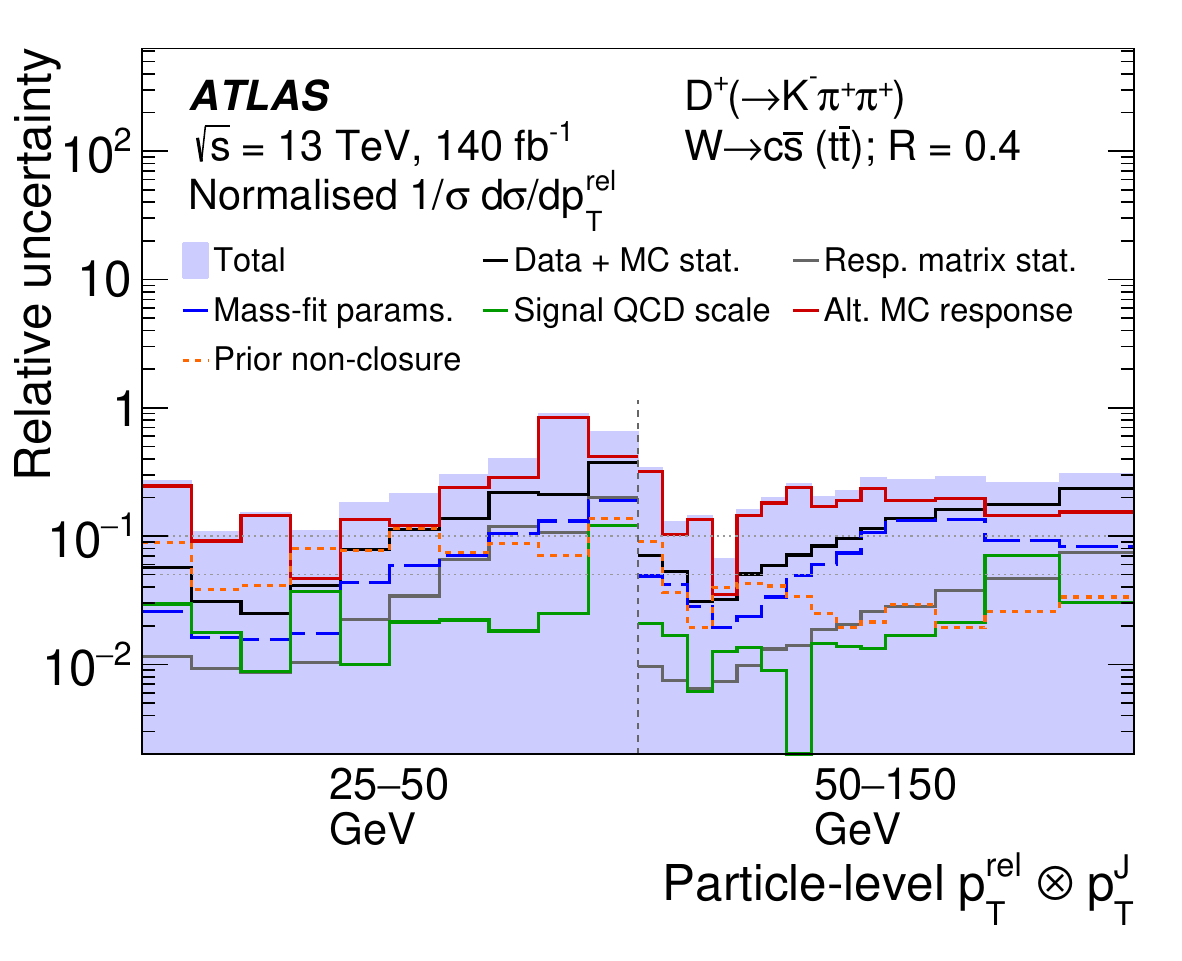}
\\
\caption{
Relative uncertainty in the normalised particle-level cross sections in the
\Dplus channel with $R=0.4$ particle jets, for \zl (top) and \ptRel (bottom), in \Wplusc events
(0-tag, left) and in \Wtocs decays in \ttbar events ($\geq 2$-tag, right).
The thin lines show the contributions of the individual sources of uncertainty and the shaded band is the total uncertainty corresponding to their sum in quadrature.
The horizontal axis has one block per measured \ptJ interval, labelled below the axis.
Within each block the observable is shown in the bins of the measured cross section:
\zl from 0 to 1, and \ptRel from 0 to the upper edge of the last measured bin, which is
3.0 and 6.0~\GeV in the two \ptJ intervals for \Wplusc events and 3.0 and 6.0~\GeV in the two
intervals for \ttbar events. Bins that are not measured are left empty. The \zt breakdown for this jet collection is shown in \Fig{\ref{fig:unfolding:sys_breakdown_examples}}.
}
\end{figure}

\begin{figure}[tbph]
\centering
\includegraphics[width=0.46\textwidth]{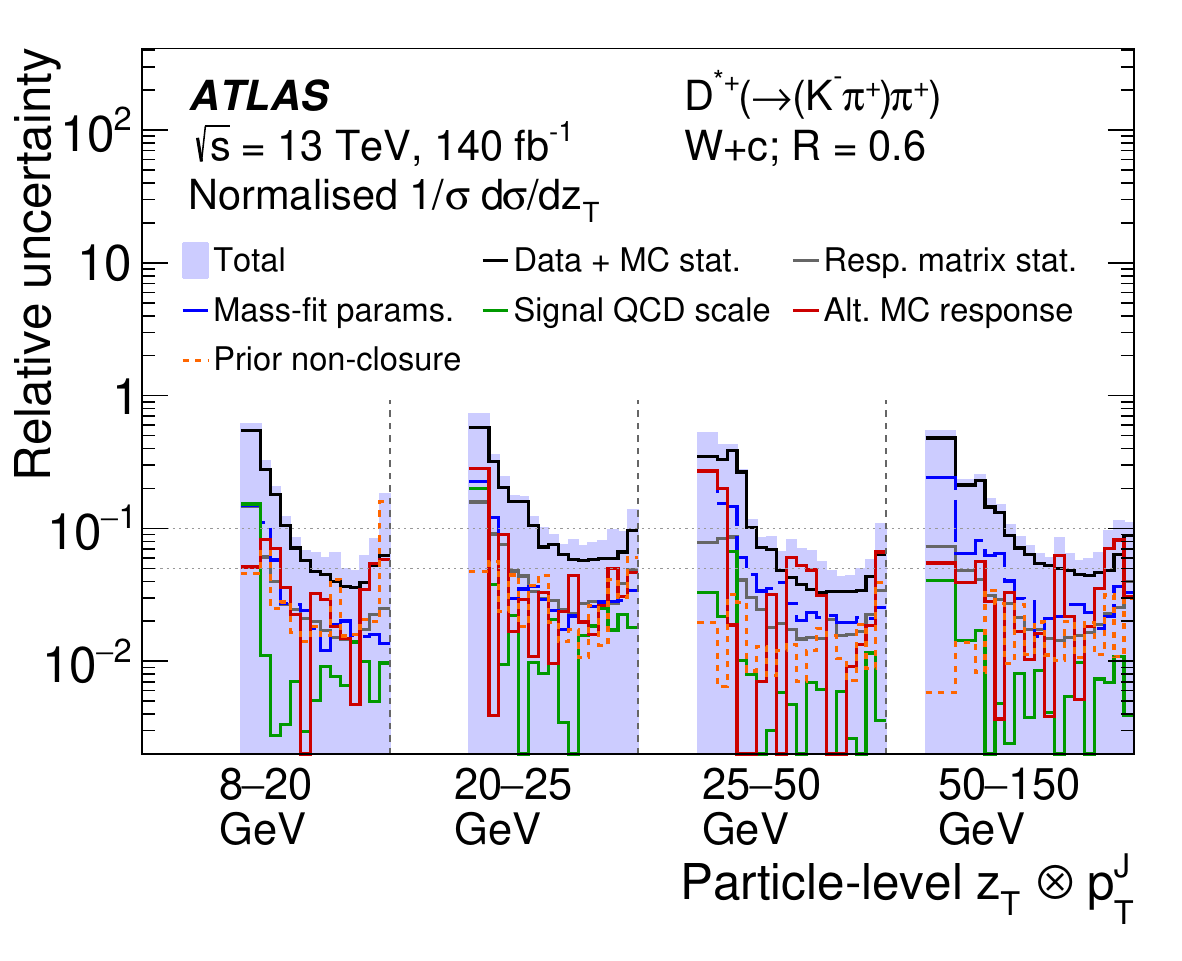}
\includegraphics[width=0.46\textwidth]{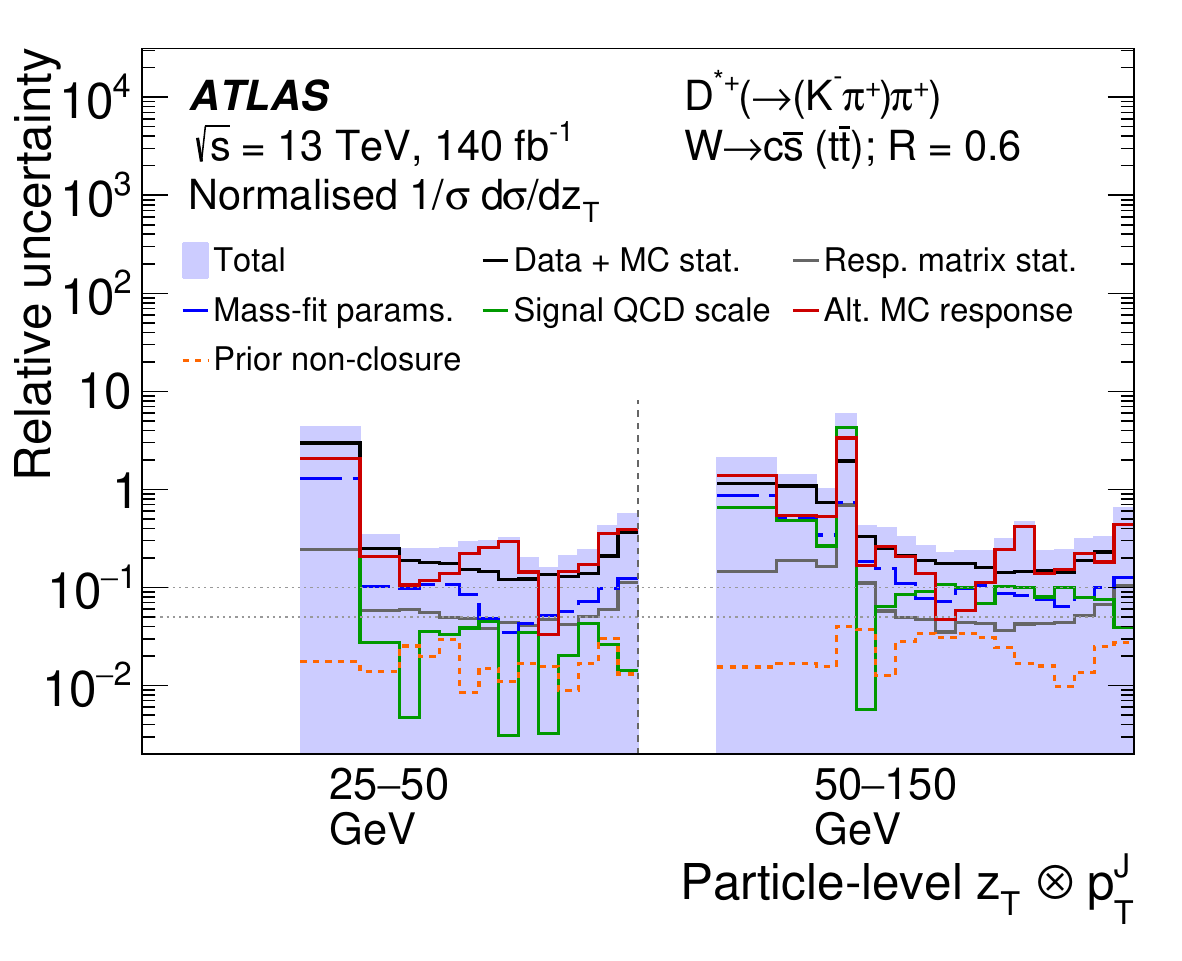}
\\
\includegraphics[width=0.46\textwidth]{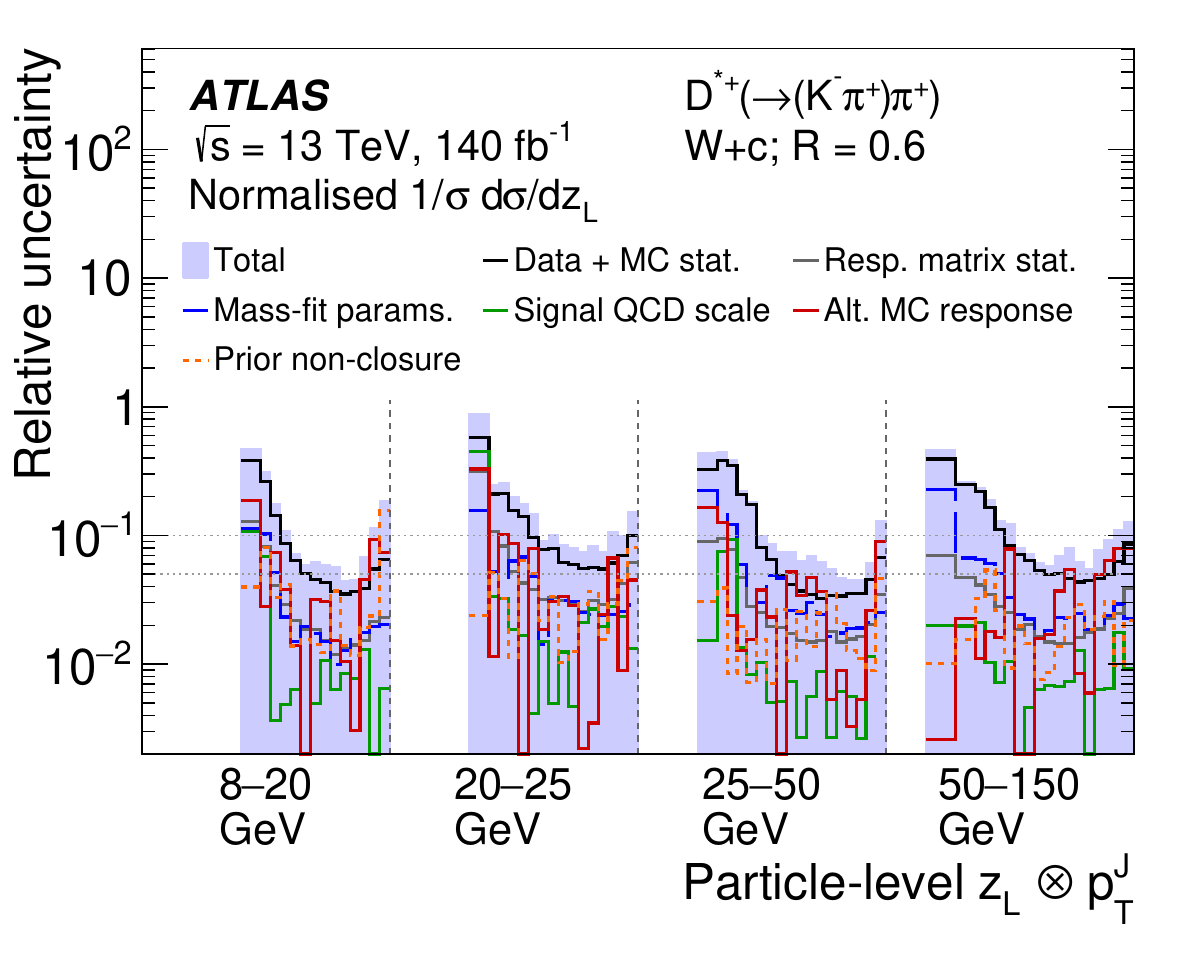}
\includegraphics[width=0.46\textwidth]{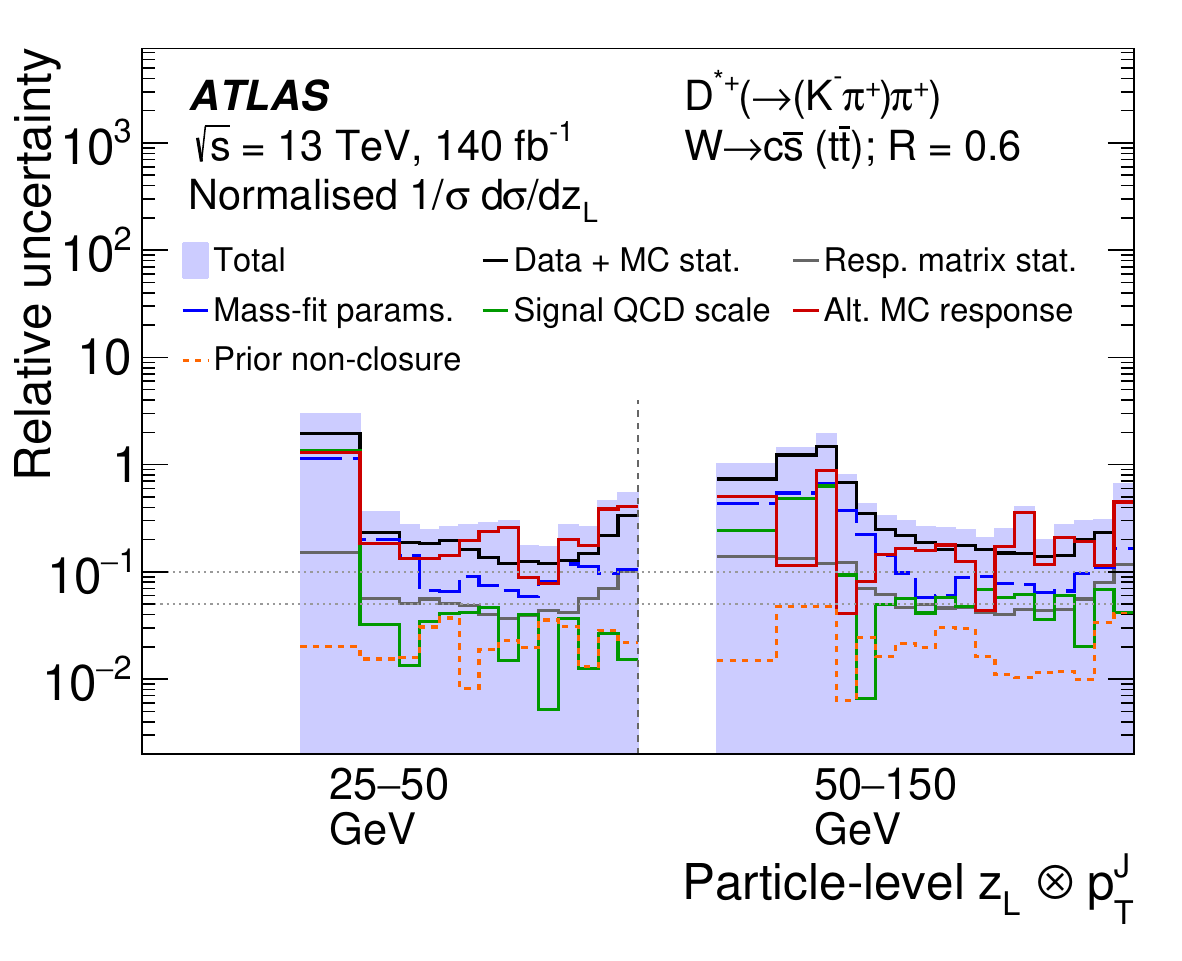}
\\
\includegraphics[width=0.46\textwidth]{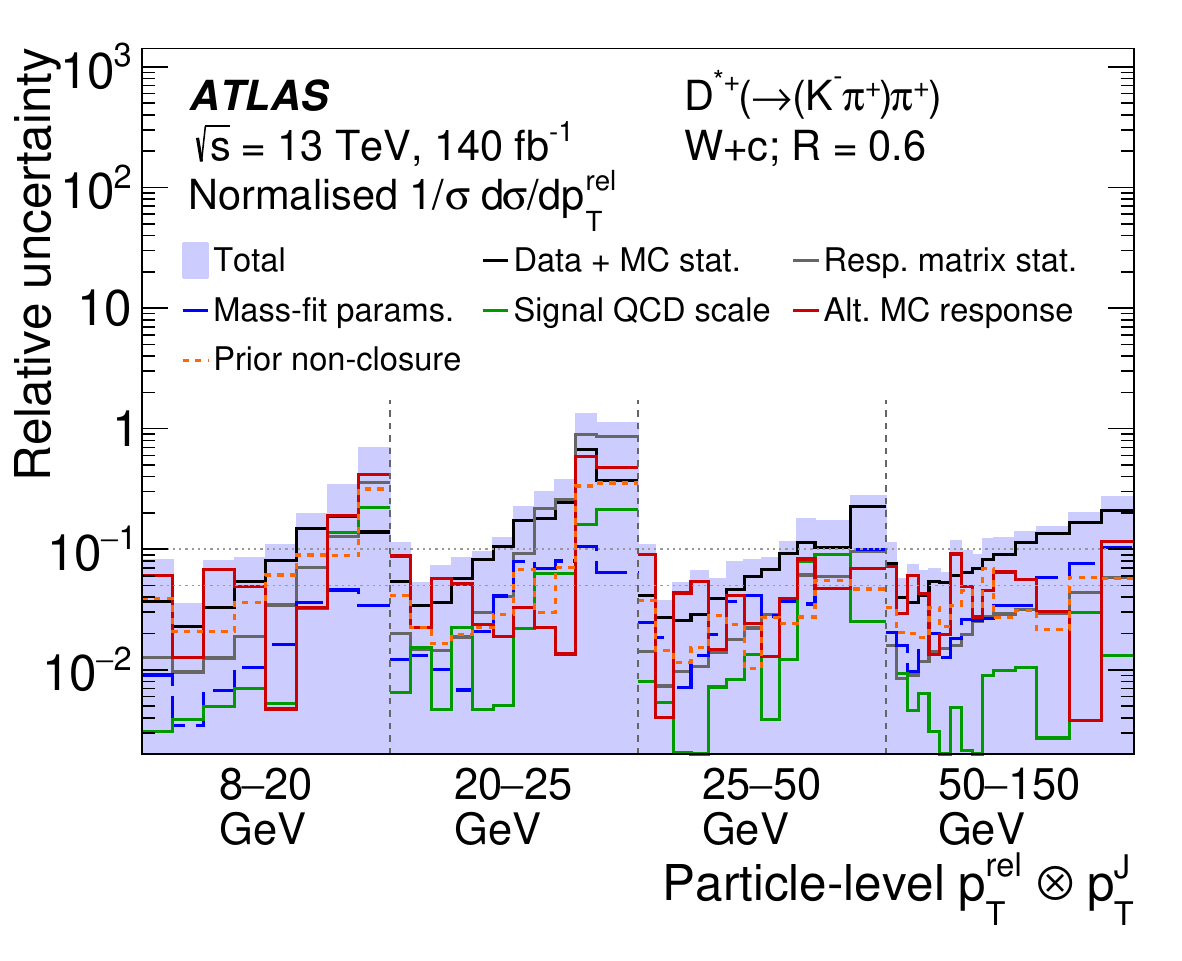}
\includegraphics[width=0.46\textwidth]{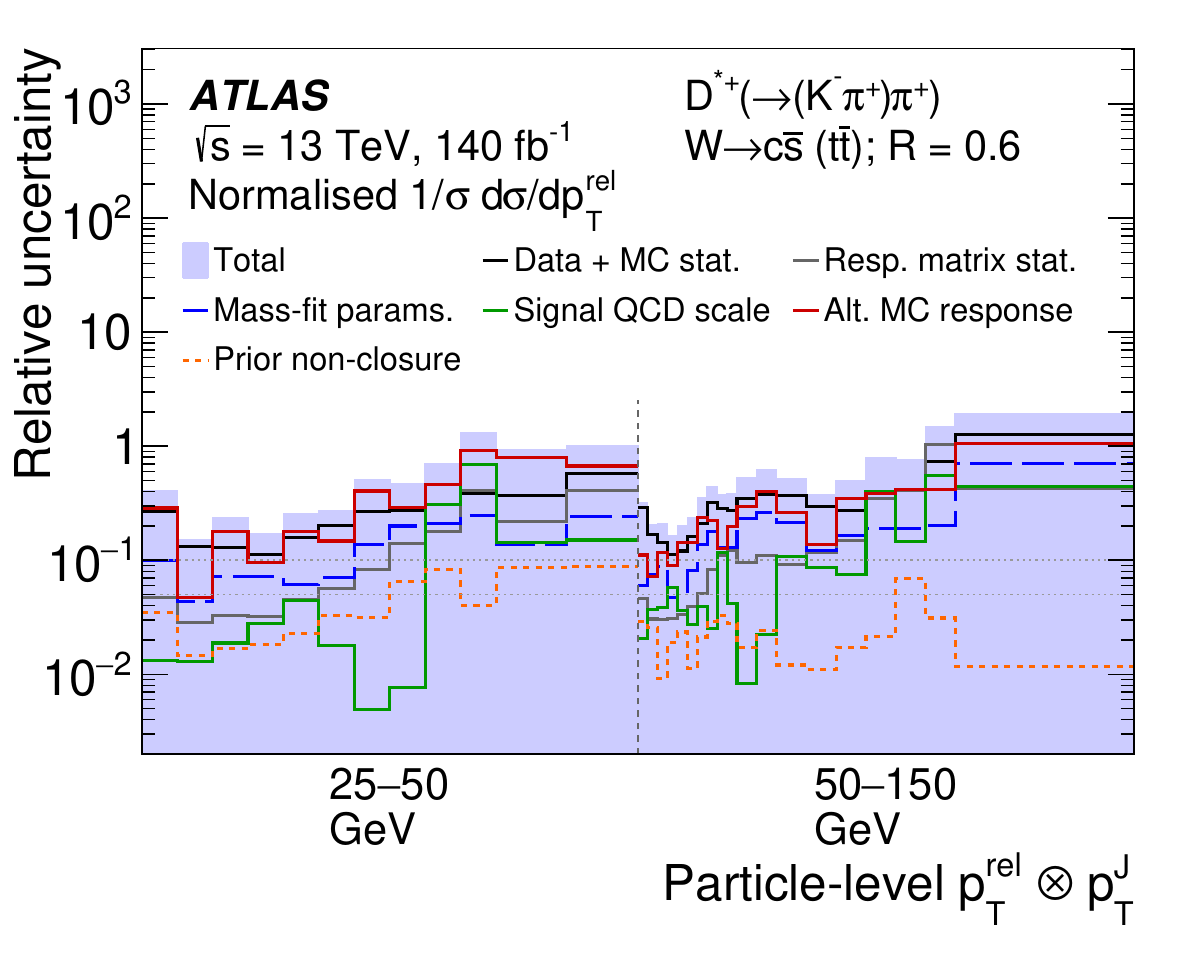}
\\
\caption{
Relative uncertainty in the normalised particle-level cross sections in the
\DstarPlus channel with $R=0.6$ \chjets, for \zt (top), \zl (middle) and \ptRel (bottom), in \Wplusc events
(0-tag, left) and in \Wtocs decays in \ttbar events ($\geq 2$-tag, right).
The thin lines show the contributions of the individual sources of uncertainty and the shaded band is the total uncertainty corresponding to their sum in quadrature.
The horizontal axis has one block per measured \ptJ interval, labelled below the axis.
Within each block the observable is shown in the bins of the measured cross section:
\zt and \zl from 0 to 1, and \ptRel from 0 to the upper edge of the last measured bin, which is
2.4, 3.6, 4.2 and 6.9~\GeV in the four \ptJ intervals for \Wplusc events and 4.2 and 15.0~\GeV in the two
intervals for \ttbar events. Bins that are not measured are left empty.
}
\end{figure}

\begin{figure}[tbph]
\centering
\includegraphics[width=0.46\textwidth]{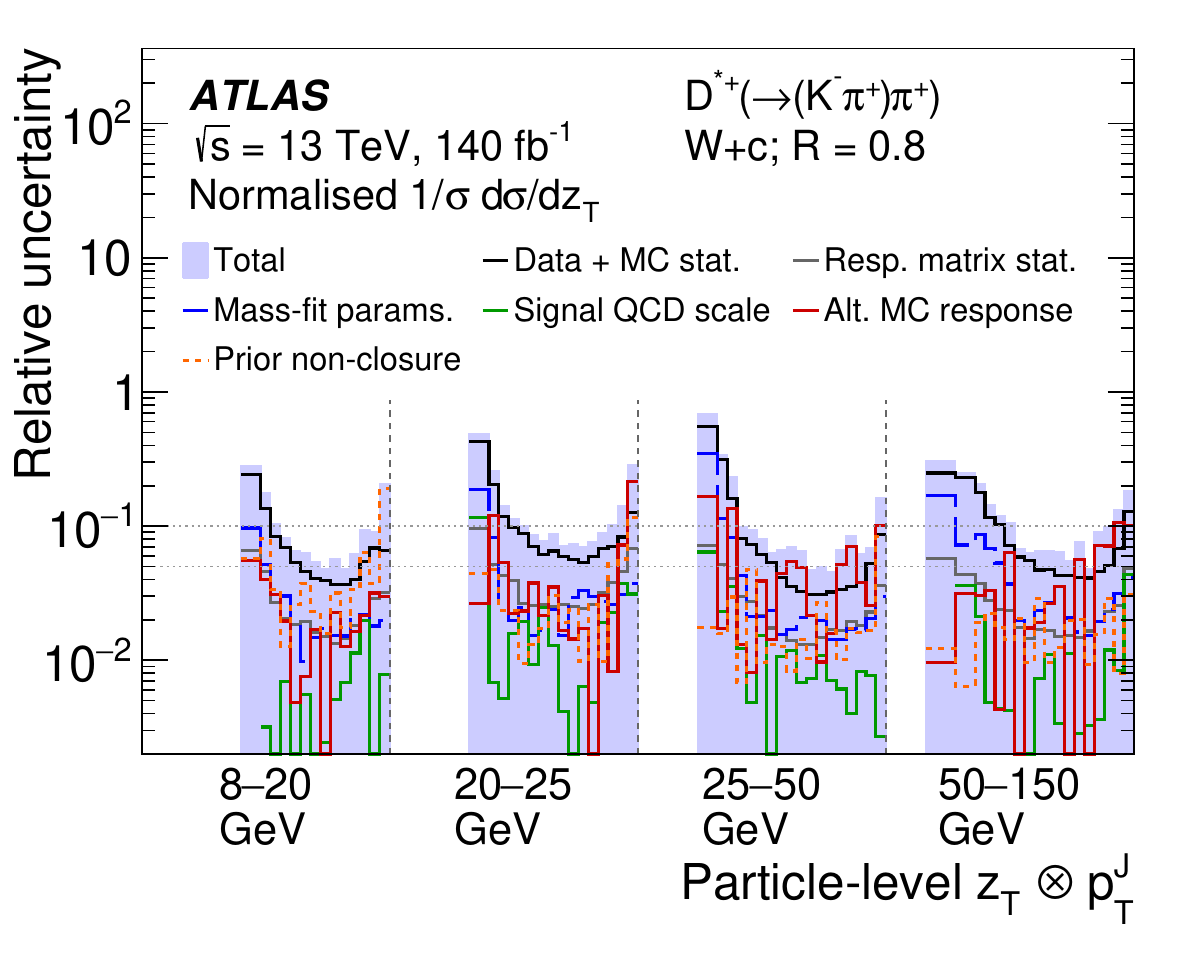}
\includegraphics[width=0.46\textwidth]{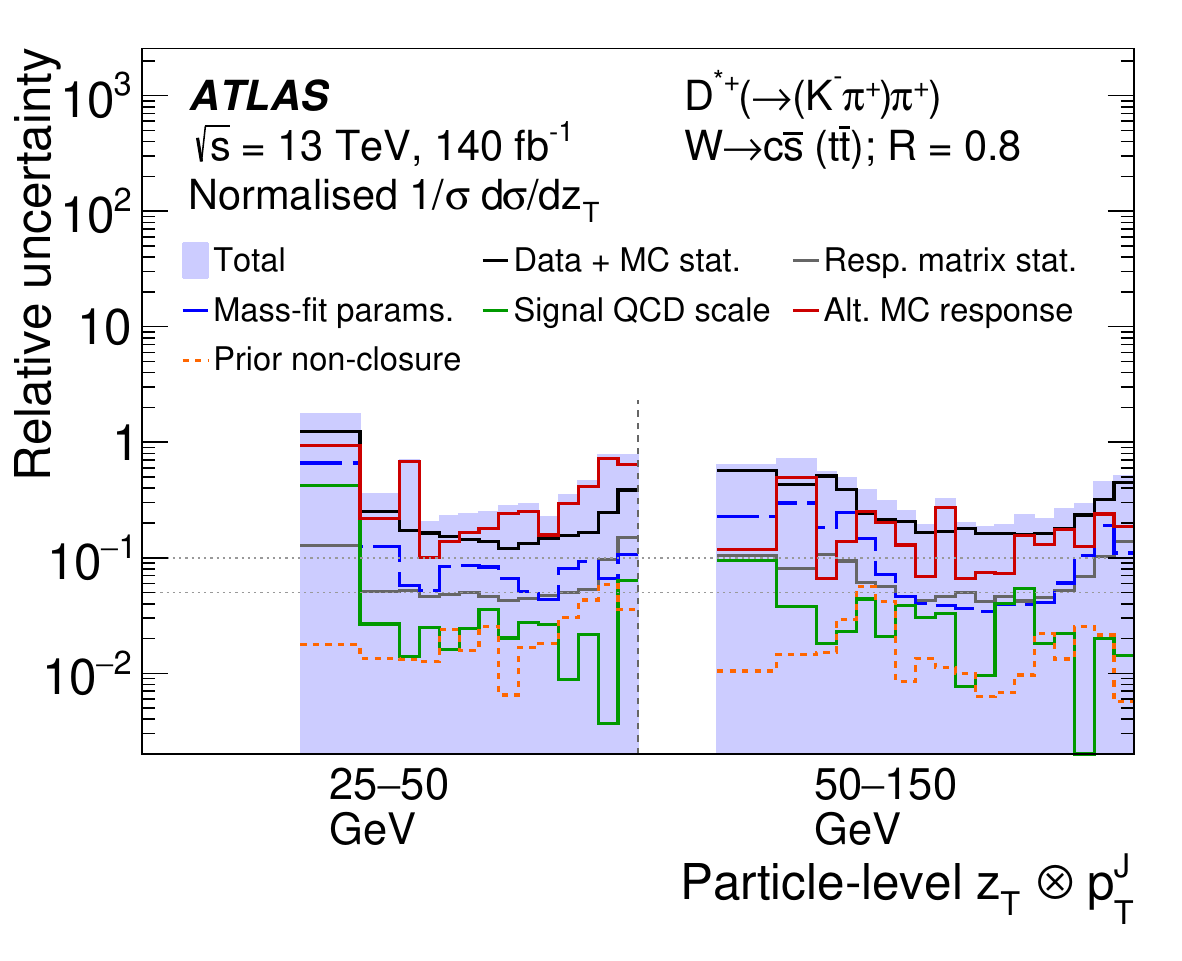}
\\
\includegraphics[width=0.46\textwidth]{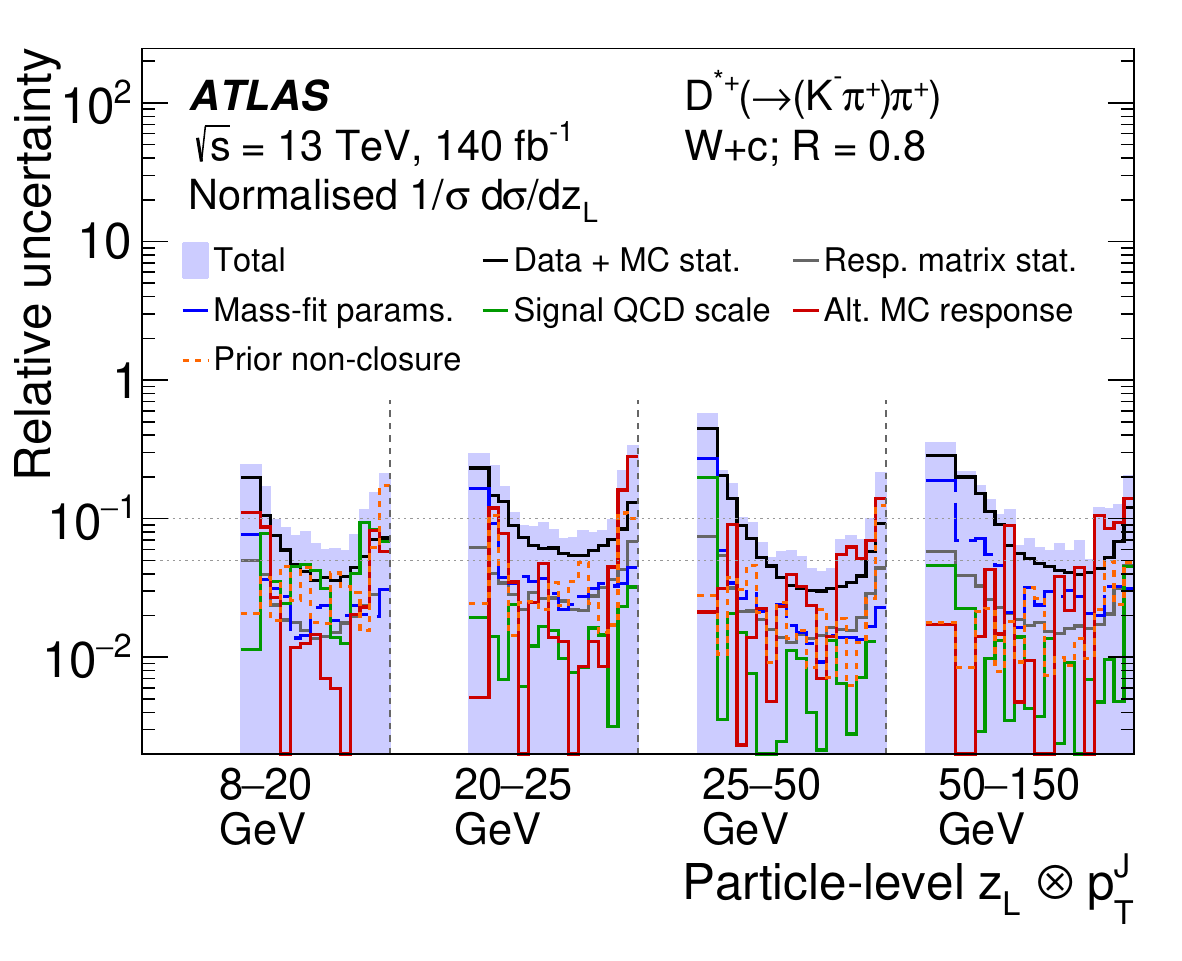}
\includegraphics[width=0.46\textwidth]{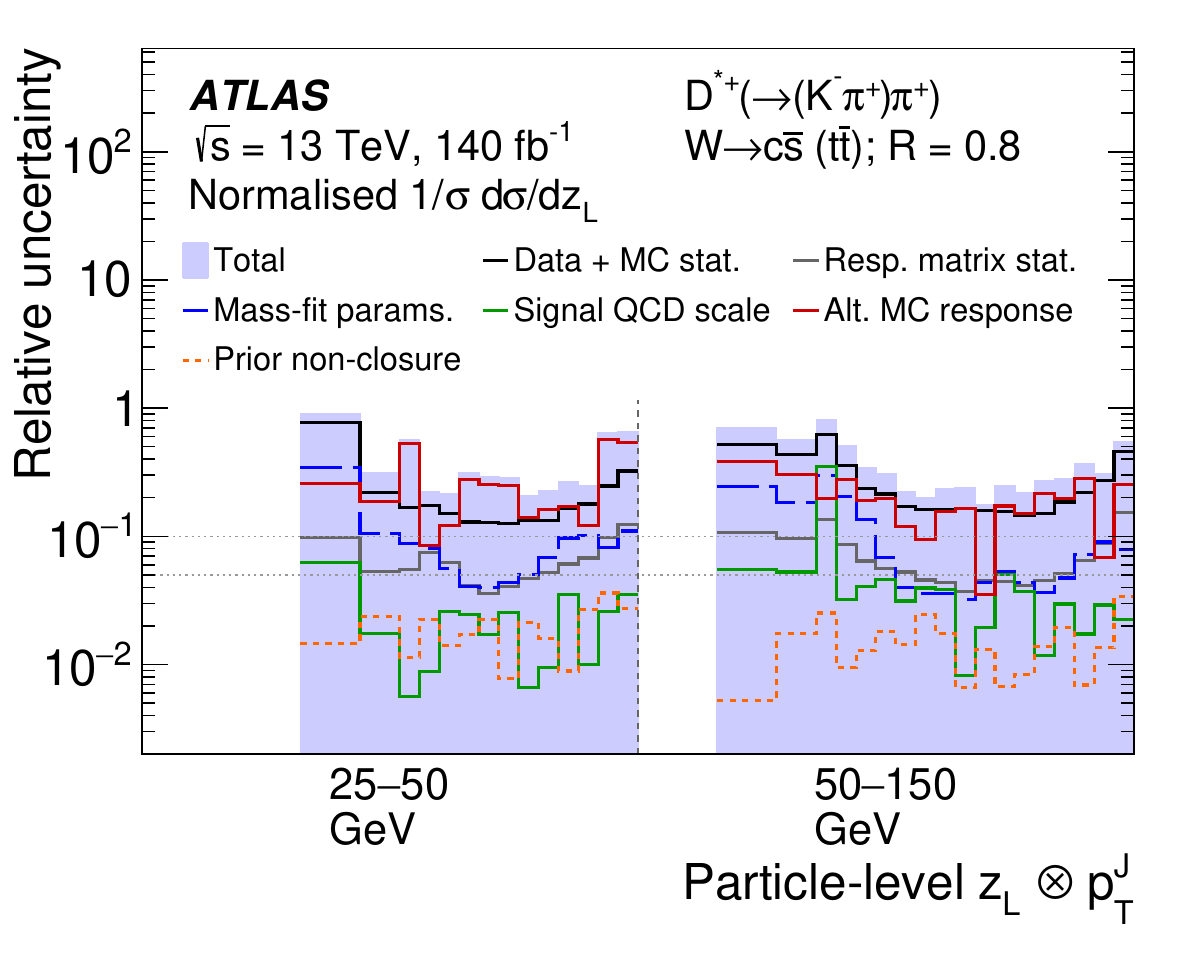}
\\
\includegraphics[width=0.46\textwidth]{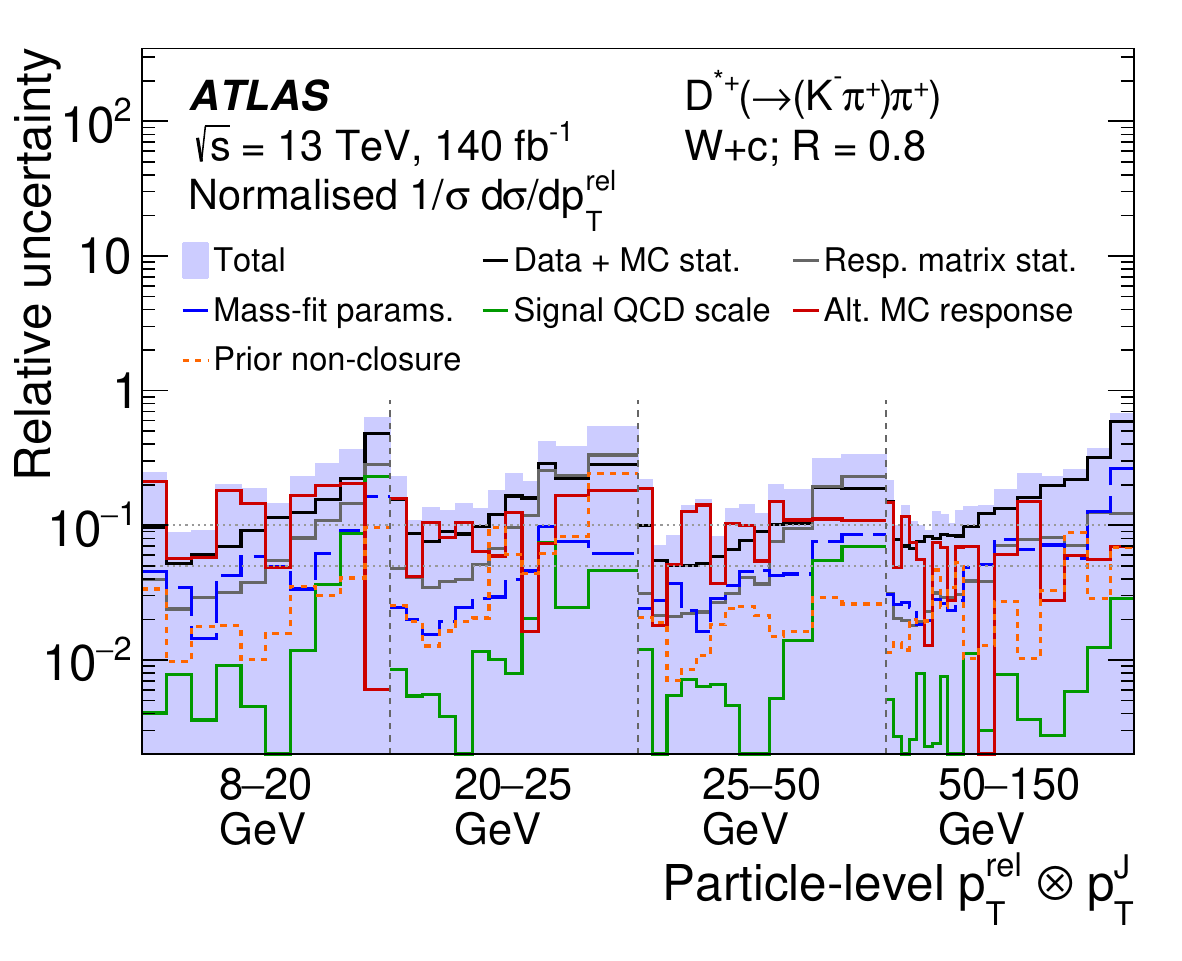}
\includegraphics[width=0.46\textwidth]{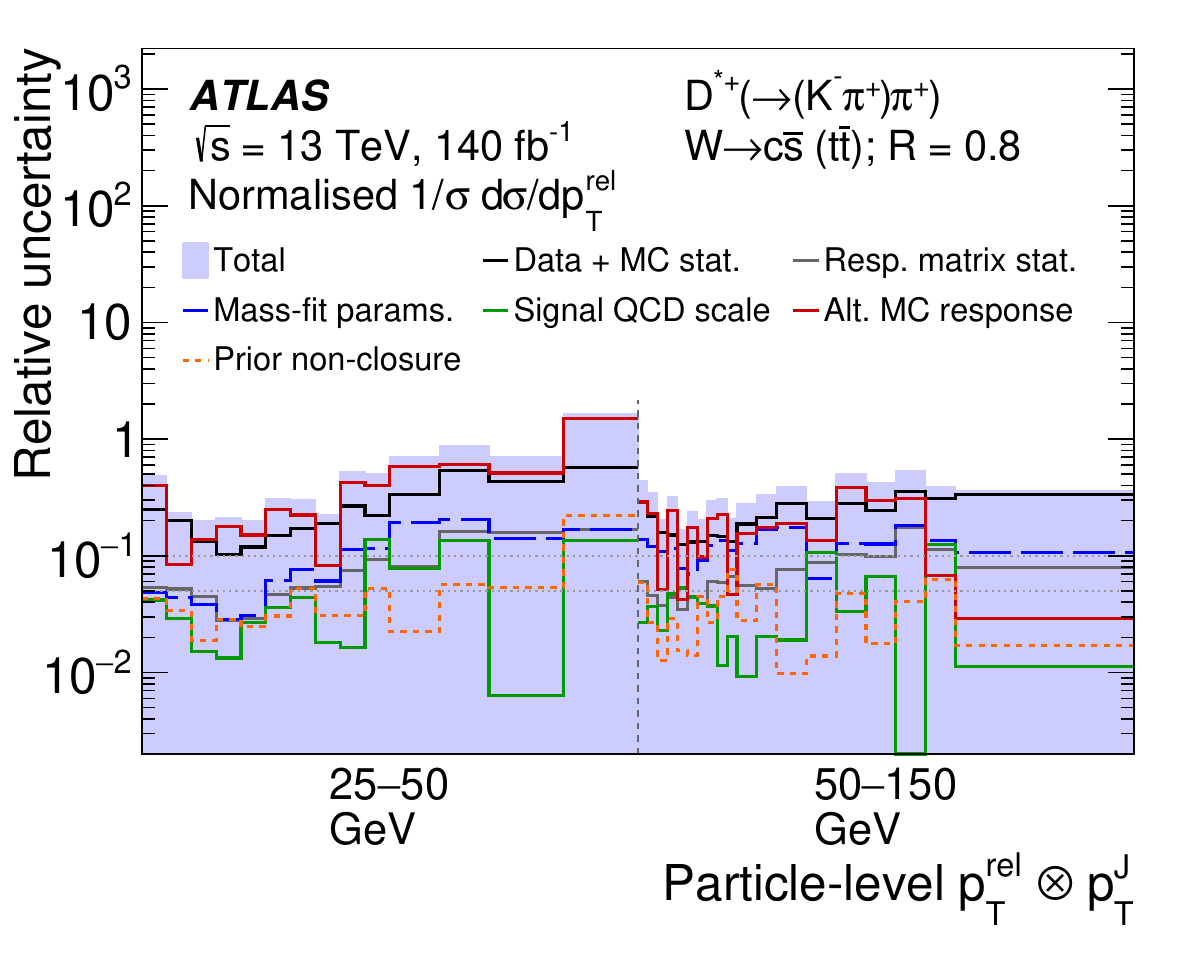}
\\
\caption{
Relative uncertainty in the normalised particle-level cross sections in the
\DstarPlus channel with $R=0.8$ \chjets, for \zt (top), \zl (middle) and \ptRel (bottom), in \Wplusc events
(0-tag, left) and in \Wtocs decays in \ttbar events ($\geq 2$-tag, right).
The thin lines show the contributions of the individual sources of uncertainty and the shaded band is the total uncertainty corresponding to their sum in quadrature.
The horizontal axis has one block per measured \ptJ interval, labelled below the axis.
Within each block the observable is shown in the bins of the measured cross section:
\zt and \zl from 0 to 1, and \ptRel from 0 to the upper edge of the last measured bin, which is
3.0, 4.5, 5.1 and 9.6~\GeV in the four \ptJ intervals for \Wplusc events and 6.0 and 15.0~\GeV in the two
intervals for \ttbar events. Bins that are not measured are left empty.
}
\end{figure}

\begin{figure}[tbph]
\centering
\includegraphics[width=0.46\textwidth]{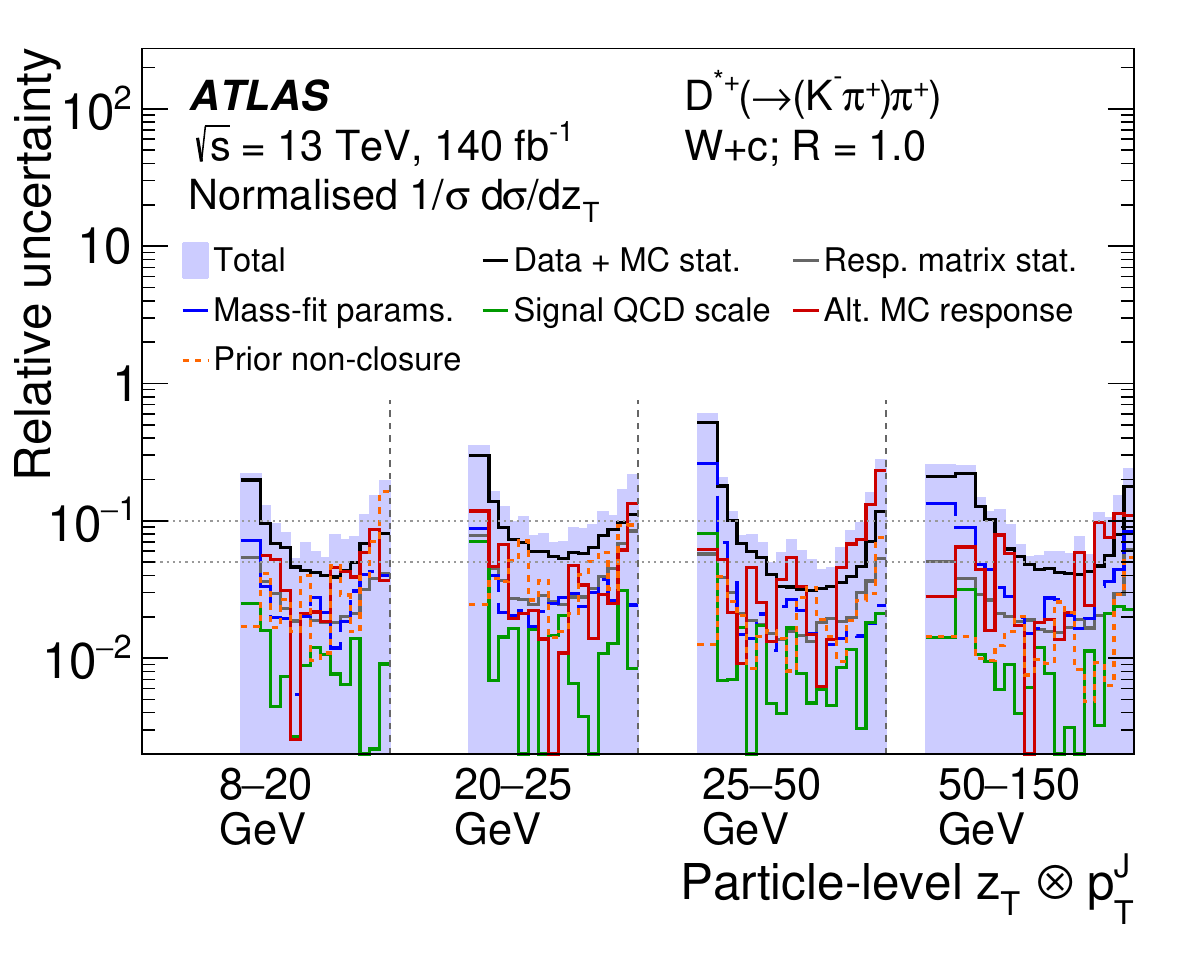}
\includegraphics[width=0.46\textwidth]{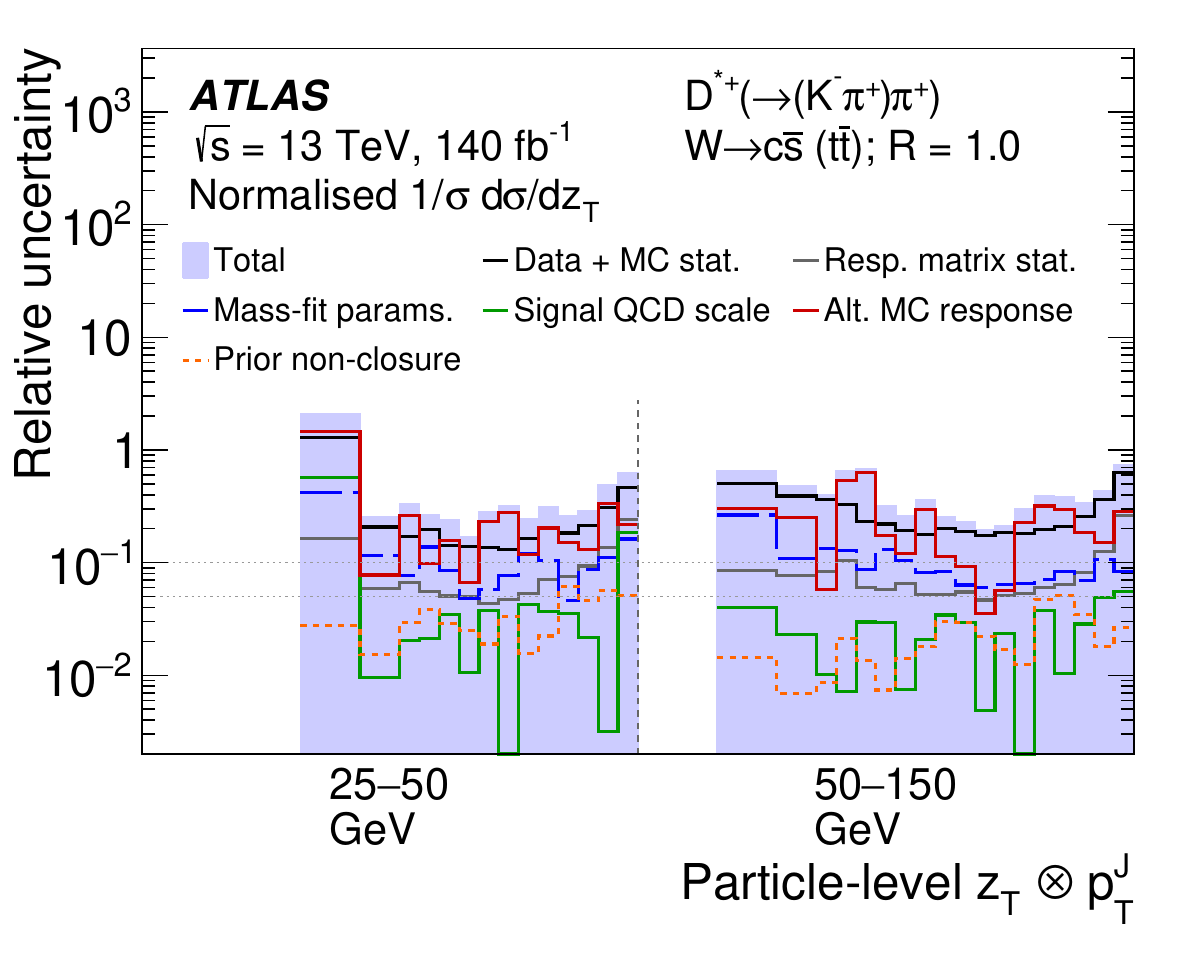}
\\
\includegraphics[width=0.46\textwidth]{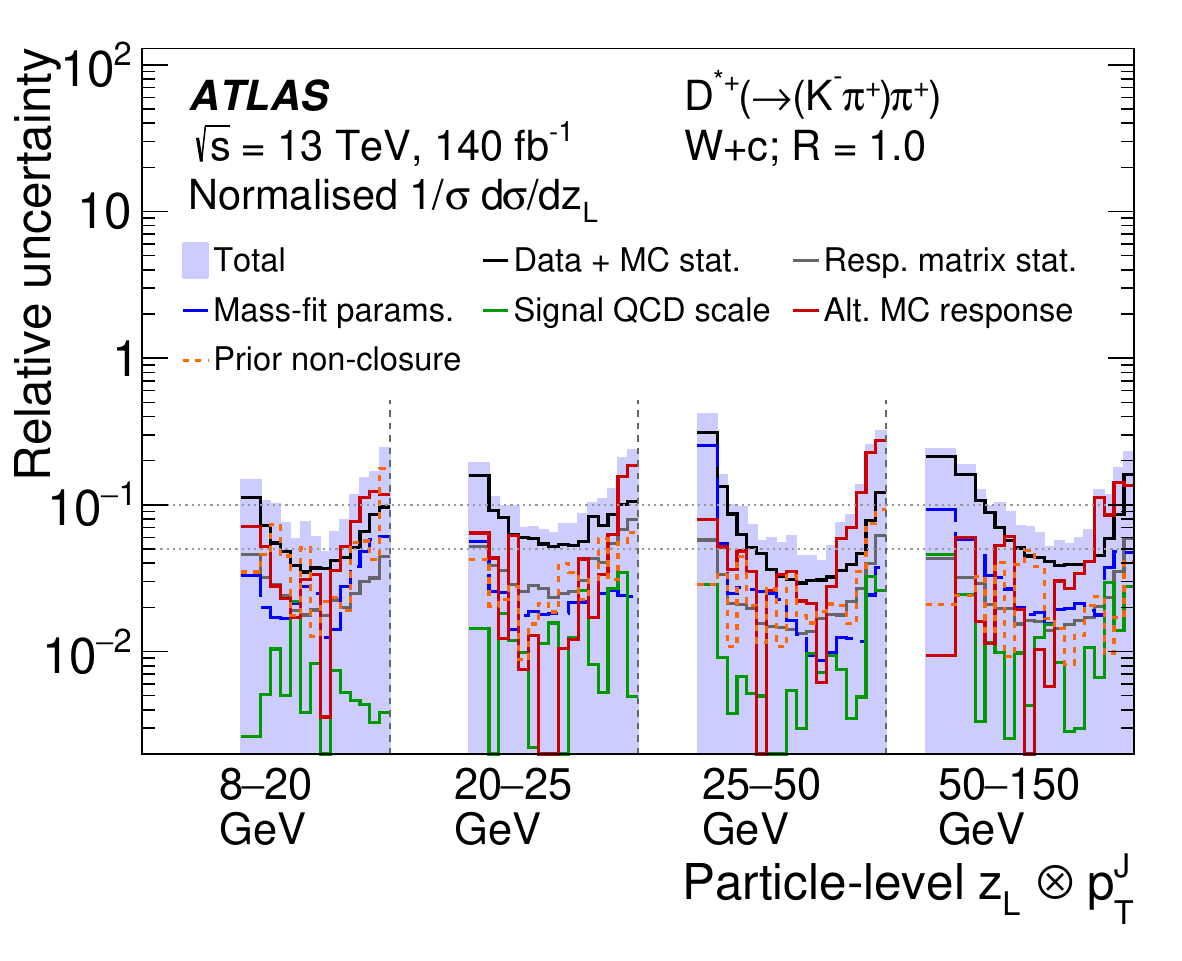}
\includegraphics[width=0.46\textwidth]{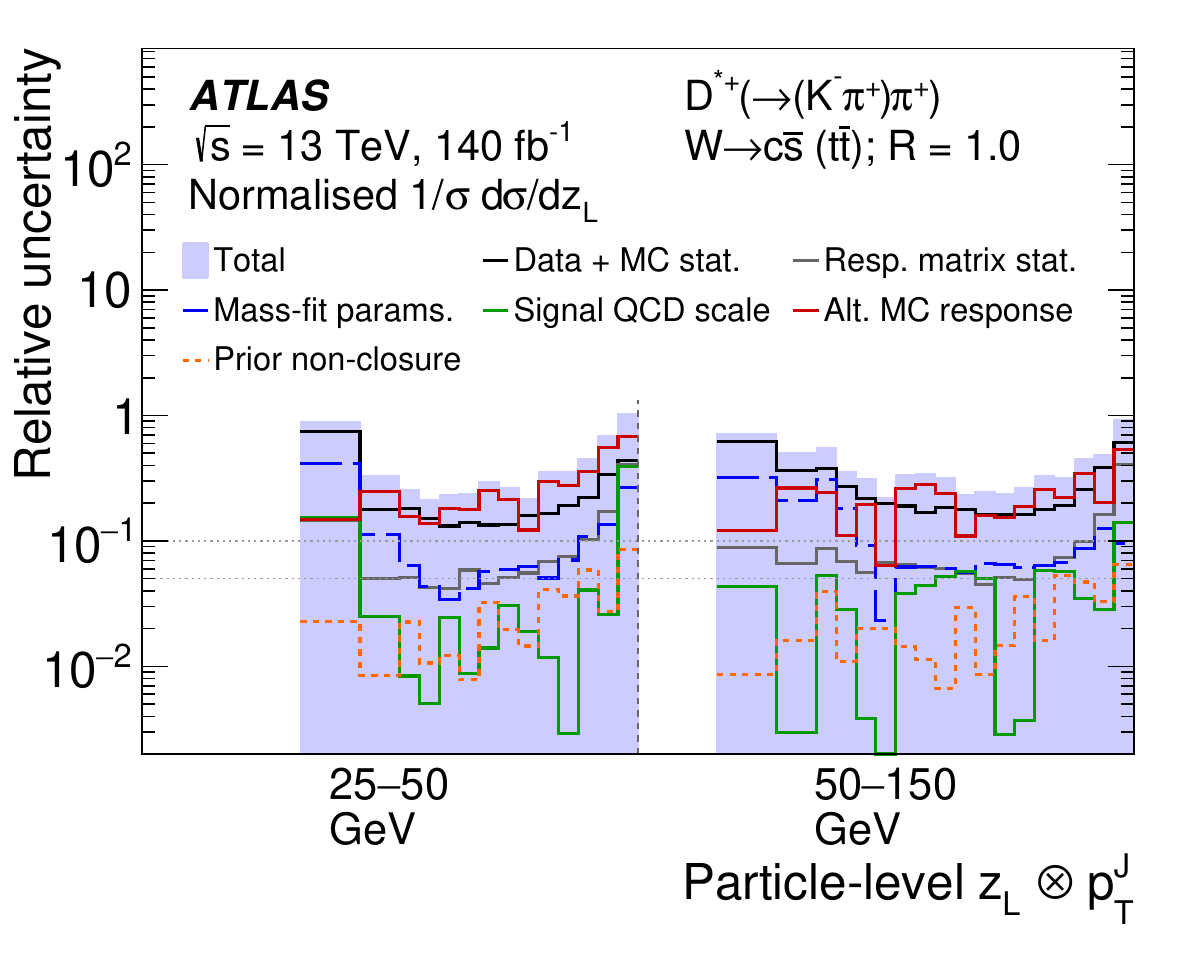}
\\
\includegraphics[width=0.46\textwidth]{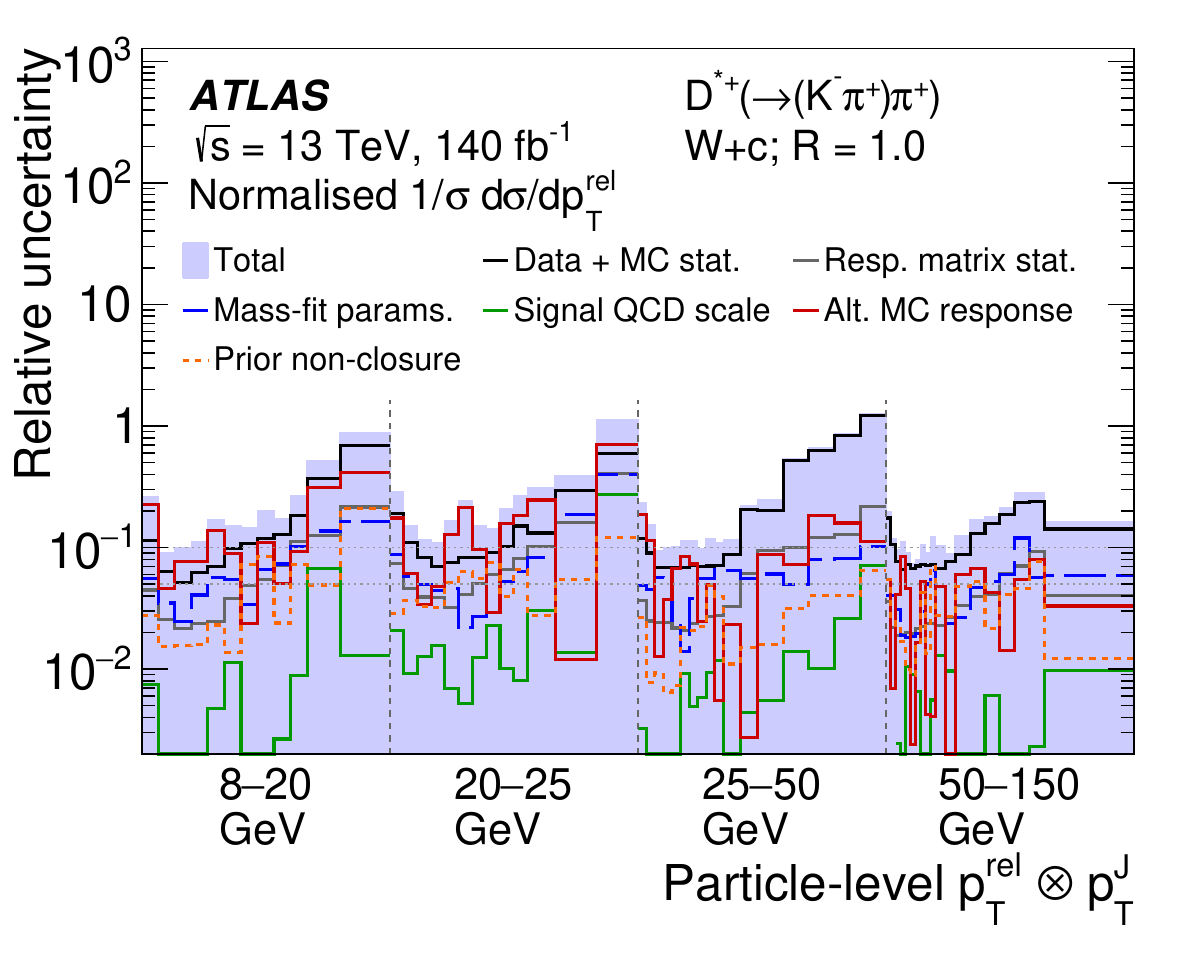}
\includegraphics[width=0.46\textwidth]{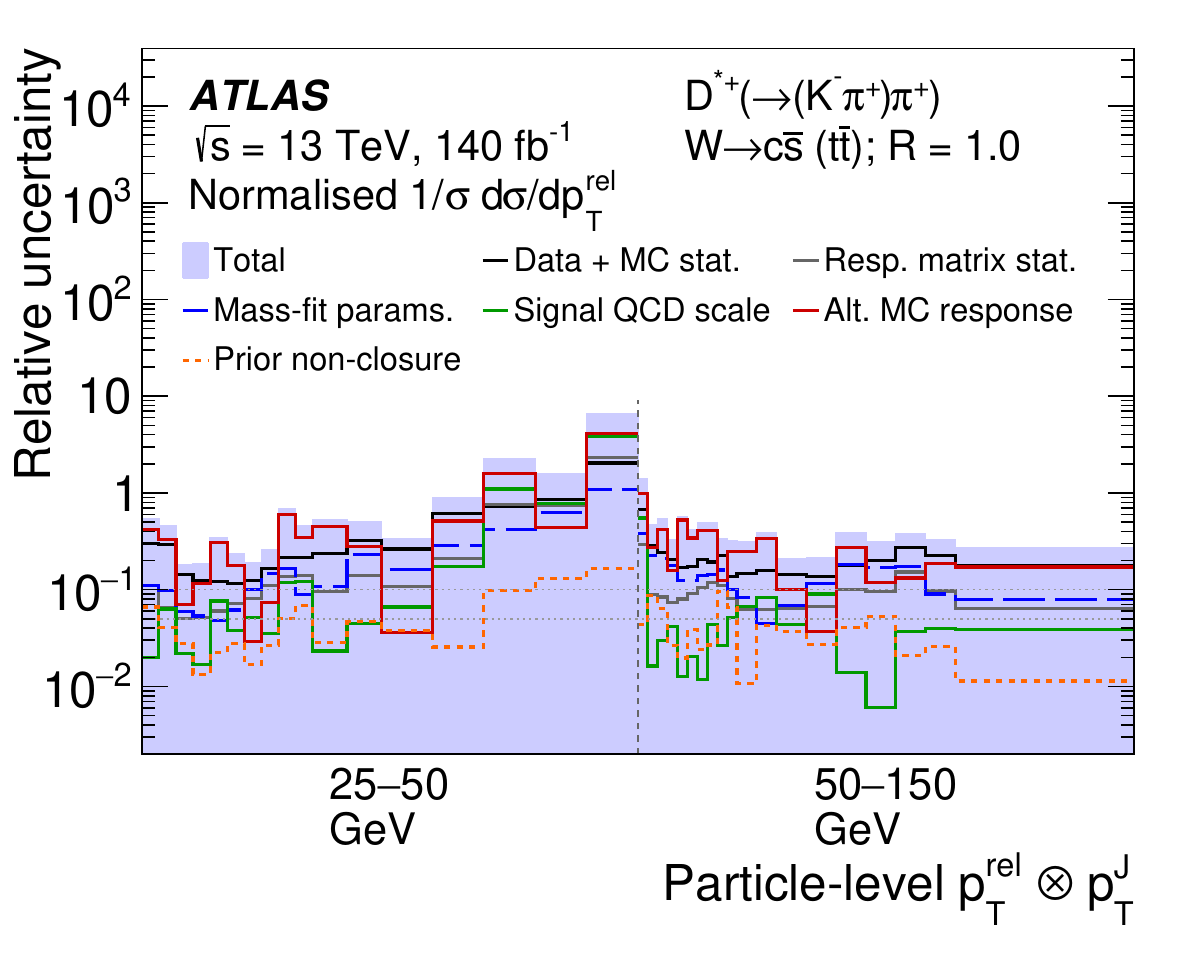}
\\
\caption{
Relative uncertainty in the normalised particle-level cross sections in the
\DstarPlus channel with $R=1.0$ \chjets, for \zt (top), \zl (middle) and \ptRel (bottom), in \Wplusc events
(0-tag, left) and in \Wtocs decays in \ttbar events ($\geq 2$-tag, right).
The thin lines show the contributions of the individual sources of uncertainty and the shaded band is the total uncertainty corresponding to their sum in quadrature.
The horizontal axis has one block per measured \ptJ interval, labelled below the axis.
Within each block the observable is shown in the bins of the measured cross section:
\zt and \zl from 0 to 1, and \ptRel from 0 to the upper edge of the last measured bin, which is
4.5, 5.4, 8.7 and 15.0~\GeV in the four \ptJ intervals for \Wplusc events and 8.7 and 15.0~\GeV in the two
intervals for \ttbar events. Bins that are not measured are left empty.
}
\end{figure}

\FloatBarrier
\clearpage


%
\section{Unfolded distributions for all fragmentation function observables}
\label{app:all_unfolded_results}

\begin{figure}[tbph]
\centering
{\def\theHsubfigure{\theHfigure.phantom.\arabic{subfigure}}%
\subfloat{
\hspace*{0.24\textwidth}
\relax
}\addtocounter{subfigure}{-1}}%
\subfloat[]{
\includegraphics[width=0.24\textwidth]{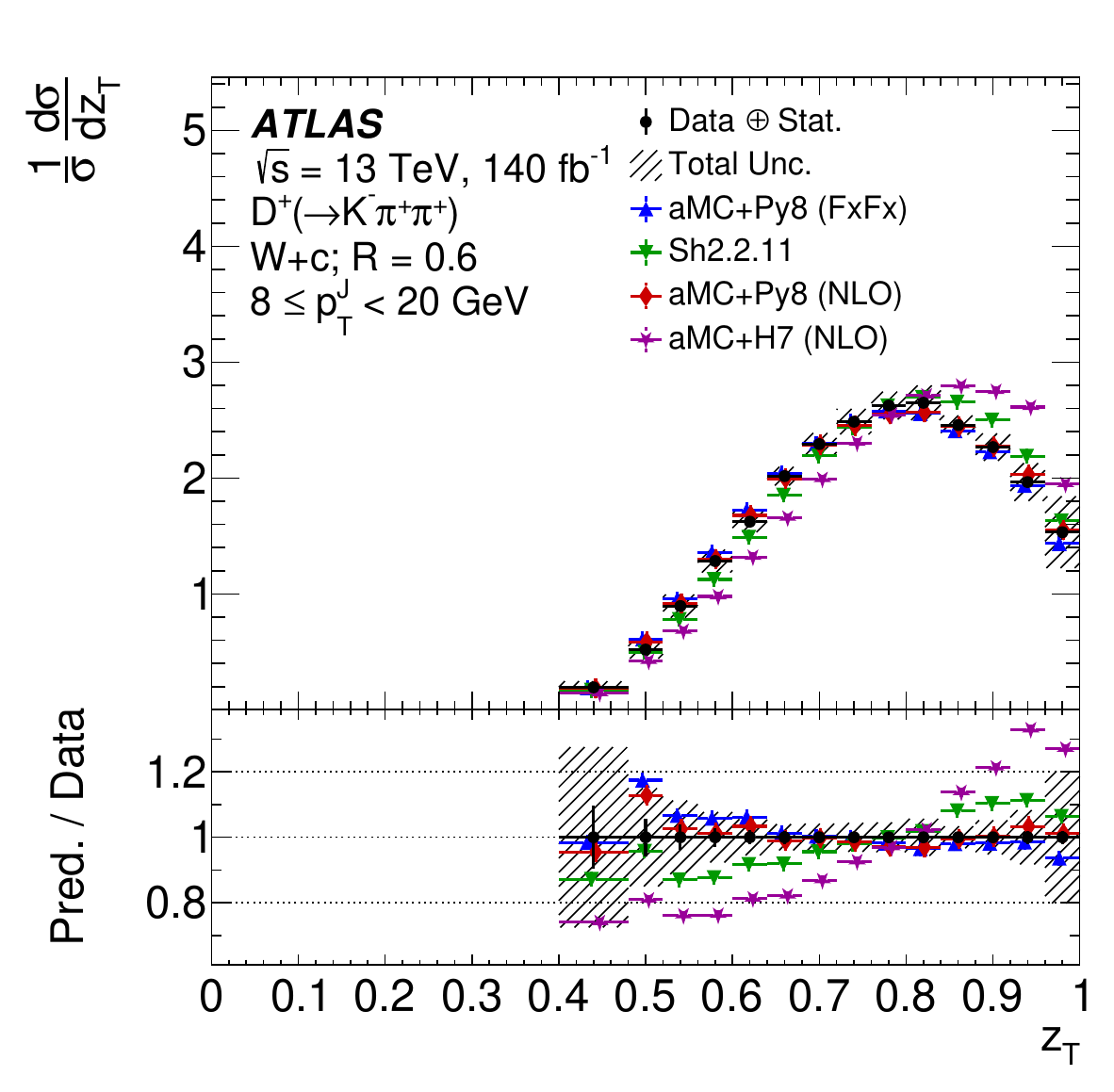}
}
\subfloat[]{
\includegraphics[width=0.24\textwidth]{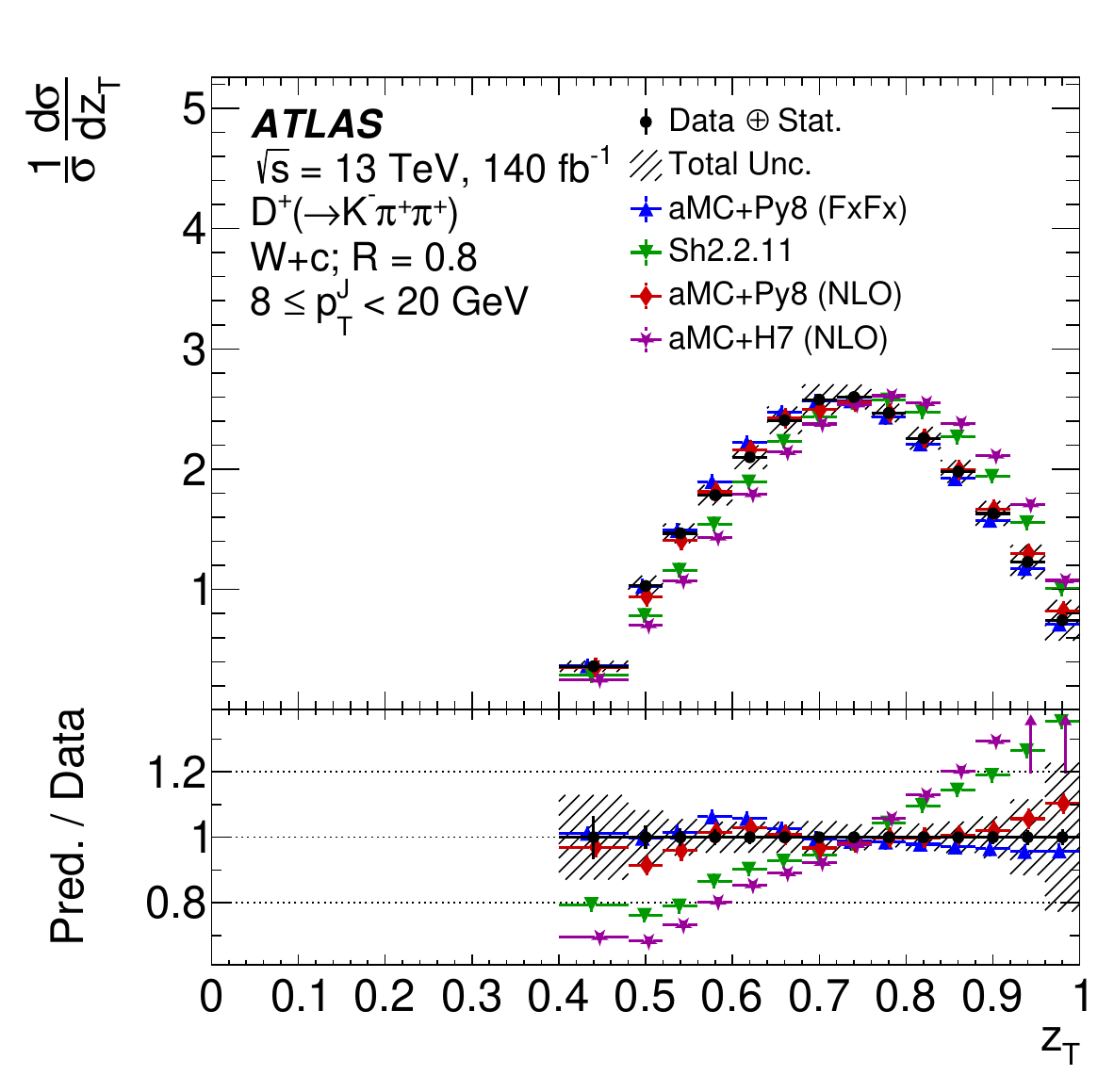}
}
\subfloat[]{
\includegraphics[width=0.24\textwidth]{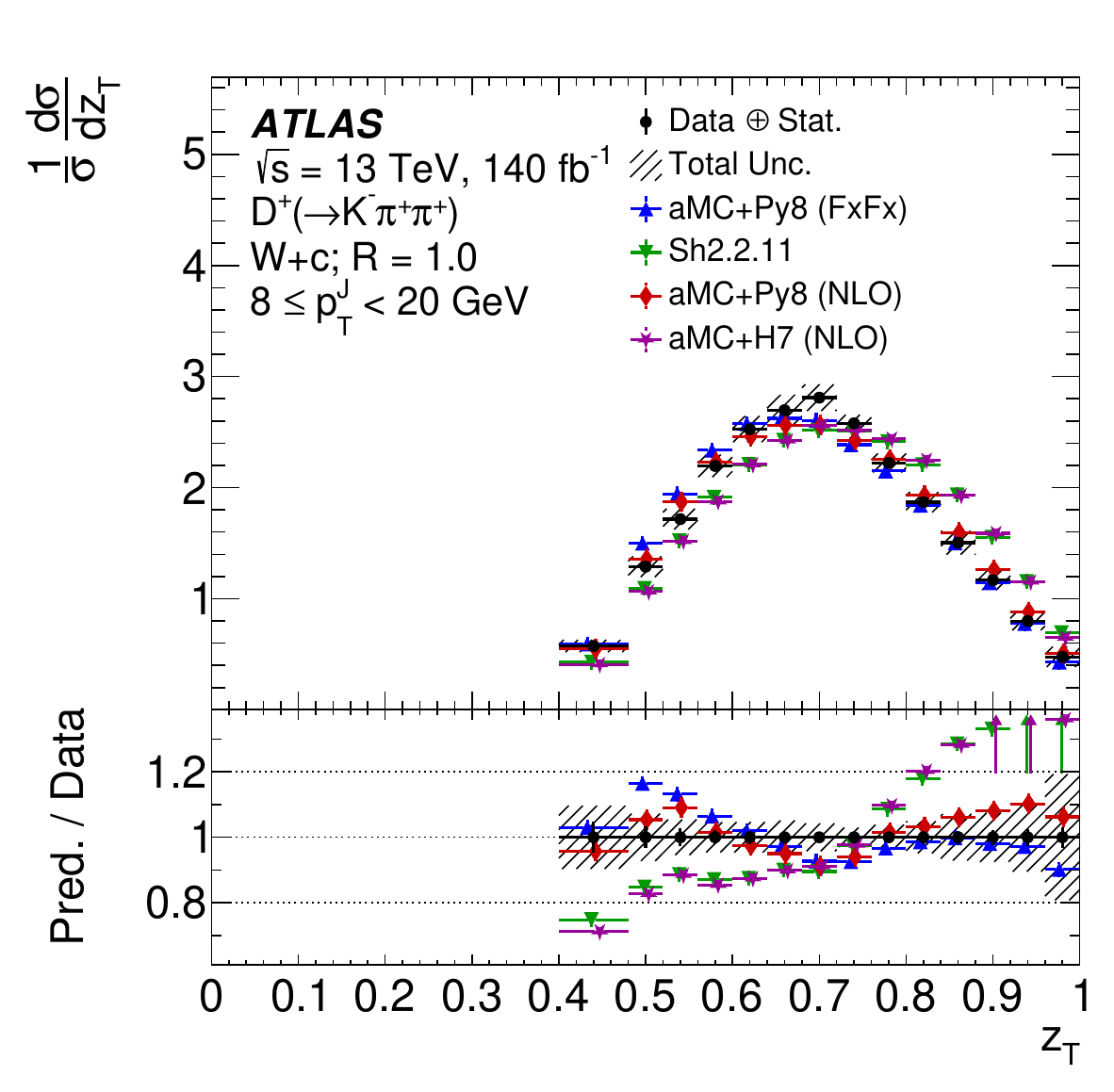}
}
\\
{\def\theHsubfigure{\theHfigure.phantom.\arabic{subfigure}}%
\subfloat{
\hspace*{0.24\textwidth}
\relax
}\addtocounter{subfigure}{-1}}%
\subfloat[]{
\includegraphics[width=0.24\textwidth]{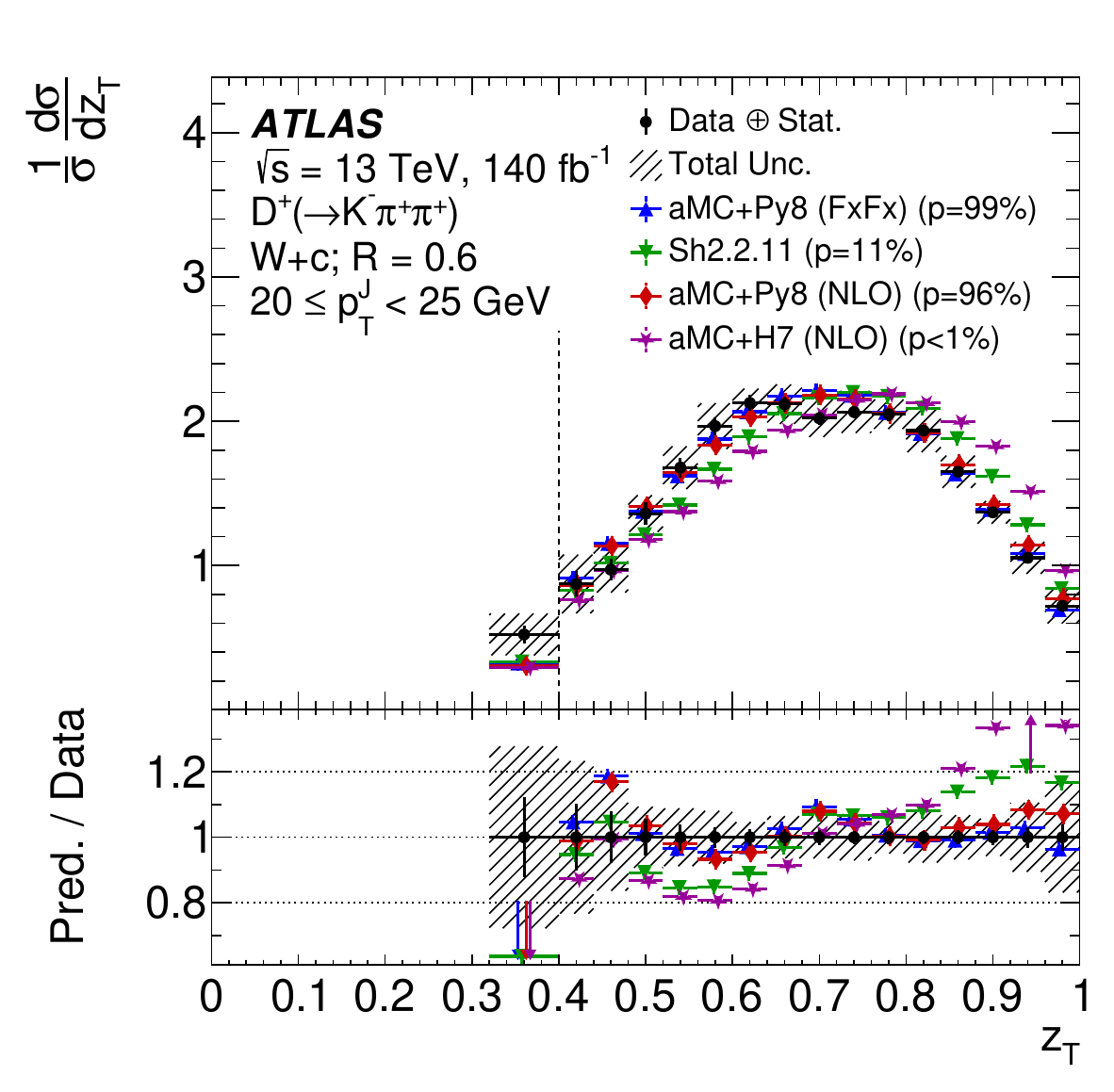}
}
\subfloat[]{
\includegraphics[width=0.24\textwidth]{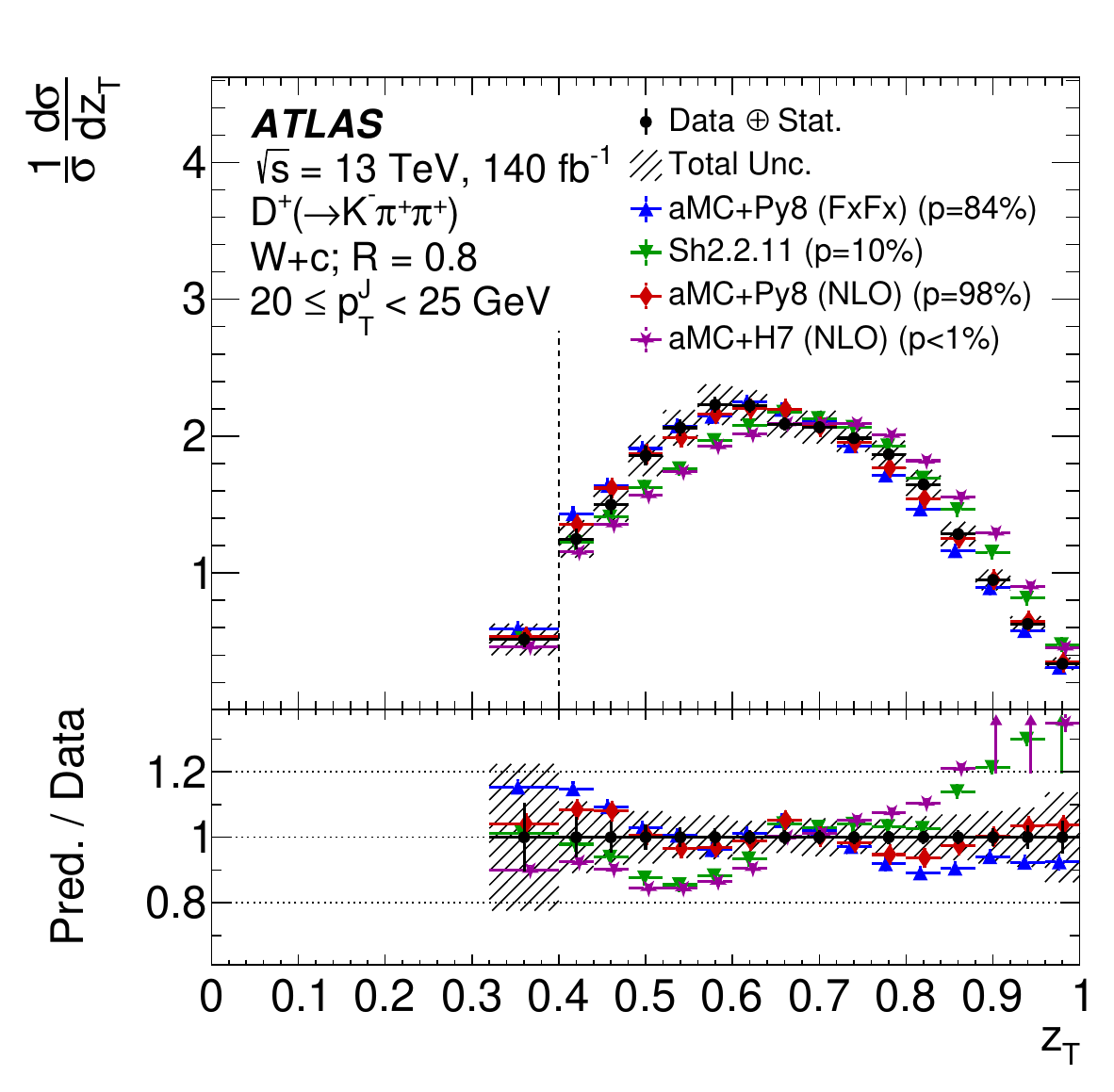}
}
\subfloat[]{
\includegraphics[width=0.24\textwidth]{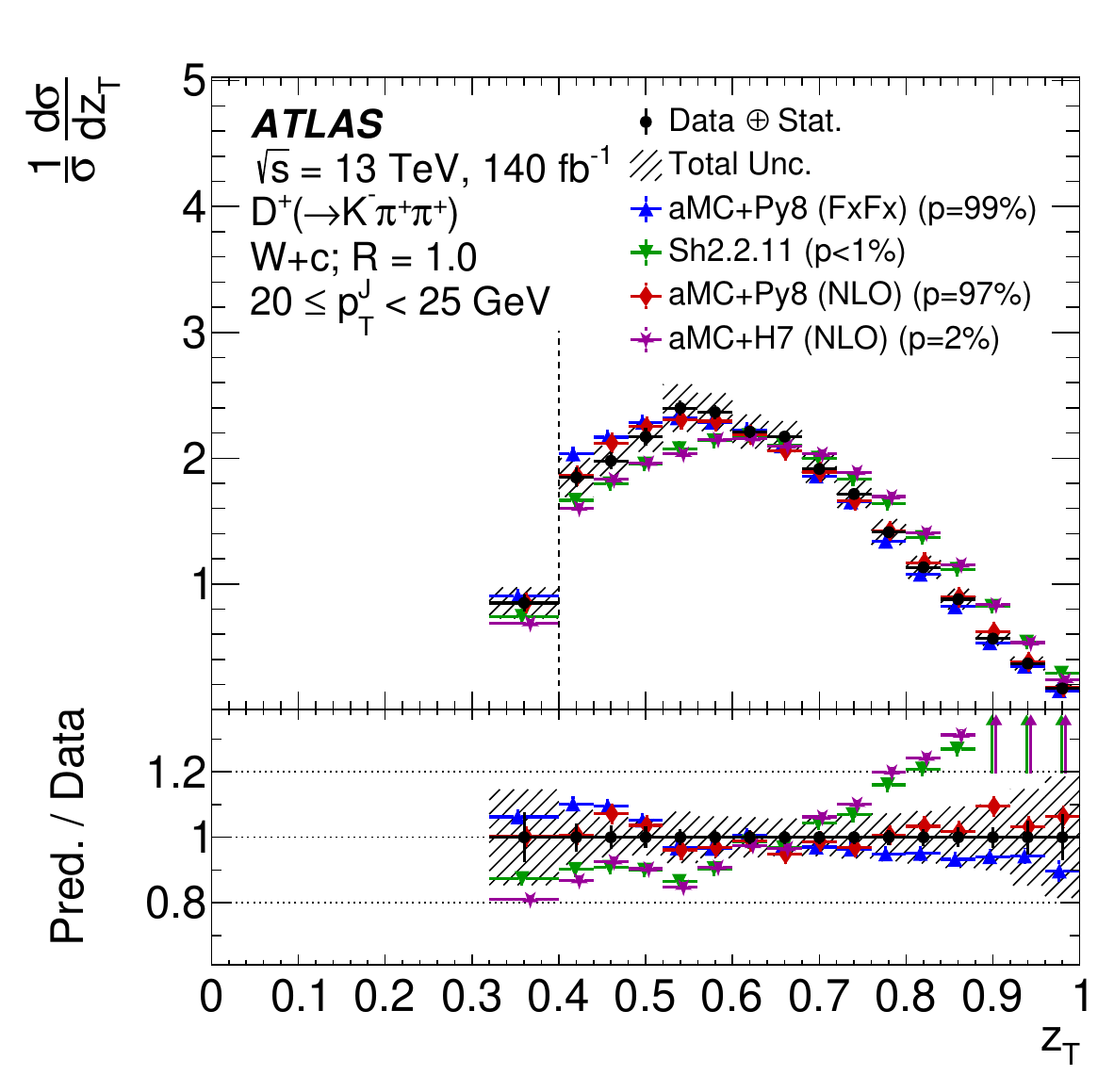}
}
\\
\subfloat[]{
\includegraphics[width=0.24\textwidth]{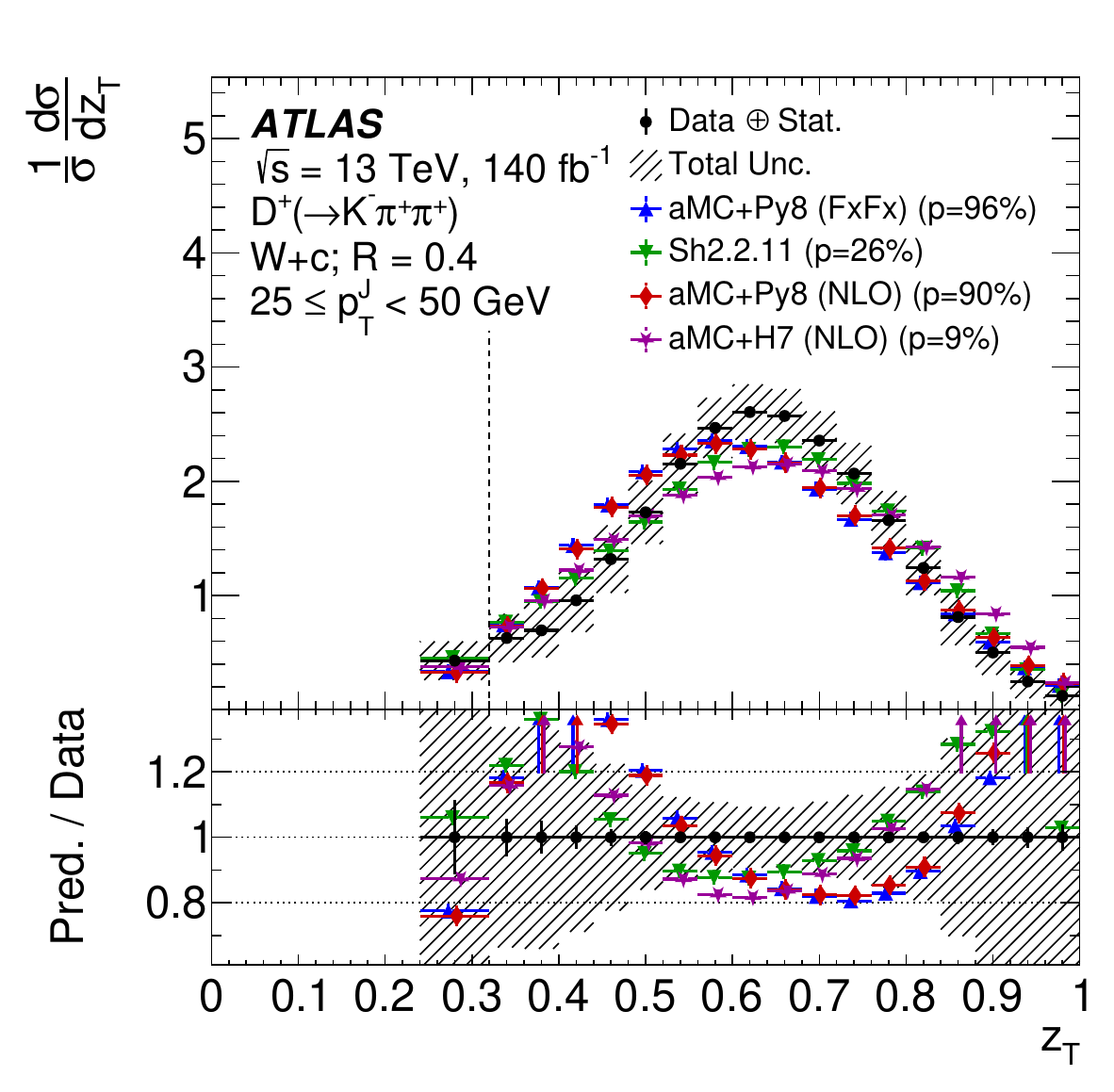}
}
\subfloat[]{
\includegraphics[width=0.24\textwidth]{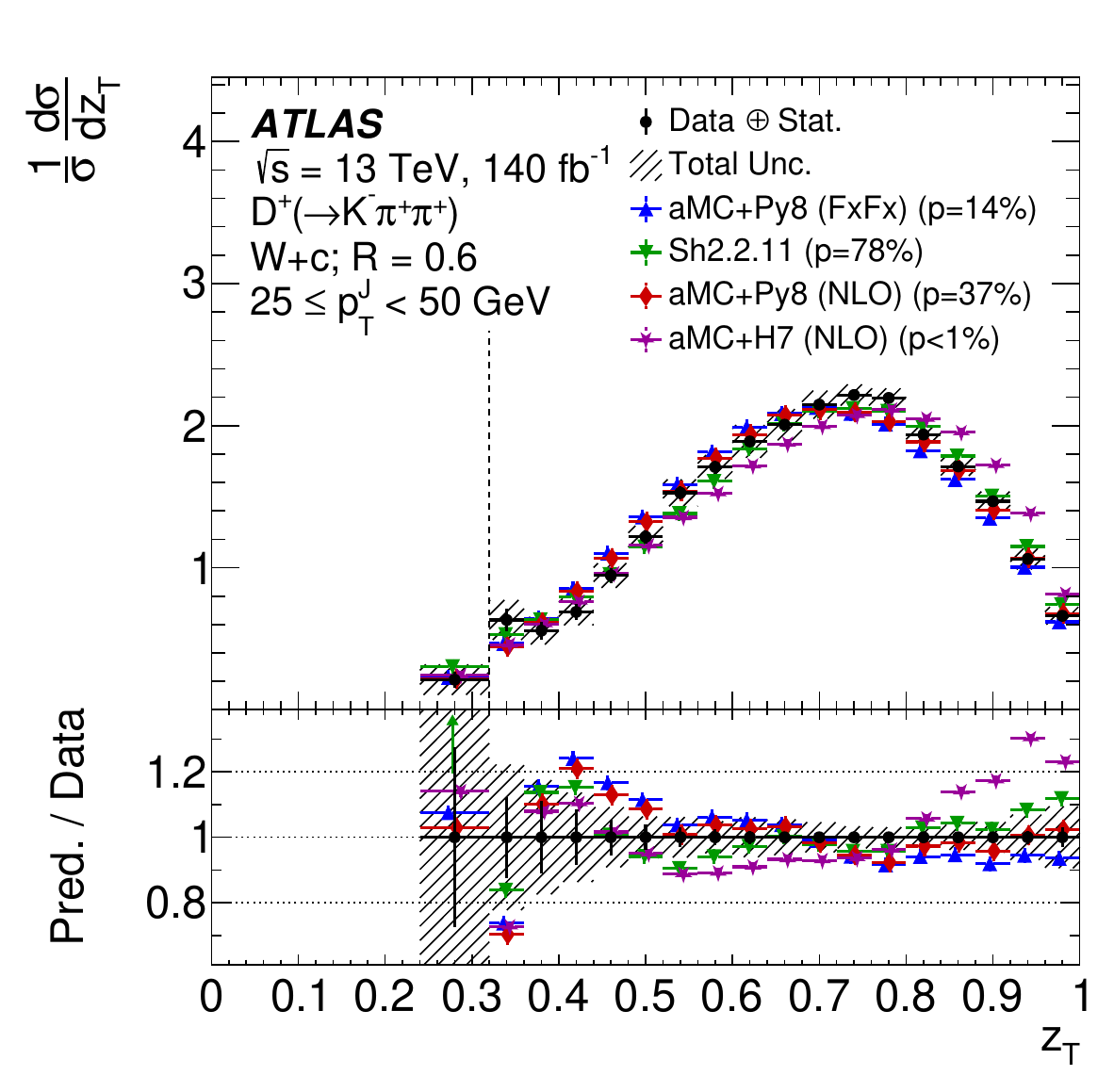}
}
\subfloat[]{
\includegraphics[width=0.24\textwidth]{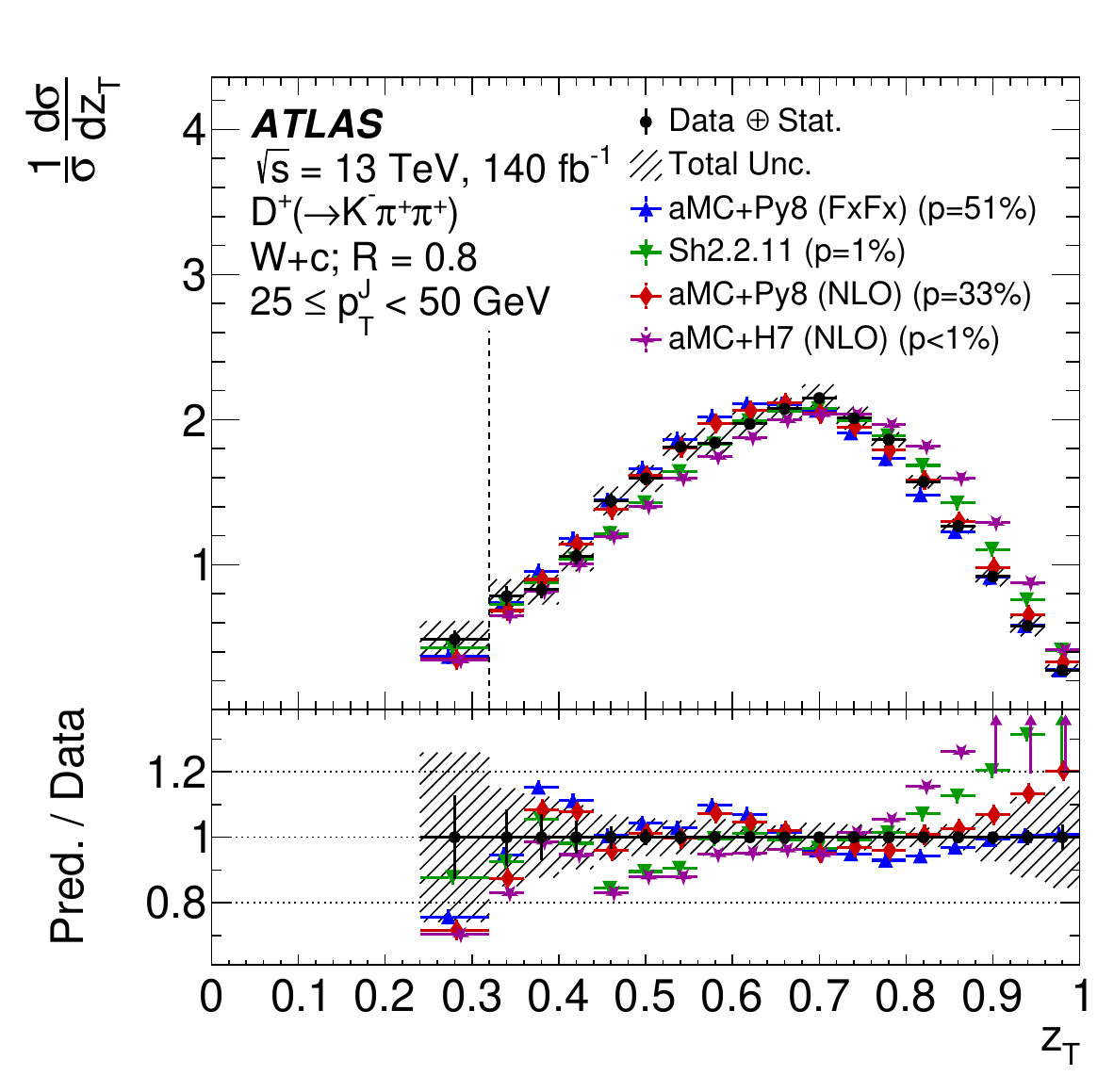}
}
\subfloat[]{
\includegraphics[width=0.24\textwidth]{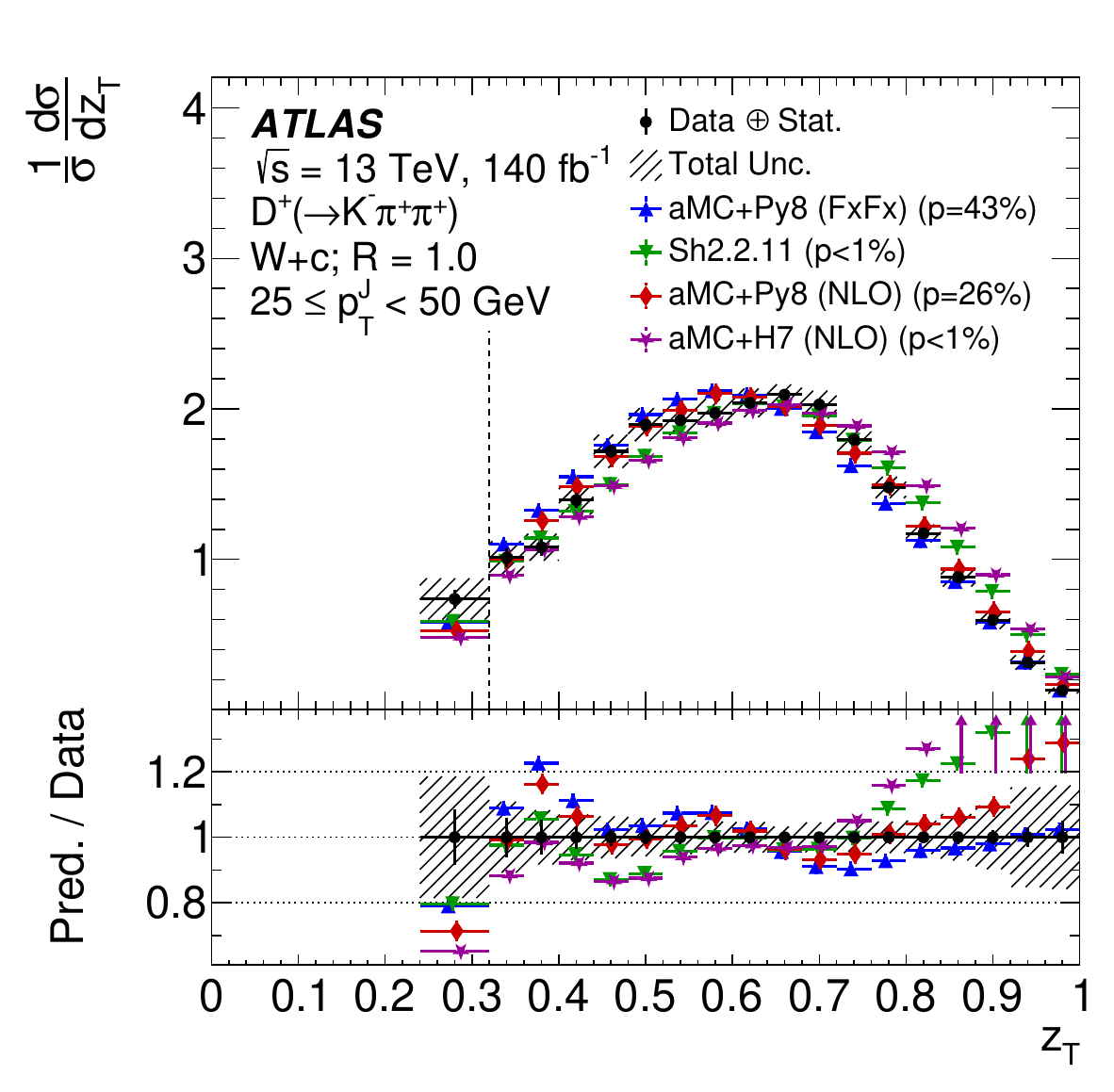}
}
\\
\subfloat[]{
\includegraphics[width=0.24\textwidth]{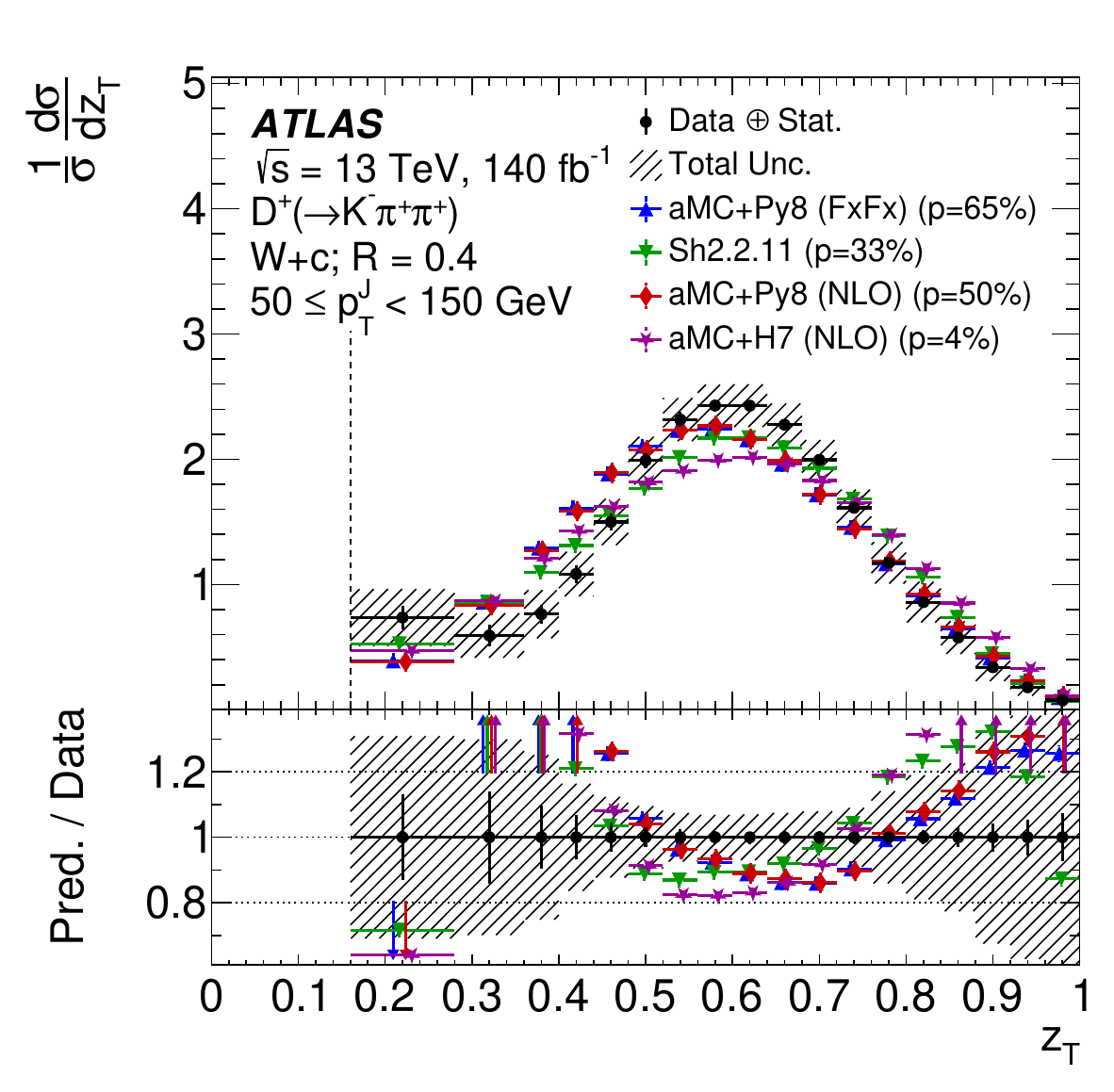}
}
\subfloat[]{
\includegraphics[width=0.24\textwidth]{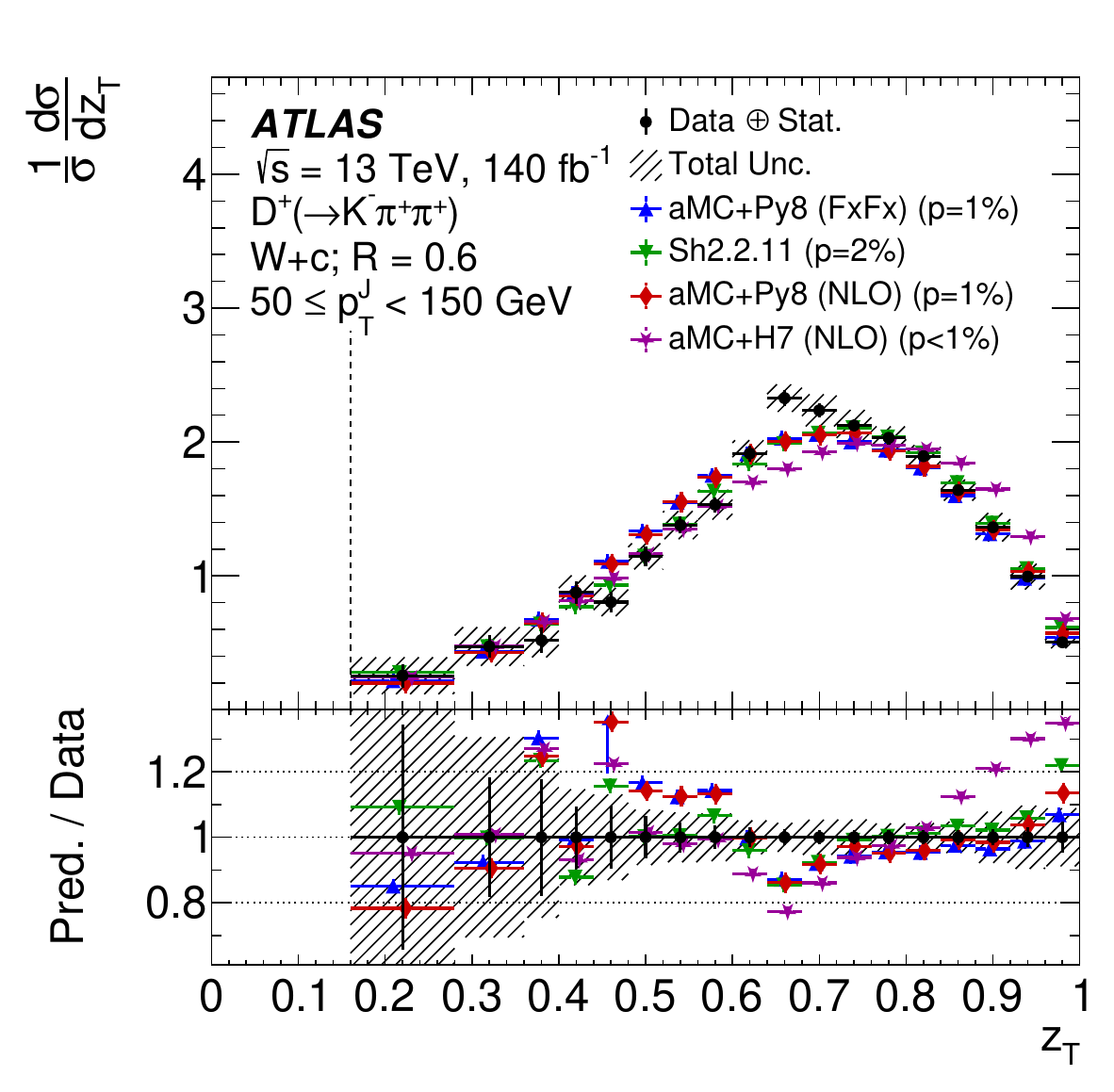}
}
\subfloat[]{
\includegraphics[width=0.24\textwidth]{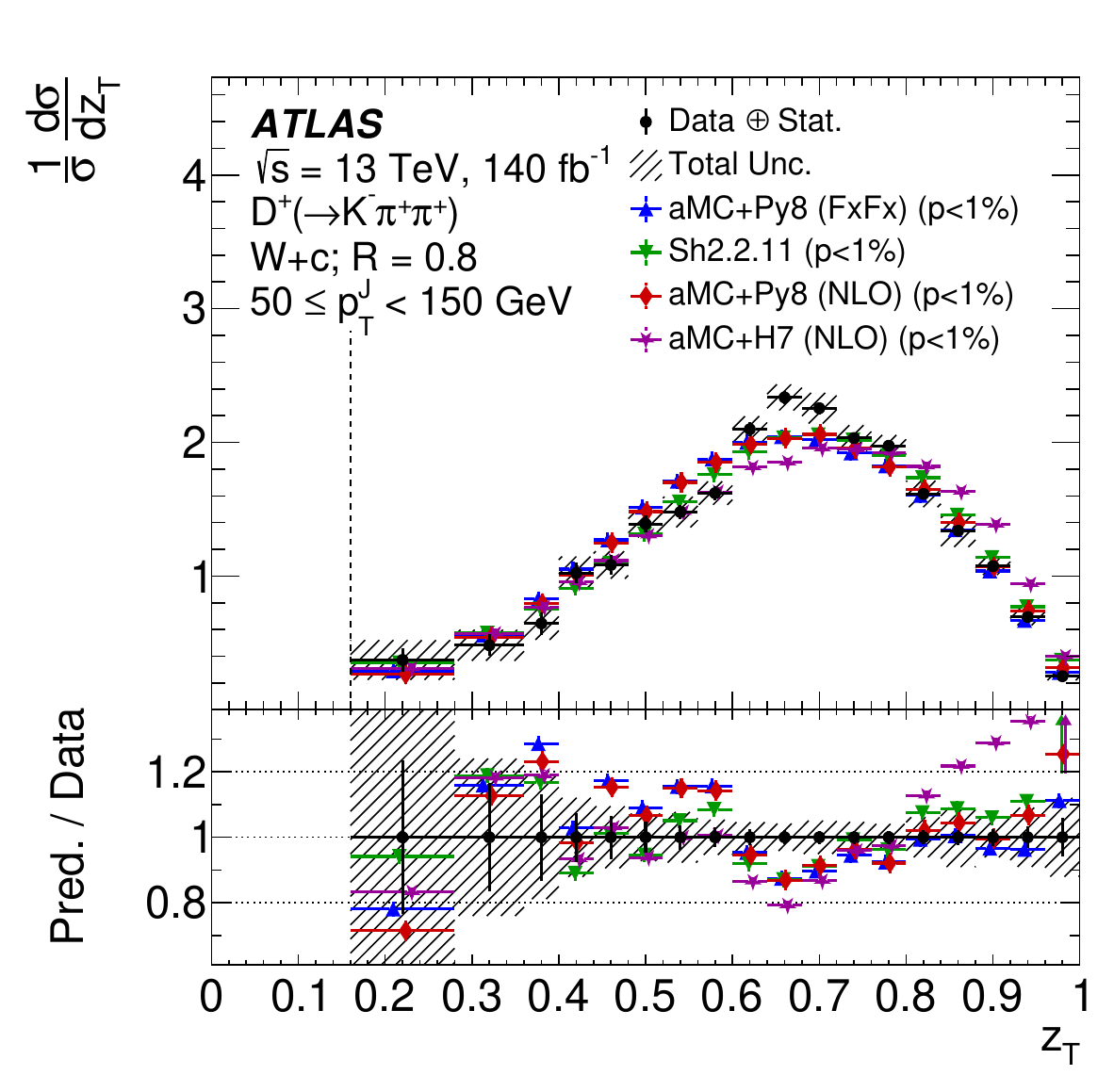}
}
\subfloat[]{
\includegraphics[width=0.24\textwidth]{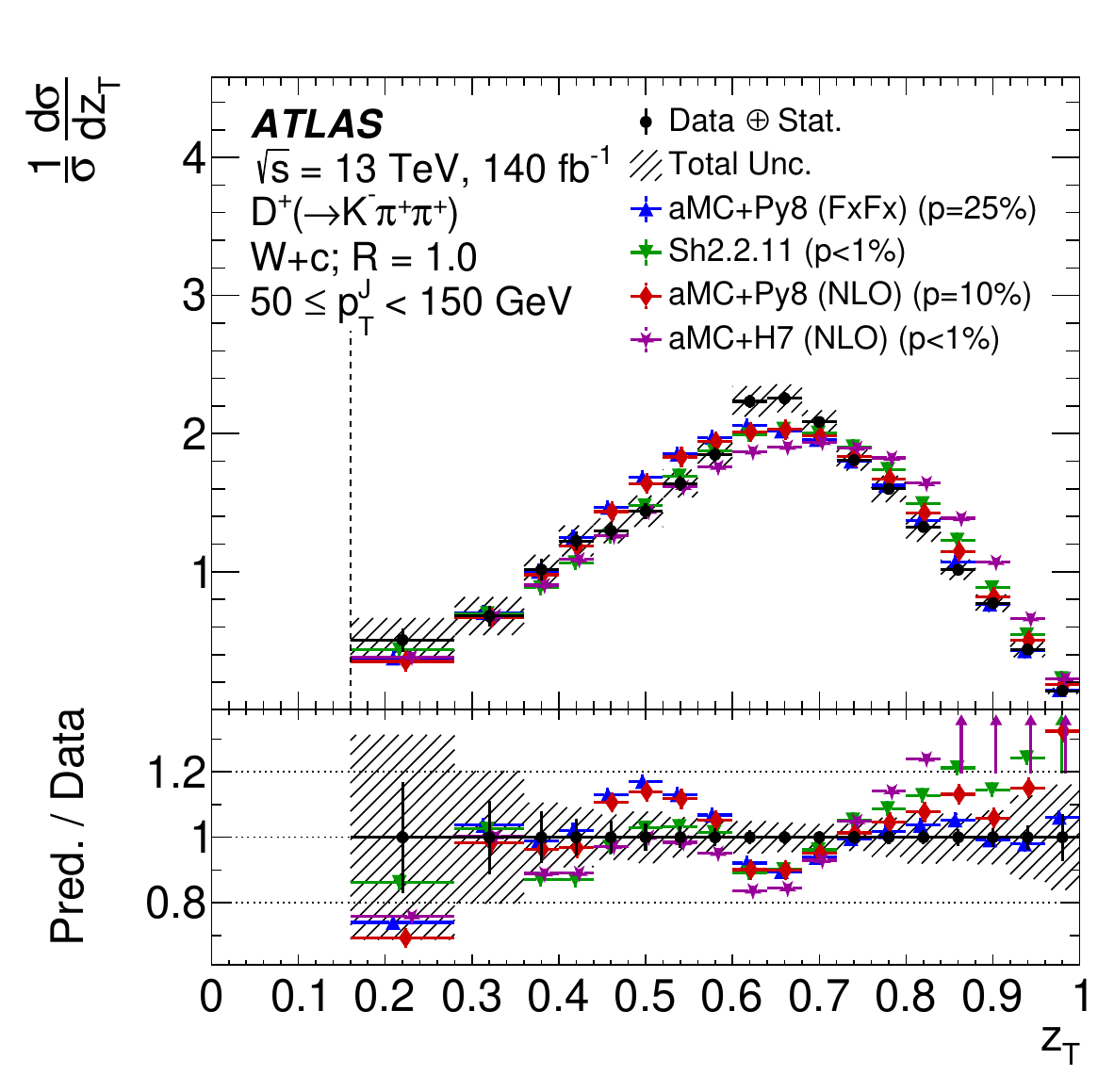}
}
\\
\caption{Normalised differential cross section at particle level of the fragmentation variable \zt for the 0-tag \Dplus region.
The rows show the \ptJ intervals 8--20, 20--25, 25--50 and 50--150~\GeV (top to bottom); the columns show the $R=0.4$ particle jets and the $R=0.6$, 0.8 and 1.0 \chjets (left to right).
Measurements are not provided for $R=0.4$ particle jets with $\ptJ < 25$~\GeV.
The vertical dotted lines indicate the minimum value of the fragmentation variable that is accessible to all jets in the \ptJ interval.
The hatched bands show the total uncertainty; the $p$-values in the legends ($\ptJ \geq \SI{20}{\GeV}$) are the $\chi^2$ probabilities of the compatibility of the data with the corresponding MC prediction, as defined in \Sect{\ref{sec:results:compatibility}}.
Arrows in the ratio panels indicate predictions outside the displayed range.
}
\label{fig:results:Dplus_0tag-zt}
\end{figure}

\begin{figure}[tbph]
\centering
\subfloat[]{
\includegraphics[width=0.32\textwidth]{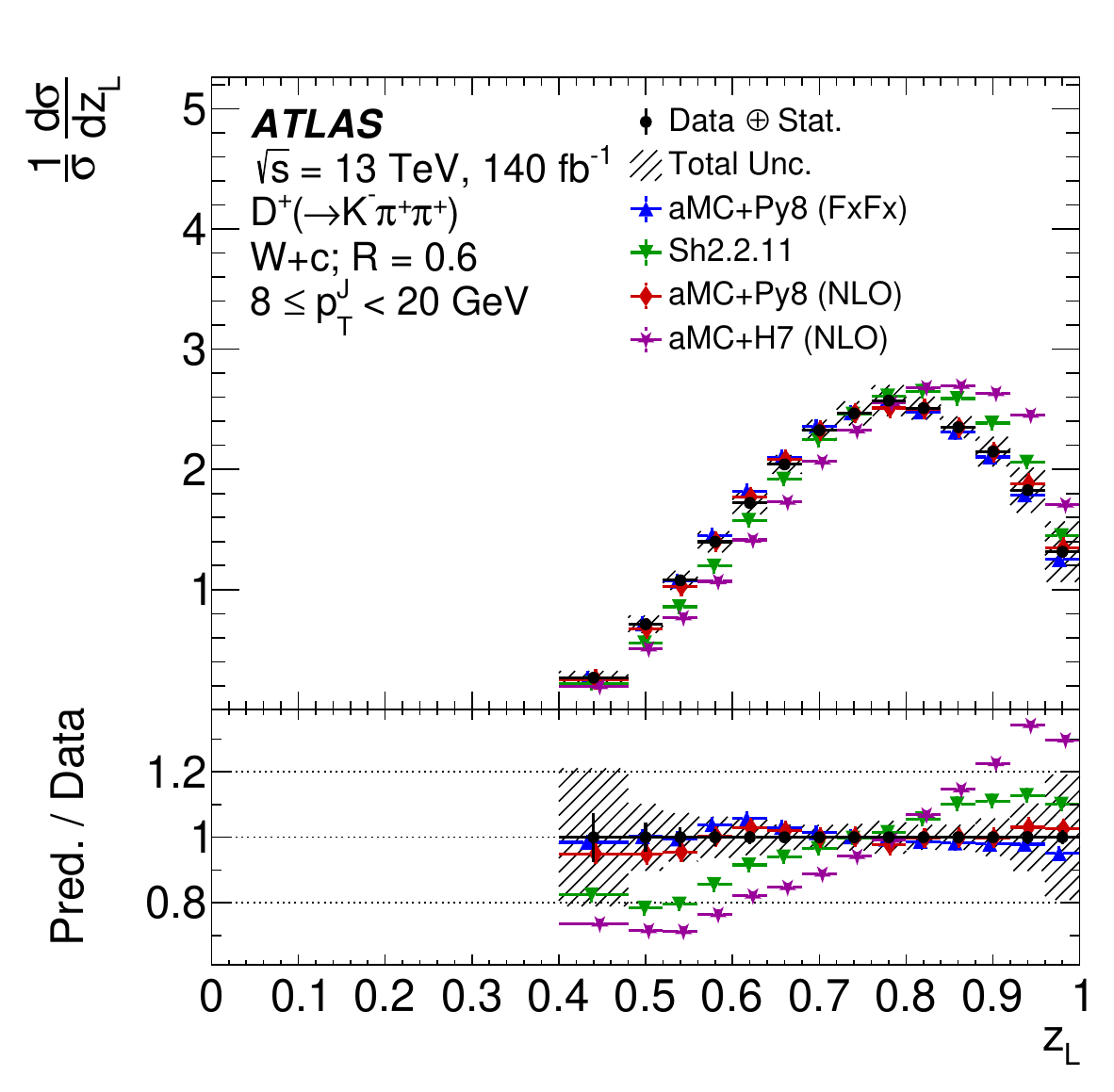}
}
\subfloat[]{
\includegraphics[width=0.32\textwidth]{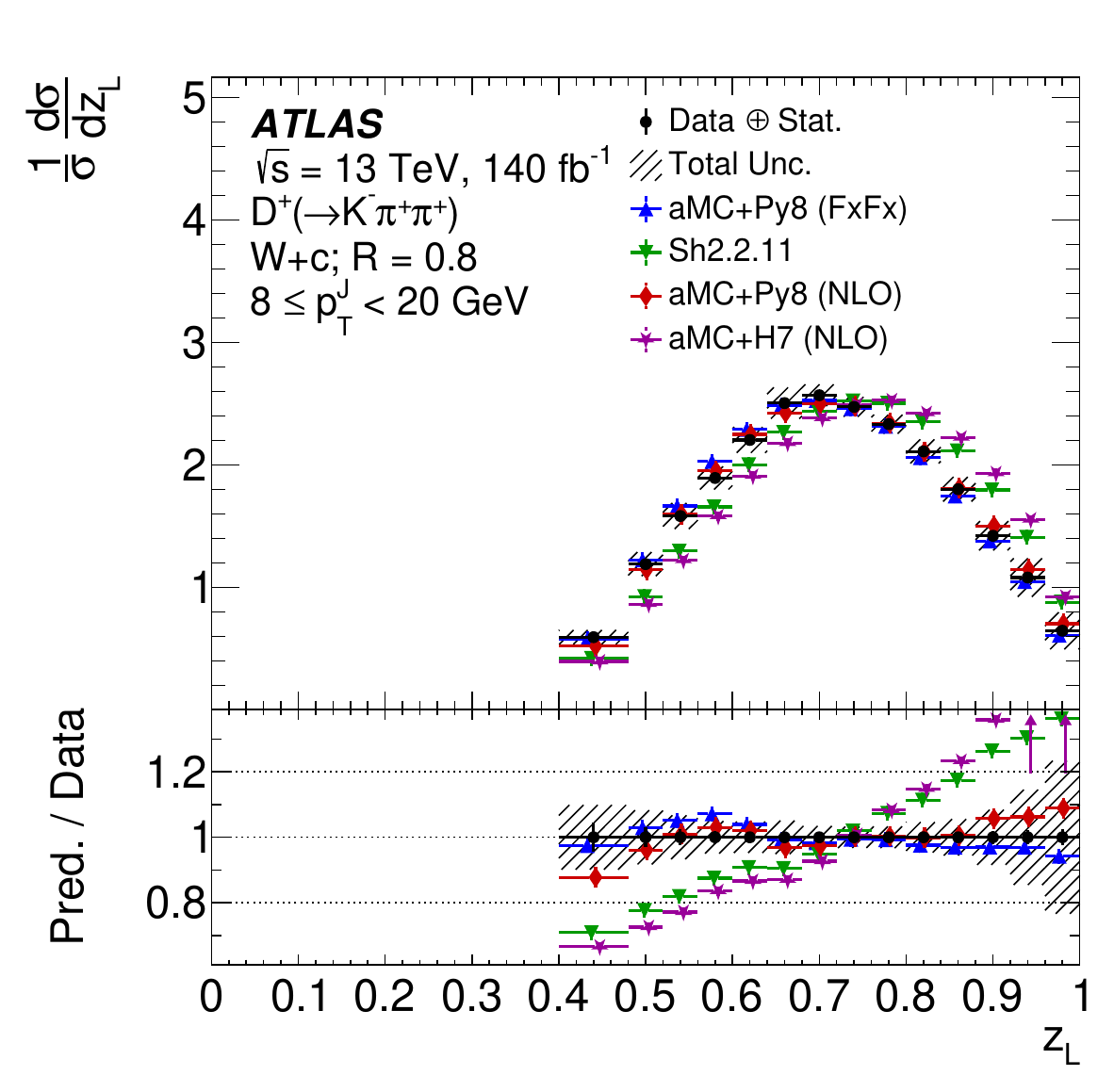}
}
\subfloat[]{
\includegraphics[width=0.32\textwidth]{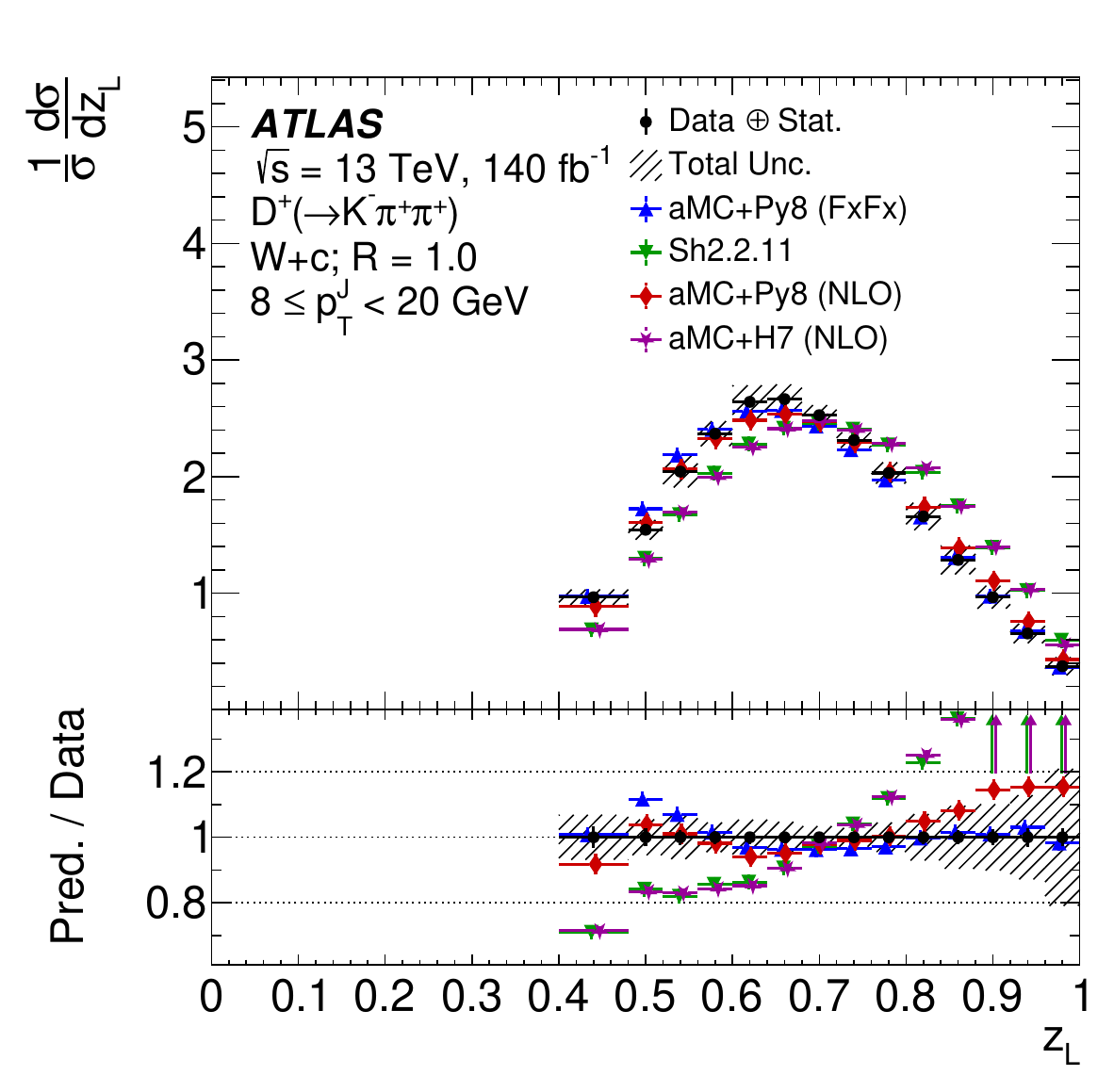}
}
\\
\subfloat[]{
\includegraphics[width=0.32\textwidth]{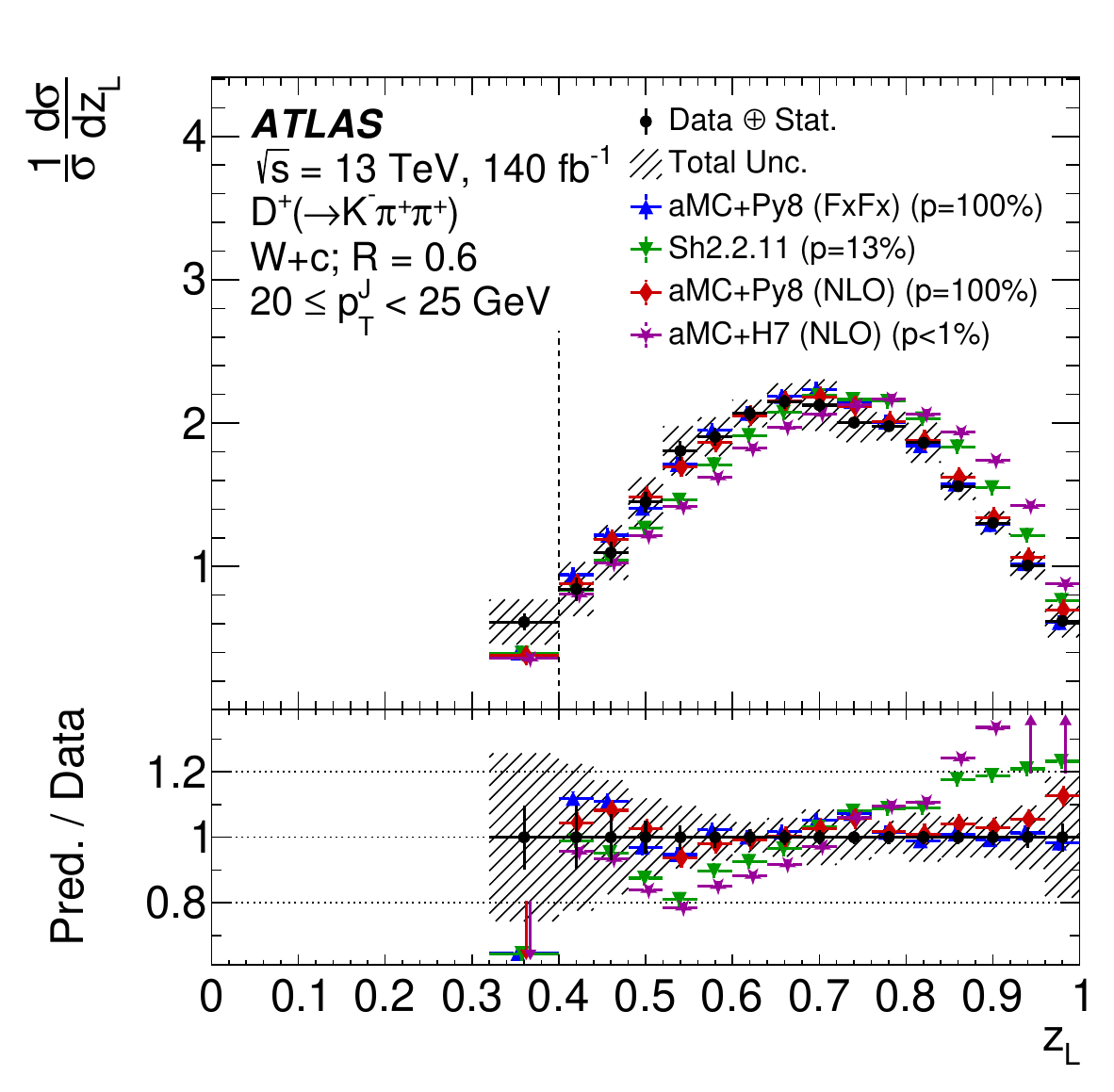}
}
\subfloat[]{
\includegraphics[width=0.32\textwidth]{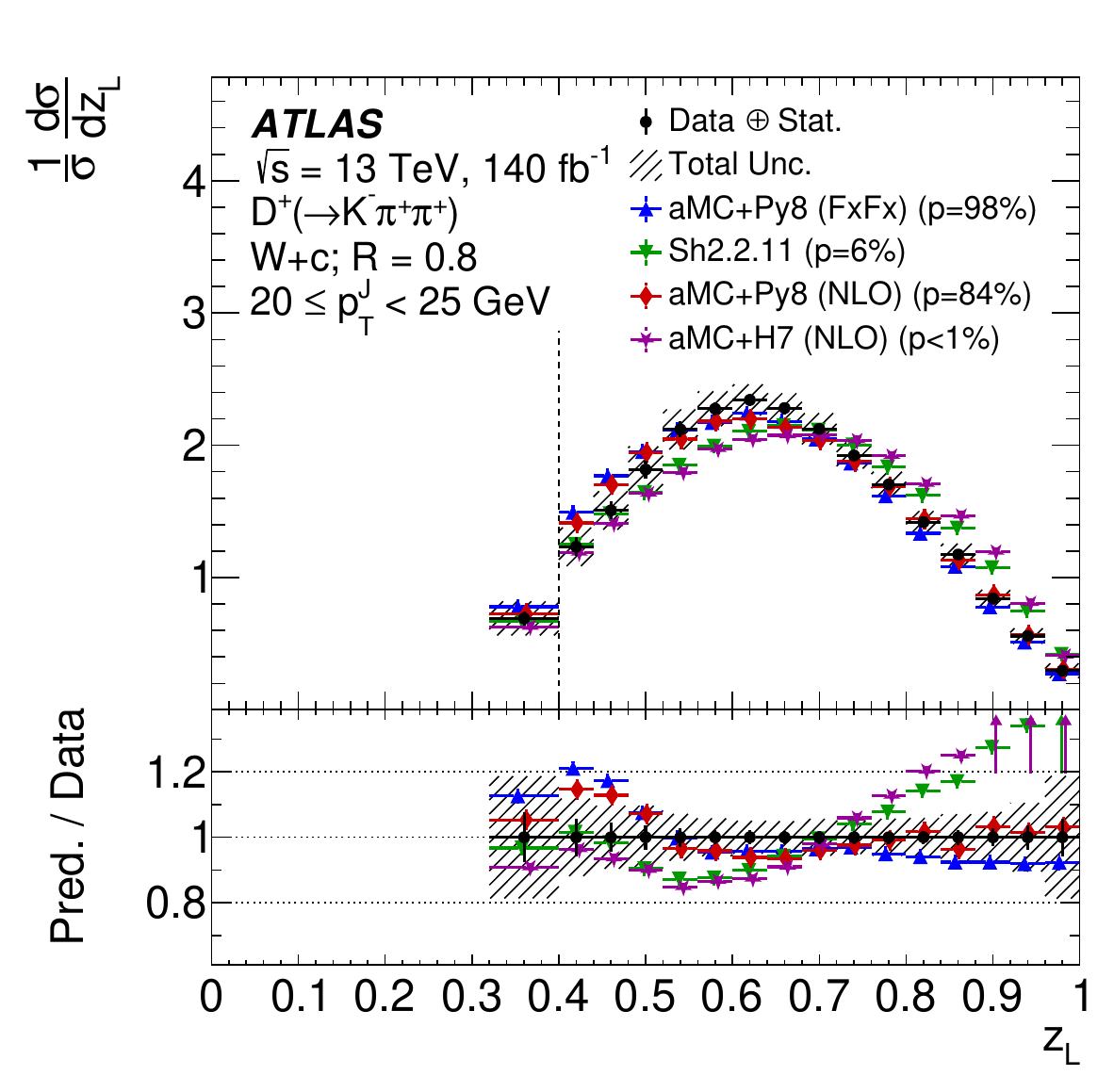}
}
\subfloat[]{
\includegraphics[width=0.32\textwidth]{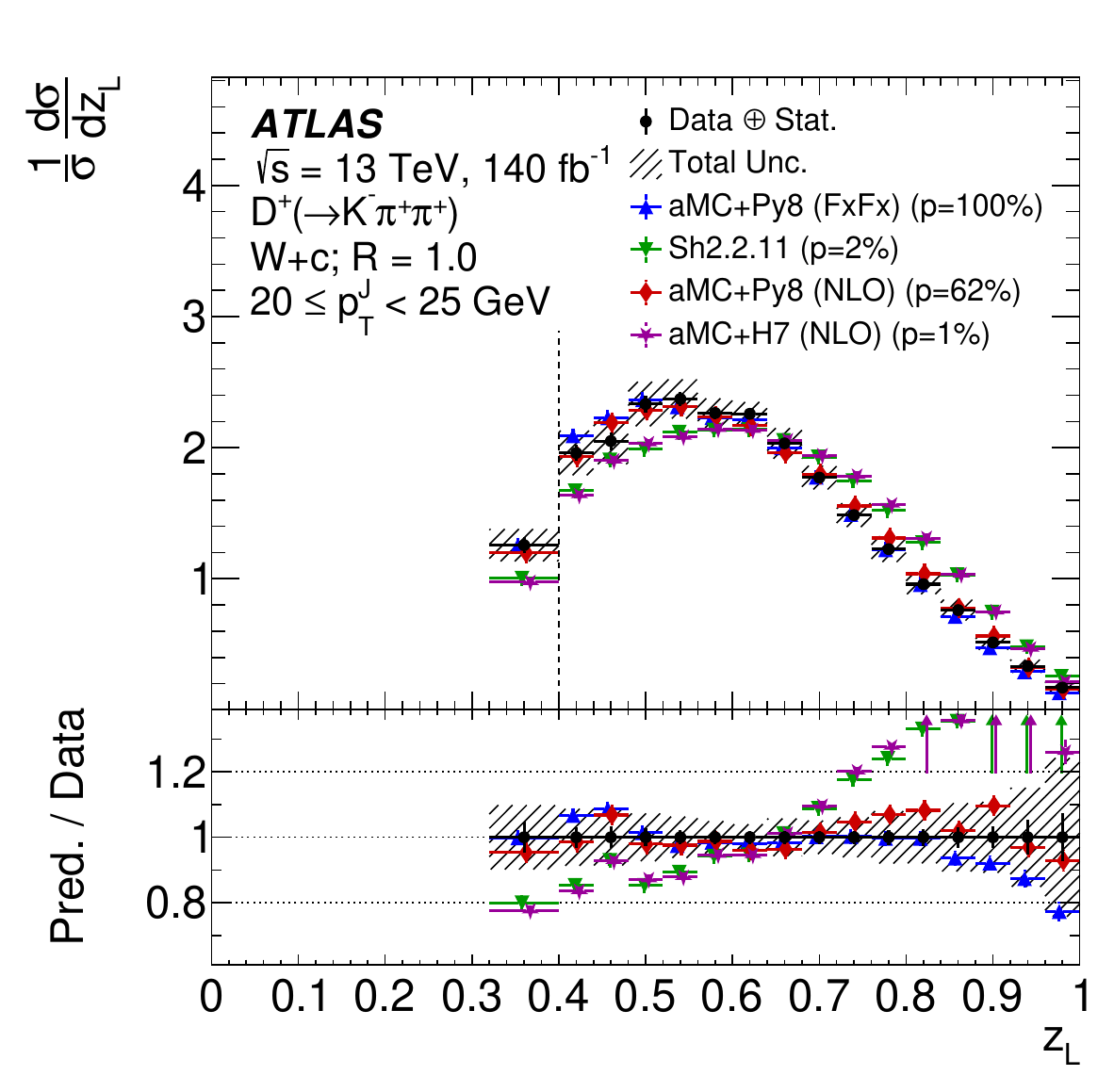}
}
\\
\caption{Normalised differential cross section at particle level of the fragmentation variable \zl for the 0-tag \Dplus region,
for $8 \le \ptJ < 20$~\GeV (top row) and $20 \le \ptJ < 25$~\GeV (bottom row), for the $R=0.6$, 0.8 and 1.0 \chjets (left to right).
Measurements are not provided for $R=0.4$ particle jets with $\ptJ < 25$~\GeV.
The higher \ptJ intervals are shown in \Figrange{\ref{fig:resultsSection:Dplus_bin3}}{\ref{fig:resultsSection:Dplus_bin4_ttbar}} and, for $R=0.8$, in \Fig{\ref{fig:results:Dplus_R8-bin34}}.
The vertical dotted lines indicate the minimum value of the fragmentation variable that is accessible to all jets in the \ptJ interval.
The hatched bands show the total uncertainty; the $p$-values in the legends ($\ptJ \geq \SI{20}{\GeV}$) are the $\chi^2$ probabilities of the compatibility of the data with the corresponding MC prediction, as defined in \Sect{\ref{sec:results:compatibility}}.
Arrows in the ratio panels indicate predictions outside the displayed range.
}
\label{fig:results:Dplus_0tag-zl}
\end{figure}

\begin{figure}[tbph]
\centering
\subfloat[]{
\includegraphics[width=0.32\textwidth]{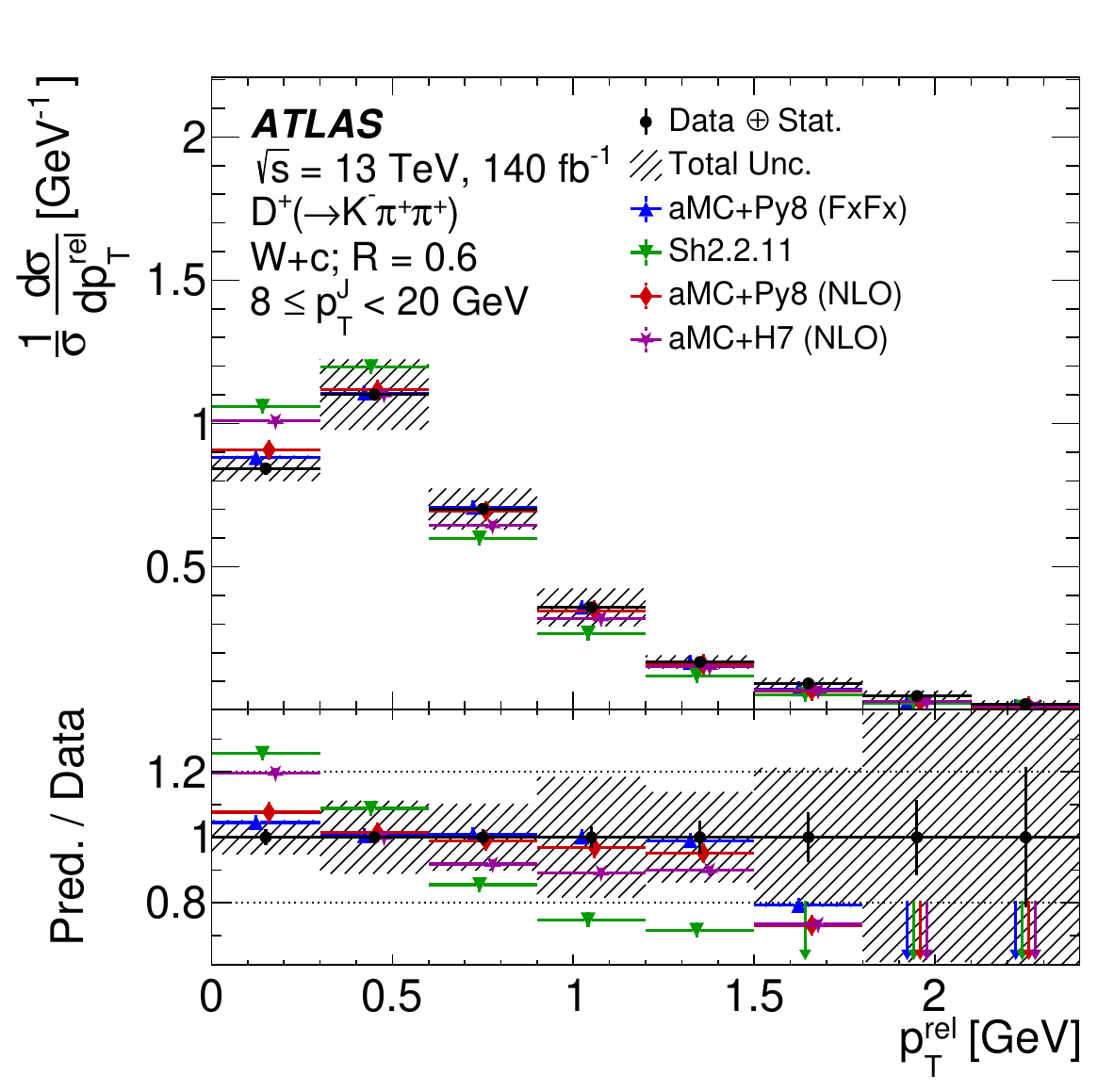}
}
\subfloat[]{
\includegraphics[width=0.32\textwidth]{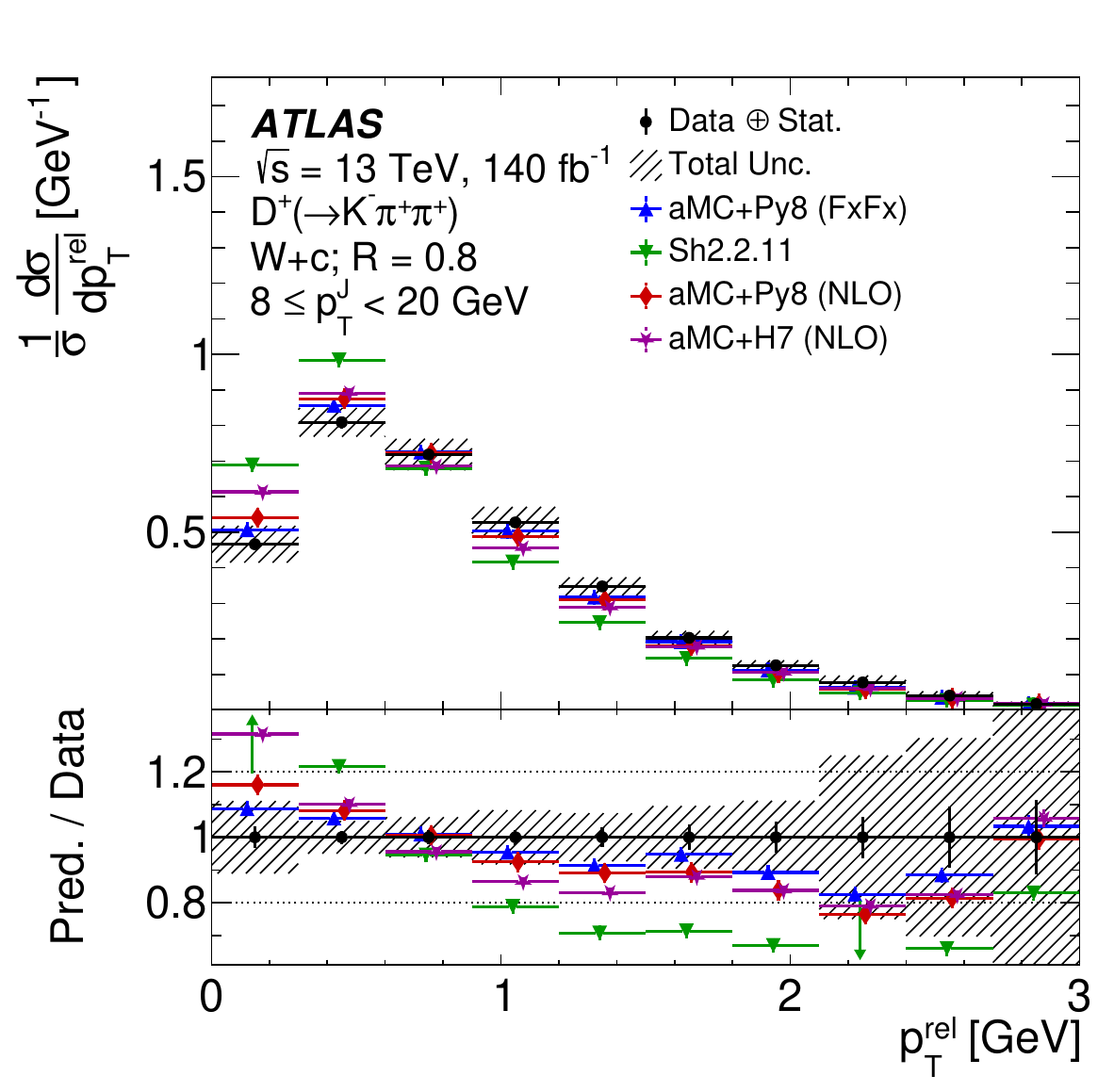}
}
\subfloat[]{
\includegraphics[width=0.32\textwidth]{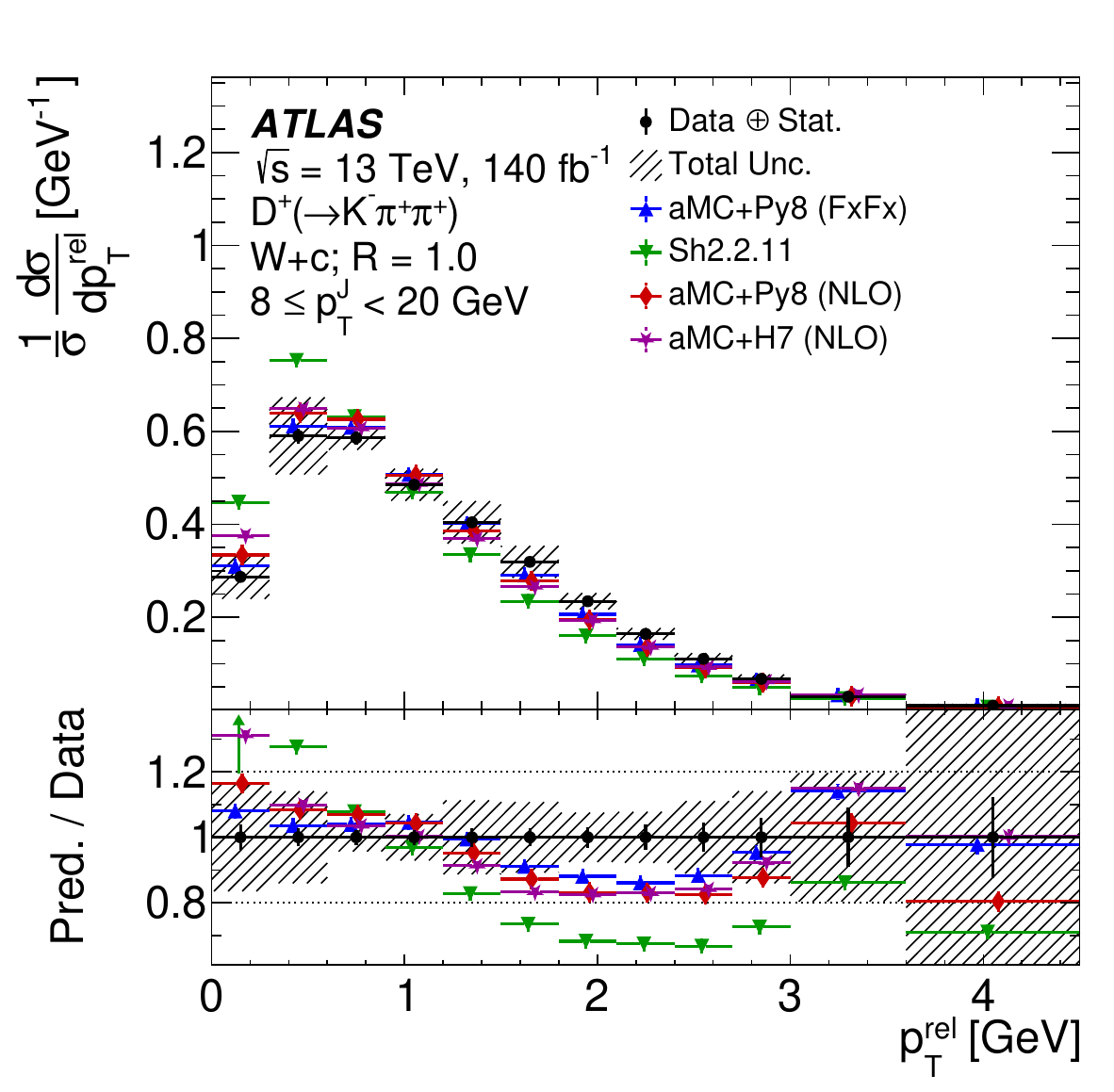}
}
\\
\subfloat[]{
\includegraphics[width=0.32\textwidth]{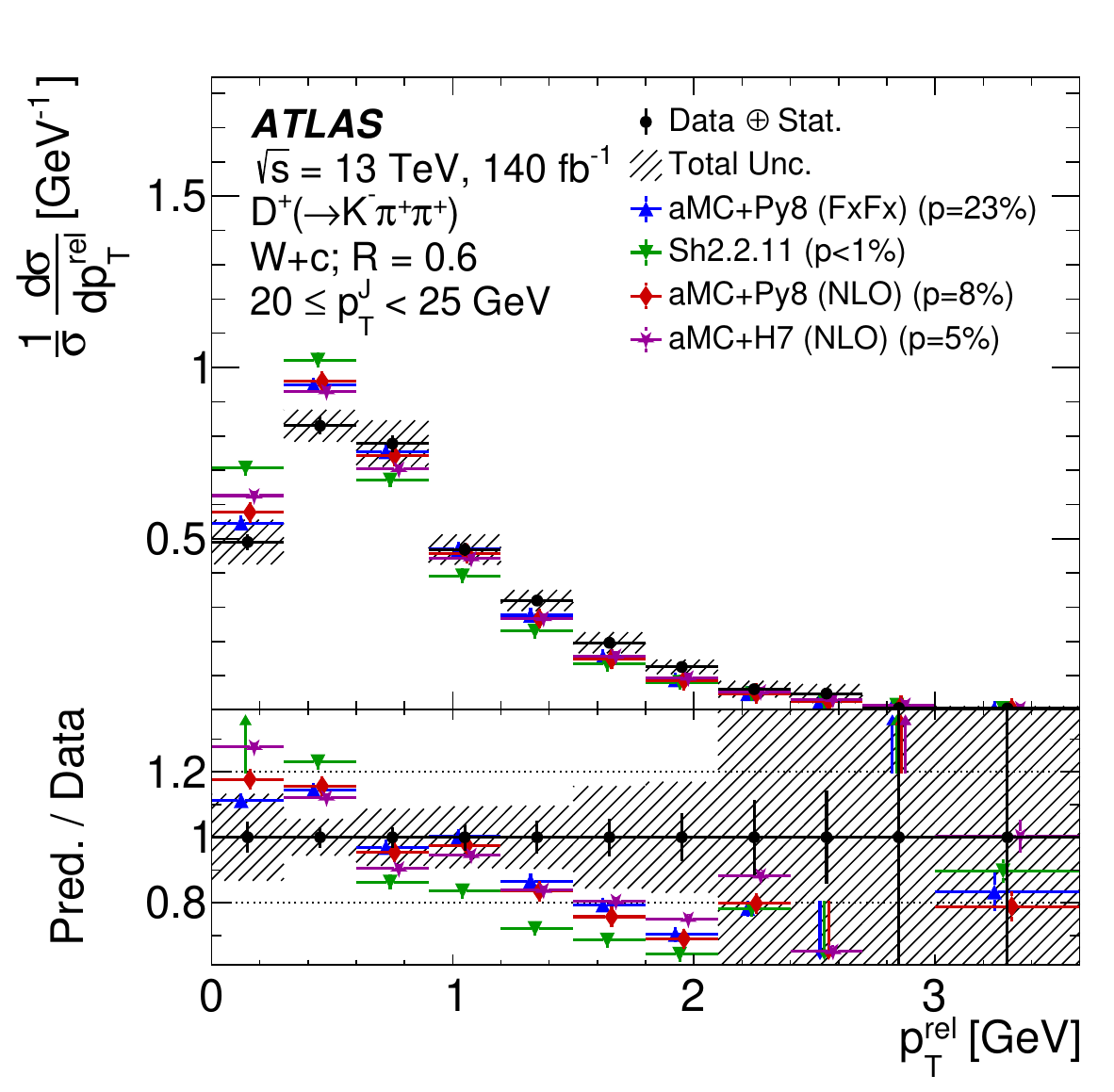}
}
\subfloat[]{
\includegraphics[width=0.32\textwidth]{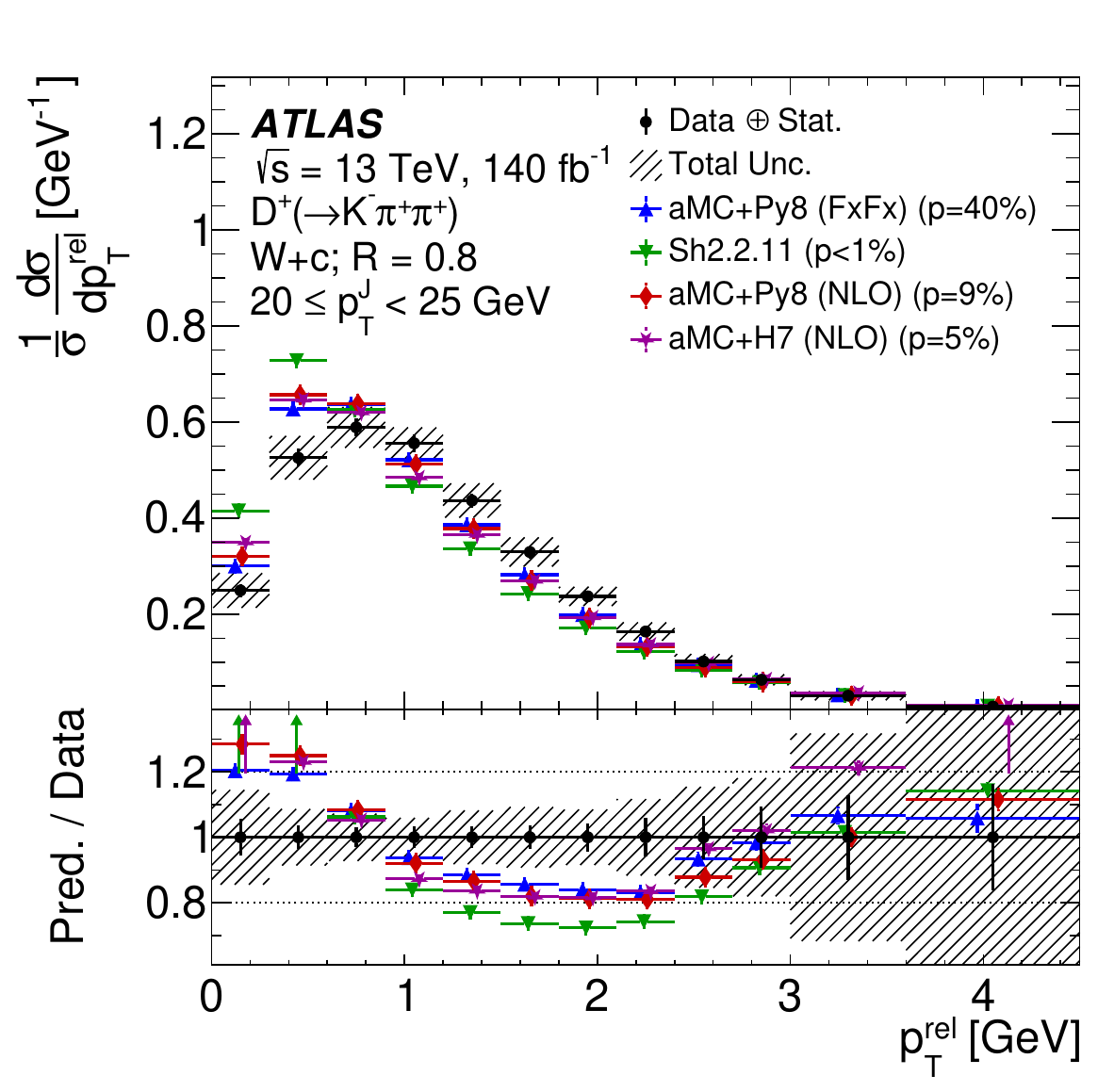}
}
\subfloat[]{
\includegraphics[width=0.32\textwidth]{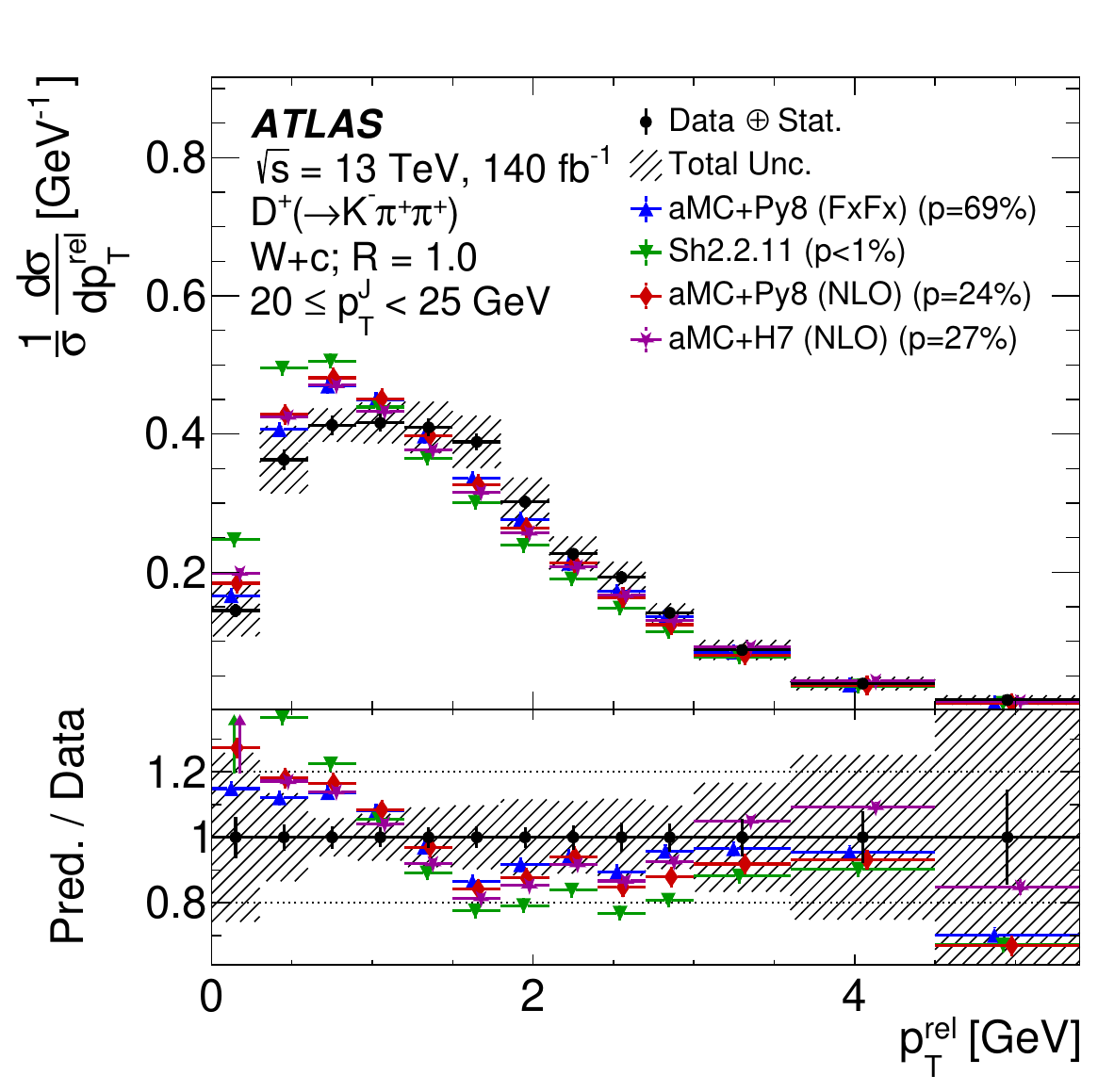}
}
\\
\caption{Normalised differential cross section at particle level of the fragmentation variable \ptRel for the 0-tag \Dplus region,
for $8 \le \ptJ < 20$~\GeV (top row) and $20 \le \ptJ < 25$~\GeV (bottom row), for the $R=0.6$, 0.8 and 1.0 \chjets (left to right).
Measurements are not provided for $R=0.4$ particle jets with $\ptJ < 25$~\GeV.
The higher \ptJ intervals are shown in \Figrange{\ref{fig:resultsSection:Dplus_bin3}}{\ref{fig:resultsSection:Dplus_bin4_ttbar}} and, for $R=0.8$, in \Fig{\ref{fig:results:Dplus_R8-bin34}}.
The vertical dotted lines indicate the minimum value of the fragmentation variable that is accessible to all jets in the \ptJ interval.
The hatched bands show the total uncertainty; the $p$-values in the legends ($\ptJ \geq \SI{20}{\GeV}$) are the $\chi^2$ probabilities of the compatibility of the data with the corresponding MC prediction, as defined in \Sect{\ref{sec:results:compatibility}}.
Arrows in the ratio panels indicate predictions outside the displayed range.
}
\label{fig:results:Dplus_0tag-ptRel}
\end{figure}

\begin{figure}[tbph]
\centering
{\def\theHsubfigure{\theHfigure.phantom.\arabic{subfigure}}%
\subfloat{
\hspace*{0.24\textwidth}
\relax
}\addtocounter{subfigure}{-1}}%
\subfloat[]{
\includegraphics[width=0.24\textwidth]{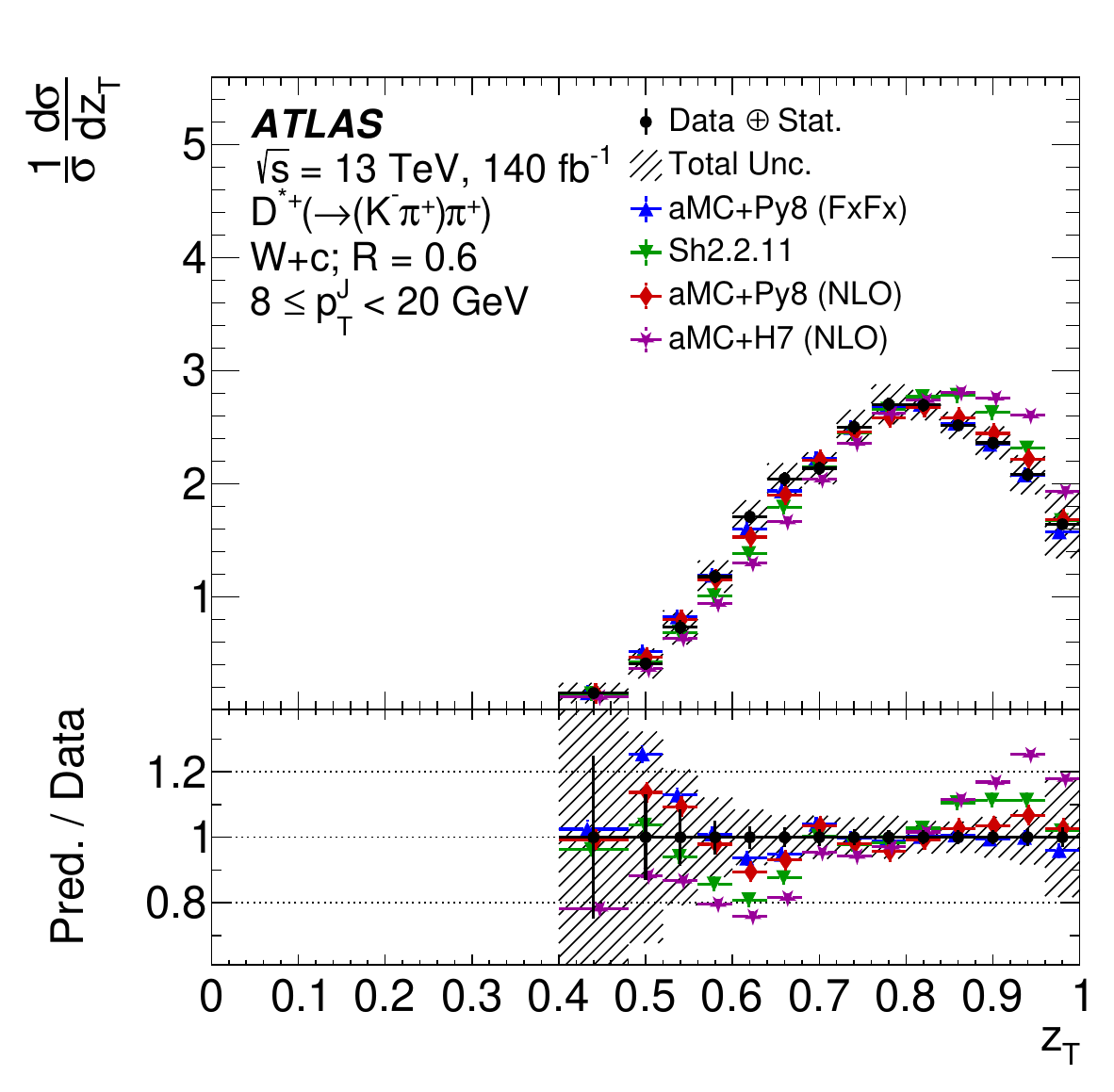}
}
\subfloat[]{
\includegraphics[width=0.24\textwidth]{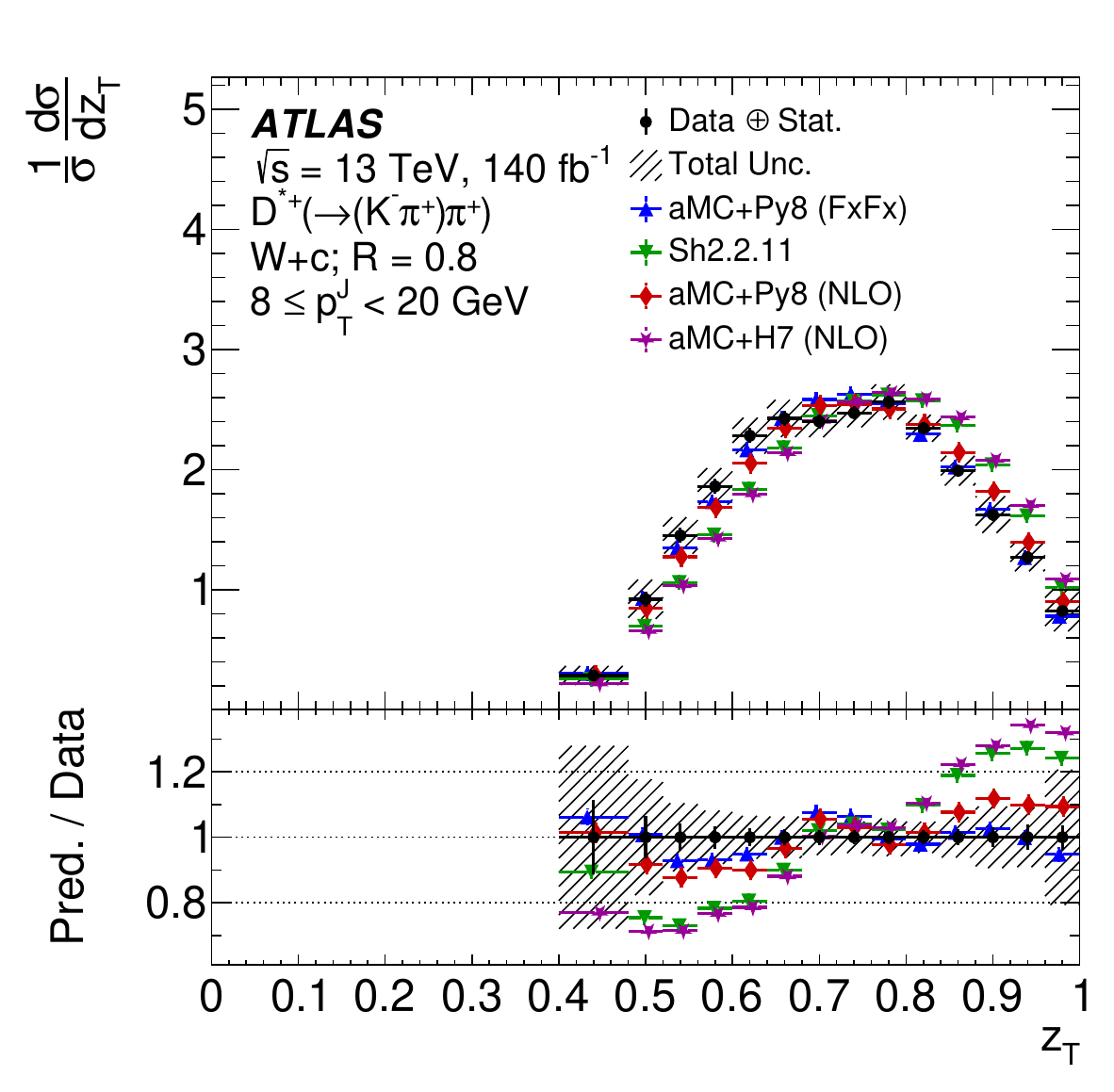}
}
\subfloat[]{
{\includegraphics[width=0.24\textwidth]{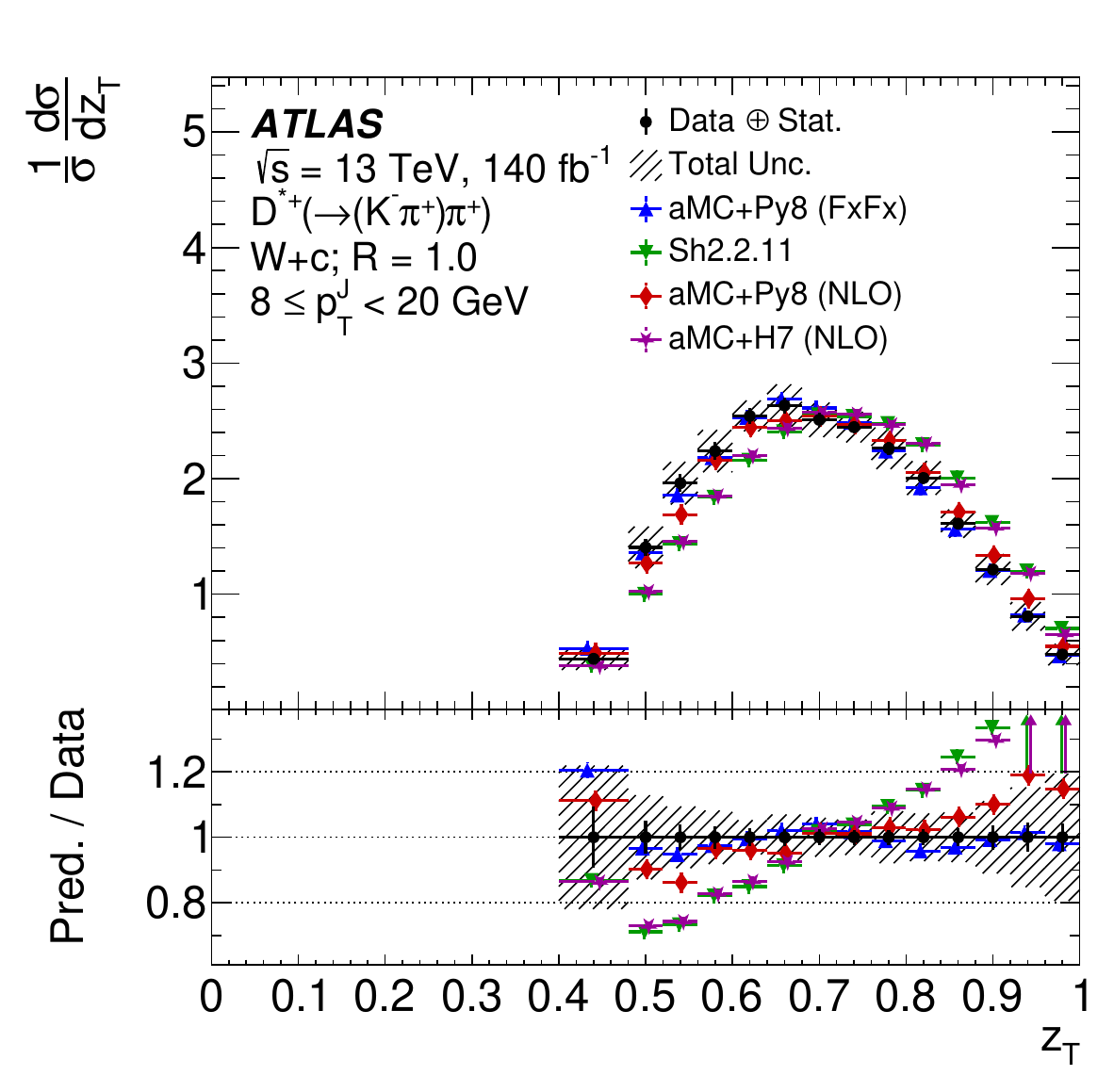}}
}
\\
{\def\theHsubfigure{\theHfigure.phantom.\arabic{subfigure}}%
\subfloat{
\hspace*{0.24\textwidth}
\relax
}\addtocounter{subfigure}{-1}}%
\subfloat[]{
\includegraphics[width=0.24\textwidth]{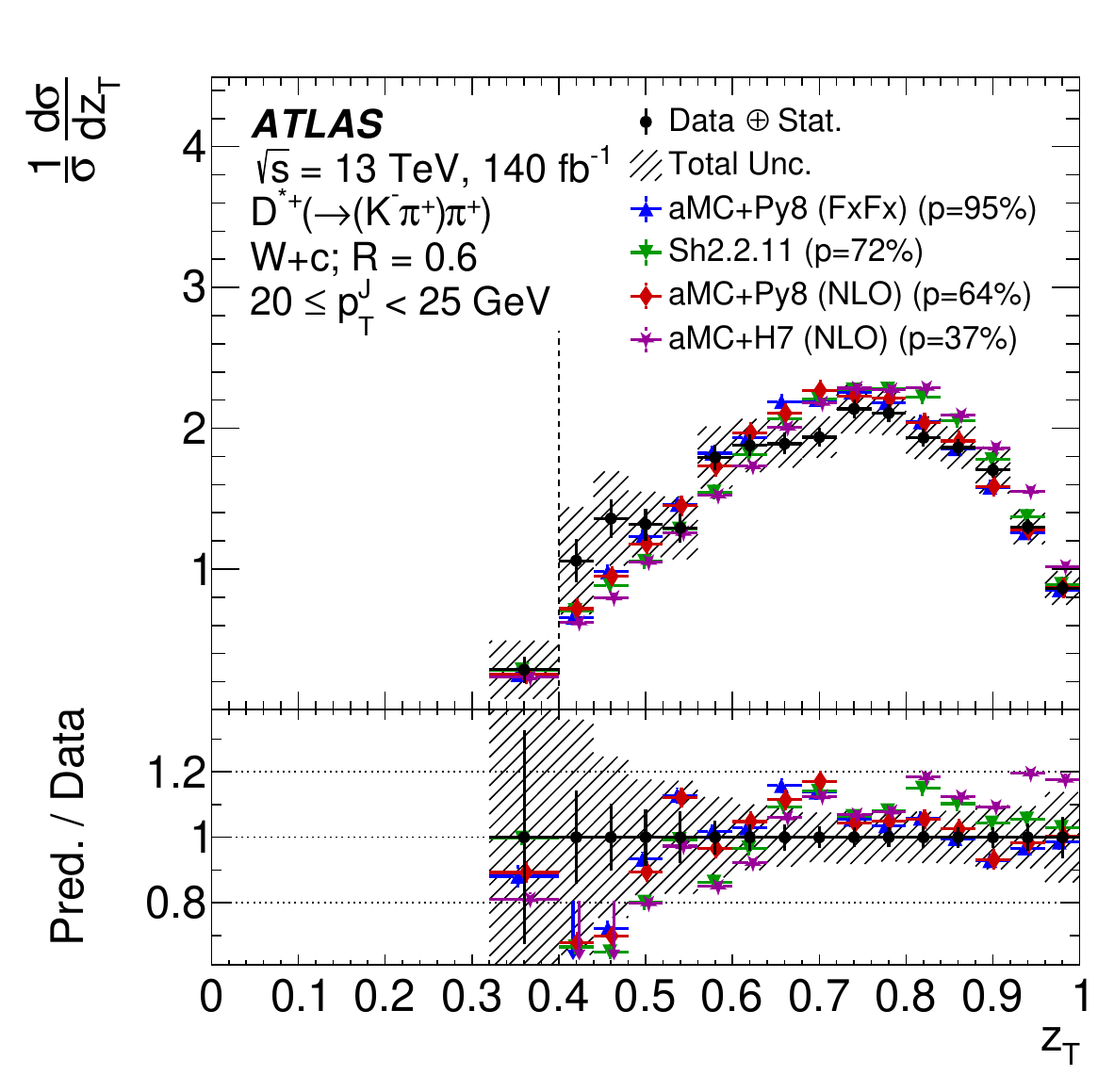}
}
\subfloat[]{
\includegraphics[width=0.24\textwidth]{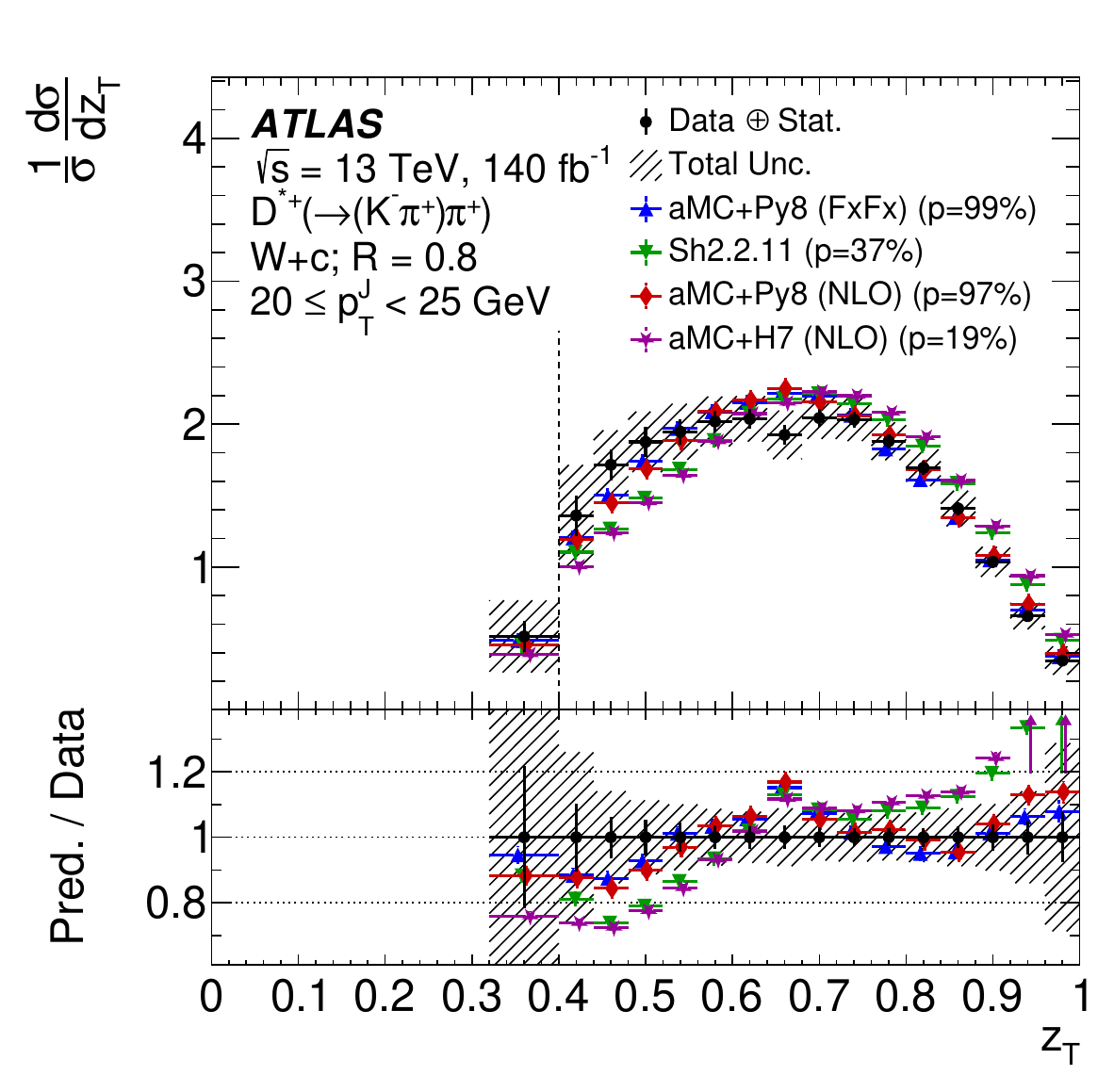}
}
\subfloat[]{
\includegraphics[width=0.24\textwidth]{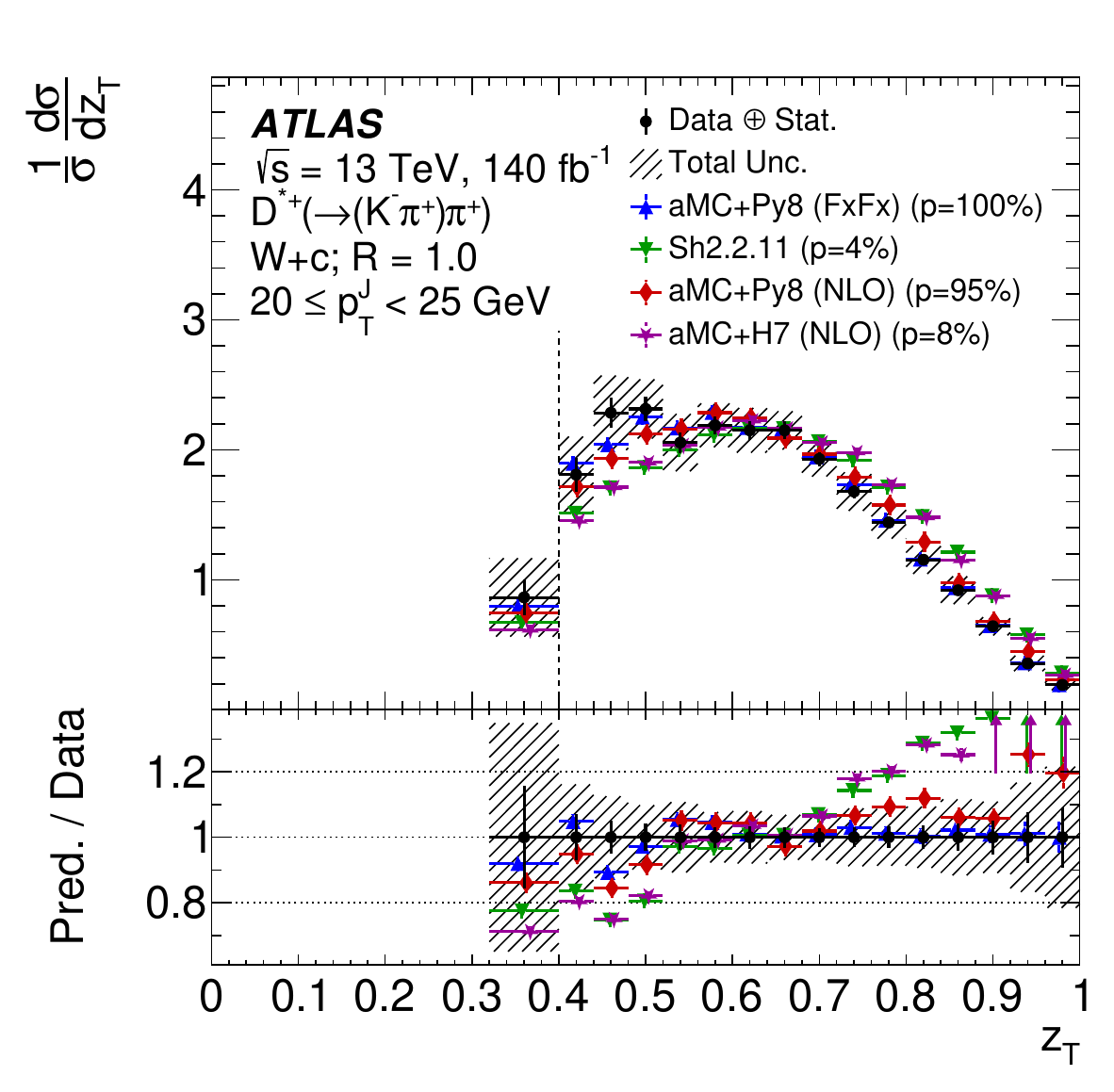}
}
\\
\subfloat[]{
\includegraphics[width=0.24\textwidth]{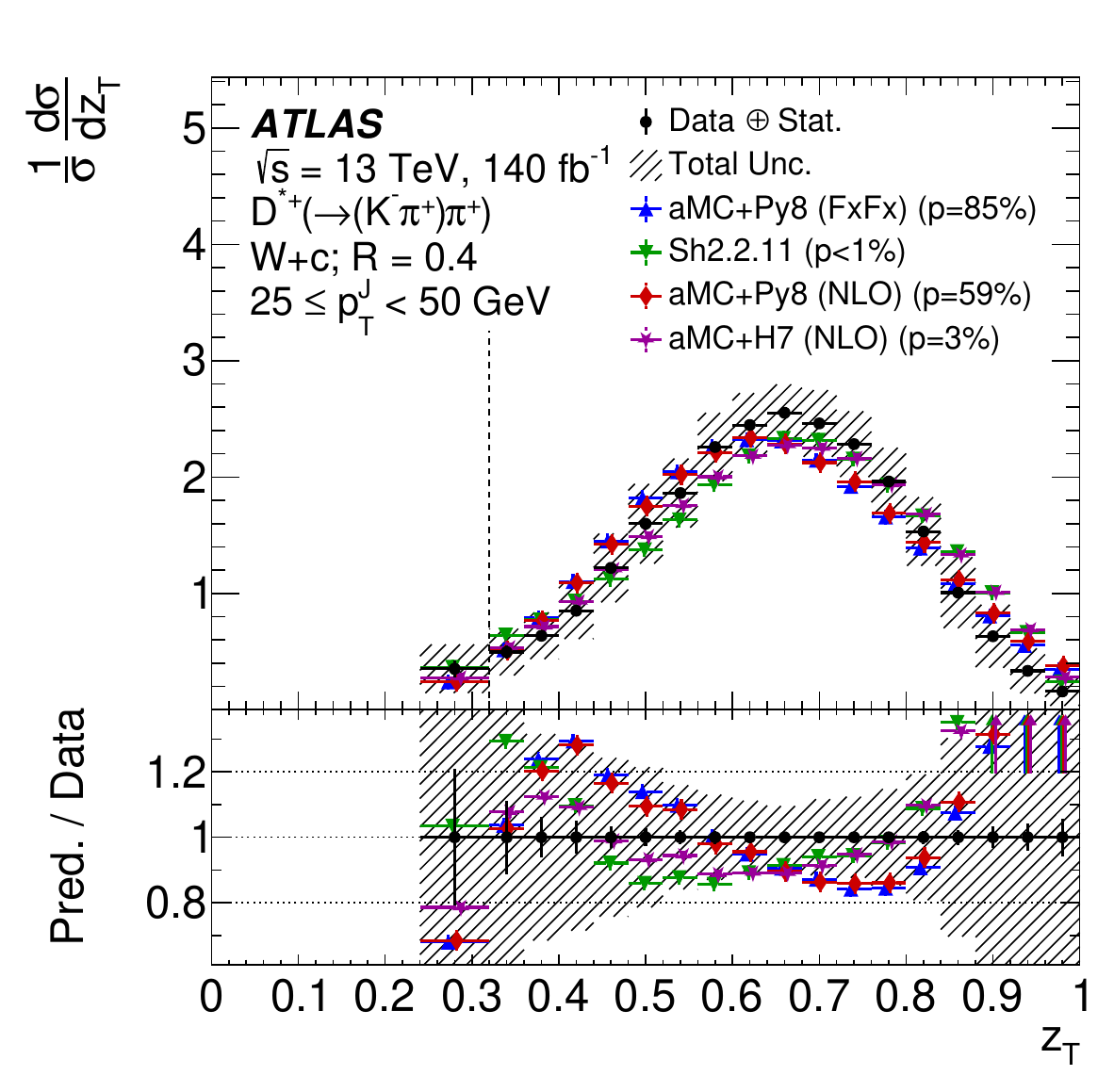}
}
\subfloat[]{
\includegraphics[width=0.24\textwidth]{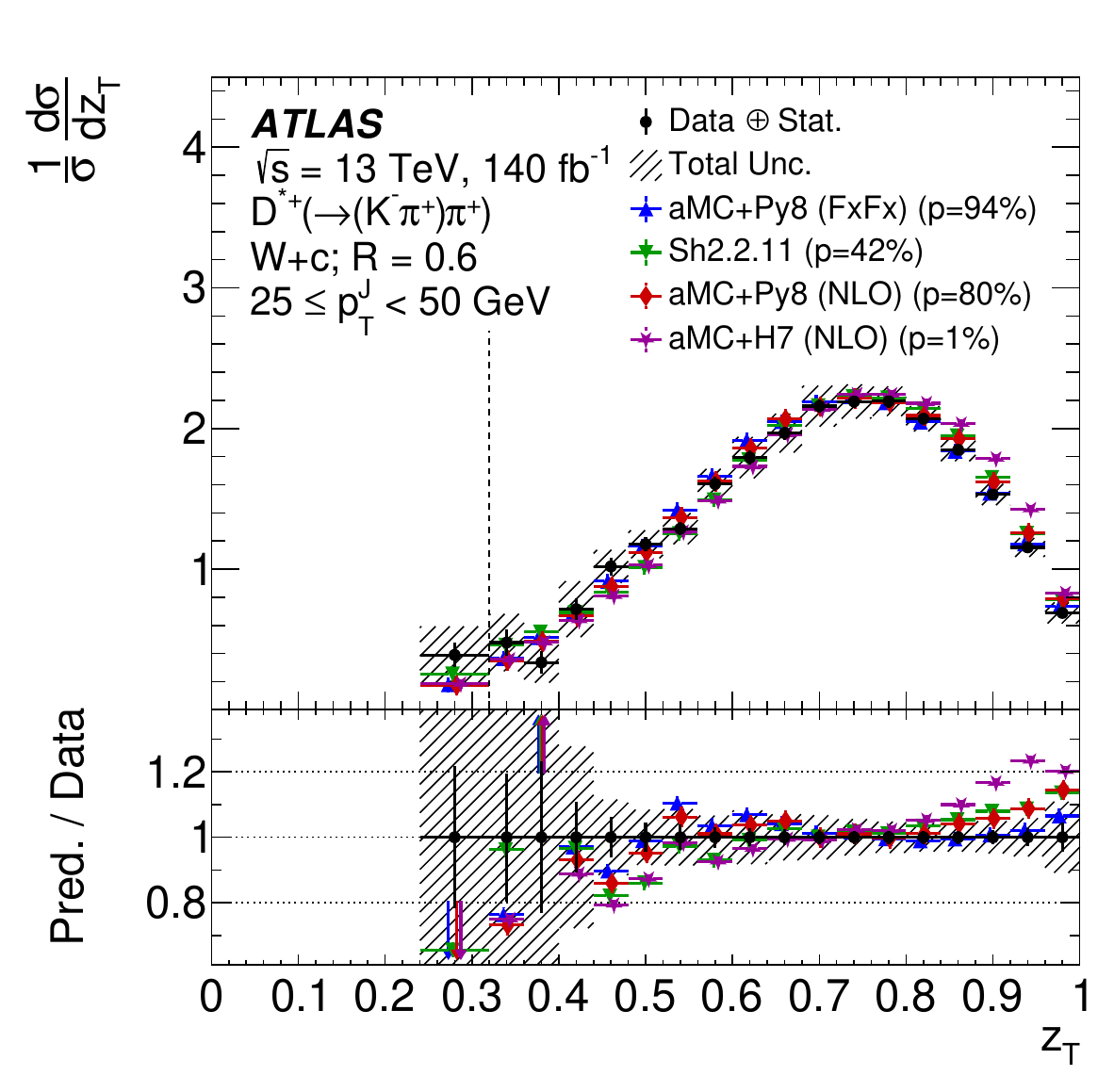}
}
\subfloat[]{
\includegraphics[width=0.24\textwidth]{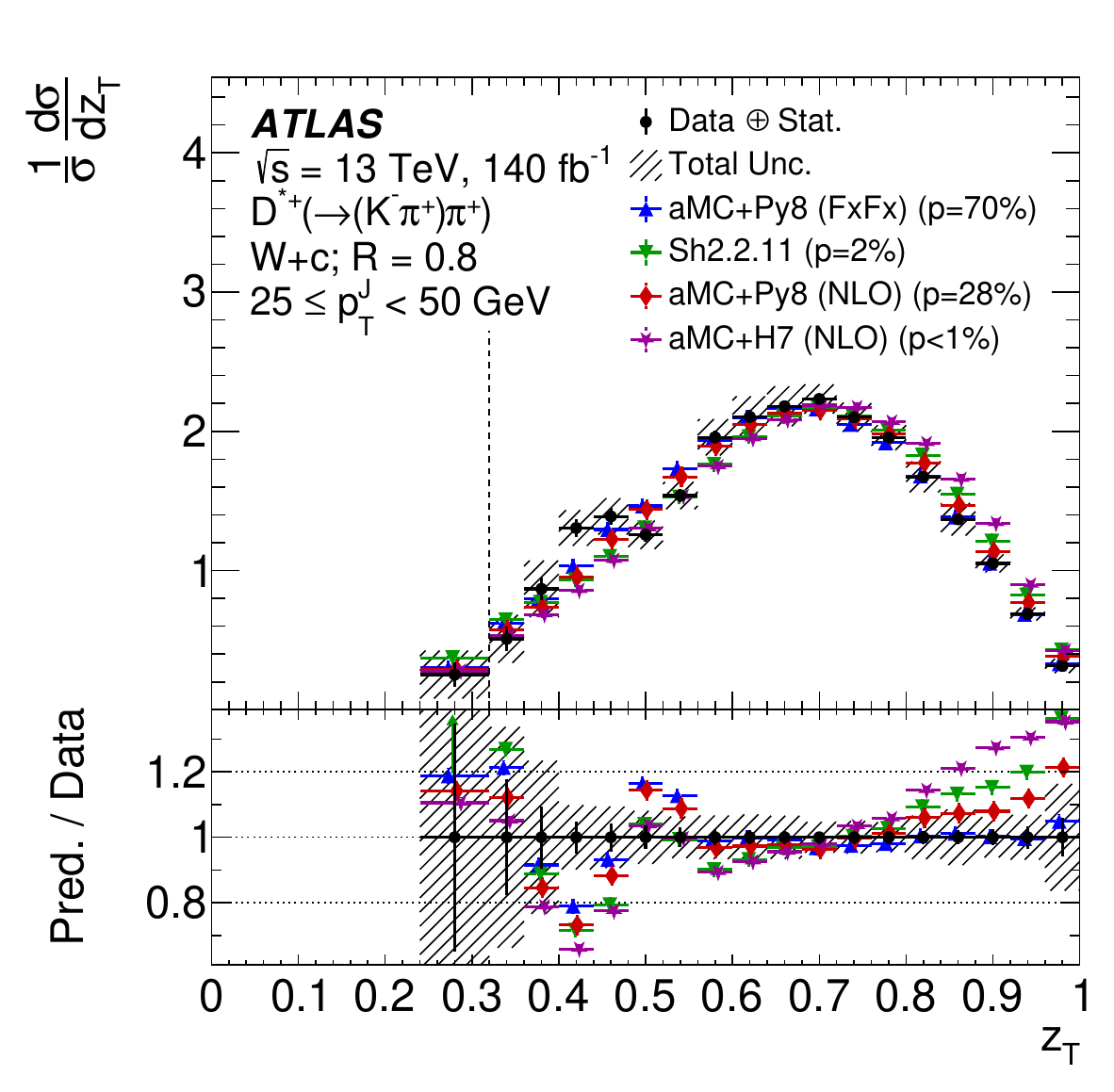}
}
\subfloat[]{
\includegraphics[width=0.24\textwidth]{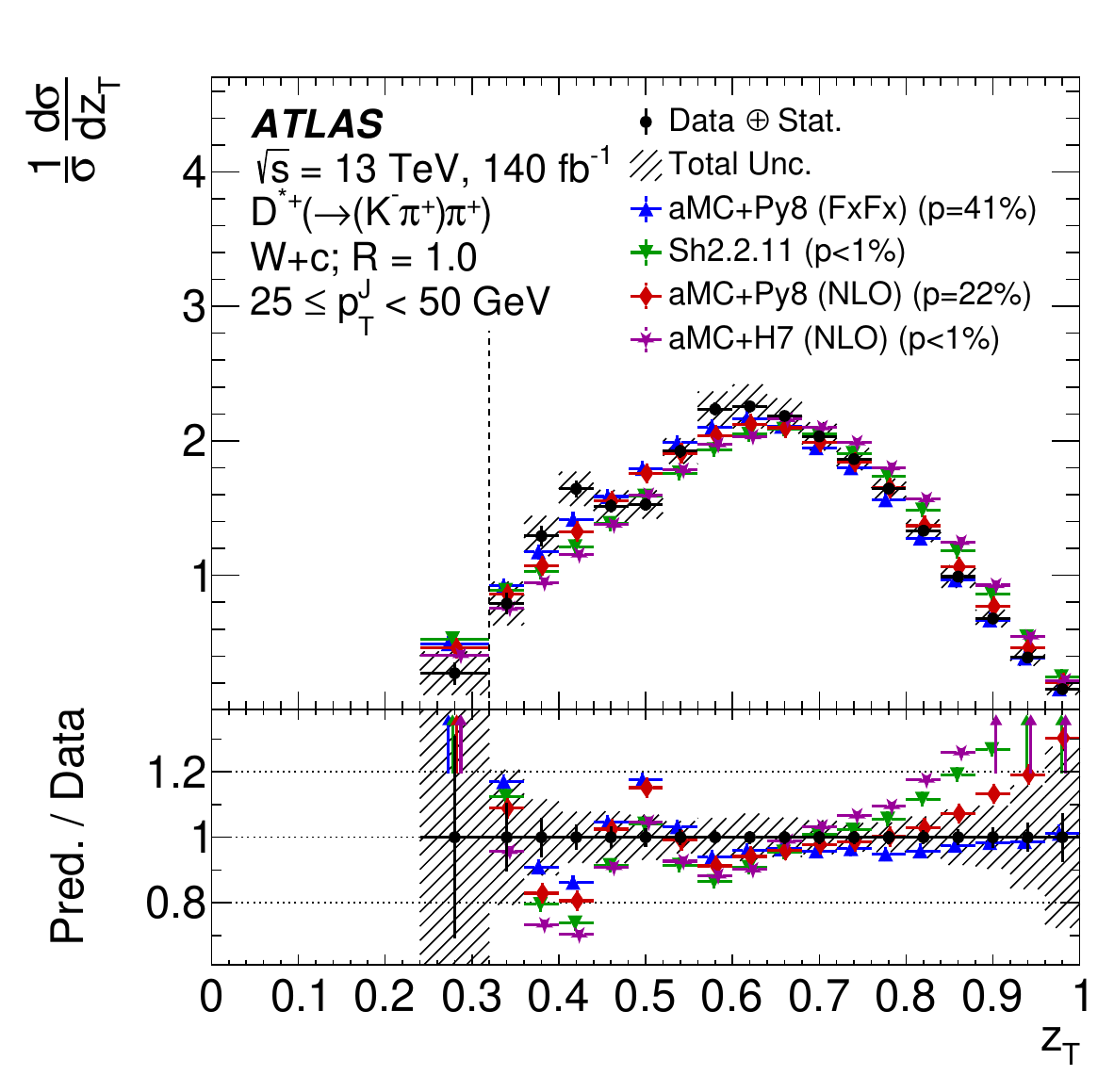}
}
\\
\subfloat[]{
\includegraphics[width=0.24\textwidth]{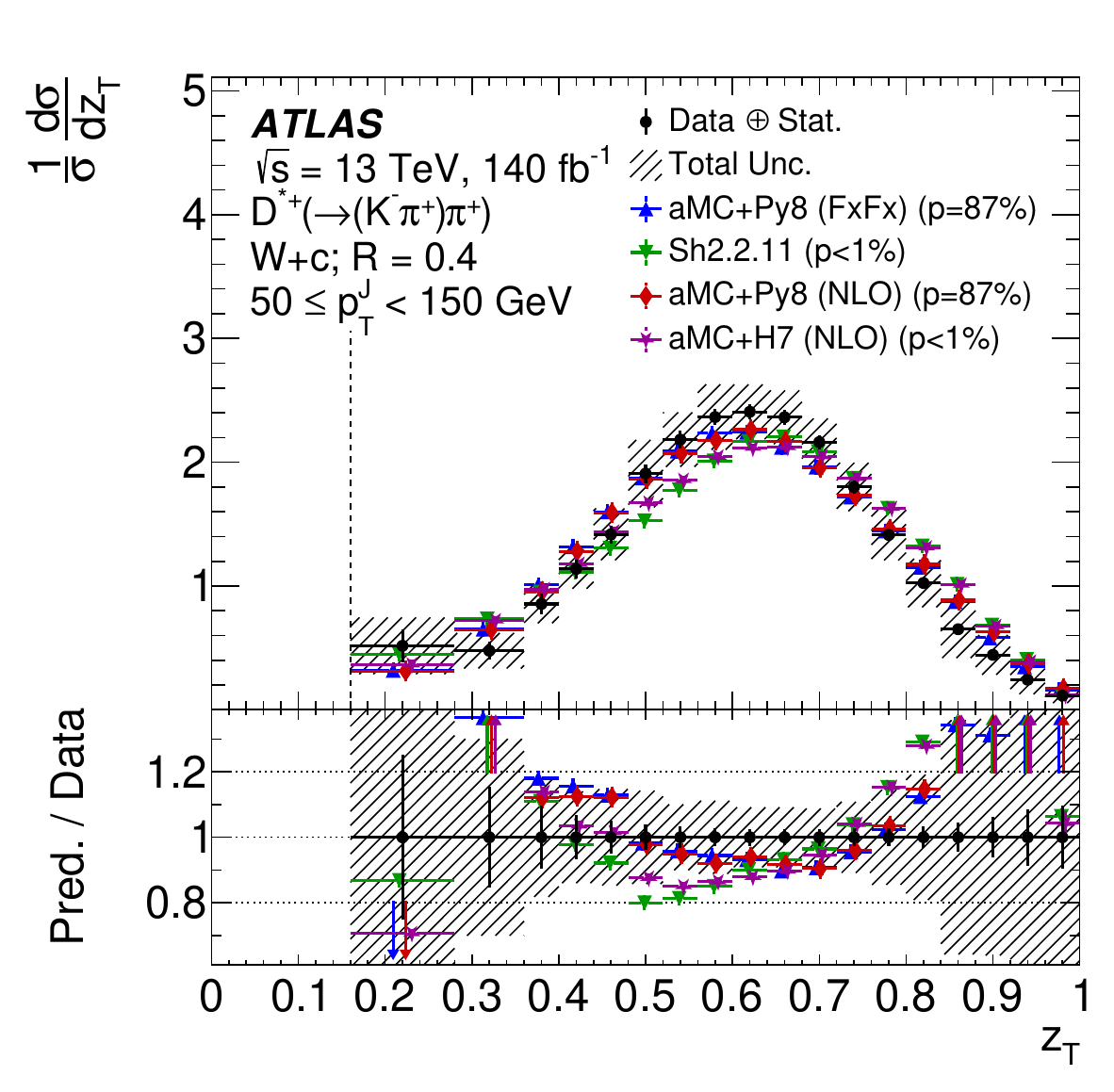}
}
\subfloat[]{
\includegraphics[width=0.24\textwidth]{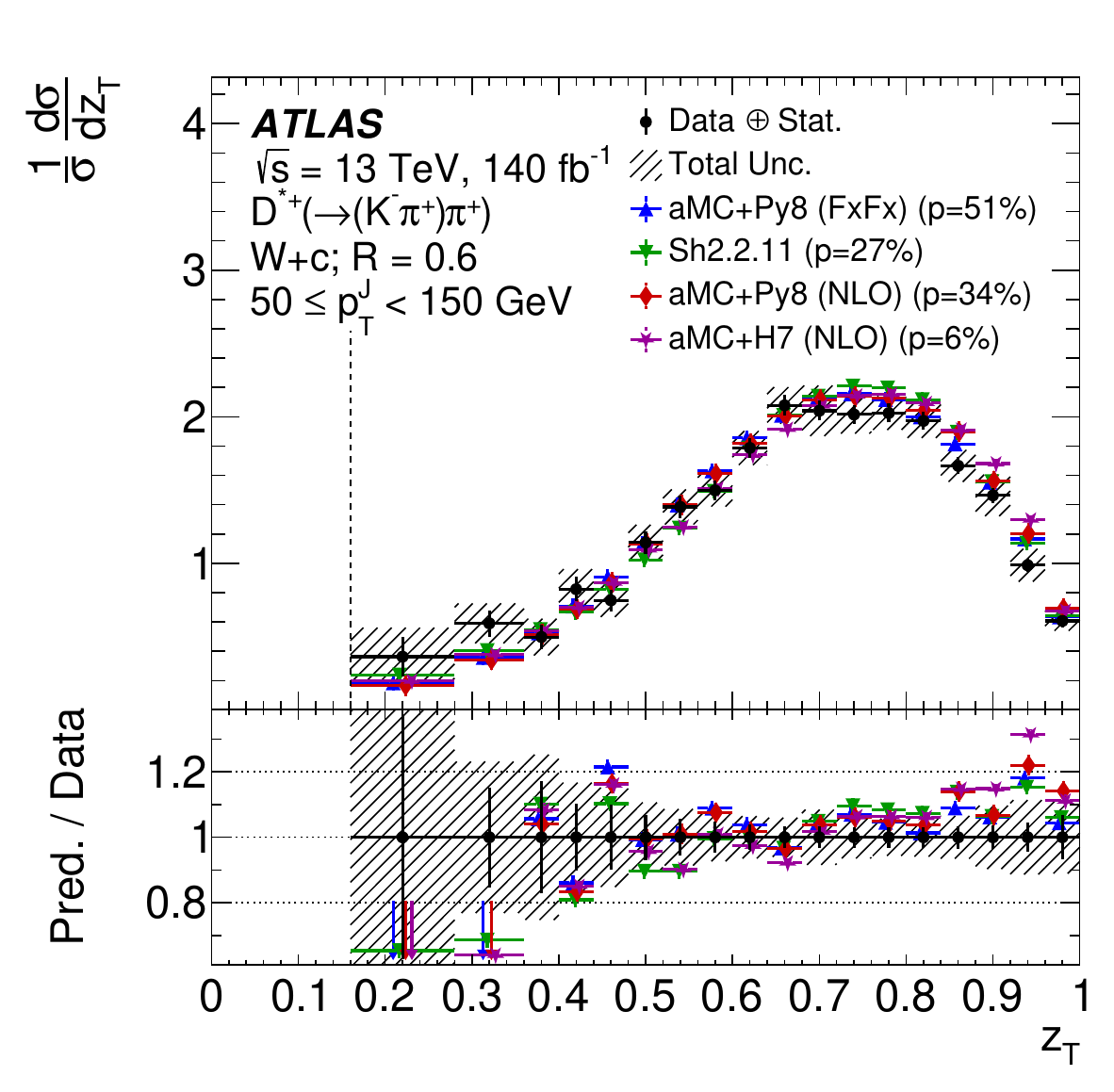}
}
\subfloat[]{
\includegraphics[width=0.24\textwidth]{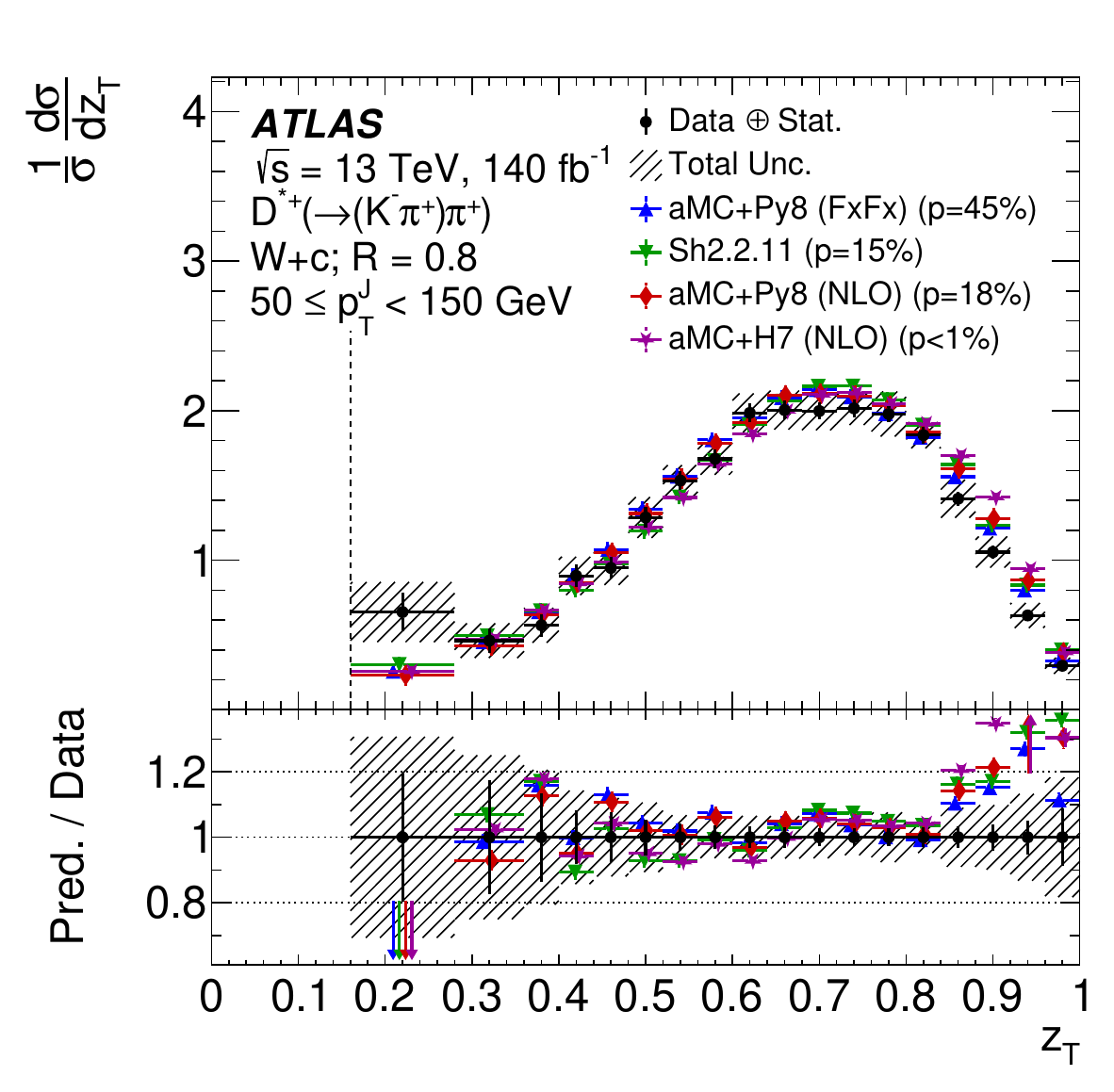}
}
\subfloat[]{
\includegraphics[width=0.24\textwidth]{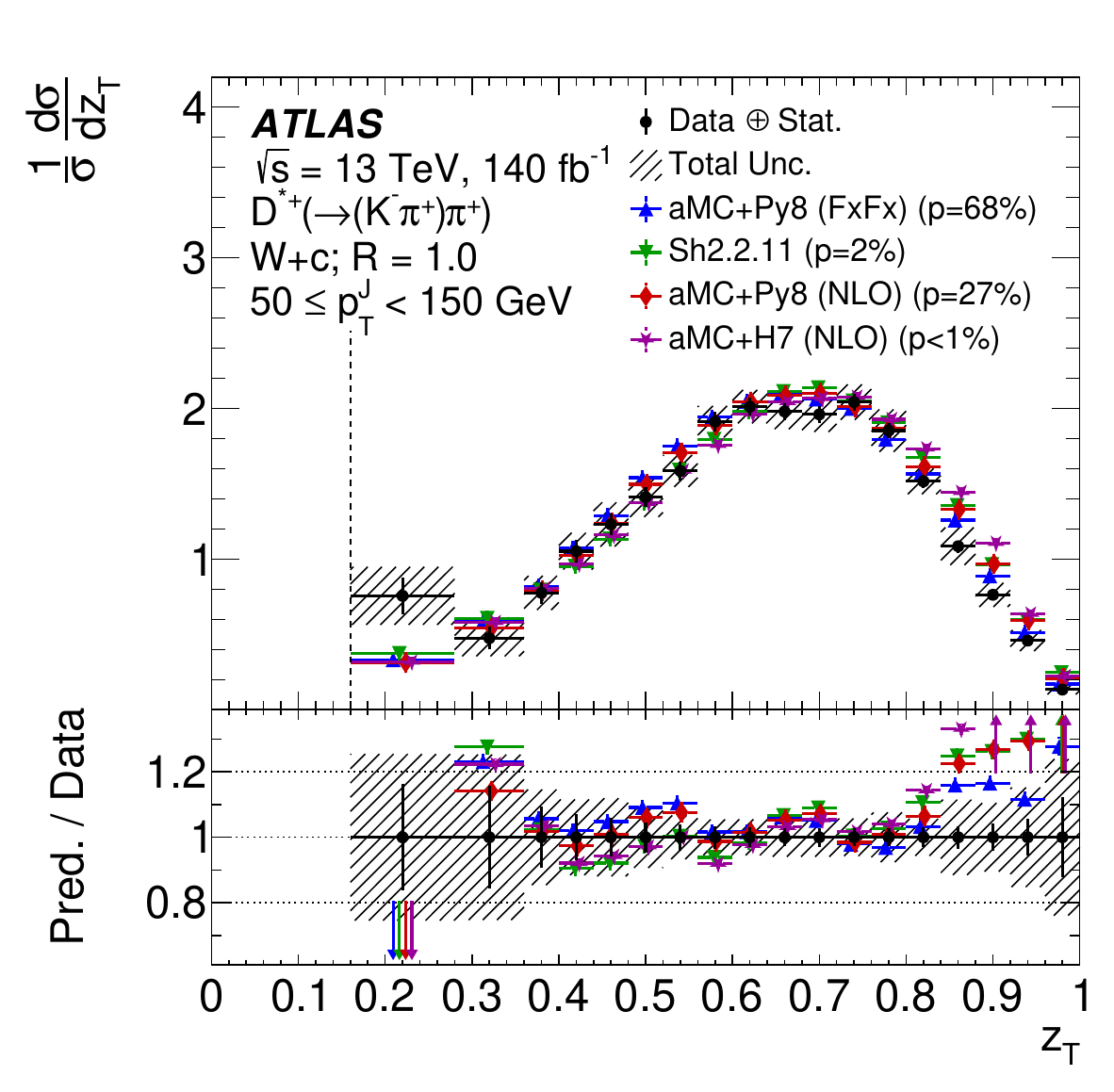}
}
\\
\caption{Normalised differential cross section at particle level of the fragmentation variable \zt for the 0-tag \DstarPlus region.
The rows show the \ptJ intervals 8--20, 20--25, 25--50 and 50--150~\GeV (top to bottom); the columns show the $R=0.4$ particle jets and the $R=0.6$, 0.8 and 1.0 \chjets (left to right).
Measurements are not provided for $R=0.4$ particle jets with $\ptJ < 25$~\GeV.
The vertical dotted lines indicate the minimum value of the fragmentation variable that is accessible to all jets in the \ptJ interval.
The hatched bands show the total uncertainty; the $p$-values in the legends ($\ptJ \geq \SI{20}{\GeV}$) are the $\chi^2$ probabilities of the compatibility of the data with the corresponding MC prediction, as defined in \Sect{\ref{sec:results:compatibility}}.
Arrows in the ratio panels indicate predictions outside the displayed range.
}
\label{fig:results:Dstar_0tag-zt}
\end{figure}

\begin{figure}[tbph]
\centering
{\def\theHsubfigure{\theHfigure.phantom.\arabic{subfigure}}%
\subfloat{
\hspace*{0.24\textwidth}
\relax
}\addtocounter{subfigure}{-1}}%
\subfloat[]{
\includegraphics[width=0.24\textwidth]{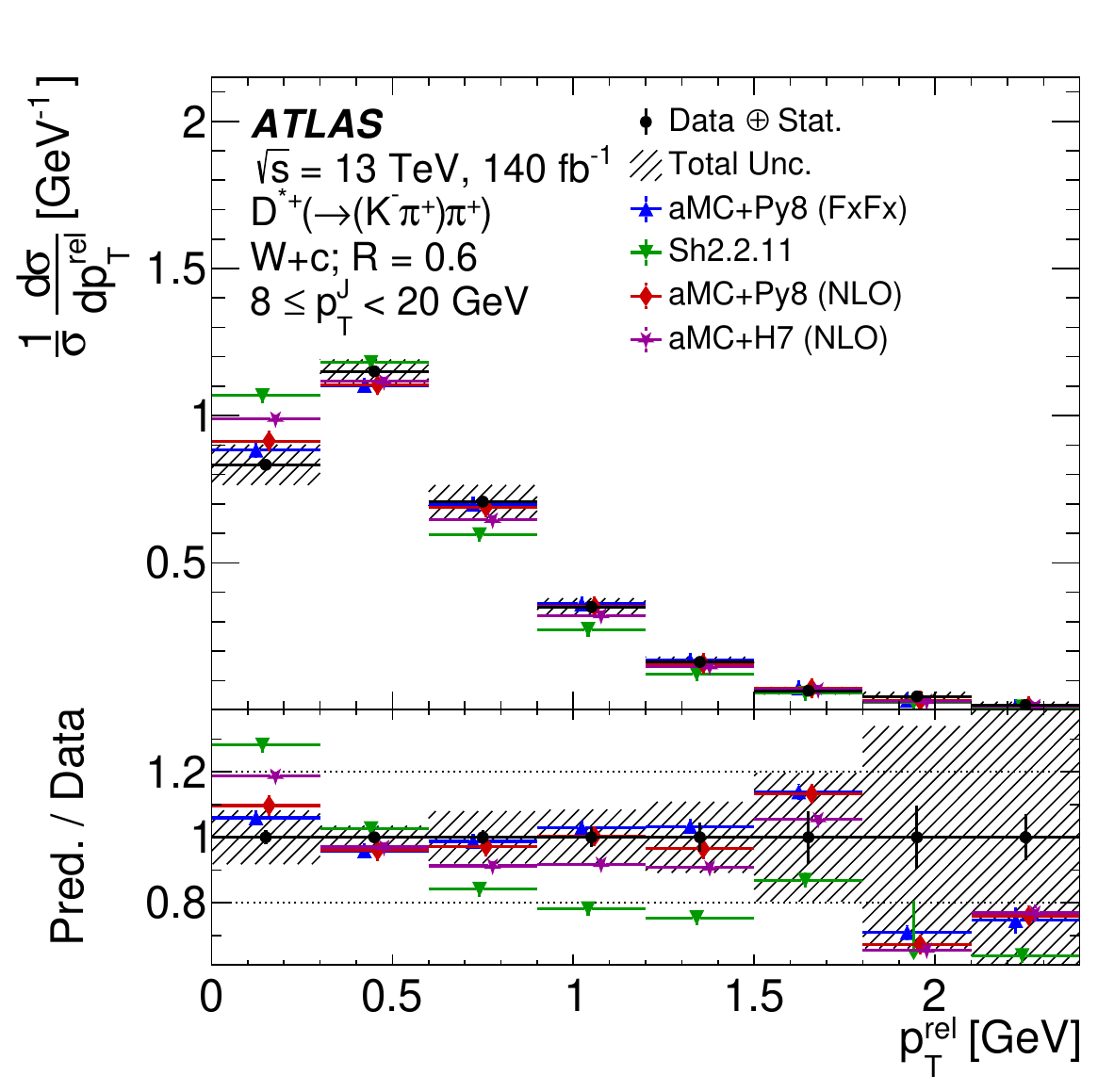}
}
\subfloat[]{
\includegraphics[width=0.24\textwidth]{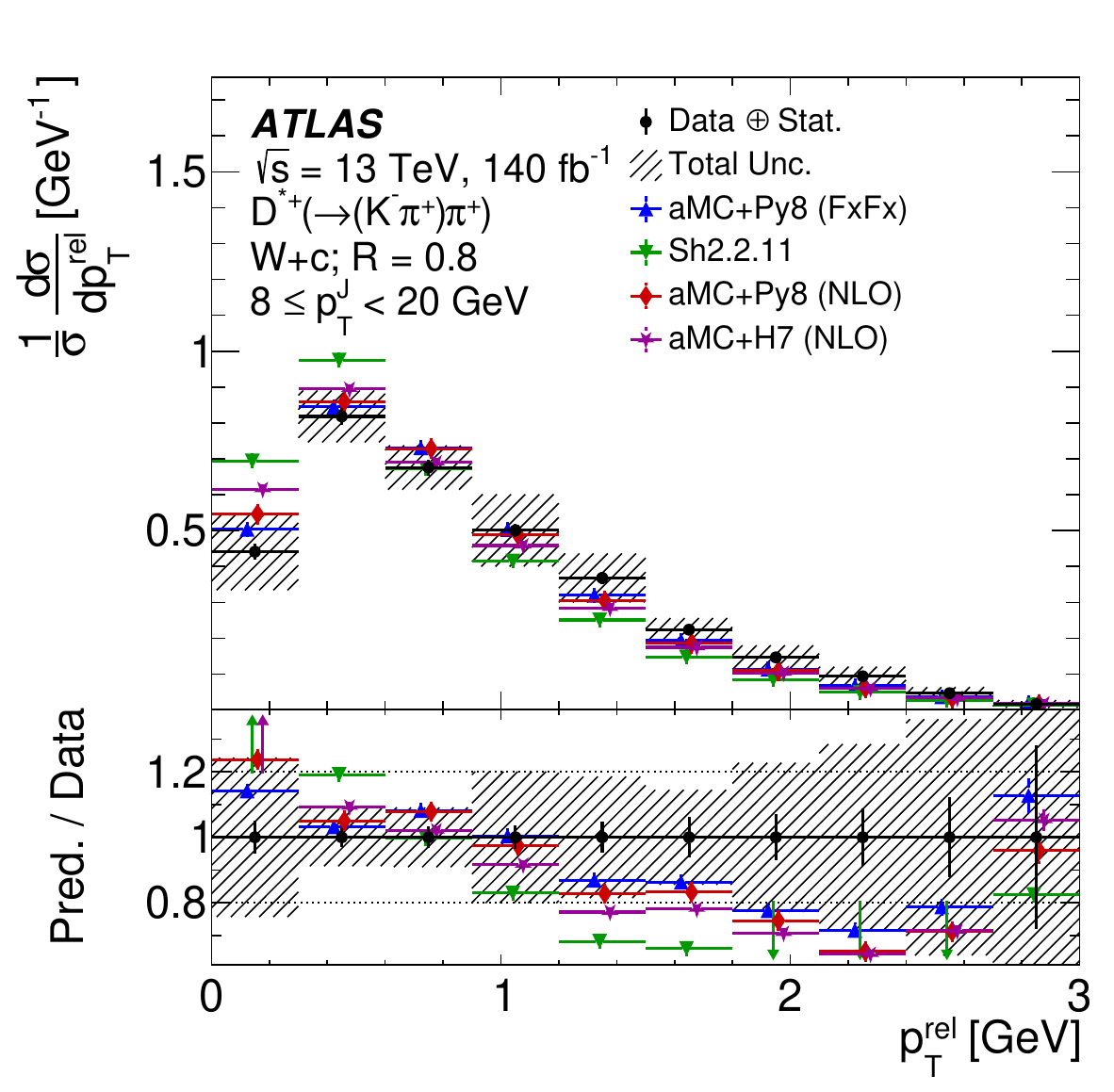}
}
\subfloat[]{
\includegraphics[width=0.24\textwidth]{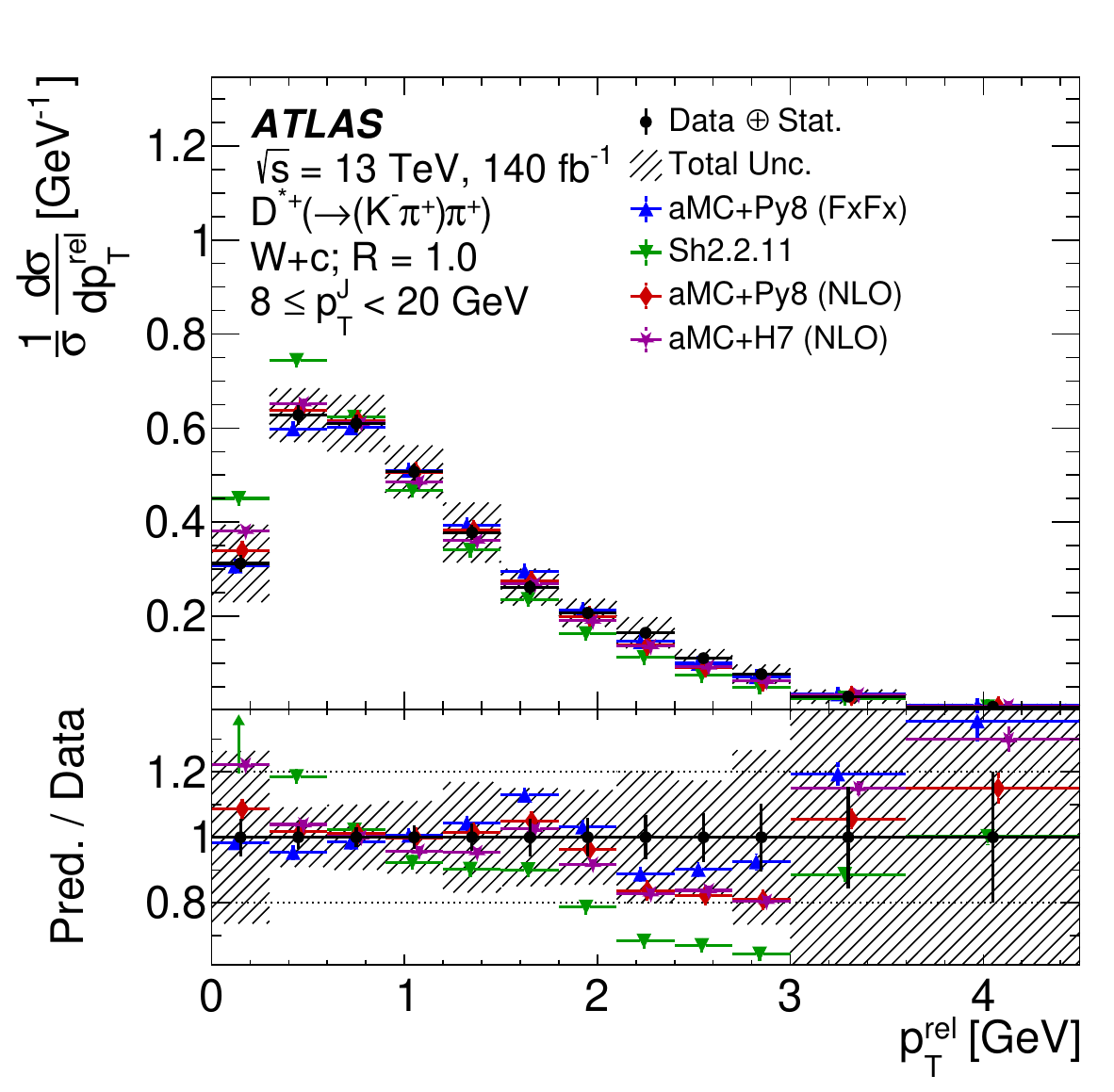}
}
\\
{\def\theHsubfigure{\theHfigure.phantom.\arabic{subfigure}}%
\subfloat{
\hspace*{0.24\textwidth}
\relax
}\addtocounter{subfigure}{-1}}%
\subfloat[]{
\includegraphics[width=0.24\textwidth]{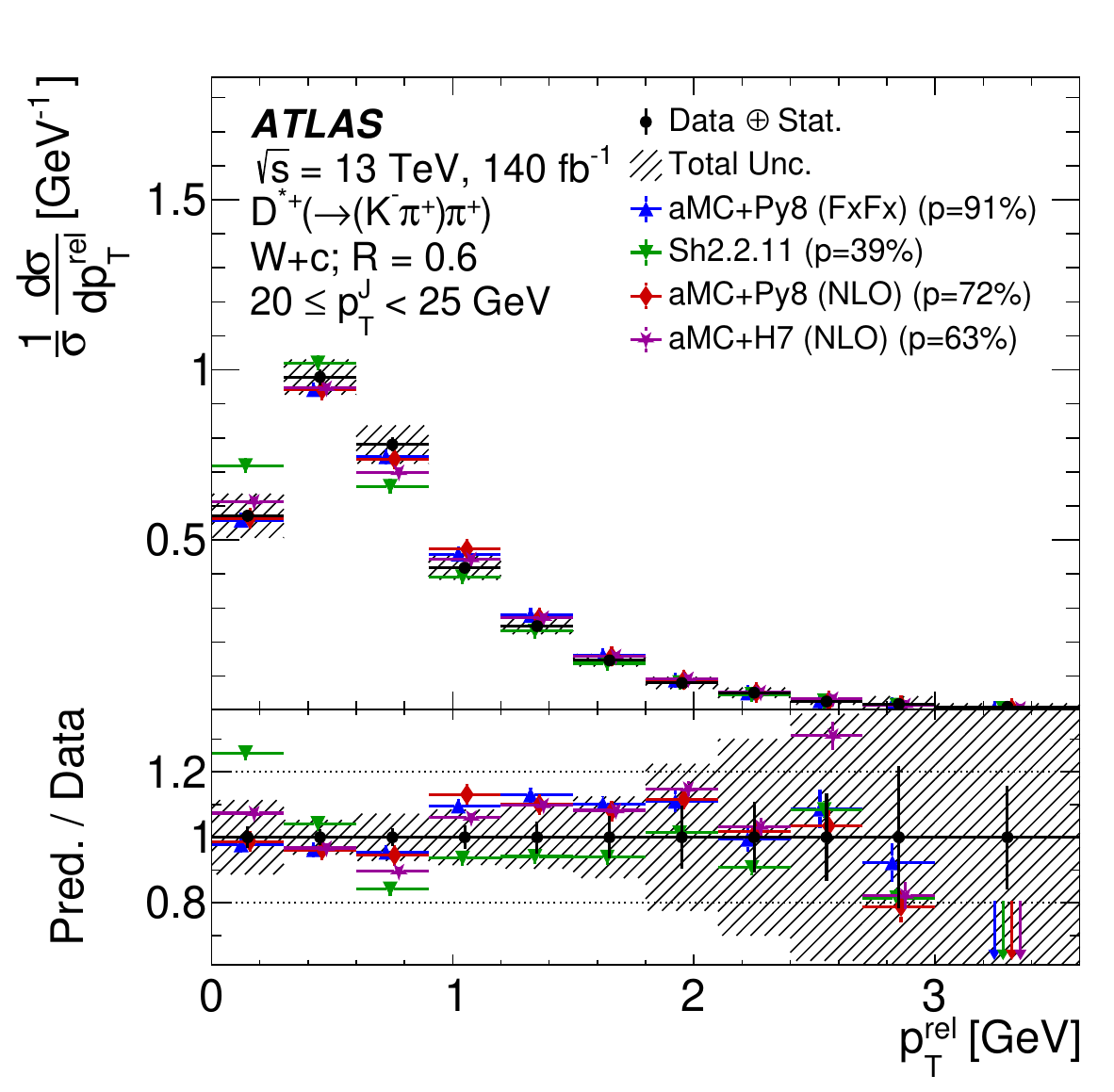}
}
\subfloat[]{
\includegraphics[width=0.24\textwidth]{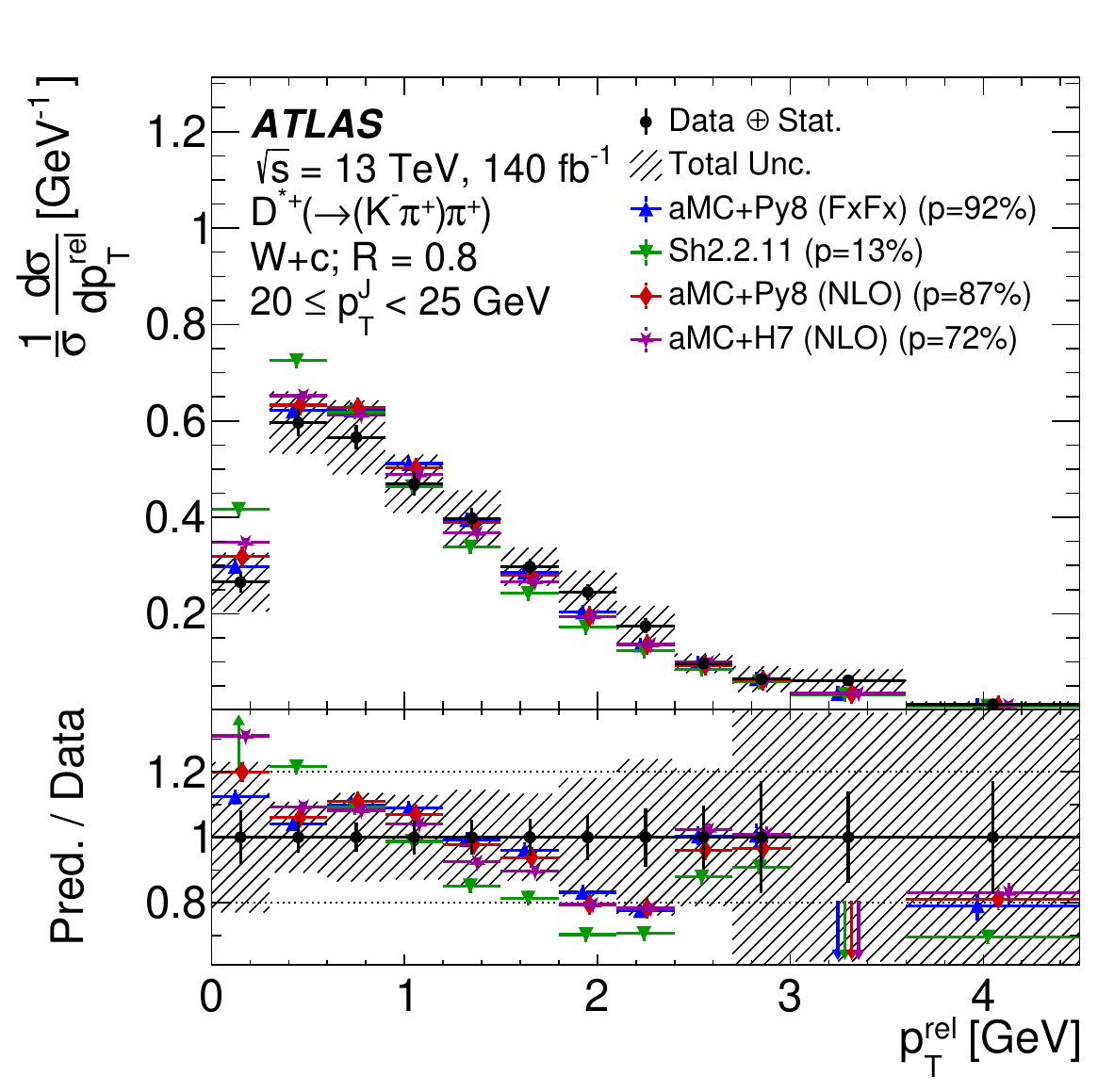}
}
\subfloat[]{
\includegraphics[width=0.24\textwidth]{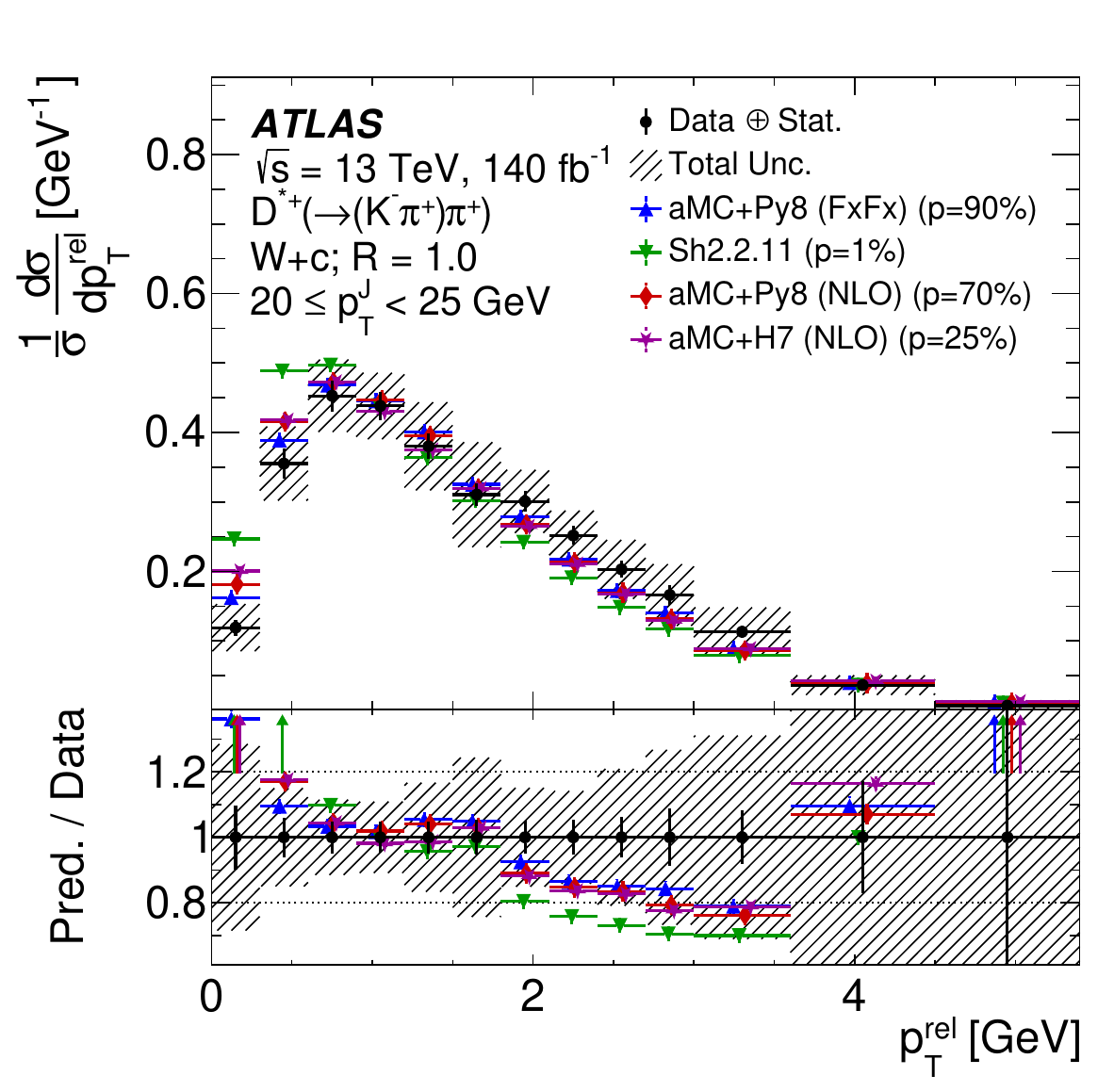}
}
\\
\subfloat[]{
\includegraphics[width=0.24\textwidth]{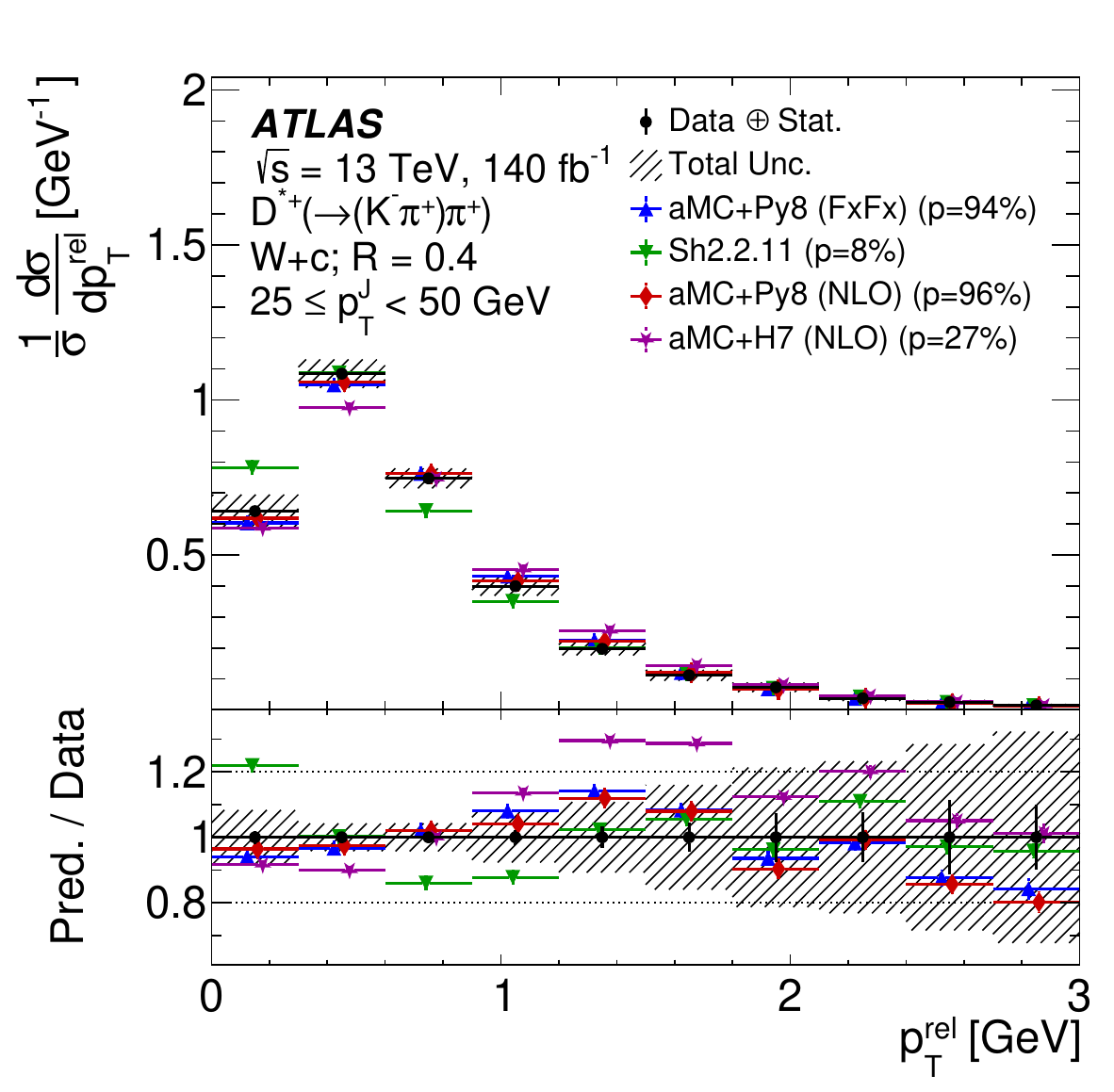}
}
\subfloat[]{
\includegraphics[width=0.24\textwidth]{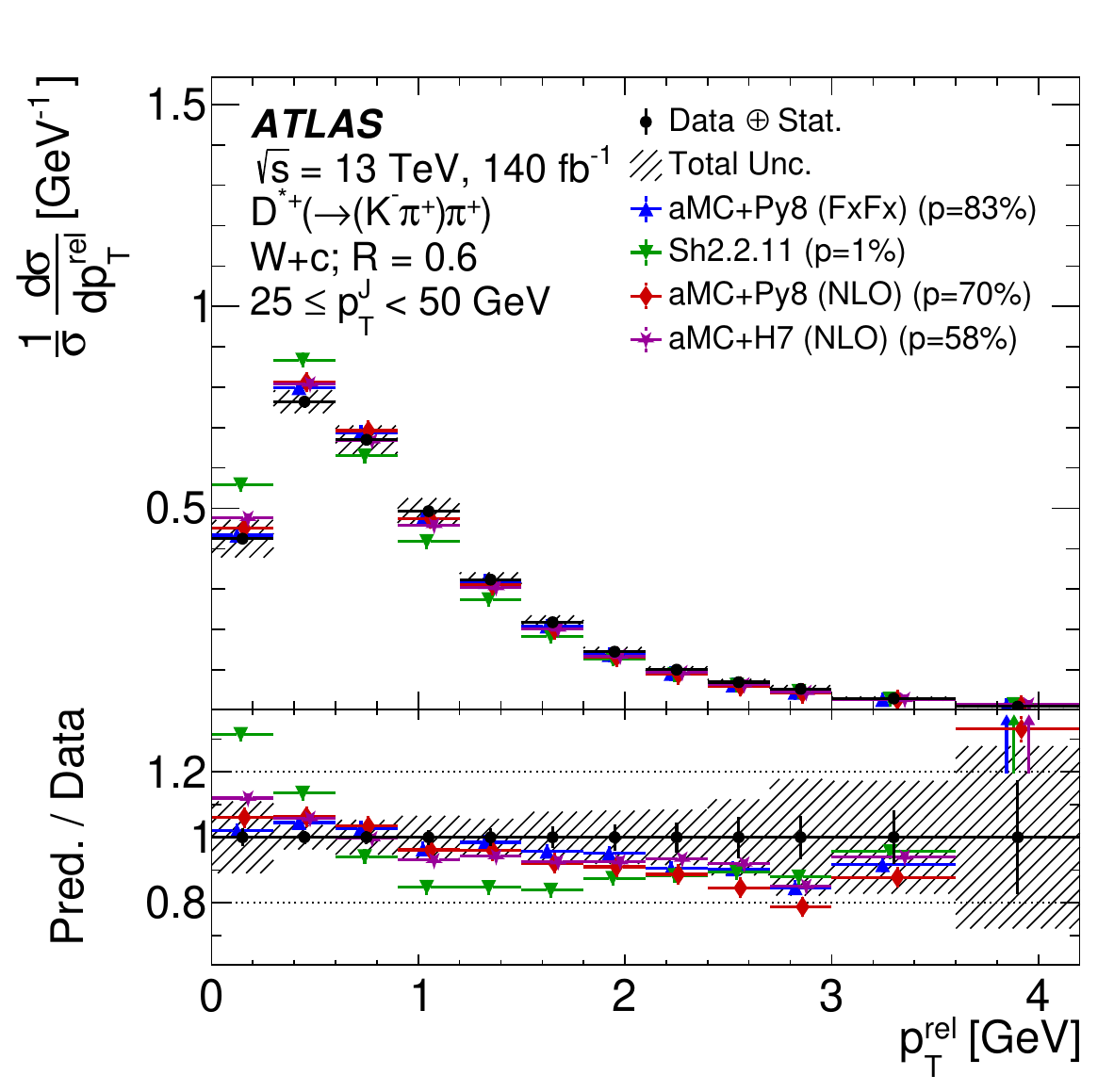}
}
\subfloat[]{
\includegraphics[width=0.24\textwidth]{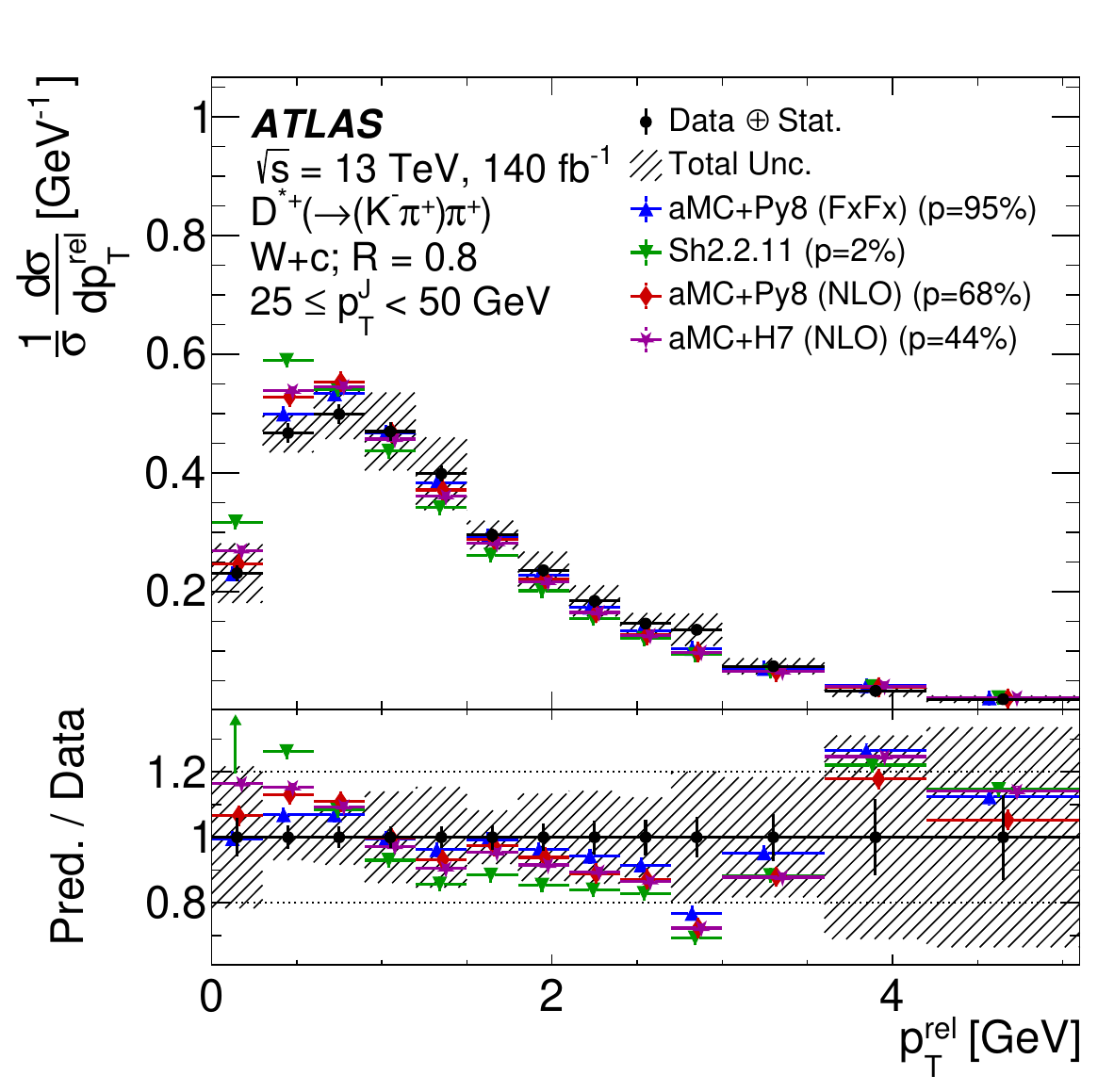}
}
\subfloat[]{
\includegraphics[width=0.24\textwidth]{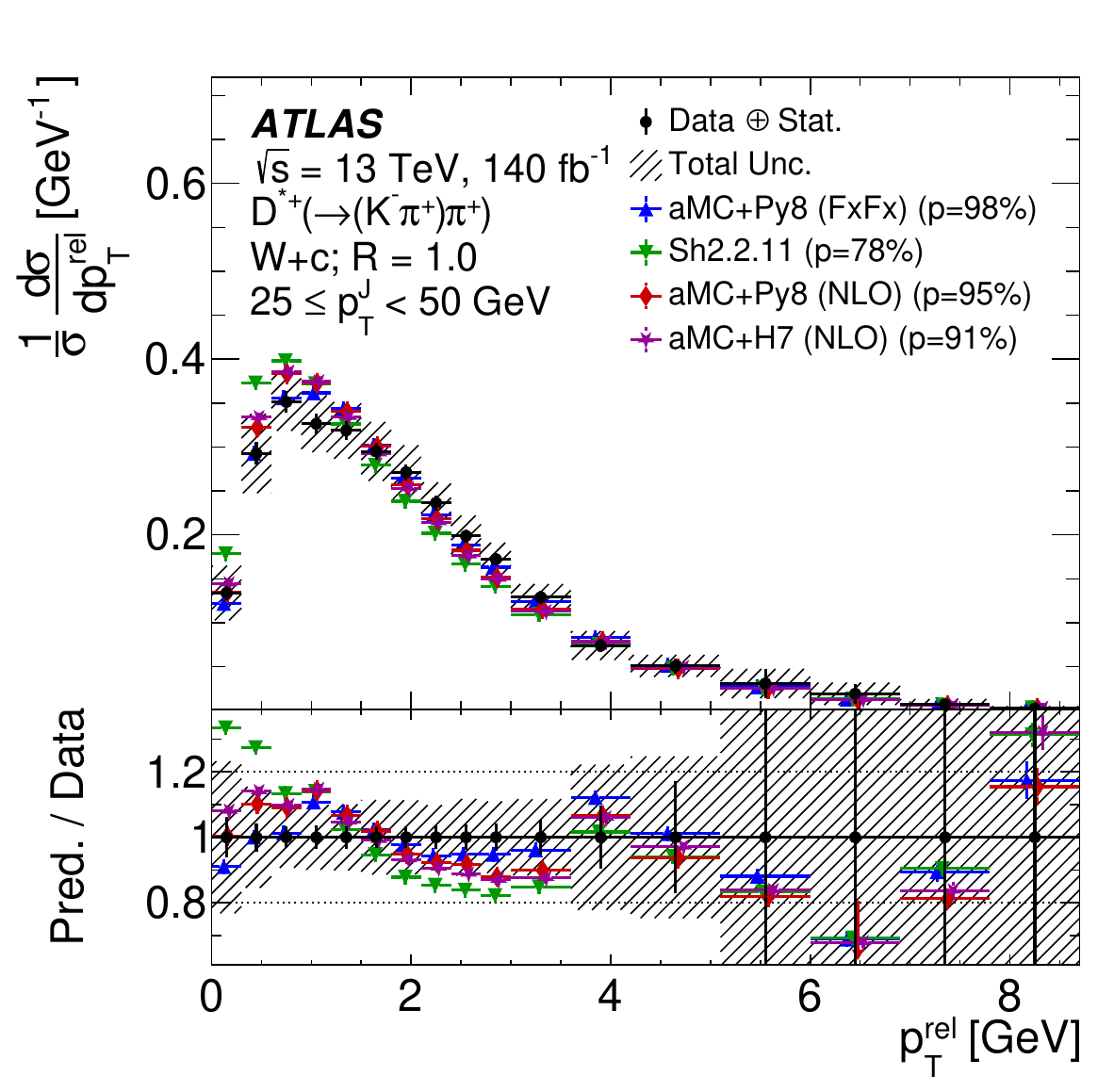}
}
\\
\subfloat[]{
\includegraphics[width=0.24\textwidth]{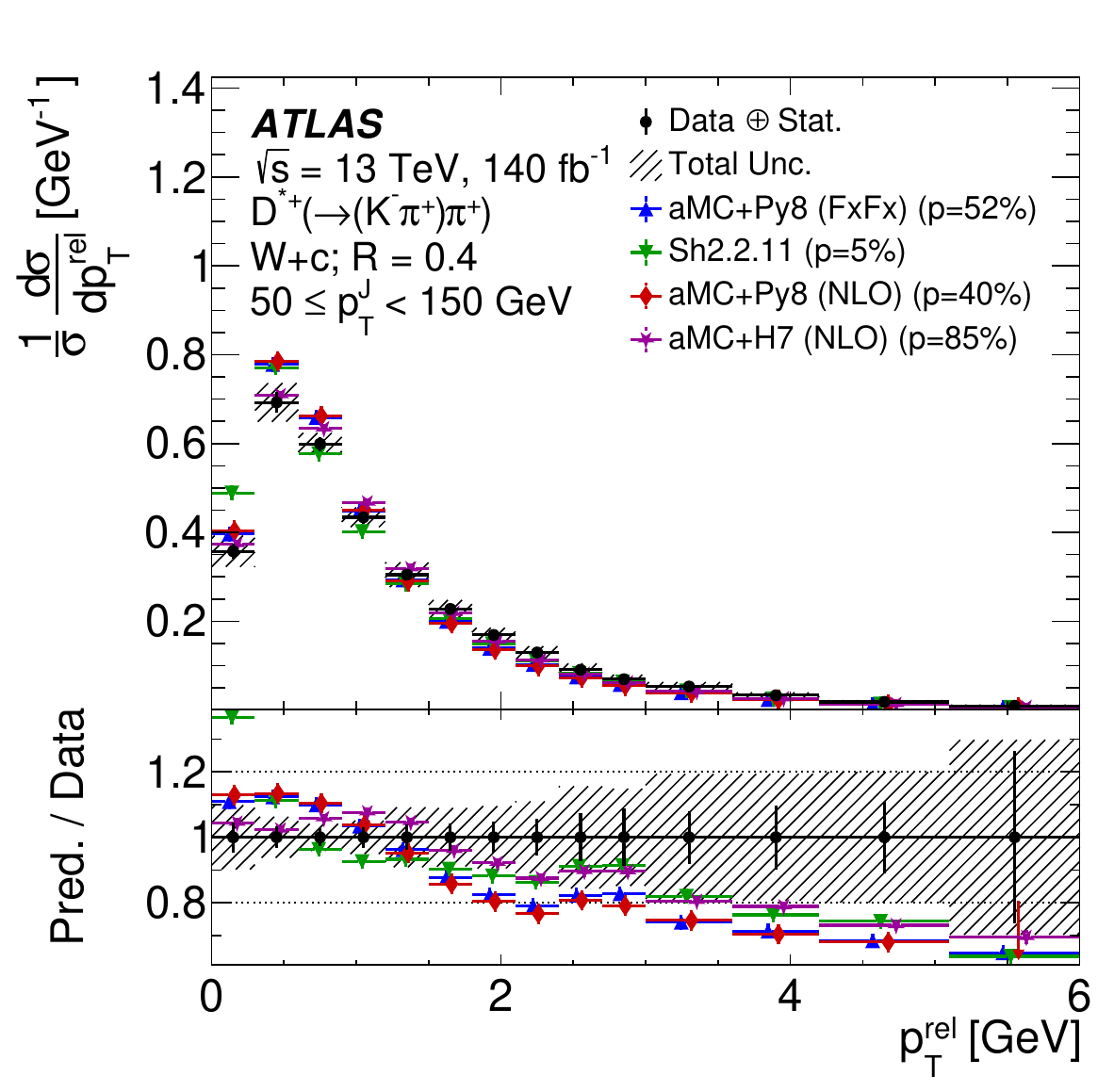}
}
\subfloat[]{
\includegraphics[width=0.24\textwidth]{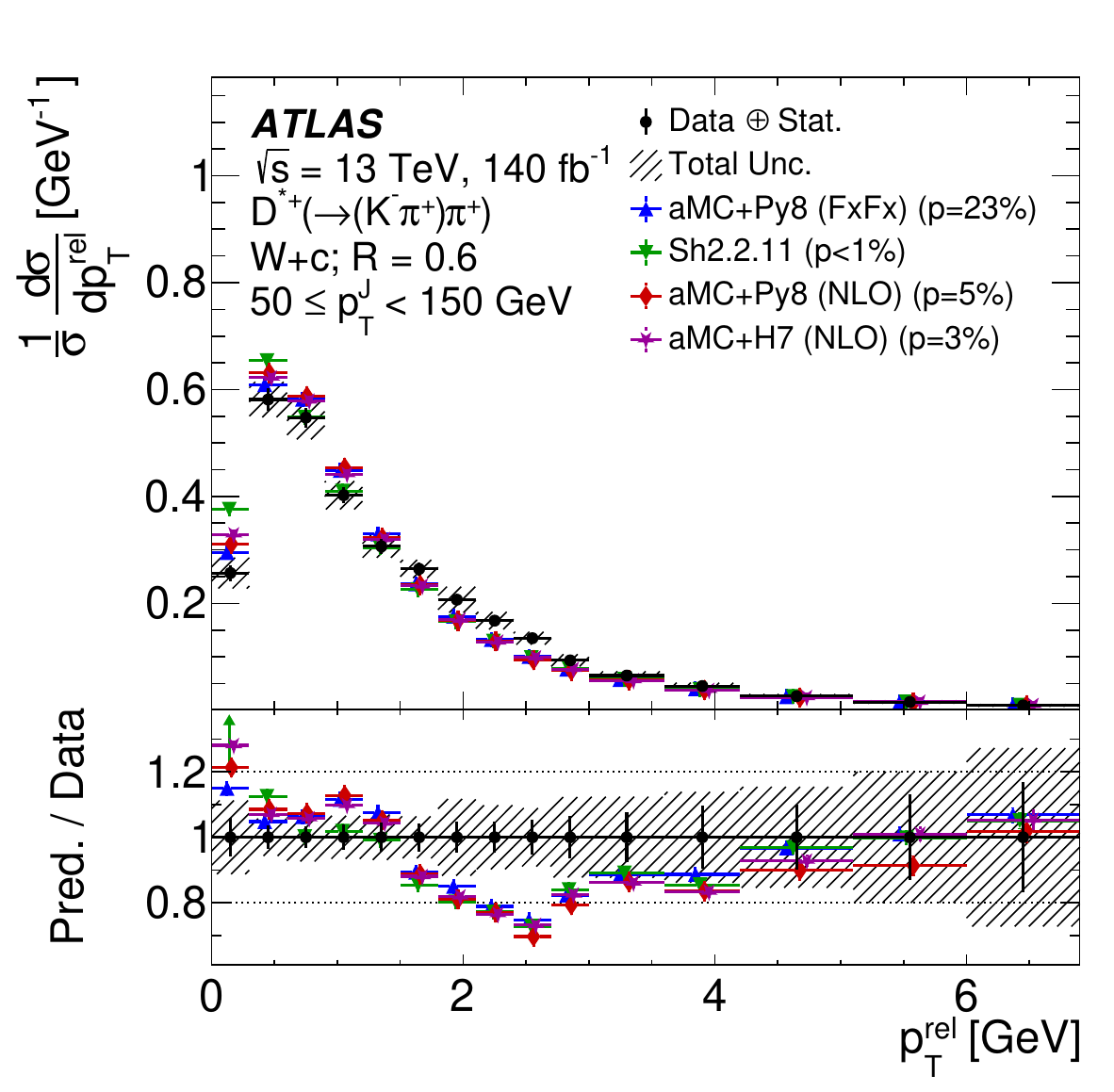}
}
\subfloat[]{
\includegraphics[width=0.24\textwidth]{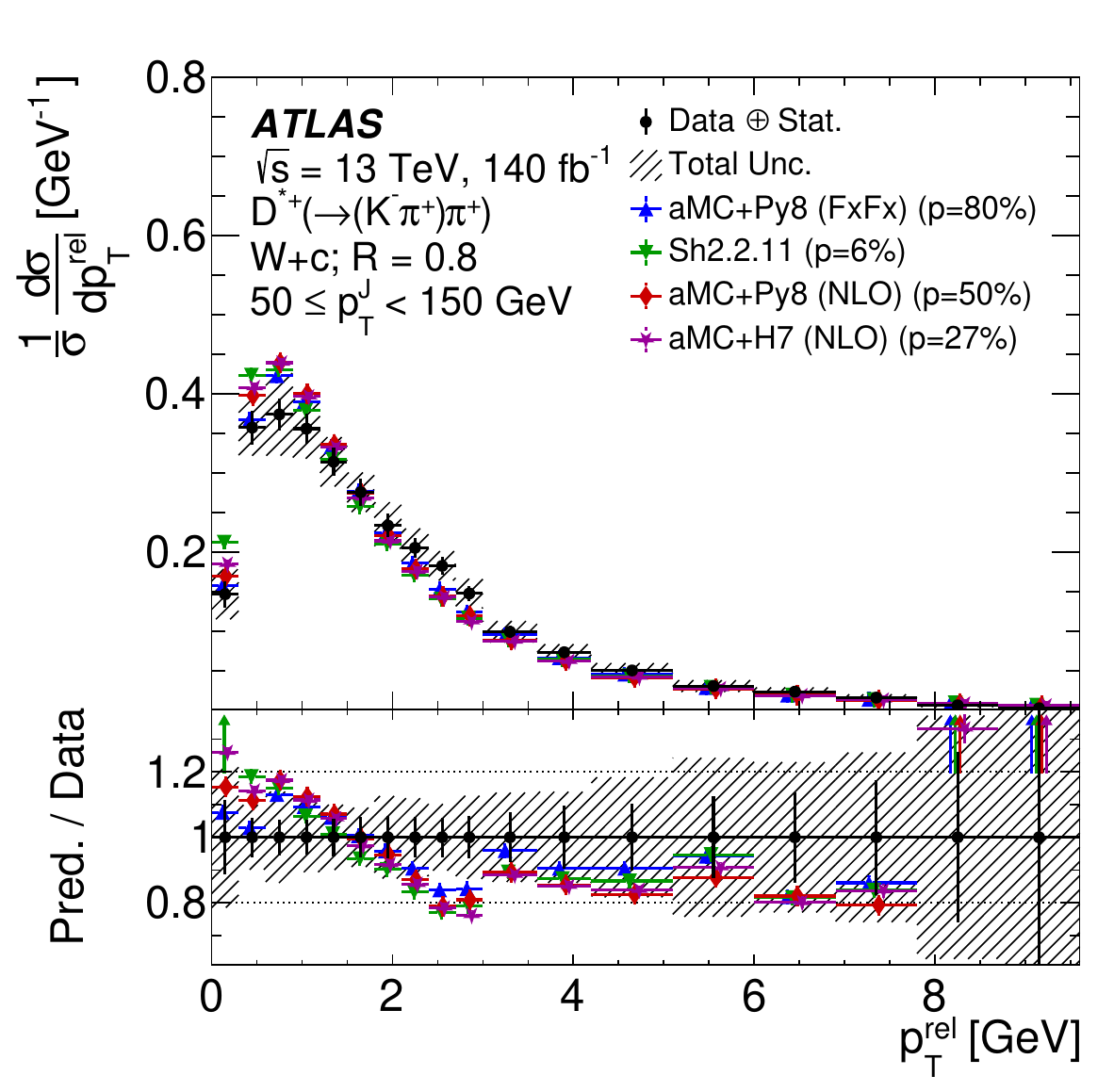}
}
\subfloat[]{
\includegraphics[width=0.24\textwidth]{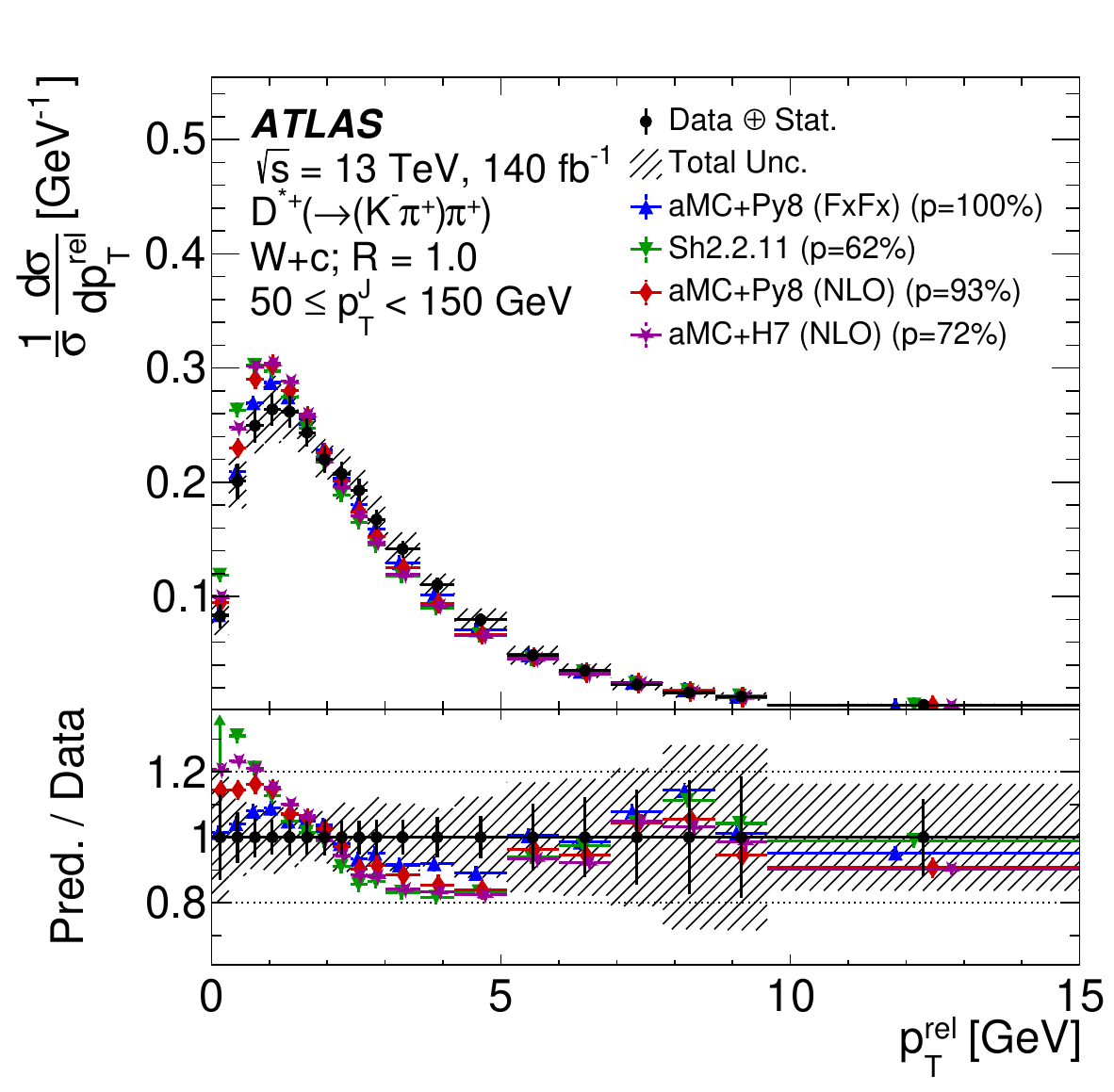}
}
\\
\caption{Normalised differential cross section at particle level of the fragmentation variable \ptRel for the 0-tag \DstarPlus region.
The rows show the \ptJ intervals 8--20, 20--25, 25--50 and 50--150~\GeV (top to bottom); the columns show the $R=0.4$ particle jets and the $R=0.6$, 0.8 and 1.0 \chjets (left to right).
Measurements are not provided for $R=0.4$ particle jets with $\ptJ < 25$~\GeV.
The hatched bands show the total uncertainty; the $p$-values in the legends ($\ptJ \geq \SI{20}{\GeV}$) are the $\chi^2$ probabilities of the compatibility of the data with the corresponding MC prediction, as defined in \Sect{\ref{sec:results:compatibility}}.
Arrows in the ratio panels indicate predictions outside the displayed range.
}
\label{fig:results:Dstar_0tag-ptRel}
\end{figure}

\begin{figure}[tbph]
\centering
\subfloat[]{
\includegraphics[width=0.24\textwidth]{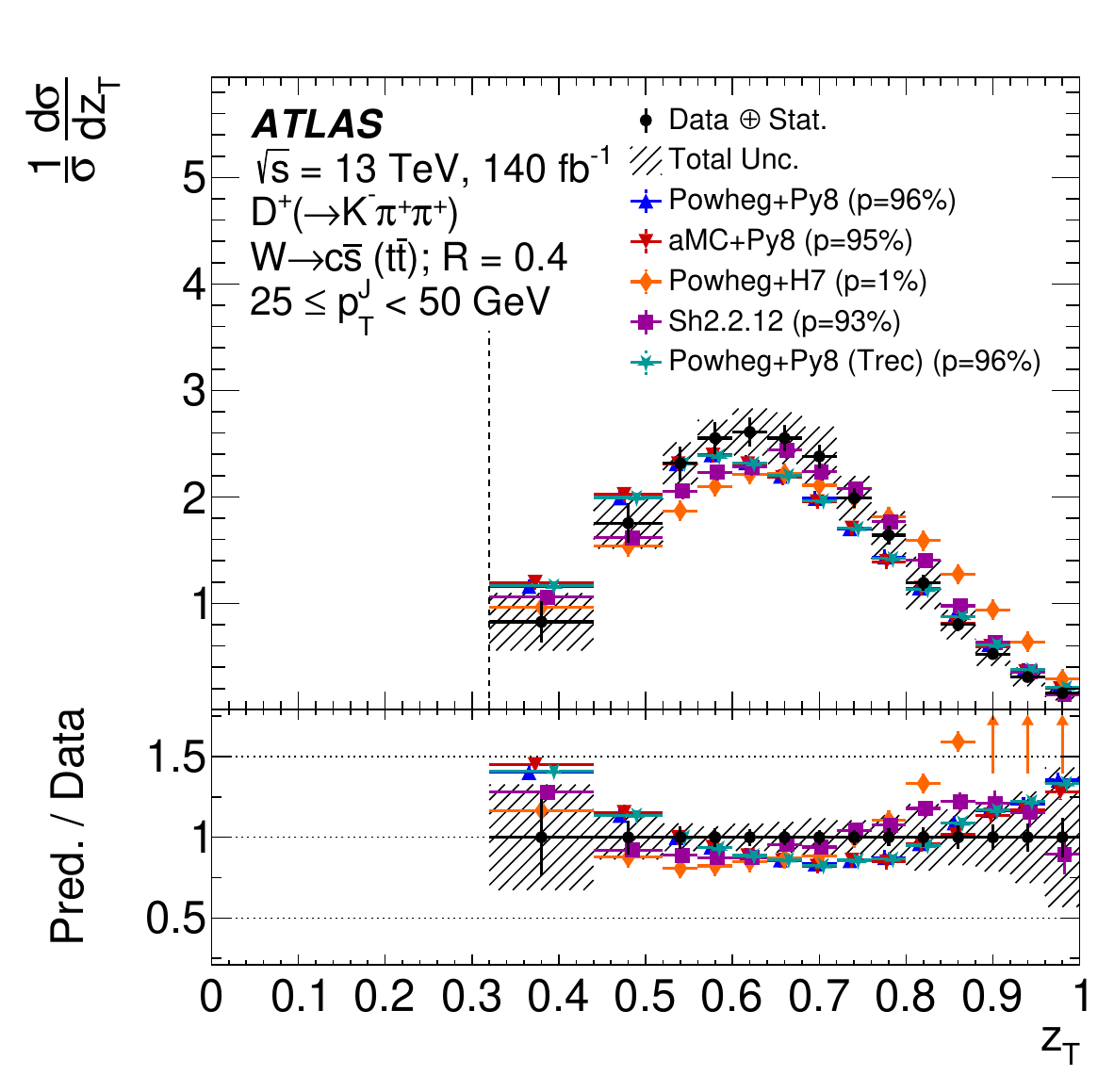}
}
\subfloat[]{
\includegraphics[width=0.24\textwidth]{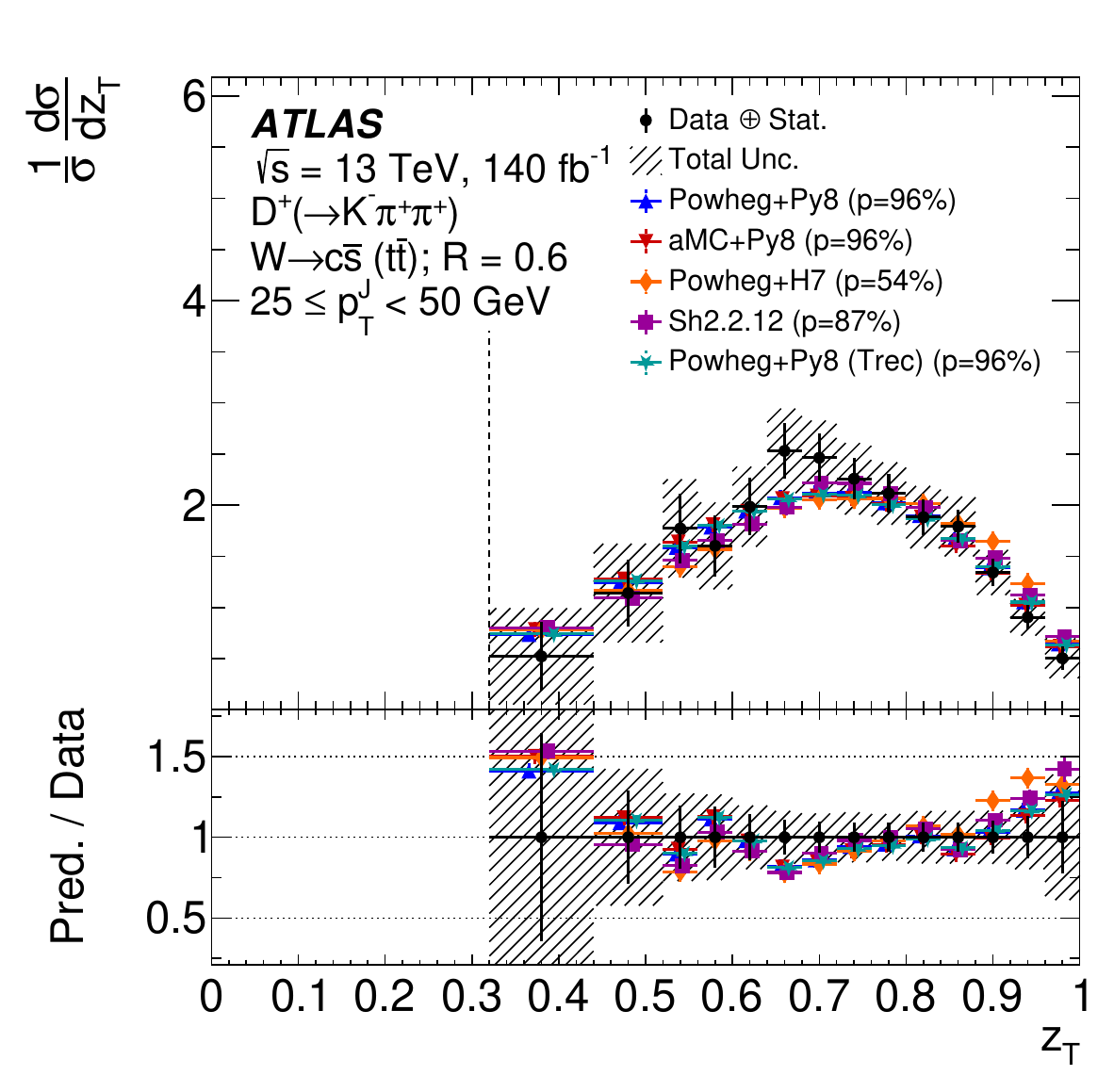}
}
\subfloat[]{
\includegraphics[width=0.24\textwidth]{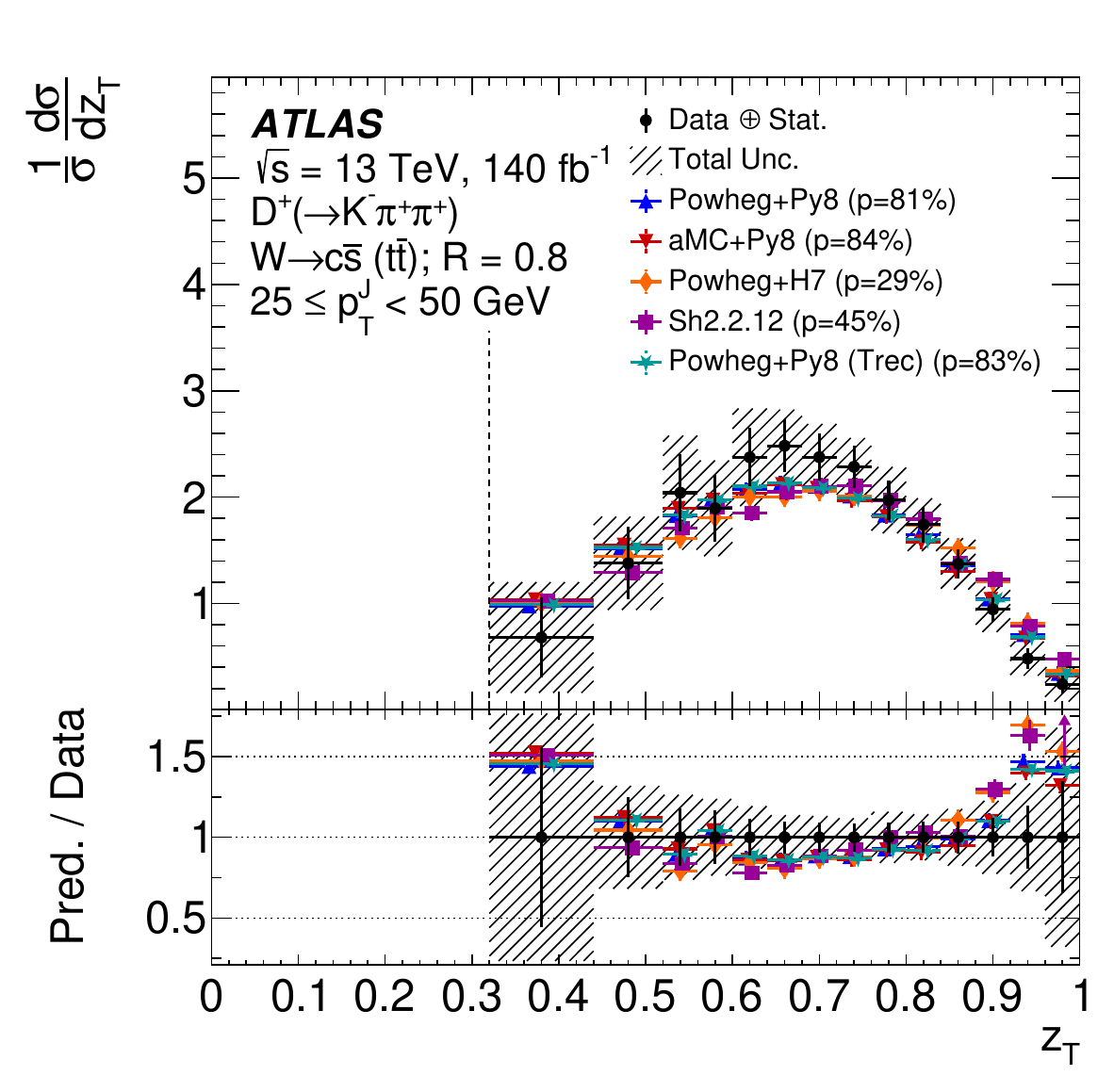}
}
\subfloat[]{
\includegraphics[width=0.24\textwidth]{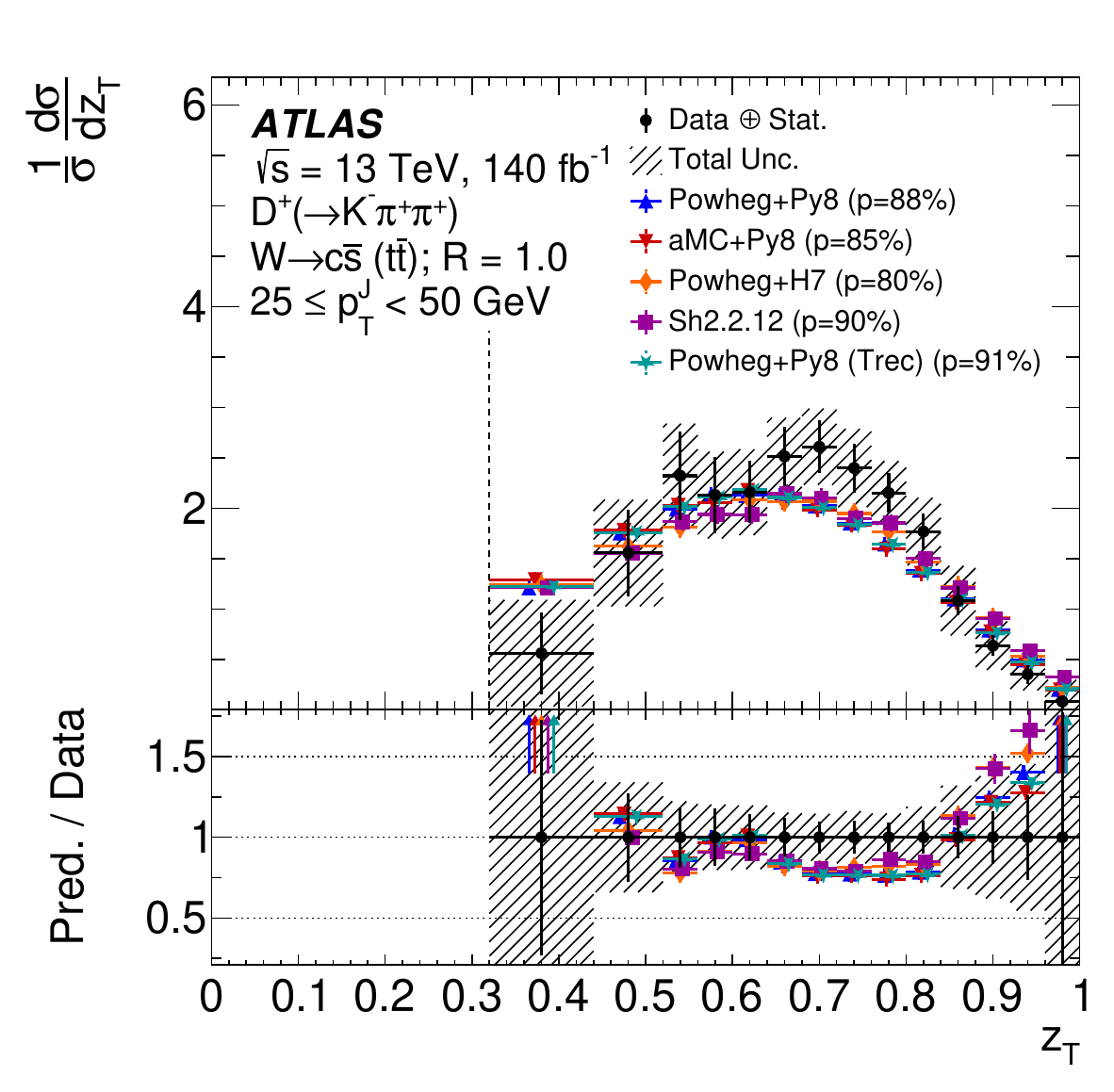}
}
\\
\subfloat[]{
\includegraphics[width=0.24\textwidth]{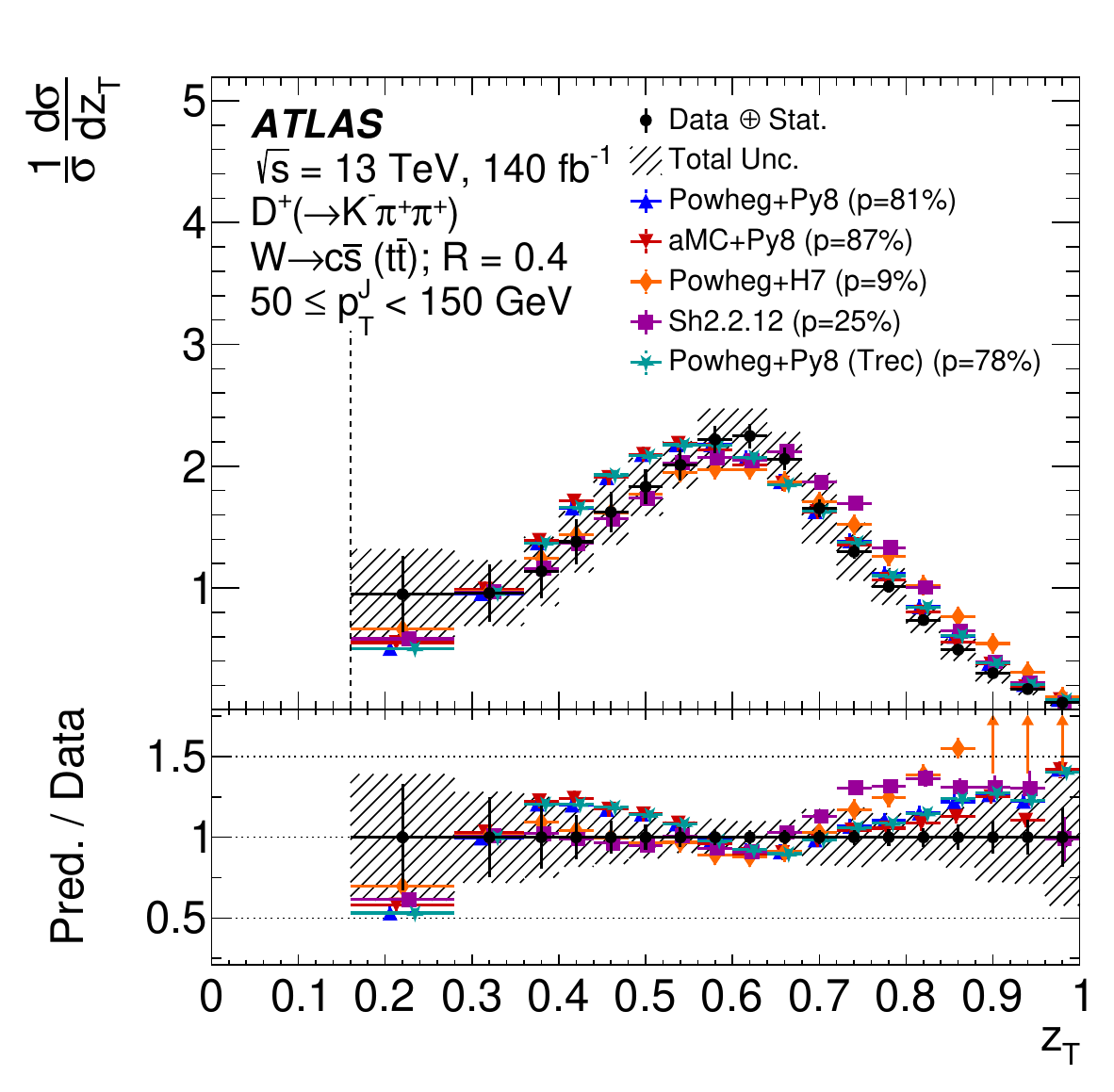}
}
\subfloat[]{
\includegraphics[width=0.24\textwidth]{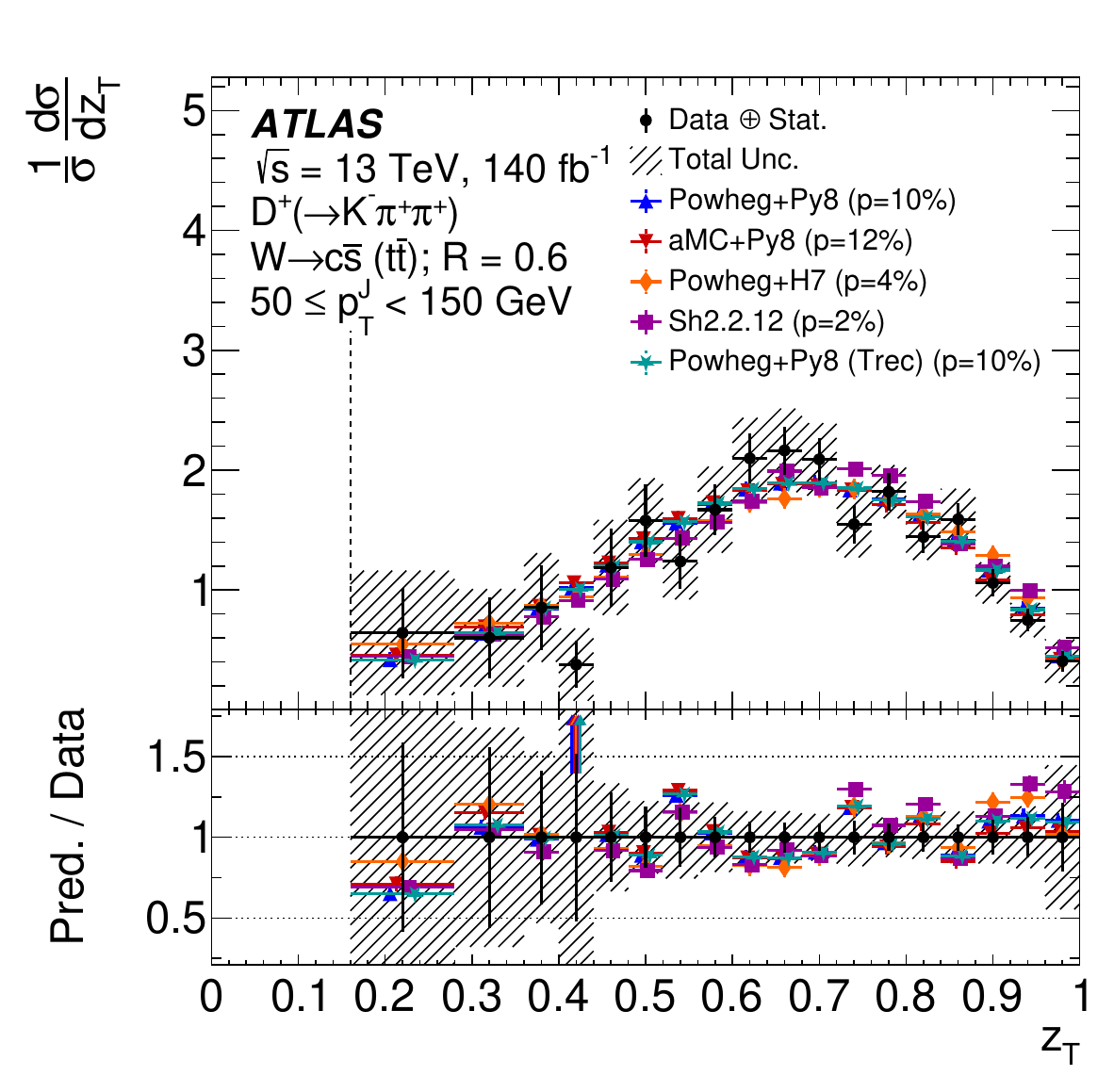}
}
\subfloat[]{
\includegraphics[width=0.24\textwidth]{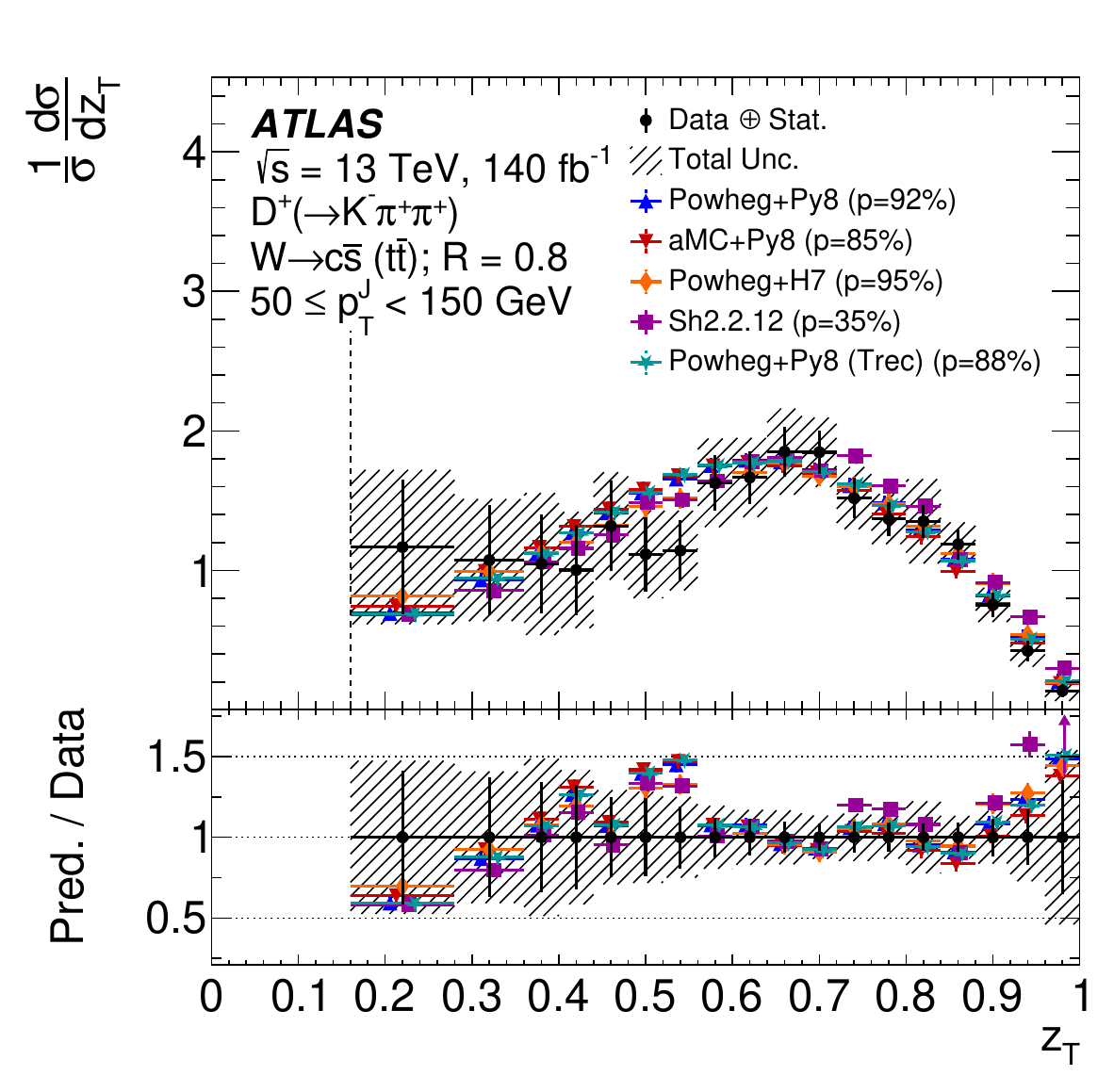}
}
\subfloat[]{
\includegraphics[width=0.24\textwidth]{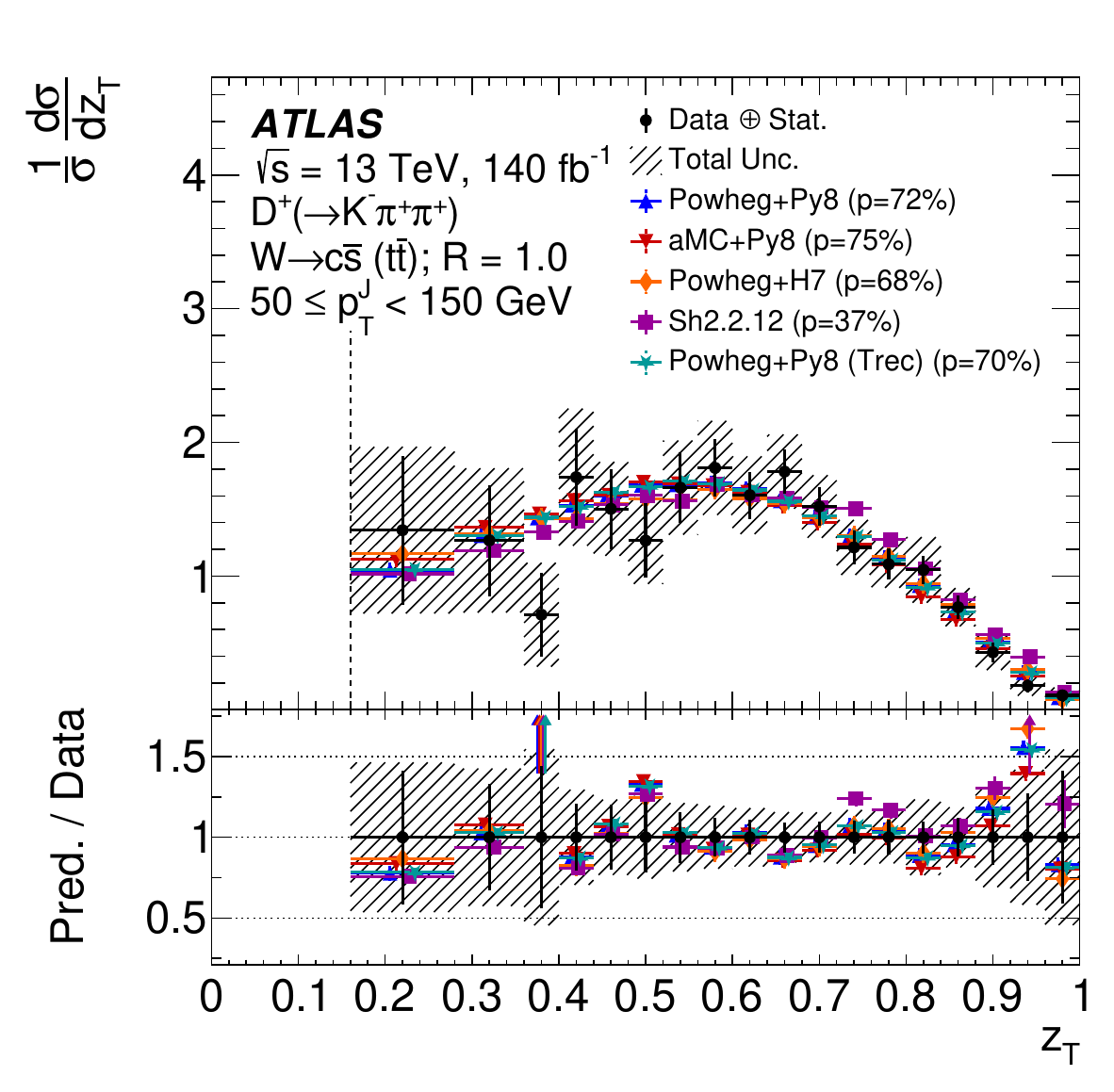}
}
\\
\caption{Normalised differential cross section at particle level of the fragmentation variable \zt for \Dplus mesons produced in \Wtocs decays via the \ttbar process.
Each row shows the distributions for a different \ptJ interval:
$25\le \ptJ < 50$~\GeV (first row) and $50\le \ptJ < 150$~\GeV (second row).
Each column corresponds to a different jet collection:
$R=0.4$ particle jets (first column),  $R=0.6$ \chjets (second column), $R=0.8$ \chjets (third column) and $R=1.0$ \chjets (fourth column).
The vertical dotted lines indicate the minimum value of the fragmentation variable that is accessible to all jets in the \ptJ interval.
The hatched bands show the total uncertainty; the $p$-values in the legends ($\ptJ \geq \SI{20}{\GeV}$) are the $\chi^2$ probabilities of the compatibility of the data with the corresponding MC prediction, as defined in \Sect{\ref{sec:results:compatibility}}.
Arrows in the ratio panels indicate predictions outside the displayed range.
}
\label{fig:results:Dplus_2tag-zt}
\end{figure}

\begin{figure}[tbph]
\centering
\subfloat[]{
\includegraphics[width=0.24\textwidth]{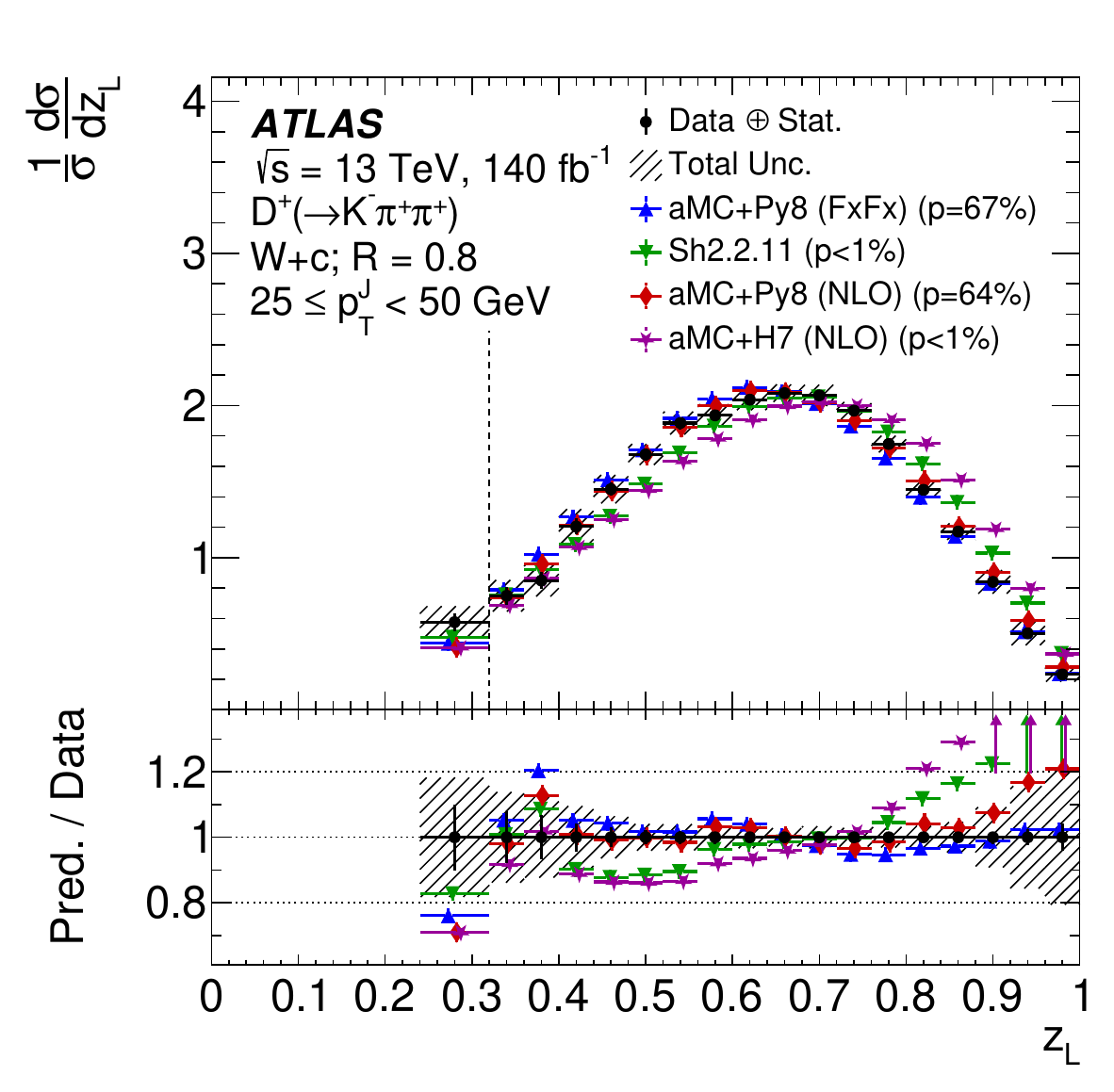}
}
\subfloat[]{
\includegraphics[width=0.24\textwidth]{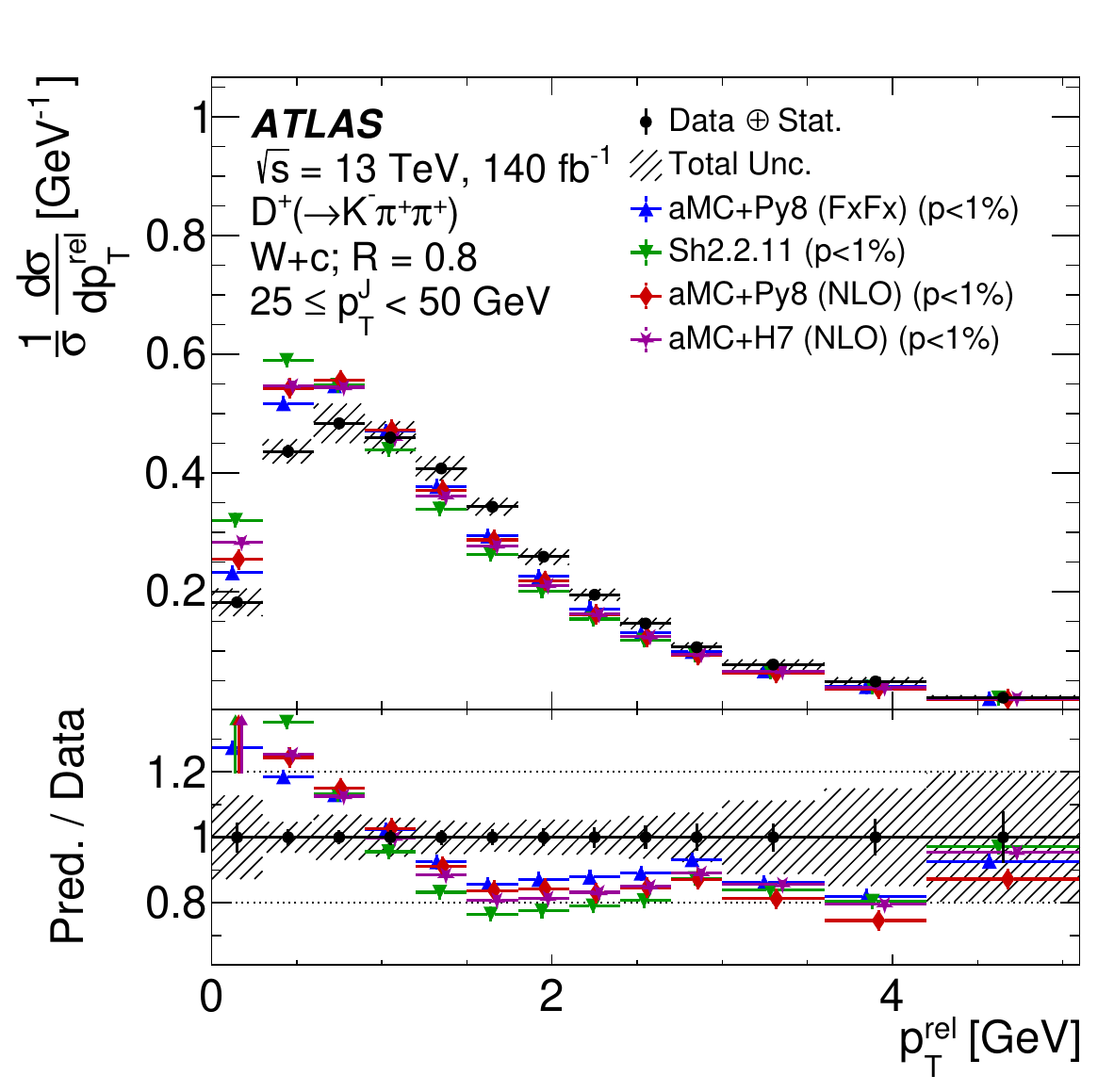}
}
\subfloat[]{
\includegraphics[width=0.24\textwidth]{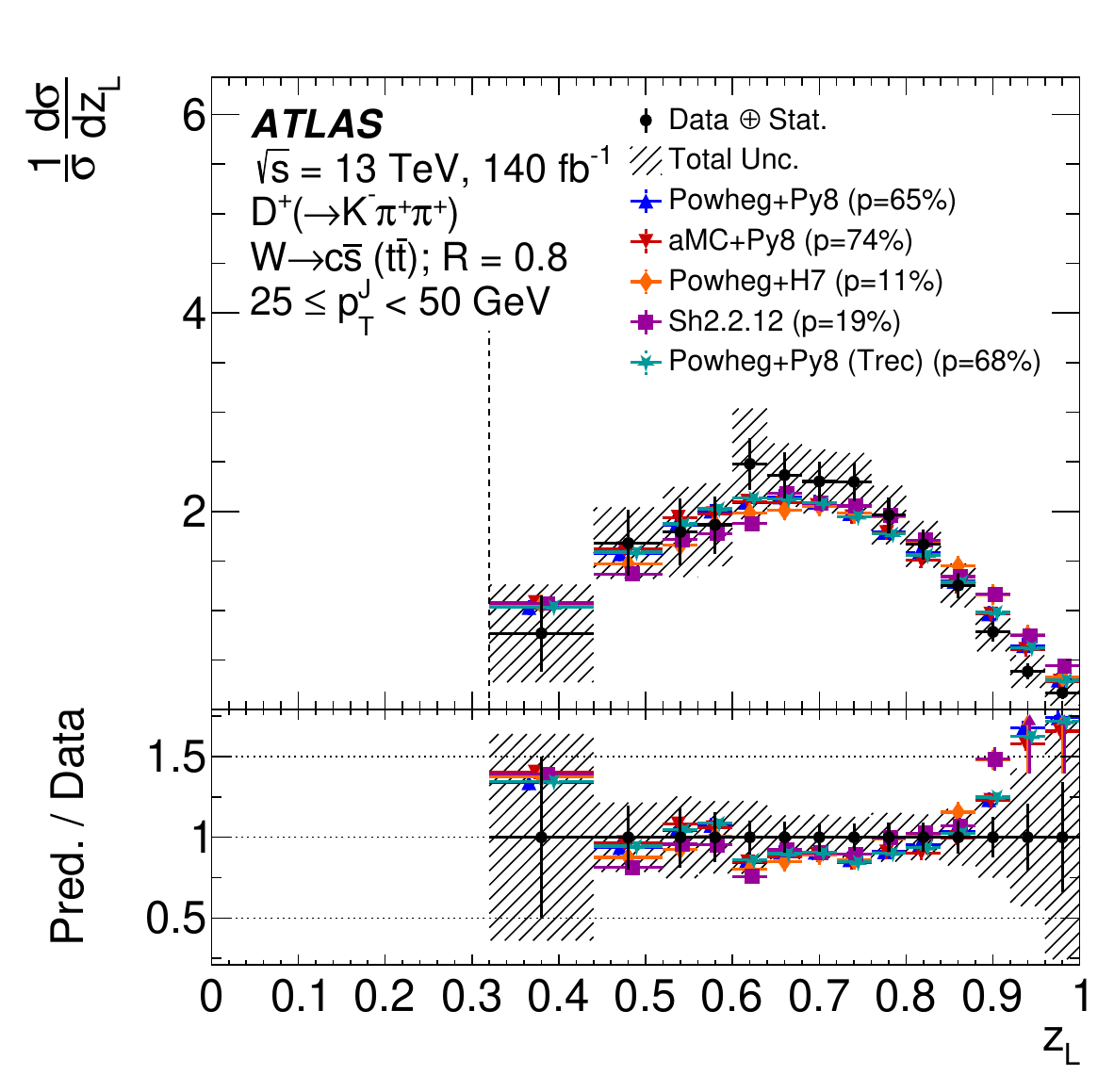}
}
\subfloat[]{
\includegraphics[width=0.24\textwidth]{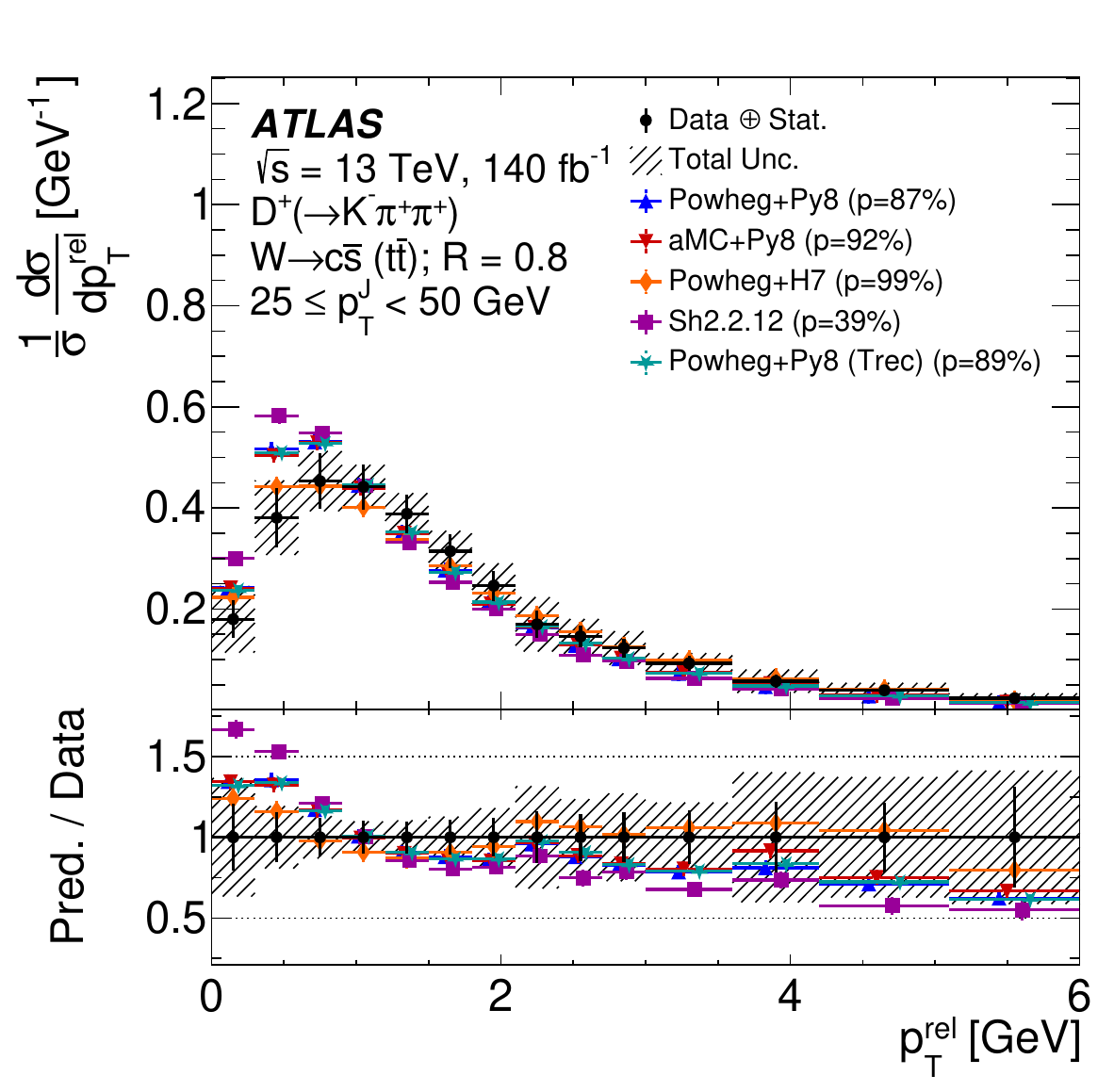}
}
\\
\subfloat[]{
\includegraphics[width=0.24\textwidth]{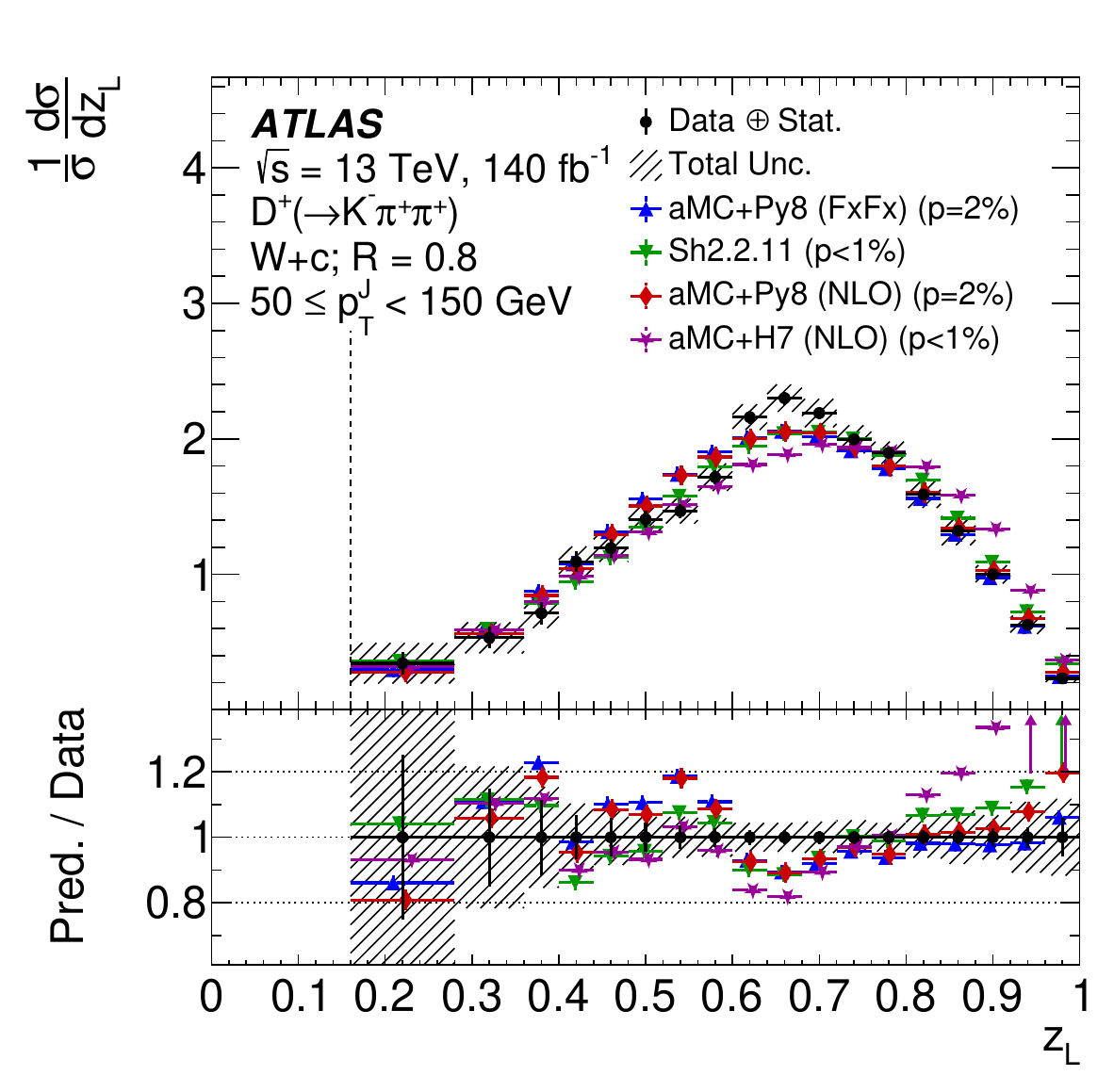}
}
\subfloat[]{
\includegraphics[width=0.24\textwidth]{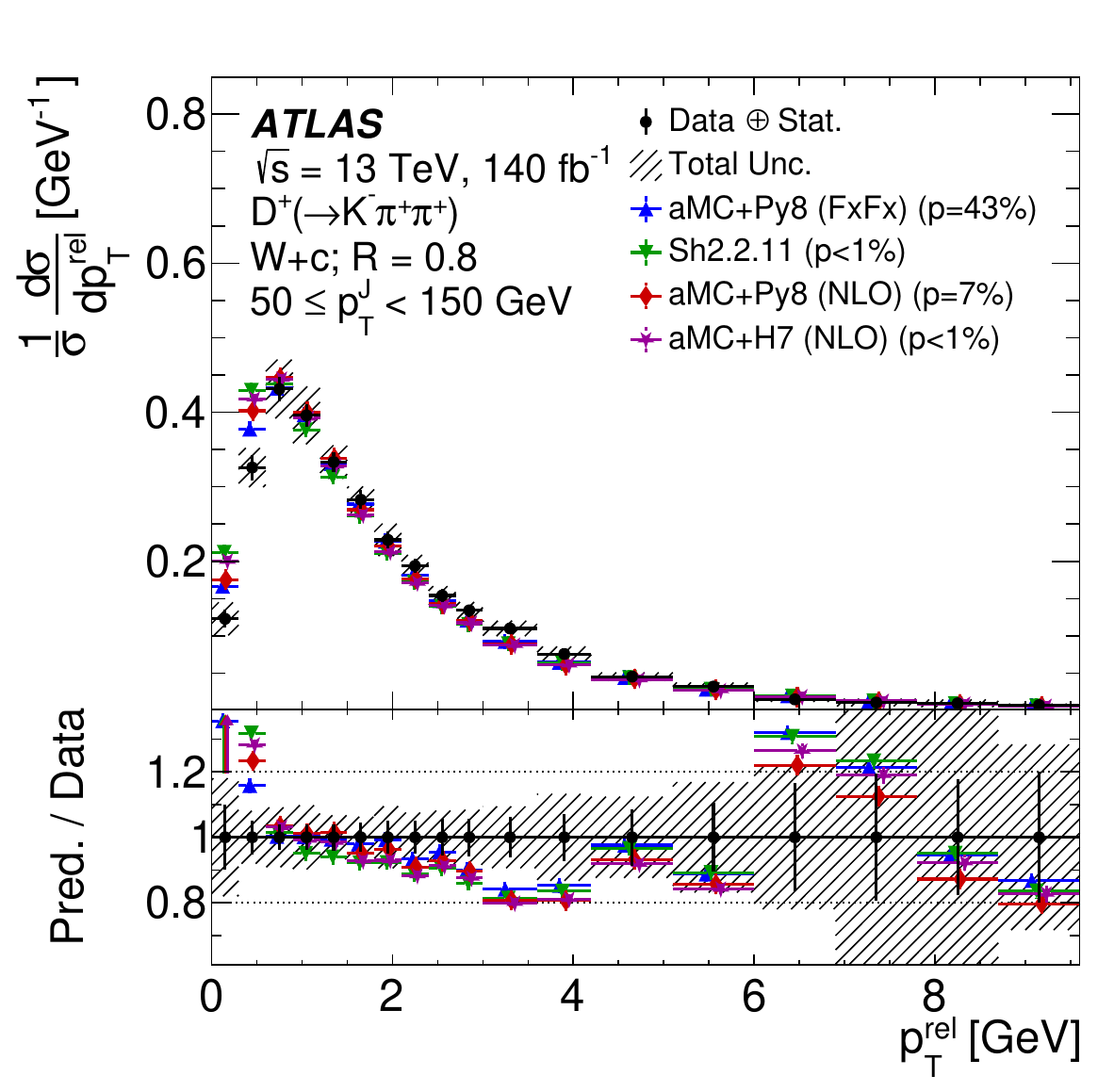}
}
\subfloat[]{
\includegraphics[width=0.24\textwidth]{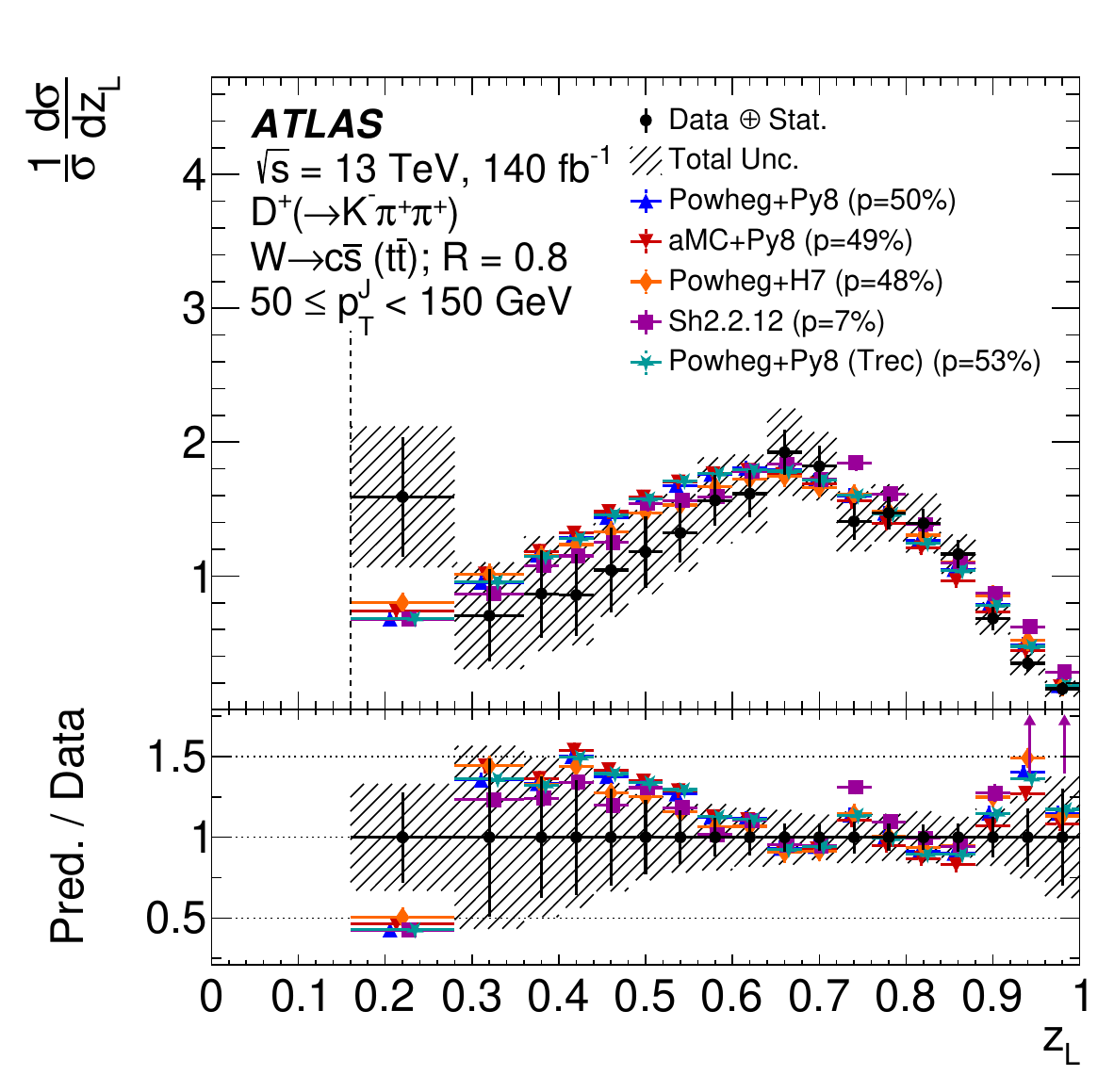}
}
\subfloat[]{
\includegraphics[width=0.24\textwidth]{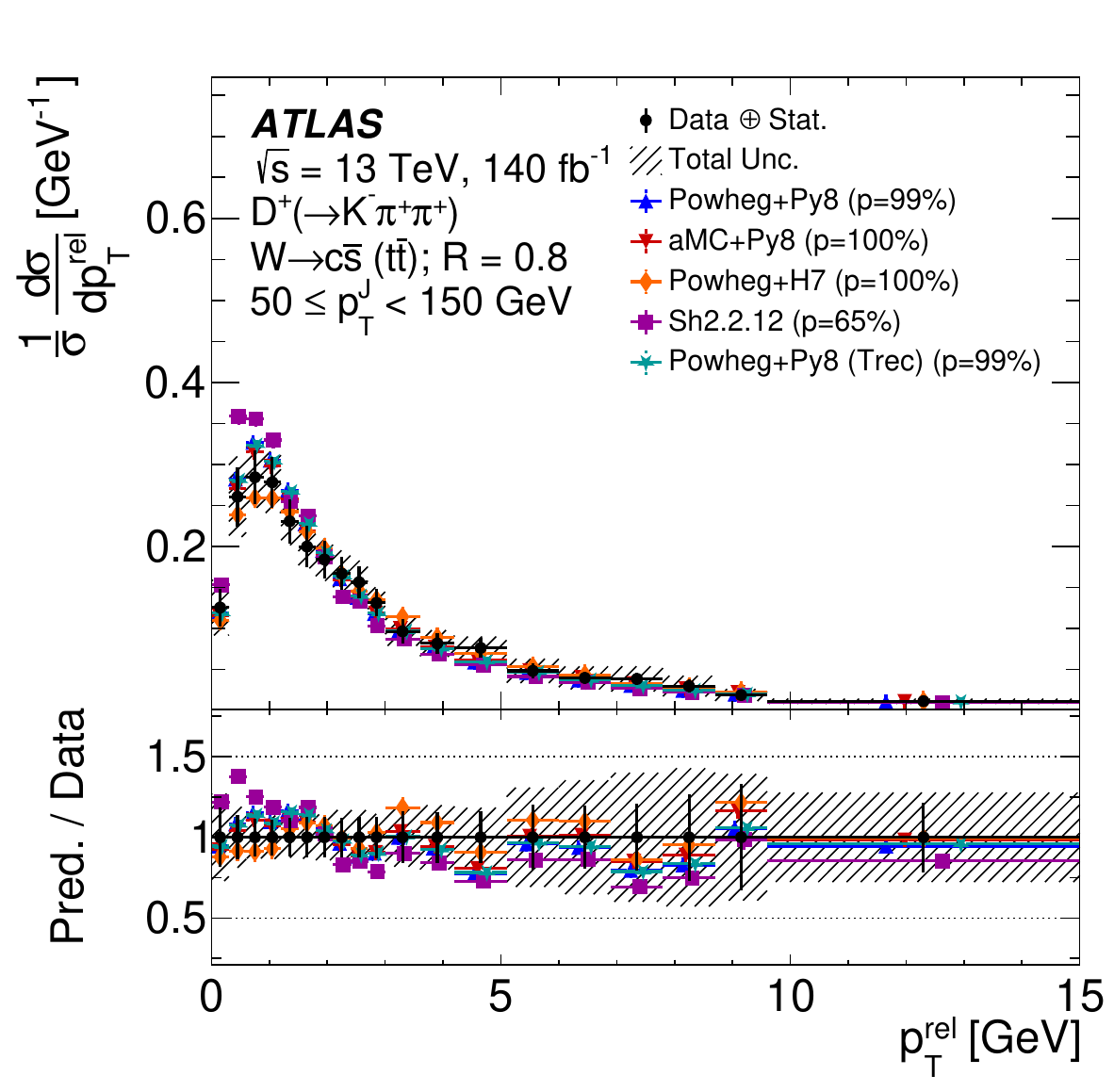}
}
\\
\caption{Normalised differential cross section at particle level for \Dplus mesons and $R=0.8$ \chjets,
for $25 \le \ptJ < 50$~\GeV (top row) and $50 \le \ptJ < 150$~\GeV (bottom row),
as a function of \zl and \ptRel in \Wplusc events (first and second column) and in \Wtocs decays in \ttbar events (third and fourth column).
The other jet collections are shown in \Figrange{\ref{fig:resultsSection:Dplus_bin3}}{\ref{fig:resultsSection:Dplus_bin4_ttbar}}.
The vertical dotted lines indicate the minimum value of the fragmentation variable that is accessible to all jets in the \ptJ interval.
The hatched bands show the total uncertainty; the $p$-values in the legends are the $\chi^2$ probabilities of the compatibility of the data with the corresponding MC prediction, as defined in \Sect{\ref{sec:results:compatibility}}.
Arrows in the ratio panels indicate predictions outside the displayed range.
}
\label{fig:results:Dplus_R8-bin34}
\end{figure}

\begin{figure}[tbph]
\centering
\subfloat[]{
\includegraphics[width=0.24\textwidth]{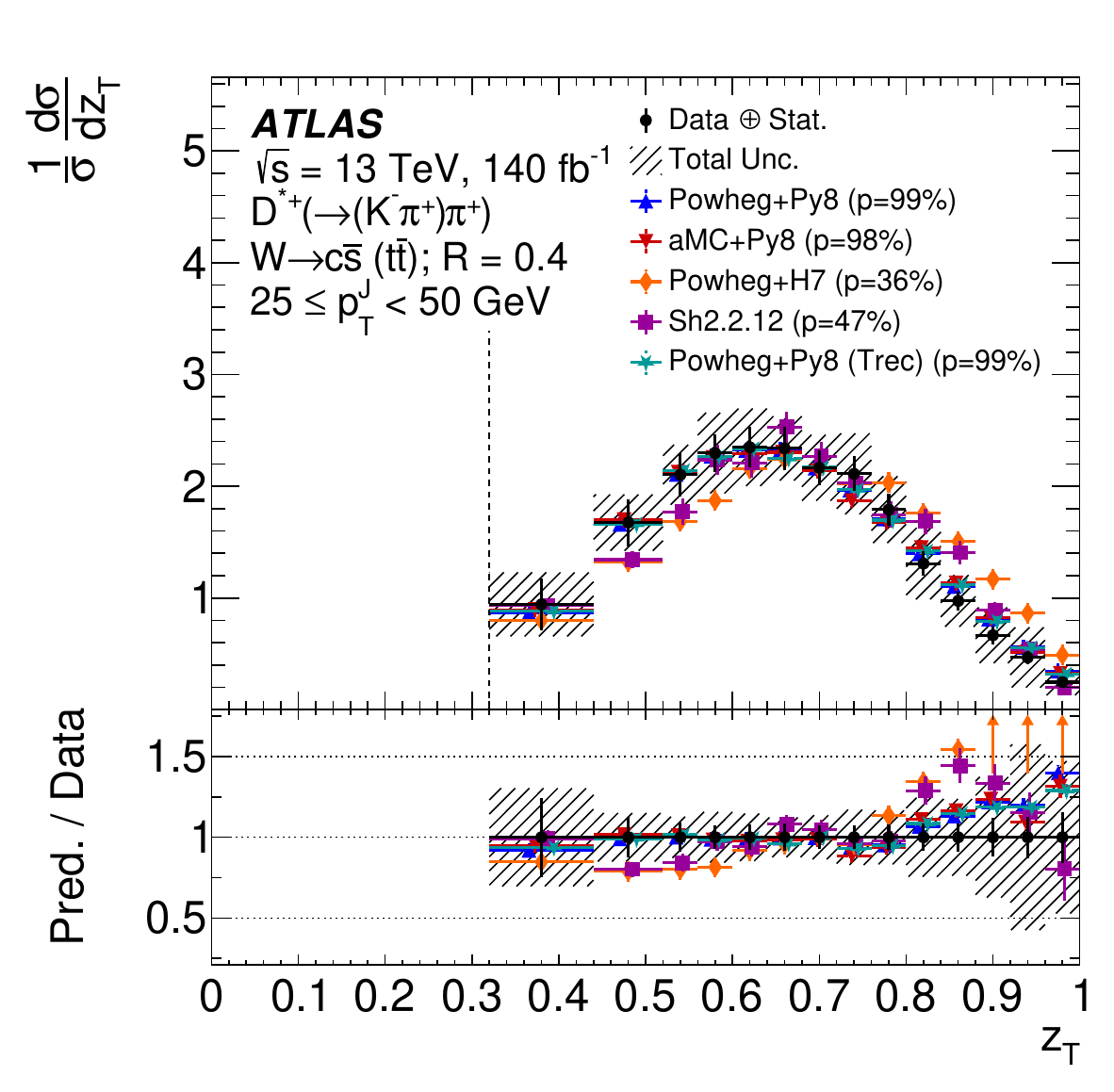}
}
\subfloat[]{
\includegraphics[width=0.24\textwidth]{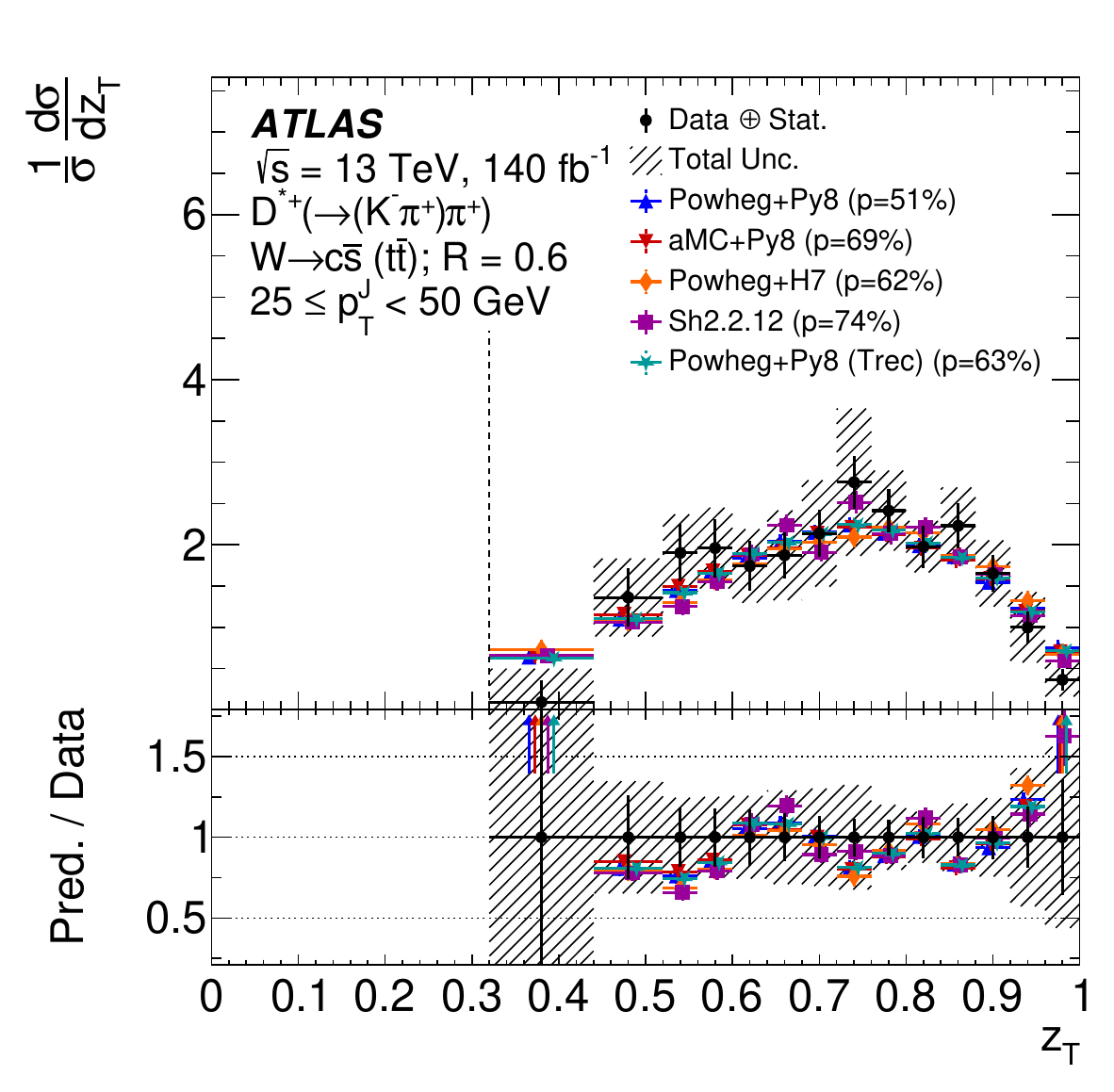}
}
\subfloat[]{
\includegraphics[width=0.24\textwidth]{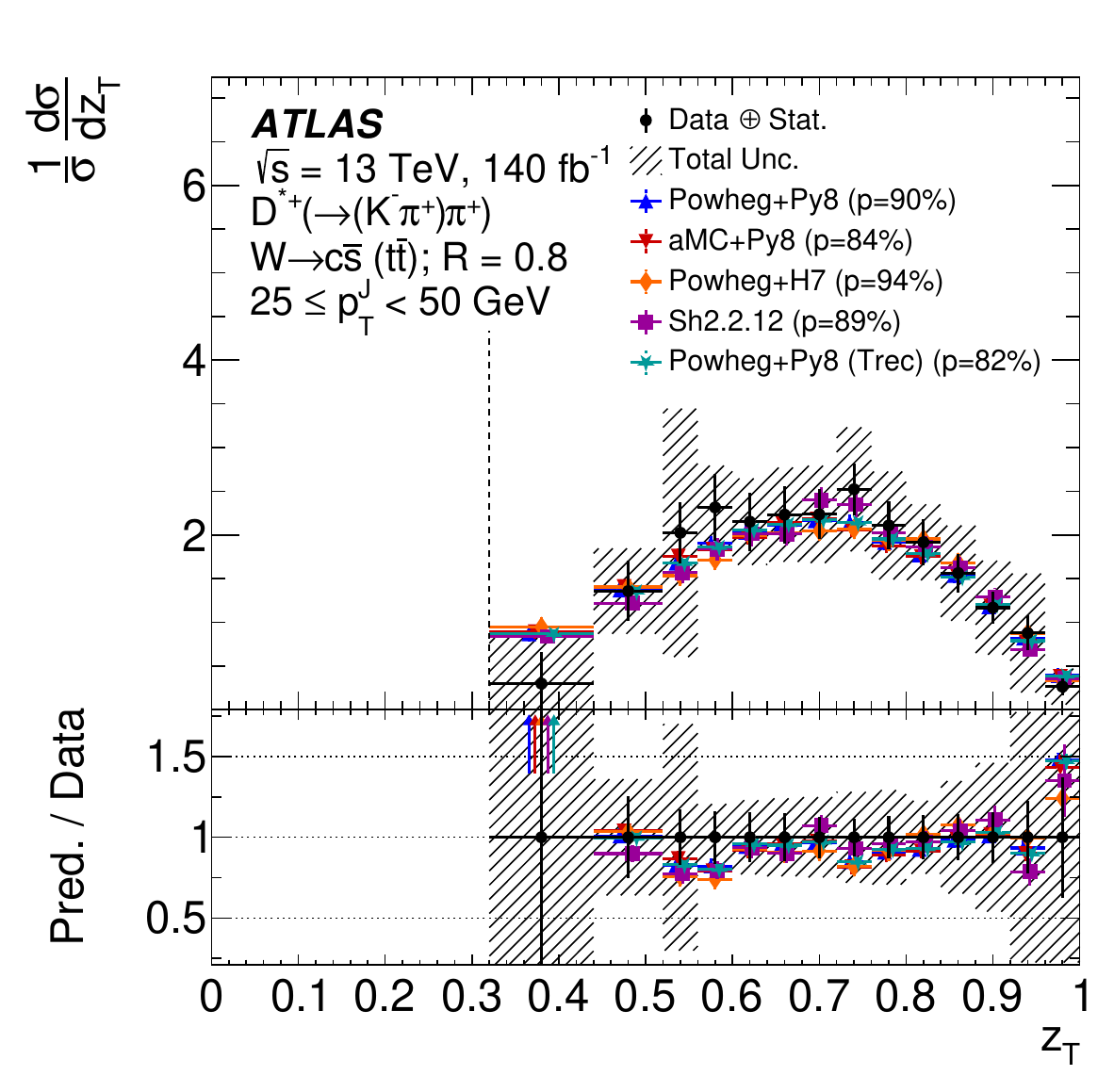}
}
\subfloat[]{
\includegraphics[width=0.24\textwidth]{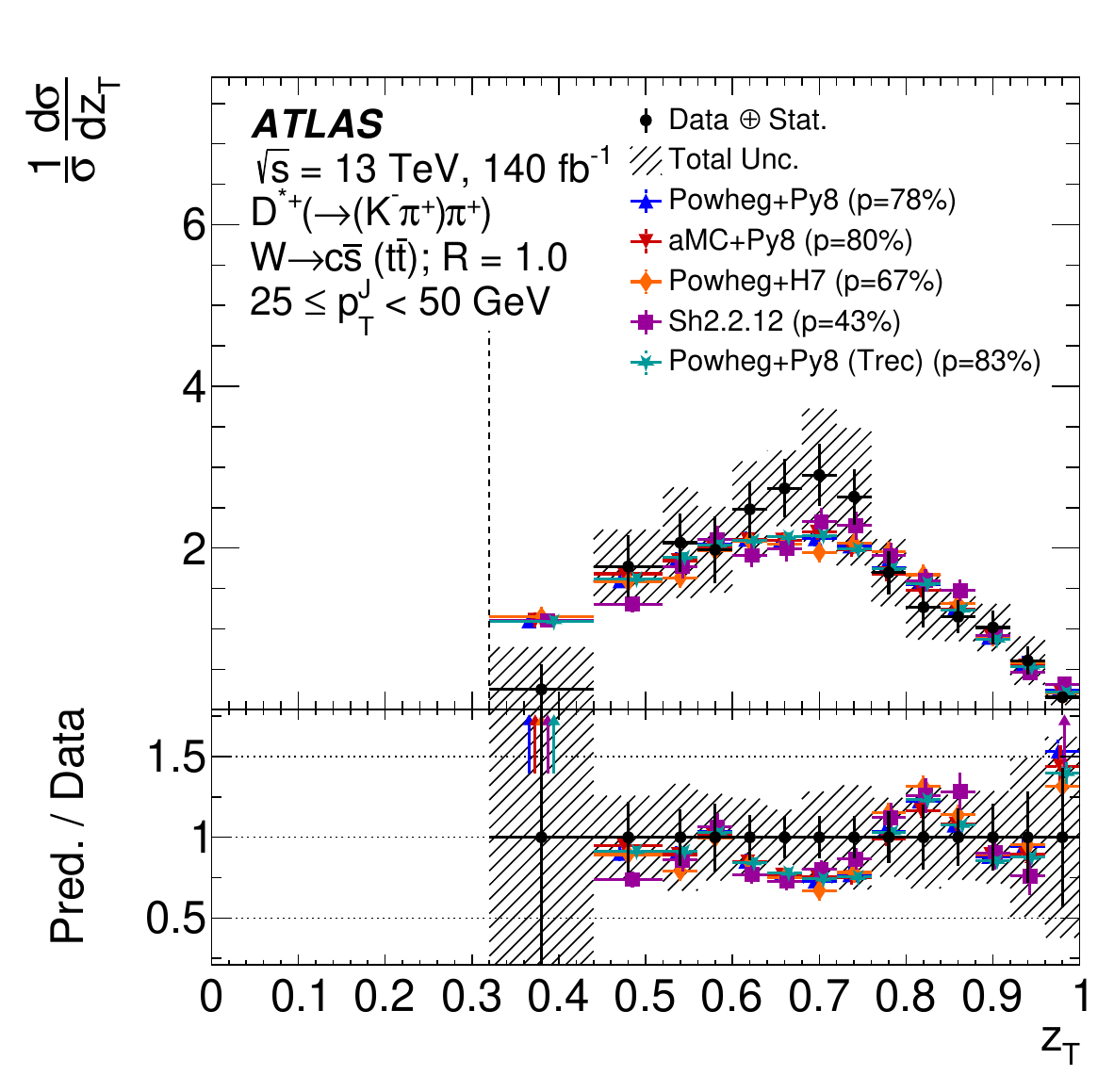}
}
\\
\subfloat[]{
\includegraphics[width=0.24\textwidth]{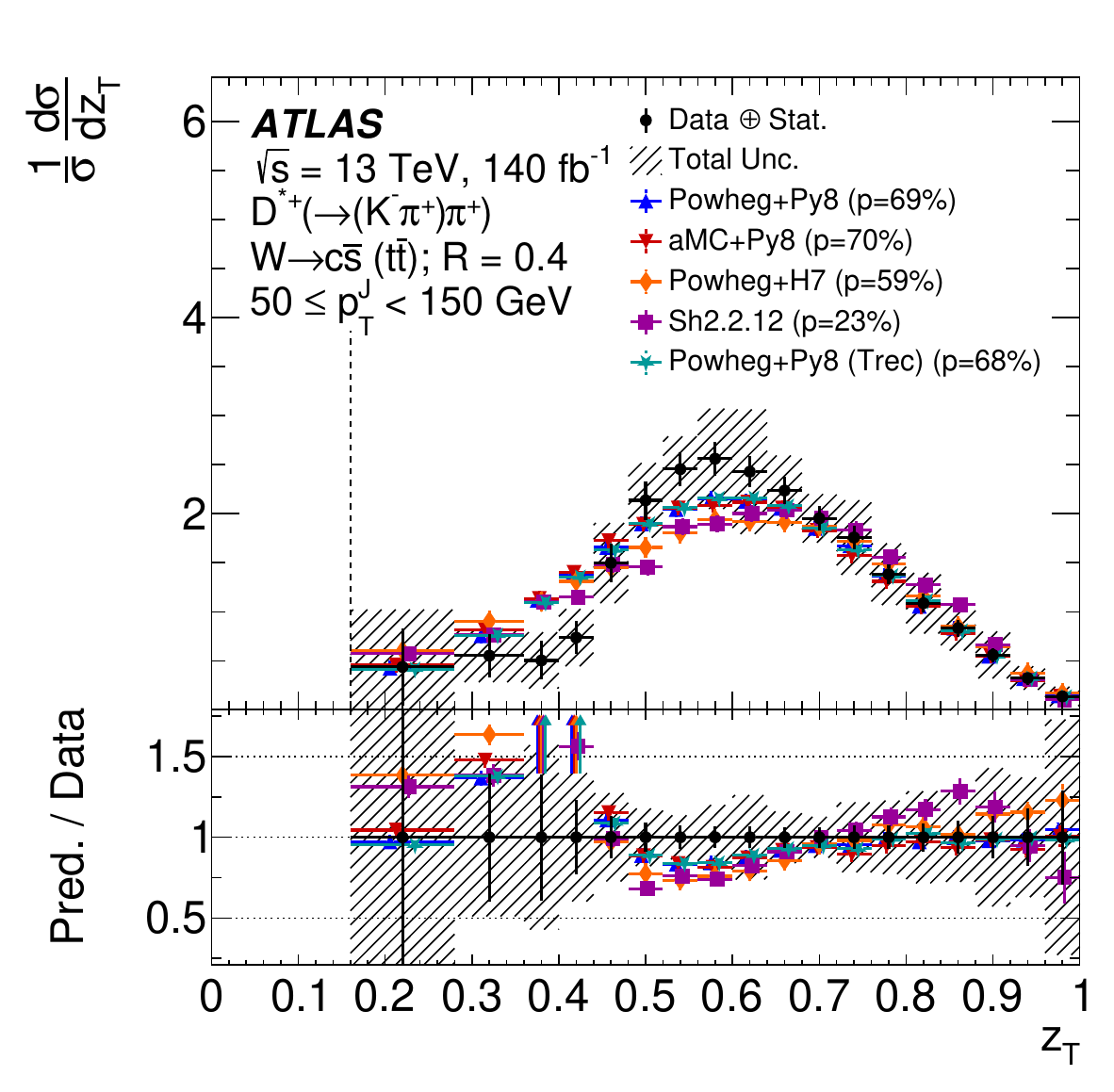}
}
\subfloat[]{
\includegraphics[width=0.24\textwidth]{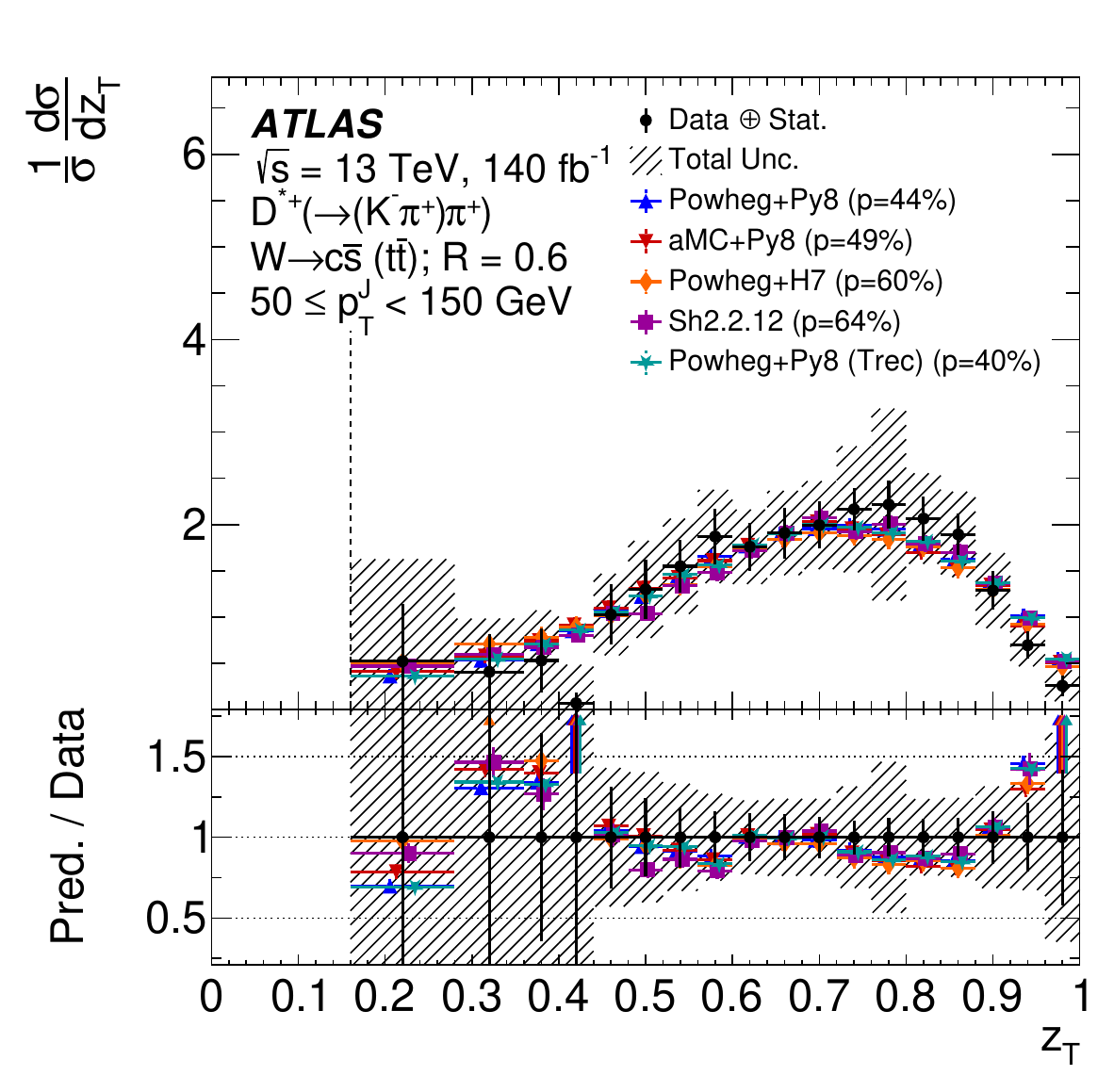}
}
\subfloat[]{
\includegraphics[width=0.24\textwidth]{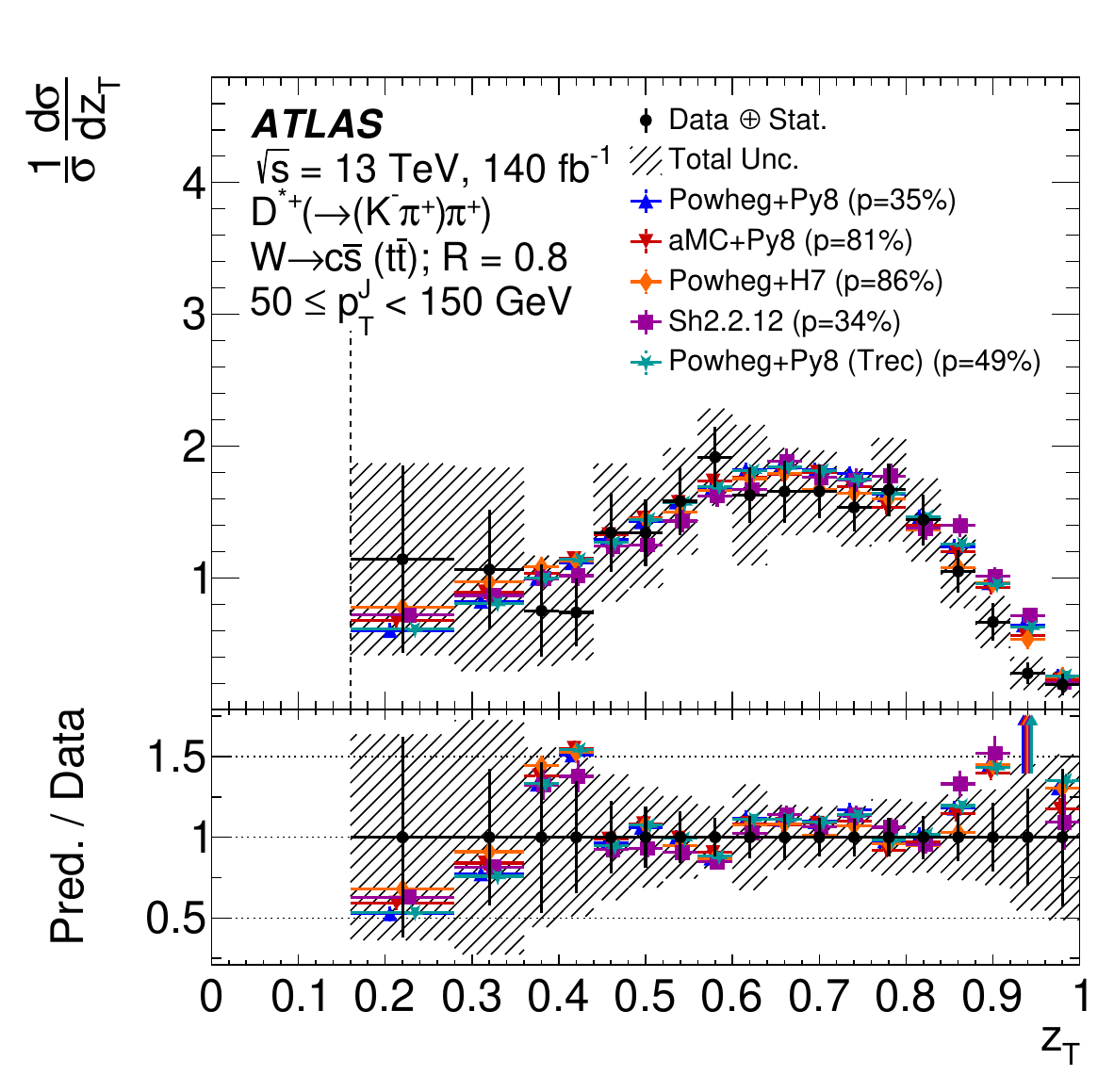}
}
\subfloat[]{
\includegraphics[width=0.24\textwidth]{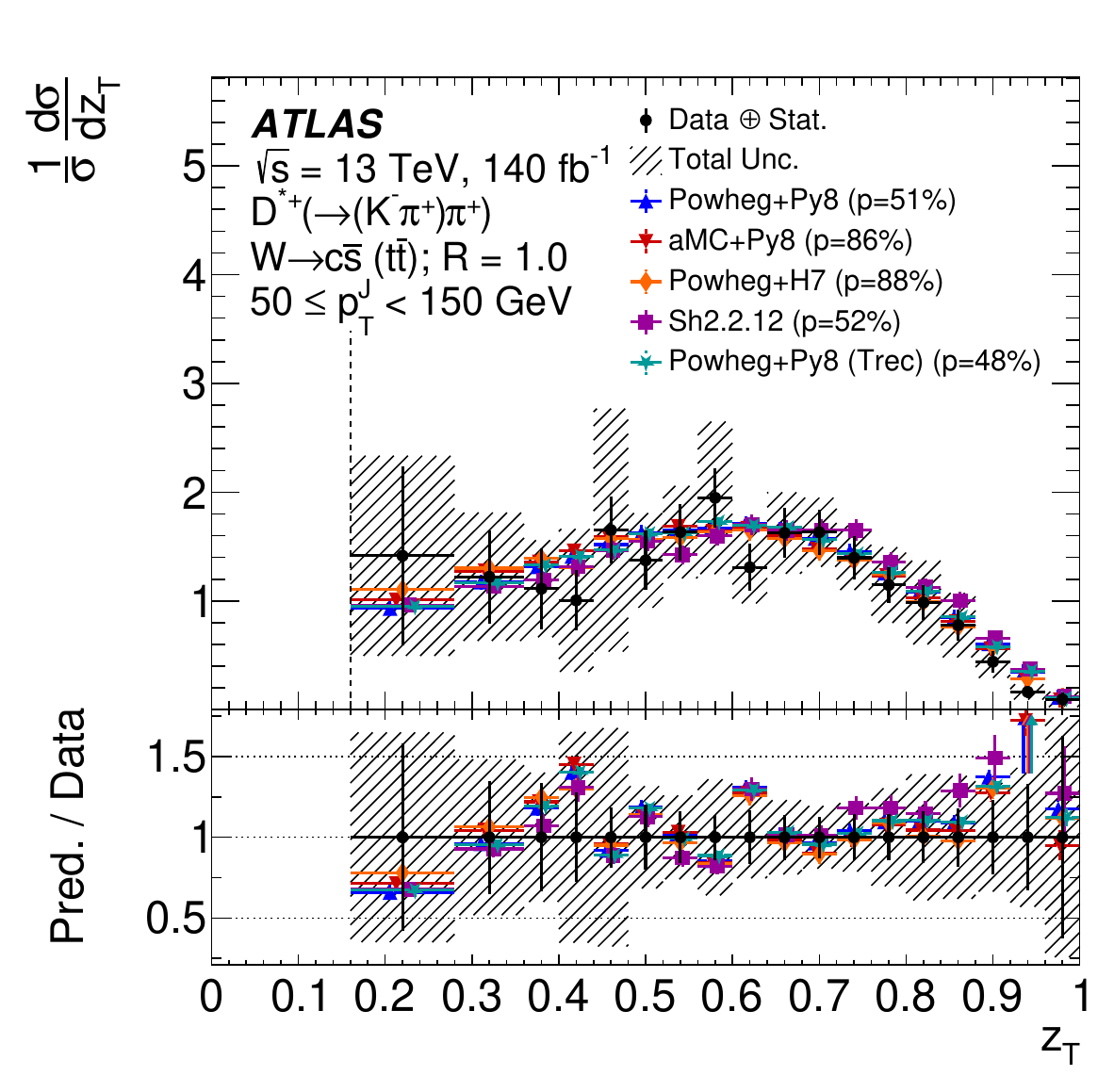}
}
\\
\caption{Normalised differential cross section at particle level of the fragmentation variable \zt for \DstarPlus mesons produced in \Wtocs decays via the \ttbar process.
Each row shows the distributions for a different \ptJ interval:
$25\le \ptJ < 50$~\GeV (first row) and $50\le \ptJ < 150$~\GeV (second row).
Each column corresponds to a different jet collection:
$R=0.4$ particle jets (first column),  $R=0.6$ \chjets (second column), $R=0.8$ \chjets (third column) and $R=1.0$ \chjets (fourth column).
The vertical dotted lines indicate the minimum value of the fragmentation variable that is accessible to all jets in the \ptJ interval.
The hatched bands show the total uncertainty; the $p$-values in the legends ($\ptJ \geq \SI{20}{\GeV}$) are the $\chi^2$ probabilities of the compatibility of the data with the corresponding MC prediction, as defined in \Sect{\ref{sec:results:compatibility}}.
Arrows in the ratio panels indicate predictions outside the displayed range.
}
\label{fig:results:Dstar_2tag-zt}
\end{figure}

\begin{figure}[!t]
\centering
\subfloat[]{
\includegraphics[width=0.24\textwidth]{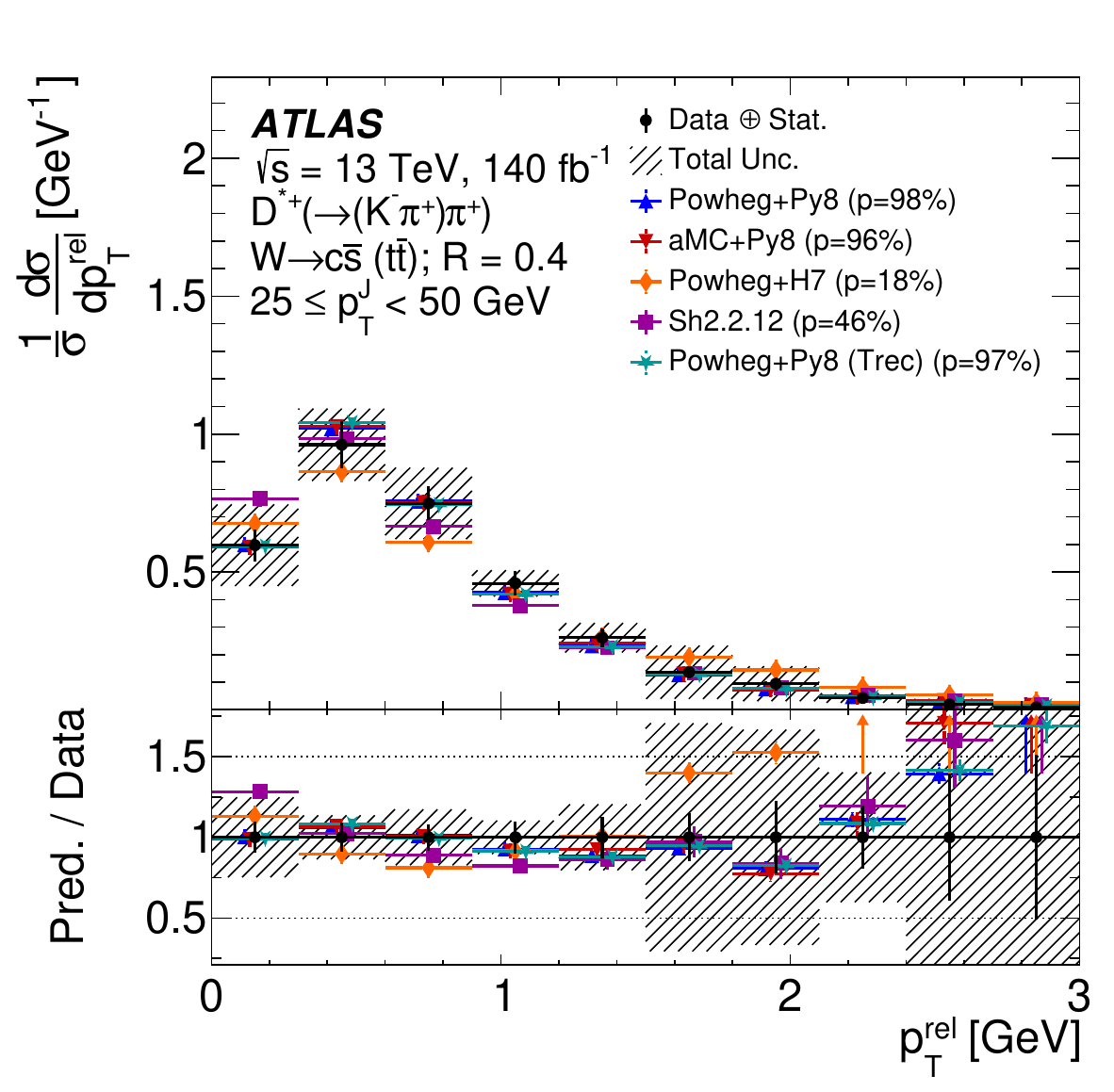}
}
\subfloat[]{
\includegraphics[width=0.24\textwidth]{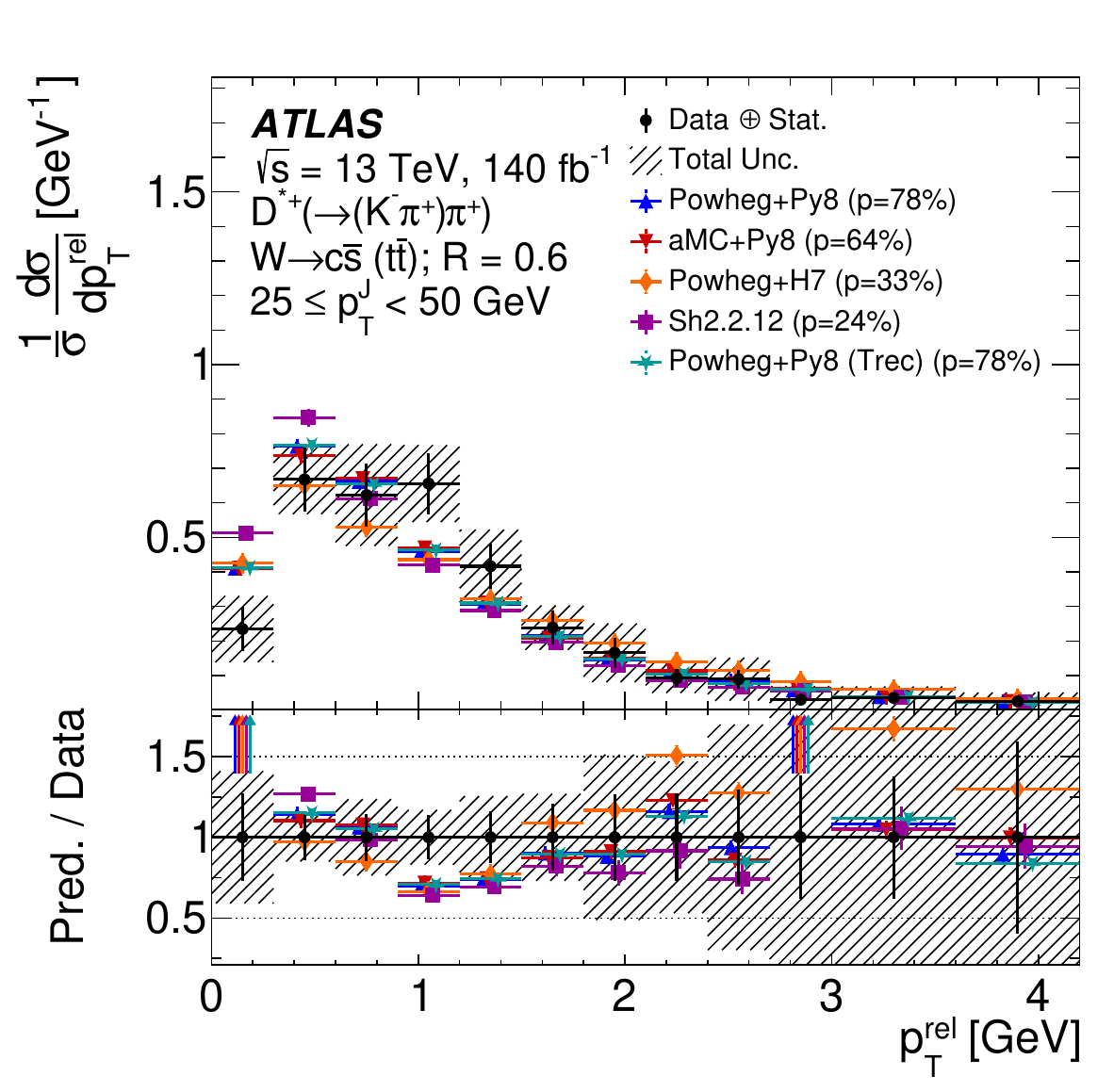}
}
\subfloat[]{
\includegraphics[width=0.24\textwidth]{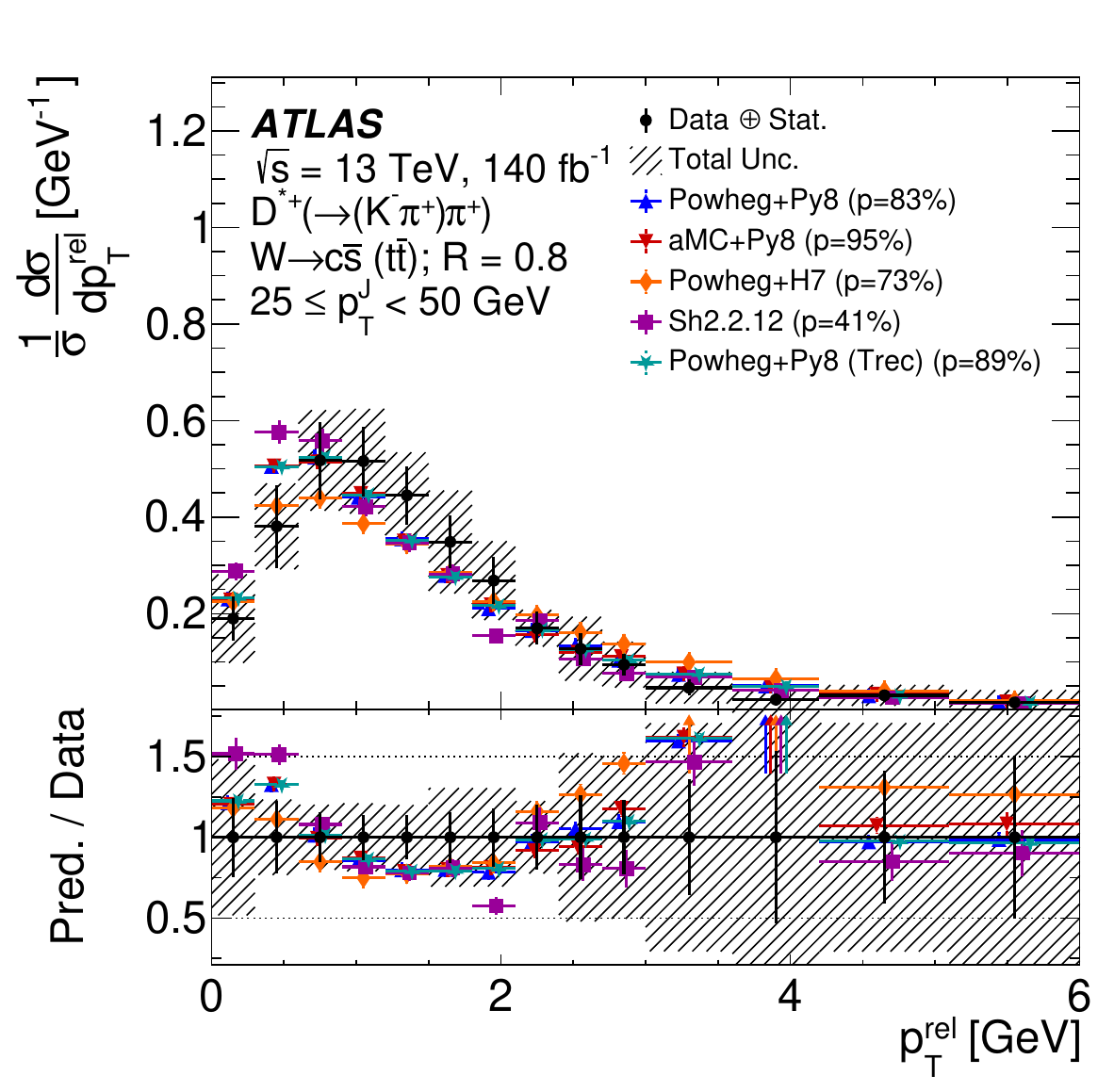}
}
\subfloat[]{
\includegraphics[width=0.24\textwidth]{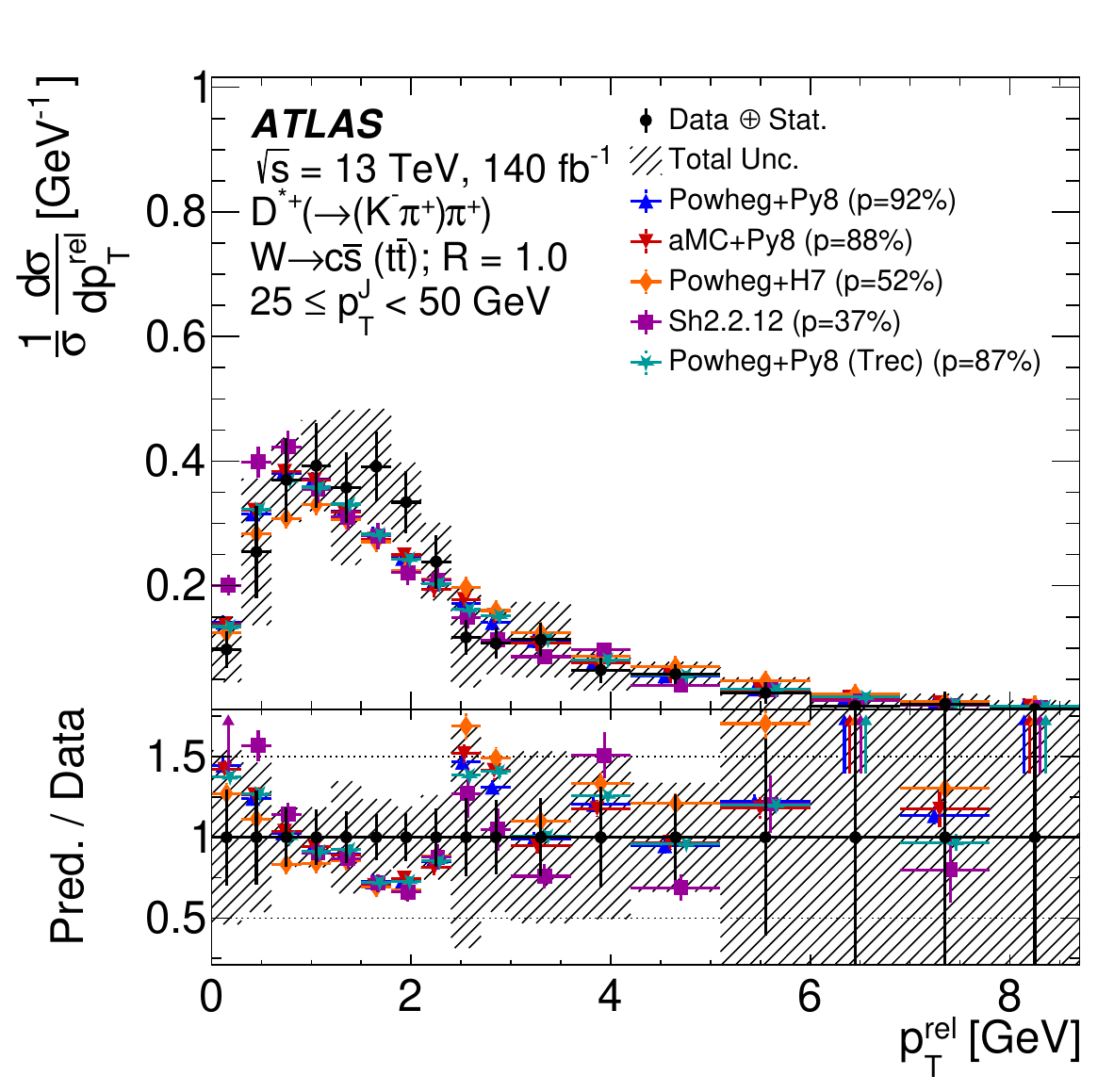}
}
\\
\subfloat[]{
\includegraphics[width=0.24\textwidth]{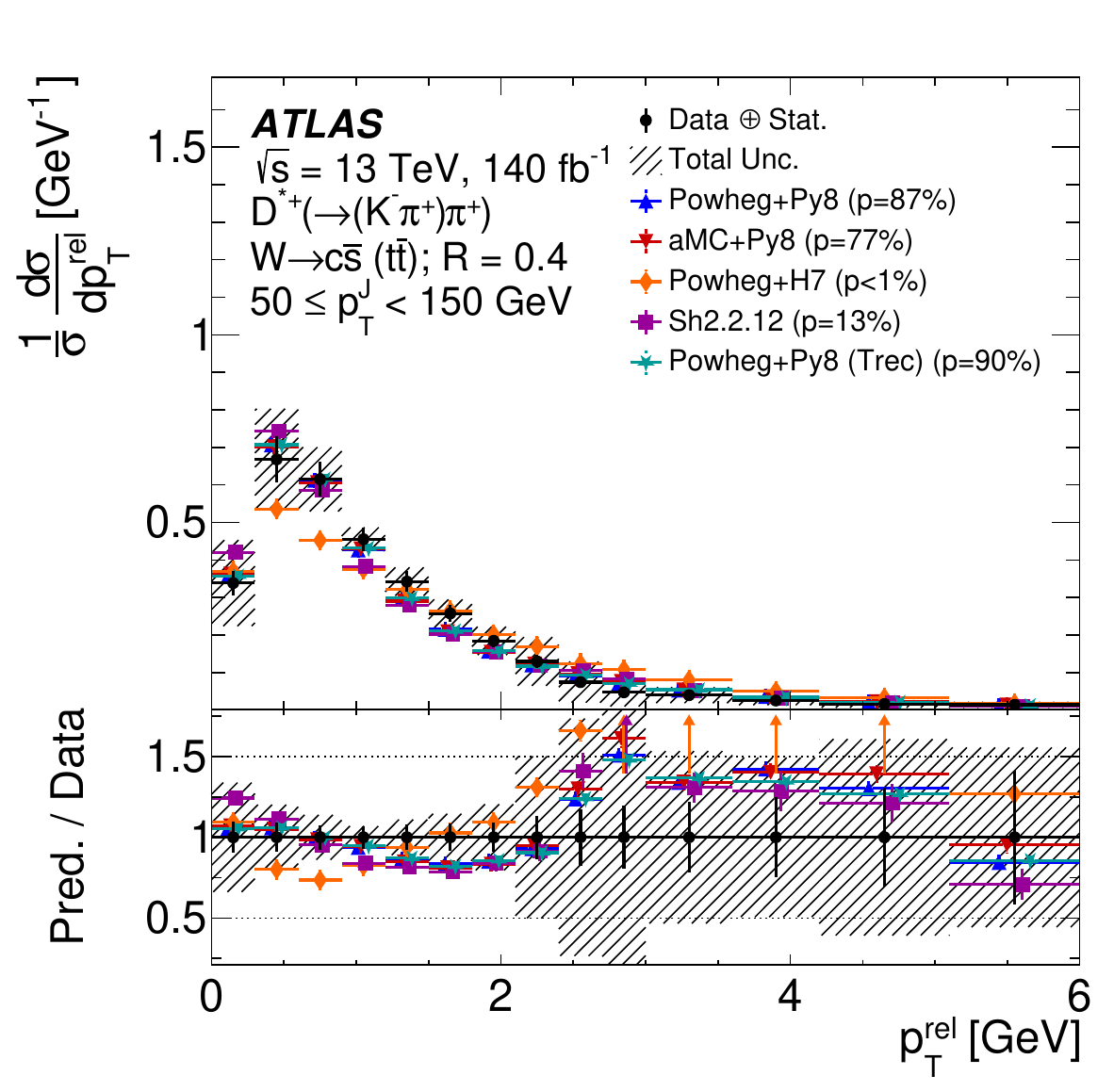}
}
\subfloat[]{
\includegraphics[width=0.24\textwidth]{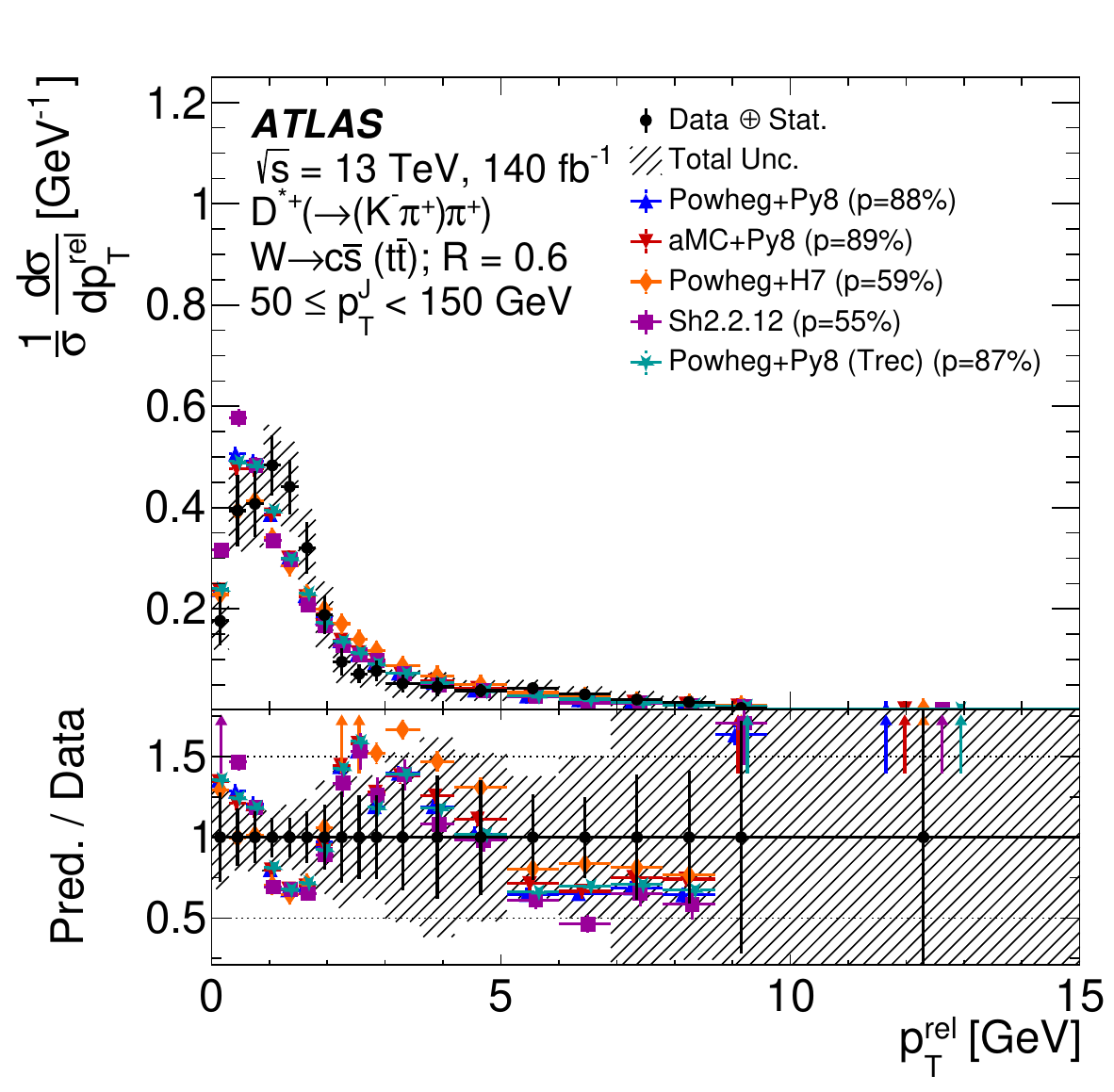}
}
\subfloat[]{
\includegraphics[width=0.24\textwidth]{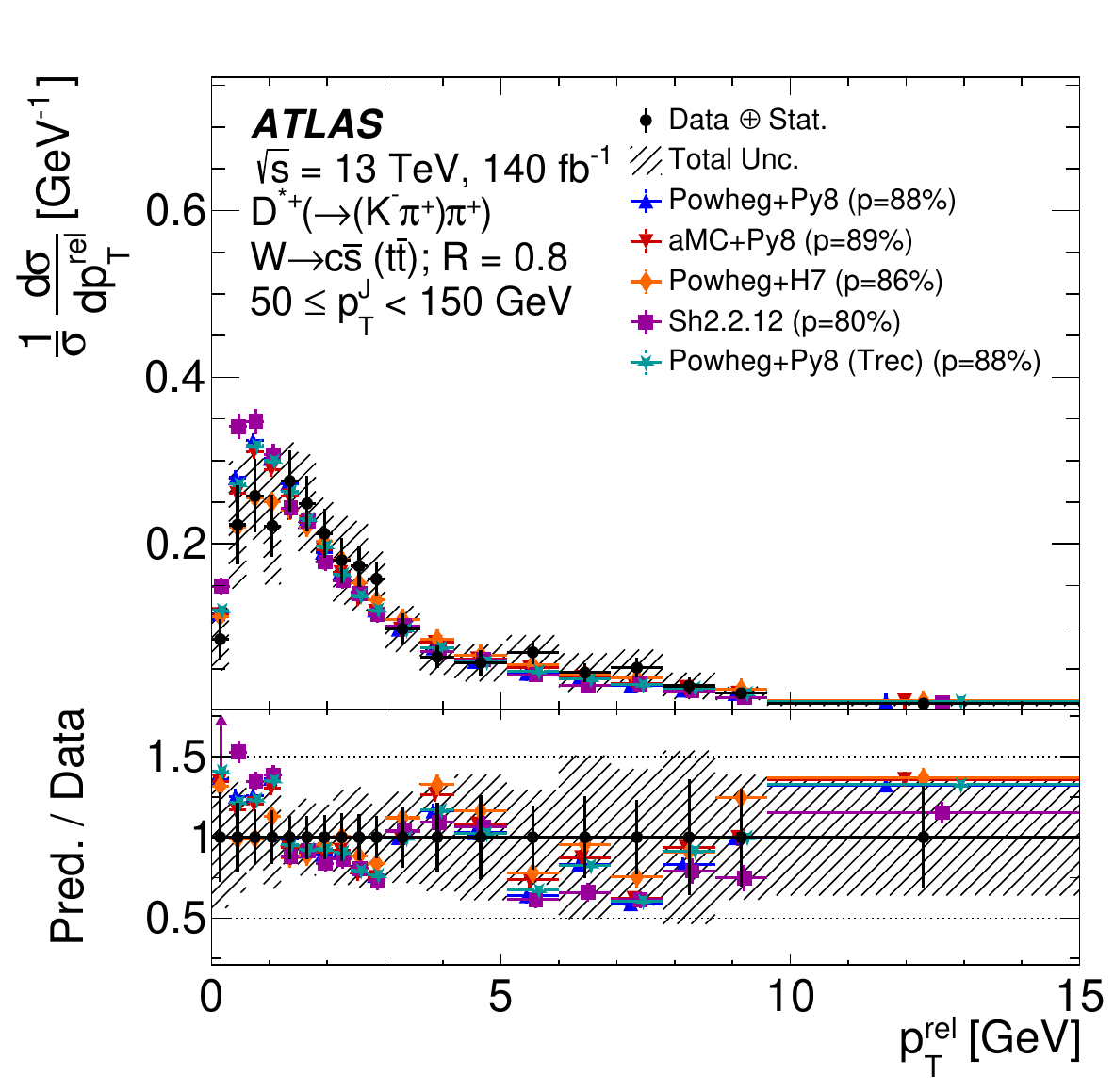}
}
\subfloat[]{
\includegraphics[width=0.24\textwidth]{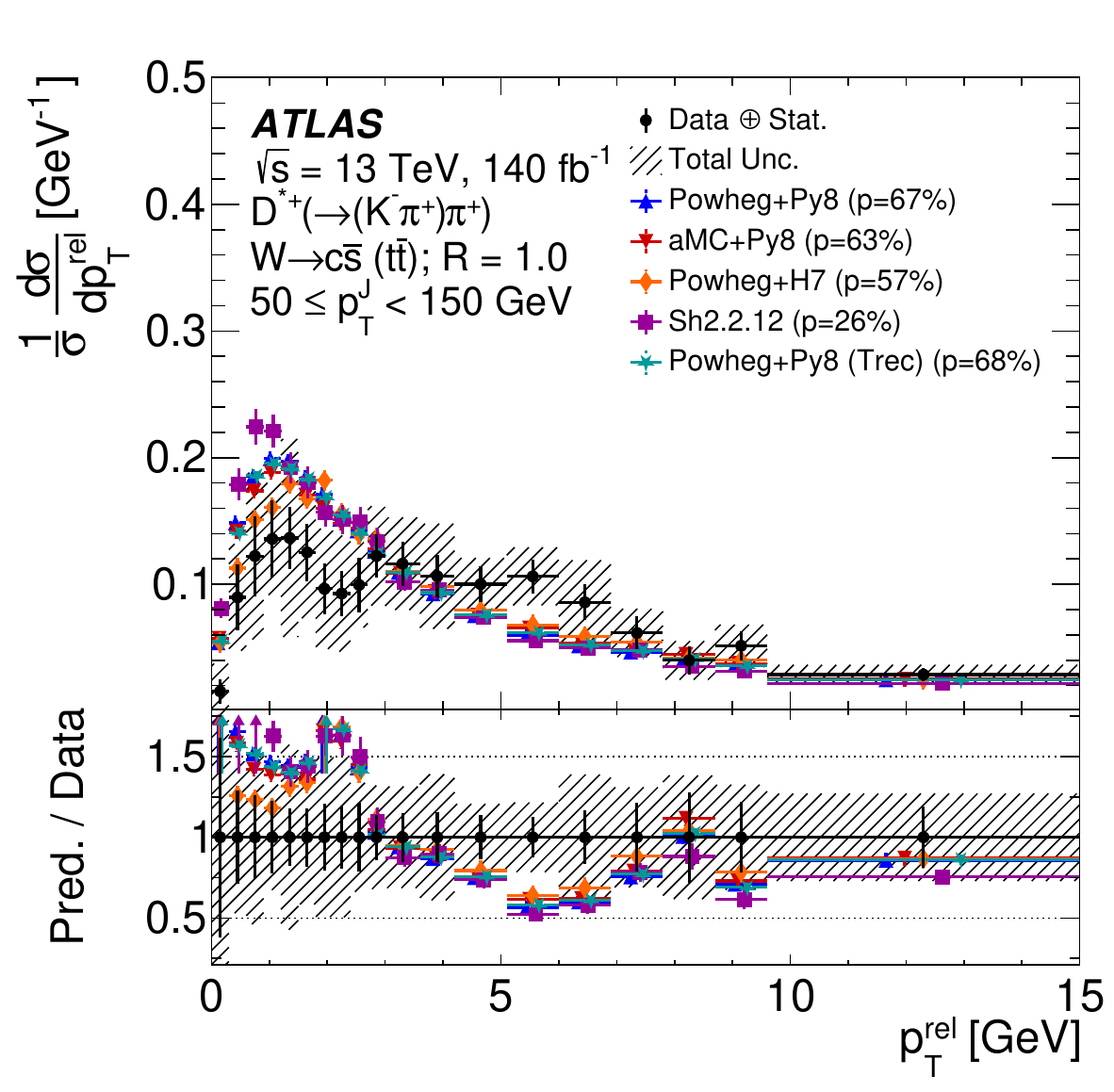}
}
\\
\caption{Normalised differential cross section at particle level of the fragmentation variable \ptRel for \DstarPlus mesons produced in \Wtocs decays via the \ttbar process.
Each row shows the distributions for a different \ptJ interval:
$25\le \ptJ < 50$~\GeV (first row) and $50\le \ptJ < 150$~\GeV (second row).
Each column corresponds to a different jet collection:
$R=0.4$ particle jets (first column),  $R=0.6$ \chjets (second column), $R=0.8$ \chjets (third column) and $R=1.0$ \chjets (fourth column).
The hatched bands show the total uncertainty; the $p$-values in the legends ($\ptJ \geq \SI{20}{\GeV}$) are the $\chi^2$ probabilities of the compatibility of the data with the corresponding MC prediction, as defined in \Sect{\ref{sec:results:compatibility}}.
Arrows in the ratio panels indicate predictions outside the displayed range.
}
\label{fig:results:Dstar_2tag-ptRel}
\end{figure}

This appendix presents the particle-level results not included in \Sect{\ref{sec:results:normalized}}, together with the MC predictions.
\Fig{\ref{fig:results:Dplus_0tag-zt}} shows \zt for \Dplus mesons in \Wplusc events.
\Figs{\ref{fig:results:Dplus_0tag-zl}}{\ref{fig:results:Dplus_0tag-ptRel}} show \zl and \ptRel for the same events with $\ptJ < 25$~\GeV.
\Fig{\ref{fig:results:Dplus_2tag-zt}} shows \zt for \Dplus mesons from \Wtocs decays in \ttbar events.
\Fig{\ref{fig:results:Dplus_R8-bin34}} shows \zl and \ptRel for $R=0.8$ \chjets with $\ptJ \geq 25$~\GeV in both processes.
The \DstarPlus results are shown in \Figrange{\ref{fig:results:Dstar_0tag-zt}}{\ref{fig:results:Dstar_0tag-ptRel}} (\Wplusc)
and \Figrange{\ref{fig:results:Dstar_2tag-zt}}{\ref{fig:results:Dstar_2tag-ptRel}} (\ttbar).

\begin{figure}[tbph]
\centering
{\def\theHsubfigure{\theHfigure.phantom.\arabic{subfigure}}%
\subfloat{
\hspace*{0.24\textwidth}
\relax
}\addtocounter{subfigure}{-1}}%
\subfloat[]{
\includegraphics[width=0.24\textwidth]{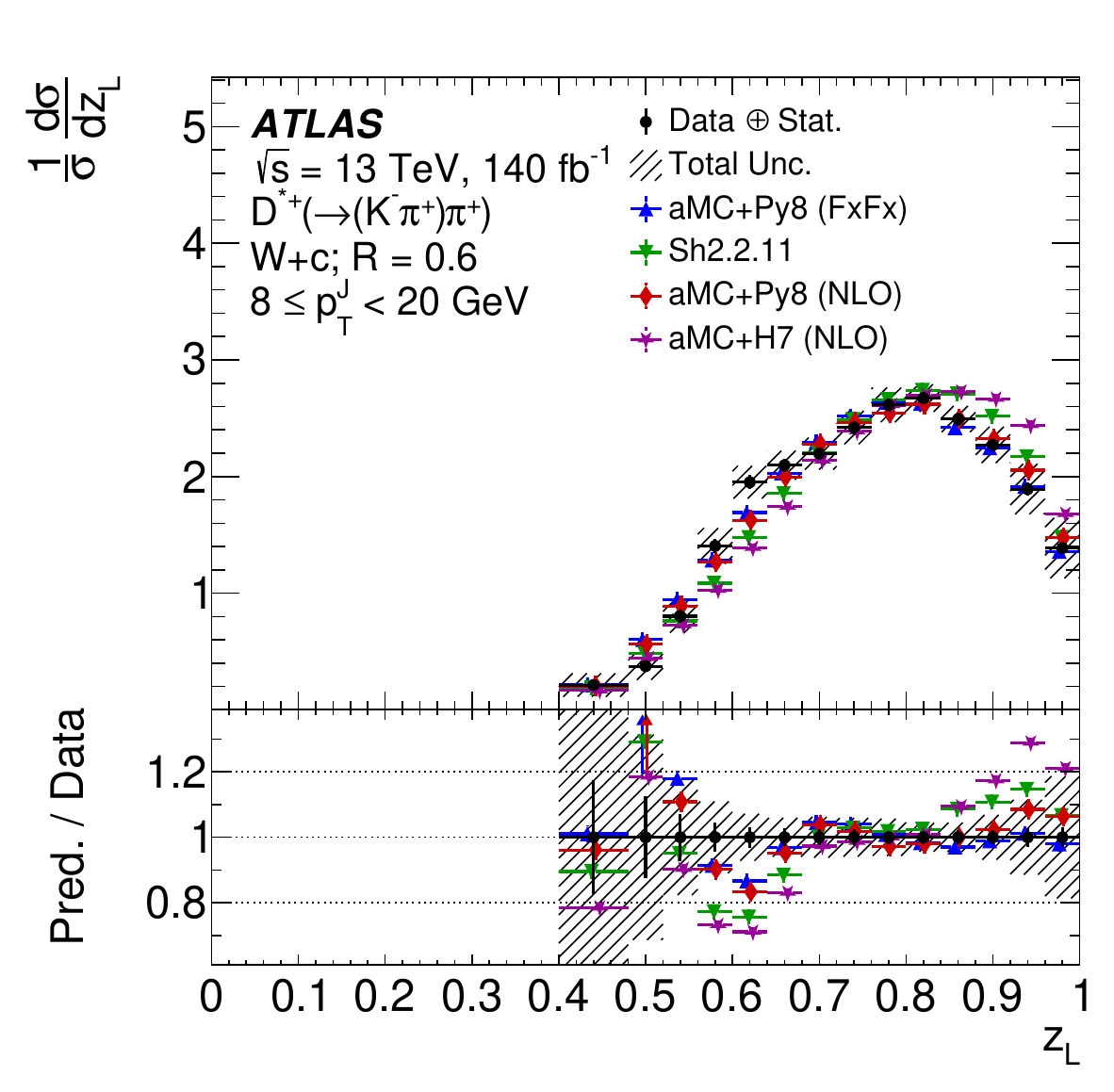}
}
\subfloat[]{
\includegraphics[width=0.24\textwidth]{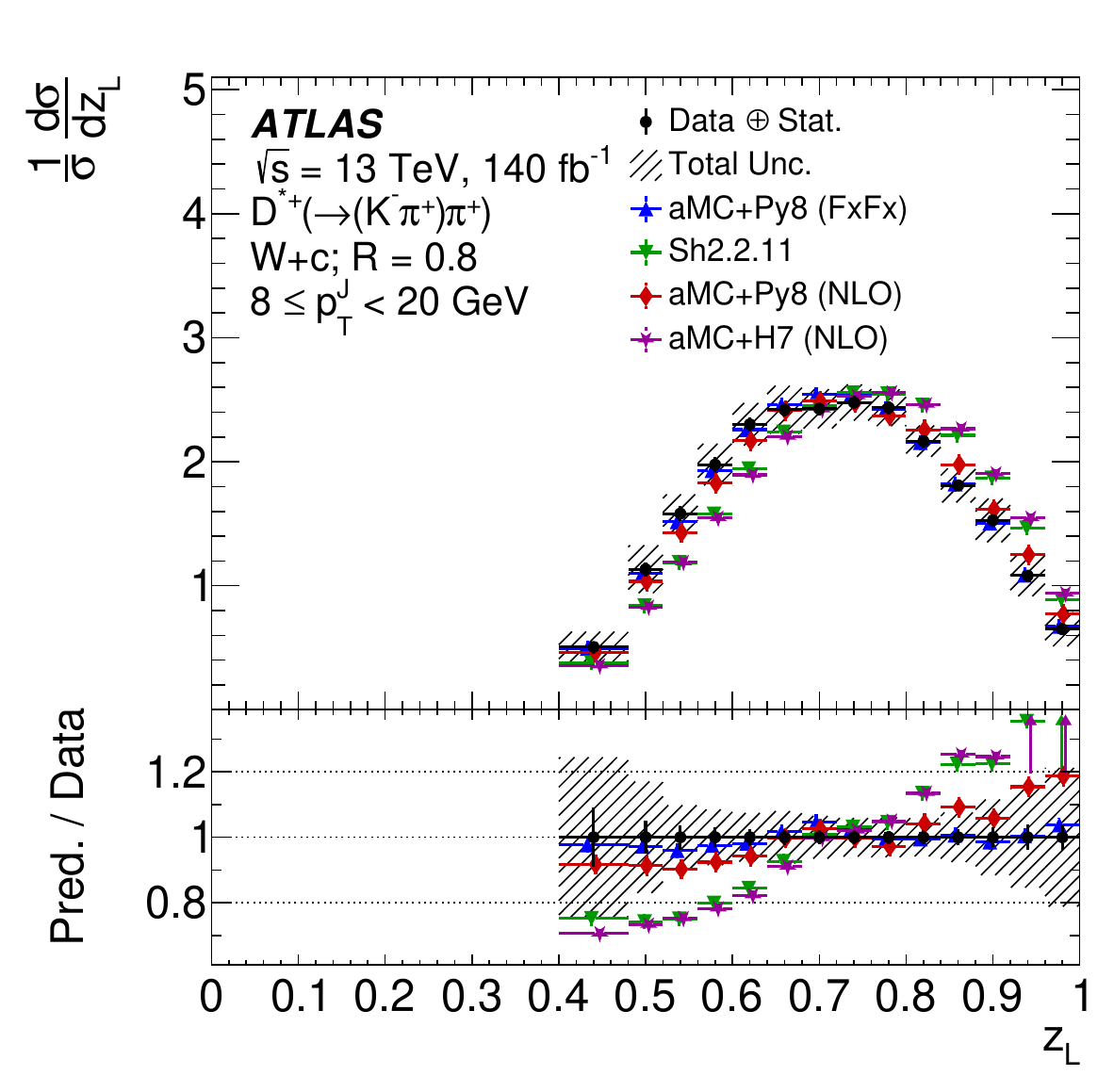}
}
\subfloat[]{
\includegraphics[width=0.24\textwidth]{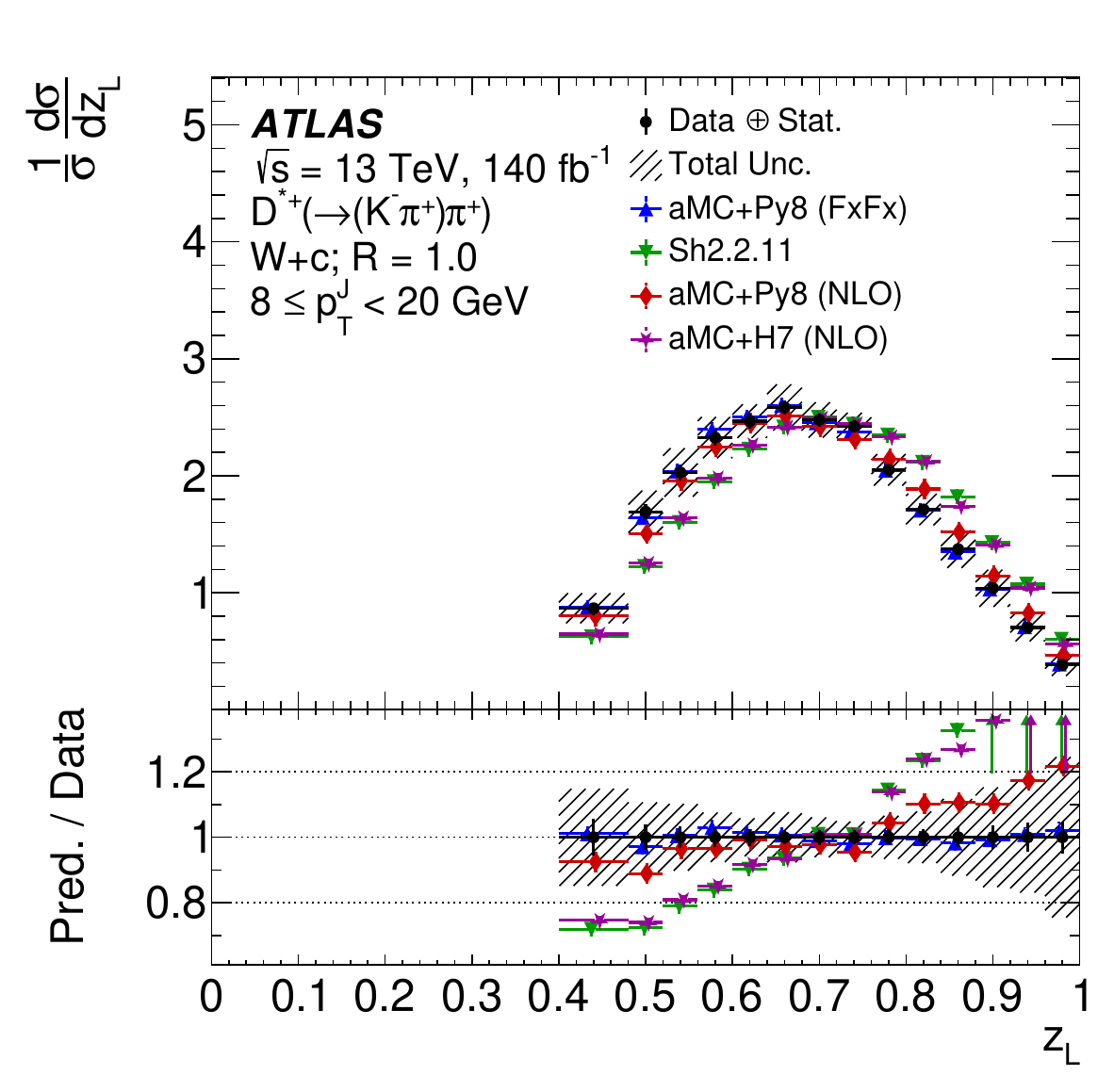}
}
\\
{\def\theHsubfigure{\theHfigure.phantom.\arabic{subfigure}}%
\subfloat{
\hspace*{0.24\textwidth}
\relax
}\addtocounter{subfigure}{-1}}%
\subfloat[]{
\includegraphics[width=0.24\textwidth]{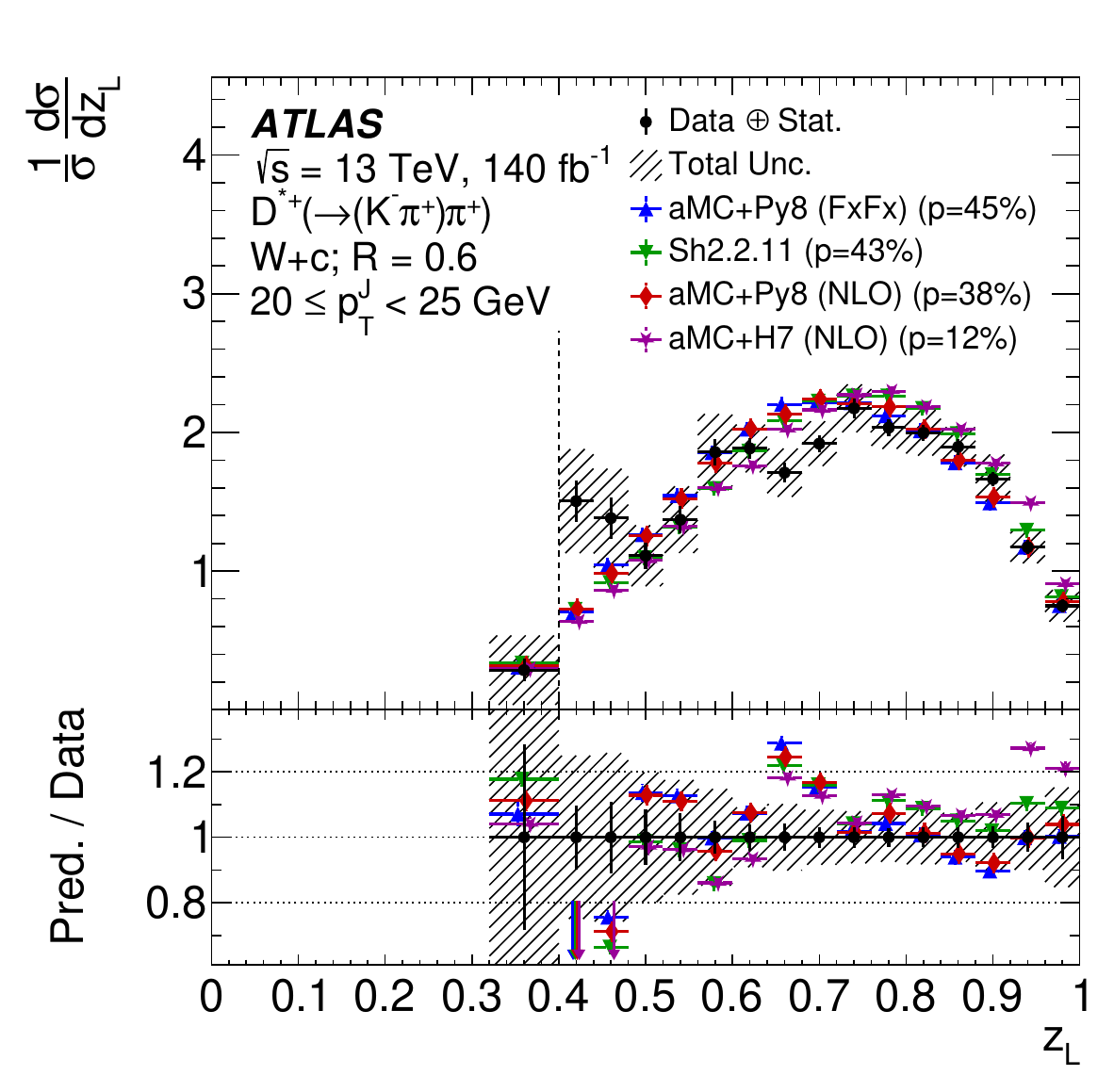}
}
\subfloat[]{
\includegraphics[width=0.24\textwidth]{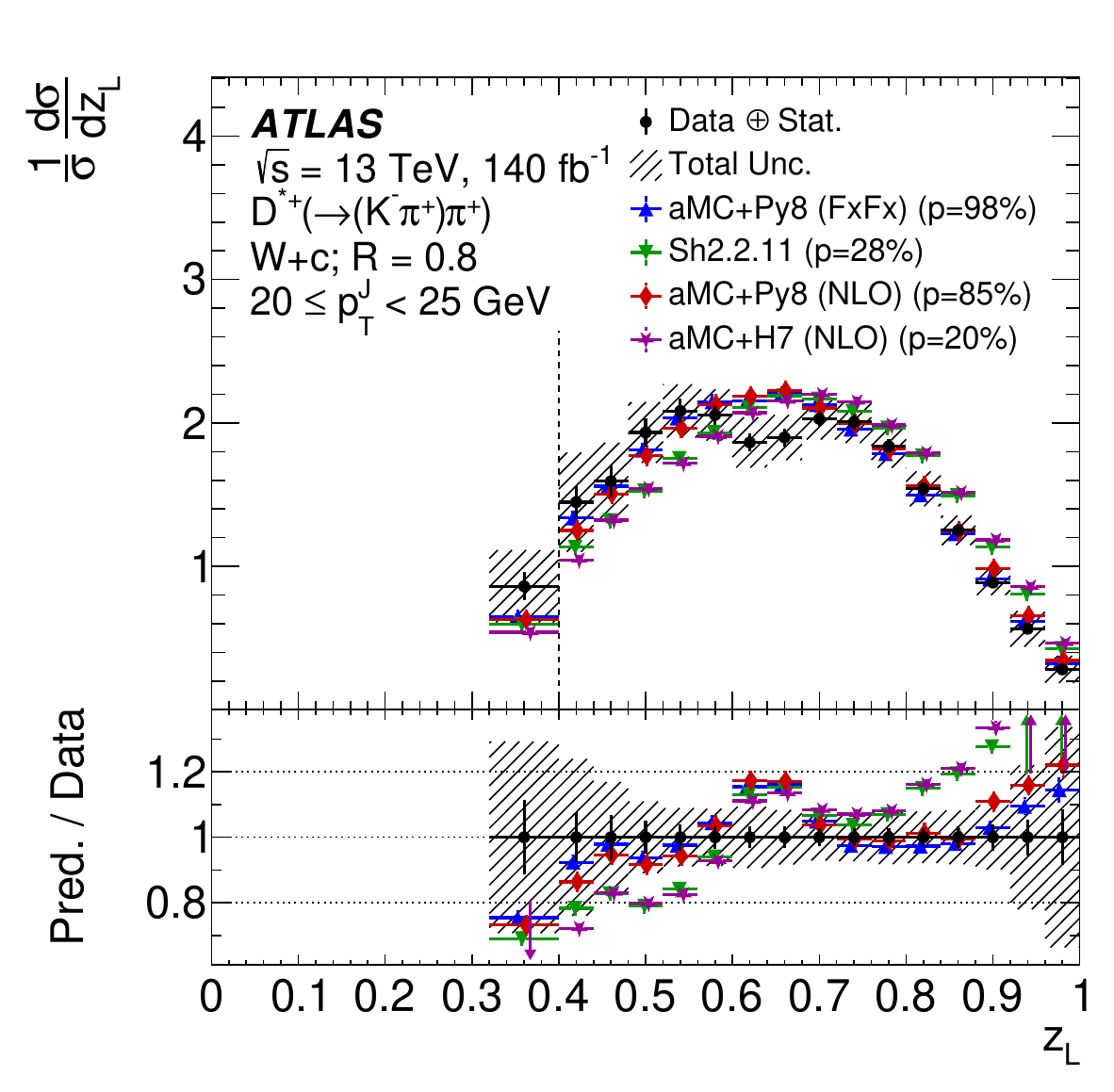}
}
\subfloat[]{
\includegraphics[width=0.24\textwidth]{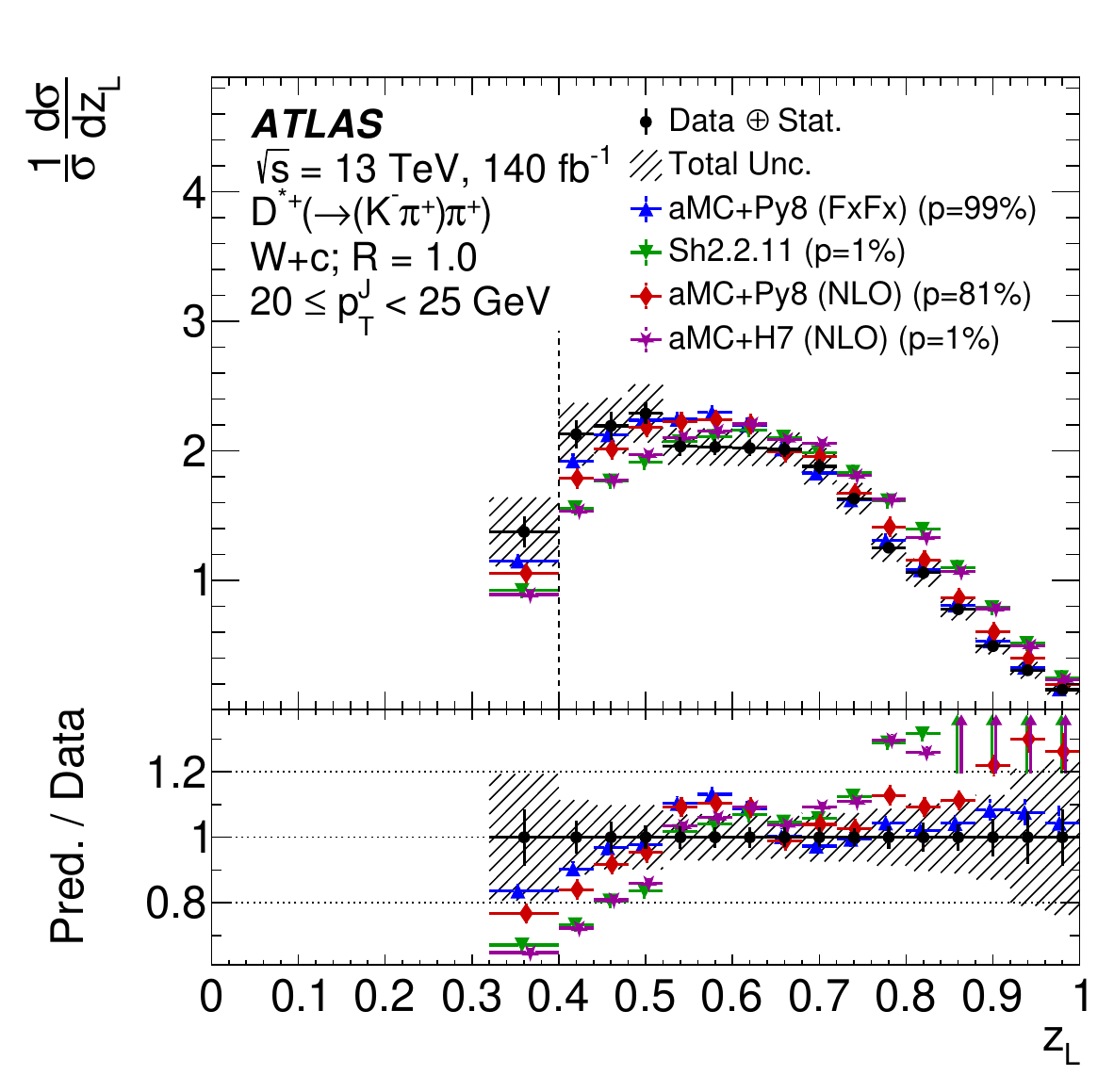}
}
\\
\subfloat[]{
\includegraphics[width=0.24\textwidth]{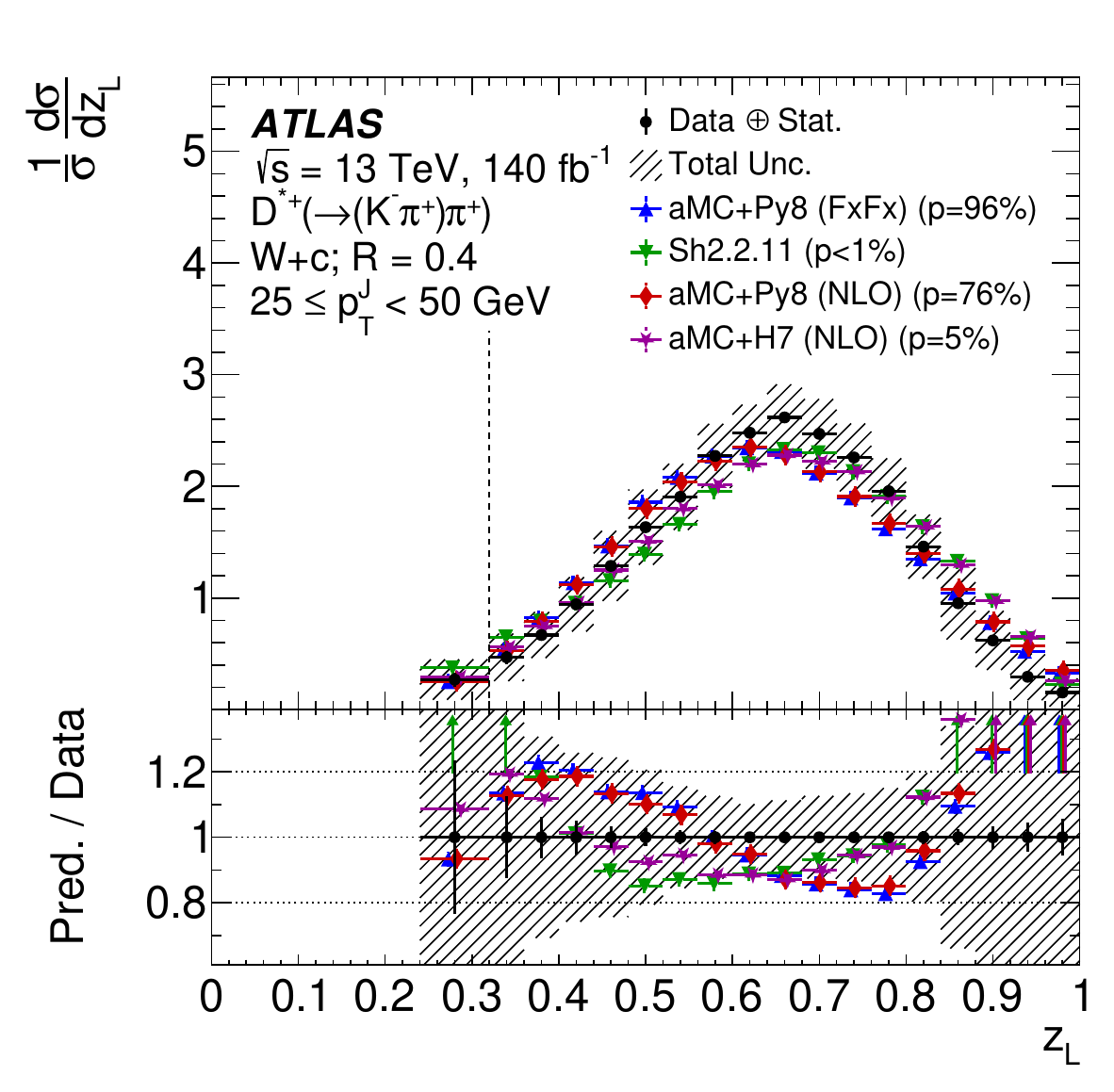}
}
\subfloat[]{
\includegraphics[width=0.24\textwidth]{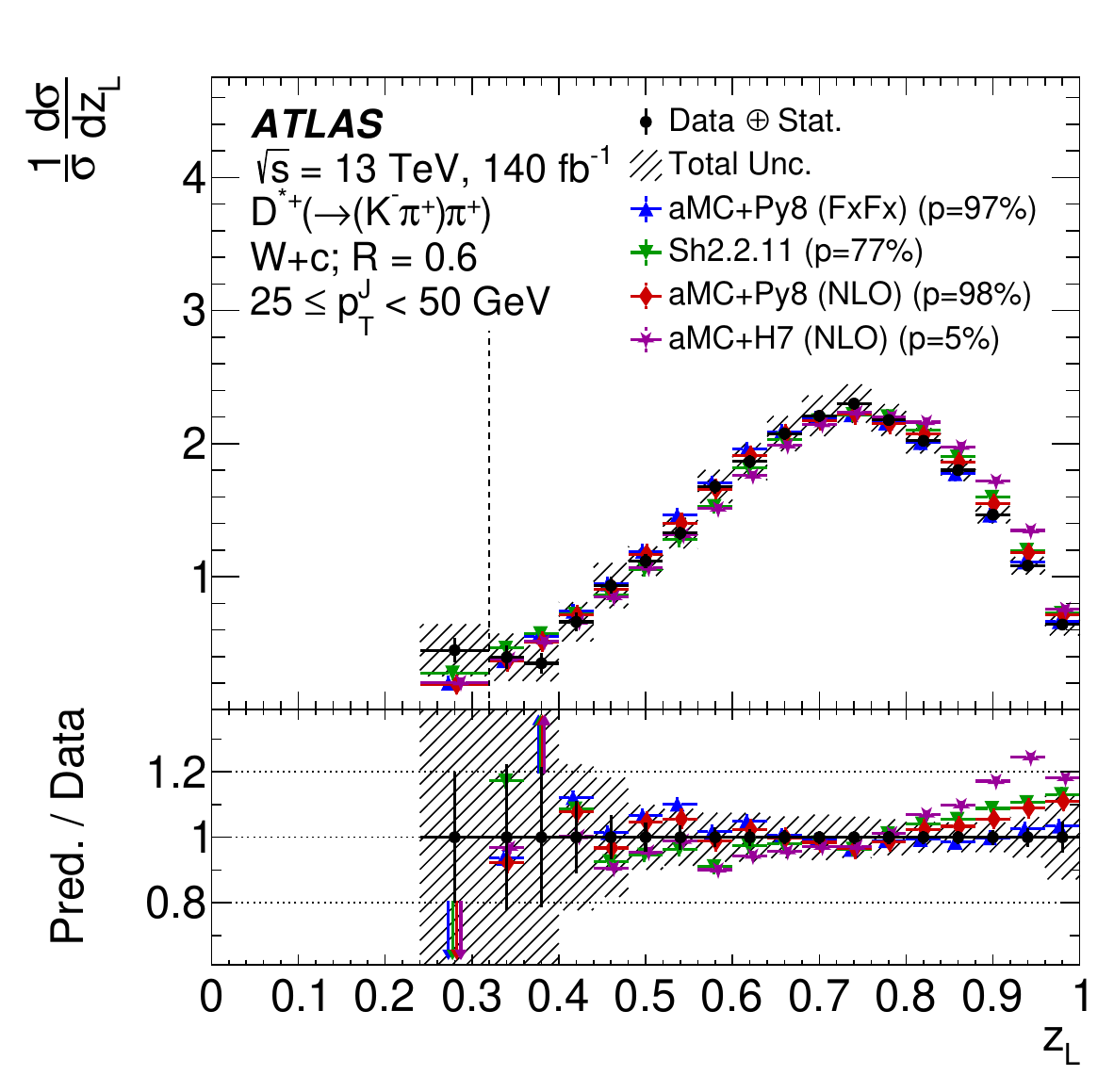}
}
\subfloat[]{
\includegraphics[width=0.24\textwidth]{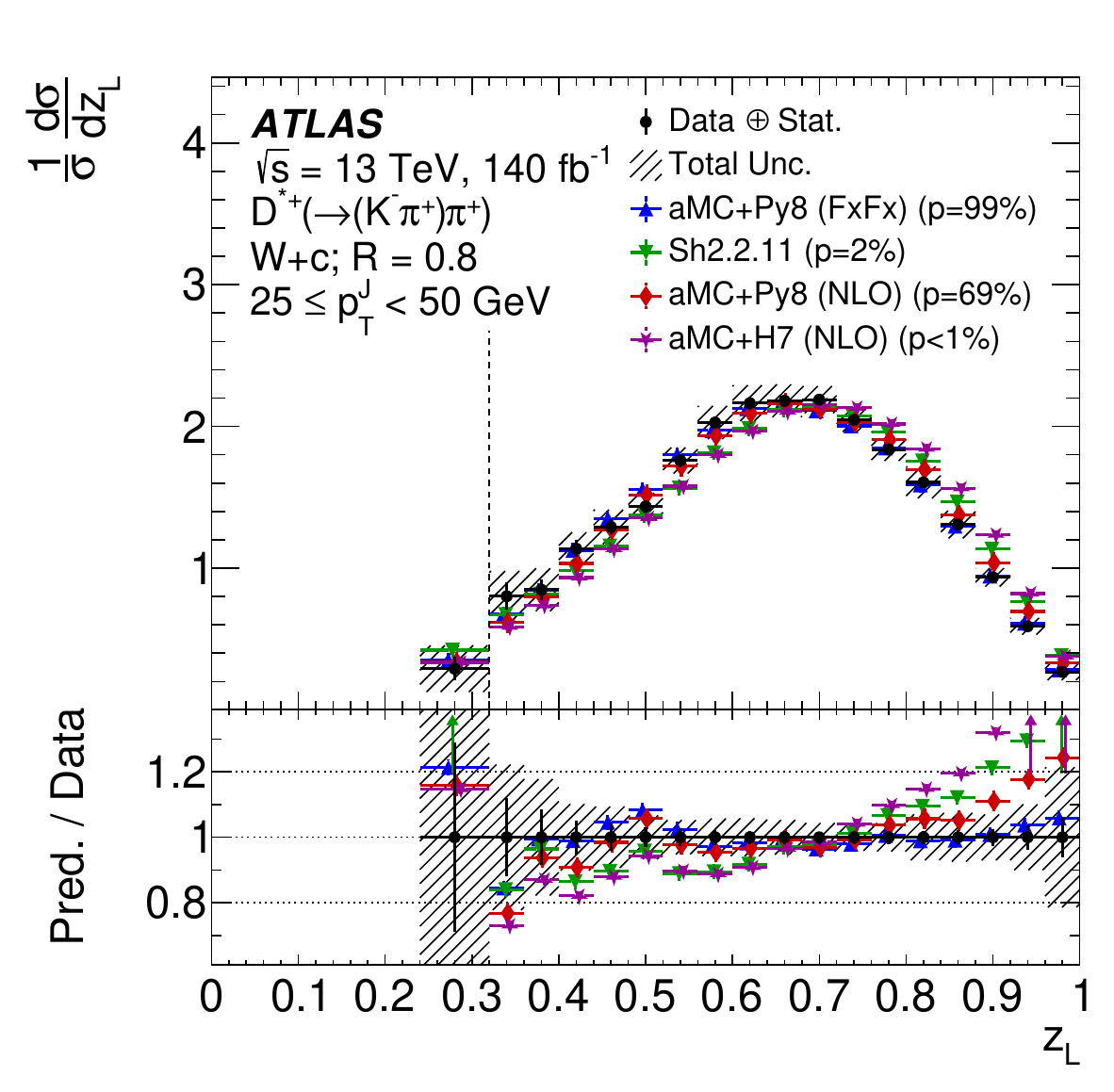}
}
\subfloat[]{
\includegraphics[width=0.24\textwidth]{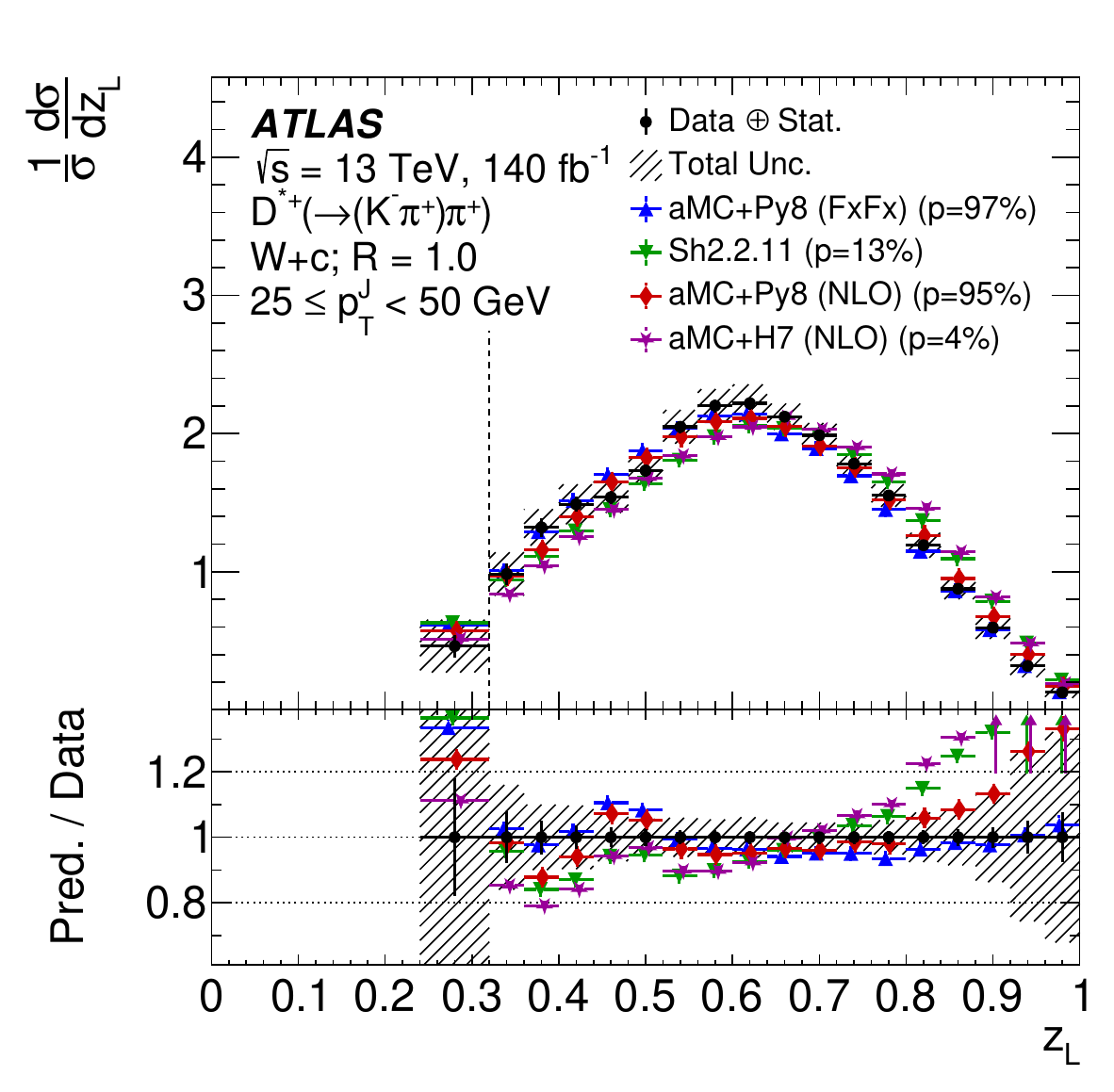}
}
\\
\subfloat[]{
\includegraphics[width=0.24\textwidth]{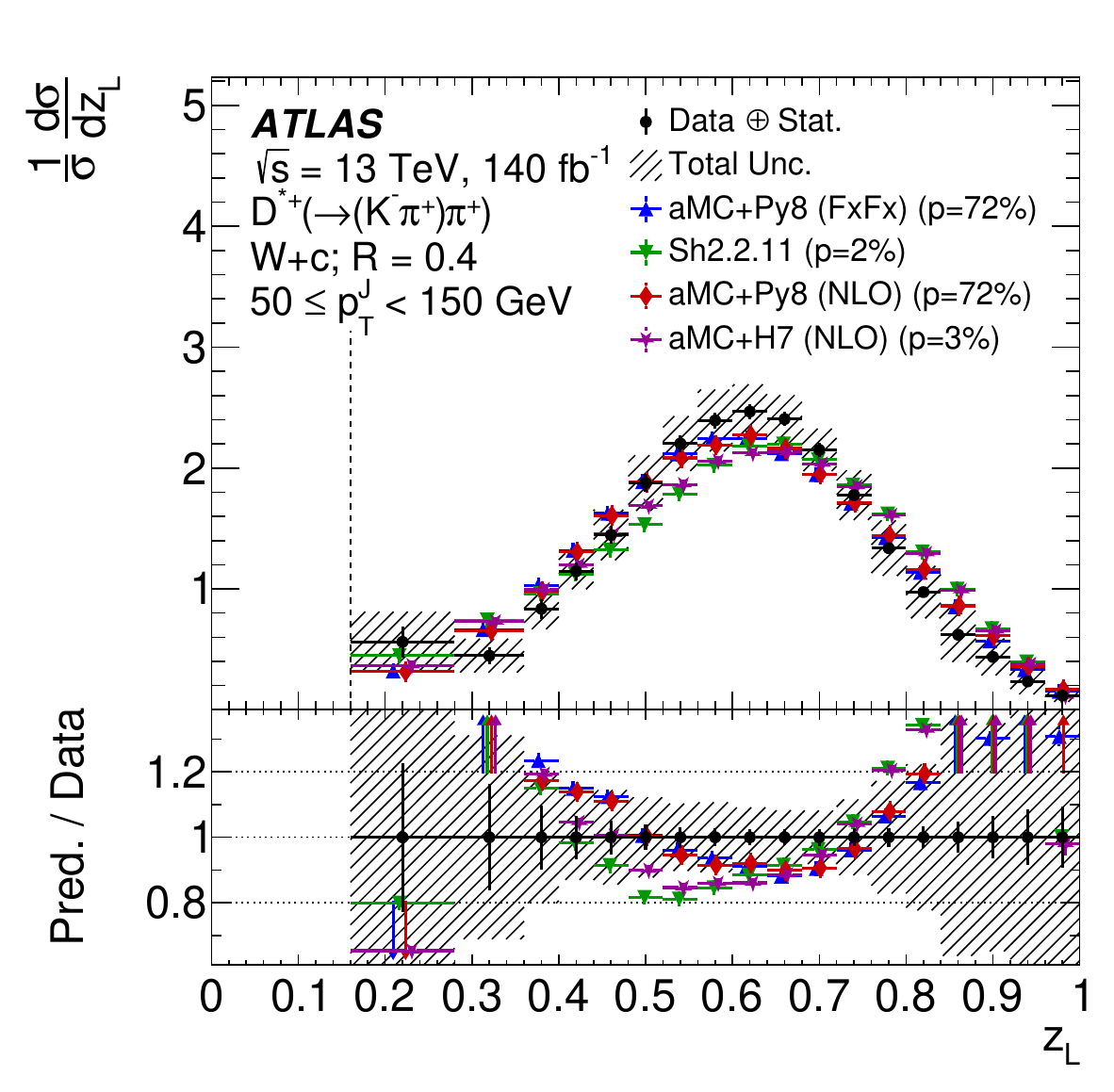}
}
\subfloat[]{
\includegraphics[width=0.24\textwidth]{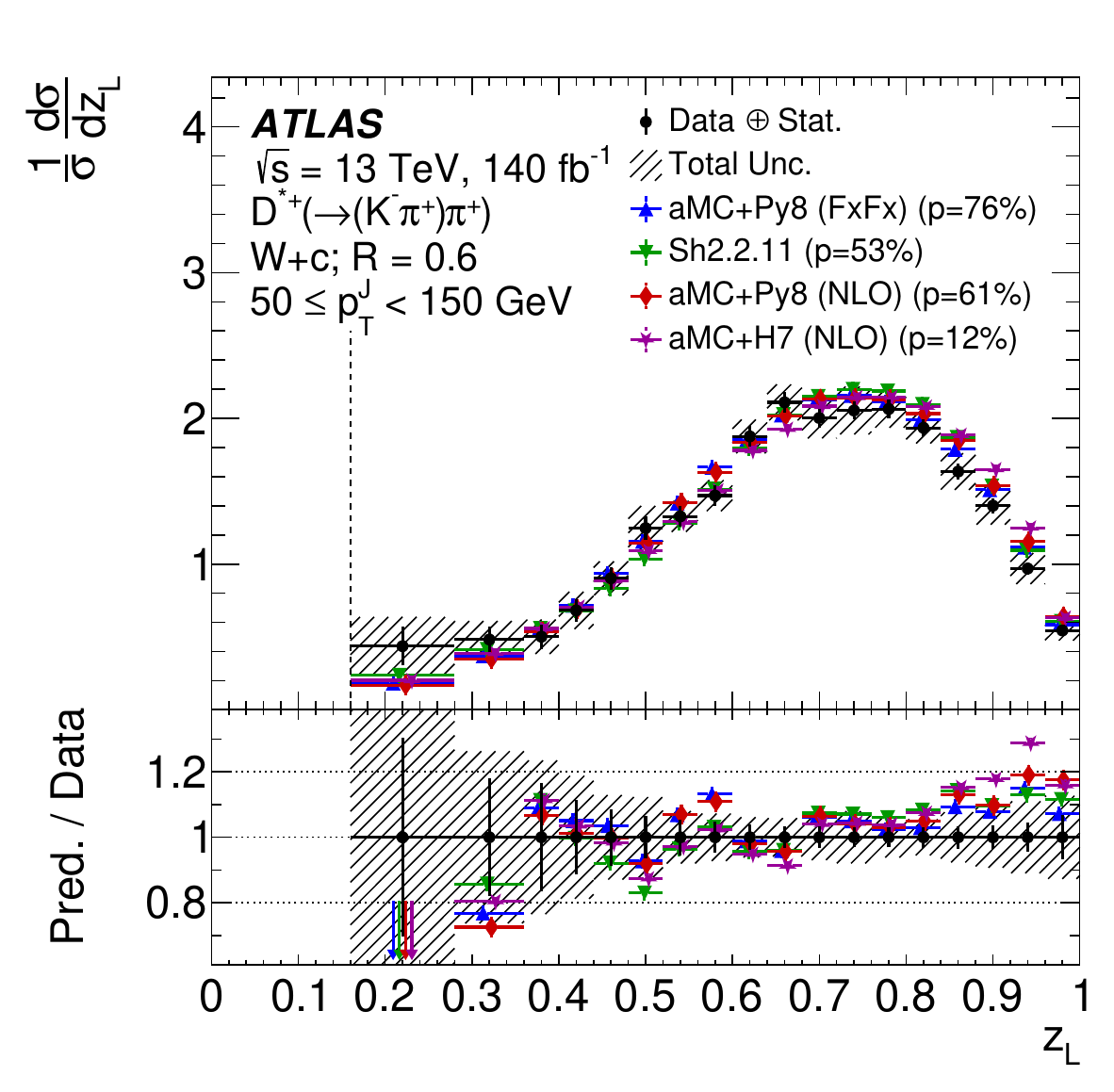}
}
\subfloat[]{
\includegraphics[width=0.24\textwidth]{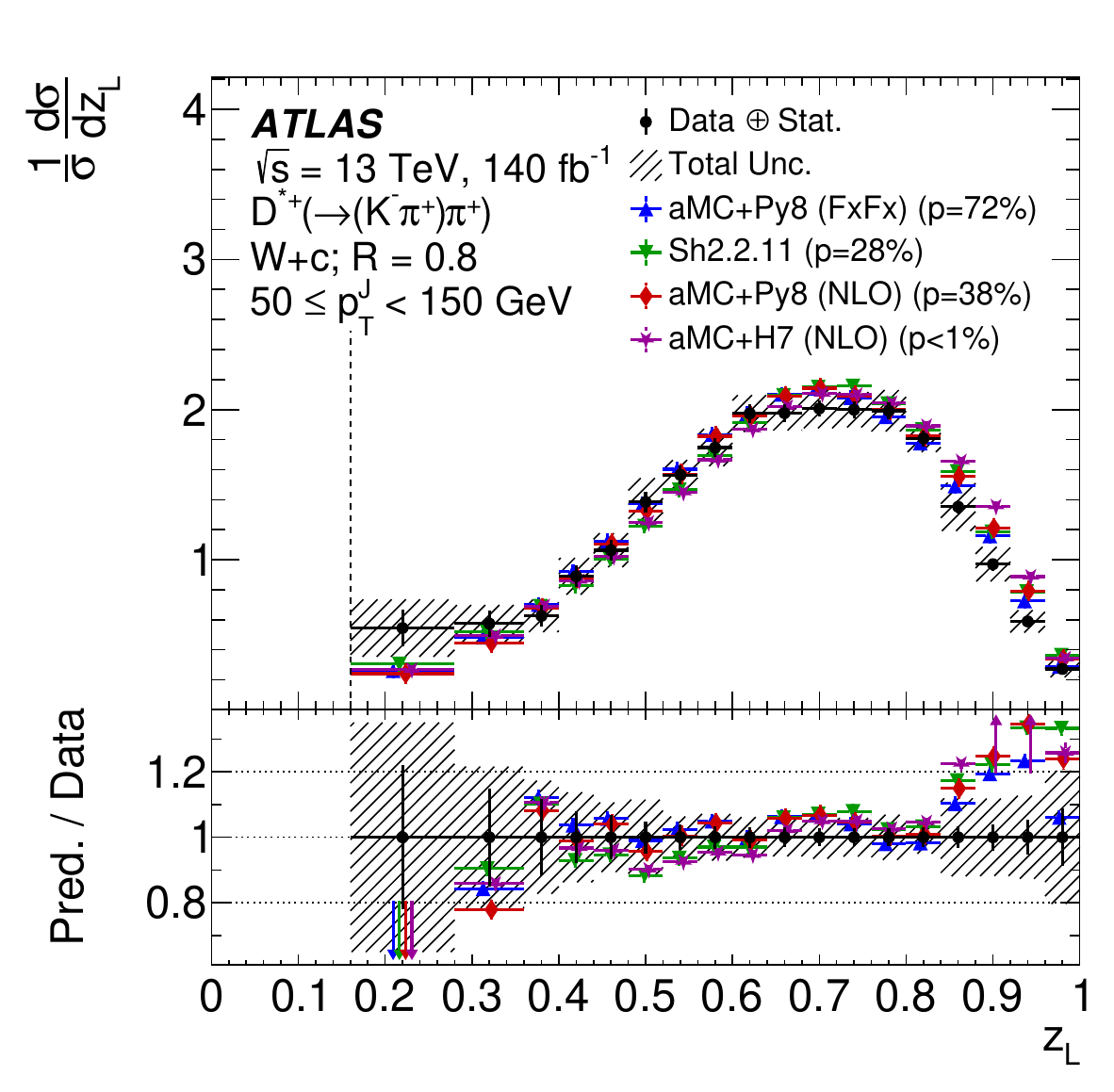}
}
\subfloat[]{
\includegraphics[width=0.24\textwidth]{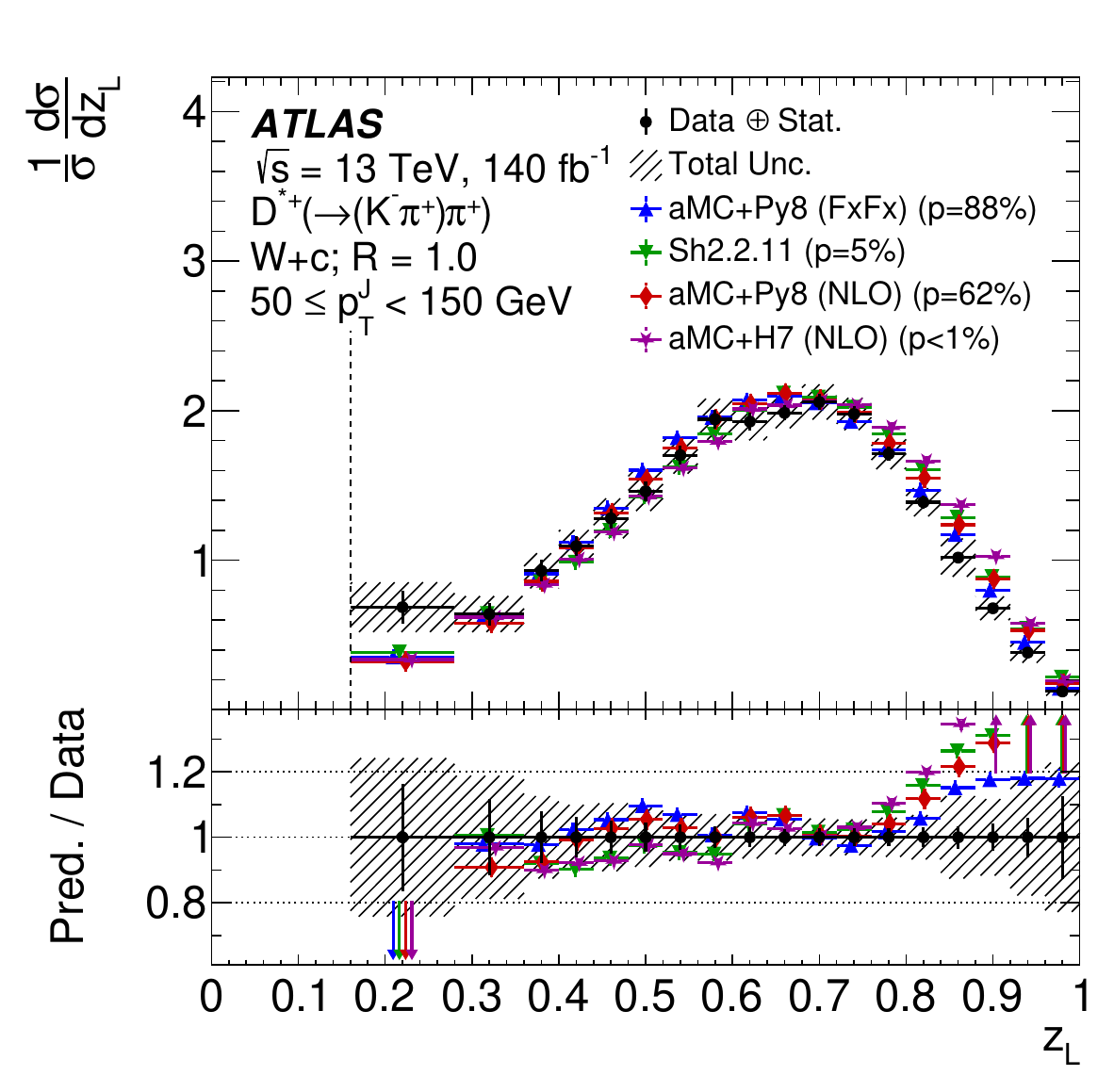}
}
\\
\caption{Normalised differential cross section at particle level of the fragmentation variable \zl for the 0-tag \DstarPlus region.
The rows show the \ptJ intervals 8--20, 20--25, 25--50 and 50--150~\GeV (top to bottom); the columns show the $R=0.4$ particle jets and the $R=0.6$, 0.8 and 1.0 \chjets (left to right).
Measurements are not provided for $R=0.4$ particle jets with $\ptJ < 25$~\GeV.
The vertical dotted lines indicate the minimum value of the fragmentation variable that is accessible to all jets in the \ptJ interval.
The hatched bands show the total uncertainty; the $p$-values in the legends ($\ptJ \geq \SI{20}{\GeV}$) are the $\chi^2$ probabilities of the compatibility of the data with the corresponding MC prediction, as defined in \Sect{\ref{sec:results:compatibility}}.
Arrows in the ratio panels indicate predictions outside the displayed range.
}
\end{figure}

\begin{figure}[tbph]
\centering
\subfloat[]{
\includegraphics[width=0.24\textwidth]{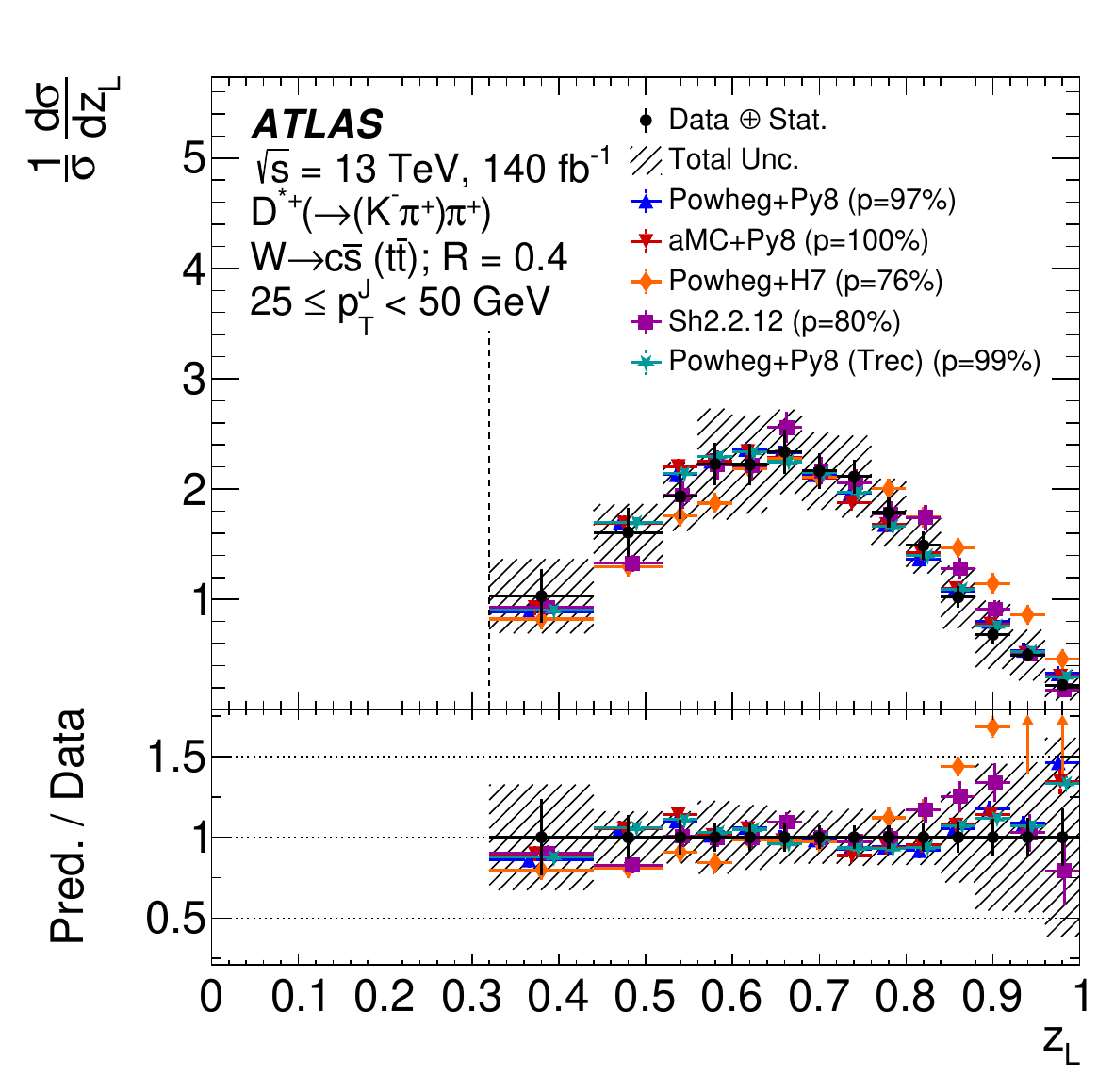}
}
\subfloat[]{
\includegraphics[width=0.24\textwidth]{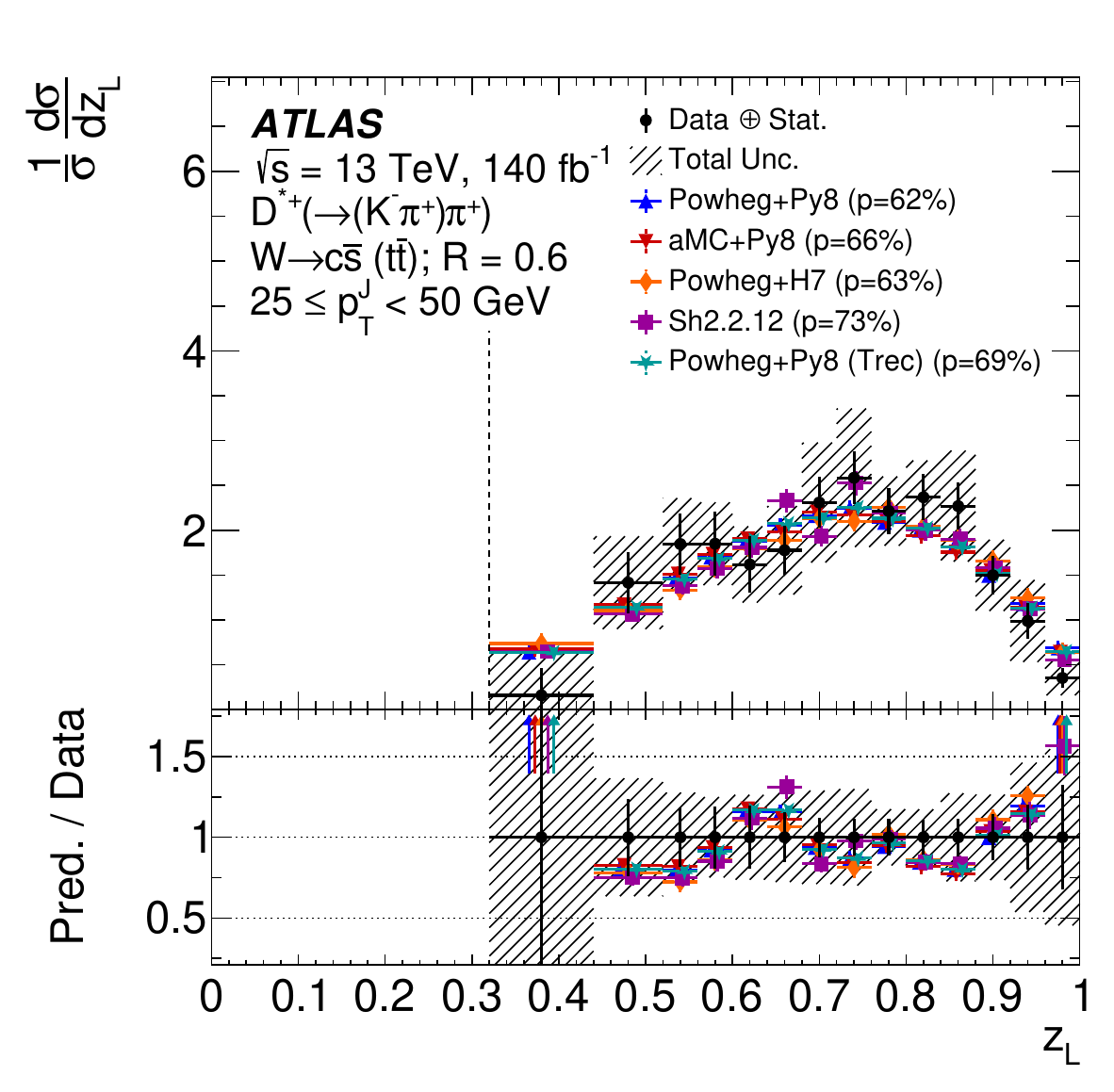}
}
\subfloat[]{
\includegraphics[width=0.24\textwidth]{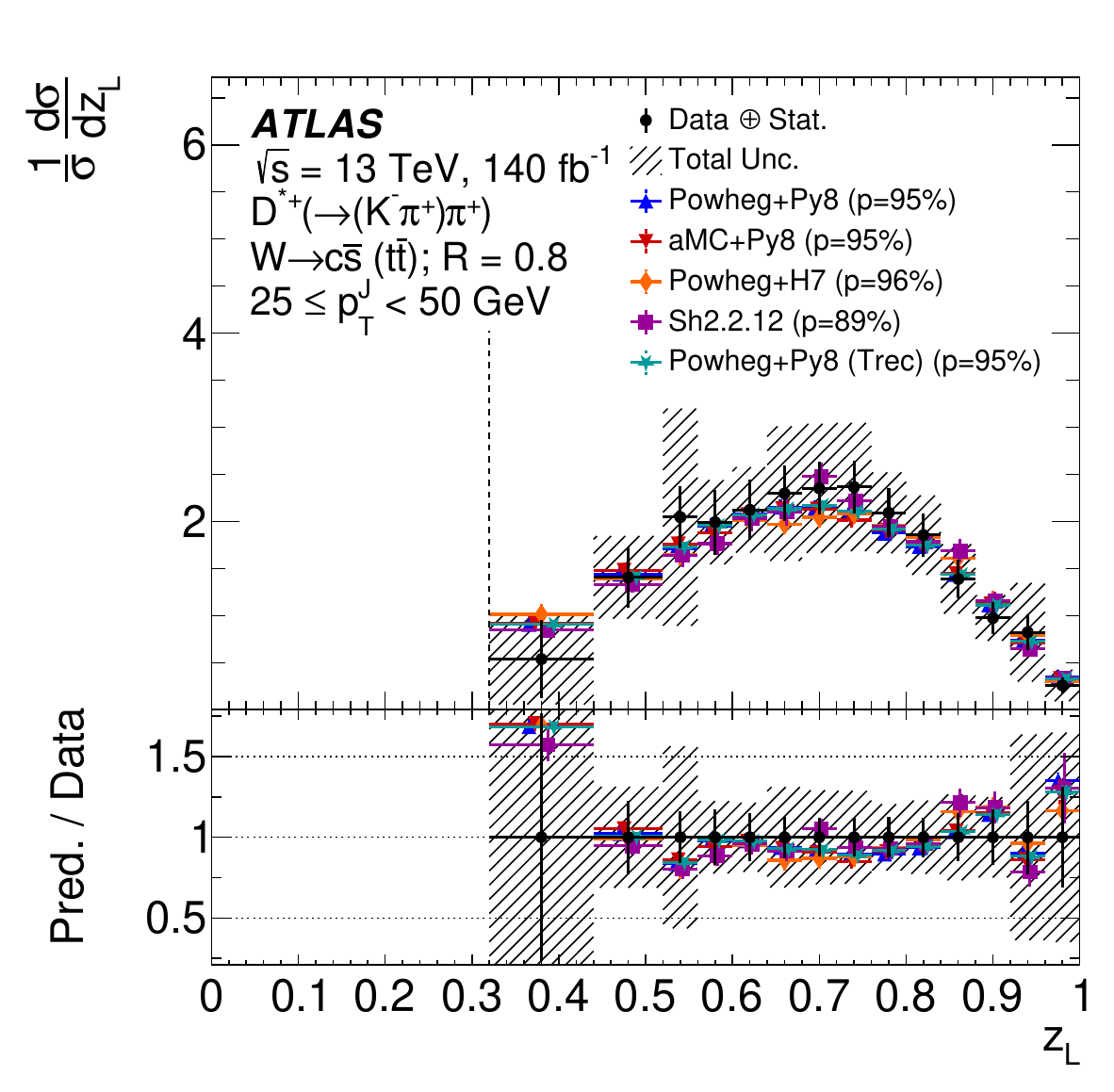}
}
\subfloat[]{
\includegraphics[width=0.24\textwidth]{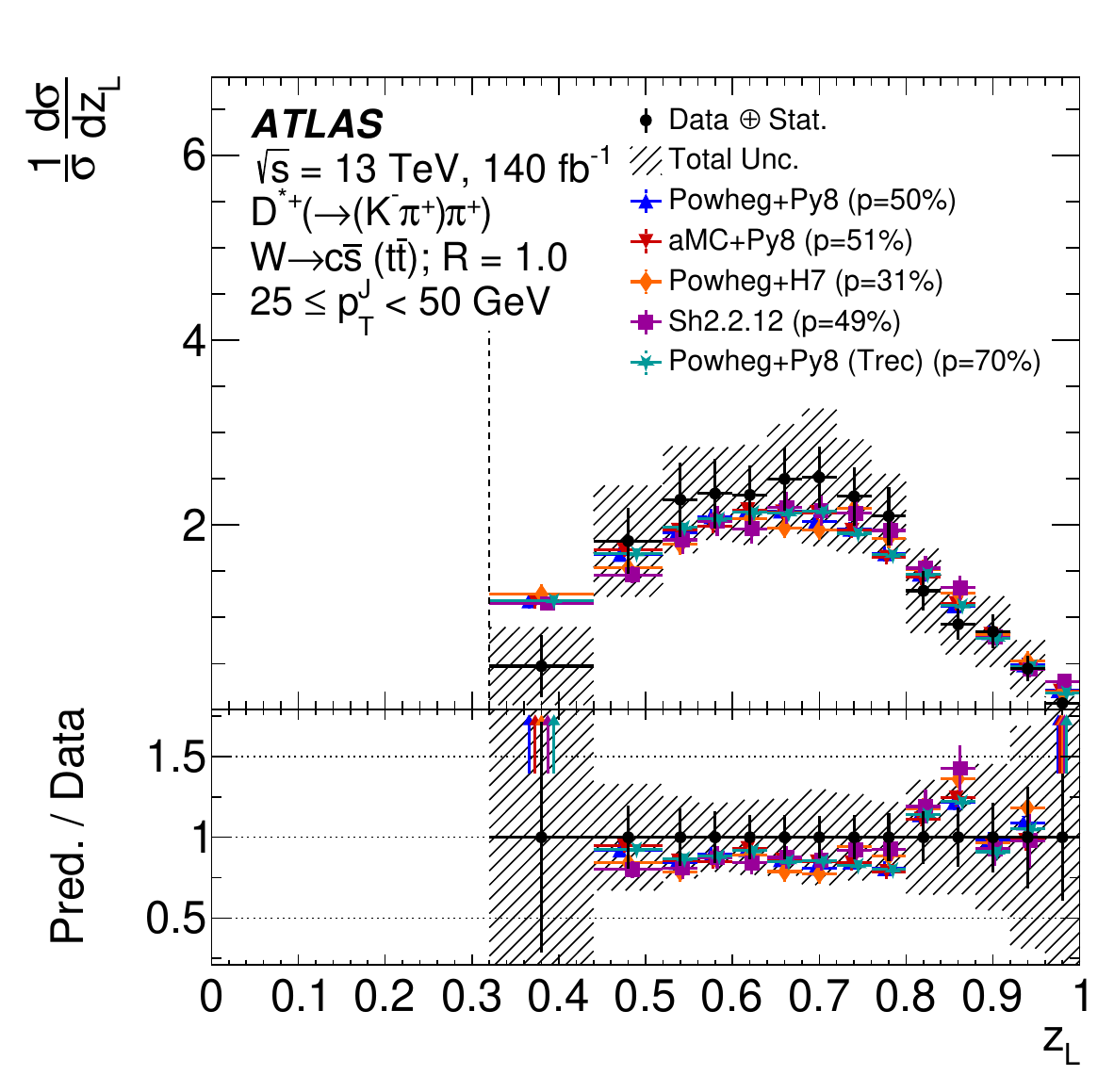}
}
\\
\subfloat[]{
\includegraphics[width=0.24\textwidth]{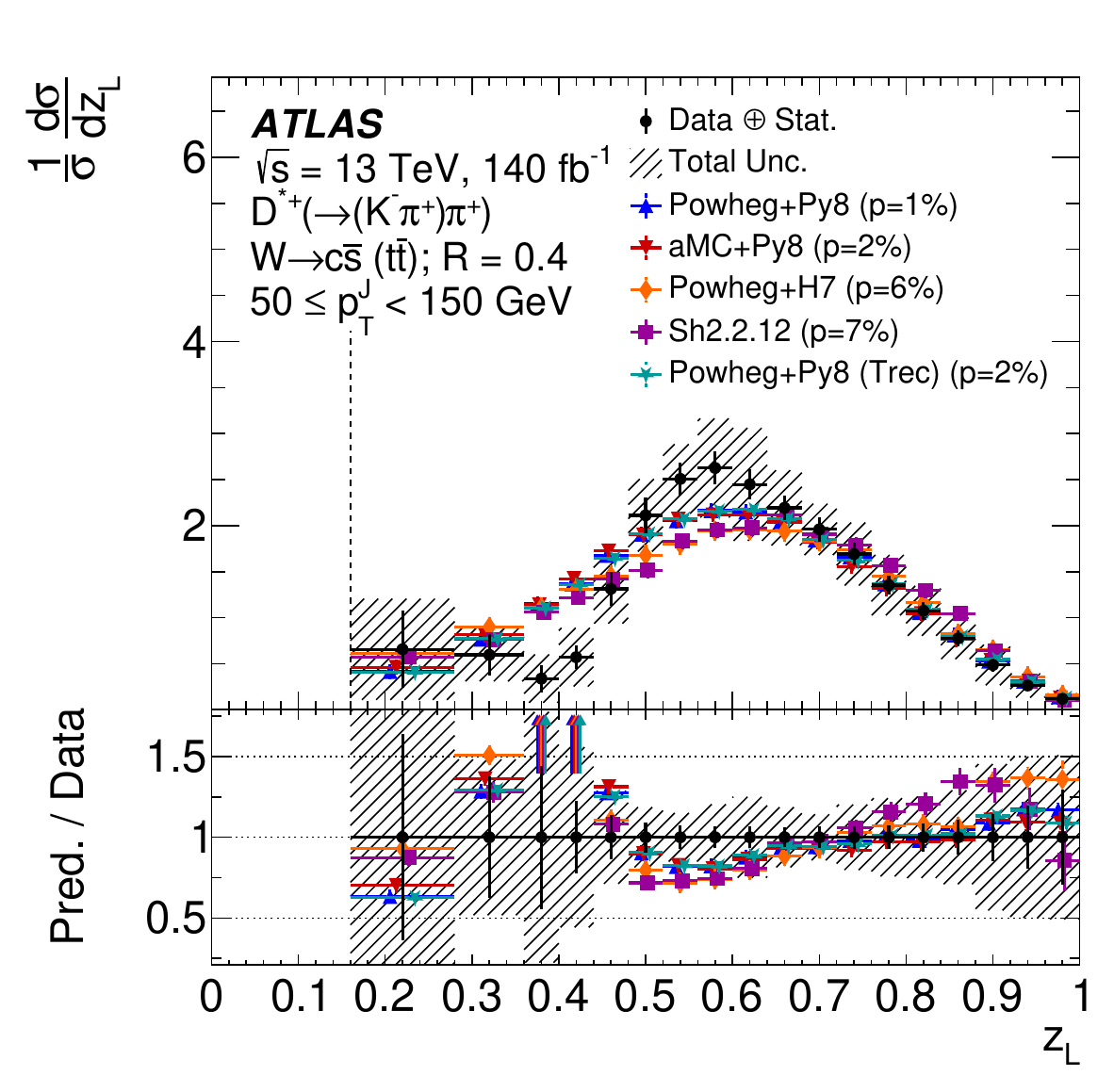}
}
\subfloat[]{
\includegraphics[width=0.24\textwidth]{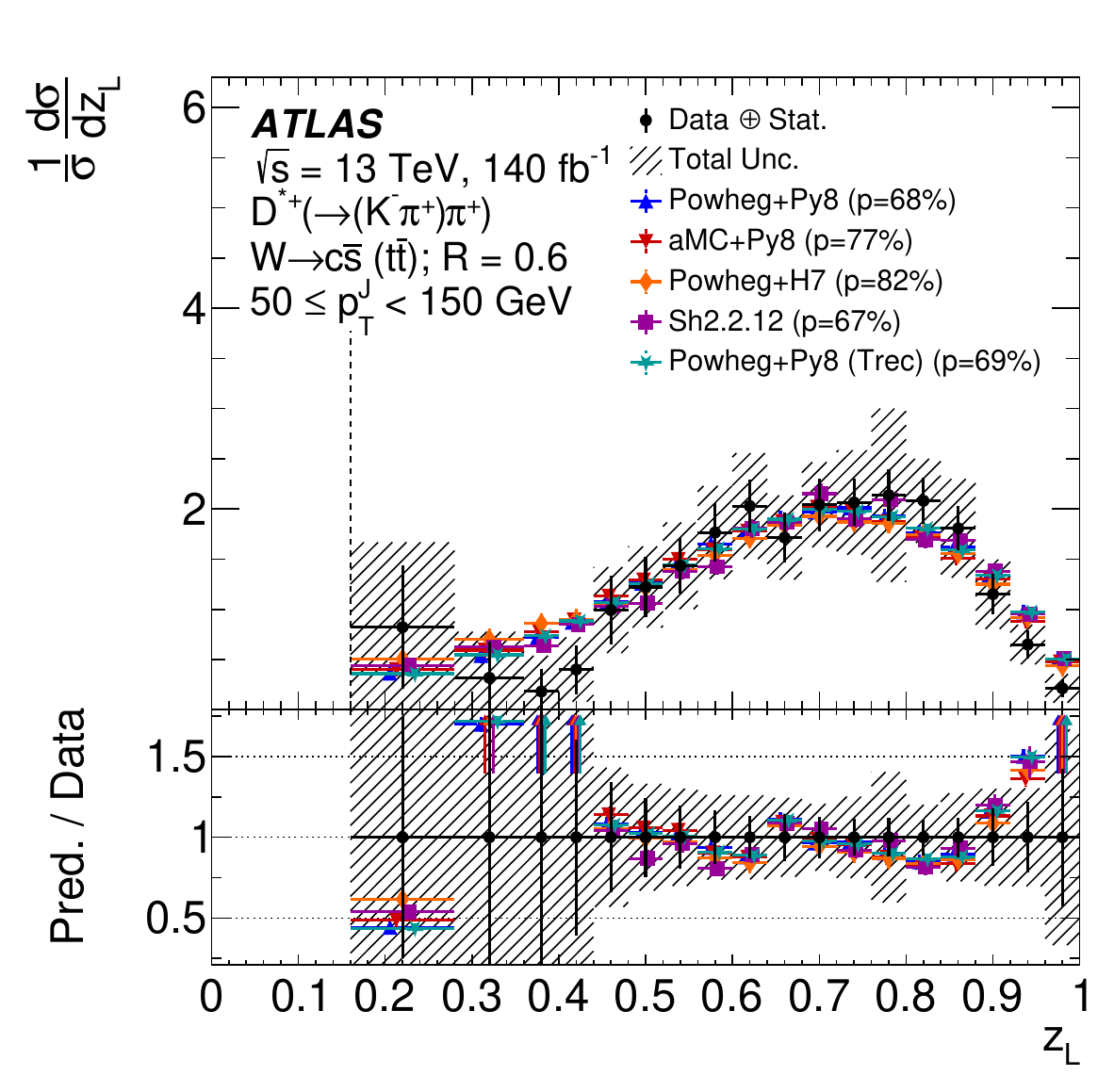}
}
\subfloat[]{
\includegraphics[width=0.24\textwidth]{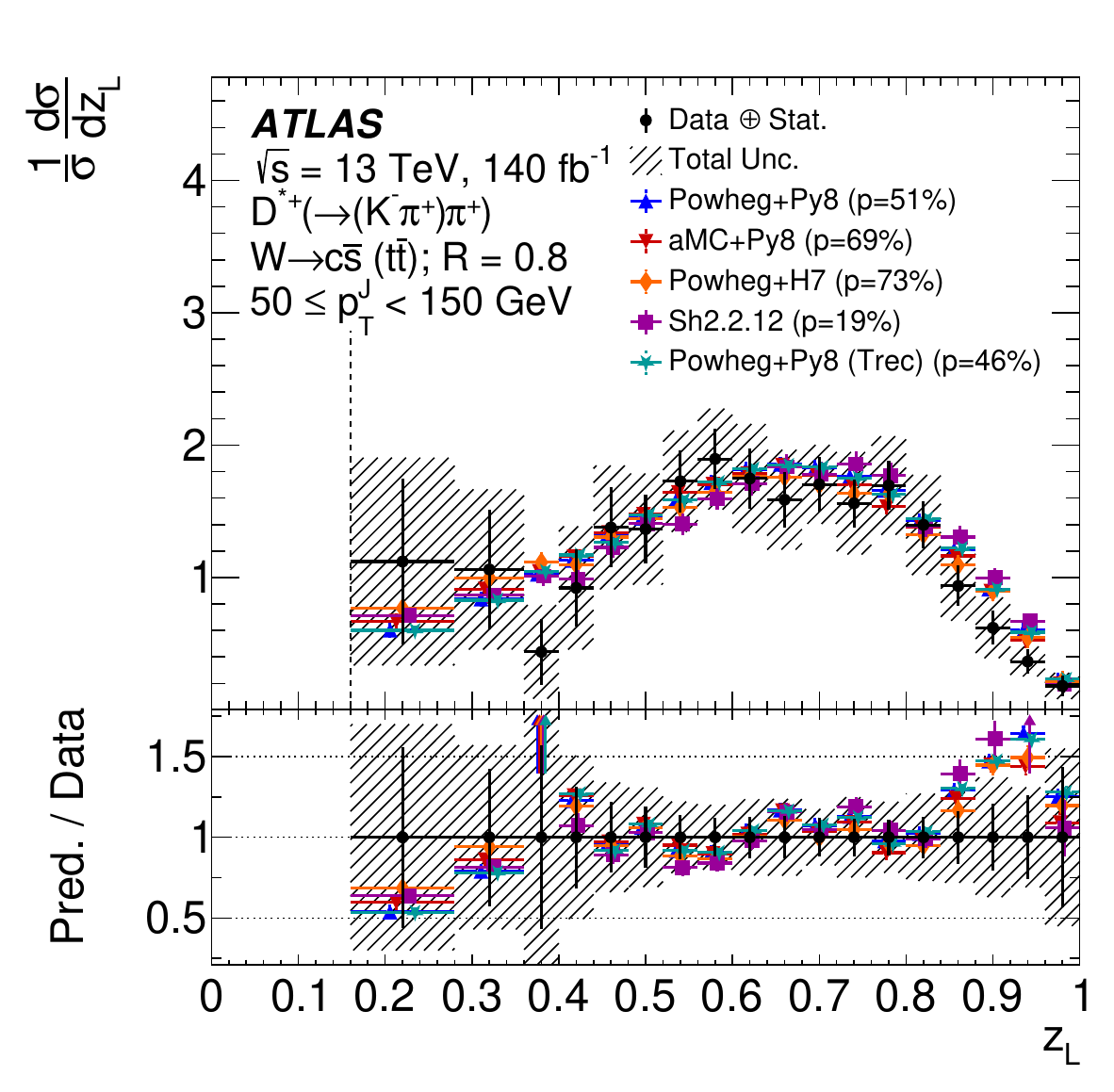}
}
\subfloat[]{
\includegraphics[width=0.24\textwidth]{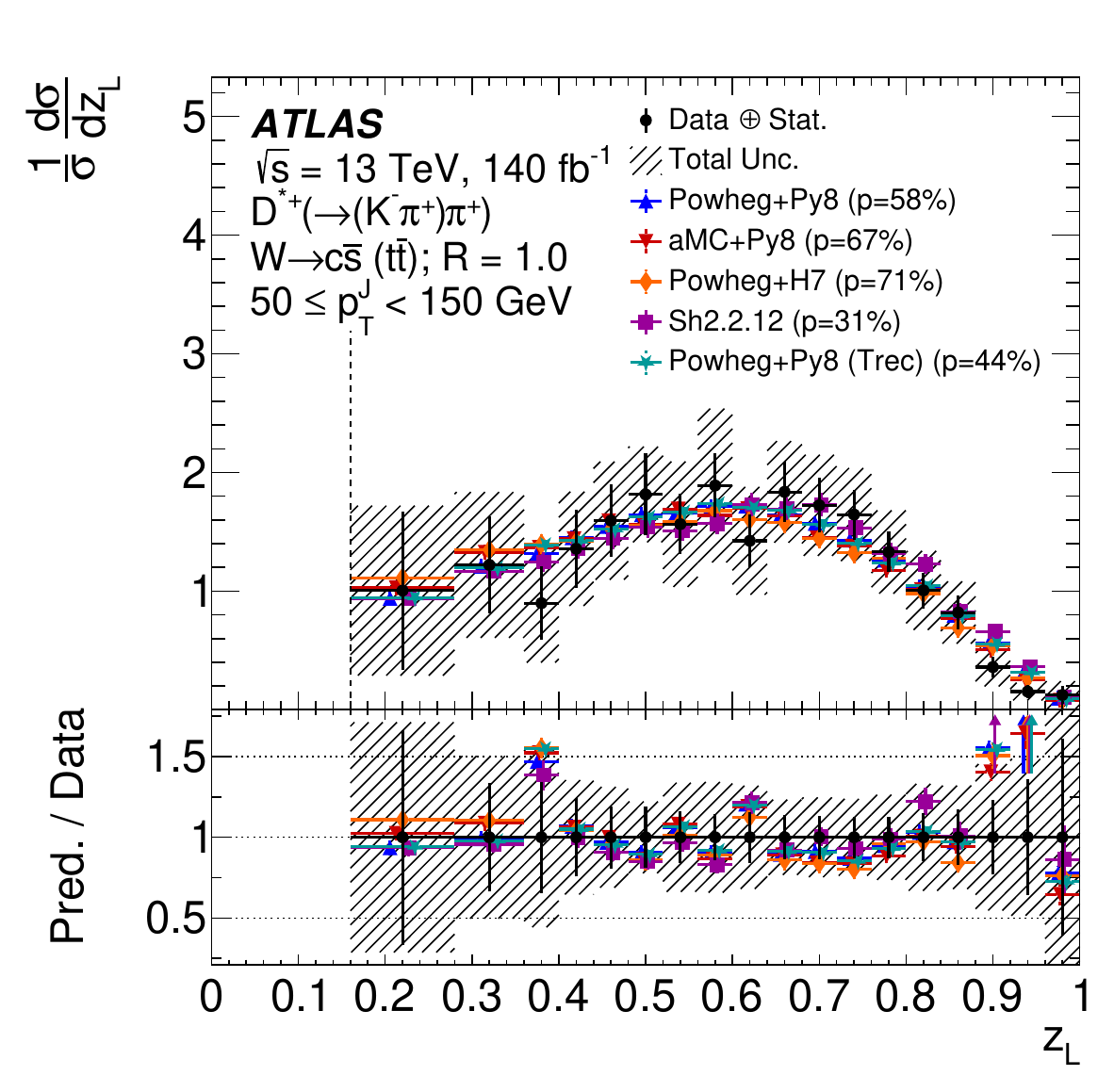}
}
\\
\caption{Normalised differential cross section at particle level of the fragmentation variable \zl for \DstarPlus mesons produced in \Wtocs decays via the \ttbar process.
Each row shows the distributions for a different \ptJ interval:
$25\le \ptJ < 50$~\GeV (first row) and $50\le \ptJ < 150$~\GeV (second row).
Each column corresponds to a different jet collection:
$R=0.4$ particle jets (first column),  $R=0.6$ \chjets (second column), $R=0.8$ \chjets (third column) and $R=1.0$ \chjets (fourth column).
The vertical dotted lines indicate the minimum value of the fragmentation variable that is accessible to all jets in the \ptJ interval.
The hatched bands show the total uncertainty; the $p$-values in the legends ($\ptJ \geq \SI{20}{\GeV}$) are the $\chi^2$ probabilities of the compatibility of the data with the corresponding MC prediction, as defined in \Sect{\ref{sec:results:compatibility}}.
Arrows in the ratio panels indicate predictions outside the displayed range.
}
\end{figure}

\FloatBarrier


\section{Additional moments distributions}
\label{app:moments}

\Figs{\ref{fig:results:moments_Dplus_0tag_bin2}}{\ref{fig:results:moments_Dplus_0tag_bin3}} (\Figs{\ref{fig:results:moments_Dplus_2tag_bin2}}{\ref{fig:results:moments_Dplus_2tag_bin3}}) present the moments of the \zt, \zl and \ptRel distributions associated with
\Dplus mesons produced in the  \Wplusc process (\Wtocs decays via the \ttbar process)  for the \ptJ intervals
$\SI{25}{\GeV} \le \ptJ\  < \SI{50}{\GeV}$ and
$\SI{50}{\GeV} \le \ptJ < \SI{150}{\GeV}$.

\begin{figure}[tbph]
\centering
\subfloat[]{
\includegraphics[width=0.32\textwidth]{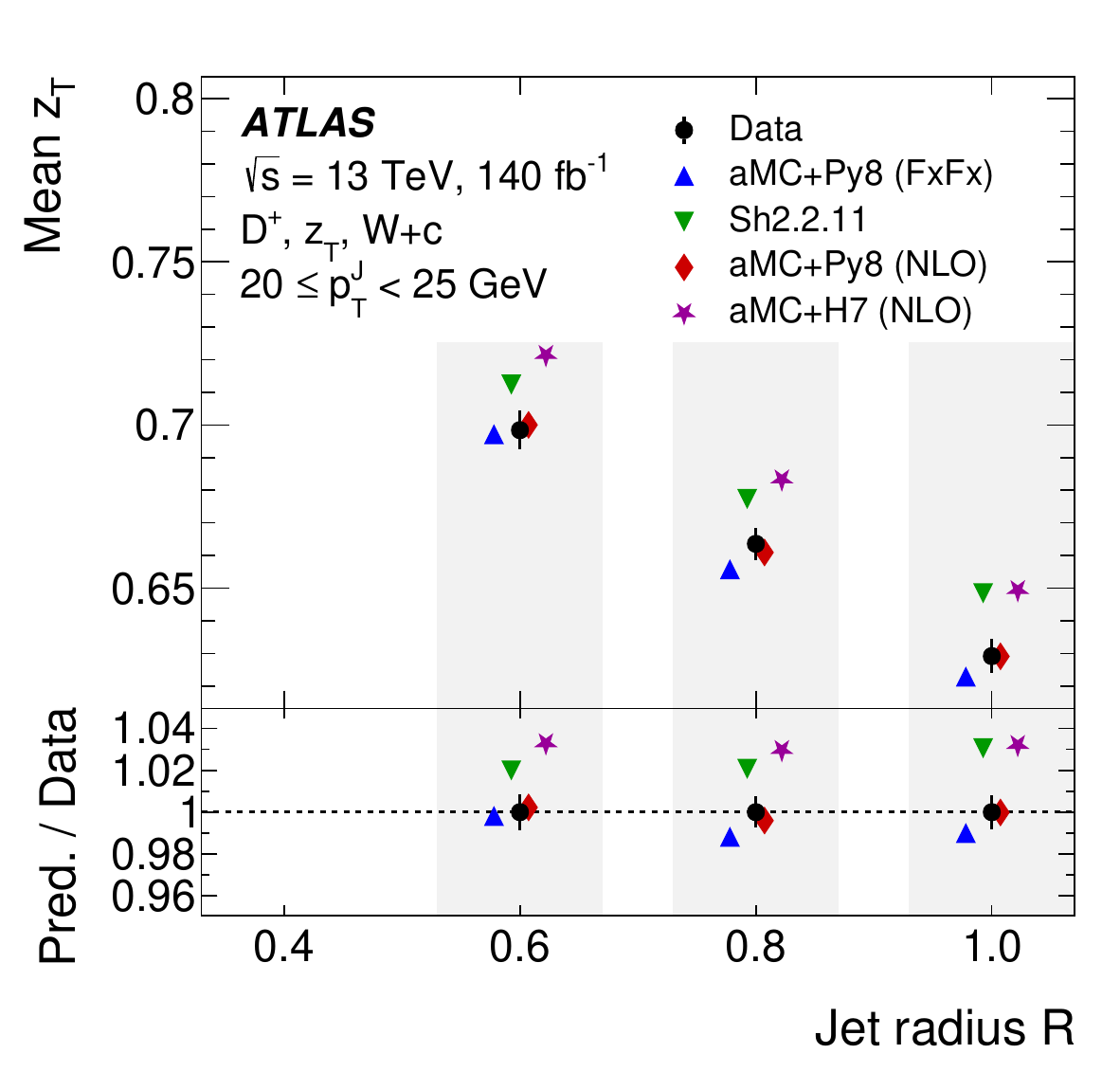}
\label{app:results:moments_mean_Dplus_0tag_zt_ptbin1}
}
\subfloat[]{
\includegraphics[width=0.32\textwidth]{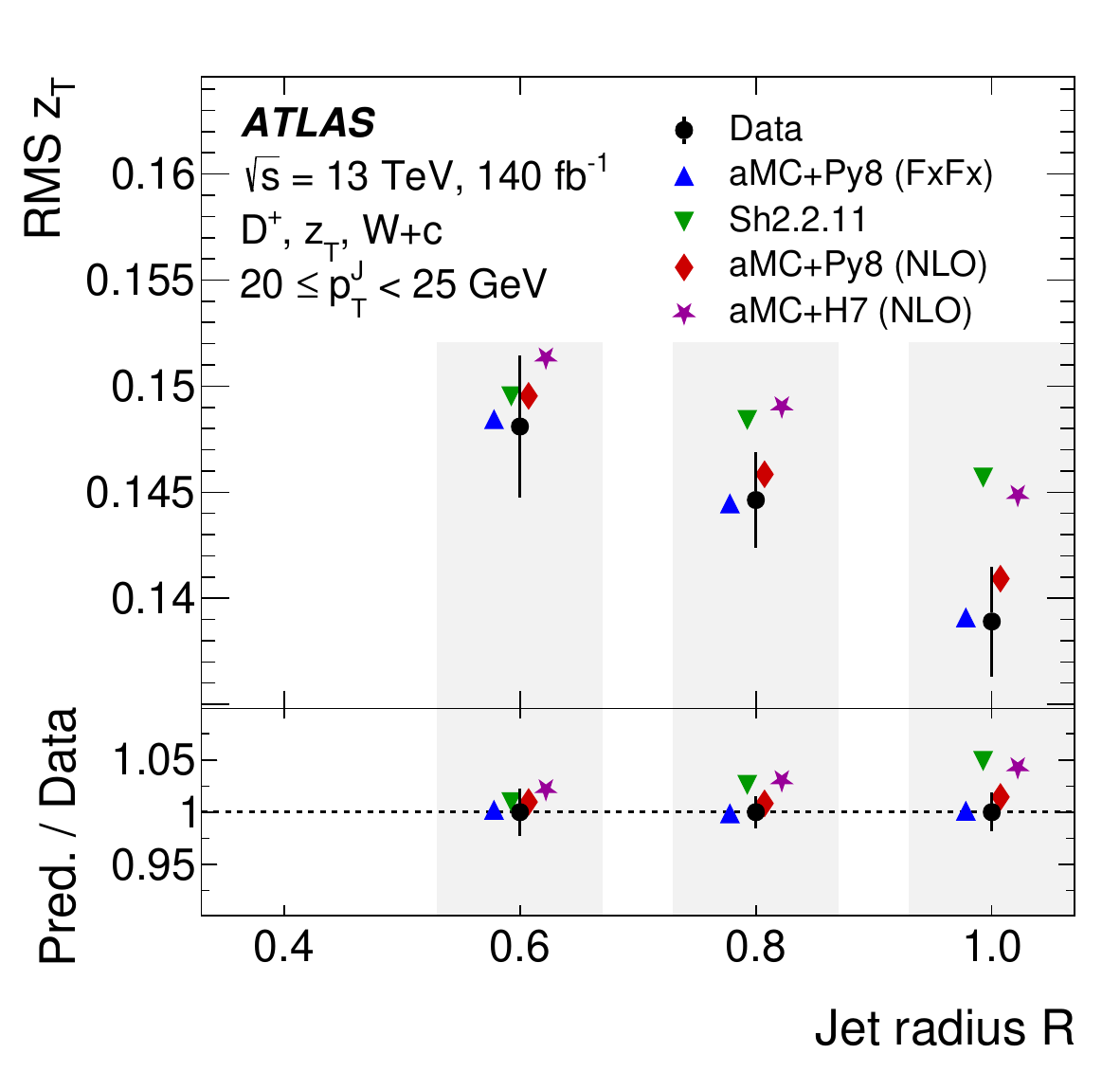}
}
\subfloat[]{
\includegraphics[width=0.32\textwidth]{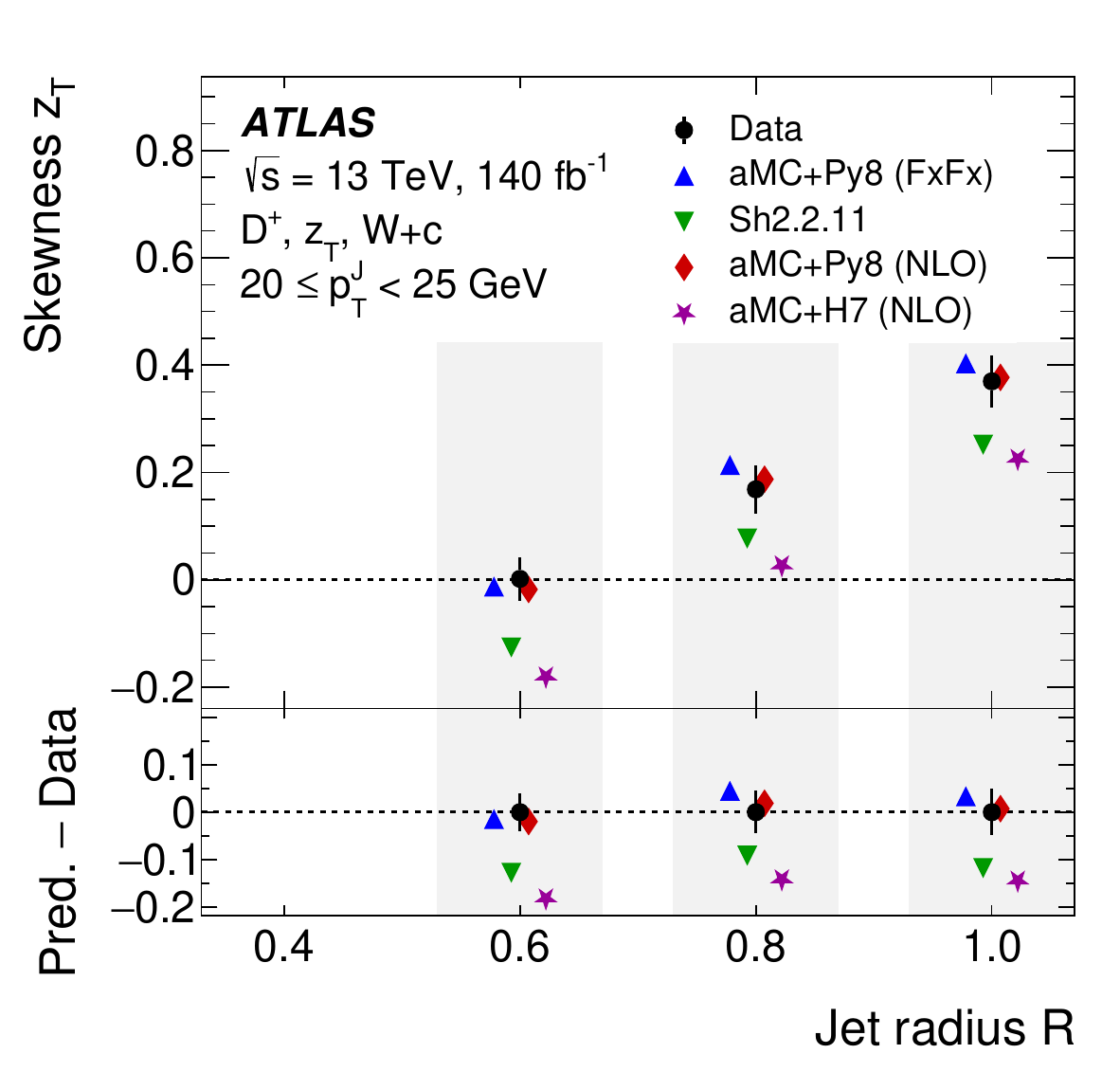}
\label{app:results:moments_skew_Dplus_0tag_zt_ptbin1}
}
\\
\subfloat[]{
\includegraphics[width=0.32\textwidth]{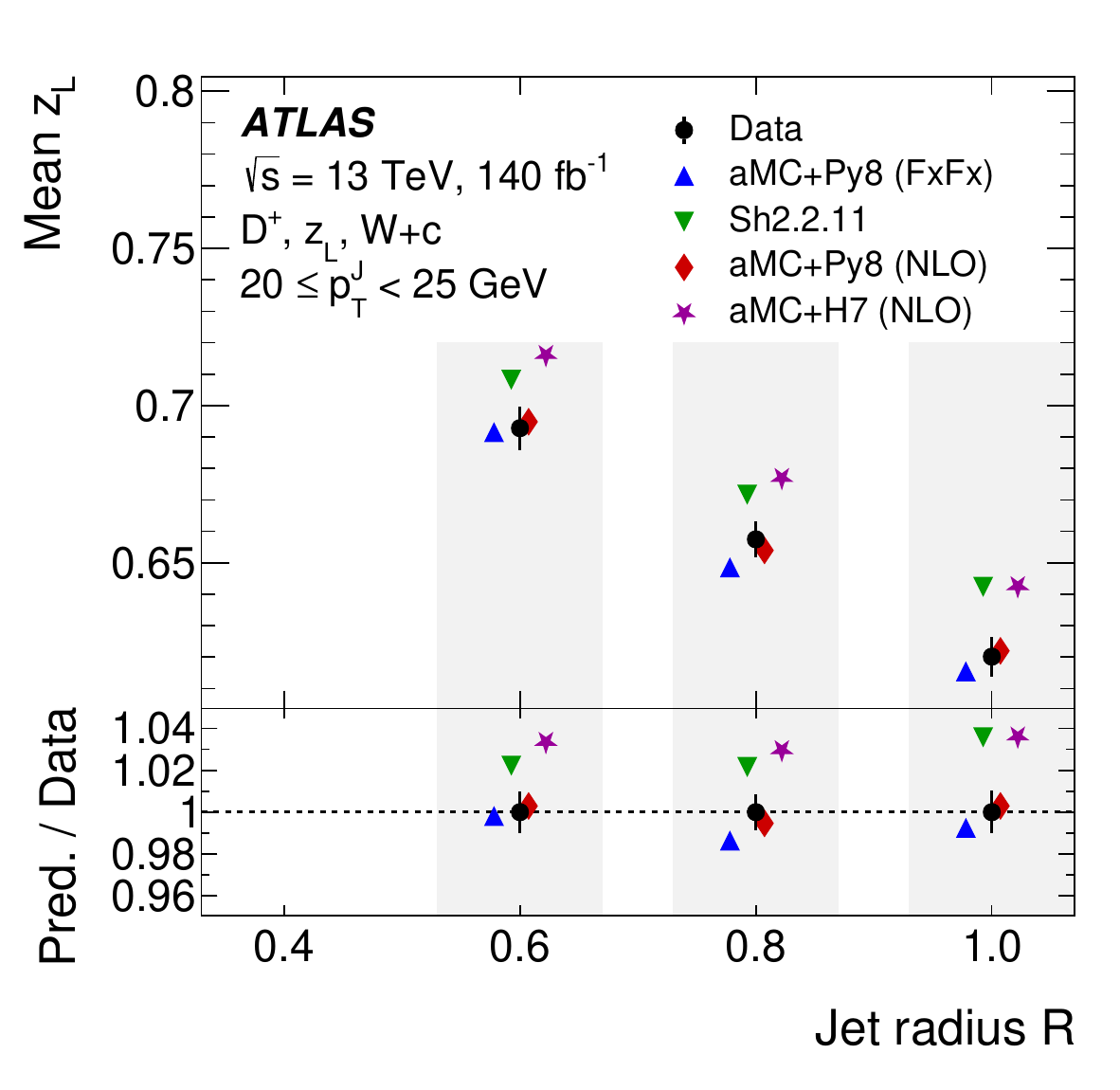}
\label{app:results:moments_mean_Dplus_0tag_zl_ptbin1}
}
\subfloat[]{
\includegraphics[width=0.32\textwidth]{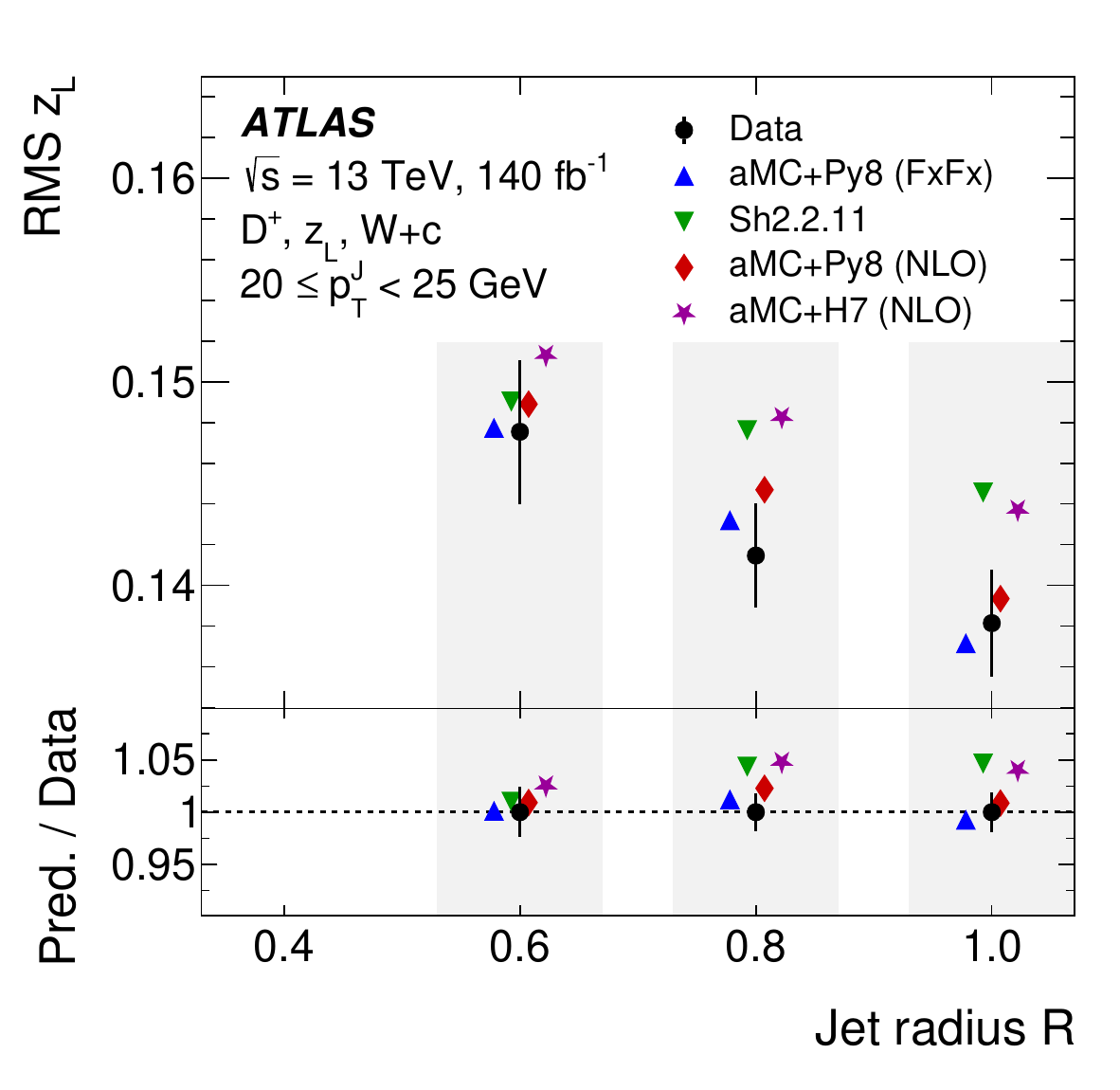}
}
\subfloat[]{
\includegraphics[width=0.32\textwidth]{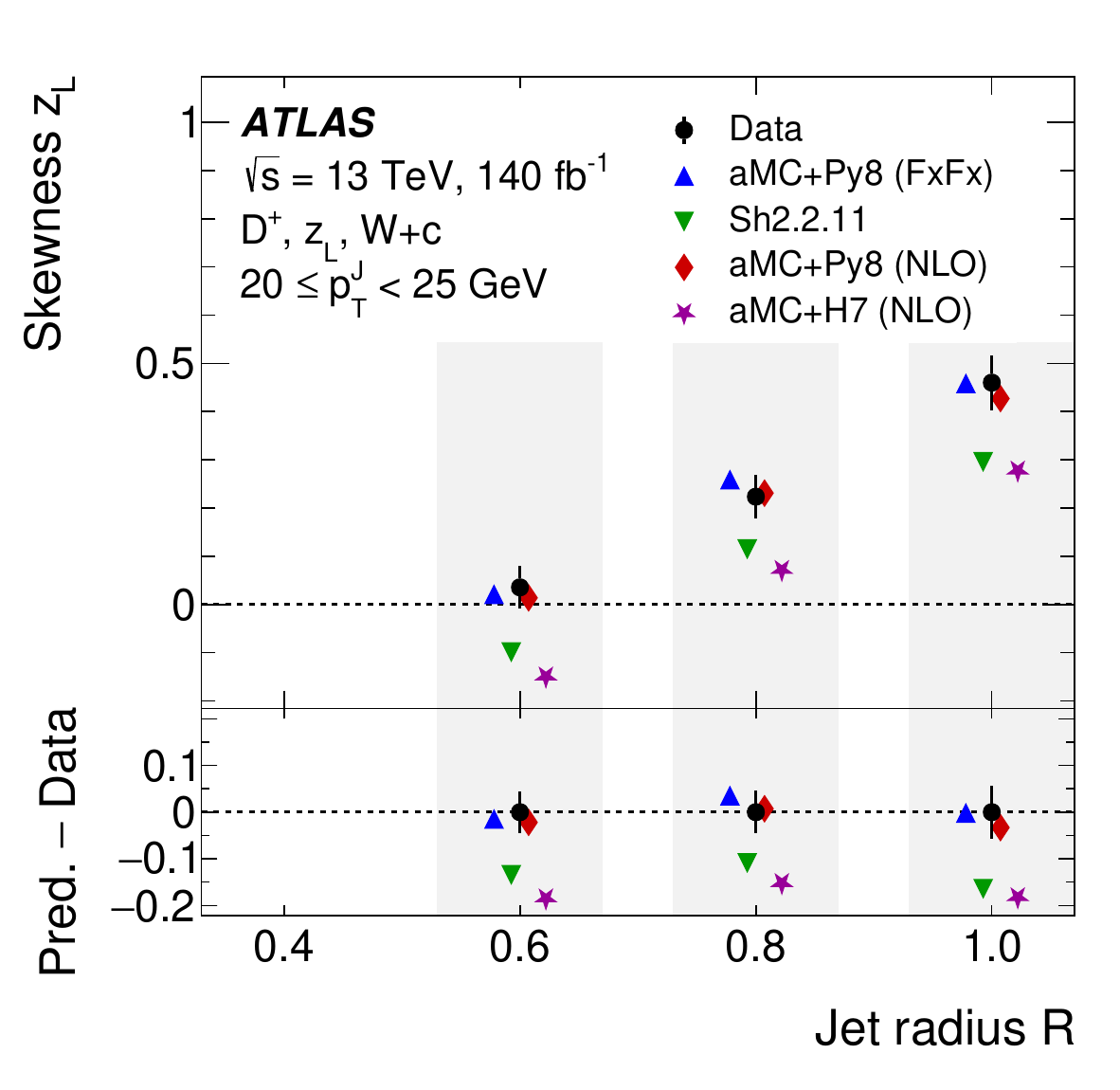}
\label{app:results:moments_skew_Dplus_0tag_zl_ptbin1}
}
\\
\subfloat[]{
\includegraphics[width=0.32\textwidth]{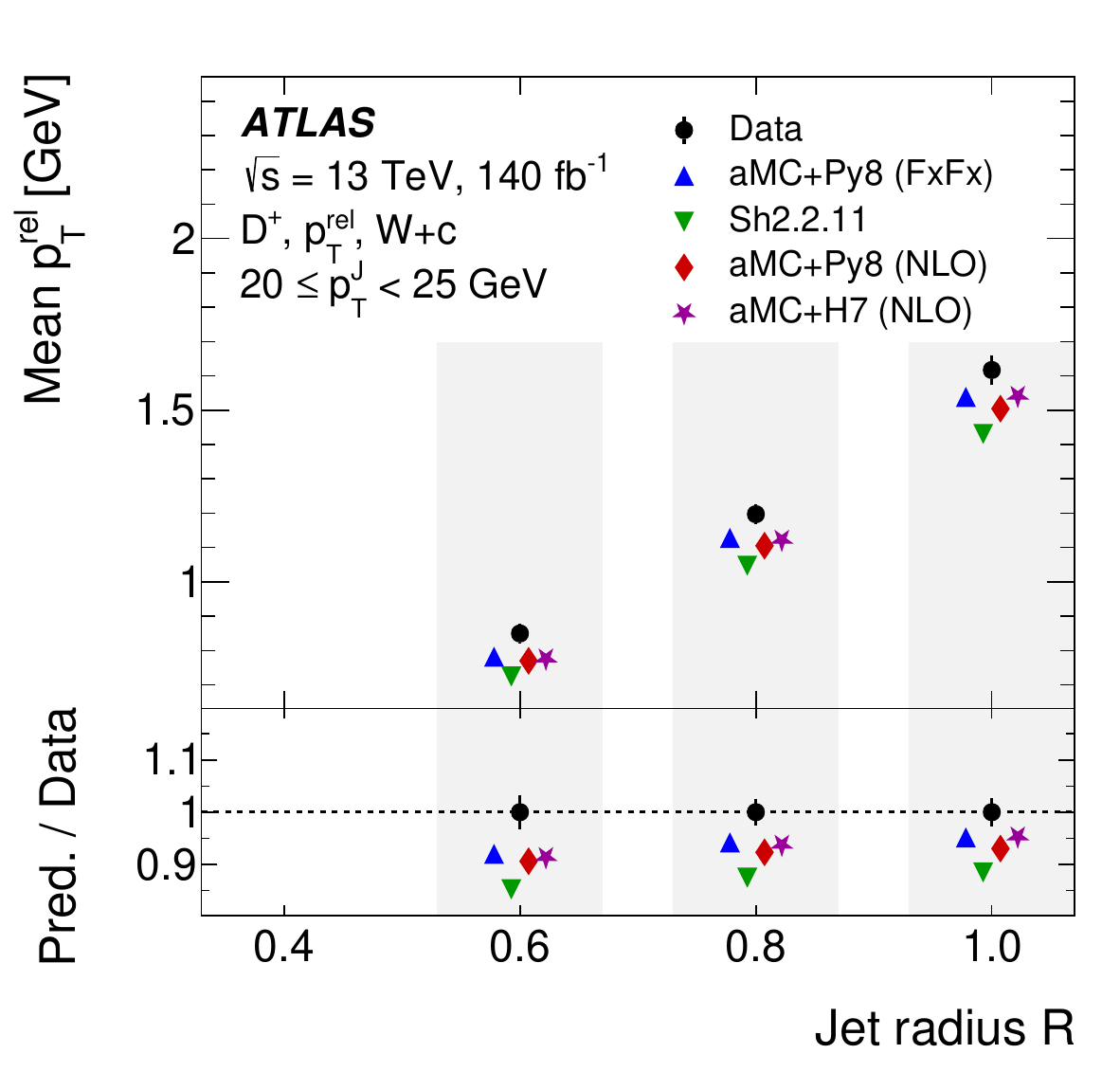}
\label{app:results:moments_mean_Dplus_0tag_ptRel_ptbin1}
}
\subfloat[]{
\includegraphics[width=0.32\textwidth]{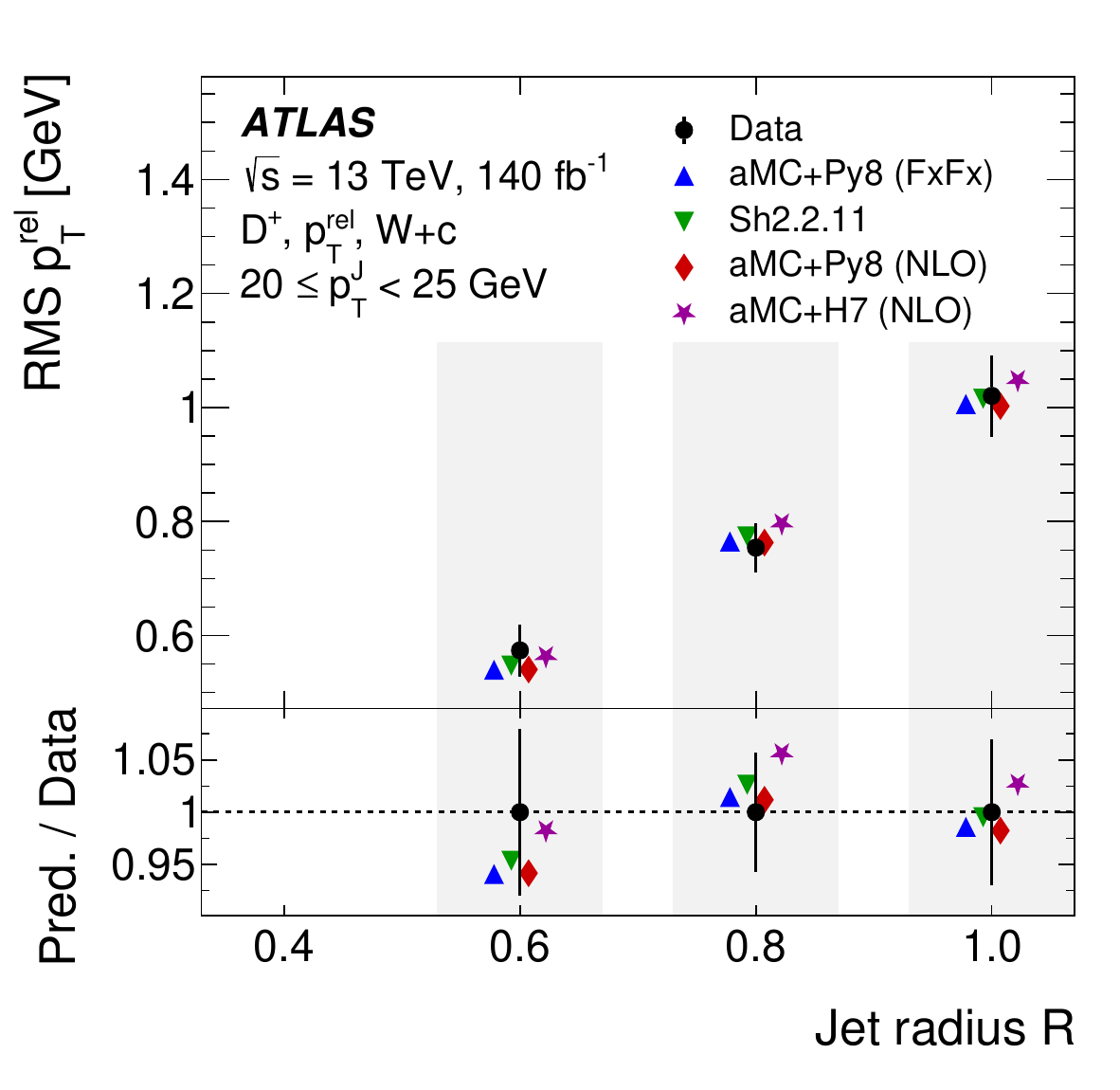}
}
\subfloat[]{
\includegraphics[width=0.32\textwidth]{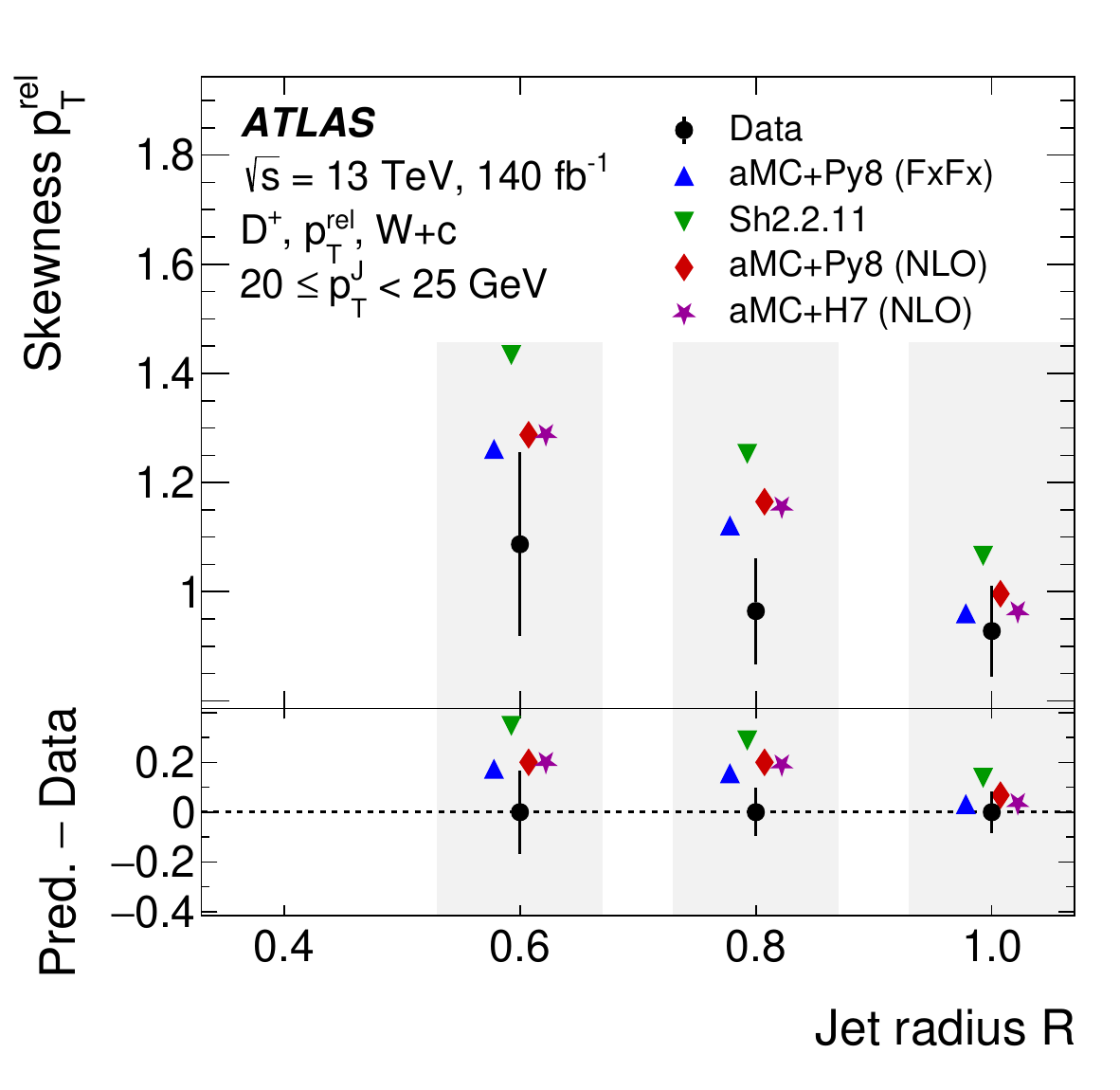}
\label{app:results:moments_skew_Dplus_0tag_ptRel_ptbin1}
}
\\
\caption{
Mean (left), RMS (centre), and skewness (right)  of the fragmentation observables measured using  the \Dplus channel and \ptJ interval  $20 \le \ptJ<25$~\GeV as a function of jet radius $R$ for the \Wplusc process for \zt (\protect\subref{app:results:moments_mean_Dplus_0tag_zt_ptbin1}--\protect\subref{app:results:moments_skew_Dplus_0tag_zt_ptbin1}),
\zl (\protect\subref{app:results:moments_mean_Dplus_0tag_zl_ptbin1}--\protect\subref{app:results:moments_skew_Dplus_0tag_zl_ptbin1}),
and \ptRel (\protect\subref{app:results:moments_mean_Dplus_0tag_ptRel_ptbin1} -
\protect\subref{app:results:moments_skew_Dplus_0tag_ptRel_ptbin1}).
Measurements are not provided for $R=0.4$ particle jets with $\ptJ < 25$~\GeV.
The data points include the total uncertainties propagated from the unfolding covariance matrix.
MC predictions are overlaid; the lower panel shows the ratio to data (mean, RMS) or the difference (skewness).
For visual clarity the prediction points are shifted horizontally around the data point; a grey band around each jet radius groups the data point and the predictions for that radius.
}
\label{app:results:moments_Dplus_0tag_bin1}
\end{figure}

\begin{figure}[tbph]
\centering
\subfloat[]{
\includegraphics[width=0.32\textwidth]{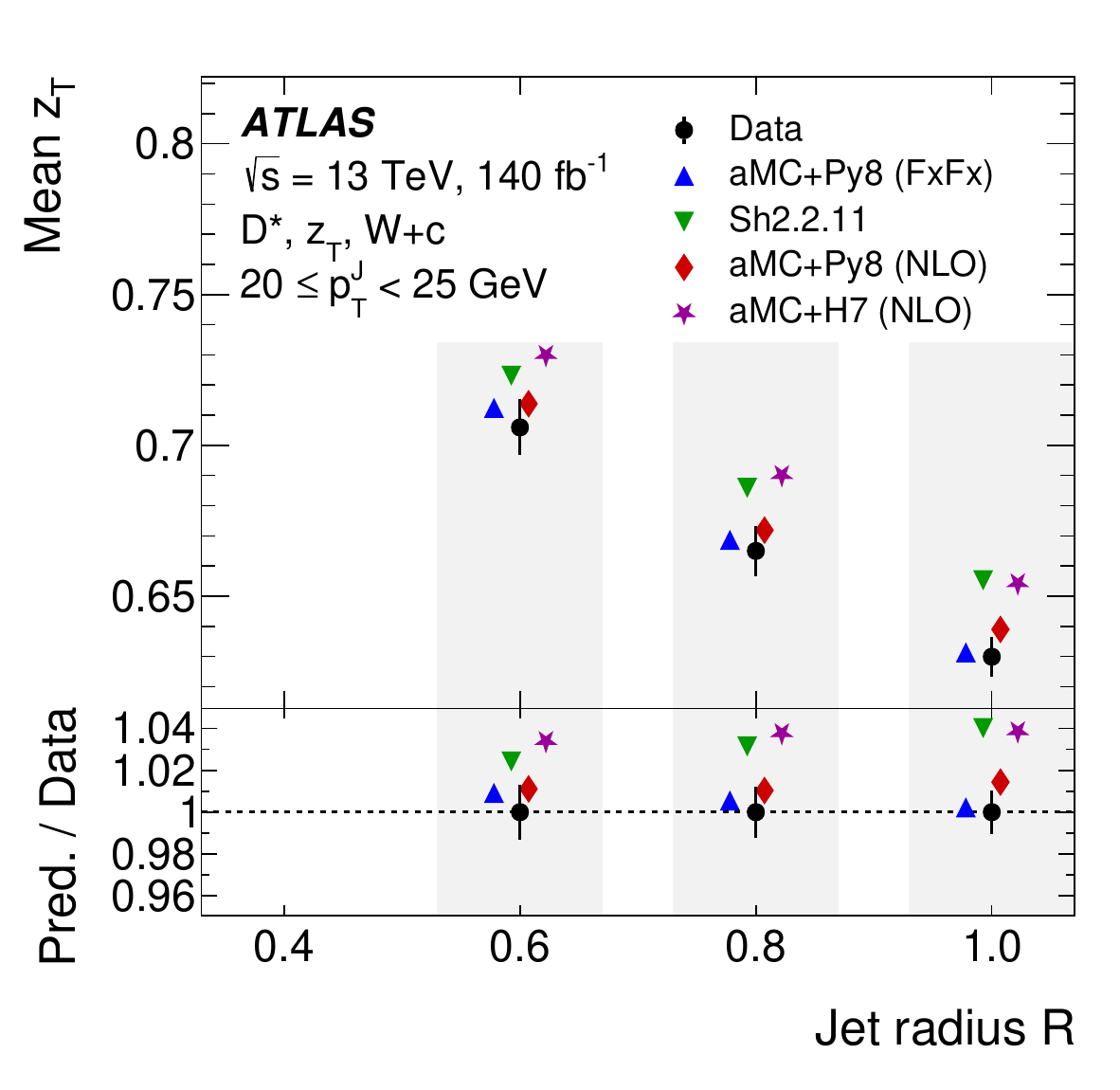}
\label{app:results:moments_mean_Dstar_0tag_zt_ptbin1}
}
\subfloat[]{
\includegraphics[width=0.32\textwidth]{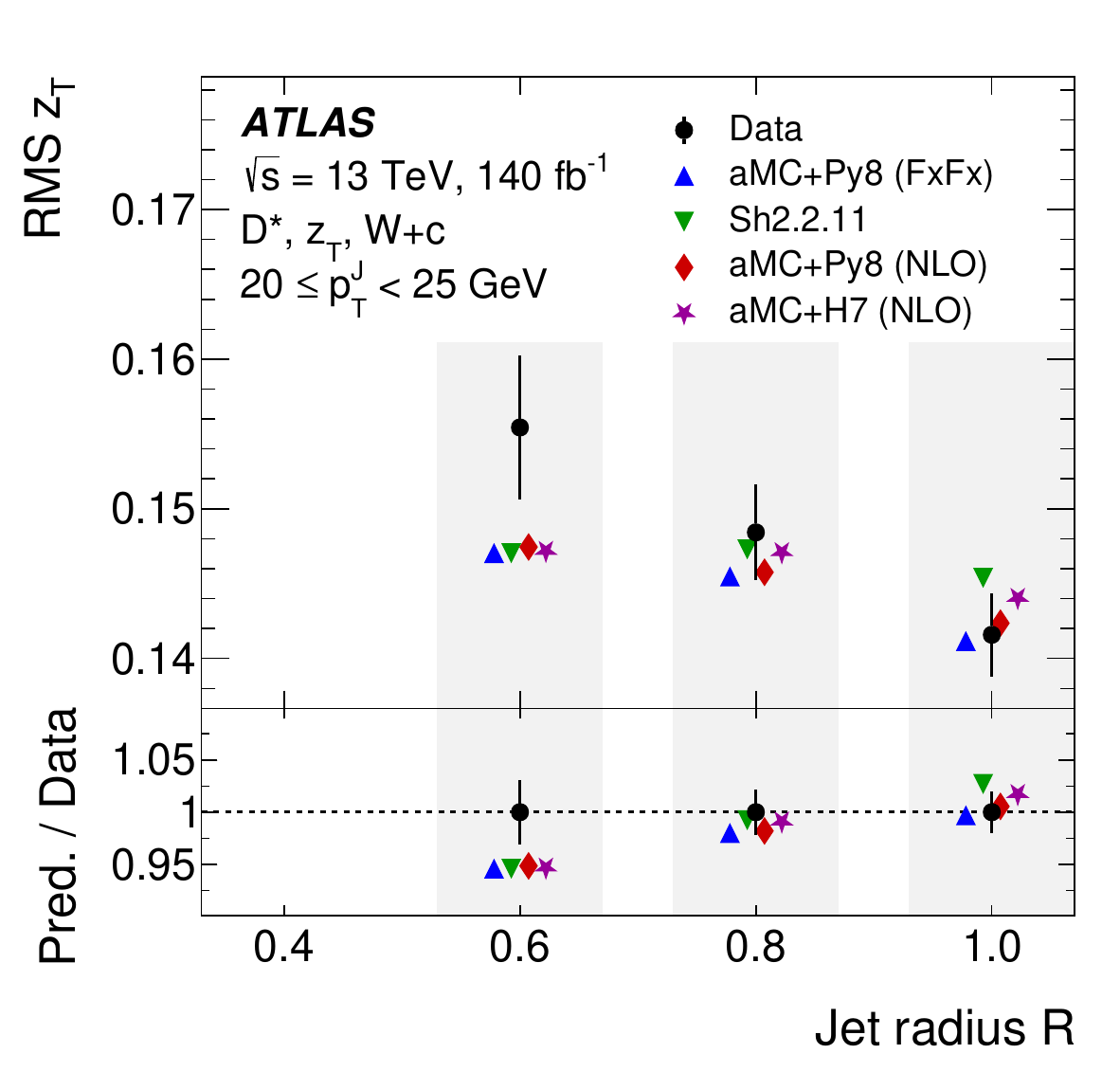}
}
\subfloat[]{
\includegraphics[width=0.32\textwidth]{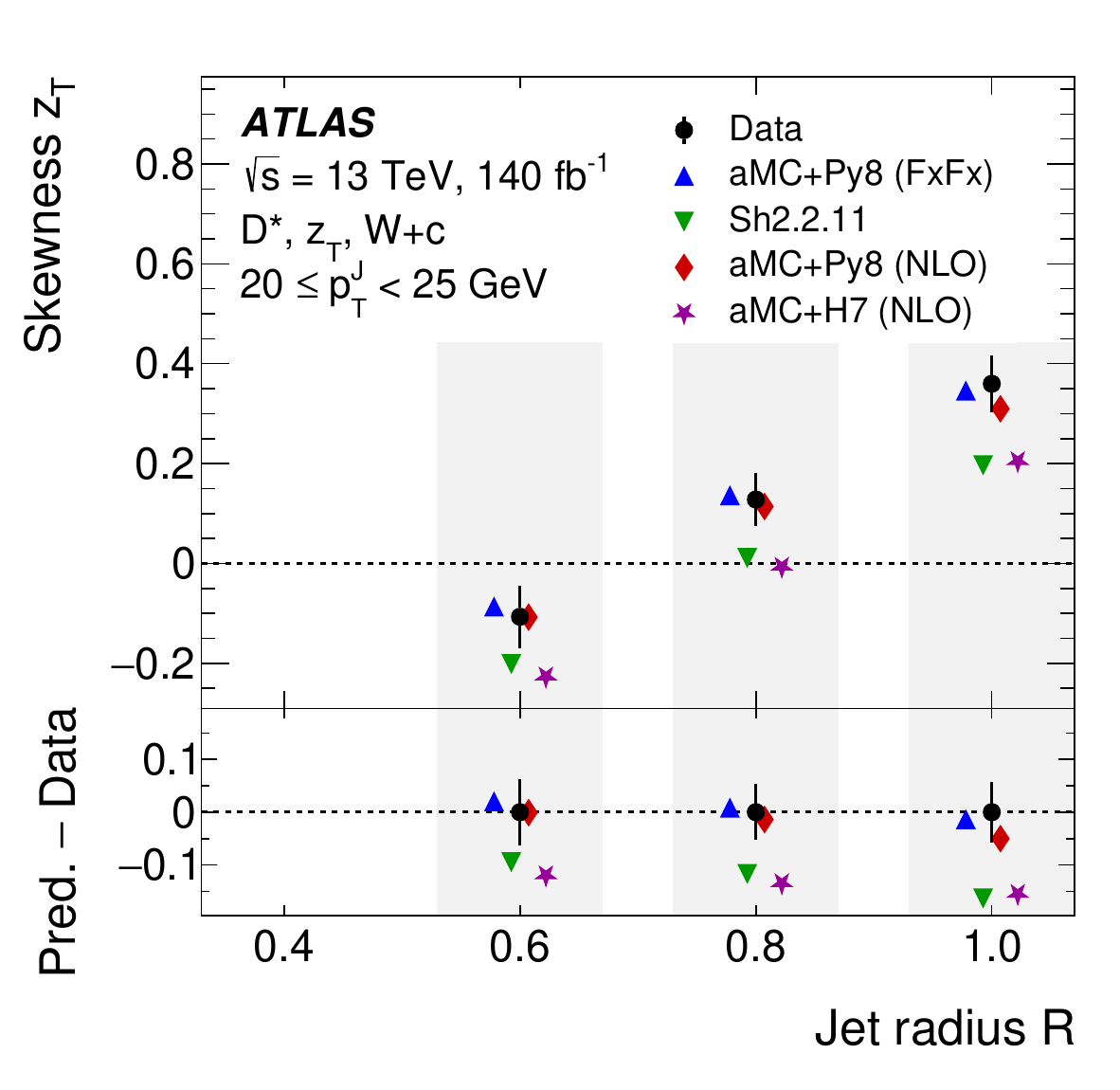}
\label{app:results:moments_skew_Dstar_0tag_zt_ptbin1}
}
\\
\subfloat[]{
\includegraphics[width=0.32\textwidth]{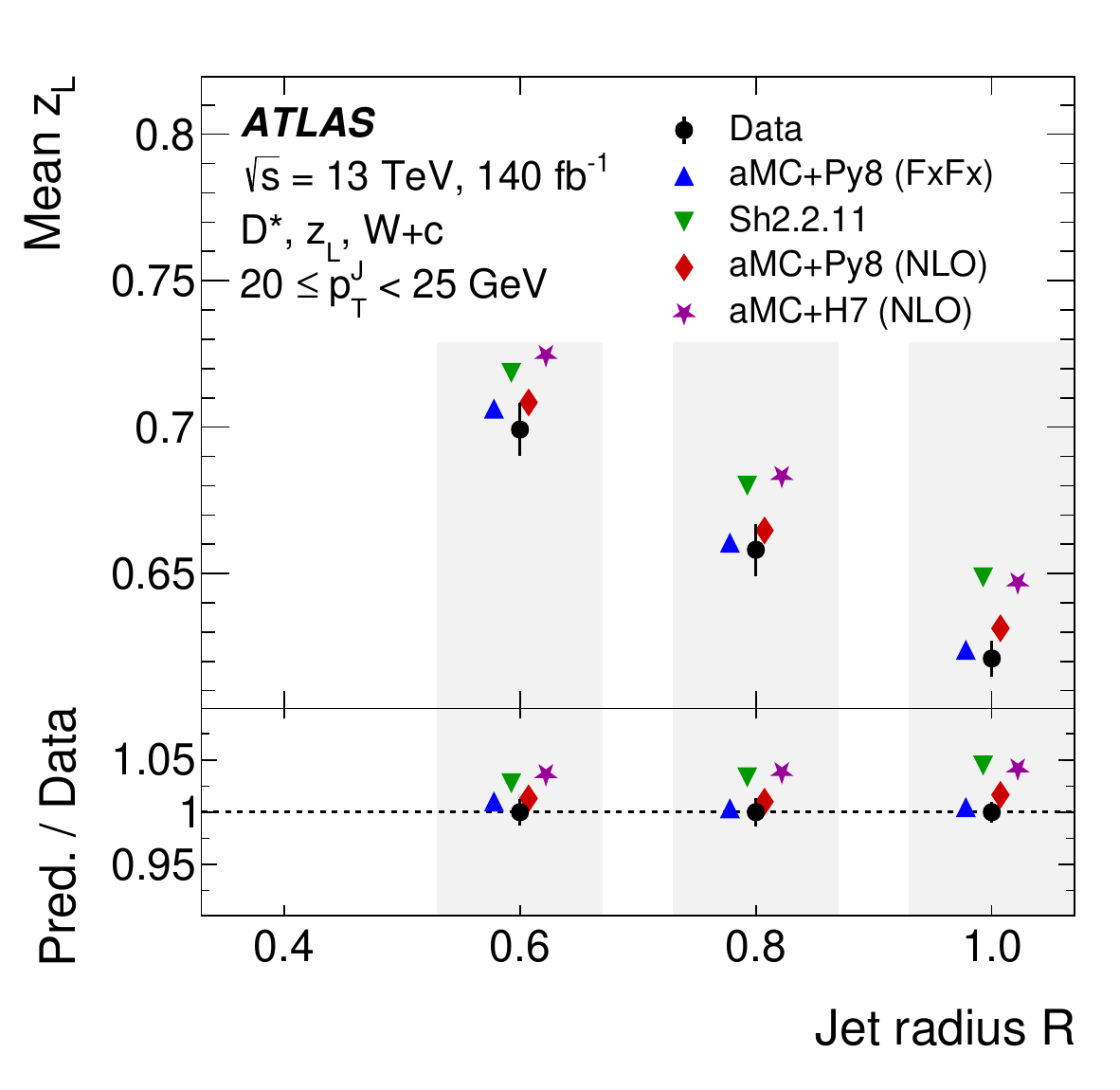}
\label{app:results:moments_mean_Dstar_0tag_zl_ptbin1}
}
\subfloat[]{
\includegraphics[width=0.32\textwidth]{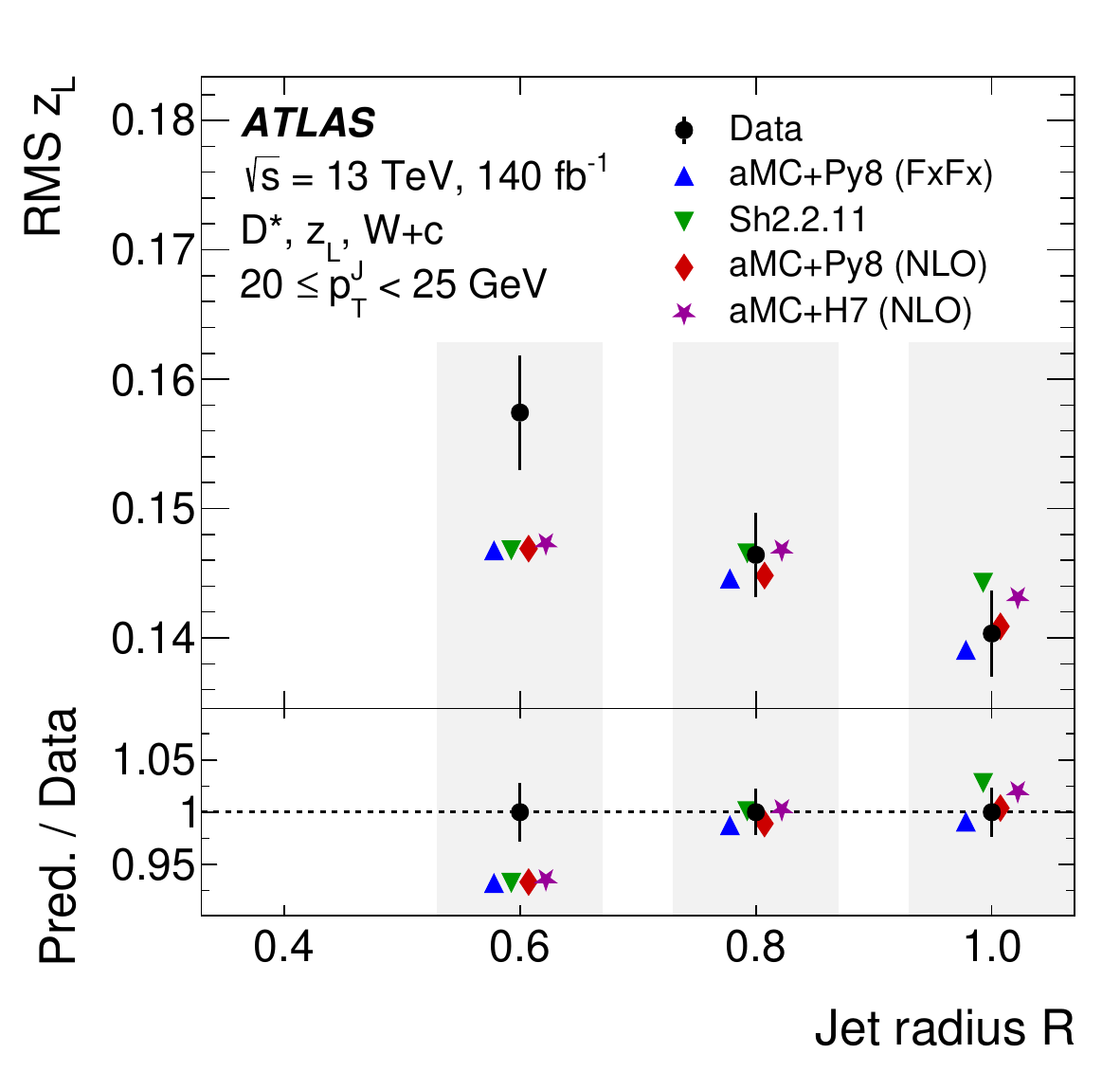}
}
\subfloat[]{
\includegraphics[width=0.32\textwidth]{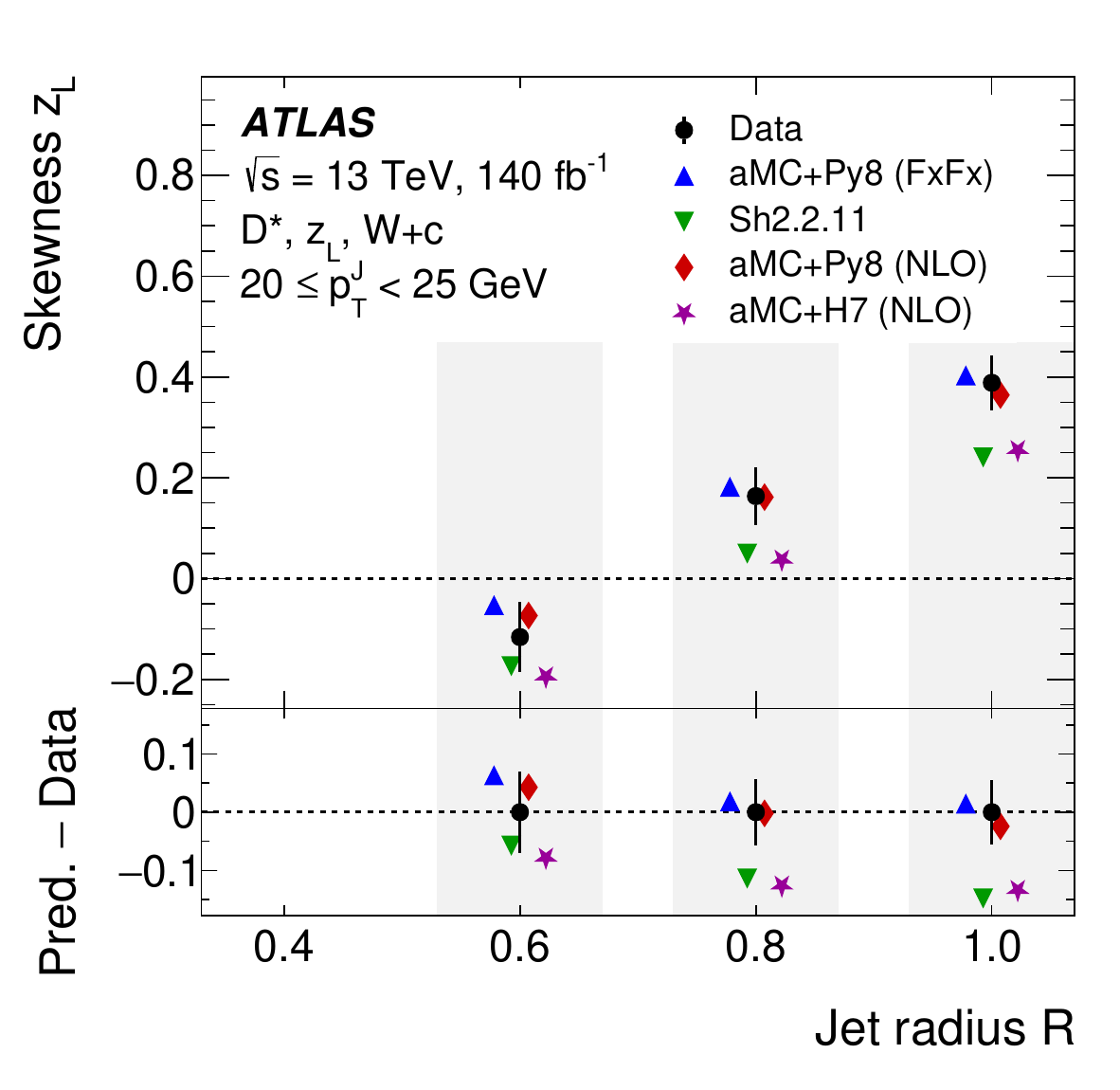}
\label{app:results:moments_skew_Dstar_0tag_zl_ptbin1}
}
\\
\subfloat[]{
\includegraphics[width=0.32\textwidth]{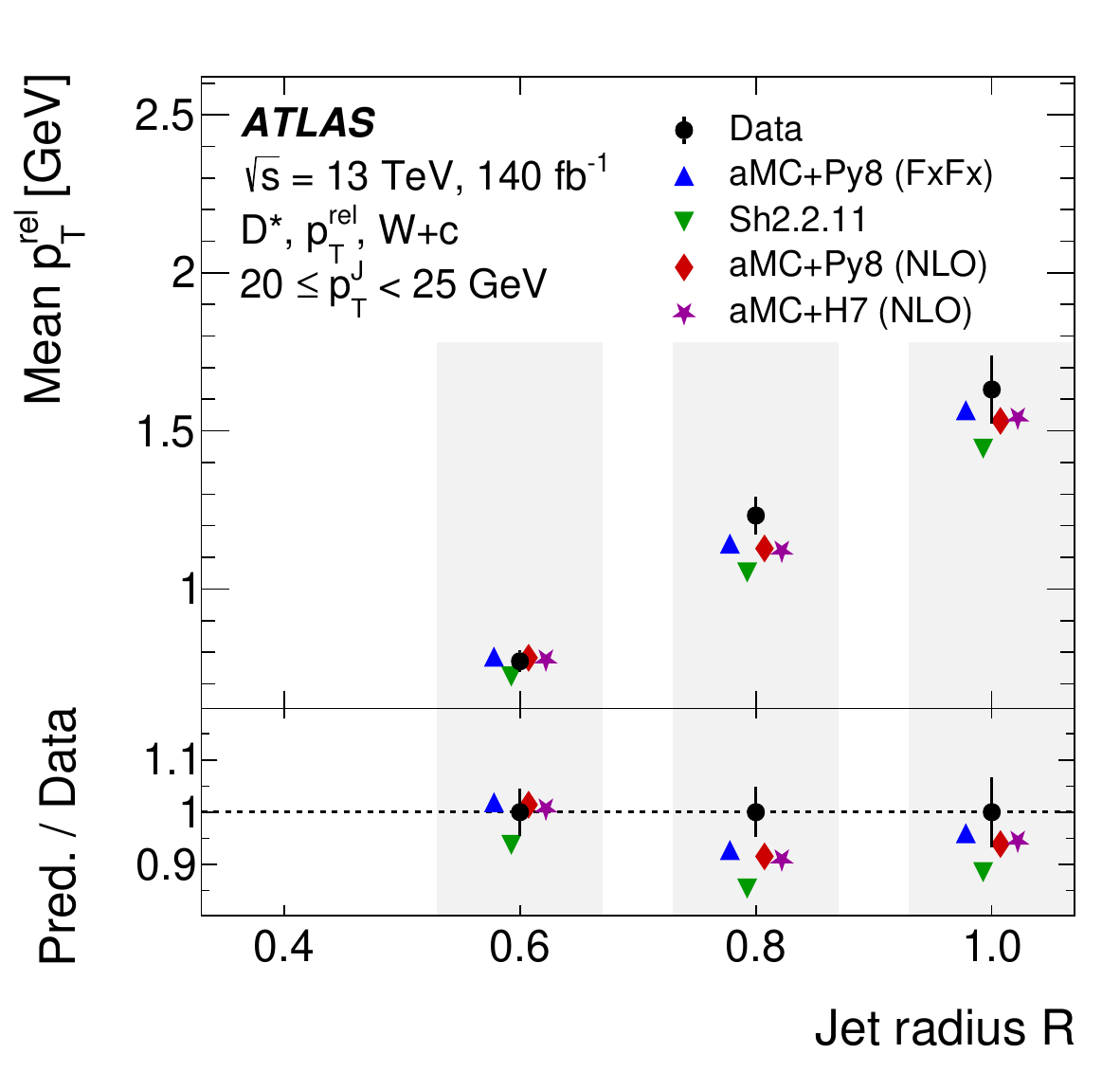}
\label{app:results:moments_mean_Dstar_0tag_ptRel_ptbin1}
}
\subfloat[]{
\includegraphics[width=0.32\textwidth]{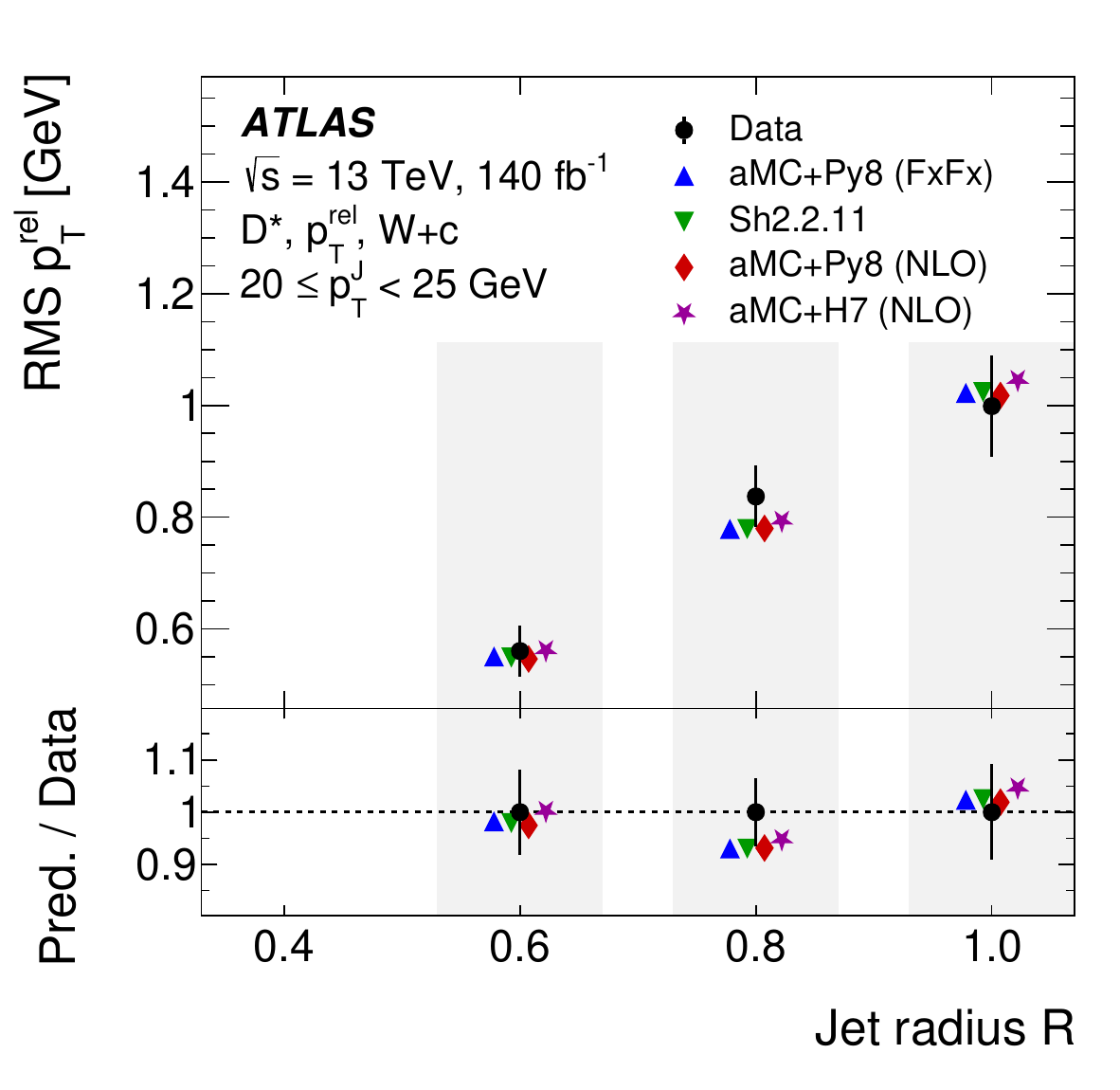}
}
\subfloat[]{
\includegraphics[width=0.32\textwidth]{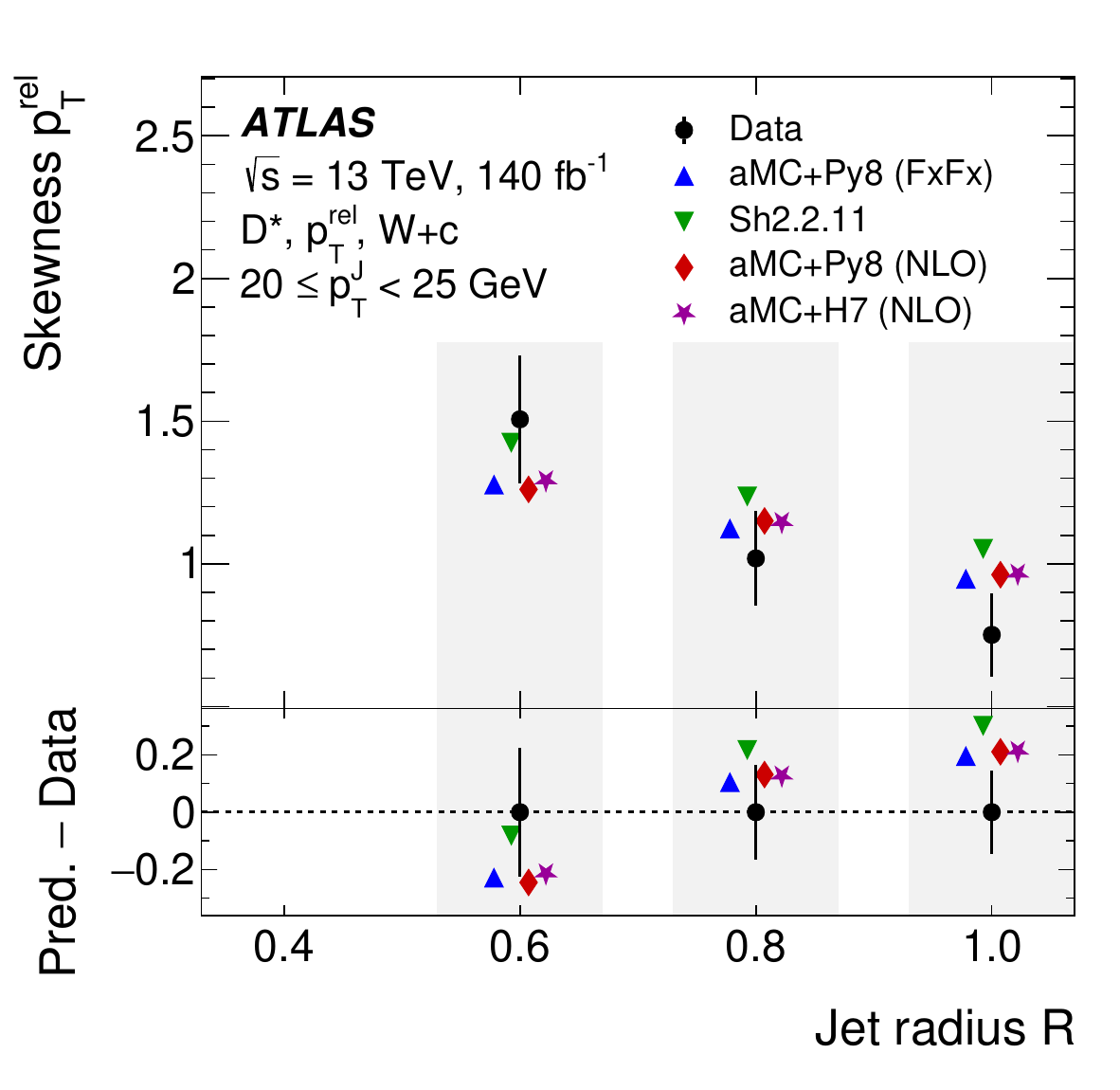}
\label{app:results:moments_skew_Dstar_0tag_ptRel_ptbin1}
}
\\
\caption{
Mean (left), RMS (centre), and skewness (right)  of the fragmentation observables measured using  the \DstarPlus channel and \ptJ interval  $20 \le \ptJ<25$~\GeV as a function of jet radius $R$ for the \Wplusc process for \zt (\protect\subref{app:results:moments_mean_Dstar_0tag_zt_ptbin1}--\protect\subref{app:results:moments_skew_Dstar_0tag_zt_ptbin1}),
\zl (\protect\subref{app:results:moments_mean_Dstar_0tag_zl_ptbin1}--\protect\subref{app:results:moments_skew_Dstar_0tag_zl_ptbin1}),
and \ptRel (\protect\subref{app:results:moments_mean_Dstar_0tag_ptRel_ptbin1} -
\protect\subref{app:results:moments_skew_Dstar_0tag_ptRel_ptbin1}).
Measurements are not provided for $R=0.4$ particle jets with $\ptJ < 25$~\GeV.
The data points include the total uncertainties propagated from the unfolding covariance matrix.
MC predictions are overlaid; the lower panel shows the ratio to data (mean, RMS) or the difference (skewness).
For visual clarity the prediction points are shifted horizontally around the data point; a grey band around each jet radius groups the data point and the predictions for that radius.
}
\label{app:results:moments_Dstar_0tag_bin1}
\end{figure}

\begin{figure}[tbph]
\centering
\subfloat[]{
\includegraphics[width=0.32\textwidth]{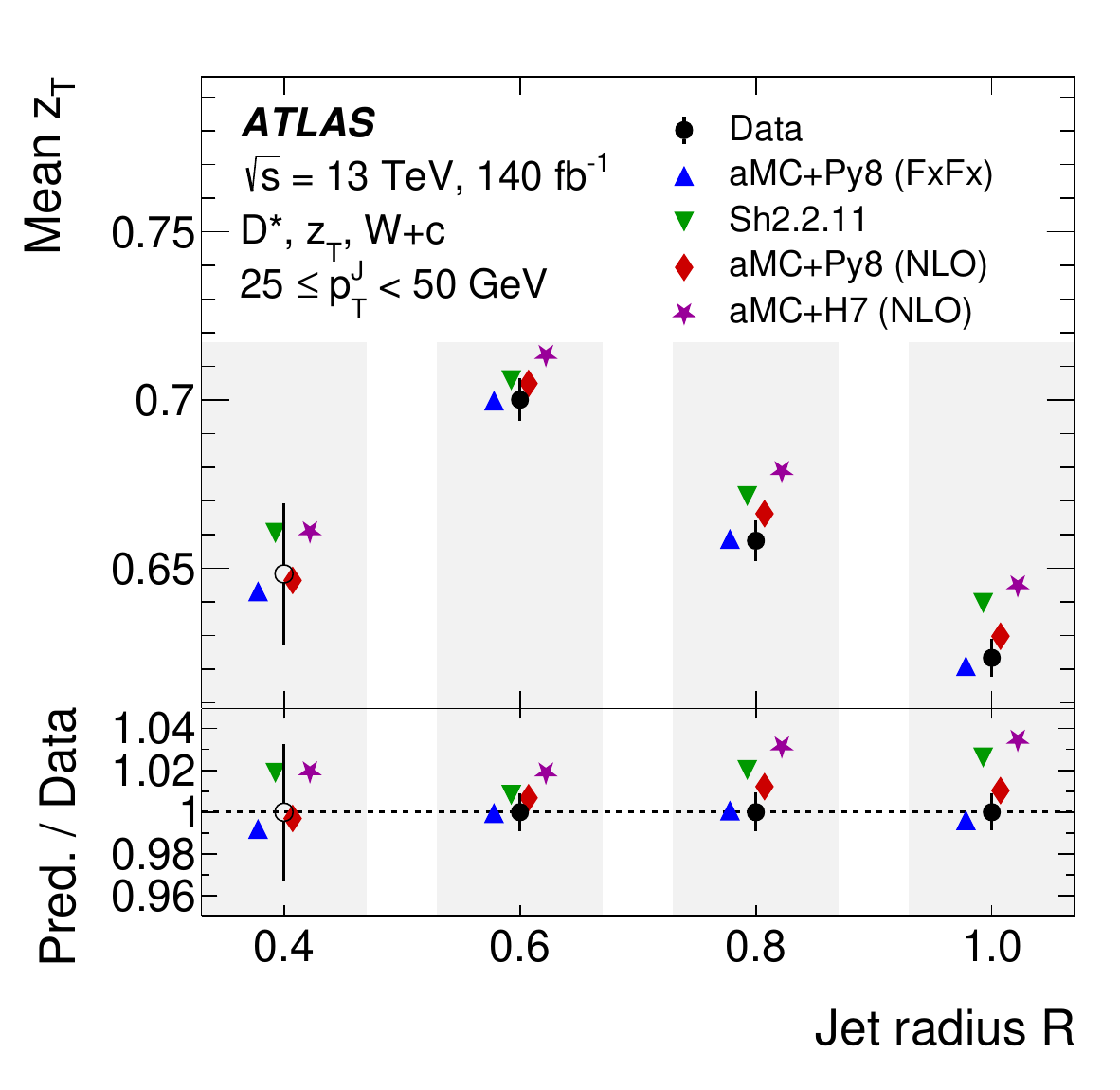}
\label{app:results:moments_mean_Dstar_0tag_zt_ptbin2}
}
\subfloat[]{
\includegraphics[width=0.32\textwidth]{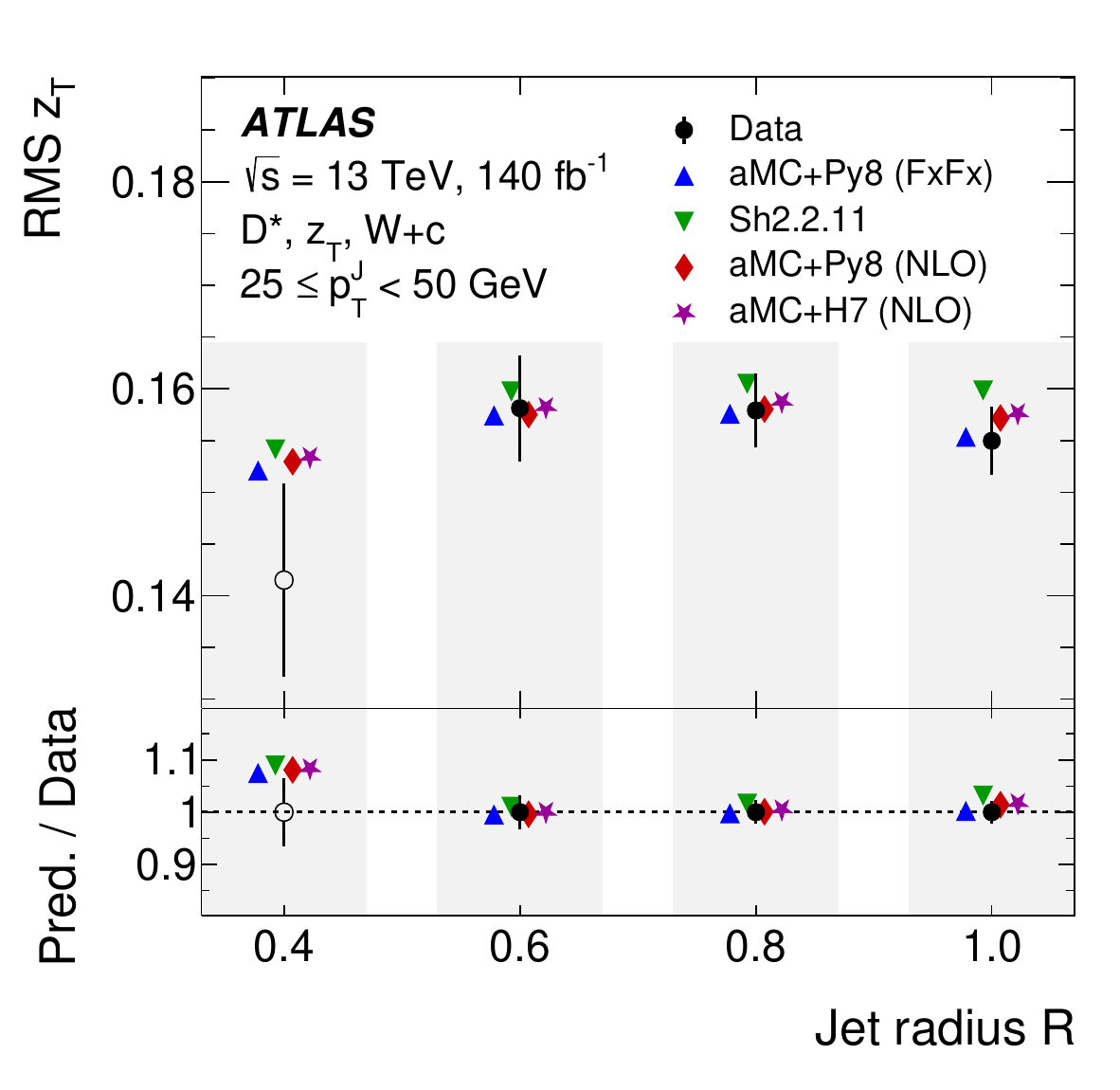}
}
\subfloat[]{
\includegraphics[width=0.32\textwidth]{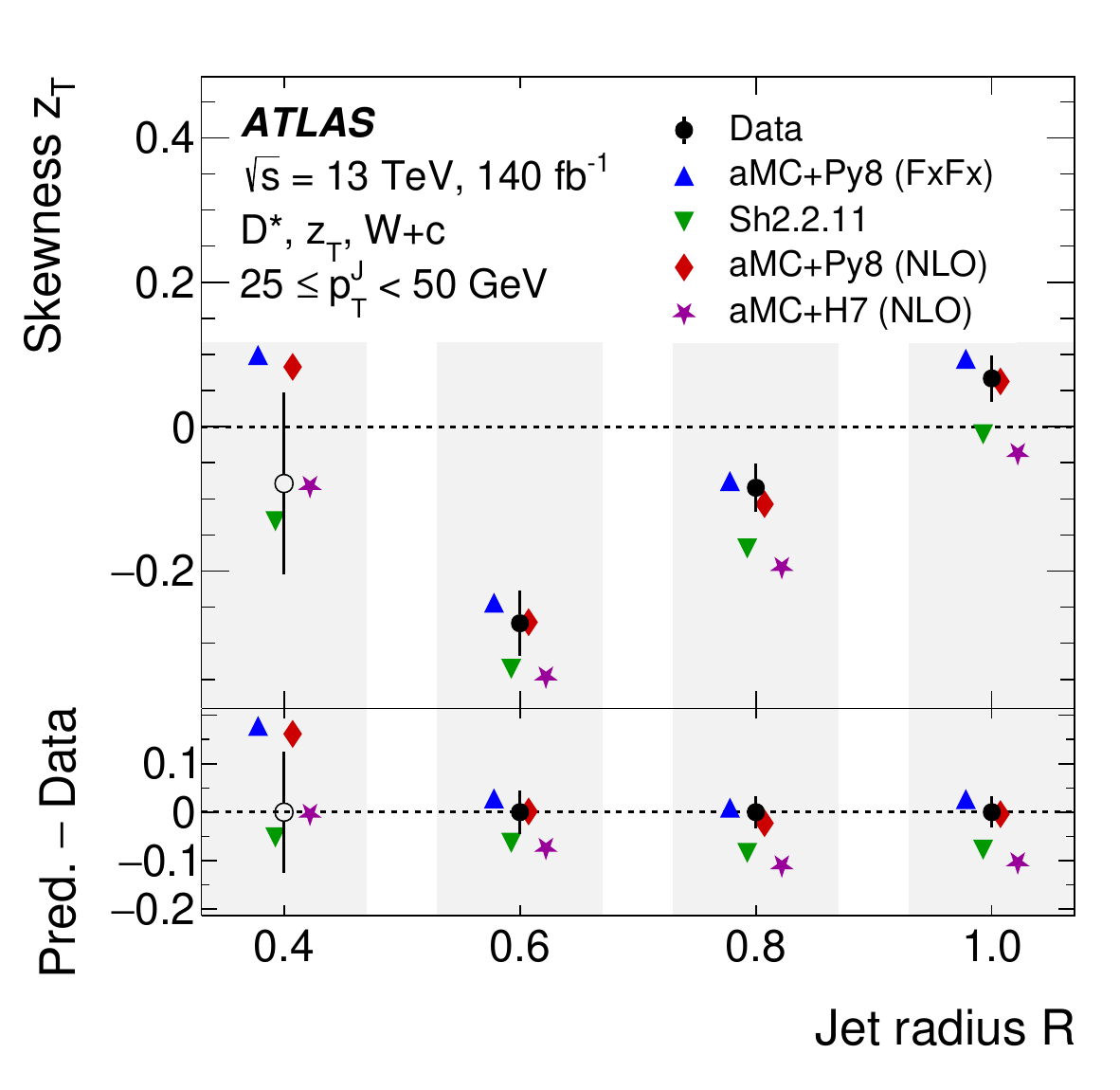}
\label{app:results:moments_skew_Dstar_0tag_zt_ptbin2}
}
\\
\subfloat[]{
\includegraphics[width=0.32\textwidth]{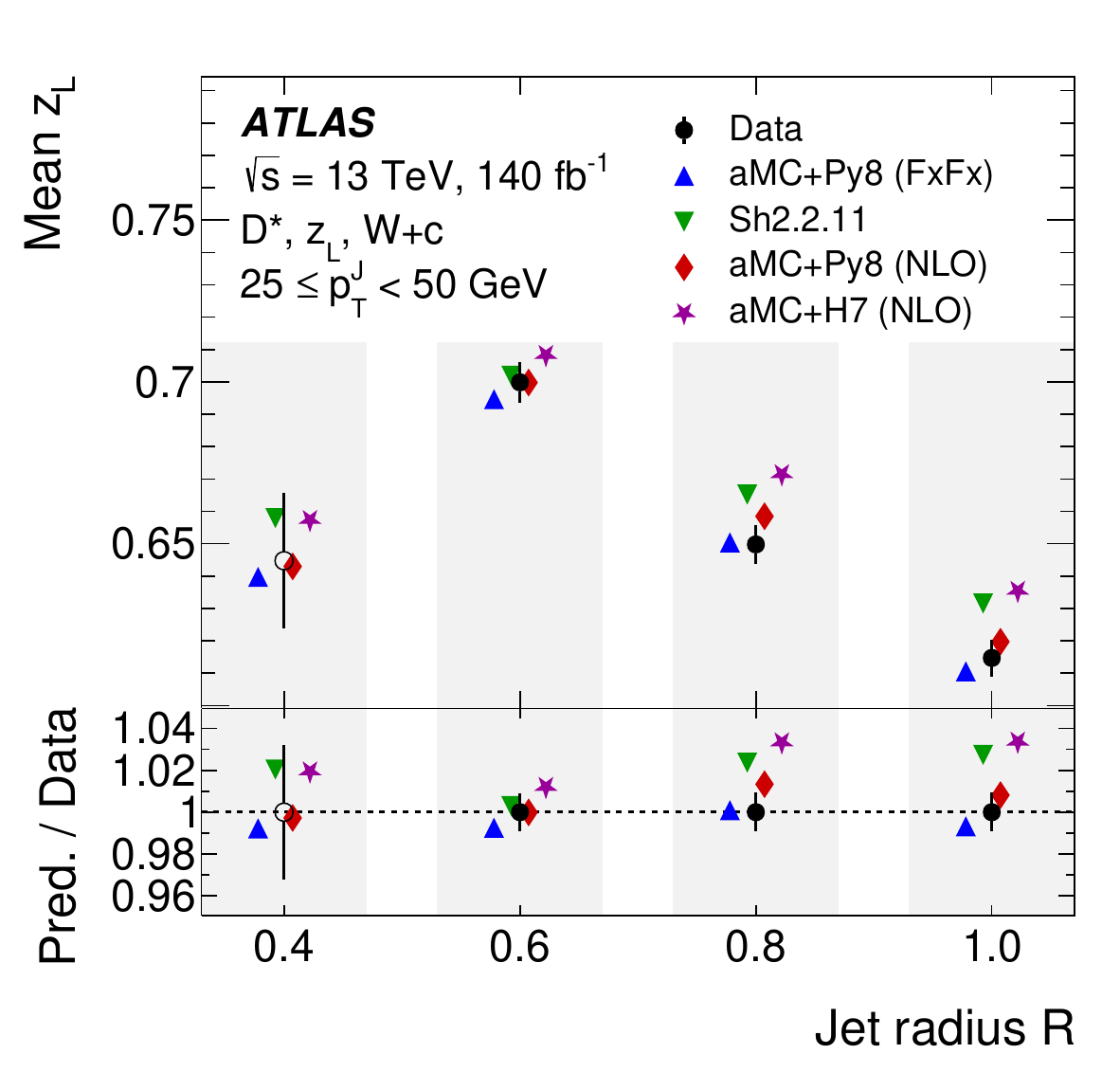}
\label{app:results:moments_mean_Dstar_0tag_zl_ptbin2}
}
\subfloat[]{
\includegraphics[width=0.32\textwidth]{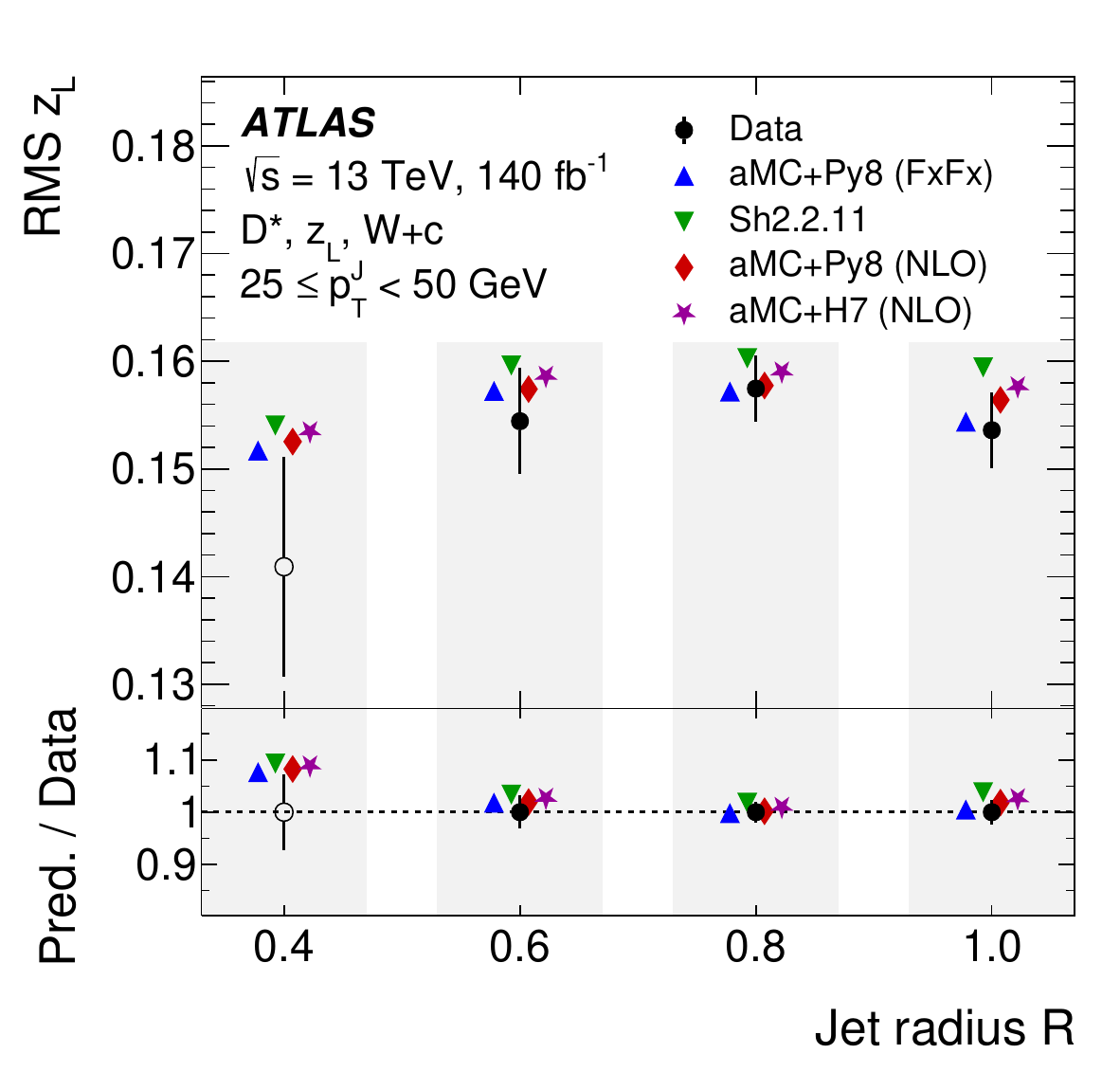}
}
\subfloat[]{
\includegraphics[width=0.32\textwidth]{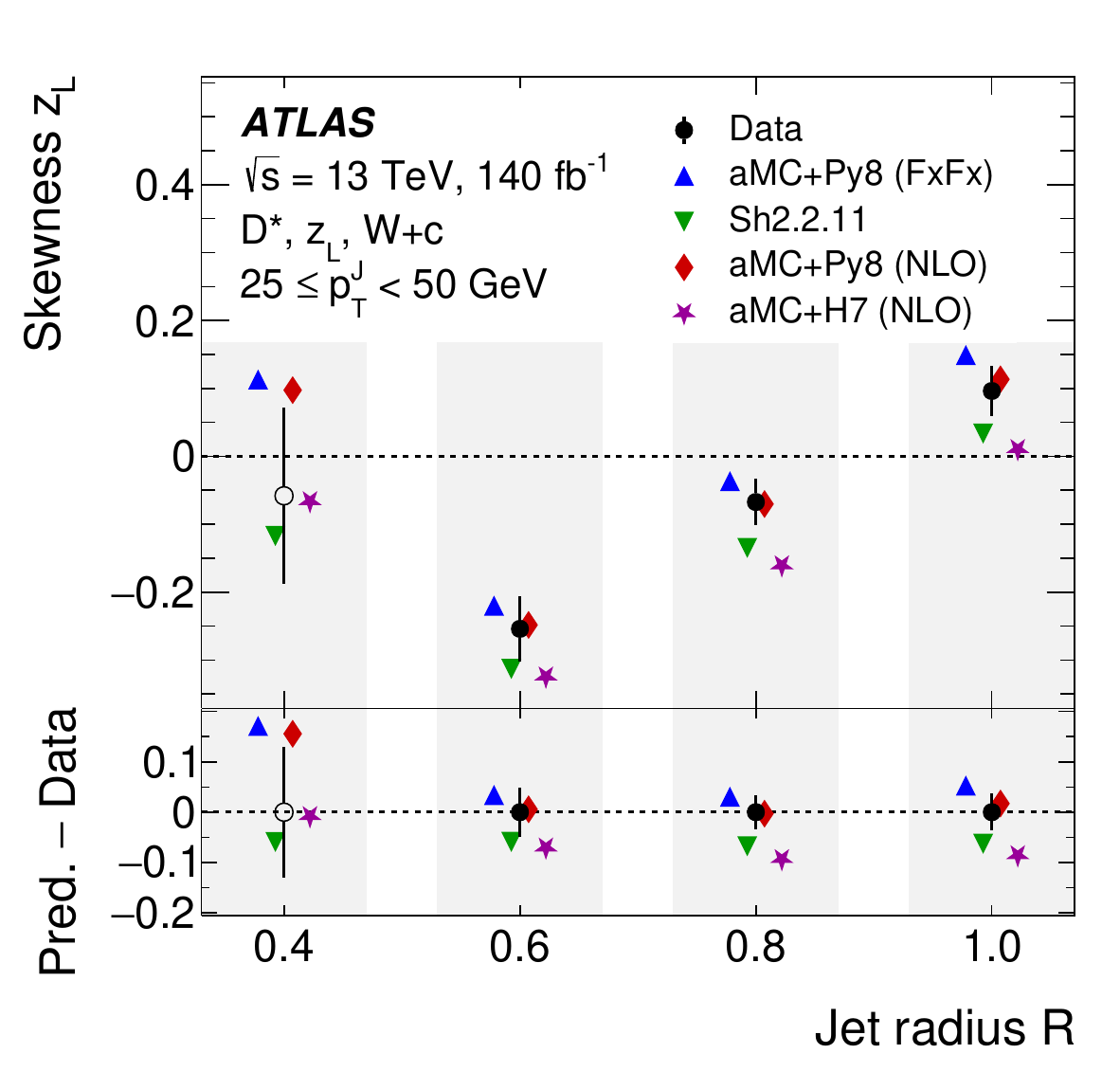}
\label{app:results:moments_skew_Dstar_0tag_zl_ptbin2}
}
\\
\subfloat[]{
\includegraphics[width=0.32\textwidth]{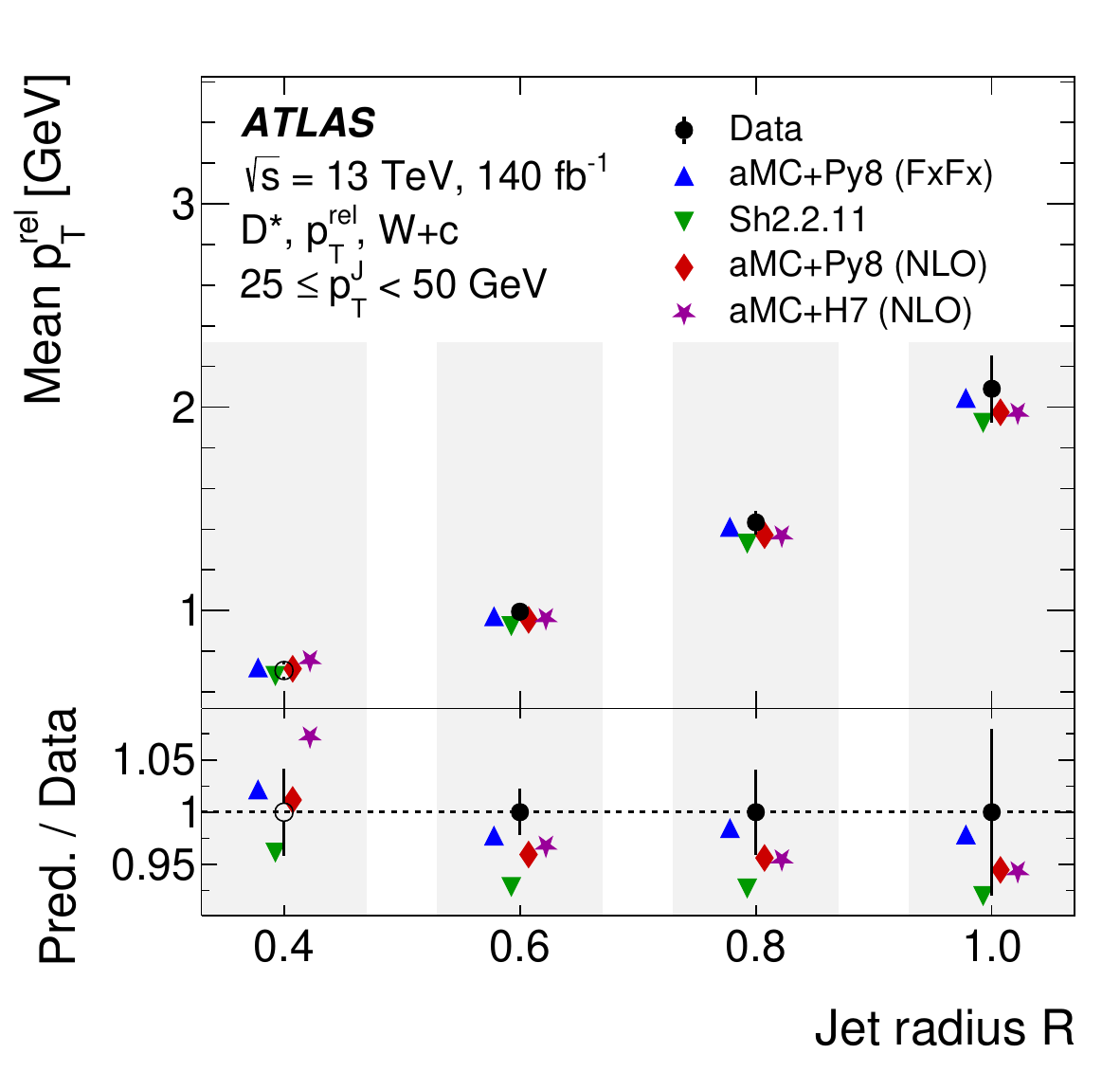}
\label{app:results:moments_mean_Dstar_0tag_ptRel_ptbin2}
}
\subfloat[]{
\includegraphics[width=0.32\textwidth]{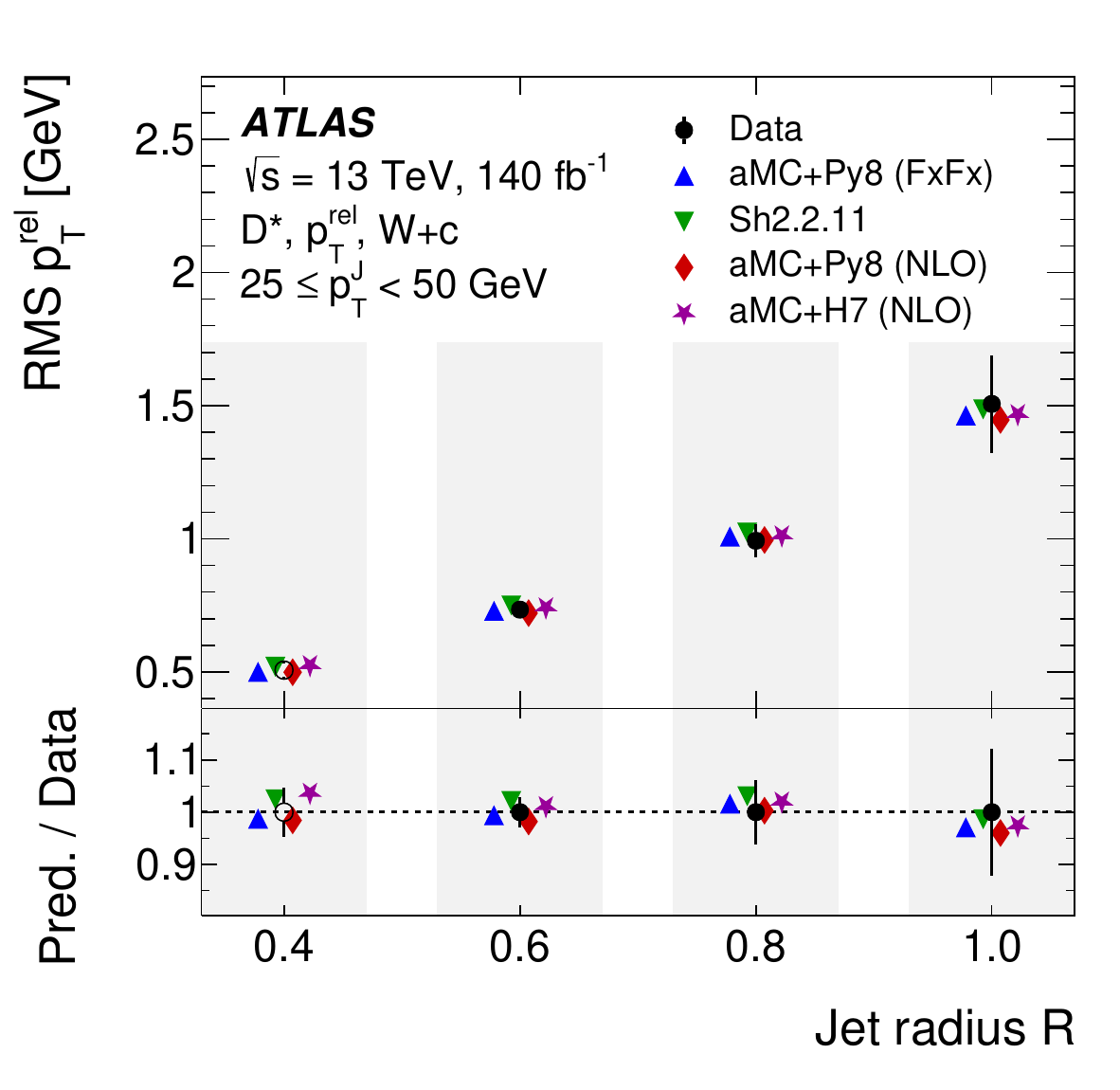}
}
\subfloat[]{
\includegraphics[width=0.32\textwidth]{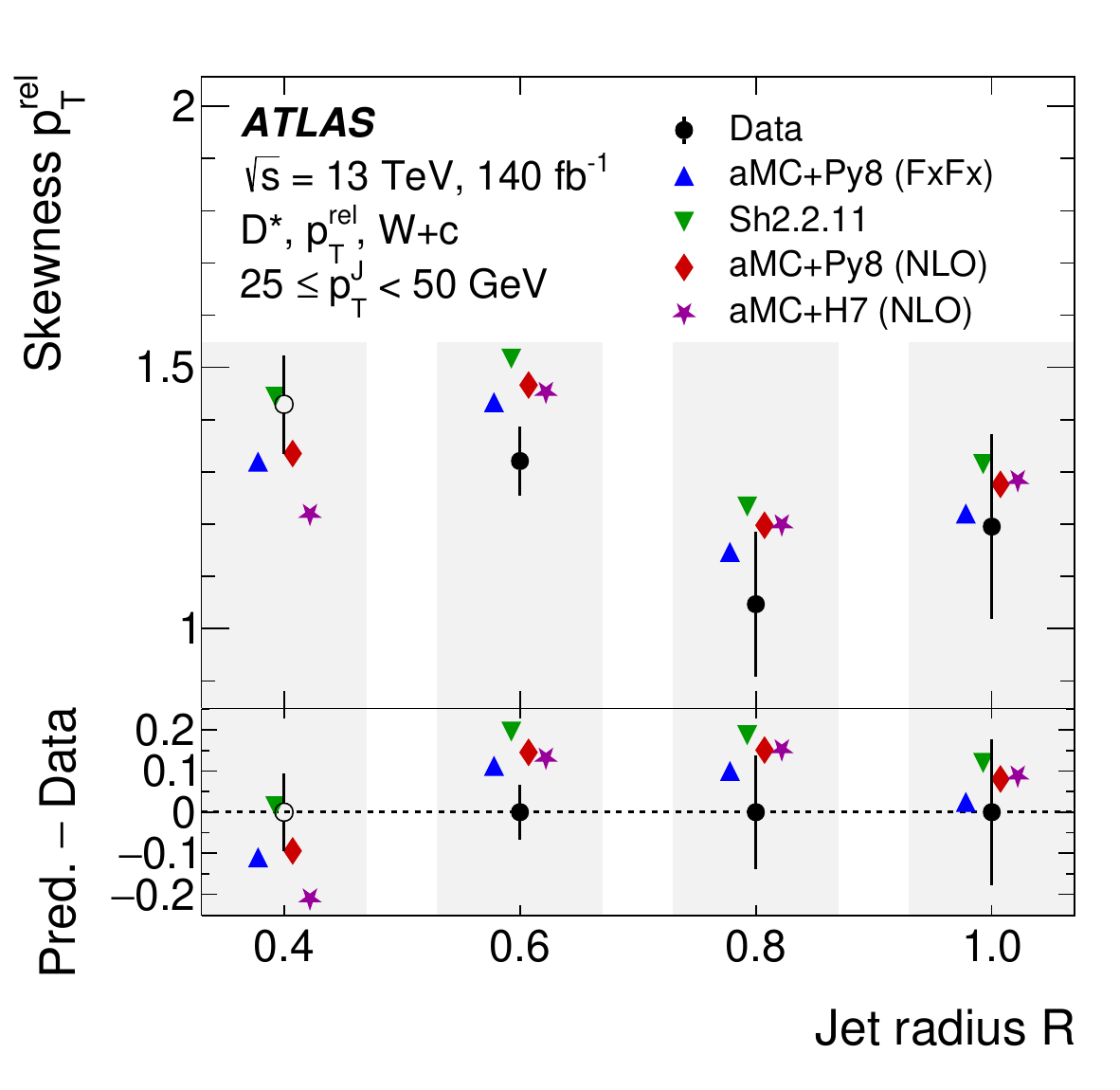}
\label{app:results:moments_skew_Dstar_0tag_ptRel_ptbin2}
}
\\
\caption{
Mean (left), RMS (centre), and skewness (right)  of the fragmentation observables measured using  the \DstarPlus channel and \ptJ interval  $25 \le \ptJ<50$~\GeV as a function of jet radius $R$ for the \Wplusc process for \zt (\protect\subref{app:results:moments_mean_Dstar_0tag_zt_ptbin2}--\protect\subref{app:results:moments_skew_Dstar_0tag_zt_ptbin2}),
\zl (\protect\subref{app:results:moments_mean_Dstar_0tag_zl_ptbin2}--\protect\subref{app:results:moments_skew_Dstar_0tag_zl_ptbin2}),
and \ptRel (\protect\subref{app:results:moments_mean_Dstar_0tag_ptRel_ptbin2} -
\protect\subref{app:results:moments_skew_Dstar_0tag_ptRel_ptbin2}).
The data points include the total uncertainties propagated from the unfolding covariance matrix.
MC predictions are overlaid; the lower panel shows the ratio to data (mean, RMS) or the difference (skewness).
For visual clarity the prediction points are shifted horizontally around the data point; a grey band around each jet radius groups the data point and the predictions for that radius.
}
\label{app:results:moments_Dstar_0tag_bin2}
\end{figure}

\begin{figure}[tbph]
\centering
\subfloat[]{
\includegraphics[width=0.32\textwidth]{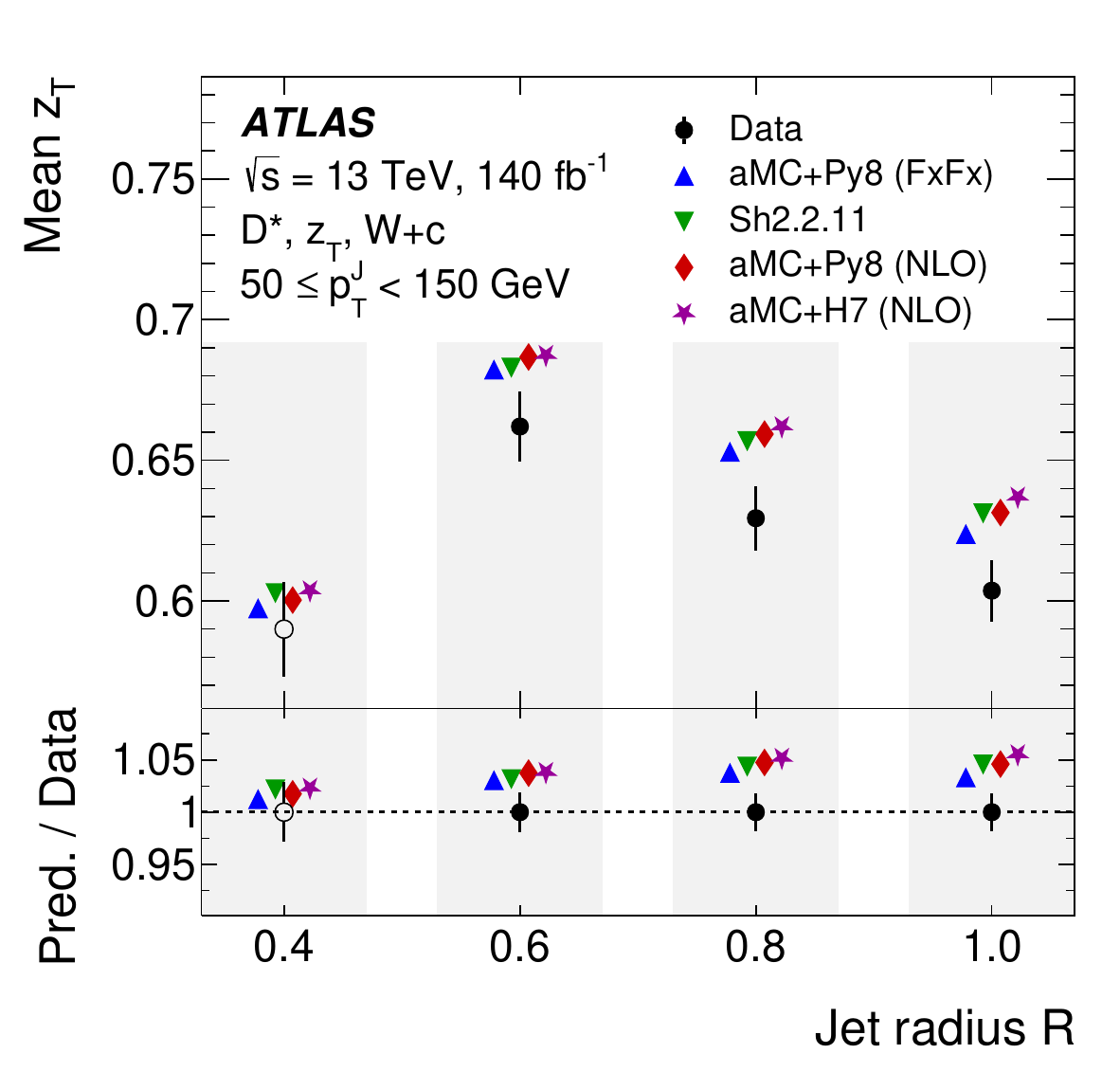}
\label{app:results:moments_mean_Dstar_0tag_zt_ptbin3}
}
\subfloat[]{
\includegraphics[width=0.32\textwidth]{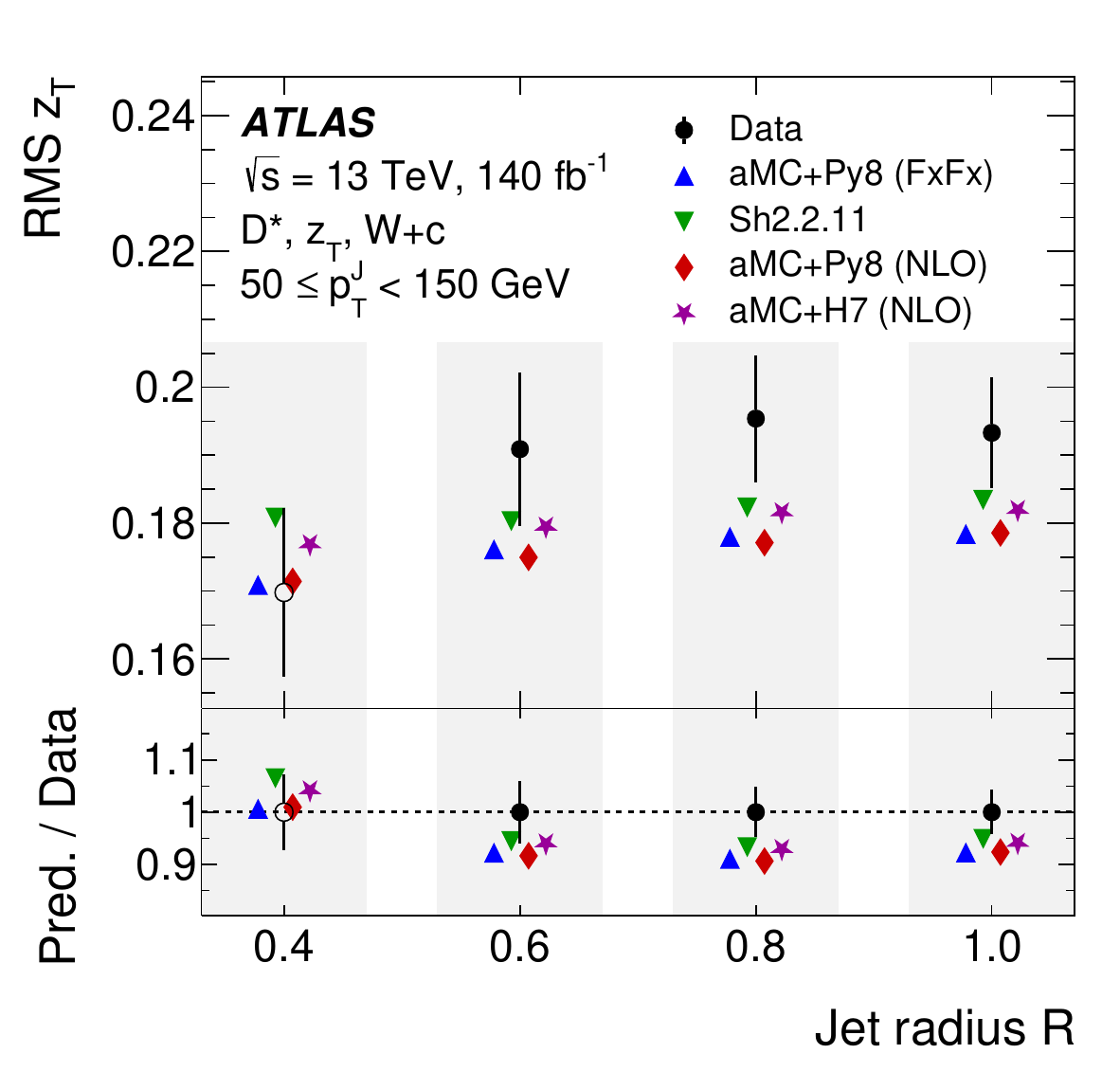}
}
\subfloat[]{
\includegraphics[width=0.32\textwidth]{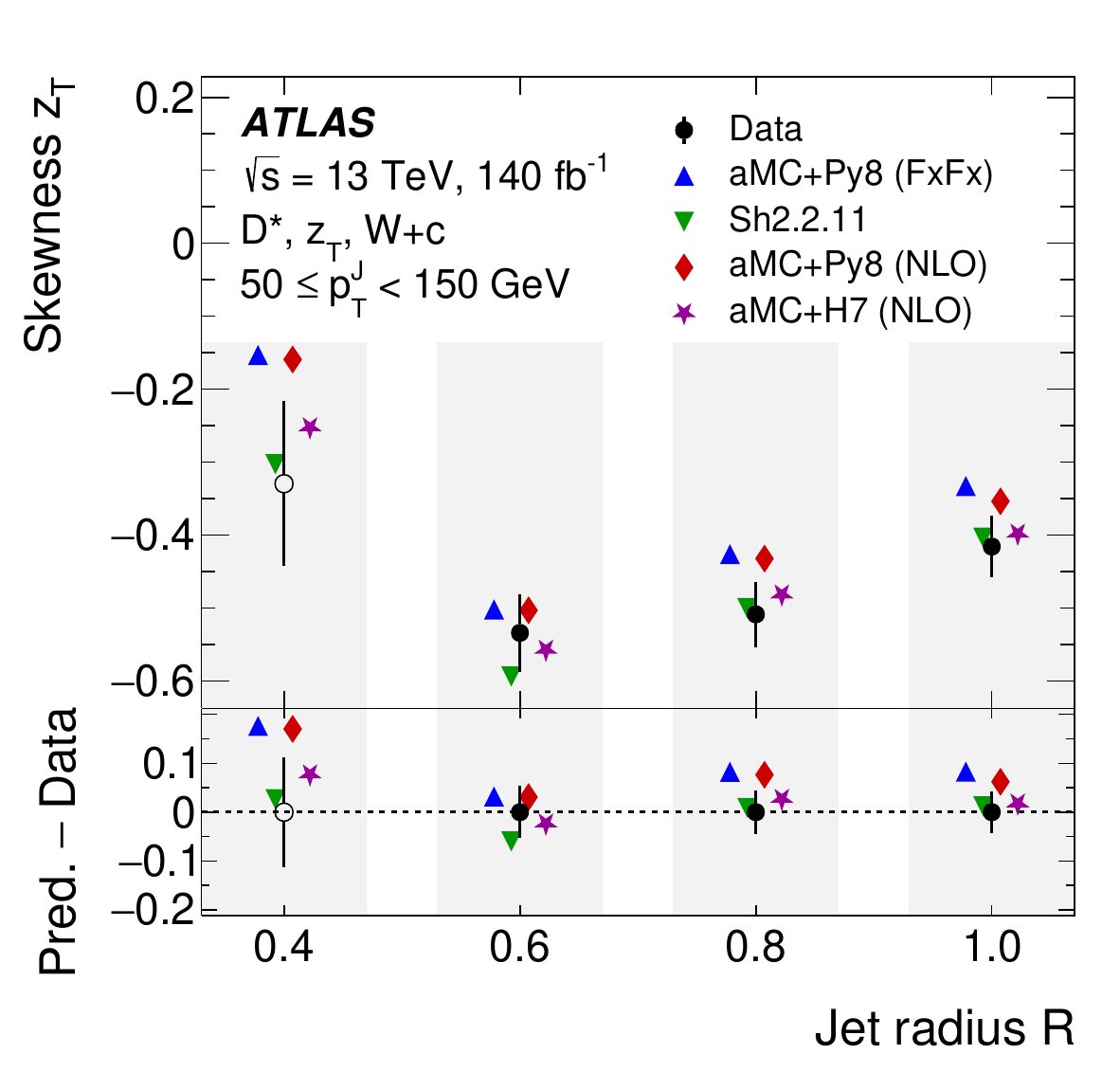}
\label{app:results:moments_skew_Dstar_0tag_zt_ptbin3}
}
\\
\subfloat[]{
\includegraphics[width=0.32\textwidth]{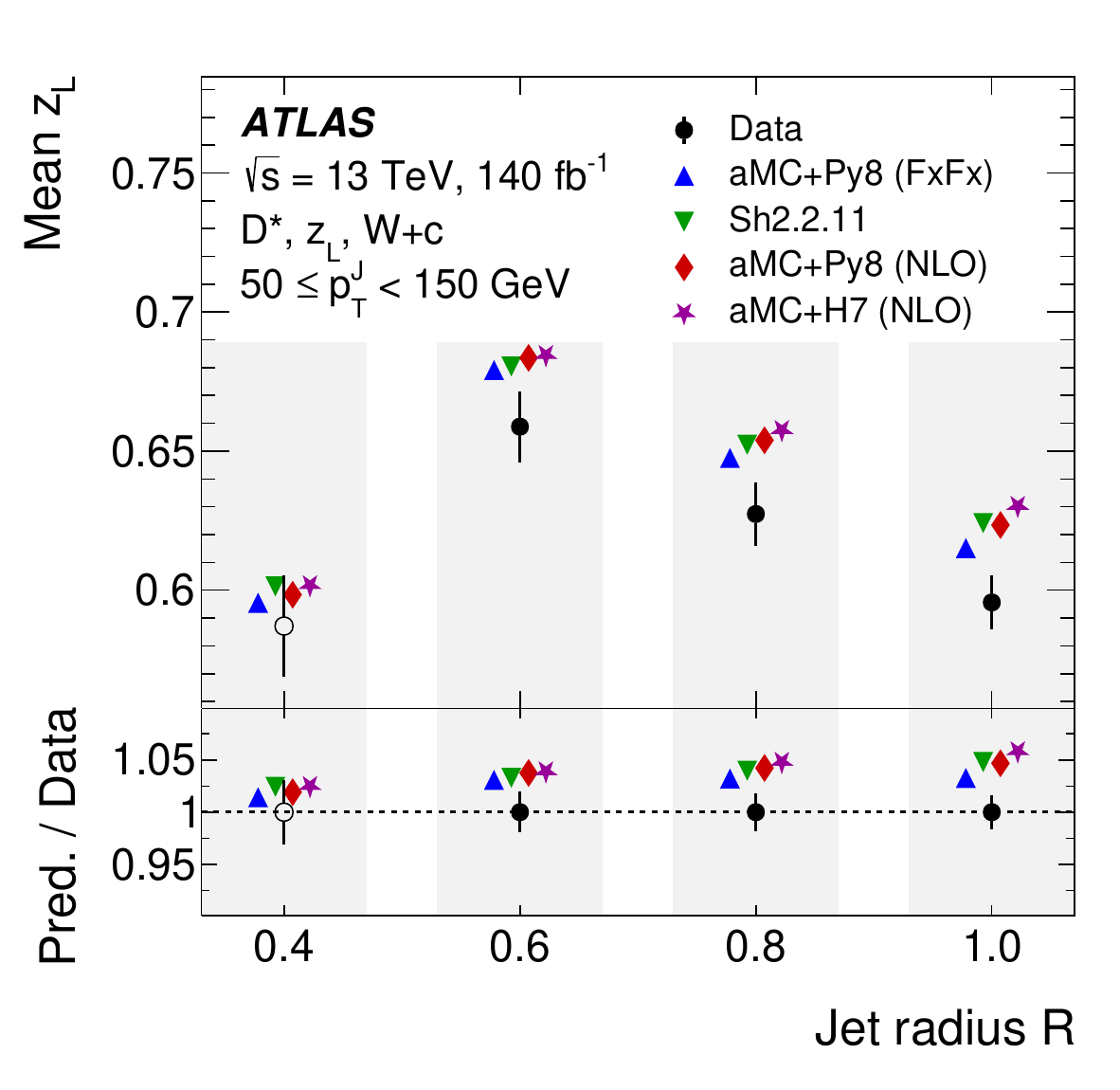}
\label{app:results:moments_mean_Dstar_0tag_zl_ptbin3}
}
\subfloat[]{
\includegraphics[width=0.32\textwidth]{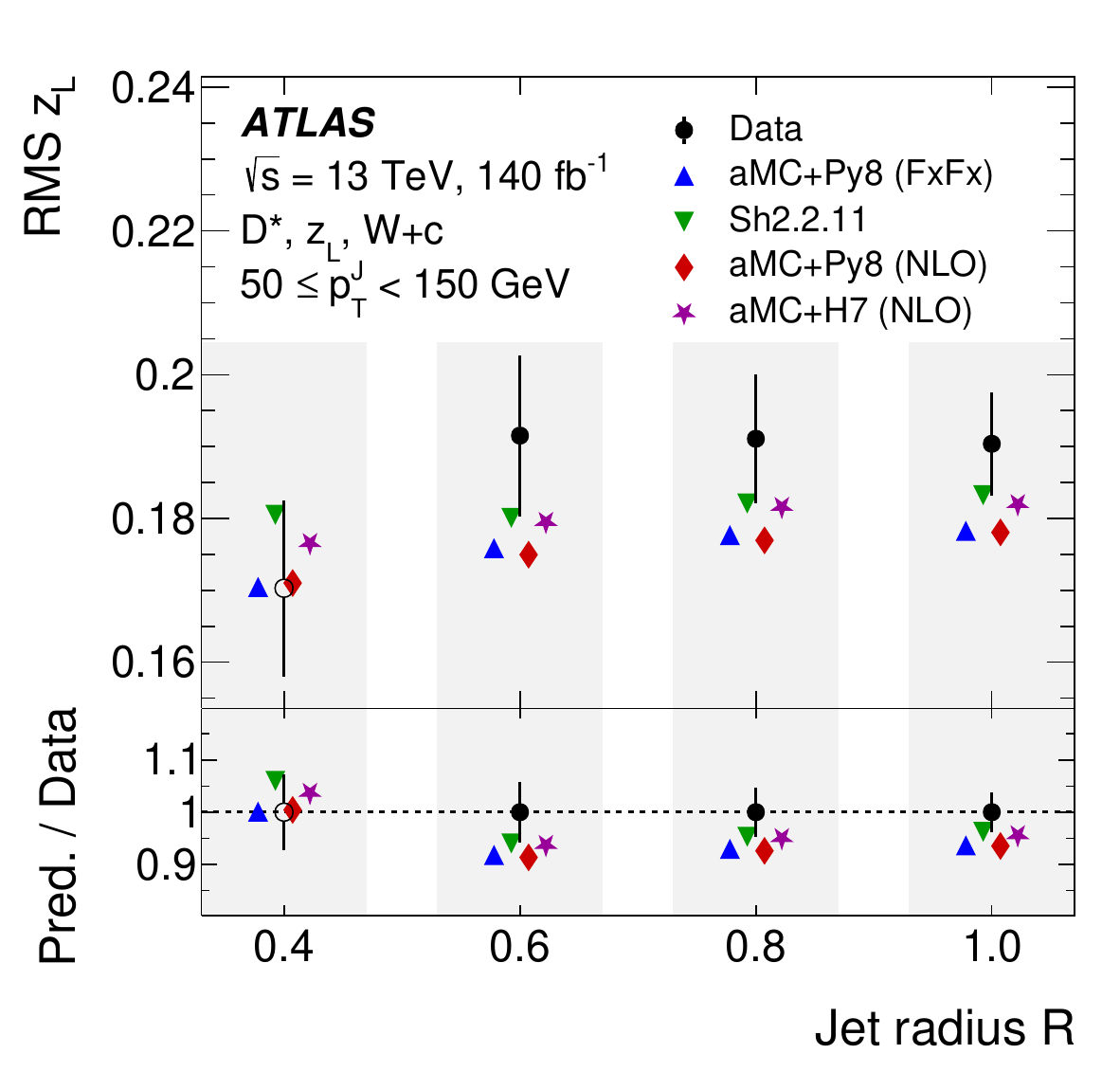}
}
\subfloat[]{
\includegraphics[width=0.32\textwidth]{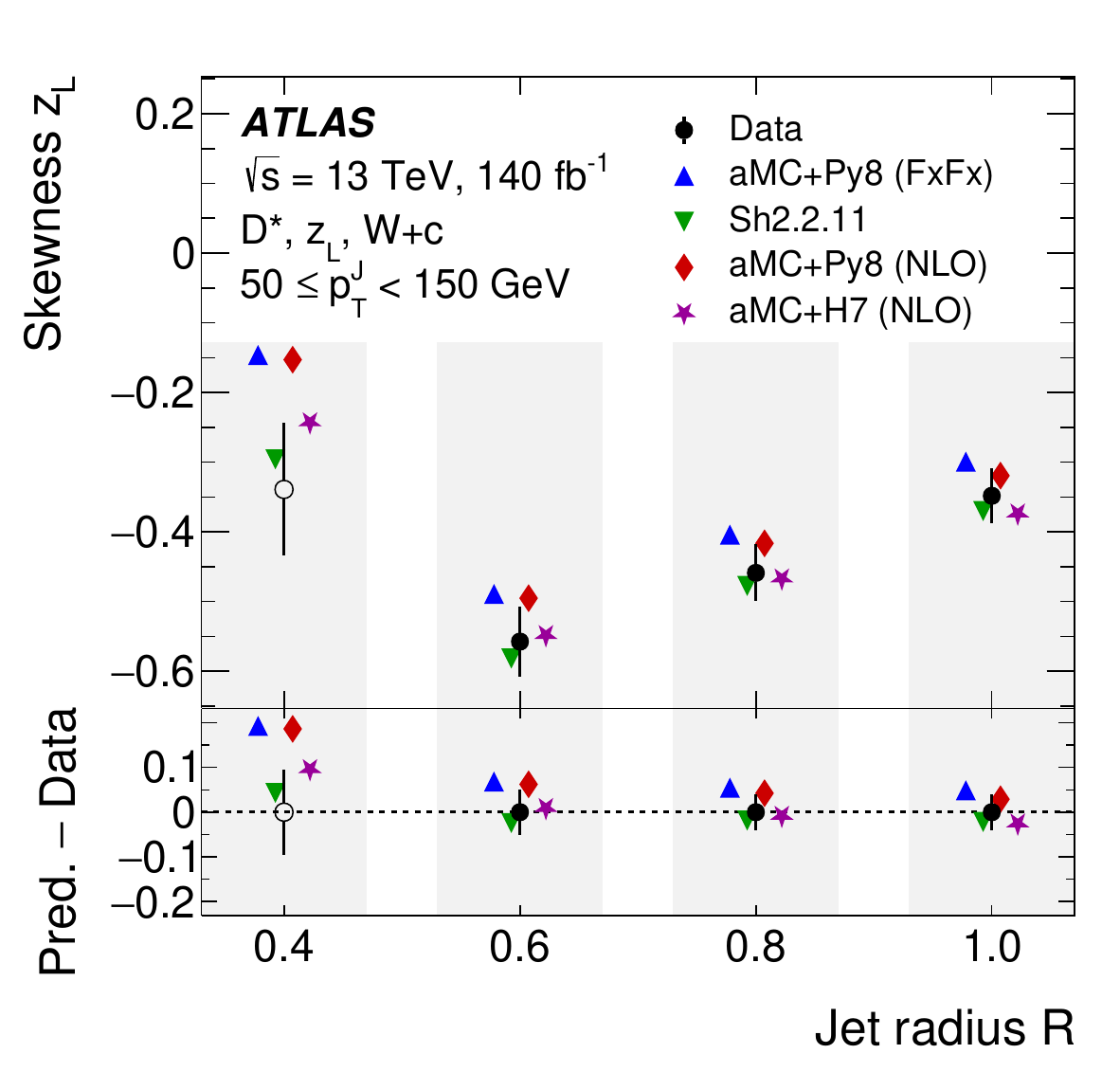}
\label{app:results:moments_skew_Dstar_0tag_zl_ptbin3}
}
\\
\subfloat[]{
\includegraphics[width=0.32\textwidth]{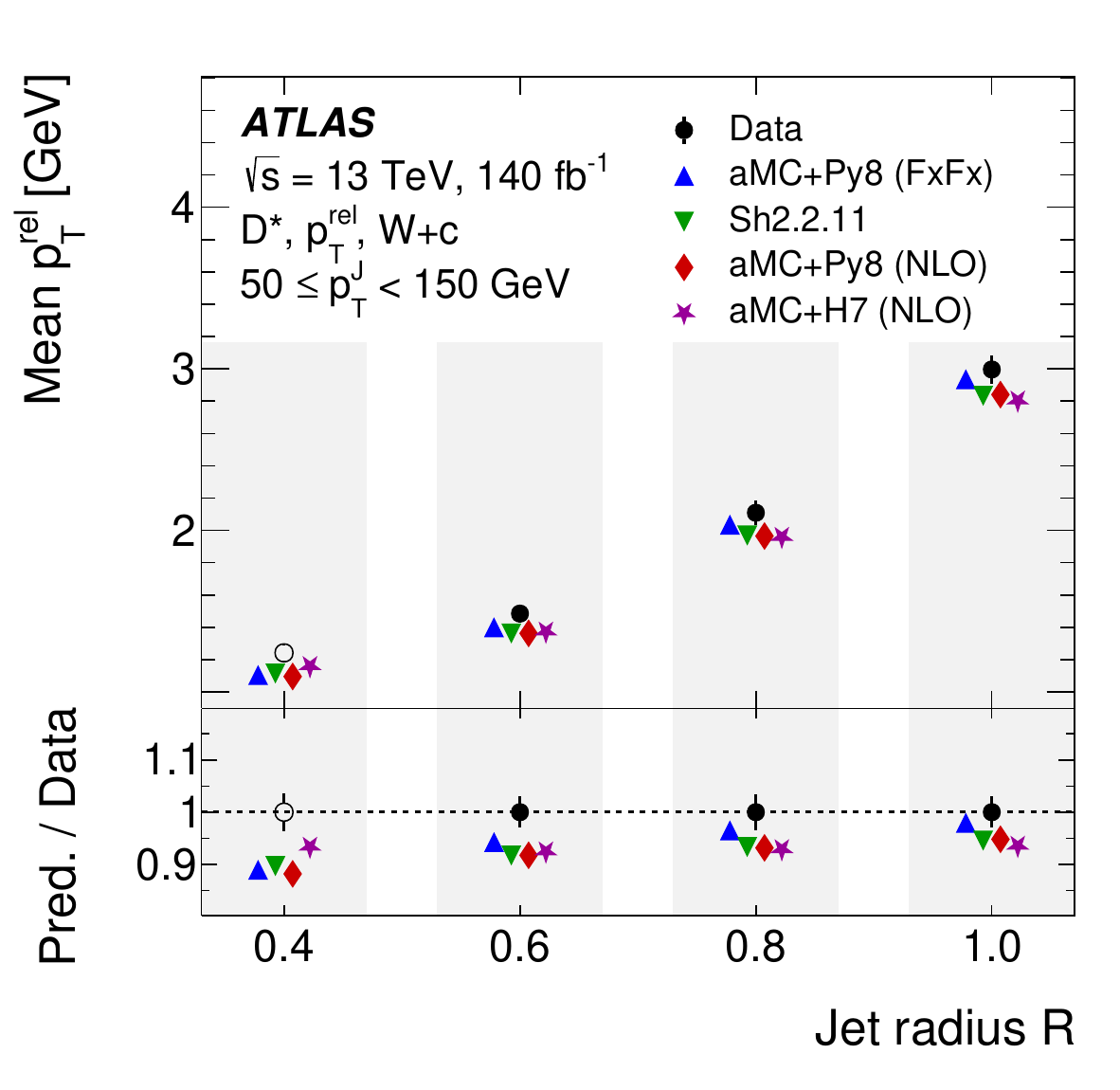}
\label{app:results:moments_mean_Dstar_0tag_ptRel_ptbin3}
}
\subfloat[]{
\includegraphics[width=0.32\textwidth]{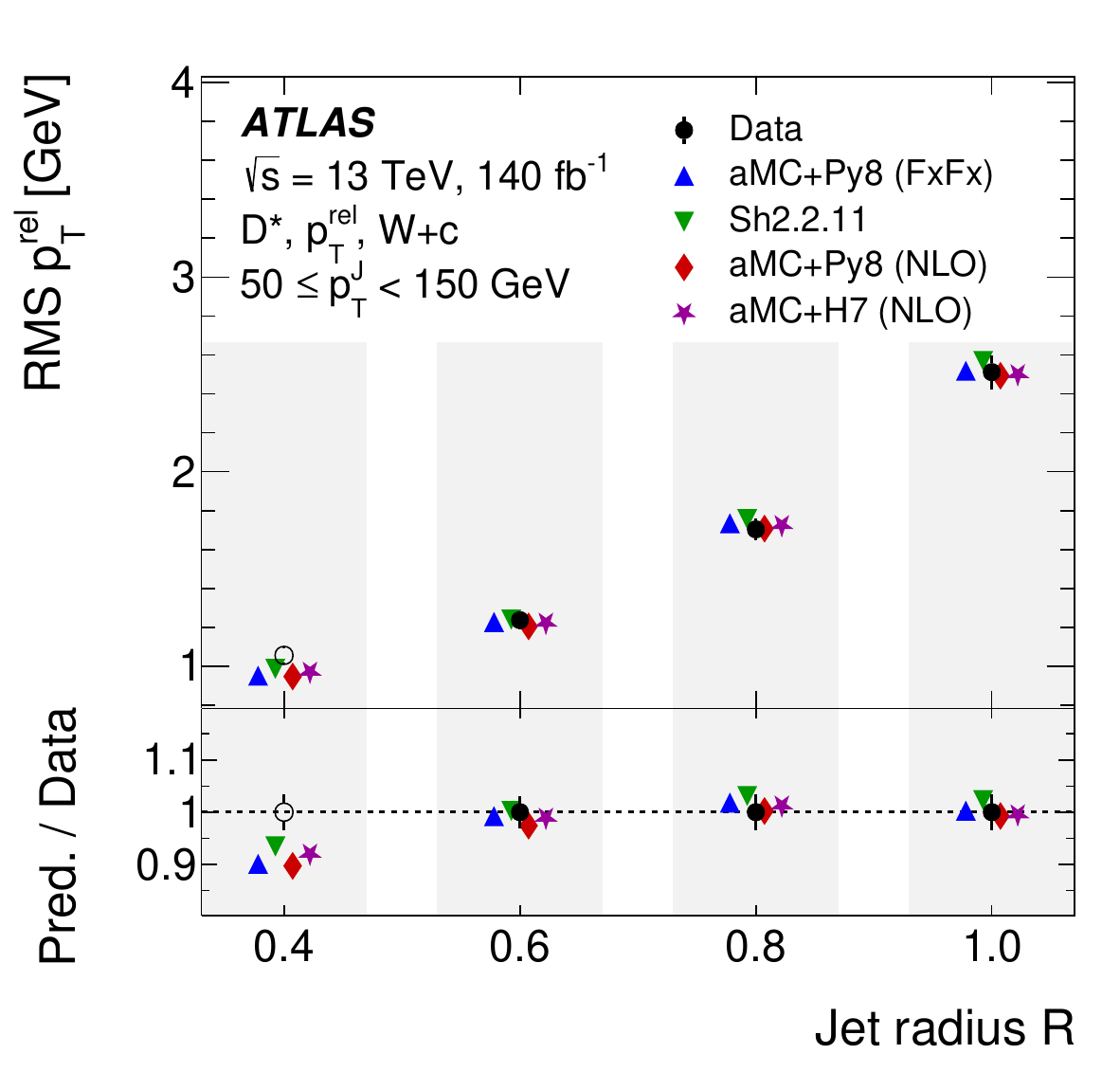}
}
\subfloat[]{
\includegraphics[width=0.32\textwidth]{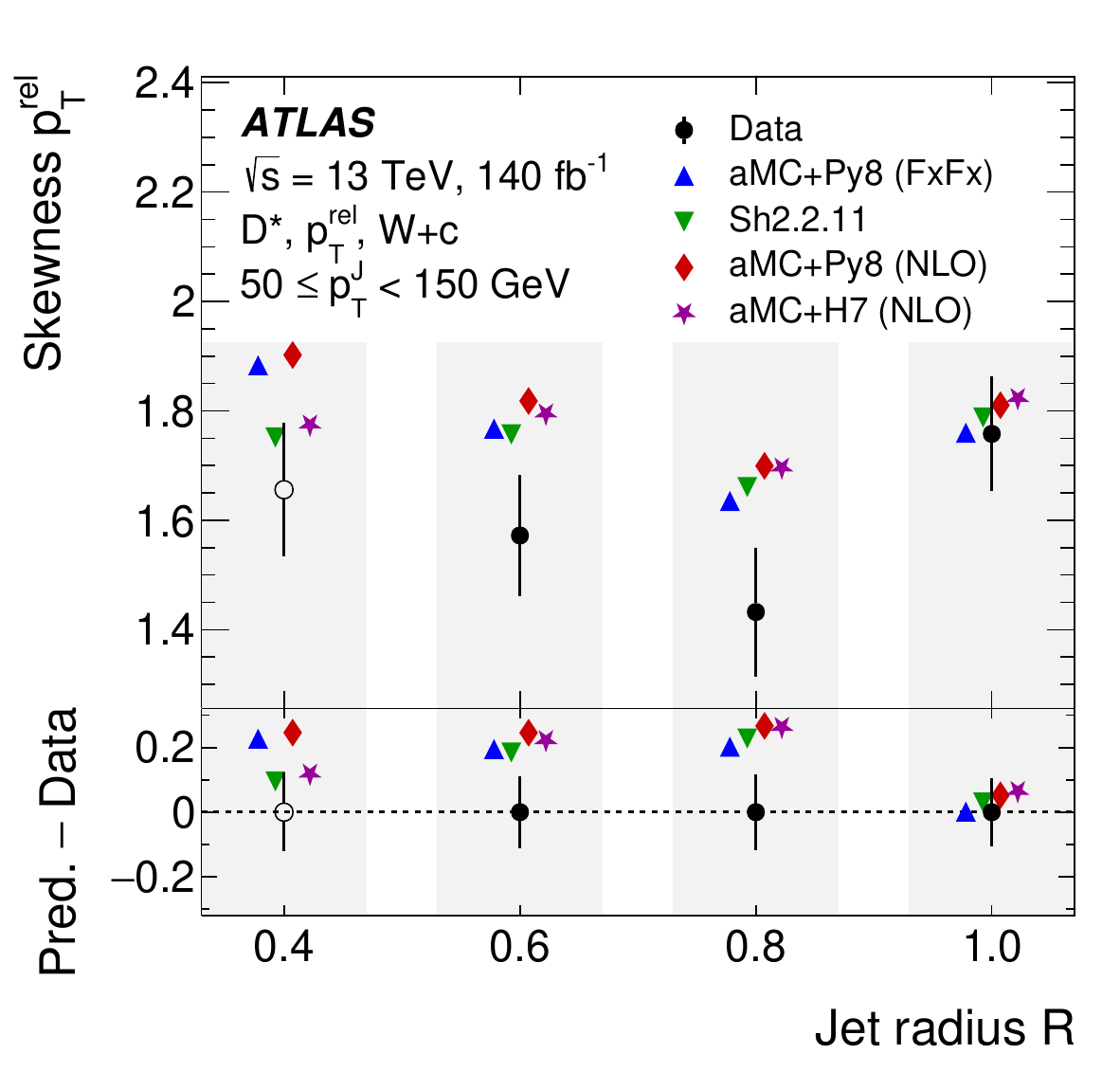}
\label{app:results:moments_skew_Dstar_0tag_ptRel_ptbin3}
}
\\
\caption{
Mean (left), RMS (centre), and skewness (right)  of the fragmentation observables measured using  the \DstarPlus channel and \ptJ interval  $50 \le \ptJ<150$~\GeV as a function of jet radius $R$ for the \Wplusc process for \zt (\protect\subref{app:results:moments_mean_Dstar_0tag_zt_ptbin3}--\protect\subref{app:results:moments_skew_Dstar_0tag_zt_ptbin3}),
\zl (\protect\subref{app:results:moments_mean_Dstar_0tag_zl_ptbin3}--\protect\subref{app:results:moments_skew_Dstar_0tag_zl_ptbin3}),
and \ptRel (\protect\subref{app:results:moments_mean_Dstar_0tag_ptRel_ptbin3} -
\protect\subref{app:results:moments_skew_Dstar_0tag_ptRel_ptbin3}).
The data points include the total uncertainties propagated from the unfolding covariance matrix.
MC predictions are overlaid; the lower panel shows the ratio to data (mean, RMS) or the difference (skewness).
For visual clarity the prediction points are shifted horizontally around the data point; a grey band around each jet radius groups the data point and the predictions for that radius.
}
\label{app:results:moments_Dstar_0tag_bin3}
\end{figure}

\begin{figure}[tbph]
\centering
\subfloat[]{
\includegraphics[width=0.32\textwidth]{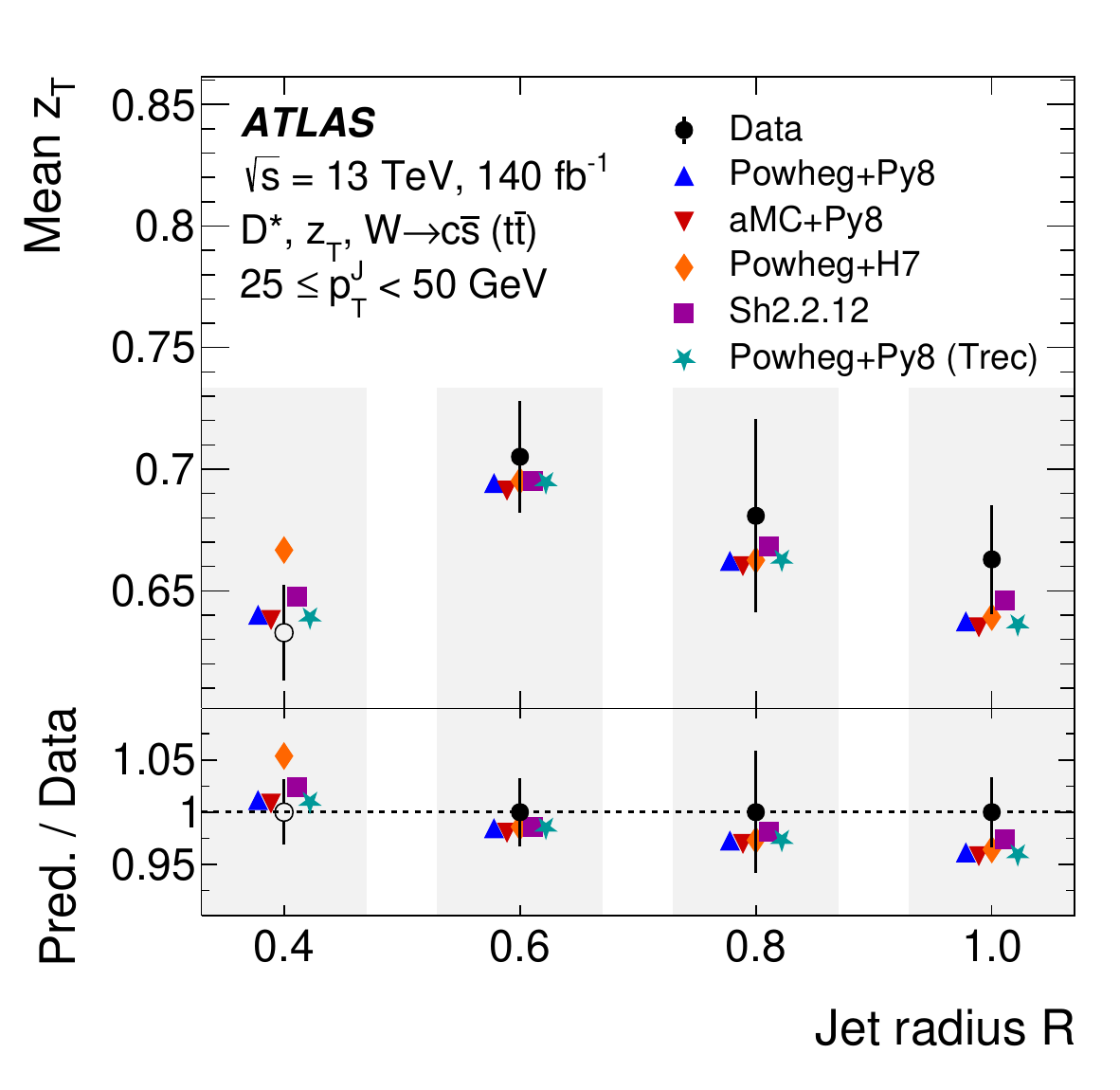}
\label{app:results:moments_mean_Dstar_2tag_zt_ptbin2}
}
\subfloat[]{
\includegraphics[width=0.32\textwidth]{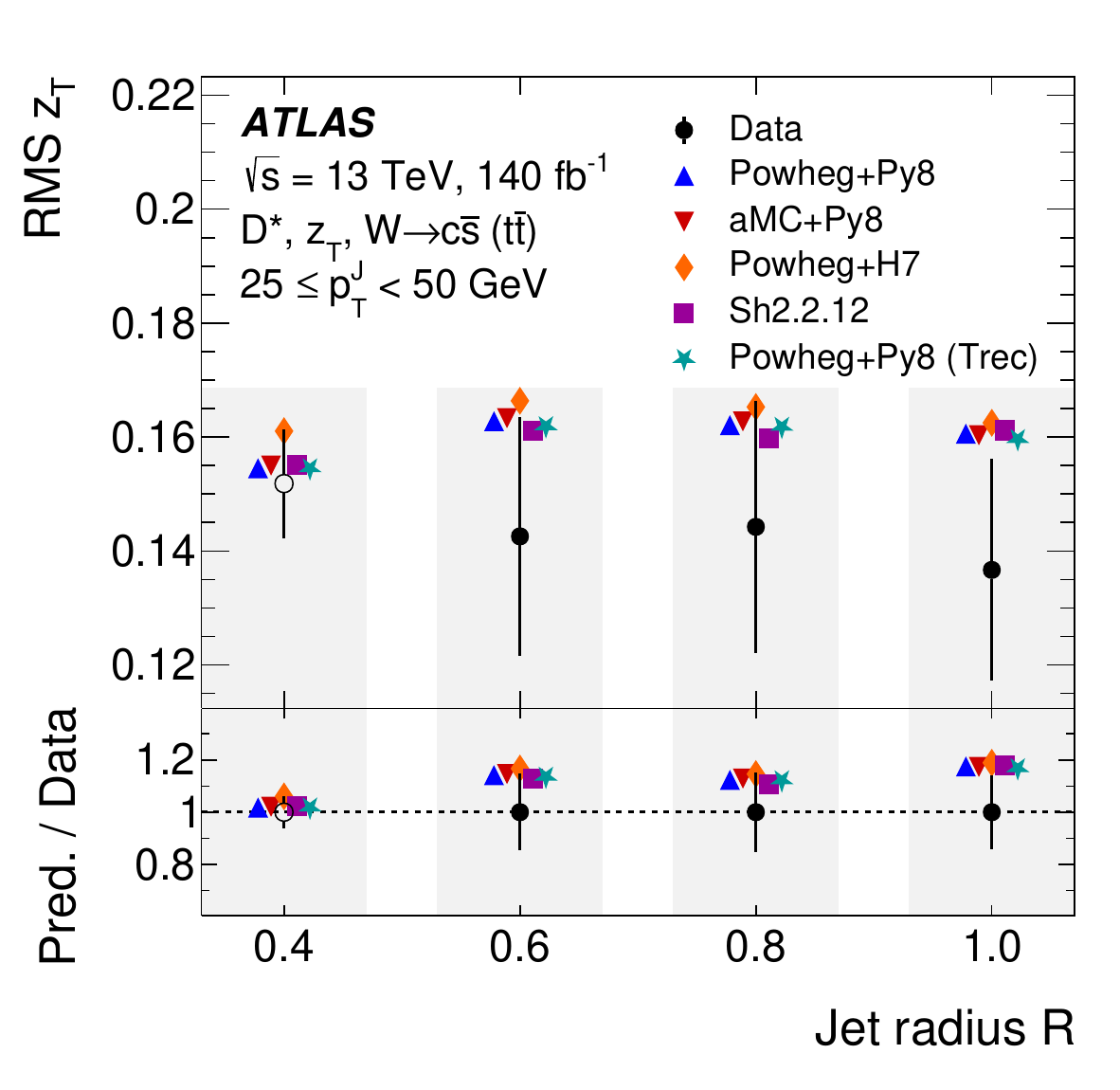}
}
\subfloat[]{
\includegraphics[width=0.32\textwidth]{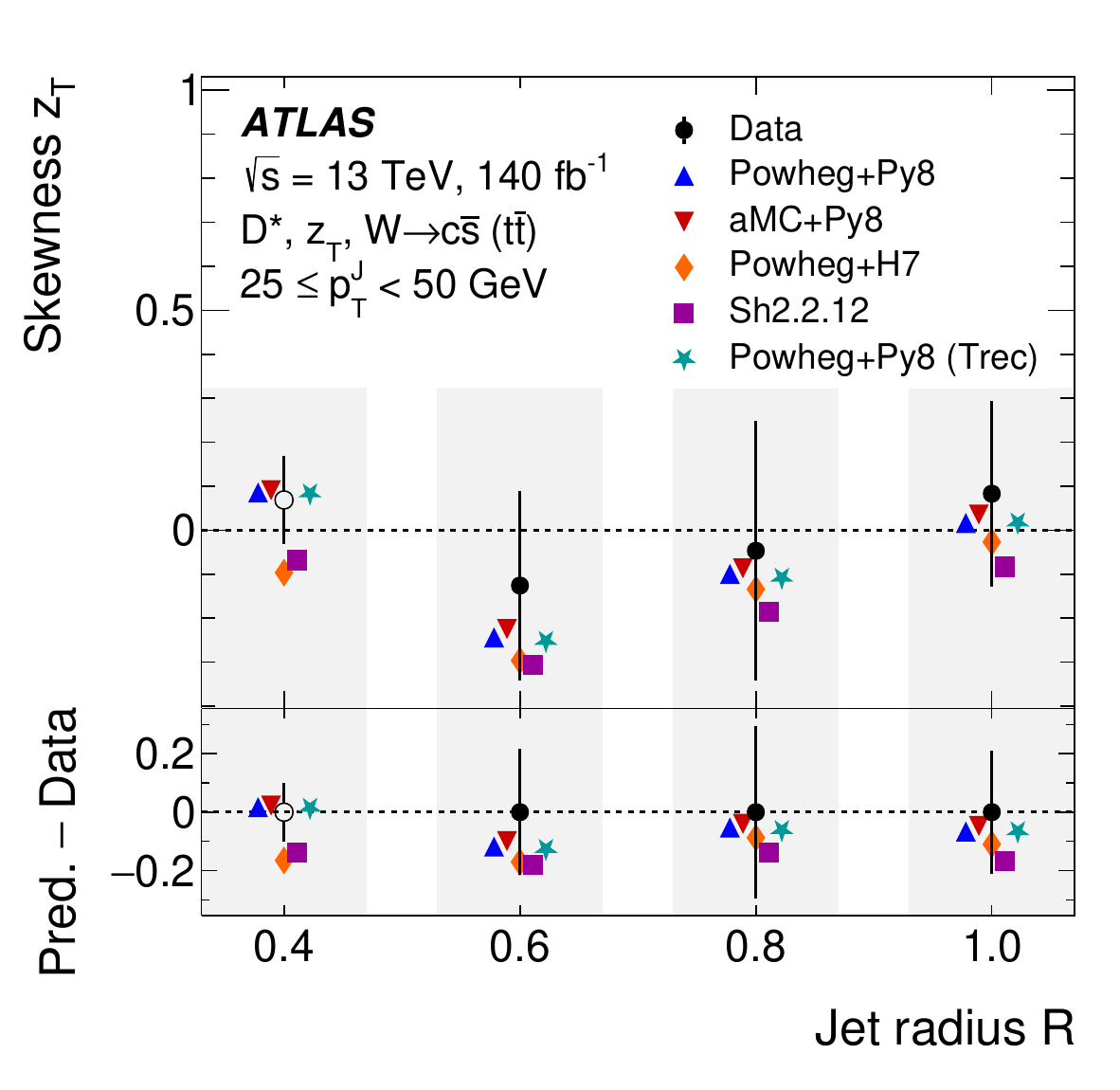}
\label{app:results:moments_skew_Dstar_2tag_zt_ptbin2}
}
\\
\subfloat[]{
\includegraphics[width=0.32\textwidth]{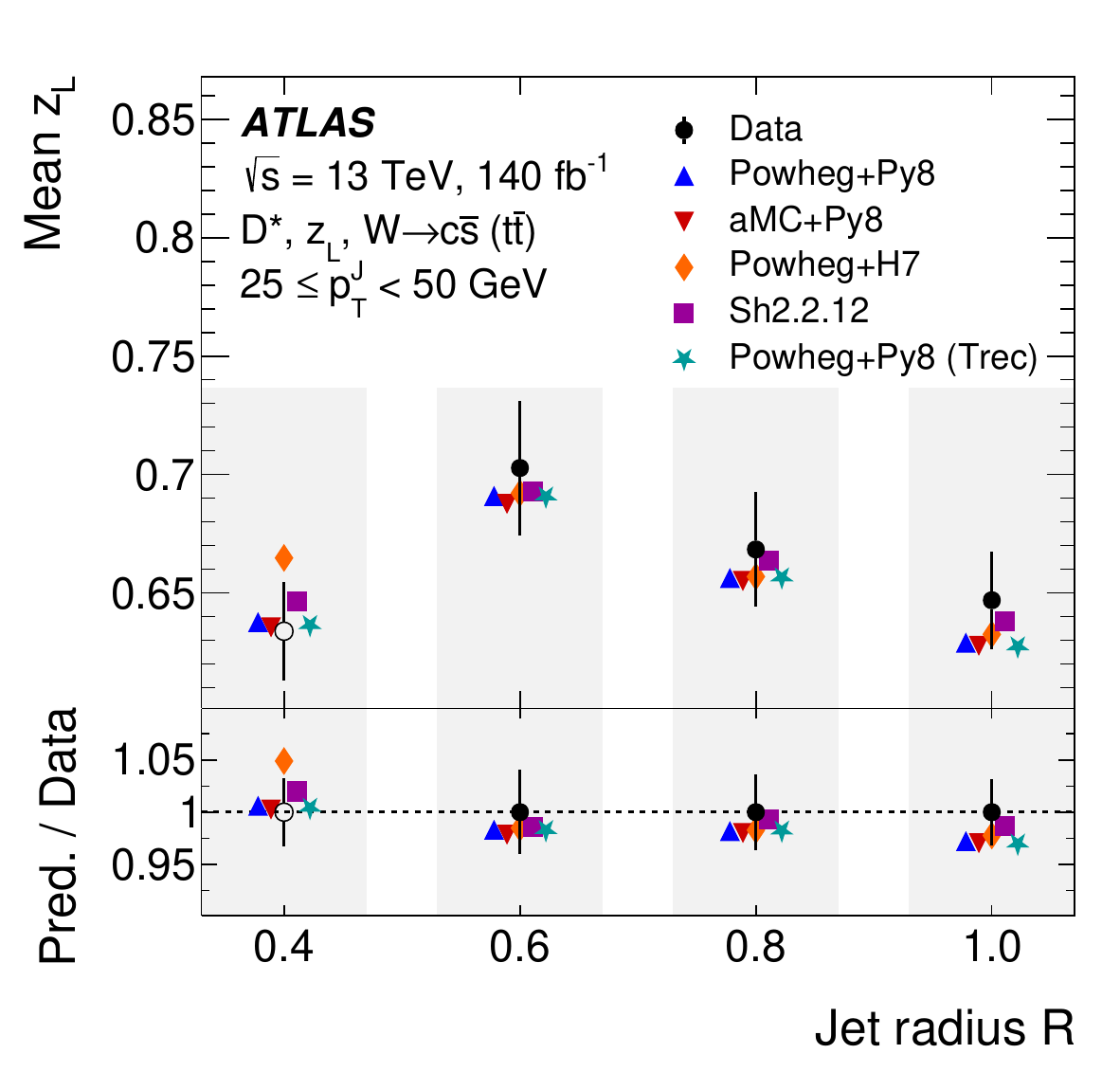}
\label{app:results:moments_mean_Dstar_2tag_zl_ptbin2}
}
\subfloat[]{
\includegraphics[width=0.32\textwidth]{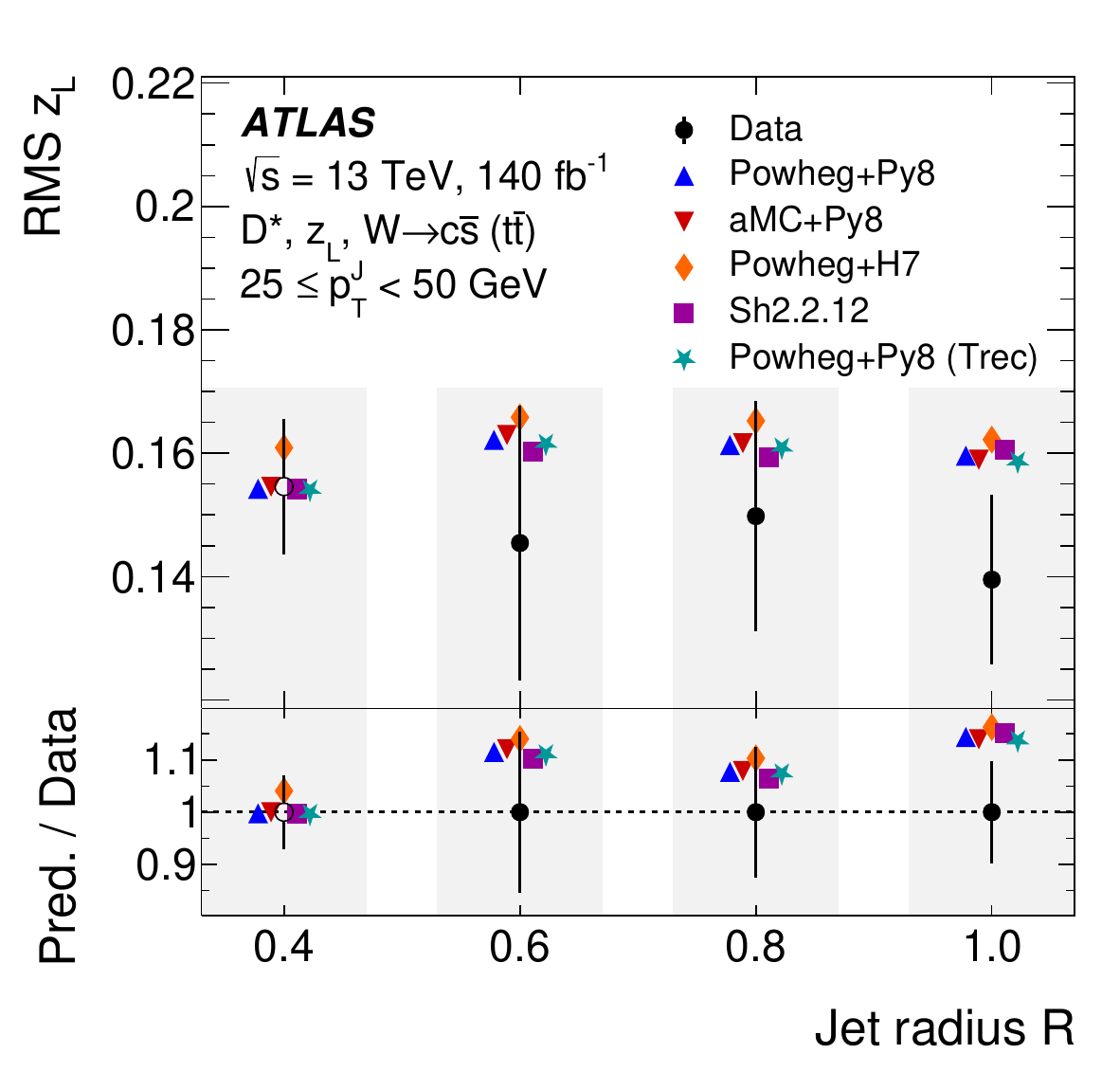}
}
\subfloat[]{
\includegraphics[width=0.32\textwidth]{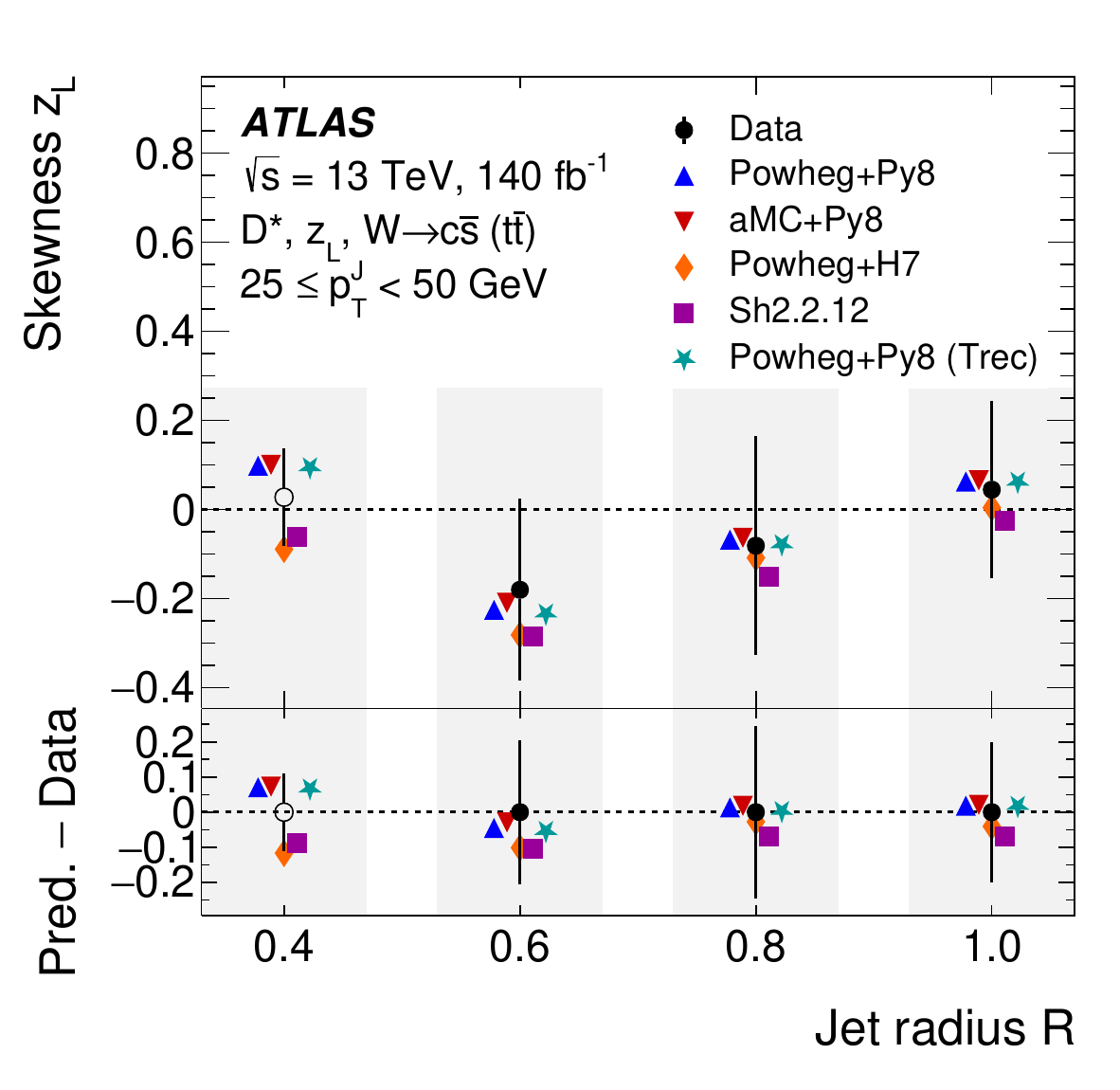}
\label{app:results:moments_skew_Dstar_2tag_zl_ptbin2}
}
\\
\subfloat[]{
\includegraphics[width=0.32\textwidth]{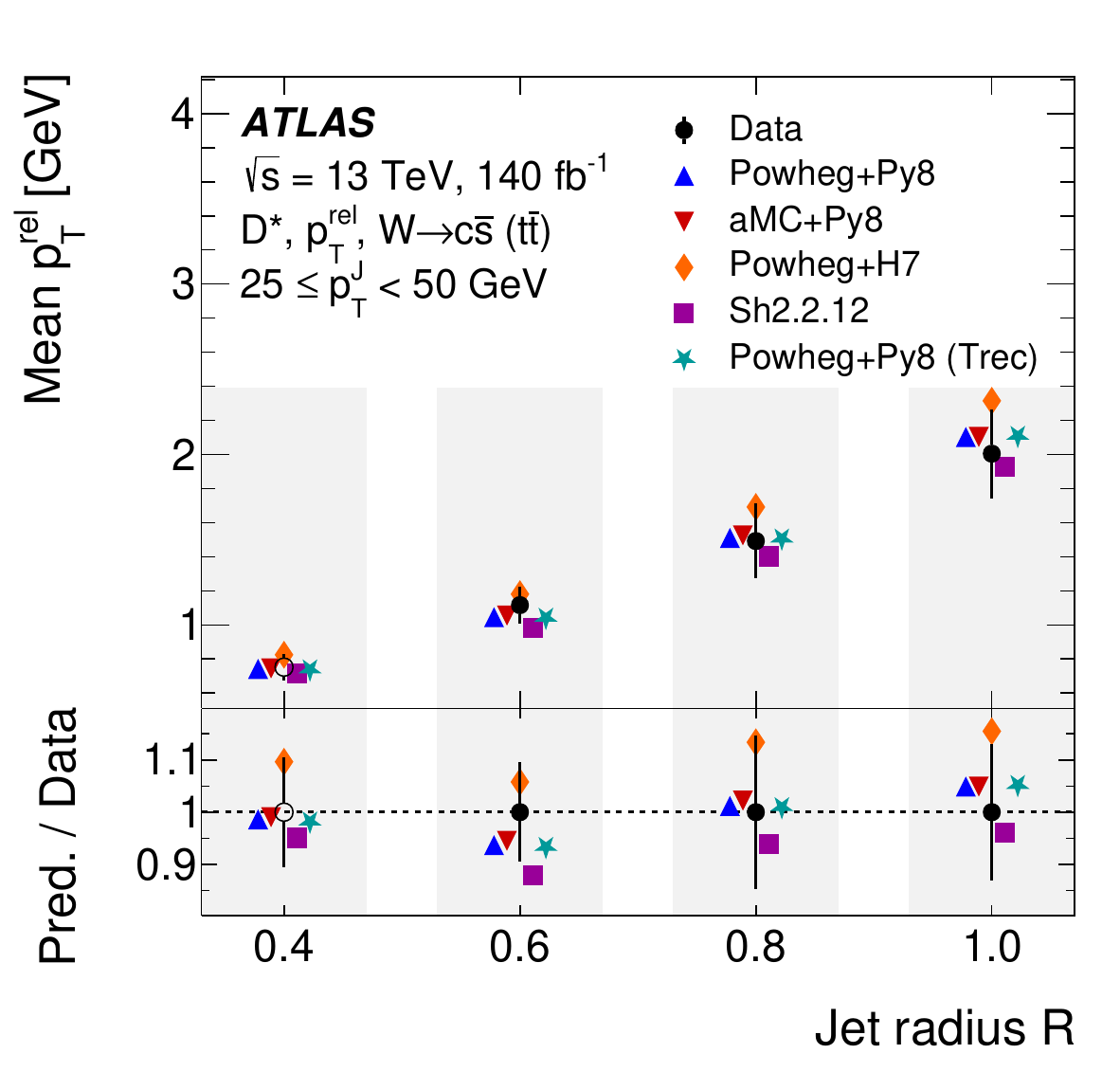}
\label{app:results:moments_mean_Dstar_2tag_ptRel_ptbin2}
}
\subfloat[]{
\includegraphics[width=0.32\textwidth]{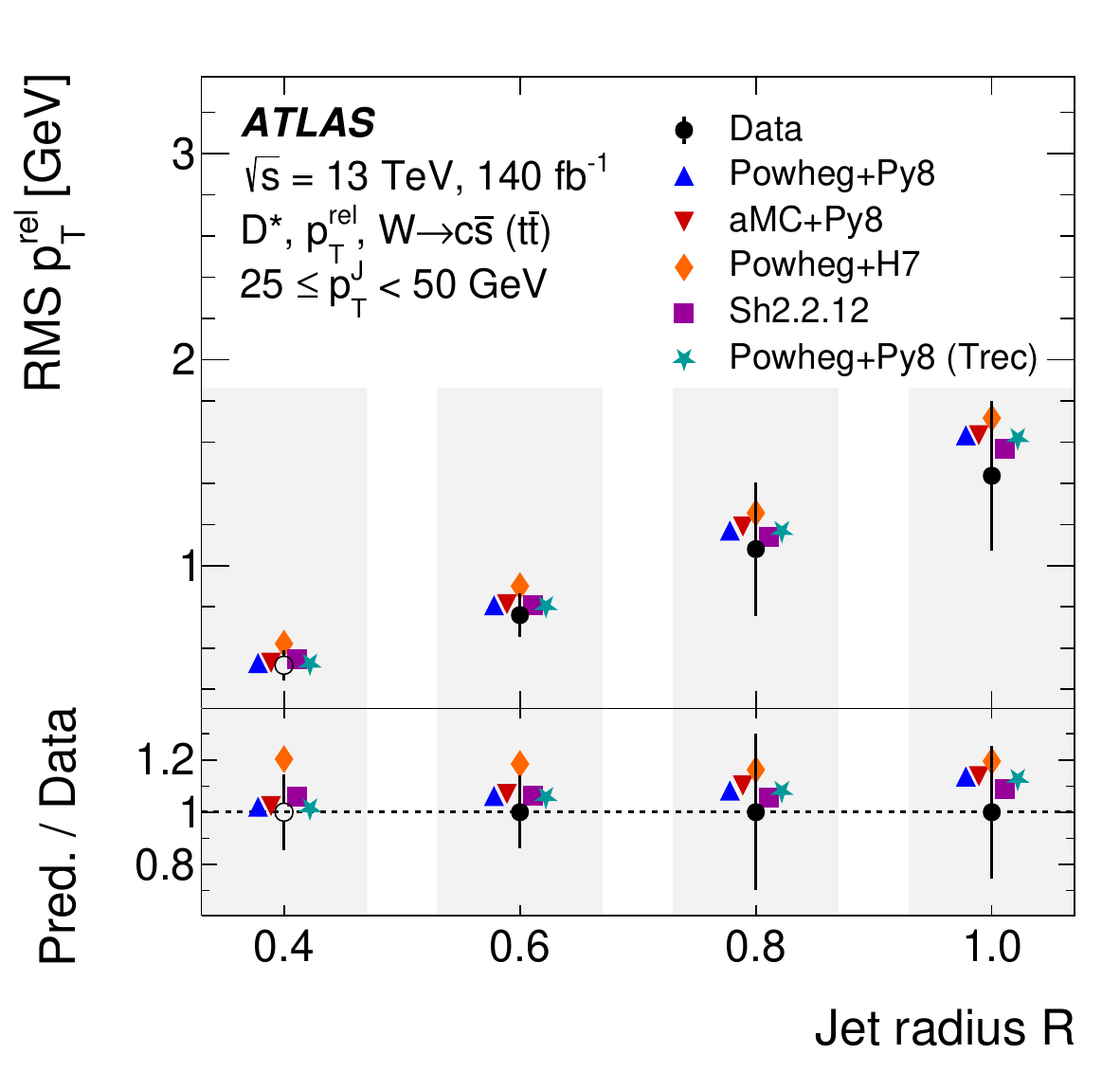}
}
\subfloat[]{
\includegraphics[width=0.32\textwidth]{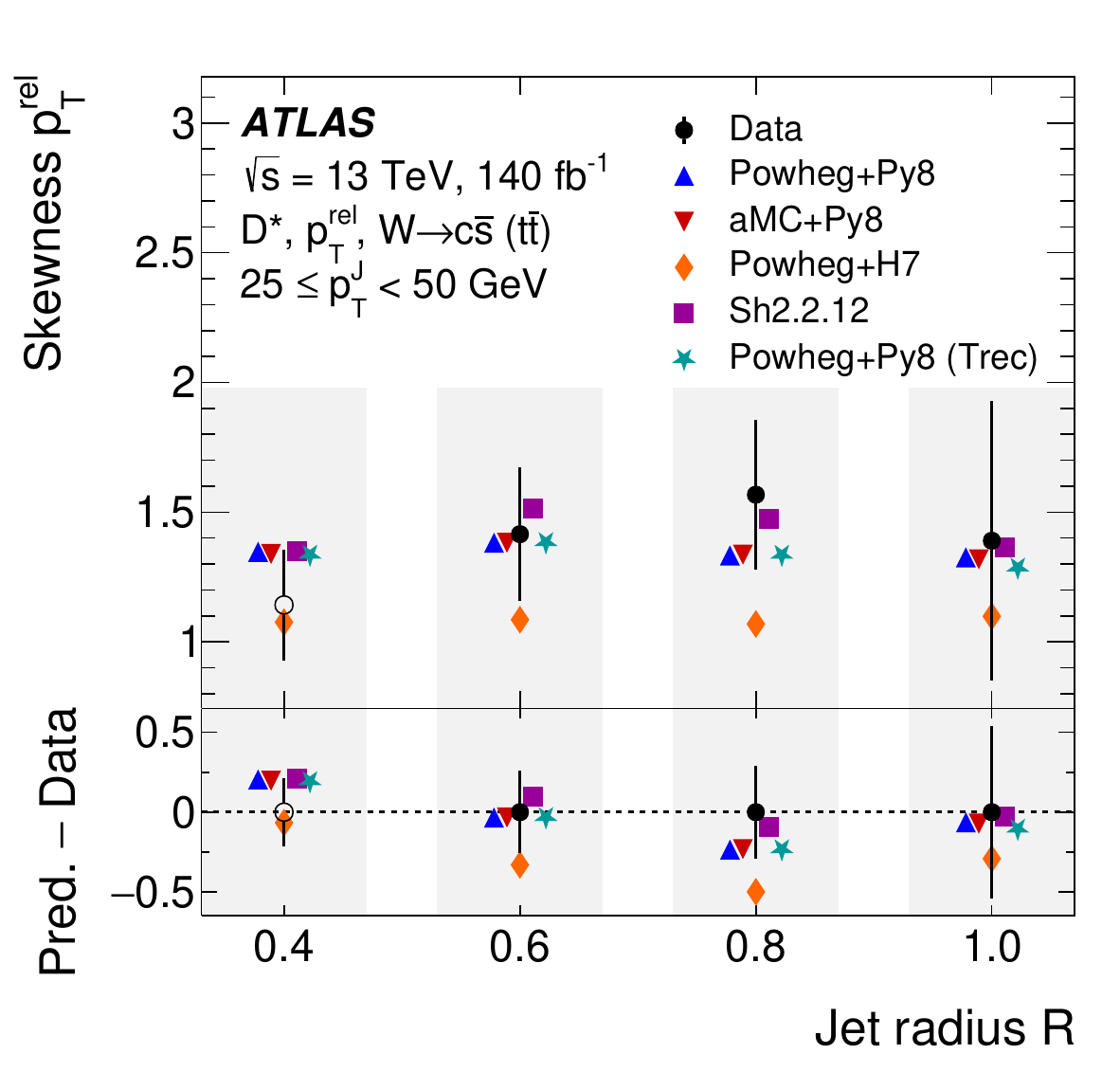}
\label{app:results:moments_skew_Dstar_2tag_ptRel_ptbin2}
}
\\
\caption{
Mean (left), RMS (centre), and skewness (right)  of the fragmentation observables measured using  the \DstarPlus channel and \ptJ interval  $25 \le \ptJ<50$~\GeV as a function of jet radius $R$ for \DstarPlus mesons from \Wtocs decays in events produced via the  \ttbar process for \zt (\protect\subref{app:results:moments_mean_Dstar_2tag_zt_ptbin2}--\protect\subref{app:results:moments_skew_Dstar_2tag_zt_ptbin2}),
\zl (\protect\subref{app:results:moments_mean_Dstar_2tag_zl_ptbin2}--\protect\subref{app:results:moments_skew_Dstar_2tag_zl_ptbin2}),
and \ptRel (\protect\subref{app:results:moments_mean_Dstar_2tag_ptRel_ptbin2} -
\protect\subref{app:results:moments_skew_Dstar_2tag_ptRel_ptbin2}).
The data points include the total uncertainties propagated from the unfolding covariance matrix.
MC predictions are overlaid; the lower panel shows the ratio to data (mean, RMS) or the difference (skewness).
For visual clarity the prediction points are shifted horizontally around the data point; a grey band around each jet radius groups the data point and the predictions for that radius.
}
\label{app:results:moments_Dstar_2tag_bin2}
\end{figure}

\begin{figure}[tbph]
\centering
\subfloat[]{
\includegraphics[width=0.32\textwidth]{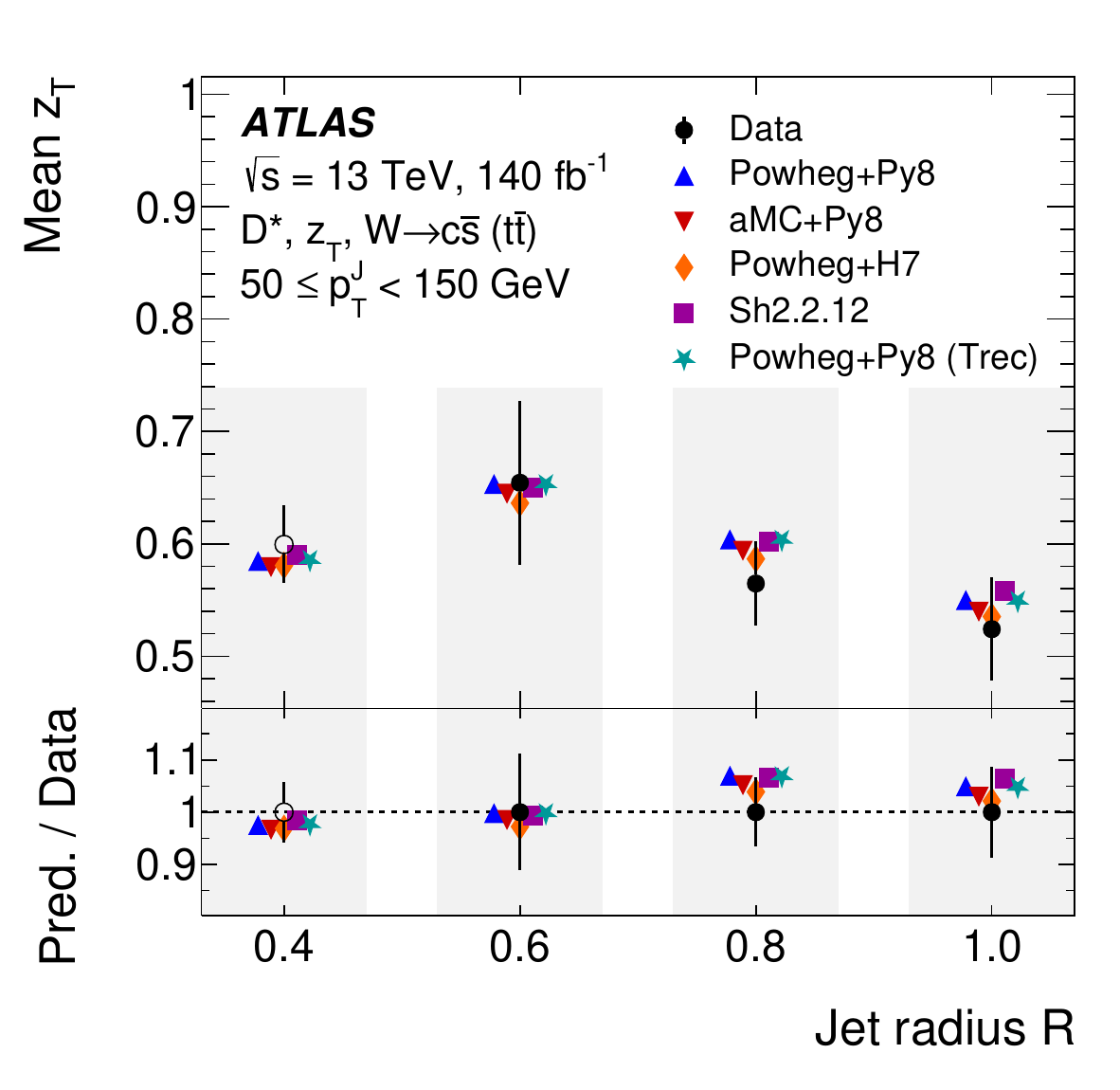}
\label{app:results:moments_mean_Dstar_2tag_zt_ptbin3}
}
\subfloat[]{
\includegraphics[width=0.32\textwidth]{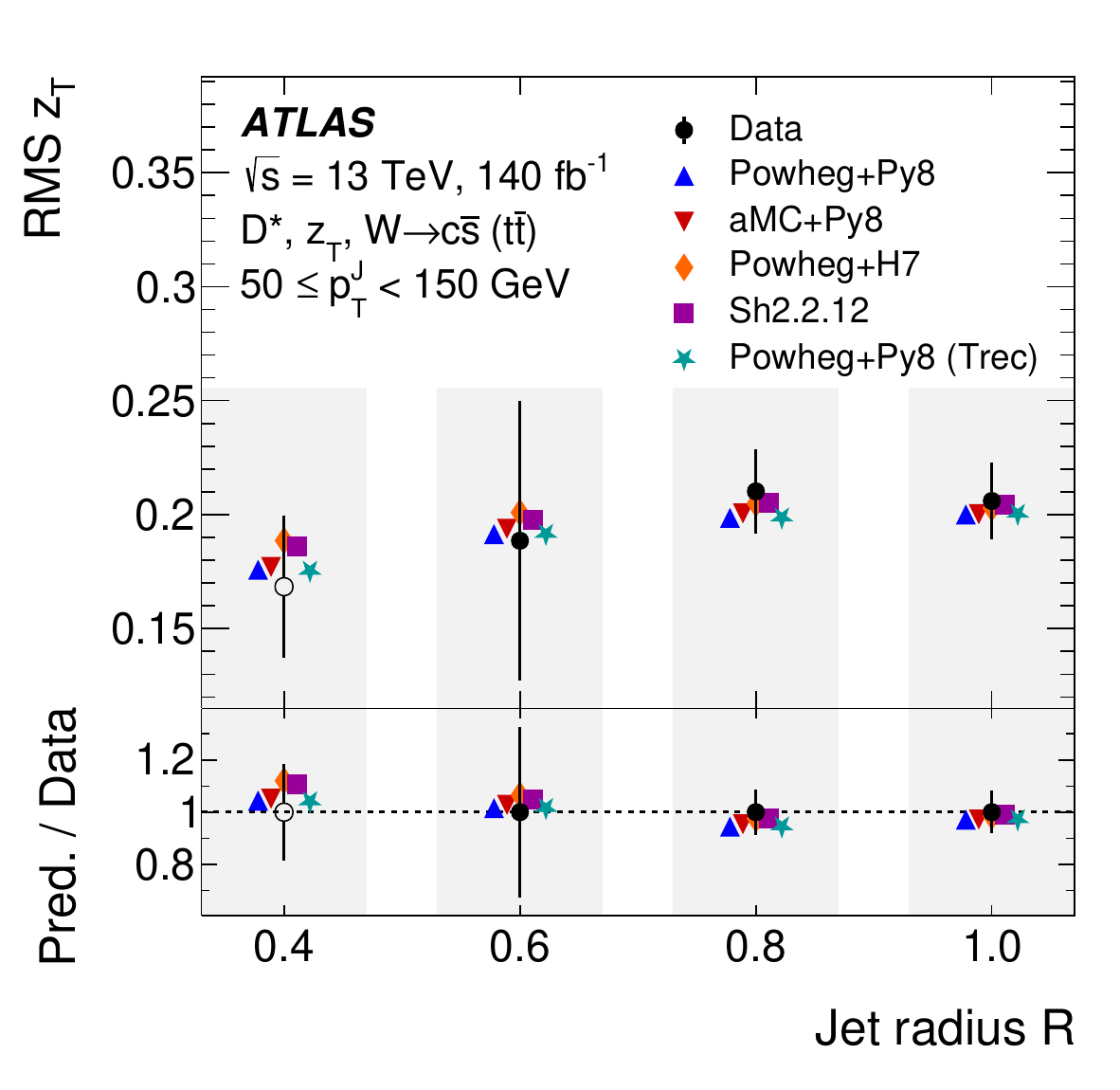}
}
\subfloat[]{
\includegraphics[width=0.32\textwidth]{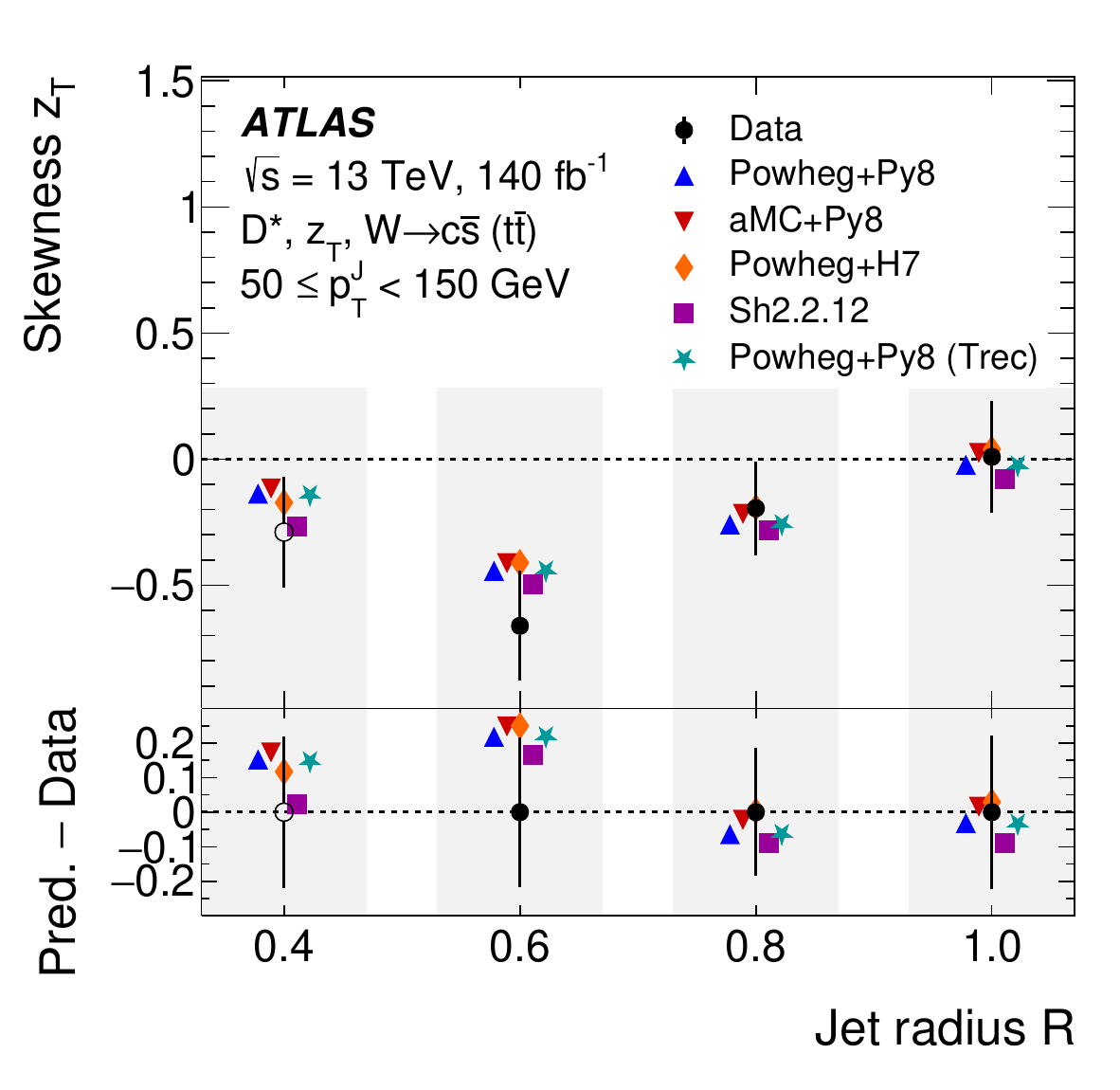}
\label{app:results:moments_skew_Dstar_2tag_zt_ptbin3}
}
\\
\subfloat[]{
\includegraphics[width=0.32\textwidth]{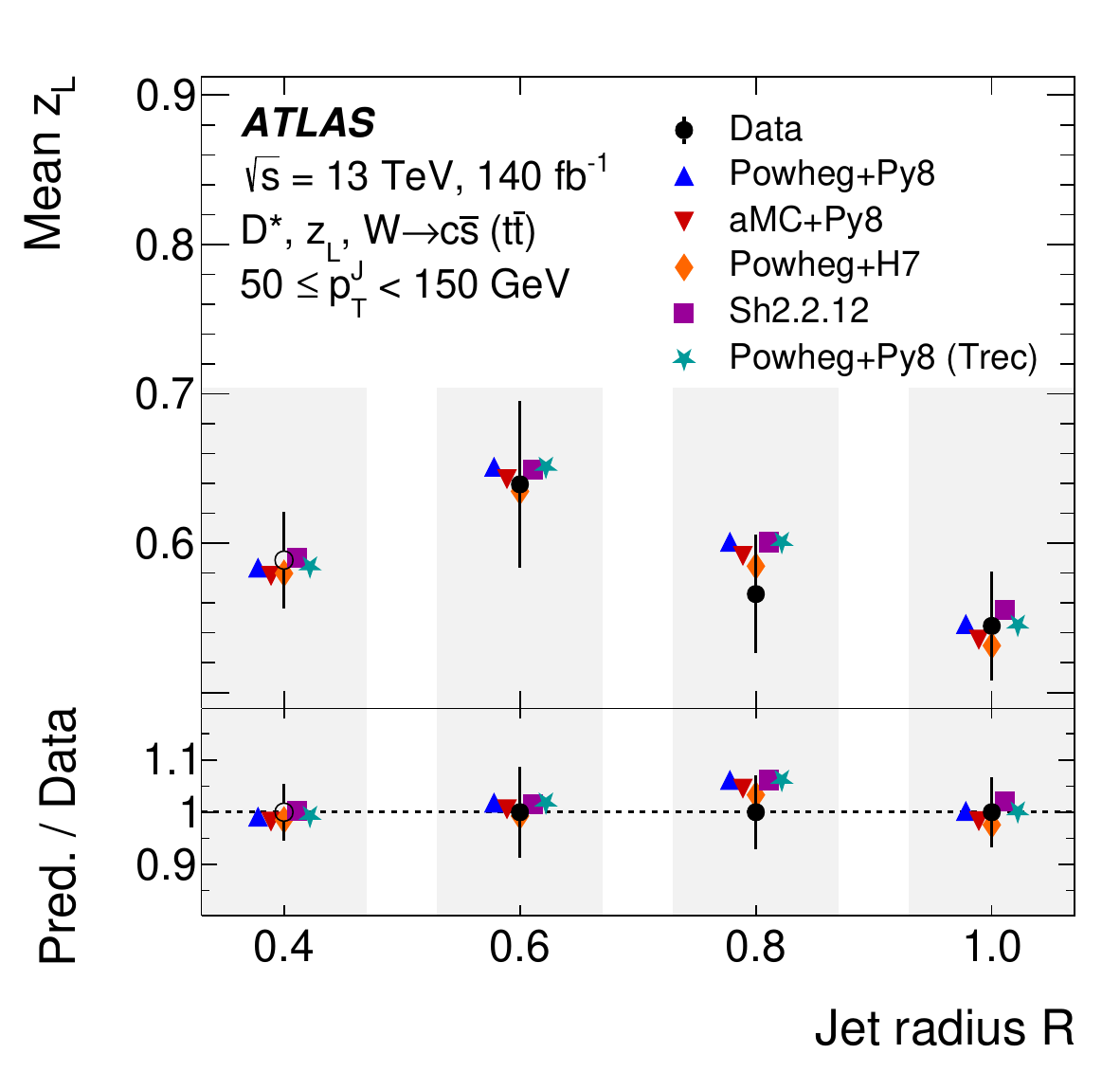}
\label{app:results:moments_mean_Dstar_2tag_zl_ptbin3}
}
\subfloat[]{
\includegraphics[width=0.32\textwidth]{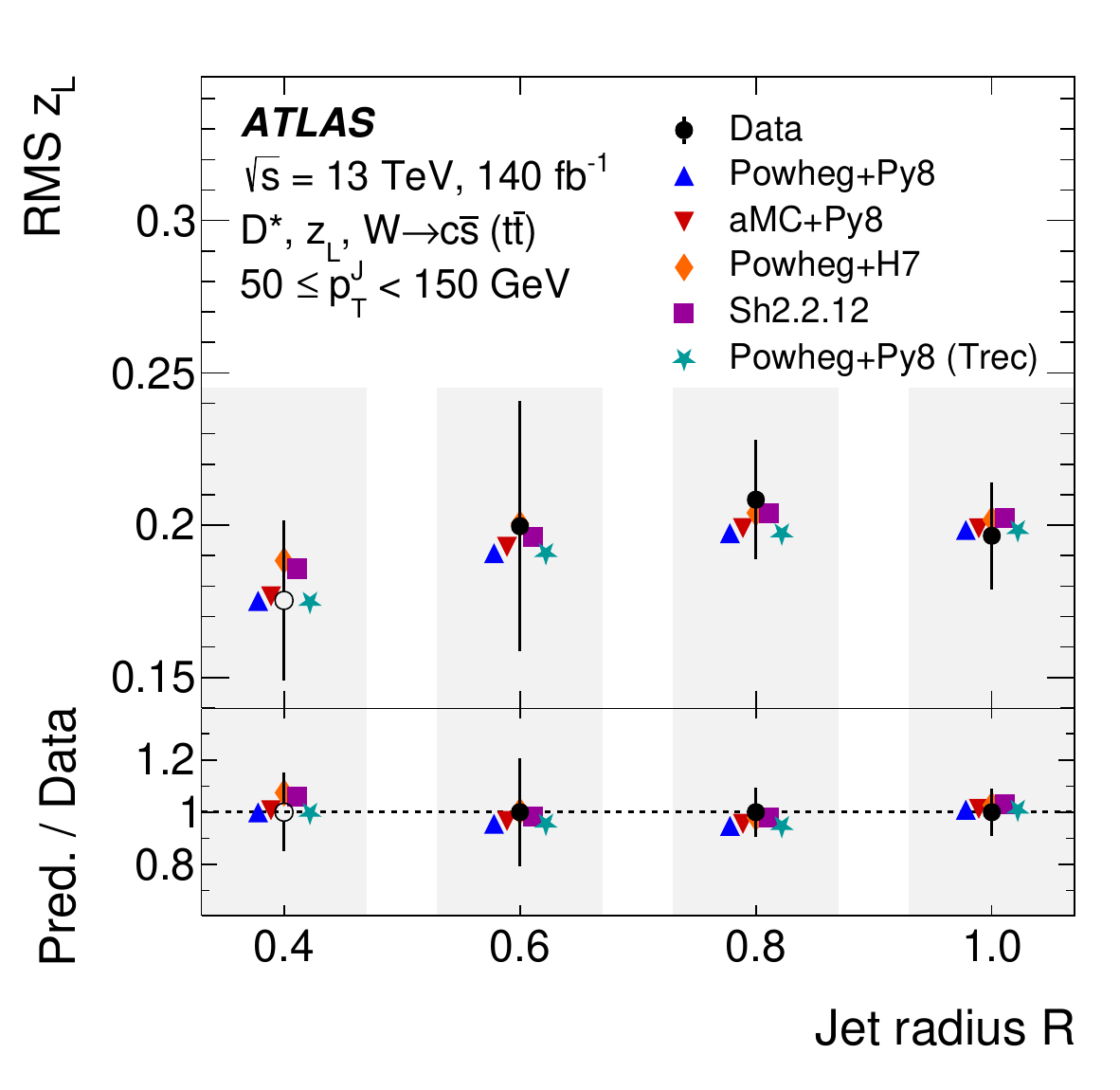}
}
\subfloat[]{
\includegraphics[width=0.32\textwidth]{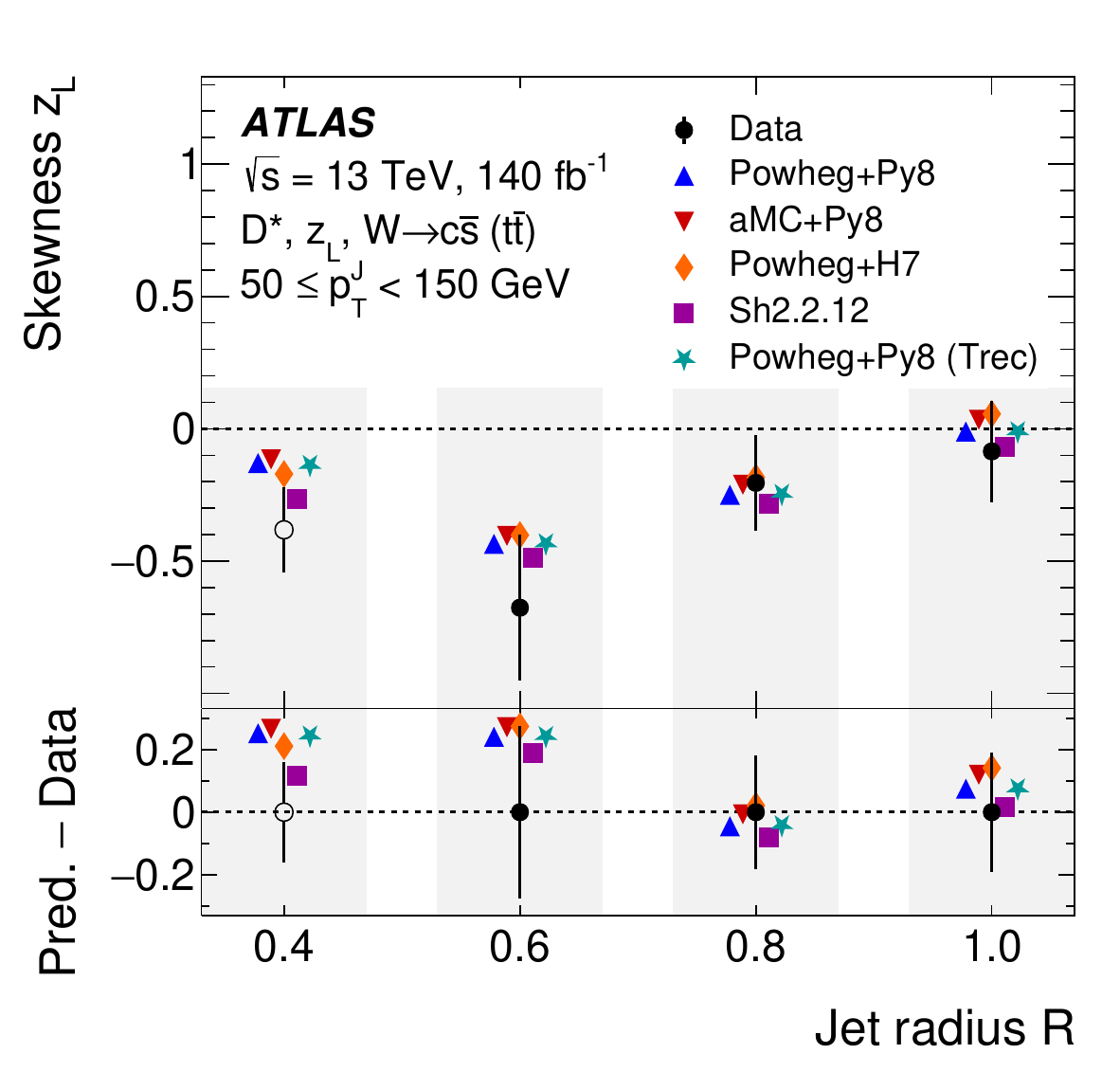}
\label{app:results:moments_skew_Dstar_2tag_zl_ptbin3}
}
\\
\subfloat[]{
\includegraphics[width=0.32\textwidth]{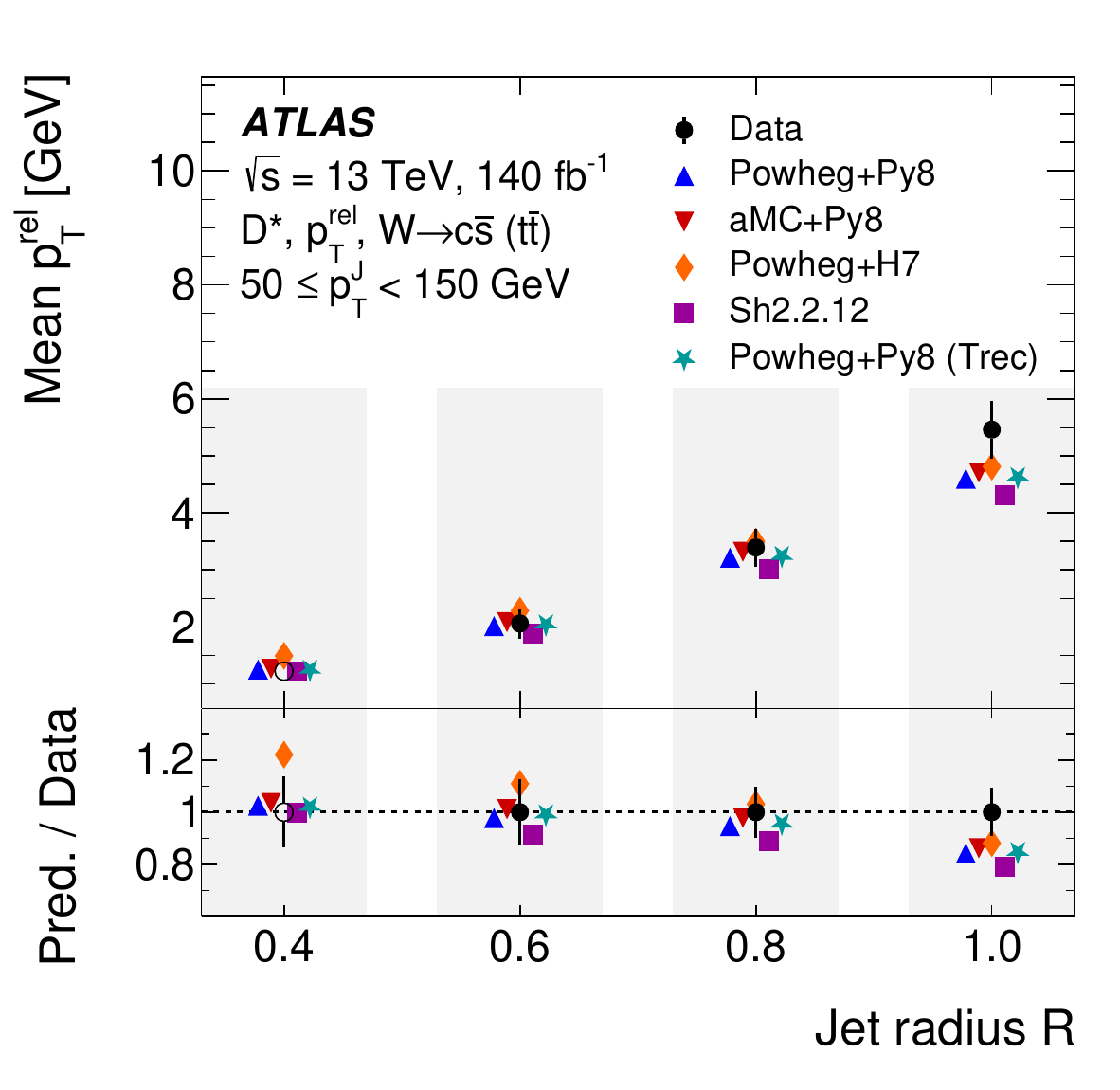}
\label{app:results:moments_mean_Dstar_2tag_ptRel_ptbin3}
}
\subfloat[]{
\includegraphics[width=0.32\textwidth]{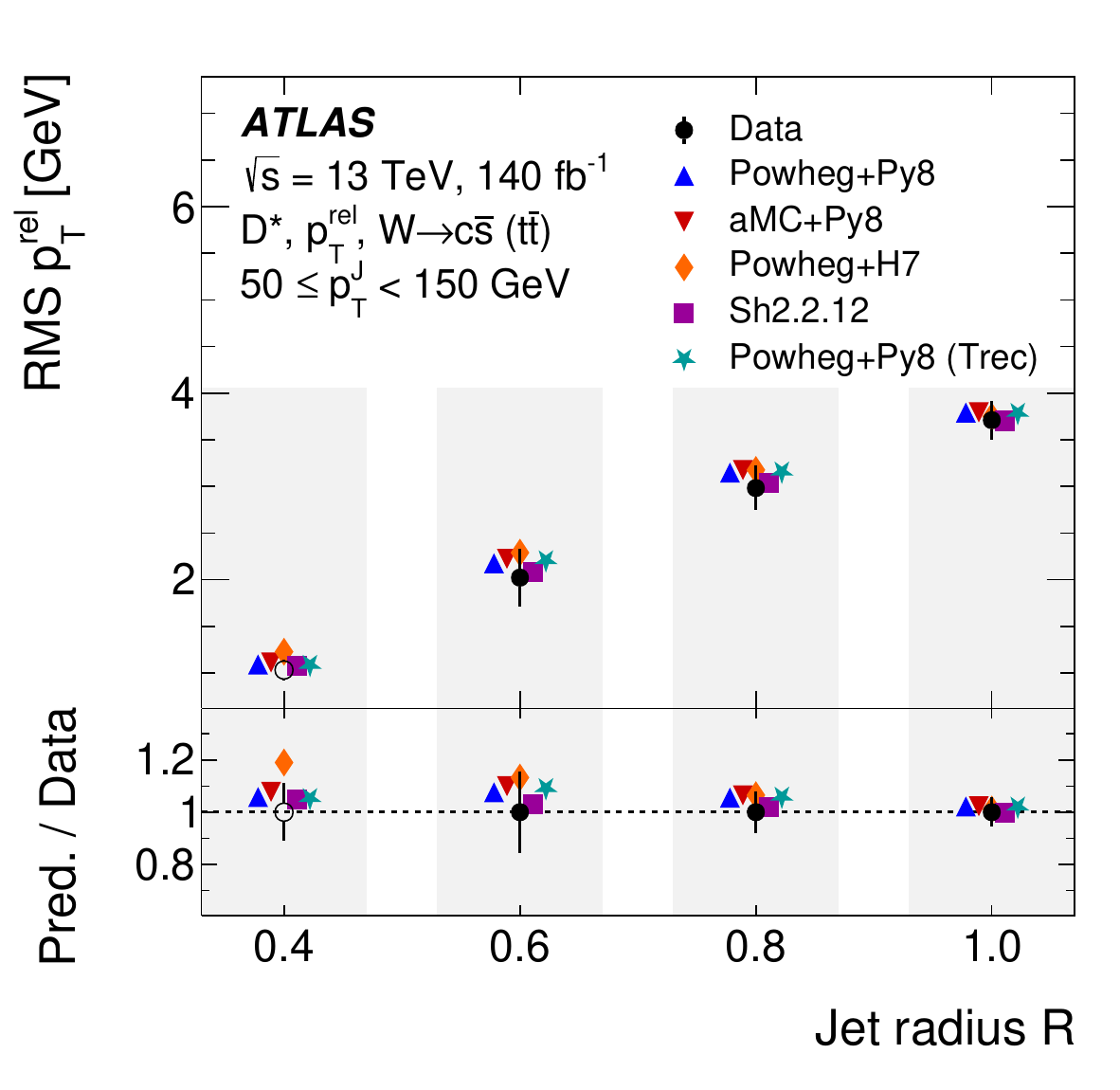}
}
\subfloat[]{
\includegraphics[width=0.32\textwidth]{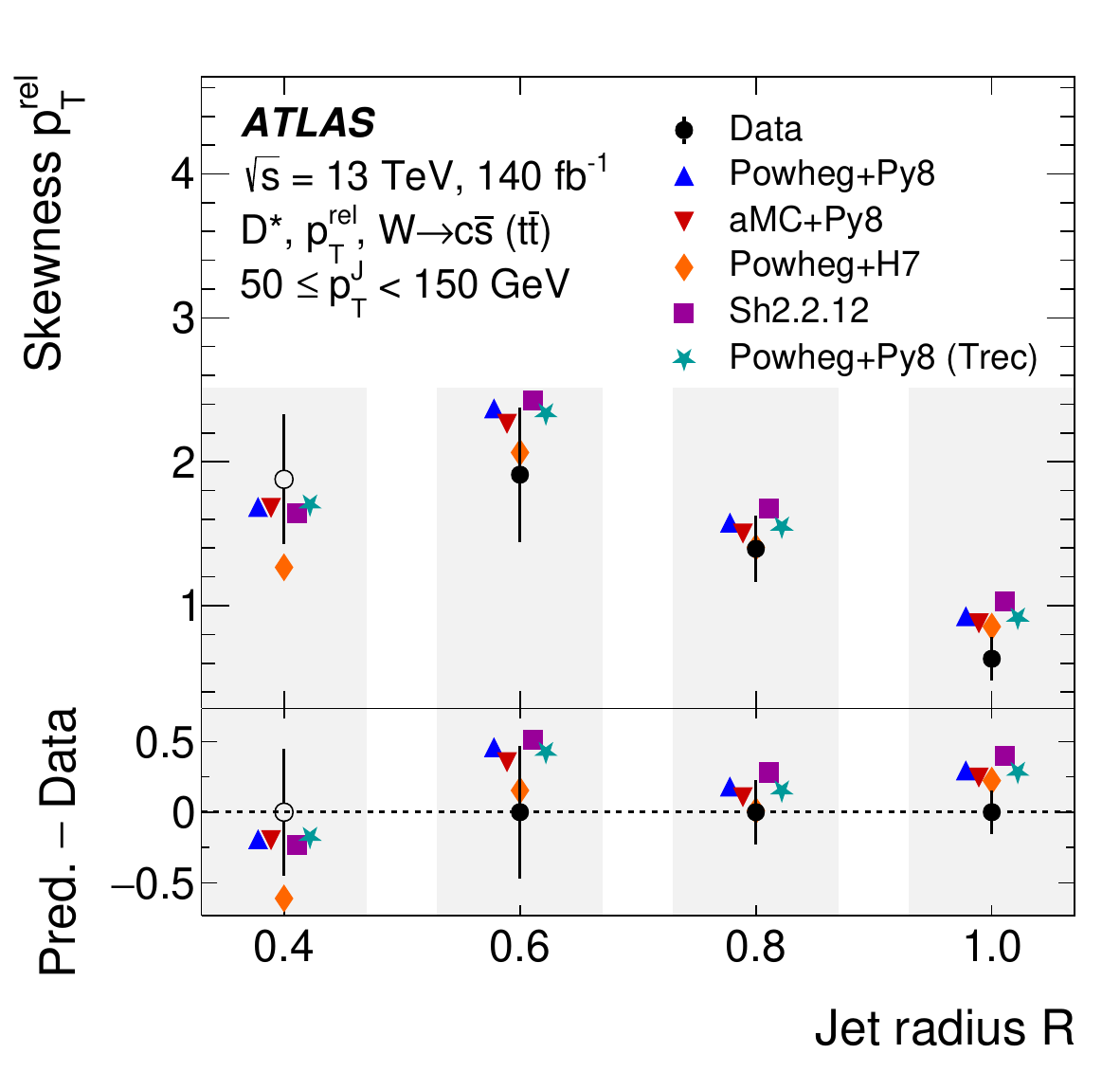}
\label{app:results:moments_skew_Dstar_2tag_ptRel_ptbin3}
}
\\
\caption{
Mean (left), RMS (centre), and skewness (right)  of the fragmentation observables measured using  the \DstarPlus channel and \ptJ interval  $50 \le \ptJ<150$~\GeV as a function of jet radius $R$ for \DstarPlus mesons from \Wtocs decays in events produced via the  \ttbar process for \zt (\protect\subref{app:results:moments_mean_Dstar_2tag_zt_ptbin3}--\protect\subref{app:results:moments_skew_Dstar_2tag_zt_ptbin3}),
\zl (\protect\subref{app:results:moments_mean_Dstar_2tag_zl_ptbin3}--\protect\subref{app:results:moments_skew_Dstar_2tag_zl_ptbin3}),
and \ptRel (\protect\subref{app:results:moments_mean_Dstar_2tag_ptRel_ptbin3} -
\protect\subref{app:results:moments_skew_Dstar_2tag_ptRel_ptbin3}).
The data points include the total uncertainties propagated from the unfolding covariance matrix.
MC predictions are overlaid; the lower panel shows the ratio to data (mean, RMS) or the difference (skewness).
For visual clarity the prediction points are shifted horizontally around the data point; a grey band around each jet radius groups the data point and the predictions for that radius.
}
\label{app:results:moments_Dstar_2tag_bin3}
\end{figure}

This appendix provides the \Dplus distributions for the
$\SI{20}{\GeV} \le \ptJ\  < \SI{25}{\GeV}$ interval in the \Wplusc process (\Fig{\ref{app:results:moments_Dplus_0tag_bin1}})
as well as the \DstarPlus distributions for all three \ptJ intervals above \SI{20}{\GeV} in the \Wplusc process
(\Fig{\ref{app:results:moments_Dstar_0tag_bin1}}, \Fig{\ref{app:results:moments_Dstar_0tag_bin2}} and \Fig{\ref{app:results:moments_Dstar_0tag_bin3}})
and in \Wtocs decays via the \ttbar process
(\Figs{\ref{app:results:moments_Dstar_2tag_bin2}}{\ref{app:results:moments_Dstar_2tag_bin3}}).

\FloatBarrier
\clearpage


\clearpage
\printbibliography
\clearpage
 
\begin{flushleft}
\hypersetup{urlcolor=black}
{\Large The ATLAS Collaboration}

\bigskip

\AtlasOrcid[0000-0002-6665-4934]{G.~Aad}$^\textrm{\scriptsize 102}$,
\AtlasOrcid[0000-0001-7616-1554]{E.~Aakvaag}$^\textrm{\scriptsize 18}$,
\AtlasOrcid[0000-0002-5888-2734]{B.~Abbott}$^\textrm{\scriptsize 121}$,
\AtlasOrcid[0000-0002-0287-5869]{S.~Abdelhameed}$^\textrm{\scriptsize 83b}$,
\AtlasOrcid[0000-0002-1002-1652]{K.~Abeling}$^\textrm{\scriptsize 54}$,
\AtlasOrcid[0000-0001-5763-2760]{N.J.~Abicht}$^\textrm{\scriptsize 48}$,
\AtlasOrcid[0000-0002-8496-9294]{S.H.~Abidi}$^\textrm{\scriptsize 30}$,
\AtlasOrcid[0009-0003-6578-220X]{M.~Aboelela}$^\textrm{\scriptsize 44}$,
\AtlasOrcid[0000-0002-9987-2292]{A.~Aboulhorma}$^\textrm{\scriptsize 36e}$,
\AtlasOrcid[0000-0001-5329-6640]{H.~Abramowicz}$^\textrm{\scriptsize 154}$
% ...
\bigskip
\\

% ...
$^{18}$Department for Physics and Technology, University of Bergen, Bergen; Norway.\\
% ...
$^{30}$Physics Department, Brookhaven National Laboratory, Upton NY; United States of America.\\
% ...
$^{36}$$^{(a)}$Facult\'e des Sciences Ain Chock, Universit\'e Hassan II de Casablanca;$^{(b)}$Facult\'{e} des Sciences, Universit\'{e} Ibn-Tofail, K\'{e}nitra;$^{(c)}$Facult\'e des Sciences Semlalia, Universit\'e Cadi Ayyad, LPHEA-Marrakech;$^{(d)}$LPMR, Facult\'e des Sciences, Universit\'e Mohamed Premier, Oujda;$^{(e)}$Facult\'e des sciences, Universit\'e Mohammed V, Rabat;$^{(f)}$Institute of Applied Physics, Mohammed VI Polytechnic University, Ben Guerir; Morocco.\\
% ...
$^{44}$Physics Department, Southern Methodist University, Dallas TX; United States of America.\\
% ...
$^{48}$Fakult\"{a}t Physik, Technische Universit{\"a}t Dortmund, Dortmund; Germany.\\
% ...
$^{54}$II. Physikalisches Institut, Georg-August-Universit\"{a}t G\"ottingen, G\"ottingen; Germany.\\
% ...
$^{83}$$^{(a)}$Khalifa University of Science and Technology, Abu Dhabi;$^{(b)}$New York University Abu Dhabi, Abu Dhabi;$^{(c)}$United Arab Emirates University, Al Ain;$^{(d)}$University of Sharjah, Sharjah; United Arab Emirates.\\
% ...
$^{102}$CPPM, Aix-Marseille Universit\'e, CNRS/IN2P3, Marseille; France.\\
% ...
$^{121}$Homer L. Dodge Department of Physics and Astronomy, University of Oklahoma, Norman OK; United States of America.\\
% ...
$^{154}$Raymond and Beverly Sackler School of Physics and Astronomy, Tel Aviv University, Tel Aviv; Israel.\\
% ...
$^{a}$ Also at Affiliated with an institute formerly covered by a cooperation agreement with CERN.\\
$^{b}$ Also at An-Najah National University, Nablus; Palestine.\\
$^{c}$ Also at Borough of Manhattan Community College, City University of New York, New York NY; United States of America.\\
$^{d}$ Also at Center for Interdisciplinary Research and Innovation (CIRI-AUTH), Thessaloniki; Greece.\\
$^{e}$ Also at Centre of Physics of the Universities of Minho and Porto (CF-UM-UP); Portugal.\\
$^{f}$ Also at CERN, Geneva; Switzerland.\\
% ...

\end{flushleft}


%

%
%

%
%
%
%

\end{document}